\documentclass[12pt,reqno,english]{article}
\usepackage[T1]{fontenc}
\usepackage[utf8]{inputenc}
\usepackage{xcolor}
\usepackage{babel}
\usepackage{mathtools}
\usepackage{dsfont}
\usepackage{amsmath}
\usepackage{amsthm}
\usepackage{amssymb}
\usepackage[a4paper,margin=1in,includefoot,footskip=23pt]{geometry}
\usepackage[protrusion=false]{microtype}
\usepackage{anyfontsize}
\usepackage{setspace}
\usepackage[authoryear,sort,semicolon]{natbib}
\makeatletter
\renewcommand{\footnotesize}{\@setfontsize\footnotesize{11pt}{13.6pt}}
\makeatother
\DeclareMathSizes{11}{11}{8}{6}
\usepackage{xurl}
\usepackage[pdfusetitle,colorlinks=true,allcolors=blue,bookmarksnumbered=true,bookmarksopen=false]{hyperref}
\hypersetup{pdftitle={Adaptive Hypothesis Testing for Nonparametric Quantile IV Models with Many Endogenous Regressors}}
\date{}
\renewenvironment{abstract}
  {\begin{center}\bfseries\abstractname\end{center}\par
   \setlength{\parfillskip}{0pt plus .6\linewidth}\indent\ignorespaces}
  {\par}
\numberwithin{equation}{section}
\allowdisplaybreaks[4]

\newcommand{\R}{\mathbb{R}}
\newcommand{\e}{\mathbb{E}}
\theoremstyle{plain}
\newtheorem{theorem}{Theorem}[section]
\newtheorem{lemma}{Lemma}[section]
\newtheorem{proposition}{Proposition}[section]
\newtheorem{assumption}{Assumption}[section]
\theoremstyle{definition}

\newtheorem{remark}{Remark}[section]

\newenvironment{steplist}{%
  \begin{list}{}{%
    \setlength{\leftmargin}{0pt}%
    \setlength{\labelwidth}{0pt}%
    \setlength{\labelsep}{0pt}%
    \setlength{\itemindent}{0pt}%
    \setlength{\listparindent}{\parindent}%
  }%
}{\end{list}}

\author{Chunrong Ai\thanks{School of Management and Economics, The Chinese University of Hong Kong, Shenzhen.\newline
  \hspace*{1.8em}Email: \href{mailto:chunrongai@cuhk.edu.cn}{chunrongai@cuhk.edu.cn}.}
  \texorpdfstring{\qquad}{ }Xiaohong Chen\thanks{Cowles Foundation for Research in Economics, Yale University.\newline
  \hspace*{1.8em}Email: \href{mailto:xiaohong.chen@yale.edu}{xiaohong.chen@yale.edu}.}
  \texorpdfstring{\qquad}{ }Zeqi Wu\thanks{Institute of Statistics and Big Data, Renmin University of China.\newline
  \hspace*{1.8em}Email: \href{mailto:wuzeqi@ruc.edu.cn}{wuzeqi@ruc.edu.cn}.}}

\usepackage{booktabs,array}
\usepackage{multirow}
\usepackage{threeparttable}
\newcommand{\tablenote}{%
  \footnotesize\setstretch{1}%
  \setlength{\labelsep}{0pt}%
  \item[] \textit{Notes.}\space}
\usepackage[font={normalsize,onehalfspacing}]{caption}
\usepackage{graphicx}
\usepackage[section]{placeins}

\setdisplayskipstretch{0.82}

\begin{document}
\frenchspacing
\title{Adaptive Hypothesis Testing for Nonparametric Quantile IV Models with Many Endogenous Regressors\footnote{We thank participants at the SLDS 2026 Conference in New York, Session 86 ``Machine Learning for Causal Inference and Econometrics'' for helpful comments.}}

\maketitle
\vspace{-6pt}

\begin{abstract}
This paper develops a novel adaptive hypothesis test of equality and inequality restrictions in nonparametric quantile instrumental variables models with partial identification and (possibly) many endogenous regressors. We first establish a new minimax lower bound on the separation rate, which shows how the complexity of the null class and the discontinuity of the quantile score can increase the conditional-moment distance required for detection above the classical $L^2$ separation rate. We then show that our adaptive test attains the minimax separation rate up to logarithmic factors, controls asymptotic size uniformly, and adapts to unknown smoothness and the degree of ill-posedness. It uses analytical chi-squared critical values and requires neither bootstrapping nor estimation of the identified set. Simulations show favorable finite-sample performance even with up to 50 endogenous regressors entering the structural function nonparametrically. Empirical applications examine symmetry in cereal demand, the Slutsky inequality in gasoline demand, and revealed preference restrictions on Engel curves.

\end{abstract}
\medskip
{\raggedright\noindent\textit{Keywords}: Nonparametric quantile IV; partial identification; many endogenous variables; adaptive testing; shape restrictions; random-feature neural networks\par}
{\raggedright\noindent\textit{JEL Classification}: C12, C14, C26\par}
\clearpage

\section{Introduction}
\label{sec:introduction}

Economic restrictions are valuable because they can sharpen identification, improve estimation, and make complex structural models more tractable.
For example, revealed preference inequalities can provide informative bounds on counterfactual demand \citep{blundellBrowningCrawford2008Bounds,blundellKristensenMatzkin2014Bounding}.
Imposing the Slutsky inequality can improve the precision of nonparametric demand estimates \citep{blundellHorowitzParey2012Gasoline,blundellHorowitzParey2017Nonseparable}.
In multiproduct markets, imposing symmetry within groups of competing products can substantially reduce the number of parameters needed to estimate demand \citep{compiani2022Market,monardo2026Scalable}.
Before imposing these restrictions, however, we need to know whether they are consistent with the data.

We develop a test of equality and inequality restrictions in nonparametric quantile instrumental variables (NPQIV) models with partial identification and many endogenous regressors.
At quantile $\tau\in(0,1)$, the NPQIV model imposes the conditional moment restriction
\begin{equation}
\mathbb E_{\mathbb P}[\mathds{1}\{Y\le h(X)\}-\tau\mid W]=0,
\label{eq:intro_npqiv_model}
\end{equation}
where $h$ is a structural quantile function, $Y$ is the outcome, $X$ contains possibly endogenous regressors, $W$ contains instruments and exogenous controls, and $\mathbb P$ is the joint law of $(Y,X,W)$.
The identified set $\mathcal I(\mathbb P)$ consists of all functions in a maintained class $\mathcal H$ that satisfy \eqref{eq:intro_npqiv_model}.
We assume that $\mathcal I(\mathbb P)$ is nonempty and let $\mathcal H_0\subseteq\mathcal H$ denote the class of functions satisfying the economic restriction.
We test $H_0:\mathcal I(\mathbb P)\cap\mathcal H_0\ne\varnothing$, that is, whether the conditional moment in \eqref{eq:intro_npqiv_model} is zero for at least one $h\in\mathcal H_0$.

To measure separation from the null, we ask how close the conditional moment in \eqref{eq:intro_npqiv_model} can come to zero as $h$ ranges over $\mathcal H_0$.
Specifically, we define the conditional-moment distance
\begin{equation}
 d_{\mathbb P}(\mathcal H_0,\mathcal I(\mathbb P))
 =\inf_{h\in\mathcal H_0}\|m_{\mathbb P}(\cdot;h)\|_{L^2(W)},
\label{eq:intro_moment_separation}
\end{equation}
where $m_{\mathbb P}(w;h)=\mathbb P(Y\le h(X)\mid W=w)-\tau$.
This distance is zero under the null.
How large must this distance be for a test to reject $H_0$ with probability approaching one?

Our first contribution is to derive a new minimax lower bound on the required separation.
We show that the minimax separation rate depends on both the smoothness of the conditional moments and the economic restriction being tested.
For example, testing permutation symmetry can require greater separation than testing additivity.
Although both null classes are infinite-dimensional, permutation symmetry allows interactions among all regressors, whereas additivity restricts each component to a single regressor.
The restriction affects the rate through the smoothness $p_{\mathrm R}$ and effective dimension $d_{\mathrm R}$ of $\mathcal H_0$ (Assumption~\ref{ass:minimax_canonical_primitives}(i) and Table~\ref{tab:null_class_indices}).
Let $p_w$ denote the Sobolev smoothness of the conditional moments $m_{\mathbb P}(\cdot;h)$ for $h\in\mathcal H_0$, and let $d_x$ and $d_w$ denote the dimensions of $X$ and $W$.
Theorem~\ref{thm:minimax_canonical_lower_sum} gives the minimax lower bound
\begin{equation}
\delta_n^{\star}
=n^{-\frac{2p_w}{4p_w+d_w}}\vee
\Bigl\{\bigl(\tfrac n{\log n}\bigr)^{-\frac{\max\{p_{\mathrm R}/d_{\mathrm R},p_w/d_w\}}{2\max\{p_{\mathrm R}/d_{\mathrm R},p_w/d_w\}+1}}(\log n)^{-2}\Bigr\}\vee\Bigl\{\bigl(\tfrac n{\log n}\bigr)^{-\frac{p_{\mathrm R}}{p_{\mathrm R}+d_{\mathrm R}}}(\log n)^{-1}\Bigr\}.
\label{eq:intro_lower_rate}
\end{equation}
The first term in \eqref{eq:intro_lower_rate} is the classical $L^2$ separation rate \citep{ingsterSuslina2003Nonparametric,ingsterSapatinas2009Minimax}.
It dominates for simple and parametric nulls ($p_{\mathrm R}=\infty$).
The second term captures the cost of searching over $\mathcal H_0$ for a function that comes close to satisfying \eqref{eq:intro_npqiv_model}.
This cost depends on the complexity of the null class, with smaller values of $p_{\mathrm R}/d_{\mathrm R}$ indicating greater complexity.
A similar dependence appears in the upper bounds on separation rates derived by \citet{bullNickl2013Adaptive} and \citet{gine2015Mathematical}.
The third term arises from the quantile indicator in \eqref{eq:intro_npqiv_model}.
Two nearby functions $h_1,h_2\in\mathcal H_0$ yield different indicators only when $Y$ falls between $h_1(X)$ and $h_2(X)$.
With few such observations, it can be difficult to tell which function comes closer to satisfying \eqref{eq:intro_npqiv_model}.
When the null class $\mathcal H_0$ has sufficiently low complexity ($p_{\mathrm R}/d_{\mathrm R}\ge 2p_w/d_w$), the lower bound in \eqref{eq:intro_lower_rate} reduces to the classical $L^2$ separation rate.
For more complex null classes, the second term exceeds the classical rate.
For even smaller values of $p_{\mathrm R}/d_{\mathrm R}$, the third term can exceed the second.
Thus, no test can attain the simple-null rate $n^{-2p_w/(4p_w+d_w)}$ uniformly over our model class when $p_{\mathrm R}/d_{\mathrm R}<2p_w/d_w$.

Our second contribution is to construct an adaptive test with uniform asymptotic size control and a separation rate that matches the minimax lower bound in \eqref{eq:intro_lower_rate} up to logarithmic factors.
To adapt to unknown smoothness and the degree of ill-posedness, we combine tests over a data-driven range of sieve dimensions $J$ \citep{spokoiny1996Adaptive,horowitzSpokoiny2001Adaptive,breunig2024Adaptive}.
For each $J$, we use $J$ functions of $W$ as instruments to approximate the conditional moments in \eqref{eq:intro_moment_separation}.
Our test statistic is based on the resulting approximation to the squared conditional-moment distance.
We reject if any statistic exceeds its Bonferroni-adjusted $\chi^2$ critical value.
The testing procedure is computationally simple.
It requires only one restricted fit per $J$ and involves neither bootstrapping nor estimation of the identified set.

For a given $J$, the power of our test depends on which functions of $W$ we choose.
Our third contribution is to develop an $X$-guided rule for choosing these instruments.
When $W$ is high-dimensional, approximating the conditional moments in \eqref{eq:intro_moment_separation} may require a large number $K$ of basis functions of $W$.
Under a given alternative, however, many of these functions may contribute noise but little signal \citep*{liLiaoZhou2026Learning}.
We therefore construct $J<K$ instruments as linear combinations of the $K$ basis functions.
Our rule is motivated by the use of fitted values of endogenous regressors as instruments in IV quantile regression \citep{ChernozhukovHansen2006,kaplanSun2017Smoothed}.
We regress $J$ basis functions of $X$ on the $K$ basis functions of $W$.
The fitted values help us describe how small departures from the conditional moment restriction in \eqref{eq:intro_npqiv_model} can vary with $W$.
We choose the $J$ instruments whose linear combinations best approximate these departures on average (Section~\ref{subsec:augmented_sieve_motivation}).
The aim is to improve power by reducing sampling noise while retaining as much of the signal as possible.
To implement the $X$-guided rule in high dimensions, we construct each basis using either balanced randomized splines or random-feature neural networks.
Both approaches allow us to choose $J$ and $K$ directly while accommodating interactions without constructing full tensor-product bases (Sections~\ref{subsec:bspline_sieves} and~\ref{subsec:random_feature_sieves}).

We conduct two simulation studies of multiproduct demand.
In both designs, the structural function is partially identified.
In the first design, adapted from \citet{compiani2022Market}, we test own-price monotonicity of inverse demand with up to 50 endogenous regressors and 50 instruments.
In the second, adapted from \citet{monardo2026Scalable}, we test symmetry across competing goods with up to 59 regressors and 60 instruments.
The results suggest that our $X$-guided test controls size and can have substantially higher power than its unguided counterpart, which simply uses the first $J$ basis functions of $W$ as instruments.

We also test for symmetry using the cereal demand data analyzed by \citet{fosgerauMonardoDePalma2024Inverse}.
We ask whether demand for a given cereal is invariant to permutations of competitors' price--share pairs within groups defined by brand and market segment.
We allow demand to depend on own price and the prices and relative shares of 25 competitors.
This gives us 51 endogenous regressors in 1,675 store--month observations.
Our adaptive tests reject within-group symmetry at all three quantiles, with all adjusted $p$-values below $0.001$.
Using the gasoline demand data of \citet{blundellHorowitzParey2017Nonseparable}, we do not reject the Slutsky inequality at any of the three quantiles.
This finding is consistent with consumer theory, which implies that compensated demand for gasoline is nonincreasing in its own price \citep{masColellWhinstonGreen1995Microeconomic}.
For mean Engel curves, we extend our test to nonparametric instrumental variables (NPIV) models with conditional mean restrictions.
We do not reject the generalized axiom of revealed preference at the $5\%$ level, consistent with \citet{blundellBrowningCrawford2003Engel}.
The NPQIV test yields the same conclusion for quantile Engel curves.

\paragraph{Related literature.}
Table~\ref{tab:iv_test_comparison} compares our test with existing
tests of economic restrictions in the NPIV and NPQIV literature.
The comparison covers identification assumptions, admissible null
classes, adaptive minimax properties, and the dimensions $(d_{x,\mathrm{en}},d_x,d_w)$
used in simulations and empirical applications.
Existing tests in NPIV and NPQIV models cover parametric, semiparametric, and shape restrictions on the structural function \citep{horowitz2006Testing,HorowitzLee2009,fangSeo2021Projection,breunig2024Adaptive}.
Under partial identification, \citet{santos2012Inference} and \citet{hong2017Inference} test whether at least one function in the identified set satisfies a system of linear equalities.
\citet{zhu2020Inference} also allows for inequalities, provided that the null class $\mathcal H_0$ is convex.
More generally, \citet*{chernozhukovNeweySantos2023Constrained} allow $\mathcal H_0$ to be nonconvex and establish uniform size control for tests of equality and inequality restrictions in conditional moment models.
In our NPQIV model, their sufficient condition for consistency against a fixed alternative is that the conditional-moment distance in \eqref{eq:intro_moment_separation} be positive.
We allow this distance to shrink with the sample size and ask how much separation is needed for power to converge uniformly to one.
We derive a minimax lower bound on the  separation rate and construct an adaptive test that attains this bound up to logarithmic factors.
We also differ from \citet*{chernozhukovNeweySantos2023Constrained} in how we compute critical values.
They estimate the restricted identified set $\mathcal I(\mathbb P)\cap\mathcal H_0$ and solve a constrained optimization problem for each bootstrap draw.
Our adaptive test uses analytical $\chi^2$ critical values and controls asymptotic size uniformly under partial identification.
It requires only one restricted fit per $J$ and no estimate of the identified set.

\begin{table}[!htp]
\centering
\begin{singlespace}
\caption{Hypothesis tests of economic restrictions in NPIV and NPQIV models}
\label{tab:iv_test_comparison}
\small
\setlength{\tabcolsep}{2pt}
\thinmuskip=0mu
\renewcommand{\arraystretch}{1.16}
\resizebox{\textwidth}{!}{%
\begin{tabular}{@{}lccccccc@{}}
\toprule
\multirow{2}{*}[-3pt]{Study}
& \multirow{2}{*}[-3pt]{Model}
& \multirow{2}{*}[-5pt]{\shortstack{Partial\\[3pt]identification}}
& \multicolumn{2}{c}{Null class $\mathcal H_0$}
& \multicolumn{2}{c}{Dim. ($d_{x,\mathrm{en}},d_x,d_w$)}
& \multirow{2}{*}[-5pt]{\shortstack{Adaptive\\[3pt]minimax}}\\
\cmidrule(lr){4-5}\cmidrule(lr){6-7}
& & & Nonconvex & Ineq. & Sim. & Appl. & \\
\midrule
\citet{horowitz2006Testing}
& NPIV & $\times$ & $\checkmark$ & $\times$
& $(1,1,1)$ & $(1,1,1)$ & $\times$\\
\citet{HorowitzLee2009}
& NPQIV & $\times$ & $\checkmark$ & $\times$
& $(1,1,1)$ & --- & $\times$\\
\citet{santos2012Inference}
& NPIV & $\checkmark$ & $\times$ & $\times$
& $(1,1,1)$ & $(1,1,1)$ & $\times$\\
\citet{ChenPouzo2015}
& CM & $\times$ & $\checkmark$ & $\times$
& $(1,1,1)^{{\textstyle\bullet}\,\triangle}$
& $(1,1,1)^{\textstyle\bullet}$ & $\times$\\
\addlinespace[3pt]
\citet{hong2017Inference}$^{a}$
& CM & $\checkmark$ & $\times$ & $\times$
& $(1,2,1)^{\textstyle\bullet}$ & $(1,1,1)^{\textstyle\bullet}$ & $\times$\\
\citet{zhu2020Inference}
& CM & $\checkmark$ & $\times$ & $\checkmark$
& $(1,1,1)^{\triangle}$ & --- & $\times$\\
\citet{fangSeo2021Projection}$^{b}$
& NPIV & $\times$ & $\times$ & $\checkmark$
& $(1,1,1)$ & --- & $\times$\\
\citet{chernozhukovNeweySantos2023Constrained}$^{c}$
& CM & $\checkmark$ & $\checkmark$ & $\checkmark$
& $(1,1,1)^{\triangle}$ & $(1,2,2)^{\triangle}$ & $\times$\\
\addlinespace[3pt]
\citet{breunig2024Adaptive}
& NPIV & $\times$ & $\times$ & $\checkmark$
& $(1,1,1)$ & $(5,6,8)$ & $\checkmark$\\
\midrule
\multicolumn{2}{@{}l}{This paper\hfill NPQIV, NPIV\enspace}
& $\checkmark$ & $\checkmark$ & $\checkmark$
& $(50,50,50)^{{\textstyle\bullet}\,\triangle}$
& $(51,51,5)^{\textstyle\bullet}$ & $\checkmark$\\
\bottomrule
\end{tabular}%
}
\par\smallskip
\begin{minipage}{\textwidth}
\footnotesize
\textit{Notes.} CM~$=$ conditional moment models, Ineq.~$=$ inequalities,
Dim.~$=$ dimensions.
For simulations (Sim.) and applications (Appl.), we report
$(d_{x,\mathrm{en}},d_x,d_w)$, where $d_{x,\mathrm{en}}$ is the number of
endogenous regressors in $X$.
For studies labeled CM and for this paper, the superscripts on
$(d_{x,\mathrm{en}},d_x,d_w)$ indicate whether the corresponding
simulation or empirical application uses NPIV
($\triangle$), NPQIV ($\bullet$), or both ($\bullet\,\triangle$).
A dash indicates that the study reports no comparable NPIV or NPQIV application.
All but the first two studies allow $\mathcal H_0$ to be infinite-dimensional.\\[2pt]
$^{a}$ \citet{hong2017Inference} uses a semiparametric quantile IV model
in the Monte Carlo simulations.\\[2pt]
$^{b}$ Since the published version of \citet{fangSeo2021Projection}
contains no NPIV simulations, we use the simulation from
\href{https://arxiv.org/abs/1910.07689v1}{Section~4 of their 2019 arXiv version}.\\[2pt]
$^{c}$ \citet{chernozhukovNeweySantos2023Constrained} allow partial
identification in general but assume point identification under the
null in their NPQIV example (Assumption~A.2.12(ii)).
Since the published version omits the simulation study,
we use the simulation from
\href{https://arxiv.org/abs/1509.06311v3}{Section~5.1 of their 2022 arXiv version}.
\end{minipage}
\end{singlespace}
\end{table}

Our results also contribute to the literature on minimax testing \citep{ingsterSuslina2003Nonparametric,spokoiny1996Adaptive,juditsky2002Nonparametric,bullNickl2013Adaptive}.
The closest adaptive testing result is that of \citet{breunig2024Adaptive}, who study point-identified NPIV models and measure separation in structural $L^2(X)$ distance.
We allow for partial identification and measure separation in conditional-moment distance.
\citet{breunig2024Adaptive} restrict the complexity of the null class so that simple and composite nulls have the same adaptive separation rate.
By contrast, our minimax lower bound shows that the complexity of the null class can raise the separation rate above the simple-null rate.
The discontinuity of quantile scores can further increase the separation required for detection.

\paragraph{Organization.} Section~\ref{sec:model_fixed_jk_statistics} presents the model and test. Section~\ref{sec:separation_rates} establishes the minimax lower bound and the size and power properties of our test. Sections~\ref{sec:simulation_evidence} and~\ref{sec:empirical_applications} report simulations and applications. The Appendix contains proofs and additional results.

\paragraph{Notation.} For vectors, $\|\cdot\|$ is the Euclidean norm;
for matrices, $\|\cdot\|$ is the operator norm, $\|\cdot\|_{F}$
is the Frobenius norm, and $\sigma_{\min}(A)$ denotes the smallest
singular value of a matrix $A$. Let $\mathbb P$ denote the joint law of one observation $Z=(Y,X,W)$.
We write $\mathbb E_{\mathbb P}$ for expectation under $\mathbb P$ and omit the subscript when the law is clear.
We define $\|g\|_{L^2(X)}=(\mathbb E_{\mathbb P}[g(X)^2])^{1/2}$ and $\|g\|_{L^2(W)}$ analogously.
For measurable functions $\ell$ and $u$, the bracket $[\ell,u]$ consists of all $f$ with $\ell\le f\le u$ pointwise.
We write $N_{[]}(\epsilon,\mathcal F,\|\cdot\|_\infty)$ for the minimum number of such brackets with bounded endpoints and $\|u-\ell\|_\infty\le\epsilon$ needed to cover $\mathcal F$.
For $p\ge0$, $H^p(\mathbb R^d)$ denotes the $L^2$ Sobolev space with norm $\|F\|_{H^p(\mathbb R^d)}^2=\int_{\mathbb R^d}(1+\|\xi\|^2)^p|\widehat F(\xi)|^2\,d\xi$, where $\widehat F$ denotes the Fourier transform of $F$, normalized so that $\|\widehat F\|_{L^2(\mathbb R^d)}=\|F\|_{L^2(\mathbb R^d)}$. For a bounded support $\mathcal S\subset\mathbb R^d$, $H^p(\mathcal S)$ consists of the restrictions of functions in $H^p(\mathbb R^d)$ to $\mathcal S$, with norm $\|f\|_{H^p(\mathcal S)}=\inf\{\|F\|_{H^p(\mathbb R^d)}:F\in H^p(\mathbb R^d),\ F|_{\mathcal S}=f\}$, where the equality is almost everywhere. For $p>d/2$, we use continuous representatives. A Sobolev ball in $H^p(\mathcal S)$ is a set $\{f\in H^p(\mathcal S):\|f\|_{H^p(\mathcal S)}\le M\}$, with radius $M>0$ fixed for each function class.

\section{Model and Testing Problem}

\label{sec:model_fixed_jk_statistics}

\subsection{Model, null classes, and separated alternatives}

\label{subsec:model_hypotheses_dictionaries}

The outcome $Y$ is real-valued, $X\in\mathcal{X}\subset\mathbb{R}^{d_{x}}$
is a vector of possibly endogenous regressors, and $W\in\mathcal{W}\subset\mathbb{R}^{d_{w}}$
is a vector of conditional (instrumental) variables. Fix a quantile
level $\tau\in(0,1)$. The nonparametric quantile instrumental variables
(NPQIV) model for an observed-data law $\mathbb P$ of $Z=(Y,X,W)$ is specified by
\begin{equation}
\mathbb E_{\mathbb P}[\mathds{1}\{Y\le h(X)\}-\tau\mid W]=0,\label{eq:npqiv_model}
\end{equation}
where $h\in\mathcal H\subset L^2(X)$ is a structural quantile function.
We take $\mathcal H$ to be the ball of radius $R$ in the Sobolev space
$H^{p_x}(\mathcal X)$, where $R>0$ and $p_x>d_x/2$ are fixed.
Let $\mathcal P$ denote the class of observed-data laws $\mathbb P$ for which \eqref{eq:npqiv_model} holds for at least one $h\in\mathcal H$. We observe an independent and
identically distributed (i.i.d.) sample $\{Z_i\}_{i=1}^n$ from $\mathbb P\in\mathcal P$.
For events involving this sample, we write $\mathbb P$ for the product law $\mathbb P^{\otimes n}$.

For a candidate $\varphi\in\mathcal H$, write
$\rho(Z,\varphi)=\mathds{1}\{Y\le\varphi(X)\}-\tau$ and
$m_{\mathbb P}(w;\varphi)=\e_{\mathbb P}[\rho(Z,\varphi)\mid W=w]$.
The identified set is
$\mathcal I(\mathbb P)=\{h\in\mathcal H:m_{\mathbb P}(W;h)=0\}$.
Every $\mathbb P\in\mathcal P$ has a nonempty identified set, which may contain
several structural functions. Let $\mathcal H_0\subset\mathcal H$
be a nonempty class satisfying the conjectured restriction. The class $\mathcal H_0$ may impose shape, semiparametric,
additive, or parametric restrictions, including combinations of these
restrictions.
For any $\varphi_1,\varphi_2\in\mathcal H$, define the conditional-moment pseudometric
$d_{\mathbb P}(\varphi_1,\varphi_2)
=\|m_{\mathbb P}(\cdot;\varphi_1)-m_{\mathbb P}(\cdot;\varphi_2)\|_{L^2(W)}$.
We measure separation between $\mathcal H_0$ and $\mathcal I(\mathbb P)$ by
\begin{equation}
\begin{split}
d_{\mathbb P}(\mathcal H_0,\mathcal I(\mathbb P))
&=\inf_{\varphi\in\mathcal H_0}\inf_{h\in\mathcal I(\mathbb P)}d_{\mathbb P}(\varphi,h)=\inf_{\varphi\in\mathcal H_0}\|m_{\mathbb P}(\cdot;\varphi)\|_{L^2(W)}.
\end{split}
\label{eq:conditional_moment_distance}
\end{equation}
The second equality uses $m_{\mathbb P}(\cdot;h)=0$ for every $h\in\mathcal I(\mathbb P)$.
For $\delta>0$ we test
\[
H_0:\mathcal I(\mathbb P)\cap\mathcal H_0\ne\varnothing
\qquad\text{against}\qquad
H_1(\delta):d_{\mathbb P}(\mathcal H_0,\mathcal I(\mathbb P))\ge\delta.
\]
Under $H_0$, at least one $h\in\mathcal I(\mathbb P)$ satisfies the restriction, so the infimum in \eqref{eq:conditional_moment_distance} is attained and equals zero.
A positive distance means that conditional-moment violations are uniformly bounded away from zero over $\mathcal H_0$.
Write $\mathcal P_0=\{\mathbb P\in\mathcal P:\mathcal I(\mathbb P)\cap\mathcal H_0\ne\varnothing\}$
and define the separated alternatives by
$\mathcal P_1(\delta)
=\{\mathbb P\in\mathcal P:d_{\mathbb P}(\mathcal H_0,\mathcal I(\mathbb P))\ge\delta\}$.

We seek to control size uniformly over $\mathcal P_0$ and to achieve uniform power over $\mathcal P_1(\delta)$.
For a measurable test $\mathtt T_n\in\{0,1\}$, where $\mathtt T_n=1$ denotes rejection,
we therefore consider the sum of its worst-case type I and type II error probabilities,
$\sup_{\mathbb P\in\mathcal P_0}\mathbb P(\mathtt T_n=1)
+\sup_{\mathbb P\in\mathcal P_1(\delta)}\mathbb P(\mathtt T_n=0)$.
A sequence $\delta_n^\star\to0$ provides a \emph{minimax lower bound}
on the separation rate if, for every $\alpha\in(0,1)$,
there exists $c_\alpha>0$ such that
\[
\liminf_{n\to\infty}\inf_{\mathtt T_n}
\left\{
\sup_{\mathbb P\in\mathcal P_0}\mathbb P(\mathtt T_n=1)
+\sup_{\mathbb P\in\mathcal P_1(c_\alpha\delta_n^\star)}
\mathbb P(\mathtt T_n=0)
\right\}>\alpha,
\]
where the infimum is over all measurable $\{0,1\}$-valued tests.
A test sequence $\mathtt T_{n,\alpha}$ attains a separation rate $\delta_n\to0$
at asymptotic level $\alpha\in(0,1)$ if, for some $0<M_\alpha<\infty$,
\[
\limsup_{n\to\infty}
\left\{
\sup_{\mathbb P\in\mathcal P_0}\mathbb P(\mathtt T_{n,\alpha}=1)
+\sup_{\mathbb P\in\mathcal P_1(M_\alpha\delta_n)}
\mathbb P(\mathtt T_{n,\alpha}=0)
\right\}\le\alpha.
\]
We call $\mathtt T_{n,\alpha}$ \emph{minimax rate-optimal} if $\delta_n\asymp\delta_n^\star$
and both bounds hold over the same model class.
Our minimax criterion follows from the minimax testing
literature \citep[e.g.,][]{ingsterSapatinas2009Minimax,breunig2024Adaptive},
with separation measured by \eqref{eq:conditional_moment_distance}.
Theorem~\ref{thm:minimax_canonical_lower_sum} establishes the lower
bound \eqref{eq:intro_lower_rate}. The adaptive test in
Section~\ref{subsec:adaptive_structural_grid} selects sieve dimensions
without prior knowledge of $p_w$ or $p_{\mathrm R}/d_{\mathrm R}$.
Theorem~\ref{thm:conditional_moment_power} shows that the test controls size
uniformly over $\mathcal P_0$ and that its power converges to one uniformly
over $\mathcal P_1(M\delta_n)$ for a sufficiently large fixed $M$.
For a wide range of null classes $\mathcal H_0$, the adaptive rate $\delta_n$
matches the lower bound $\delta_n^\star$ up to logarithmic factors.

\subsection{Adaptive testing procedure}

\label{subsec:adaptive_structural_grid}
\label{subsec:structure_space_test}

Let $\{\psi_j\}_{j\ge1}$ and $\{b_k\}_{k\ge1}$ be sieve bases for $L^2(X)$ and
$L^2(W)$, respectively. Write $\psi^J(x)=(\psi_1(x),\ldots,\psi_J(x))'$
for the structural sieve basis vector and $b^K(w)=(b_1(w),\ldots,b_K(w))'$
for the instrument sieve basis vector, where $K=K(J)>J$.
For a nominal level
$\alpha\in(0,1)$, the adaptive test is computed as follows.
\begin{steplist}

\item \textbf{Step 1. Select the candidate dimensions.}
Let $d_{x,\mathrm{en}}$ and $d_{x,\mathrm{ex}}$ denote the numbers of endogenous and exogenous coordinates of $X$, respectively, so that $d_x=d_{x,\mathrm{en}}+d_{x,\mathrm{ex}}$. We start the scan at
$\underline J_n=\max\{2d_x+1,\lfloor\frac{1+d_x+d_{x,\mathrm{ex}}}{2}\sqrt{\log_2(n/d_x)}\rfloor\}$
and fix $C_{\mathrm{RES}}>0$. For each $J=\underline J_n2^\ell$,
$\ell\ge0$, with $K(J)<n$, form the empirical Gram matrices
$\widehat G_{\psi,J}=n^{-1}\sum_{i=1}^n\psi^J(X_i)\psi^J(X_i)'$ and
$\widehat G_{b,K}=n^{-1}\sum_{i=1}^n b^K(W_i)b^K(W_i)'$, and compute
$\widehat S_{J,K}=\widehat G_{\psi,J}^{-1/2}
\left\{\frac1n\sum_{i=1}^n\psi^J(X_i)b^K(W_i)'\right\}
\widehat G_{b,K}^{-1/2}$.\footnote{\label{fn:singular_gram}Whenever a sample Gram matrix is singular,
we implicitly add $\epsilon I$ to it for some small $\epsilon>0$. For example, if $\widehat G_{b,K}$ is singular,
we replace it by $\widehat G_{b,K}+\epsilon I_K$. In our implementation, we take $\epsilon=10^{-8}$.
As shown in the proof of Lemma~\ref{lem:augmented_matrix_res_projector}, this adjustment does not affect
the asymptotic size and power results in Theorem~\ref{thm:conditional_moment_power}.}
The random exponential scan (RES) index set is
\begin{equation}
\widehat{\mathcal{I}}_{n}=\{(J,K(J)):J=\underline{J}_{n}2^{\ell},\ell\geq0,J<\widehat{J}_{n},K(J)<n\},\label{eq:adaptive_res_index_set}
\end{equation}
where the empirical upper bound is
\begin{equation}
\widehat{J}_{n}=\inf\left\{ J=\underline{J}_{n}2^{\ell}:C_{\mathrm{RES}}(\log\log n)K\sqrt{\frac{\log(K)}{n}}\ge\sigma_{\min}({\widehat{S}_{J,K}}),\ell\geq1,K(J)<n\right\} \label{eq:adaptive_res_upper_bound}
\end{equation}
with $\widehat{J}_{n}=\infty$ if the set is empty.

\item \textbf{Step 2. Compute the statistics.}
For each $(J,K)\in\widehat{\mathcal I}_n$, use the $X$-guided rule in \eqref{eq:sample_augmented_sieve_matrix} to compute $\widehat A_{J,K}$, which selects $J$ linear combinations of the $K$ basis functions of $W$ as instruments.
Let $\mathcal H_{0,J_{\mathrm R}}$ be deterministic, nonempty, nested subsets of $\mathcal H_0$ whose union is dense in $\mathcal H_0$, where
$J_{\mathrm R}=\max\{J,\lfloor\frac{\log_2(1+d_x)}{20(1+2d_{x,\mathrm{en}}/d_x)}\,n^{2/3}\rfloor\}$.
Compute the restricted fit by solving
\begin{equation}
\widehat{h}^{\mathrm{R}}_{J,K}\in\underset{\varphi\in\mathcal{H}_{0,J_{\mathrm R}}}{\arg\min}\left\Vert \frac{1}{n}\sum^{n}_{i=1}\widehat{A}_{J,K}\widehat{G}^{-1/2}_{b,K}b^{K}(W_{i})\rho(Z_{i},\varphi)\right\Vert ^{2}.\label{eq:restricted_jk_estimator}
\end{equation}
Appendix~\ref{app:restricted_fit_computation} describes the numerical implementation of \eqref{eq:restricted_jk_estimator}.
Delete the diagonal terms from the fitted quadratic criterion and
normalize to obtain the test statistic
\begin{equation}
\widehat{W}_{n}(J,K)=\frac{1}{n\tau(1-\tau)\sqrt{J}}\sum_{i\ne j}
\rho(Z_{i},\widehat{h}^{\mathrm{R}}_{J,K})\rho(Z_{j},\widehat{h}^{\mathrm{R}}_{J,K}) b^{K}(W_{i})^{\prime}\widehat{G}^{-1/2}_{b,K}
\widehat{A}^{\prime}_{J,K}\widehat{A}_{J,K}\widehat{G}^{-1/2}_{b,K}b^{K}(W_{j}).
\label{eq:jk_statistic}
\end{equation}

\item \textbf{Step 3. Apply the adaptive rejection rule.}
For each $(J,K)\in\widehat{\mathcal{I}}_n$, use the Bonferroni-adjusted
critical value
\begin{equation}
\widehat{\eta}_{J}(\alpha)=\frac{q(\alpha/|\widehat{\mathcal{I}}_{n}|,J)-J}{\sqrt{J}},\label{eq:adaptive_bonferroni_critical_value}
\end{equation}
where $q(a,J)$ is the $(1-a)$-quantile of the chi-square distribution
with $J$ degrees of freedom.
Reject the null when at least one statistic exceeds its critical value:
\begin{equation}
\widehat{\mathtt{T}}_{n}=\mathds{1}\left\{ \text{there exists }(J,K)\in\widehat{\mathcal{I}}_{n}\text{ such that }\widehat{W}_{n}(J,K)>\widehat{\eta}_{J}(\alpha)\right\} .\label{eq:phi_bonferroni_shell}
\end{equation}
The $p$-value is computed as
$\min\{1,\,|\widehat{\mathcal{I}}_{n}|\min_{(J,K)\in\widehat{\mathcal{I}}_{n}}
\mathbb{P}(\chi^{2}_{J}\ge J+\sqrt{J}\widehat{W}_{n}(J,K))\}$.
\end{steplist}

\begin{remark}[Choice of \texorpdfstring{\(C_{\mathrm{RES}}\)}{C_RES}]
\label{rem:res_calibration}
 The theory treats $C_{\mathrm{RES}}$ as a fixed positive constant.
The analogous RES rule in
\citet[equation~(2.11) and Remark~2.1]{breunig2024Adaptive} fixes the
tuning constant at $1.5$. In our higher-dimensional designs, however,
we find that this value can make the RES index set too small. We therefore choose the finite-sample
tuning constant $\widehat{C}_{\mathrm{RES}}$ as follows.
Let $(J_{0},K_{0})$ denote the first candidate
pair, with $J_{0}=\underline{J}_{n}$, and define
$\widehat{C}_{0,n}=3n^{1/4}/\{4(\log\log n)\,K_0\sqrt{\log K_0}\}$.
In the simulations and empirical applications, we set $\widehat{C}_{\mathrm{RES}}=\min\{1,\widehat{C}_{0,n}\}$
and hold this value fixed across candidate $J$.
Since $K_0\asymp J_0$ and $J_0\asymp\sqrt{\log n}$,
$\widehat C_{0,n}\asymp n^{1/4}/\{(\log n)^{1/2}(\log\log n)^{3/2}\}\to\infty$.
Hence $\widehat C_{\mathrm{RES}}=1$ for all sufficiently large $n$,
so Theorem~\ref{thm:conditional_moment_power} remains valid with this choice.
\end{remark}

\begin{remark}[Choice of \texorpdfstring{$\underline J_n$ and $J_{\mathrm R}$}{the starting and restricted sieve dimensions}]
Steps~1 and~2 specify the starting dimension $\underline J_n$ and the restricted sieve dimension $J_{\mathrm R}$, respectively. We use these choices in our simulations and empirical applications.
\citet{chen2018Optimal} observe that when some regressors are exogenous, the NPIV problem can be less ill-posed, allowing the sieve dimension to grow faster.
Motivated by this observation, our finite-sample rules allow a larger $\underline J_n$ and, at each candidate $J$, a larger $J_{\mathrm R}$ when a greater share of the regressors is exogenous.
Since $d_x$ is fixed, the starting dimension $\underline J_n\asymp\sqrt{\log n}$ is eventually smaller than the dimension needed to attain the adaptive separation rate.
Under the assumptions of Theorem~\ref{thm:conditional_moment_power}, the RES index set $\widehat{\mathcal I}_n$ therefore contains, with probability tending to one, a pair $(J,K(J))$ at which the test attains this rate.
The bound $J_{\mathrm R}\gtrsim n^{2/3}$ and Assumption~\ref{ass:sieve_approximation}(iii) ensure that, under the null, the restricted sieve $\mathcal H_{0,J_{\mathrm R}}$ can approximate at least one $h\in\mathcal I(\mathbb P)\cap\mathcal H_0$ with error $O(n^{-1/2})$ in the conditional-moment distance $d_{\mathbb P}$.
\end{remark}

Like the adaptive NPIV test of \citet{breunig2024Adaptive}, our test uses
a diagonal-deleted quadratic statistic, a random exponential scan over
sieve dimensions, and Bonferroni-adjusted chi-square critical values.
A central difference is the choice of the matrix $\widehat A_{J,K}$ in
\eqref{eq:jk_statistic}. Their matrix $\widehat A_{J,K}$ comes from sieve two-stage least
squares and yields a statistic that measures structural separation in
$L^2(X)$. Our matrix $\widehat A_{J,K}$ selects $J$ orthonormal
combinations of the $K$ instrument functions to maximize the signal
they jointly capture on average across a family of local departures
from the conditional quantile restriction.
Section~\ref{subsec:augmented_sieve_motivation} derives the
selection criterion in \eqref{eq:sample_augmented_sieve_matrix} and shows
how to solve it using singular value decomposition (SVD).

\subsection{\texorpdfstring{$X$}{X}-guided instrument selection}
\label{subsec:augmented_sieve_motivation}

A standard approach to testing conditional moment restrictions is to form unconditional moments with $K$ instrument basis functions, allowing $K$ to grow with the sample size \citep[e.g.,][]{deJongBierens1994,donaldImbensNewey2003,breunig2020SpecificationTesting,chernozhukovNeweySantos2023Constrained}.
When $W$ is high-dimensional, approximating a range of conditional moments may require a large $K$. A particular departure from zero, however, may be concentrated in only a few instrument directions. Directions orthogonal to that departure have zero population moments, yet their sample moments still contribute noise to the statistic.

To see how this noise accumulates across directions, suppose the null hypothesis holds. Then $\e[\rho(Z,h)\mid W]=0$ for some $h\in\mathcal H_0$.
Fix $(J,K)$ and write $\widetilde b^K(W)=G_{b,K}^{-1/2}b^K(W)$, where $G_{b,K}=\e[b^K(W)b^K(W)']$.
At this $h$, each component of the sample moment vector $n^{-1}\sum_{i=1}^n\widetilde b^K(W_i)\rho(Z_i,h)$ has mean zero and variance $\tau(1-\tau)/n$.
The squared norm of the vector, scaled by $n/\{\tau(1-\tau)\}$, has a $\chi_K^2$ limit.
For a fixed $A\in\mathbb R^{J\times K}$ with $AA'=I_J$, the $J$ instruments $A\widetilde b^K(W)$ are orthonormal and give a $\chi_J^2$ limit under the same scaling.
Thus using $J$ directions reduces the standard deviation of the limiting null distribution from $\sqrt{2K}$ to $\sqrt{2J}$.

It remains to choose $A$. To this end, we examine which instrument directions
capture the first-order change in the conditional moment when
$h\in\mathcal I(\mathbb P)$ is perturbed to $h+t\Delta$, with $\Delta\in L^2(X)$.
Suppose the conditional density $f_{Y\mid X,W,\mathbb P}$ is continuous at $h(X)$ and satisfies the bound in Assumption~\ref{ass:sampling_density}. Separating the density at $h(X)$ into its conditional mean given $X$ and a remainder gives
\begin{equation}
\begin{aligned}
&\left.\frac{\partial}{\partial t}m_{\mathbb P}(W;h+t\Delta)\right|_{t=0}
 =\e[\Delta(X) f_{Y\mid X,W,\mathbb P}(h(X)\mid X,W)\mid W]\\
&=\e\!\left[\Delta(X)\e[f_{Y\mid X,W,\mathbb P}(h(X)\mid X,W)\mid X]\mid W\right]\\
&\quad+\e\!\left[\Delta(X)\big\{f_{Y\mid X,W,\mathbb P}(h(X)\mid X,W)
 -\e[f_{Y\mid X,W,\mathbb P}(h(X)\mid X,W)\mid X]\big\}\mid W\right].
\end{aligned}
\label{eq:conditional_drift_decomposition}
\end{equation}
For example, if the conditional density at $h(X)$ is a positive constant, the derivative in \eqref{eq:conditional_drift_decomposition} for $\Delta=\psi_j$ is proportional to $\e[\psi_j(X)\mid W]$.
More generally, the first term of \eqref{eq:conditional_drift_decomposition} is the conditional expectation of a function of $X$ given $W$, so the structural sieve can guide our choice of instrument directions.
We approximate this term by a linear combination of the conditional means $\e[\widetilde\psi^J(X)\mid W]$, where $\widetilde\psi^J(X)=G_{\psi,J}^{-1/2}\psi^J(X)$ and $G_{\psi,J}=\e[\psi^J(X)\psi^J(X)']$.
Since these conditional means are unknown, we project each onto the span of $b^K(W)$. With $S_{J,K}=\e[\widetilde\psi^J(X)\widetilde b^K(W)']$, the vector of projections is $S_{J,K}\widetilde b^K(W)$.
Since $S_{J,K}$ has full row rank under Assumption~\ref{ass:augmented_geometry_res}, its SVD gives an orthonormal basis $V_{J,K}\widetilde b^K(W)$ for the span of these projections.
The rows of $V_{J,K}$ are the transposes of the leading $J$ right singular vectors of $S_{J,K}$.

The second term in \eqref{eq:conditional_drift_decomposition} can fall outside the span of $V_{J,K}\widetilde b^K(W)$.
We therefore choose $A_{J,K}$ so that the span of the $J$ instruments $A_{J,K}\widetilde b^K(W)$ contains the first $r=r(J)\in\{1,\ldots,J-1\}$ instrument basis functions, collected in $b^r(W)=(b_1(W),\ldots,b_r(W))'$.
To express these functions in the same coordinates, let $\Pi_{K,r}=(I_r,0_{r\times(K-r)})'$ and $B_{K,r}=G_{b,K}^{1/2}\Pi_{K,r}G_{b,r}^{-1/2}$.
Then $B_{K,r}'B_{K,r}=I_r$ and $B_{K,r}'\widetilde b^K(W)=\widetilde b^r(W)$, where $\widetilde b^r(W)=G_{b,r}^{-1/2}b^r(W)$.

We first remove the part of $V_{J,K}\widetilde b^K(W)$ that lies in the span of $b^r(W)$. Subtracting the componentwise projection onto this span gives $\widetilde\phi^J(W)=V_{J,K}(I_K-B_{K,r}B_{K,r}')\widetilde b^K(W)$.
We approximate the derivative in \eqref{eq:conditional_drift_decomposition} by $\alpha'\widetilde\phi^J(W)+\beta'\widetilde b^r(W)$, with $\alpha\in\mathbb R^J$ and $\beta\in\mathbb R^r$.
For any $(\alpha,\beta)$, the vector $\e[A\widetilde b^K(W)\{\alpha'\widetilde\phi^J(W)+\beta'\widetilde b^r(W)\}]$ gives the approximate first-order change in the $J$ moments formed with the selected instruments $A\widetilde b^K(W)$.
Its squared norm measures the signal captured by $A$ for that departure.
We choose $A$ to maximize the average signal over coefficient pairs on the unit sphere,
\[
 A_{J,K}\in\underset{A\in\mathbb R^{J\times K}:\,AA'=I_J}{\arg\max}
 \int_{\|\alpha\|^2+\|\beta\|^2=1}
 \left\|\e\!\left[A\widetilde b^K(W)
 \big\{\alpha'\widetilde\phi^J(W)+\beta'\widetilde b^r(W)\big\}\right]\right\|^2
 \,d\sigma(\alpha,\beta),
\]
where $\sigma$ is the uniform probability measure on the unit sphere of coefficient pairs $(\alpha,\beta)$.
By symmetry of the unit sphere, the cross terms average to zero and each squared coefficient averages to $1/(J+r)$, giving the equivalent criterion
\begin{equation}
 A_{J,K}\in\underset{A\in\mathbb R^{J\times K}:\,AA'=I_J}{\arg\max}
 \left\{\|A(I_K-B_{K,r}B_{K,r}')V_{J,K}'\|_F^2
 +\|AB_{K,r}\|_F^2\right\}.
\label{eq:reference_drift_matrix_criterion}
\end{equation}

Step~2 in Section~\ref{subsec:adaptive_structural_grid} uses the sample analogue of \eqref{eq:reference_drift_matrix_criterion},
\begin{equation}
\widehat A_{J,K}\in\underset{A\in\mathbb R^{J\times K}:\,AA'=I_J}{\arg\max}
\left\{\|A(I_K-\widehat B_{K,r}\widehat B_{K,r}')\widehat V_{J,K}'\|_F^2
+\|A\widehat B_{K,r}\|_F^2\right\},
\label{eq:sample_augmented_sieve_matrix}
\end{equation}
where $\widehat G_{b,r}=\Pi_{K,r}'\widehat G_{b,K}\Pi_{K,r}$,
$\widehat B_{K,r}=\widehat G_{b,K}^{1/2}\Pi_{K,r}\widehat G_{b,r}^{-1/2}$,
and the columns of $\widehat V_{J,K}'$ are the leading $J$ right singular vectors of $\widehat S_{J,K}$ from Step~1.
Let $\widehat u_1,\ldots,\widehat u_{J-r}$ be the last $J-r$ right singular vectors in a full SVD of $\widehat B_{K,r}'\widehat V_{J,K}'$.
We solve \eqref{eq:sample_augmented_sieve_matrix} by setting $\widehat A_{J,K}'=[\widehat B_{K,r},\,\widehat V_{J,K}'\widehat u_1,\ldots,\widehat V_{J,K}'\widehat u_{J-r}]$.\footnote{We select the $J$ instruments using only $X$ and $W$. For related approaches to choosing functions of $W$, see \citet*{chenLeeSeoSong2025Inference}, who maximize an
$\ell_1$-penalized Bierens statistic over exponential functions of $W$,
and \citet*{liLiaoZhou2026Learning}, who use Lasso to select series
terms for approximating the conditional moment function.}

\begin{remark}[Choice of \texorpdfstring{\(K(J)\) and \(r(J)\)}{K(J) and r(J)}]
We fix $K(J)$ as a nondecreasing function of $J$, so the search in \eqref{eq:adaptive_res_index_set} ranges over $J$ alone. Following \citet[Remark~2.2]{breunig2024Adaptive}, we take $K(J)$ proportional to $J$. Choosing $K(J)>J$ gives us a larger instrument basis from which to select $J$ directions. Our default is $K(J)=10J$.
We retain the first $r(J)=\max\{\lfloor0.1J\rfloor,1\}$ instrument basis functions and use the structural sieve to select the remaining $J-r(J)$ directions.
\end{remark}

\begin{remark}[Gains from \texorpdfstring{$X$}{X}-guided instrument selection]
\label{rem:guided_instrument_gains}
For a given number of instruments $J$, our $X$-guided rule can capture signals that would be missed by simply taking the first $J$ components of $b^K(W)$, collected in $b^J(W)$.
We refer to the latter approach as \emph{unguided instrument selection}.
The unguided test uses $\widehat B_{K,J}'$ in place of $\widehat A_{J,K}$ throughout the testing procedure, where $\widehat B_{K,J}$ is obtained by setting $r=J$ in the definition of $\widehat B_{K,r}$.
The resulting instruments are $\widehat G_{b,J}^{-1/2}b^J(W)$.
Under the assumptions of Theorem~\ref{thm:conditional_moment_power}, both tests control asymptotic size uniformly and attain the same adaptive separation rate.\footnote{Both rules retain the first $r(J)$ instrument basis functions.
Since $r(J)\asymp J$, the lower bound on the projected signal in Lemma~\ref{lem:w_sieve_bridge_smooth_moments} applies to both rules.}
Nevertheless, their finite-sample power can differ substantially, depending on the relationship between $X$ and $W$.

Consider first the case of quantile regression (QR), where $X=W$. Suppose that $\psi^J(X)=b^J(W)$ for every candidate $J$ and that the sample Gram matrices are nonsingular.
Then $\widehat S_{J,K}'=\widehat B_{K,J}$ for each $(J,K)\in\widehat{\mathcal I}_n$.
Since the column space of $\widehat B_{K,J}$ contains that of $\widehat B_{K,r}$, the construction following \eqref{eq:sample_augmented_sieve_matrix} gives
$\widehat A_{J,K}'\widehat A_{J,K}=\widehat B_{K,J}\widehat B_{K,J}'$.
Hence the $X$-guided instruments $\widehat A_{J,K}\widehat G_{b,K}^{-1/2}b^K(W)$ are an orthogonal transformation of the unguided instruments $\widehat G_{b,J}^{-1/2}b^J(W)$.
The criterion in \eqref{eq:restricted_jk_estimator} is invariant to this transformation.
Using the same rule to select a minimizer in \eqref{eq:restricted_jk_estimator}, we obtain the same restricted fit $\widehat h^{\mathrm R}_{J,K}$ and hence the same statistic in \eqref{eq:jk_statistic}.
Thus the two tests coincide even in finite samples.

In models with endogenous regressors, $X$-guided instrument selection can substantially improve finite-sample power.
To see why, recall from the example following \eqref{eq:conditional_drift_decomposition} that for $\Delta=\psi_j$, the first-order change in the conditional moment is proportional to $\e[\psi_j(X)\mid W]$.
For $j\leq J$, this conditional mean equals $b_j(W)$ in the QR setting above.
With endogenous regressors, however, much of the variation in this conditional mean may lie outside the span of $b^J(W)$ even when $\psi_j$ is a simple function of $X$.
By projecting $\psi^J(X)$ onto the span of $b^K(W)$, we can exploit the relationship between $X$ and $W$ to capture more of the signal with only $J$ instruments.
Since $B_{K,J}'$ is itself feasible in \eqref{eq:reference_drift_matrix_criterion}, our rule captures at least as much signal as the unguided rule on average over the local departures considered in \eqref{eq:reference_drift_matrix_criterion}.
Our simulations illustrate these power gains (see Sections~\ref{subsec:simulation_compiani_monotonicity}--\ref{subsec:simulation_monardo_symmetry} and Appendix~\ref{app:additional_simulations}).
\end{remark}

\subsection{Adaptive test for NPIV models}

\label{subsec:adaptive_npiv_test}

We also consider a version of our test for the mean NPIV model of \citet{breunig2024Adaptive}, where $\mathcal I(\mathbb P)=\{h\in\mathcal H:\e[Y-h(X)\mid W]=0\}$.
We test whether $\mathcal I(\mathbb P)\cap\mathcal H_0$ is nonempty.
We use the same null class $\mathcal{H}_{0}$, restricted sieves
$\mathcal{H}_{0,J_{\mathrm R}}$, and instrument sieve $b^{K}$ as in
Sections~\ref{subsec:model_hypotheses_dictionaries} and~\ref{subsec:structure_space_test}.
Since $\widehat A_{J,K}$ depends only on $X$ and $W$, we construct it as in Section~\ref{subsec:augmented_sieve_motivation}.
We also retain the RES index set $\widehat{\mathcal I}_n$ in \eqref{eq:adaptive_res_index_set} and the Bonferroni critical values $\widehat\eta_J(\alpha)$ in \eqref{eq:adaptive_bonferroni_critical_value}.
\begin{steplist}

\item \textbf{Step 1.} For each pair $(J,K)\in\widehat{\mathcal{I}}_{n}$,
compute the restricted fit by solving
\[
\widehat{h}^{\mathrm{R}}_{J,K}\in\underset{\varphi\in\mathcal{H}_{0,J_{\mathrm R}}}{\arg\min}\left\Vert \frac{1}{n}\sum^{n}_{i=1}\widehat{A}_{J,K}\widehat{G}^{-1/2}_{b,K}b^{K}(W_{i})\{Y_{i}-\varphi(X_{i})\}\right\Vert ^{2}.
\]

\item \textbf{Step 2.} Using the restricted NPIV residuals, compute
the normalization factor
\[
\widehat{v}_{J,K} =\left\Vert \widehat{A}_{J,K}\left\{ \frac{1}{n}\sum^{n}_{i=1}\{Y_{i}-\widehat{h}^{\mathrm{R}}_{J,K}(X_{i})\}^{2}\widehat{G}^{-1/2}_{b,K}b^{K}(W_{i})b^{K}(W_{i})'\widehat{G}^{-1/2}_{b,K}\right\} \widehat{A}'_{J,K}\right\Vert _{F}.
\]
Replace the quantile scores in \eqref{eq:jk_statistic} by
$Y_i-\widehat{h}^{\mathrm{R}}_{J,K}(X_i)$ and the normalization factor
$\tau(1-\tau)\sqrt{J}$ by $\widehat{v}_{J,K}$ to obtain the NPIV statistic
\begin{equation}
\widehat{W}_{n}(J,K)=\frac{1}{n\widehat{v}_{J,K}}\sum_{i\ne j}\!\{Y_{i}-\widehat{h}^{\mathrm{R}}_{J,K}(X_{i})\}\{Y_{j}-\widehat{h}^{\mathrm{R}}_{J,K}(X_{j})\}b^{K}(W_{i})'\widehat{G}^{-1/2}_{b,K}\widehat{A}'_{J,K}\widehat{A}_{J,K}\widehat{G}^{-1/2}_{b,K}b^{K}(W_{j}).
\label{eq:npiv_statistic}
\end{equation}
\item \textbf{Step 3.} The adaptive NPIV test rejects whenever some
$\widehat{W}_{n}(J,K)$ exceeds its Bonferroni critical value: 
\(
\widehat{\mathtt{T}}_{n}=\mathds{1}\left\{ \text{there exists }(J,K)\in\widehat{\mathcal{I}}_{n}\text{ such that }\widehat{W}_{n}(J,K)>\widehat{\eta}_{J}(\alpha)\right\} .
\)
\end{steplist}

\begin{remark}[General conditional moment restrictions]
The procedure can also be implemented for general conditional moment
restrictions $\e[\rho(Y,X;h)\mid W]=0$, as studied by
\citet{ChenPouzo2012,ChenPouzo2015} and \citet*{chernozhukovNeweySantos2023Constrained}. We replace the quantile score
$\mathds{1}\{Y\le\varphi(X)\}-\tau$ with $\rho(Y,X;\varphi)$
when computing the restricted fit and the test statistic. The variance normalization
is computed as in the NPIV case.
\end{remark}

\subsection{Balanced randomized spline sieves}
\label{subsec:bspline_sieves}

Both the NPQIV and NPIV tests allow different choices of structural and instrument sieves.
We use balanced randomized splines (BRS) to construct the structural sieve $\psi^J$ and the instrument sieve $b^K$.
Starting from nested univariate spline bases, we order their products to balance the use of different coordinates,
breaking remaining ties at random.
We then use the first $J$ basis functions of $X$ for the structural sieve
and the first $K$ basis functions of $W$ for the instrument sieve.
Their dimensions can be increased one term at a time,
giving nested spaces without requiring a full tensor-product basis.

We fix an integer spline degree $\kappa\geq1$ and describe the construction
for $X$. The same steps apply to $W$. Without loss of generality, we
consider coordinates taking values in $[0,1]$. For the univariate case
$d_{x}=1$, we start with the $\kappa+1$ Legendre polynomials of degrees
$0,\ldots,\kappa$, orthonormal under the uniform measure on $[0,1]$.
The first two are $\psi_{1}(x)=1$ and
$\psi_{2}(x)=\sqrt{3}(2x-1)$. For $\kappa\geq2$, the third is
$\psi_{3}(x)=\sqrt{5}(6x^{2}-6x+1)$.
These polynomials form a basis for the spline space with no interior knots.
We enlarge the space by inserting knots in the order $1/2$, $1/4$,
$3/4$, $1/8$, $3/8$, $5/8$, $7/8$, and so on, bisecting intervals
from left to right at each refinement level. For each new knot $t$,
we subtract from $(x-t)_{+}^{\kappa}$ its $L^{2}[0,1]$ projection onto
the span of all previously constructed functions. We then normalize
the residual to have unit $L^{2}[0,1]$ norm and append it to the
sequence. Each inserted knot adds one dimension to the spline space,
and the normalized residual supplies the additional basis function.
The resulting sequence is orthonormal under the uniform measure on
$[0,1]$.
The largest knot interval is at most twice the smallest, so the mesh
remains quasi-uniform throughout the construction.
For any $m\geq\kappa+1$, the first $m$ constructed functions span the
same space as a degree-$\kappa$ B-spline basis whose knot vector contains
the first $m-\kappa-1$ inserted interior knots, each appearing once,
and the boundary knots $0$ and $1$, each repeated $\kappa+1$ times
\citep{chenChristensen2015Optimal}.
Our basis construction ensures that each knot insertion adds one
function while leaving all existing basis functions unchanged.
By contrast, the ordinary B-spline basis generally changes when knots
are inserted.

For multivariate $X$, we apply the univariate construction to each
coordinate. An index vector $\boldsymbol{k}=(k_1,\ldots,k_{d_x})$
with $k_\ell\geq0$ specifies the product basis function
$\prod_{\ell=1}^{d_x}\psi_{k_\ell+1}(x_\ell)$.
Here $k_\ell=0$ selects the constant $1$, and positive indices select successive nonconstant functions in the construction order.
Thus the number of positive indices counts the coordinates entering the product.

We order the products first by refinement complexity and then, among
products of the same complexity, by the number of coordinates involved.
To measure refinement complexity, assign each univariate index
$k\geq0$ the weight
$c_{\kappa}(k)=k$ for $k\leq\kappa$ and
$c_{\kappa}(k)=\kappa+2^{\lfloor\log_{2}(k-\kappa)\rfloor}$ for $k>\kappa$.
Functions introduced at the same knot-refinement level receive the
same weight. For example, the functions introduced at knots $1/4$
and $3/4$ both have weight $\kappa+2$.
The functions introduced at knots $1/8$, $3/8$, $5/8$, and $7/8$
all have weight $\kappa+4$.
We implement this ordering by comparing the pairs
$\bigl(\sum_{\ell=1}^{d_{x}}c_{\kappa}(k_{\ell}),\,
\sum_{\ell=1}^{d_{x}}\mathds{1}\{k_{\ell}>0\}\bigr)$
from left to right, with smaller values first.

Among products tied on both refinement complexity and the number
of coordinates involved, we balance the use of different coordinates.
Let $N_{\ell}$ be the number of
products already ordered within the current tied group whose $\ell$th
factor is nonconstant ($k_{\ell}>0$). Each such product contributes one to $N_{\ell}$.
We reset all counts to zero at the start of each tied group.
For the next position, we choose a
remaining index $\boldsymbol{k}$ minimizing
$\sum_{\ell:\,k_{\ell}>0}N_{\ell}$, breaking ties uniformly at random,
independently of the observations, using a fixed seed. We then increase
$N_{\ell}$ by one for every coordinate with $k_{\ell}>0$.
Each update increases $N_{\ell}^{2}$ by
$(N_{\ell}+1)^{2}-N_{\ell}^{2}=2N_{\ell}+1$.
All candidates in the group update the same number of coordinates,
so the $+1$ terms contribute the same amount for every candidate.
Minimizing $\sum_{\ell:\,k_{\ell}>0}N_{\ell}$ therefore minimizes
the increase in $\sum_{\ell=1}^{d_x}N_{\ell}^{2}$.
We keep the resulting order fixed throughout the testing procedure.\footnote{In unreported simulations, we find that average rejection probabilities vary little with the seed used to break ties. We obtain similar results when we use the method of \citet*{gasparinWangRamdas2025Combining} to combine the $p$-values from different seeds within each replication.}
We form $\psi^J(X)$ from the first $J$ ordered product basis
functions for $X$, and $b^K(W)$ from the first $K$ for $W$.

For the instrument sieve $b^K$, the ordering retains the standard spline
approximation rate for fixed $d_w$. Although the span of $b^{K}$ need not itself be a full
tensor-product space, it contains a full tensor-product spline subspace
whose dimension is of order $K$ for sufficiently large $K$.
To see this, note that
$k/2\leq c_{\kappa}(k)\leq k$ and choose
$m$ as the largest nonnegative integer satisfying
$\binom{2m+d_{w}}{d_{w}}\leq K$.
Then $m\asymp K^{1/d_{w}}$ as $K\to\infty$ for fixed $d_{w}$.
Every product with total weight at most $m$ has total index at most
$2m$, so there are at most $\binom{2m+d_{w}}{d_{w}}\leq K$ such
products. The ordering therefore includes all of them in $b^{K}$.
In particular, $b^{K}$ contains every product with
$0\leq k_{\ell}\leq\lfloor m/d_{w}\rfloor$ for all $\ell$, since
$\sum_{\ell=1}^{d_{w}}c_{\kappa}(k_{\ell})
\leq\sum_{\ell=1}^{d_{w}}k_{\ell}\leq m$.
For fixed $\kappa$, these product basis functions span a full tensor-product B-spline space
with marginal mesh widths of order $K^{-1/d_{w}}$.
Suppose that the density of $W$ on a fixed rectangular support
$\mathcal{W}$ is bounded above uniformly over $\mathbb P\in\mathcal P$ and that the conditional
moment functions belong to a common ball in
$H^{p_{w}}(\mathcal{W})$, where $0<p_{w}\leq\kappa+1$.
Then
$\inf_{\theta\in\mathbb{R}^{K}}\|m_{\mathbb P}(\cdot;\varphi)-b^{K}(\cdot)'\theta\|_{L^{2}(W)}\lesssim K^{-p_{w}/d_{w}}$
uniformly in $(\mathbb P,\varphi)$
\citep{chen2018Optimal,sandeManniSpeleers2020Explicit}.

\subsection{Random-feature neural-network sieves}
\label{subsec:random_feature_sieves}

Our second construction uses random-feature neural networks (RFNNs)
\citep{rahimi2007Random,rahimi2008Uniform,gonon2023Approximation,liuMaoXu2025IntegralRepresentations}.
An RFNN is a neural network with a single hidden layer whose weights
are randomly drawn and held fixed, while only the output-layer
weights are estimated.
We consider $\mathrm{ReLU}^{\kappa}$ and trigonometric activation functions.
We describe both constructions for $\psi^J(X)$ and apply the same
approach to $b^K(W)$.

For an integer $\kappa\geq1$, define the $\mathrm{ReLU}^{\kappa}$ RFNN sieve functions
\begin{equation}
\psi_{j}(x)=\mathrm{ReLU}^{\kappa}\!\left(\theta_{\psi,j}'(x',1)'\right),
\qquad j\geq1,
\label{eq:rfnn_sieve_functions}
\end{equation}
where $\mathrm{ReLU}^{\kappa}(t)=\max\{t,0\}^{\kappa}$.
For trigonometric activation functions, we define the Fourier RFNN sieve functions
\[
\psi_{2j-1}(x)=\cos\!\left(\theta_{\psi,j}'(x',1)'\right),\qquad
\psi_{2j}(x)=\sin\!\left(\theta_{\psi,j}'(x',1)'\right),\qquad j\geq1.
\]
In both constructions, we draw the hidden-layer weight vectors
$\theta_{\psi,j}$ quasi-uniformly from the unit sphere
$\mathbb S^{d_x}$.\footnote{For $\mathrm{ReLU}^{\kappa}$ networks, some hidden-layer weights may generate features that vanish identically on $\mathcal X$. A basis for the resulting sieve space can be obtained by retaining a maximal linearly independent subset of the features in $L^2(X)$. We use Fourier RFNNs in our simulations and empirical applications.}
The weights are generated independently of the observed sample
$\{(Y_i,X_i,W_i)\}_{i=1}^n$ and held fixed throughout estimation
and testing.
Approximation results are available for both activation choices.
\citet{liuMaoXu2025IntegralRepresentations} establish $L^2$
approximation bounds over Sobolev balls using $\mathrm{ReLU}^{\kappa}$
networks with fixed quasi-uniform hidden-layer weights.
For trigonometric random-feature networks,
\citet{rahimi2008Uniform} and \citet{bach2017Equivalence} derive approximation
bounds in $L^2$ and uniform norms.
\citet{neufeld2024Universal} further develop approximation results
for random-feature models in weighted Sobolev spaces.

With $m$ basis functions per coordinate, full tensor-product sieves for $X$ and $W$ have dimensions $m^{d_x}$ and $m^{d_w}$, respectively, and can become computationally infeasible in high dimensions.
RFNNs let us choose $J$ and $K$ directly without forming these products.

Computationally, our RFNN construction differs from existing neural-network
sieve estimators for conditional moment models by fixing the hidden-layer
weights in both the structural and instrument sieves. In sieve minimum-distance
implementations, the structural function is approximated by a trainable
neural network, while the conditional moments are approximated by
projecting residuals onto a fixed linear instrument sieve \citep*{chen2023Efficient,chenLiaoWang2025NonlinearSieves}.
Adversarial methods instead train a structural network and a test
function through a min--max problem \citep{bennettKallusSchnabel2019DeepGMM,dikkalaLewisMackeySyrgkanis2020Minimax}.
Neural sieve minimum-distance estimators can be sensitive to learning
rates and stopping rules \citep{chen2023Efficient}.
Adversarial estimators can involve nonconvex--nonconcave optimization
problems for which global convergence guarantees remain limited
\citep{zhuEtAl2026MeanField}.
Fixing the hidden-layer weights makes both the structural and instrument
RFNN spaces linear in their coefficients.
Computing the restricted fit therefore requires optimization only over
the output coefficients and involves no adversarial saddle-point problem.

\section{Minimax and Adaptive Separation Rates}
\label{sec:separation_rates}

For testing $H_0$ against $H_1(\delta)$, we derive a lower bound on the minimax separation rate in conditional-moment distance. The lower bound is the maximum of a classical $L^2$ separation term, a composite null term, and a quantile threshold term. We then establish size and power for our adaptive NPQIV test. Under suitable conditions, our adaptive test achieves a separation rate that agrees with the lower bound up to logarithmic factors.

\subsection{Minimax lower bound on the separation rate}

\label{sec:minimax_lower_bound}

We first impose a uniform bound on the conditional density of $Y$ given $(X,W)$, as is standard in the NPQIV literature \citep[see, e.g.,][]{ChernozhukovHansen2005,ChernozhukovHansen2006,HorowitzLee2007,HorowitzLee2009,ChenPouzo2012,ChenPouzo2015}.
\begin{assumption}\label{ass:sampling_density}
The conditional law of $Y$ given $(X,W)=(x,w)$ admits a measurable density satisfying $f_{Y\mid X,W,\mathbb P}(y\mid x,w)\le\bar f$ for some $\bar f<\infty$, uniformly over $\mathbb P\in\mathcal P$ and $(x,w,y)\in\mathcal X\times\mathcal W\times\mathbb R$.
\end{assumption}

For the lower bound, we impose additional conditions on the marginal distributions of $X$ and $W$, the smoothness of the conditional moments, and the local structure of the null class $\mathcal H_0$. We write $C^\infty$ for the class of infinitely differentiable functions. For a nonnegative integer $r$, the norm $\|g\|_{C^r}$ is the maximum of the sup norms of $g$ and its partial derivatives of orders up to $r$, with all suprema taken over the domain of $g$.

\begin{assumption}\label{ass:minimax_canonical_primitives}
The marginal distributions of $X$ and $W$ have densities on fixed bounded supports $\mathcal X$ and $\mathcal W$, respectively. Each support contains a rectangle of positive volume.
The maintained class is $\mathcal{H}=\{h\in H^{p_x}(\mathcal X):\|h\|_{H^{p_x}(\mathcal X)}\le R\}$, with fixed radius $R>0$ and $p_x/d_x>1/2$. The null class  $\mathcal{H}_0\subseteq\mathcal{H}$ contains a function $h_\star$ with $\|h_\star\|_{H^{p_x}(\mathcal X)}<R$. For some $p_w/d_w\ge p_x/d_x$, the moments $m_{\mathbb P}(\cdot;\varphi)$, $\mathbb P\in\mathcal P$, $\varphi\in\mathcal H_0$, belong to a common ball in $H^{p_w}(\mathcal W)$.
For the two local conditions below, fix a nonempty open set $\mathcal D\subset\mathcal X$ such that $\mathcal X\setminus\mathcal D$ contains a nonempty open rectangle.
\begin{enumerate}
\renewcommand{\labelenumi}{(\roman{enumi})}
\item If possible, choose $d_{\mathrm R}\in\{1,\ldots,d_x\}$ and $p_x\le p_{\mathrm R}<\infty$ with the following property. After a fixed coordinate reordering $x=(x^{(1)},x^{(2)})$, there are nonempty open rectangles $\mathcal X^{(1)}\subset\R^{d_{\mathrm R}}$ and $\mathcal X^{(2)}\subset\R^{d_x-d_{\mathrm R}}$ with $\mathcal X^{(1)}\times\mathcal X^{(2)}\subseteq\mathcal X\setminus\mathcal D$, an integer $r\in\{0,\ldots,\lfloor p_{\mathrm R}\rfloor\}$, and constants $c_{\mathrm{loc}},C>0$ such that every nonnegative $g\in C^\infty(\R^{d_{\mathrm R}})$ compactly supported in $\mathcal X^{(1)}$ with $\|g\|_{H^{p_{\mathrm R}}(\R^{d_{\mathrm R}})}+\|g\|_{C^r}\le c_{\mathrm{loc}}$ admits $h_g\in\mathcal H_0$ satisfying
\[
 h_g(x)=
 \begin{cases}
h_\star(x)+g(x^{(1)}),&x\in\mathcal X^{(1)}\times\mathcal X^{(2)},\\
 h_\star(x),&x\in\mathcal D,
 \end{cases}
 \enspace\text{and}\enspace
 \|h_g-h_\star\|_{H^{p_x}(\mathcal X)}\le C\|g\|_{H^{p_{\mathrm R}}(\R^{d_{\mathrm R}})}.
\]
If no such pair exists, set $p_{\mathrm R}=\infty$ and $d_{\mathrm R}=d_x$.
\item For the chosen $h_\star$ and $\mathcal D$, there exist a function $v\in C^\infty(\mathcal D)$ with compact support in $\mathcal D$ and $\int_{\mathcal D}|v|=1$, and fixed constants $c_D,\delta_0>0$ such that
\begin{equation}\label{eq:gen-geometry}
 \inf_{\varphi\in\mathcal{H}_0}\int_{\mathcal D}
 |\varphi-h_\star-\delta v|\,dx\ge c_D\delta,
 \qquad 0<\delta\le\delta_0.
\end{equation}

\end{enumerate}

\end{assumption}

For finite $p_{\mathrm R}$, Assumption~\ref{ass:minimax_canonical_primitives}(i) allows an infinite-dimensional family of local perturbations $g$ in $d_{\mathrm R}$ variables with bounded $H^{p_{\mathrm R}}$ norm.
Since the lower bound in \eqref{eq:intro_lower_rate} is nondecreasing in $d_{\mathrm R}/p_{\mathrm R}$, we seek to make $d_{\mathrm R}$ as large and $p_{\mathrm R}$ as small as $\mathcal H_0$ allows.
For simple and parametric nulls, we set $p_{\mathrm R}=\infty$.
Assumption~\ref{ass:minimax_canonical_primitives}(ii) requires $h_\star+\delta v$ to be separated from $\mathcal H_0$ on $\mathcal D$.
Table~\ref{tab:null_class_indices} reports the smoothness $p_{\mathrm R}$ and effective dimension $d_{\mathrm R}$ of $\mathcal H_0$ under different restrictions.
Appendix~\ref{app:lower_examples} defines the null class $\mathcal H_0$ for each restriction and verifies Assumption~\ref{ass:minimax_canonical_primitives}(i)--(ii).
In Section~\ref{sec:theory_augmented_projection}, we use the same values of $p_{\mathrm R}$ and $d_{\mathrm R}$ to verify the bracketing entropy bound in Assumption~\ref{ass:sieve_approximation}(ii).

\begin{table}[!htb]
\centering
\caption{Smoothness and effective dimension of some null classes}
\label{tab:null_class_indices}
\begin{threeparttable}
\begin{tabular*}{0.9\textwidth}{@{\extracolsep{\fill}}lcc@{}}
\toprule
Restriction & $p_{\mathrm R}$ & $d_{\mathrm R}$ \\
\midrule
Nonnegativity, permutation symmetry & $p_x$ & $d_x$ \\
Monotonicity, Slutsky inequality & $p_x$ & $d_x$ \\
Convexity, supermodularity & $p_x$ & $d_x$ \\
\addlinespace[3pt]
Additivity & $p_x$ & $1$ \\
Partial linearity & $p_x$ & $\dim(x^{(1)})$ \\
Single-index model & $p_x$ & $1$ \\
\bottomrule
\end{tabular*}
\begin{tablenotes}[flushleft]
\tablenote We assume $p_x\ge1$ for monotonicity and the Slutsky inequality, and $p_x\ge2$ for convexity and supermodularity. For additivity, we assume $f(x)=\sum_{j=1}^{d_x}g_j(x_j)$ for each $f\in\mathcal H_0$. For partial linearity, $x^{(1)}$ denotes the regressors entering nonparametrically.
\end{tablenotes}
\end{threeparttable}
\end{table}

\begin{theorem}[Minimax lower bound]\label{thm:minimax_canonical_lower_sum}
Let $\mathcal P$ consist of all laws satisfying \eqref{eq:npqiv_model} and Assumptions~\ref{ass:sampling_density} and~\ref{ass:minimax_canonical_primitives}, where the density bound $\bar f$ and the radius of the $H^{p_w}(\mathcal W)$ ball are arbitrary fixed positive constants. For every $\alpha\in(0,1)$, there exists $c_\alpha>0$ such that
\begin{equation}
\liminf_{n\to\infty}\inf_{\mathtt T_n}\left\{
\sup_{\mathbb P\in\mathcal P_0}\mathbb P(\mathtt T_n=1)
+\sup_{\mathbb P\in\mathcal P_1(c_\alpha\delta_n^\star)}\mathbb P(\mathtt T_n=0)
\right\}>\alpha,
\label{eq:minimax_canonical_lower_sum_conclusion}
\end{equation}
where the infimum is over all measurable $\{0,1\}$-valued tests and $\delta_n^\star$ is defined in \eqref{eq:intro_lower_rate}.
\end{theorem}

Theorem~\ref{thm:minimax_canonical_lower_sum} illustrates how the economic restriction being tested can affect the minimax separation rate. Consider additivity and permutation symmetry in Table~\ref{tab:null_class_indices}.
Both null classes have the same smoothness $p_{\mathrm R}=p_x$, but their effective dimensions differ. Under additivity, each component depends on a single regressor, giving $d_{\mathrm R}=1$. Permutation symmetry allows interactions among all regressors, giving $d_{\mathrm R}=d_x$.
Consequently, when $p_x/d_x<2p_w/d_w\leq p_x$, the lower bound in \eqref{eq:intro_lower_rate} reduces to the classical $L^2$ separation rate for additivity but is polynomially slower for permutation symmetry.

\citet{breunig2024Adaptive} measure separation by the $L^2(X)$ distance from the structural function to $\mathcal H_0$.
Their Assumption~5(ii) restricts the complexity of $\mathcal H_0$ so that their adaptive test attains the same separation rate for simple and composite nulls (see their Remark~4.3).
By contrast, we characterize how the complexity of $\mathcal H_0$ affects the minimax separation rate in the conditional-moment distance $d_{\mathbb P}(\mathcal H_0,\mathcal I(\mathbb P))$ defined in \eqref{eq:conditional_moment_distance}.
In particular, no test can attain the simple-null rate uniformly over $\mathcal P$ when $p_{\mathrm R}/d_{\mathrm R}<2p_w/d_w$.

\subsection{Separation rate of the adaptive test}

\label{sec:theory_augmented_projection}

We now establish uniform size and adaptive power for the test in \eqref{eq:phi_bonferroni_shell}.

\begin{assumption}
 \label{ass:augmented_geometry_res} There exist $a\ge0$ and constants
$0<c<C<\infty$ such that the following conditions hold uniformly
over $\mathbb P\in\mathcal P$ and all pairs $(J,K)$, with $K=K(J)$ and $r=r(J)$:
(i) $K\asymp r\asymp J$; and (ii) $\sigma_{\min}(V_{J,K}B_{K,r})\ge c$
and $cJ^{-a/d_{x}}\le\sigma_{\min}(S_{J,K})\le CJ^{-a/d_{x}}$.
\end{assumption}

Since $r\asymp K$, the span of the $J$ selected instruments $A_{J,K}\widetilde b^K(W)$ contains at least a fixed fraction of the basis functions in $b^K(W)$. The bound $\sigma_{\min}(V_{J,K}B_{K,r})\ge c$ means that every unit vector in the column space of $B_{K,r}$ has a projection of length at least $c$ onto the row space of $S_{J,K}$. In our simulations, $\sigma_{\min}(\widehat V_{J,K}\widehat B_{K,r})$ typically exceeds $0.1$.
The condition $\sigma_{\min}(S_{J,K})\asymp J^{-a/d_{x}}$ is a finite-sieve
version of polynomial ill-posedness for the conditional-expectation
operator $T:L^{2}(X)\to L^{2}(W)$, $(T\phi)(w)=\mathbb{E}[\phi(X)\mid W=w]$.
A standard set of sufficient conditions for $\sigma_{\min}(S_{J,K})\asymp J^{-a/d_{x}}$
is that the exact link condition for $T$ holds with a positive decreasing
sequence $\nu_{j}\asymp j^{-a/d_{x}}$ (\citealp{chenReiss2011Rate});
the structural sieve $\widetilde{\psi}^{J}$ is compatible with the
basis used in that link condition; and, uniformly over $h\in\mathrm{span}\{\widetilde{\psi}_{1},\ldots,\widetilde{\psi}_{J}\}$
with $\|h\|_{L^{2}(X)}=1$, the $W$-sieve approximation error satisfies
$\inf_{\theta\in\mathbb{R}^{K}}\|(Th)(\cdot)-\theta'\widetilde{b}^{K}(\cdot)\|_{L^{2}(W)}=o(\nu_{J})$.
Under these conditions, with $K\asymp J$, we obtain $\sigma_{\min}(S_{J,K})\asymp\nu_{J}\asymp J^{-a/d_{x}}$.
Thus the ratio $a/d_{x}$ represents the finite-sieve ill-posedness
inherited from $T$. For detailed discussion, see, e.g., \citet{NeweyPowell2003},
\citet{HallHorowitz2005}, \citet{chenReiss2011Rate},
\citet{chen2018Optimal}, \citet{chen2024Adaptive}, and \citet{breunig2024Adaptive}. 
\begin{assumption}
 \label{ass:sieve_approximation} 
\begin{enumerate}
\renewcommand{\labelenumi}{(\roman{enumi})}
\item The Gram matrices $G_{\psi,J}$ and $G_{b,K}$ are positive definite,
where $G_{\psi,J}=\e[\psi^{J}(X)\psi^{J}(X)^{\prime}]$ and $G_{b,K}=\e[b^{K}(W)b^{K}(W)^{\prime}]$.
Set $\zeta_{\psi}(J):=\sup_{x\in\mathcal{X}}\|G^{-1/2}_{\psi,J}\psi^{J}(x)\|$
and $\zeta_{b}(K):=\sup_{w\in\mathcal{W}}\|G^{-1/2}_{b,K}b^{K}(w)\|$.
Assume $\zeta_{\psi}(J)^{2}\lesssim J$ and $\zeta_{b}(K)^{2}\lesssim K$ uniformly over $\mathbb P\in\mathcal P$.
\item For some $d_{\mathrm R}>0$, $p_{\mathrm R}\in(0,\infty]$, and $C_{\mathrm R}<\infty$
with $p_{\mathrm R}/d_{\mathrm R}\ge3/4$, the null class $\mathcal{H}_0$ satisfies $\log N_{[]}(\epsilon,\mathcal H_0,\|\cdot\|_\infty)\le C_{\mathrm R}\epsilon^{-d_{\mathrm R}/p_{\mathrm R}}$ if $p_{\mathrm R}<\infty$ and $\log N_{[]}(\epsilon,\mathcal H_0,\|\cdot\|_\infty)\le C_{\mathrm R}\log(e/\epsilon)$ if $p_{\mathrm R}=\infty$, for $0<\epsilon\le1$.
For each $J_{\mathrm R}\ge1$, the score class $\{\rho(\cdot,\varphi):\varphi\in\mathcal H_{0,J_{\mathrm R}}\}$ is pointwise measurable.
\item Let $\Pi_{b^K}$ denote the $L^2(W)$-orthogonal projection onto the span of $b^K$. There exist constants $c_W>0$, $C_W<\infty$ and $p_w/d_w>3/4+a/d_x$ such that, for every $\mathbb P\in\mathcal P$, $\varphi\in\mathcal H_0$ and  $K\ge1$,
$\|\Pi_{b^K}m_{\mathbb P}(\cdot;\varphi)\|_{L^2(W)}\ge c_W\|m_{\mathbb P}(\cdot;\varphi)\|_{L^2(W)}-C_WK^{-p_w/d_w}$.
For every $\mathbb P\in\mathcal P_0$ and  $J_{\mathrm R}\ge1$, we further require
$\inf_{\varphi\in\mathcal H_{0,J_{\mathrm R}}}\|m_{\mathbb P}(\cdot;\varphi)\|_{L^2(W)}\le C_{\mathrm R}J_{\mathrm R}^{-3/4}$.
\end{enumerate}
\end{assumption}

Assumption~\ref{ass:sieve_approximation}(i) imposes standard regularity conditions on the sieve basis functions; see \citet{Chen2007Sieve,chenChristensen2015Optimal}.
For each restriction in Table~\ref{tab:null_class_indices}, we verify the bracketing entropy bound in Assumption~\ref{ass:sieve_approximation}(ii) with the same values of $p_{\mathrm R}$ and $d_{\mathrm R}$ as in Assumption~\ref{ass:minimax_canonical_primitives}(i).
Since $\mathcal H$ is a fixed Sobolev ball with $p_x>d_x/2$ as specified in Section~\ref{subsec:model_hypotheses_dictionaries},
the bracketing bound of \citet{nicklPotscher2007BracketingMetricEntropy} gives $\log N_{[]}(\epsilon,\mathcal H,\|\cdot\|_\infty)\lesssim\epsilon^{-d_x/p_x}$.
For nonnegativity, permutation symmetry, monotonicity, the Slutsky inequality, convexity, and supermodularity, the inclusion $\mathcal H_0\subseteq\mathcal H$ therefore gives the bound with $p_{\mathrm R}=p_x$ and $d_{\mathrm R}=d_x$.
For the remaining three restrictions, Appendix~\ref{app:null_class_entropy} establishes the entropy bound with $p_{\mathrm R}=p_x$ and the smaller effective dimensions reported in Table~\ref{tab:null_class_indices}.\footnote{For these three entropy bounds, we assume that $\mathcal X$ is a Cartesian product of closed intervals.}
Specifically, $d_{\mathrm R}=1$ for additivity and the single-index model, and $d_{\mathrm R}=\dim(x^{(1)})$ for partial linearity.
The entropy bound in Assumption~\ref{ass:sieve_approximation}(ii) also applies to other null classes. For example, consider null functions of the form $\varphi(x)=c+\sum_{\ell=1}^{L}g_\ell(\pi_\ell(x))$, where $L$ is fixed, $c$ ranges over a bounded interval, and each $\pi_\ell:\mathcal X\to\mathcal S_\ell$ is a fixed measurable map into a bounded set $\mathcal S_\ell\subset\mathbb R^{d_\ell}$. If each $g_\ell$ ranges over a fixed ball in $H^{p_\ell}(\mathcal S_\ell)$ with $p_\ell>d_\ell/2$, the entropy bound holds with $d_{\mathrm R}/p_{\mathrm R}=\max_{1\le\ell\le L}d_\ell/p_\ell$.
The case $p_{\mathrm R}=\infty$ corresponds to simple and parametric nulls.

A sufficient condition for the first inequality in Assumption~\ref{ass:sieve_approximation}(iii) is the uniform $L^2(W)$ approximation bound $\inf_{\theta\in\mathbb R^K}\|m_{\mathbb P}(\cdot;\varphi)-b^K(\cdot)'\theta\|_{L^2(W)}\le C_WK^{-p_w/d_w}$, as in \citet{ChenPouzo2012}.
By the triangle inequality, we can then take $c_W=1$.
Under the conditions of Section~\ref{subsec:bspline_sieves}, BRS of degree $\kappa$ attain this rate over $H^{p_w}(\mathcal W)$ balls when $p_w\le\kappa+1$.
For RFNN sieves with $\mathrm{ReLU}^{\kappa}$ activation and fixed,
well-distributed hidden-layer weights, \citet[Theorem~2.2]{liuMaoXu2025IntegralRepresentations}
derive $L^2$ approximation rates over Sobolev balls.
However, the first inequality in Assumption~\ref{ass:sieve_approximation}(iii) is substantially weaker than the uniform approximation bound.
Consider the cubic BRS instrument sieve used in our simulations and empirical applications.
Suppose that $W$ has a density uniformly bounded above and away from zero on its fixed rectangular support $\mathcal W$ and that the conditional moments $m_{\mathbb P}(\cdot;\varphi)$ lie in a common $H^{p_w}(\mathcal W)$ ball.
When $p_w>4$, the standard approximation bound for cubic splines gives only $\|m_{\mathbb P}(\cdot;\varphi)-\Pi_{b^K}m_{\mathbb P}(\cdot;\varphi)\|_{L^2(W)}\le CK^{-4/d_w}\|m_{\mathbb P}(\cdot;\varphi)\|_{H^4(\mathcal W)}$.
The rate $K^{-4/d_w}$ is too slow to satisfy the uniform approximation bound of order $K^{-p_w/d_w}$.
By the Sobolev interpolation inequality \citep{brezisMironescu2018Gagliardo}, $\|m_{\mathbb P}(\cdot;\varphi)\|_{H^4(\mathcal W)}\le C\|m_{\mathbb P}(\cdot;\varphi)\|_{L^2(W)}^{1-4/p_w}$.
Young's inequality then gives $CK^{-4/d_w}\|m_{\mathbb P}(\cdot;\varphi)\|_{L^2(W)}^{1-4/p_w}\le \tfrac12\|m_{\mathbb P}(\cdot;\varphi)\|_{L^2(W)}+C_WK^{-p_w/d_w}$.
Thus, by the triangle inequality, the first inequality in Assumption~\ref{ass:sieve_approximation}(iii) holds with $c_W=1/2$ and a remainder of order $K^{-p_w/d_w}$.

To verify that the conditional moments $m_{\mathbb P}(\cdot;\varphi)$ lie in a common $H^{p_w}(\mathcal W)$ ball,
we relate their smoothness to that of the structural functions in $\mathcal H$.
For $\mathbb P\in\mathcal P$, $h\in\mathcal I(\mathbb P)$, $\varphi\in\mathcal{H}_{0}$,
a density weight $q$, and a function $u:\mathcal{X}\to\mathbb{R}$,
define the density-weighted conditional-expectation operator and the
secant density weight by 
\begin{align}(T_{q,\mathbb P}u)(w) & :=\e[q(X,W)u(X)\mid W=w],\notag \\
q_{\mathbb P,h,\varphi}(x,w) & :=\int^{1}_{0}f_{Y\mid X,W,\mathbb P}\!\left(h(x)+t\{\varphi(x)-h(x)\}\mid x,w\right)\,dt.
\label{eq:minimax_weighted_operator_secant_weight}
\end{align}
Using \eqref{eq:minimax_weighted_operator_secant_weight} and $m_{\mathbb P}(\cdot;h)=0$,
the fundamental theorem of calculus gives $m_{\mathbb P}(\cdot;\varphi)=T_{q_{\mathbb P,h,\varphi},\mathbb P}(\varphi-h)$.
Since $h,\varphi\in\mathcal H$, the triangle inequality gives
$\|\varphi-h\|_{H^{p_x}(\mathcal X)}\le 2R$.
Suppose that the weighted operators $T_{q_{\mathbb P,h,\varphi},\mathbb P}$ have uniform
polynomial ill-posedness degree $a_{q}/d_{x}$, in the sense that,
uniformly over $\mathbb P\in\mathcal P$, $h\in\mathcal I(\mathbb P)$, and $\varphi\in\mathcal{H}_{0}$,
they map the ball of radius $2R$ in $H^{p_x}(\mathcal X)$ into a common ball in $H^{d_{w}(p_{x}/d_{x}+a_{q}/d_{x})}(\mathcal{W})$.\footnote{For example, let $\{\eta_{j}\}_{j\ge1}$ and $\{e_{\ell}\}_{\ell\ge1}$
be orthonormal bases of $L^{2}(X)$ and $L^{2}(W)$ such that the source ball in $H^{p_x}(\mathcal X)$ is $\{u:\sum_{j\ge1}j^{2p_{x}/d_{x}}|\langle u,\eta_{j}\rangle_{L^{2}(X)}|^{2}\le 4R^2\}$
and the target ball in $H^{d_w(p_x/d_x+a_q/d_x)}(\mathcal W)$ is $\{v:\sum_{\ell\ge1}\ell^{2(p_{x}/d_{x}+a_{q}/d_{x})}|\langle v,e_{\ell}\rangle_{L^{2}(W)}|^{2}\le M^{2}_{W}\}$.
It is enough that, for all $u$ and uniformly over $\mathbb P,h,\varphi$, $\sum_{\ell\ge1}\ell^{2(p_{x}/d_{x}+a_{q}/d_{x})}|\langle T_{q_{\mathbb P,h,\varphi},\mathbb P}u,e_{\ell}\rangle_{L^{2}(W)}|^{2}\le C^{2}_{T}\sum_{j\ge1}j^{2p_{x}/d_{x}}|\langle u,\eta_{j}\rangle_{L^{2}(X)}|^{2}$,
with $2RC_{T}\le M_{W}$.} Then we may take $p_{w}/d_{w}=p_{x}/d_{x}+a_{q}/d_{x}$. In particular,
if $a_{q}/d_{x}\ge a/d_{x}$, then $p_{x}/d_{x}>3/4$ is a primitive
sufficient condition for $p_{w}>d_{w}(3/4+a/d_{x})$, which is in
line with the cosine, spline, and wavelet case of \citet[Assumption~4(iii)]{breunig2024Adaptive}.
Moreover, $p_x/d_x>3/4$ suffices for the requirement $p_{\mathrm R}/d_{\mathrm R}\ge3/4$ in Assumption~\ref{ass:sieve_approximation}(ii) provided that $p_{\mathrm R}/d_{\mathrm R}\ge p_x/d_x$,
which is natural since restricting $\mathcal H$ to $\mathcal H_0$ cannot increase bracketing entropy \citep[Remark~4.2]{breunig2024Adaptive}.

The second inequality in Assumption~\ref{ass:sieve_approximation}(iii) controls the sieve approximation error under the null. Similar conditions are also imposed by \citet[Assumption~3.6(ii) and  Assumption~A.2.14(iii)]{chernozhukovNeweySantos2023Constrained}. By \eqref{eq:conditional_moment_distance}, we have $d_{\mathbb P}(\mathcal H_{0,J_{\mathrm R}},\mathcal I(\mathbb P))\le C_{\mathrm R}J_{\mathrm R}^{-3/4}=O(n^{-1/2})$ since $J_{\mathrm R}\gtrsim n^{2/3}$. For any $h\in\mathcal I(\mathbb P)\cap\mathcal H_0$ and $\varphi\in\mathcal H_0$, Assumption~\ref{ass:sampling_density} implies that $\|m_{\mathbb P}(\cdot;\varphi)\|_{L^2(W)}\le\bar f\|\varphi-h\|_{L^2(X)}$. Thus, it suffices to find a function $\varphi\in\mathcal H_{0,J_{\mathrm R}}$ that approximates at least one such $h$ with $L^2(X)$ error $O(J_{\mathrm R}^{-3/4})$, uniformly over $\mathbb P\in\mathcal P_0$. For simple and parametric nulls, the distance is zero whenever $\mathcal H_{0,J_{\mathrm R}}=\mathcal H_0$.

Define the adaptive separation rate by
\begin{equation}
\delta_n=
\left(\frac{\sqrt{\log\log n}}n\right)^{\frac{2p_w}{4p_w+d_w}}
\vee n^{-\frac{\max\{p_{\mathrm R}/d_{\mathrm R},p_w/d_w\}}{2\max\{p_{\mathrm R}/d_{\mathrm R},p_w/d_w\}+1}}
\vee n^{-\frac{p_{\mathrm R}}{p_{\mathrm R}+d_{\mathrm R}}}.
\label{eq:intro_adaptive_rate}
\end{equation}
In both \eqref{eq:intro_lower_rate} and \eqref{eq:intro_adaptive_rate}, we define the exponents at $p_{\mathrm R}=\infty$ by taking limits as $p_{\mathrm R}\to\infty$.

\begin{theorem}\label{thm:conditional_moment_power}
Under Assumptions~\ref{ass:sampling_density}, \ref{ass:augmented_geometry_res}, and \ref{ass:sieve_approximation}, the adaptive test $\widehat{\mathtt T}_n$ in \eqref{eq:phi_bonferroni_shell} satisfies
(i) $\limsup_{n\to\infty}\sup_{\mathbb P\in\mathcal P_0}\mathbb P(\widehat{\mathtt T}_n=1)\le\alpha$ and
(ii) $\inf_{\mathbb P\in\mathcal P_1(M\delta_n)}\mathbb P(\widehat{\mathtt T}_n=1)\to1$ for some finite constant $M>0$, where $\delta_n$ is defined in \eqref{eq:intro_adaptive_rate}.
Consequently, for this $M$,
\[
\limsup_{n\to\infty}\left\{\sup_{\mathbb P\in\mathcal P_0}\mathbb P(\widehat{\mathtt T}_n=1)
+\sup_{\mathbb P\in\mathcal P_1(M\delta_n)}\mathbb P(\widehat{\mathtt T}_n=0)\right\}\le\alpha.
\]
\end{theorem}

The powers of $n$ in the adaptive rate \eqref{eq:intro_adaptive_rate} and the lower bound \eqref{eq:intro_lower_rate} match term by term whenever the ratio $p_{\mathrm R}/d_{\mathrm R}$ in Assumption~\ref{ass:minimax_canonical_primitives}(i) coincides with that in the bracketing entropy bound in Assumption~\ref{ass:sieve_approximation}(ii), as is the case for all nine restrictions in Table~\ref{tab:null_class_indices}.
Proposition~\ref{prop:minimax_common_class} shows that, for suitable choices of the sieves, the lower bound in Theorem~\ref{thm:minimax_canonical_lower_sum} remains valid under the additional assumptions of Theorem~\ref{thm:conditional_moment_power}.\footnote{When $\mathcal X$ and $\mathcal W$ are rectangles, we may use quadratic BRS for the structural sieve $\psi^J$ and cubic BRS for the instrument sieve $b^K$, as in our simulations and empirical applications.}
Thus our adaptive test attains the minimax separation rate up to logarithmic factors over the class of laws satisfying Assumptions~\ref{ass:sampling_density}--\ref{ass:sieve_approximation}.

When $p_{\mathrm R}/d_{\mathrm R}\ge1$, the third term in \eqref{eq:intro_adaptive_rate} is at most $n^{-1/2}$. Thus $\delta_n$ is the maximum of the classical adaptive $L^2$ testing rate \citep{spokoiny1996Adaptive} and the composite null term. \citet[Proposition~2]{bullNickl2013Adaptive} and \citet[p.~507]{gine2015Mathematical} obtain analogous upper bounds for density testing and Gaussian white noise, respectively, each given by the maximum of the classical $L^2$ testing rate and a term reflecting the entropy of the null class. When $p_{\mathrm R}/d_{\mathrm R}\ge2p_w/d_w$, the complexity of the null class $\mathcal H_0$ is low enough that the classical adaptive $L^2$ testing rate dominates the composite null term and determines $\delta_n$.
When $p_{\mathrm R}/d_{\mathrm R}\leq p_w/d_w$, the composite null term in \eqref{eq:intro_adaptive_rate} reduces to $n^{-p_w/(2p_w+d_w)}$, which dominates the classical adaptive $L^2$ testing rate $(\sqrt{\log\log n}/n)^{2p_w/(4p_w+d_w)}$. At $p_{\mathrm R}/d_{\mathrm R}=p_w/(p_w+d_w)$, the quantile threshold term equals the composite null term. As $p_{\mathrm R}/d_{\mathrm R}$ decreases further, the quantile threshold term becomes dominant. Thus, for $3/4\leq p_{\mathrm R}/d_{\mathrm R}\leq p_w/(p_w+d_w)$, the separation rate is $n^{-p_{\mathrm R}/(p_{\mathrm R}+d_{\mathrm R})}$.

Under point identification and an additional link condition, Theorem~\ref{thm:conditional_moment_power} also yields a separation rate in $L^2(X)$.
Suppose that $\mathcal I(\mathbb P)=\{h\}$ and that $\|\varphi-h\|_{L^2(X)}\lesssim\|m_{\mathbb P}(\cdot;\varphi)\|_{L^2(W)}^{p_x/(p_x+a_q)}$ holds for some $a_q\ge0$ uniformly over $\mathbb P\in\mathcal P$ and $\varphi\in\mathcal H_0$.
See \citet{ChenPouzo2012} for related link conditions.
Taking the infimum over $\varphi\in\mathcal H_0$ on both sides and applying \eqref{eq:conditional_moment_distance} and Theorem~\ref{thm:conditional_moment_power}(ii), we obtain an $L^2(X)$ separation rate of $\delta_n^{p_x/(p_x+a_q)}$ for our test.
When $p_w/d_w=(p_x+a_q)/d_x$ and $p_{\mathrm R}/d_{\mathrm R}\ge 2p_w/d_w$, this rate reduces to $(\sqrt{\log\log n}/n)^{2p_x/[4(p_x+a_q)+d_x]}$.
If $a_q=a$, it matches the adaptive rate of \citet[Theorem~4.2]{breunig2024Adaptive} for mildly ill-posed NPIV models.

\section{Simulation Studies}

\label{sec:simulation_evidence}

We evaluate the finite-sample size and power of our adaptive test in three
settings with partially identified structural functions. In the first, we adapt
the multiproduct demand design of \citet{compiani2022Market} to test own-price
monotonicity in NPIV and NPQIV models. In the second, we use a demand design based on
\citet{monardo2026Scalable} to test symmetry across competing goods in an
NPQIV model. In the third, we compare our NPIV monotonicity test with the
tests of \citet{zhu2020Inference}.
Appendix~\ref{app:additional_simulations} reports additional simulation results
for our monotonicity test in NPIV, NPQIV, and quantile regression models
with point-identified structural functions.

In both demand designs, we compare the $X$-guided and unguided tests to assess the finite-sample gains from instrument selection discussed in Remark~\ref{rem:guided_instrument_gains}.
We use quadratic BRS bases for the structural sieve $\psi^J$ and the restricted sieve $\mathcal H_{0,J_{\mathrm R}}$.
For the instrument sieve $b^K$, we consider cubic BRS and Fourier RFNN bases (Sections~\ref{subsec:bspline_sieves} and~\ref{subsec:random_feature_sieves}, respectively), with $K(J)=10J$.
For each instrument basis, both tests use the same simulated samples, RES index set, restricted sieve, optimization procedure, and critical values.

\subsection{Own-price monotonicity in multiproduct demand}
\label{subsec:simulation_compiani_monotonicity}

We adapt the mixed-logit Monte Carlo design in
\citet[Section 4.1]{compiani2022Market} to test whether inverse demand
for good~1 is nondecreasing in its own price.
Each market $i=1,\ldots,n$ has $d_{\mathrm g}\in\{10,25\}$
inside goods $j=1,\ldots,d_{\mathrm g}$ and an outside option. We draw
\begin{equation}\label{eq:compiani_primitives}
q_{ij}\sim\mathrm{Uniform}[0,2],\ \
\xi_{ij}\sim N(1,0.15^{2}),\ \
z_{ij}\sim\mathrm{Uniform}[0,1],\ \
\eta_{ij}\sim\mathrm{Uniform}[0,0.1].
\end{equation}
We draw $q_{ij}$, $\xi_{ij}$, $z_{ij}$, and $\eta_{ij}$ independently
of one another and across markets $i$ and goods $j$.
We generate prices as $p_{ij}=2(z_{ij}+\eta_{ij})+\xi_{ij}$.
Here, $q_{ij}$ is an observed product characteristic, $\xi_{ij}$ is
unobserved product quality, and $z_{ij}$ is an instrument, interpreted
as a cost shifter.
The variable $\eta_{ij}$ is an additional random disturbance in the
price equation.

A consumer's utility from good $j$ in market $i$ is
$\alpha p_{ij}+q_{ij}+\xi_{ij}+\varepsilon_{ij}$,
where the random price coefficient follows the two-component normal mixture
$\alpha\sim\frac12 N(-1.5,0.15^2)+\frac12 N(-1,0.15^2)$.
The two components represent low- and high-income consumers, respectively.
The $\varepsilon_{ij}$ are i.i.d. standard
Type-I extreme-value (Gumbel) shocks across consumers and goods,
independent of $\alpha$ and $q_{ij}$, $\xi_{ij}$, $z_{ij}$, and $\eta_{ij}$ for all $i,j$.
Prices are endogenous because unobserved product quality $\xi_{ij}$
affects both prices and consumer utility.
Utility from the outside option is $\varepsilon_{i0}$, an independent
standard Gumbel shock, with normalized mean utility zero.

To vary the own-price derivative, we change only high-income consumers' utility
from good~1 to
$q_{i1}+\xi_{i1}+\alpha p_{i1}-c_A\Delta(p_{i1})+\varepsilon_{i1}$,
where $c_A\geq0$ and $\Delta$ is a bounded, decreasing function.
The term $\alpha p_{i1}$ captures the direct effect of price on utility.
For $c_A>0$, the added term $-c_A\Delta(p_{i1})$ increases with price,
representing a positive effect of price on perceived quality
\citep{wolinsky1983Prices,bagwellRiordan1991High,dingRossRao2010Price}.
We allow this effect only for the high-income group.
Since $\Delta'(p_{i1})<0$, the marginal effect of price on their
utility from good~1, $\alpha-c_A\Delta'(p_{i1})$, can be positive even
when $\alpha<0$. Low-income consumers' utilities, utilities from the
other goods, and the distributions of $\alpha$, $\varepsilon_{ij}$,
$q_{ij}$, $\xi_{ij}$, $z_{ij}$, and $\eta_{ij}$ remain unchanged.
We consider two specifications of $\Delta$.

Let $p_{0.75}^*$ and $\sigma_p^*$ denote the $75$th percentile and standard deviation of the known population distribution of $p_{i1}$. We consider
\[
\Delta_1(p_1)=-\frac{\sigma_p^*}{2}\arctan\!\left(\frac{2(p_1-p_{0.75}^*)}{\sigma_p^*}\right),\quad
\Delta_2(p_1)=-\frac{\sqrt{2\pi}\,\sigma_p^*}{4}
\left\{\Phi\!\left(\frac{4(p_1-p_{0.75}^*)}{\sigma_p^*}\right)-\frac12\right\},
\]
where $\Phi$ is the standard normal distribution function.
For either $\Delta\in\{\Delta_1,\Delta_2\}$, the additional utility
$-c_A\Delta(p_{i1})$ is increasing in price and bounded, and is zero
at the common reference price $p_{i1}=p_{0.75}^*$. In particular,
\[
\Delta_1'(p_1)=-\left\{1+4\left(
\frac{p_1-p_{0.75}^*}{\sigma_p^*}\right)^2\right\}^{-1}\quad\text{and}\quad
\Delta_2'(p_1)=-\exp\!\left\{-8\left(
\frac{p_1-p_{0.75}^*}{\sigma_p^*}\right)^2\right\}.
\]
Both derivatives equal $-1$ at $p_{0.75}^*$ and approach zero in the
tails, so $c_A$ is the maximum marginal effect of price $p_{i1}$ on
the added utility term $-c_A\Delta(p_{i1})$.
The marginal effect under $\Delta_1$ declines more slowly away from the
reference price $p_{0.75}^*$ than under $\Delta_2$.

For each choice of $\Delta$ and $c_A$, conditional logit choice
probabilities are averaged over the price coefficients and the two
income groups. Let $\delta_{ij}=q_{ij}+\xi_{ij}$ denote the product-quality index.
The market share of good $j$ in market $i$ is
\begin{align}
s_{ij}={}&\frac12\mathbb{E}_{\alpha\sim N(-1.5,0.15^2)}\left[
\frac{\exp(\delta_{ij}+\alpha p_{ij})}
{1+\sum_{k=1}^{d_{\mathrm g}}\exp(\delta_{ik}+\alpha p_{ik})}\right]\notag \\
&+\frac12\mathbb{E}_{\alpha\sim N(-1,0.15^2)}\left[
\frac{\exp\{\delta_{ij}+\alpha p_{ij}-c_A\Delta(p_{i1})\mathds{1}\{j=1\}\}}
{1+\sum_{k=1}^{d_{\mathrm g}}\exp\{\delta_{ik}+\alpha p_{ik}-c_A\Delta(p_{i1})\mathds{1}\{k=1\}\}}\right].
\label{eq:compiani_market_shares}
\end{align}
We evaluate each expectation using a 60-node Gauss--Hermite quadrature
rule. We suppress dependence on $c_A$ and $\Delta$ in the notation for
shares $s_{ij}$, although shares are recomputed for each specification.

For each market $i$, we observe product characteristics $q_{ij}$,
prices $p_{ij}$, market shares $s_{ij}$, and instruments $z_{ij}$
for $j=1,\ldots,d_{\mathrm g}$, while product quality $\xi_{ij}$ is unobserved.
Let $p_i=(p_{i1},\ldots,p_{id_{\mathrm g}})'$ and
$s_i=(s_{i1},\ldots,s_{id_{\mathrm g}})'$.
For each $c_A$ and $\Delta$, inverting the share equations
\eqref{eq:compiani_market_shares} at $(s_i,p_i)$ recovers the product-quality
indices $\delta_{ij}=q_{ij}+\xi_{ij}$.
Let $\delta_{1,c_A,\Delta}(s,p)$ denote the inverse demand function for good~1.
By construction, $\delta_{1,c_A,\Delta}(s_i,p_i)=\delta_{i1}=q_{i1}+\xi_{i1}$,
so $q_{i1}=\delta_{1,c_A,\Delta}(s_i,p_i)-\xi_{i1}$.
This equation expresses the observed characteristic $q_{i1}$ as a function
of endogenous prices $p_i$ and market shares $s_i$, with $-\xi_{i1}$
as the unobserved error.

To express the equation in our notation, we take
the product characteristic as the outcome, $Y_i=q_{i1}$, and set
$X_i=(p_{i1},s_i',p_{i2},\ldots,p_{id_{\mathrm g}})'$ and
$W_i=(q_{i1},\ldots,q_{id_{\mathrm g}},z_{i1},\ldots,z_{id_{\mathrm g}})'$.\footnote{In our implementation,
we express the share components of $X_i$ in log-ratio coordinates
$\log(s_{ij}/s_{i0})$, where $s_{i0}=1-\sum_{j=1}^{d_{\mathrm g}}s_{ij}$
is the outside share. This invertible transformation uses
the outside option as a common reference.}
Thus, $d_x=d_w=2d_{\mathrm g}\in\{20,50\}$.
We define the structural function by
$h_{c_A,\Delta}(X_i)=\delta_{1,c_A,\Delta}(s_i,p_i)-1$,
where subtracting 1, the mean of $\xi_{i1}$, centers the error.
With $U_i=1-\xi_{i1}\sim N(0,0.15^2)$ independent of $W_i$, we have
\[
Y_i=h_{c_A,\Delta}(X_i)+U_i,\qquad
\mathbb{E}[U_i\mid W_i]=0,\qquad
\mathbb{E}[\mathds{1}\{U_i\leq0\}-0.5\mid W_i]=0
\]
for every $c_A\geq0$ and both perturbations $\Delta \in \{\Delta_1,\Delta_2\}$.
Let $\mathbb P_{c_A,\Delta}$ denote the law of $(Y_i,X_i,W_i)$.
Conditional on $(W_i,U_i)$, the price $p_{i1}=2z_{i1}+1-U_i+2\eta_{i1}$
is uniform on an interval of length $0.2$, one full period of $\sin(10\pi p_{i1})$.
Thus $\sin(10\pi p_{i1})$ is symmetric about zero and independent of $(W_i,U_i)$.
For any $\lambda\in\mathbb R$, the function $x\mapsto h_{c_A,\Delta}(x)+\lambda\sin(10\pi p_1)$
satisfies both the NPIV conditional mean restriction and the NPQIV conditional
median restriction because its residual $U_i-\lambda\sin(10\pi p_{i1})$
has conditional mean and median zero given $W_i$. Since $\mathcal H$ admits these
perturbations for all sufficiently small $|\lambda|$, the identified set
$\mathcal I(\mathbb P_{c_A,\Delta})$ contains a continuum of distinct functions.
The structural function is therefore partially identified in both models.

For own-price monotonicity, $\mathcal H_0$ consists of functions satisfying
$\partial h/\partial p_1\geq0$ on the support of $X$.
In both the NPIV and NPQIV models, we test $H_0:\mathcal I(\mathbb P_{c_A,\Delta})\cap\mathcal H_0\ne\varnothing$.
At $c_A=0$, direct calculation and
\citet[Lemma~1(iii)]{compiani2022Market} imply that
$h_{0,\Delta}(\cdot)$ is nondecreasing in $p_1$,
holding market shares and the other prices fixed. Thus, $c_A=0$ satisfies
the null hypothesis. We calibrate positive values of $c_A$ to vary the \emph{violation rate}, defined as the
fraction of markets in which the inverse demand function $h_{c_A,\Delta}$
has a negative own-price derivative.

To compute this derivative, we use the share equations \eqref{eq:compiani_market_shares}.
Define the $d_{\mathrm g}\times d_{\mathrm g}$ Jacobians by
$[J_{\delta,i}]_{jk}=\partial s_{ij}/\partial\delta_{ik}$ at fixed prices $p_{ik}$ and
$[J_{p,i}]_{jk}=\partial s_{ij}/\partial p_{ik}$ at fixed product-quality indices $\delta_{ik}$.
The term $-c_A\Delta'(p_{i1})$ enters
$J_{p,i}$ through high-income consumers' utility.
Using implicit differentiation as in
\citet[Section~3.3, step~4]{compiani2022Market}, we obtain
$\partial h_{c_A,\Delta}(X_i)/\partial p_1=[-J_{\delta,i}^{-1}J_{p,i}]_{11}$,
holding market shares $s_i$ and the other prices fixed.

For each value of $d_{\mathrm g}$, we generate an oracle sample of
$M=500{,}000$ markets, independent of the Monte Carlo samples, to calibrate $c_A$.
For each candidate $c_A$, we evaluate the own-price derivative
$\partial h_{c_A,\Delta}(X_i)/\partial p_1$ in all $M$ oracle markets.
For each of $\Delta_1$ and $\Delta_2$, we target violation rates of
$4\%,8\%,12\%,16\%,20\%$.
For each target rate, we choose the smallest positive $c_A$ such that
$M^{-1}\sum_{i=1}^{M}\mathds{1}\{\partial h_{c_A,\Delta}(X_i)/\partial p_1<0\}$
reaches the target. The reference price
$p_{0.75}^*$, scale $\sigma_p^*$, and calibrated
magnitudes $c_A$ are held fixed across Monte Carlo replications and
testing procedures.
We use sample sizes $n\in\{4000,8000\}$ and 300 replications per design
at the nominal $5\%$ level.

\begin{figure}[!htbp]
\centering
\includegraphics[width=0.90\textwidth]{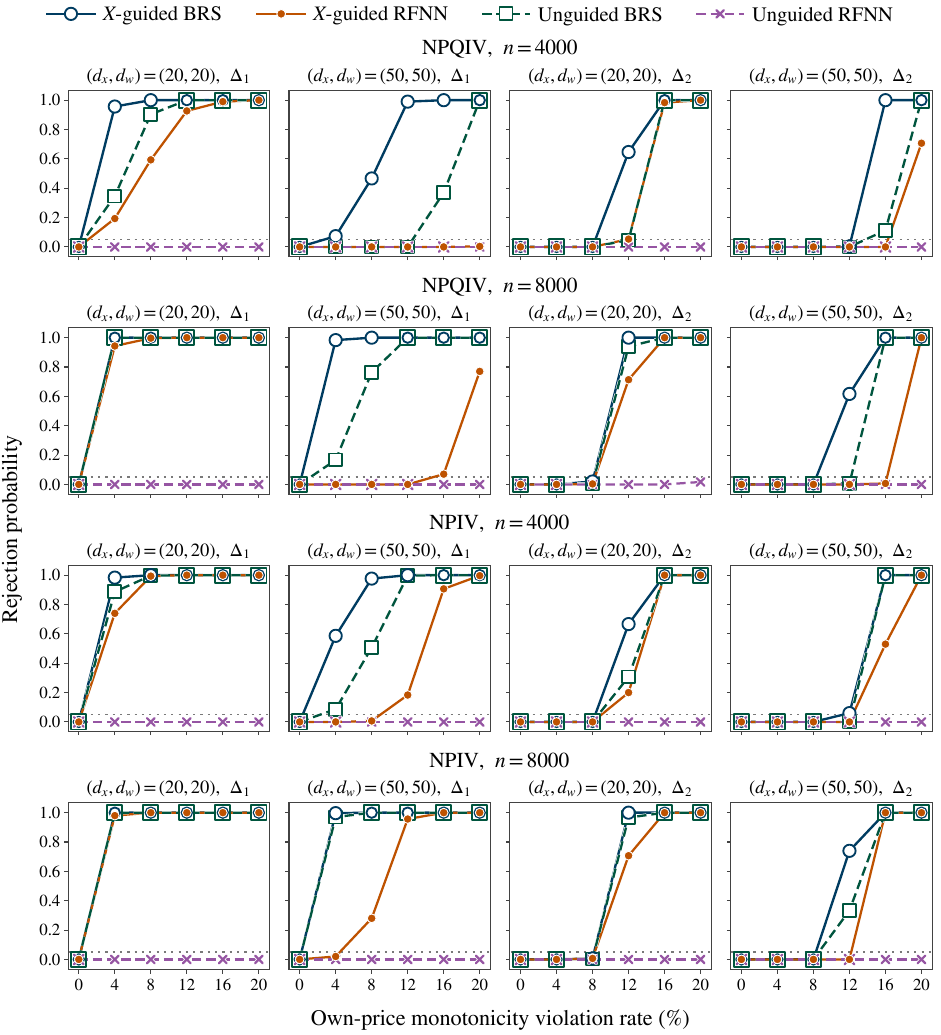}
\caption{Own-price monotonicity rejection probabilities for median NPQIV
(top two rows) and NPIV (bottom two rows).
The horizontal axis gives the calibrated percentage of oracle markets
with a negative own-price derivative; zero denotes $c_A=0$.
The four curves correspond to two instrument selection rules ($X$-guided and unguided) and two instrument bases (cubic BRS and Fourier RFNN).
The dotted line marks the nominal~$5\%$~level.}
\label{fig:simulation_multiproduct_price_power}
\end{figure}

Figure~\ref{fig:simulation_multiproduct_price_power} reports empirical rejection probabilities.
Under the null hypothesis ($c_A=0$), size is controlled for both tests across all designs.
At intermediate violation rates, the gains from $X$-guided selection can be substantial.
Consider median NPQIV with 25 goods, $n=4000$, $\Delta_1$, and cubic BRS instruments.
At a violation rate of $12\%$, the empirical rejection probabilities are $99\%$ for the $X$-guided test and $0\%$ for the unguided test.
At a violation rate of $20\%$, both rejection probabilities reach $100\%$.
For $c_A>0$, rejection probabilities for the $X$-guided test generally increase with the violation rate
and the sample size. At small violation rates, rejection probabilities tend to be higher
under $\Delta_1$ than under $\Delta_2$. Under $\Delta_2$, the rejection probability is initially
low but rises sharply in most designs as the violation rate increases.
The $X$-guided test generally rejects more often with cubic BRS instruments than with
Fourier RFNN instruments.

\subsection{Symmetry in multiproduct demand}
\label{subsec:simulation_monardo_symmetry}

We adapt the random-coefficient logit design in
\citet[Section~3.2]{monardo2026Scalable} to test symmetry across
competing goods. Each market $i=1,\ldots,n$ has
$d_{\mathrm g}\in\{10,20\}$ inside goods and an outside option.
There are $d_{\mathrm g}/5$ firms, each supplying five goods,
with ownership fixed across markets. Firm~1 supplies goods~1--5,
firm~2 supplies goods~6--10, and so on. Each firm's five goods
belong to market segments $(\mathsf{a},\mathsf{b},\mathsf{b},\mathsf{b},\mathsf{c})$ in that order. Segment membership
is fixed across markets, and each segment contains goods from multiple
firms. Good~1 belongs to segment~$\mathsf{a}$,
which contains two goods when $d_{\mathrm g}=10$ and four when
$d_{\mathrm g}=20$.
We retain the product and cost primitives in \citet{monardo2026Scalable}.
The observed characteristic $q_{ij}$ and two excluded cost shifters
$w_{ij}^{(1)},w_{ij}^{(2)}$ are independent
$\mathrm{Uniform}[0,1]$ draws across goods and markets.
Independently, we draw $u_{ij}^{(1)},u_{ij}^{(2)},u_{ij}^{(3)}$
from $\mathrm{Uniform}[-0.25,0.25]$, independently across goods
and markets. Unobserved quality and marginal cost are
$\xi_{ij}=u_{ij}^{(1)}+u_{ij}^{(2)}$ and
$c_{ij}=2+q_{ij}+w_{ij}^{(1)}+w_{ij}^{(2)}
       +u_{ij}^{(1)}+u_{ij}^{(3)}$.
The common component $u_{ij}^{(1)}$ makes product quality correlated
with marginal cost.

We consider two specifications for consumer preferences over segments.
The first is a random-coefficient nested logit model, following
\citet{berry1994Estimating} and \citet{grigolon2014Nested}, with segments
as nests. The second uses independent normal random coefficients on
segment indicators, as in Experiment~3 of
\citet{fosgerauMonardoDePalma2024Inverse}.
Let $\mathcal G_r$ be the set of goods in group $r\in\{0,\mathsf{a},\mathsf{b},\mathsf{c}\}$,
with $\mathcal G_0=\{0\}$ for the outside good. Let $r_j$ denote
the group to which good $j$ belongs, with $r_0=0$. For $0\leq\rho<1$, utility
from inside good $j$ in market $i$ is
$-3-\alpha p_{ij}+\beta q_{ij}+\xi_{ij}
  +\zeta_{i,r_j}+(1-\rho)\varepsilon_{ij}$.
The outside good has utility
$\xi_{i0}+\zeta_{i0}+(1-\rho)\varepsilon_{i0}$.
We normalize its systematic component by setting $\xi_{i0}=0$.
The consumer's taste coefficients satisfy
$\log\alpha\sim N(0,1)$ and $\beta\sim N(2,3^2)$ independently.
The good-specific errors $\varepsilon_{ij}$, $j=0,\ldots,d_{\mathrm g}$,
are i.i.d. with the standard type-I extreme-value distribution and are
independent of $(\alpha,\beta)$.
The consumer-specific group preferences $\zeta_{ir}$, $r\in\{0,\mathsf{a},\mathsf{b},\mathsf{c}\}$,
are shared by all goods in group $r$ and are independent across groups
and of $\varepsilon_{ij}$ and $(\alpha,\beta)$.
In the nested logit specification, the distribution of $\zeta_{ir}$ is chosen so that
$\zeta_{i,r_j}+(1-\rho)\varepsilon_{ij}$ has a standard type-I
extreme-value distribution for $j=0,\ldots,d_{\mathrm g}$. In the normal
specification, $\zeta_{ir}\sim N(0,\pi^2\rho(2-\rho)/6)$, independently
for $r\in\{0,\mathsf{a},\mathsf{b},\mathsf{c}\}$. Conditional on $(\alpha,\beta)$, the utility errors
$\zeta_{i,r_j}+(1-\rho)\varepsilon_{ij}$ have variance $\pi^2/6$ in both
specifications, with correlation $\rho(2-\rho)$ for distinct goods
in the same segment. 

Write $V_{ij}(\alpha,\beta)=-3-\alpha p_{ij}+\beta q_{ij}+\xi_{ij}$
for the systematic component of utility.
For the nested-logit specification, integrating out
$\zeta_{i,r_j}+(1-\rho)\varepsilon_{ij}$ conditional on $(\alpha,\beta)$
gives the choice probabilities. Averaging these over $(\alpha,\beta)$ yields the market shares
\begin{align}
D_{ir}(\alpha,\beta;\rho)
&=\sum_{k\in\mathcal G_r}
  \exp\!\left(\frac{V_{ik}(\alpha,\beta)}{1-\rho}\right),\quad r\in\{\mathsf{a},\mathsf{b},\mathsf{c}\},\notag \\
s_{ij}
&=\mathbb E_{\alpha,\beta}\!\left[
\frac{\exp\!\left(V_{ij}(\alpha,\beta)/(1-\rho)\right)
      D_{i,r_j}(\alpha,\beta;\rho)^{-\rho}}
     {1+\sum_{r\in\{\mathsf{a},\mathsf{b},\mathsf{c}\}}D_{ir}(\alpha,\beta;\rho)^{1-\rho}}
\right].
\label{eq:simulation_monardo_shares}
\end{align}
For the normal specification, integrating out the good-specific errors
$\varepsilon_{ij}$ and averaging the resulting conditional choice probabilities
over $(\alpha,\beta)$ and the group preferences $\zeta_{ir}$ gives
\begin{equation}\label{eq:simulation_monardo_normal_shares}
s_{ij}=\mathbb E_{\alpha,\beta,\zeta}\!\left[
\frac{\exp\!\left(\{V_{ij}(\alpha,\beta)+\zeta_{i,r_j}\}/(1-\rho)\right)}
{\exp\!\left(\zeta_{i0}/(1-\rho)\right)
 +\sum_{k=1}^{d_{\mathrm g}}
  \exp\!\left(\{V_{ik}(\alpha,\beta)+\zeta_{i,r_k}\}/(1-\rho)\right)}
\right].
\end{equation}
At $\rho=0$, $\zeta_{ir}$ degenerates to zero in both specifications,
and both share systems reduce exactly to
the random-coefficient logit demand model in
\citet[Section~3.2]{monardo2026Scalable}, which satisfies permutation
symmetry across competitors.
For $\rho>0$, the shared segment preference strengthens substitution
between goods in the same segment. Substitution then depends on
fixed segment membership in addition to prices and the observed
characteristic $q_{ij}$, so permutation symmetry across competitors
generally fails when segment membership is held fixed.
We use Gauss--Hermite quadrature to compute the market shares $s_{ij}$.

Each firm sets prices for its five goods to maximize profit. Let
$\mathcal P_j^{\mathrm{firm}}$ denote the five goods sold by
the firm that supplies good $j$. For each specification, we solve the share system
\eqref{eq:simulation_monardo_shares} or \eqref{eq:simulation_monardo_normal_shares}
together with the first-order conditions for Bertrand pricing
$s_{ij}+\sum_{k\in\mathcal P_j^{\mathrm{firm}}}
(p_{ik}-c_{ik})(\partial s_{ik}/\partial p_{ij})=0$
for $j=1,\ldots,d_{\mathrm g}$.
We recompute prices and shares for each specification and $\rho$,
retaining the same primitive draws within each replication.

For good~1, define the complete competitor block
$v_{ik}=(\log(s_{ik}/s_{i0}),p_{ik},q_{ik})'$ for $k=2,\ldots,d_{\mathrm g}$.
The outcome, structural regressors, and instruments are
\[
\begin{aligned}
Y_i&=\log(s_{i1}/s_{i0}),\qquad
X_i=(p_{i1},q_{i1},v_{i2}',\ldots,v_{id_{\mathrm g}}')',\\
W_i&=(q_{i1},\ldots,q_{id_{\mathrm g}},
      w_{i1}^{(1)},\ldots,w_{id_{\mathrm g}}^{(1)},
      w_{i1}^{(2)},\ldots,w_{id_{\mathrm g}}^{(2)})'.
\end{aligned}
\]
Here $s_{i0}=1-\sum_{j=1}^{d_{\mathrm g}}s_{ij}$, $d_x=3d_{\mathrm g}-1\in\{29,59\}$,
and $d_w=3d_{\mathrm g}\in\{30,60\}$.
The log share ratios in $(Y_i,X_i)$ determine all market shares. With
$\xi_{i0}=0$, share systems then uniquely determine the product
qualities at the observed prices and characteristics
\citep[Corollary~1]{berryGandhiHaile2013Connected}.
For $0\le\lambda<1$, let $h_{\rho,\lambda}(X_i)$ be the value of $Y_i$ at which
the recovered qualities satisfy $\xi_{i1}=\lambda\xi_{i2}$.\footnote{At fixed $X_i$, increasing $Y_i$ lowers every
share other than $s_{i1}$. With good~1 as the reference,
\citet[Theorem~1]{berryGandhiHaile2013Connected} implies that
$\xi_{i1}-\xi_{i2}$ is nondecreasing in $Y_i$. Strict substitution with the
outside good makes $\xi_{i1}$ strictly increasing from $-\infty$ to $+\infty$.
Thus $(1-\lambda)\xi_{i1}+\lambda(\xi_{i1}-\xi_{i2})$ crosses zero exactly once.}
The pair $(\xi_{i1},\xi_{i2})$ is independent of $W_i$ and has a density symmetric
about the origin. Hence, for every $0\le\lambda<1$,
\[
\mathbb P_\rho\{Y_i\le h_{\rho,\lambda}(X_i)\mid W_i\}
=\mathbb P_\rho\{\xi_{i1}\le\lambda\xi_{i2}\mid W_i\}
=\tfrac12.
\]
For $0\le\lambda_1<\lambda_2<1$, the event
$\{\lambda_1\xi_{i2}<\xi_{i1}<\lambda_2\xi_{i2}\}$ has positive probability
because the density is positive on $(-1/2,1/2)^2$. The functions
$h_{\rho,\lambda_1}$ and $h_{\rho,\lambda_2}$ differ on this event, since
$h_{\rho,\lambda_1}(X_i)<Y_i<h_{\rho,\lambda_2}(X_i)$.
Since $h_{\rho,\lambda}\in\mathcal H$ for all sufficiently small $\lambda\ge0$,
the identified set $\mathcal I(\mathbb P_\rho)$ contains a continuum of distinct
functions $h_{\rho,\lambda}$.

We test $H_0:\mathcal I(\mathbb P_\rho)\cap\mathcal H_0\ne\varnothing$,
where $\mathcal H_0$ consists of all functions $h\in\mathcal H$ satisfying
\begin{equation}\label{eq:simulation_monardo_symmetry_null}
h(p_{i1},q_{i1},v_{i2},\ldots,v_{id_{\mathrm g}})
=h(p_{i1},q_{i1},v_{i,\pi(2)},\ldots,v_{i,\pi(d_{\mathrm g})})
\end{equation}
for every permutation $\pi$ of $\{2,\ldots,d_{\mathrm g}\}$.
Each permutation keeps a competitor's share, price, and characteristic
together and fixes the price and characteristic of good~1. The restriction allows
nonlinear own effects and interactions with competitors.
At $\rho=0$, permuting the competitor blocks merely relabels the competitors
in \eqref{eq:simulation_monardo_shares} and \eqref{eq:simulation_monardo_normal_shares},
leaving the recovered quality of good~1 unchanged at each $Y_i$.
Since $h_{0,0}(X_i)$ is the unique value of $Y_i$ at which $\xi_{i1}=0$,
$h_{0,0}$ satisfies \eqref{eq:simulation_monardo_symmetry_null} and thus belongs
to $\mathcal I(\mathbb P_0)\cap\mathcal H_0$.
For $\rho>0$, swapping the blocks of two competitors from different segments can change $h_{\rho,0}(X_i)$.

We use $n\in\{4000,8000,16000\}$ independent markets and 300 Monte Carlo
replications at the nominal $5\%$ level for each value of $d_{\mathrm g}$ and each
specification. We vary $\rho$ over $\{0,0.15,0.30,0.45,0.60,0.75\}$.
In both specifications, we construct the symmetric basis for the restricted fit using the symmetrization procedure described in Appendix~\ref{app:symmetry_restricted_sieves}.
Figure~\ref{fig:simulation_monardo_npqiv_power} reports empirical
rejection probabilities. Under the null hypothesis ($\rho=0$), size is controlled for both tests across all designs.
For $\rho>0$, $X$-guided selection generally leads to higher rejection probabilities.
Even at $\rho=0.15$, the gains can be large.
In the nested logit model with 20 goods and $n=8000$, $X$-guided selection raises the rejection probability from $5.3\%$ to $91.7\%$ with cubic BRS instruments and from $1.7\%$ to $74.7\%$ with Fourier RFNN instruments.
For the $X$-guided test, rejection probabilities generally increase with $\rho$
and $n$ and tend to be higher with cubic BRS instruments than with Fourier RFNN
instruments, especially with 10 goods.

\begin{figure}[!htbp]
\centering
\includegraphics[width=0.90\textwidth]{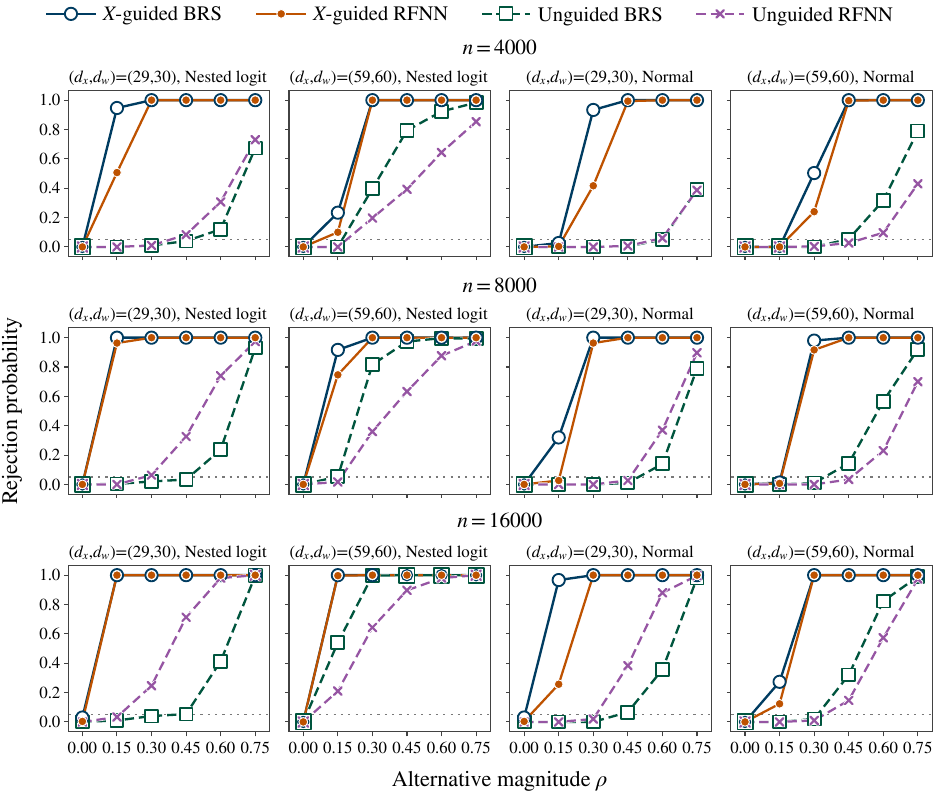}
\caption{Rejection probabilities for the NPQIV symmetry test at $\tau=0.5$.
The four curves correspond to two instrument selection rules ($X$-guided and unguided) and two instrument bases (cubic BRS and Fourier RFNN).
The dotted line marks the nominal~$5\%$~level.}
\label{fig:simulation_monardo_npqiv_power}
\end{figure}

\subsection{Monotonicity in a partially identified NPIV model}
\label{subsec:zhu_monotonicity}

In DGP~II of \citet[Section~6.1]{zhu2020Inference}, we compare our adaptive NPIV test with two versions of the minimum bootstrap (MB) test, MB1 and MB2.
Let $W$, $U$, and $V$ be
independent, with $W\sim\mathrm{Unif}[0,1]$, $U\sim\mathrm{Unif}[-1,1]$,
and $V\sim N(0,1)$. We draw $X=W+U$ and $Y=f_j(X)+U+0.1V$, where
\[
f_1(x)=0,\quad f_2(x)=x-4\phi(x-1),\quad f_3(x)=x(1-x),\quad f_4(x)=x-8\phi(x-1.15),
\]
and $\phi$ is the standard normal density. We test whether there
exists a nondecreasing function $h\colon[-1,2]\to\mathbb R$ such that
$\mathbb E[Y-h(X)\mid W]=0$ almost surely.
In this design, $f_1$ and $f_2$ generate laws in the null and $f_3$ and
$f_4$ generate alternatives.

We use quadratic BRS bases for $\psi^J$ and $\mathcal H_{0,J_{\mathrm R}}$.
We impose the restriction that each $h\in\mathcal H_{0,J_{\mathrm R}}$ is nondecreasing on $[-1,2]$.
For the instrument sieve $b^K$, we use a cubic BRS basis and consider both $K(J)=10J$ and $K(J)=15J$.
For MB1 and MB2, we use the specifications with 14 and 350 moments in
\citet{zhu2020Inference} and translate the accompanying MATLAB code into Python.

\begin{table}[!htbp]
\centering
\caption{Rejection probabilities at the 10\% significance level in DGP~II of \citet{zhu2020Inference}}
\label{tab:zhu_dgp2}
\setlength{\tabcolsep}{2pt}
\begin{tabular*}{\linewidth}{@{\extracolsep{\fill}}lc*{9}{c}@{}}
\toprule
 & & \multicolumn{4}{c}{Our adaptive test} & \multicolumn{5}{c@{}}{MB tests of \citet{zhu2020Inference}}\\
\cmidrule(lr){3-6}\cmidrule(l){7-11}
 & & \multicolumn{2}{c}{$K=10J$} & \multicolumn{2}{c}{$K=15J$}
 & \multicolumn{2}{c}{Rej. (14 moments)} & \multicolumn{2}{c}{Rej. (350 moments)} & \multirow{2}{*}[-3.1pt]{Fixed $J$}\\
\cmidrule(lr){3-4}\cmidrule(lr){5-6}\cmidrule(lr){7-8}\cmidrule(lr){9-10}
 & $f_j$ & Rej. & $\widehat J$ & Rej. & $\widehat J$ & \makebox[3.8em]{MB1} & \makebox[3.8em]{MB2} & \makebox[3.8em]{MB1} & \makebox[3.8em]{MB2} & \\
\midrule
\multirow{2}{*}{Null} & $f_1$ & 0.009 & 3.000 & 0.050 & 3.252 & 0.088 & 0.090 & 0.096 & 0.098 & 5\\
 & $f_2$ & 0.093 & 3.000 & 0.102 & 3.084 & 0.016 & 0.016 & 0.022 & 0.022 & 5\\
\multirow{2}{*}{Alternative} & $f_3$ & 0.980 & 3.000 & 0.997 & 3.003 & 0.615 & 0.628 & 0.544 & 0.552 & 5\\
 & $f_4$ & 0.788 & 3.000 & 0.877 & 3.024 & 0.768 & 0.775 & 0.869 & 0.870 & 10\\
\bottomrule
\end{tabular*}
\par\smallskip
\begin{minipage}{\linewidth}\footnotesize\setstretch{1}
\textit{Notes.}\space Rej.\ denotes the rejection probability for the NPIV monotonicity test.
Following \citet{breunig2024Adaptive}, we report the Monte Carlo average of $\widehat J$.
In each replication, $\widehat J$ is the smallest $J$ yielding rejection at significance level $\alpha$.
If we do not reject, $\widehat J$ is the smallest $J$ that maximizes
$\widehat W_n(J,K)/\widehat\eta_J(\alpha)$.
\end{minipage}
\end{table}
We use a sample size of $n=1{,}000$ and 1,000 Monte Carlo replications for each $f_j$.
In each replication, we apply all six tests in Table~\ref{tab:zhu_dgp2} to the same
sample at the nominal $10\%$ level. Our adaptive test is substantially more
powerful against the quadratic alternative $f_3$. Its power is at least $98\%$
for both $K=10J$ and $K=15J$, compared with $54.4$--$62.8\%$ for the MB tests.
Against $f_4$, our test has power of $78.8\%$ with $K=10J$ and $87.7\%$
with $K=15J$. The latter slightly exceeds the highest power attained by either
MB test ($87.0\%$ for MB2 with 350 moments).

\section{Empirical Applications}
\label{sec:empirical_applications}

\subsection{Testing the Slutsky inequality in gasoline demand}
\label{sec:empirical_gasoline_slutsky}

Consumer theory implies that compensated demand is nonincreasing in its own
price \citep{masColellWhinstonGreen1995Microeconomic}. In their gasoline
demand application, \citet{blundellHorowitzParey2017Nonseparable} impose
this Slutsky inequality when estimating demand at different quantiles of
unobserved household heterogeneity. We test this restriction while allowing demand to depend
nonparametrically on price, income, and five household characteristics.
The additional covariates allow the price and income responses to differ
across households with different demographic characteristics and access
to public transit.

\subsubsection{Data and structural quantiles}
\label{subsec:empirical_gasoline_data}

The replication data are available from the Harvard Dataverse
\citep{blundellHorowitzParey2016Data}. Following
\citet{blundellHorowitzParey2017Nonseparable}, we restrict the baseline
sample to households with annual income of at least \$15,000 and
gasoline prices of at least \$1.20 per gallon. This leaves 3,466
households. We also use the full sample of 3,640 households to assess
sensitivity to these support restrictions.

Let $Y_i$ be log annual gasoline consumption, $p_i$ the log average
gasoline price per gallon in the household's county, and $m_i$ log
household income. Following \citet{chen2023Efficient}, we include the
five household controls used in
\citet[Table~2, column~(3)]{blundellHorowitzParey2012Gasoline}:
log household size, log number of household drivers, log age of the
respondent, number of workers, and an indicator for public-transit
availability. We collect these controls in $C_i$.

We consider two specifications with the same regressor vector
$X_i=(p_i,m_i,C_i')'$. We treat income and household characteristics
as exogenous in both specifications. The NPQIV specification allows
price to be endogenous. Following
\citet{blundellHorowitzParey2012Gasoline,blundellHorowitzParey2017Nonseparable},
we use the distance from the Green Canyon oil platform in the Gulf of Mexico
to the household's state capital, measured in thousands of kilometers,
as an instrument.
Denoting this distance by $d_i$, we set $W_i=(d_i,m_i,C_i')'$.
For nonparametric quantile regression (QR), we also treat price as
exogenous and set $W_i=X_i$.
Both $X_i$ and $W_i$ are seven-dimensional. In each specification,
we maintain the conditional quantile restriction
\(
\e\!\left[\mathds{1}\{Y_i\leq h_\tau(X_i)\}-\tau
\mid W_i\right]=0
\)
at $\tau\in\{0.25,0.50,0.75\}$.
Both specifications allow demand to vary directly with the household
characteristics in $C_i$. In the quantile-IV analysis of
\citet{blundellHorowitzParey2017Nonseparable}, demand depends only on
price and income, and demographic heterogeneity is reduced by selecting
a relatively homogeneous sample. Under their interpretation of demand
as increasing in scalar unobserved gasoline-use intensity, the three
structural quantiles describe light, moderate, and heavy users at given
prices, income, and observed characteristics.

\subsubsection{Testing the Slutsky inequality}

For $x=(p,m,c')'$, the compensated own-price elasticity at structural
quantile $\tau$ is
\[
\mathcal{S}_{\tau}(x;h_{\tau})
\equiv\partial_{p}h_{\tau}(x)
+\exp\{p+h_{\tau}(x)-m\}\partial_{m}h_{\tau}(x).
\]
The expenditure share $\exp\{p+h_\tau(x)-m\}$ converts the income
elasticity into the compensation term. With household characteristics $c$ held
fixed, the inequality $\mathcal{S}_{\tau}(x;h_{\tau})\leq0$ takes the same
population share form as in
\citet[Section~III.B, equation~(6), and footnote~7]%
{blundellHorowitzParey2017Nonseparable}. At each $\tau$, we test whether there exists
$h_\tau\in\mathcal I(\mathbb P)$ such that $\mathcal S_\tau(X;h_\tau)\leq 0$
almost surely.

We implement the adaptive test in
Section~\ref{subsec:adaptive_structural_grid} using a quadratic BRS
structural sieve $\psi^J$ and either a cubic BRS or a Fourier RFNN instrument sieve $b^K$.
For the binary public transit indicator, we use only constant and linear spline terms.
We define the~restricted~sieve~as
\[
\thickmuskip=2mu \medmuskip=2mu
\mathcal{H}_{0,J_{\mathrm R}}
=\Big\{\varphi\in\mathcal{H}_{J_{\mathrm R}}:\,
\partial_{p}\varphi(x)
+\exp\{p+\varphi(x)-m\}\partial_{m}\varphi(x)\leq0
\text{ for every }x=(p,m,c')'\in\mathcal{X}\Big\},
\]
where $\mathcal H_{J_{\mathrm R}}=\operatorname{span}\{\psi_1,\ldots,\psi_{J_{\mathrm R}}\}$.
The structural sieve has analytic price and income derivatives.
Following \citet{blundellHorowitzParey2017Nonseparable}, we
approximate the continuum restriction by imposing it on a finite
set of points.
As shown in Table~\ref{tab:empirical_slutsky_results}, neither the NPQIV
nor the QR tests reject the Slutsky inequality at the $5\%$ level at any
of the three quantiles. This finding holds for both samples and both
instrument sieves.

\begin{table}[!htbp]
\centering
\caption{$p$-values for adaptive tests of the Slutsky inequality}
\label{tab:empirical_slutsky_results}
\begin{threeparttable}
\begin{tabular}{@{}c@{\hspace{14pt}}c@{\hspace{14pt}}c@{\hspace{18pt}}r@{\hspace{16pt}}r@{\hspace{32pt}}r@{\hspace{16pt}}r@{}}
\toprule
& & & \multicolumn{2}{@{}c@{\hspace{32pt}}}{NPQIV} & \multicolumn{2}{@{}c@{}}{QR} \\
\cmidrule(l{0pt}r{32pt}){4-5}\cmidrule(l{0pt}r{0pt}){6-7}
Sample & IV sieve & $\tau$ & $\widehat J$ & $p$-value & $\widehat J$ & $p$-value \\
\midrule
\multirow{6}{*}[-1.5pt]{Baseline} & \multirow{3}{*}{Fourier RFNN} & 0.25 & 20 & 1.000 & 44 & 1.000 \\
         &          & 0.50 & 40 & 1.000 & 44 & 1.000 \\
         &          & 0.75 & 20 & 1.000 & 44 & 1.000 \\
\addlinespace[3pt]
         & \multirow{3}{*}{Cubic BRS} & 0.25 & 20 & 1.000 & 44 & 1.000 \\
         &          & 0.50 & 20 & 1.000 & 44 & 1.000 \\
         &          & 0.75 & 40 & 1.000 & 44 & 1.000 \\
\midrule
\multirow{6}{*}[-1.5pt]{Full} & \multirow{3}{*}{Fourier RFNN} & 0.25 & 21 & 1.000 & 22 & 1.000 \\
         &          & 0.50 & 21 & 1.000 & 44 & 1.000 \\
         &          & 0.75 & 42 & 1.000 & 44 & 1.000 \\
\addlinespace[3pt]
         & \multirow{3}{*}{Cubic BRS} & 0.25 & 21 & 1.000 & 22 & 1.000 \\
         &          & 0.50 & 21 & 1.000 & 44 & 1.000 \\
         &          & 0.75 & 42 & 1.000 & 44 & 1.000 \\
\bottomrule
\end{tabular}
\begin{tablenotes}[flushleft]
\tablenote The baseline and full samples contain 3,466 and 3,640 observations,
respectively. The RES retains three values of $J$ for each test.
Since no test rejects, $\widehat J$ is the smallest $J$ maximizing
$\widehat W_n(J,K)/\widehat\eta_J(0.05)$.
\end{tablenotes}
\end{threeparttable}
\end{table}

\subsection{Testing restrictions in cereal demand}
\label{sec:empirical_cereal}

We revisit the cereal demand application of
\citet{fosgerauMonardoDePalma2024Inverse}. Their inverse product
differentiation logit (IPDL) model describes substitution among cereals
through overlapping groups defined by brand and market segment.
We consider a quantile demand specification in which own price and
competitors' individual prices and relative shares enter nonparametrically.
We test whether demand follows the IPDL functional form, which is linear
in own price and the product's log shares within its brand and market segment.
Motivated by exchangeability restrictions in the literature
\citep{compiani2022Market,monardo2026Scalable,nevoTaoGandhi2026Flexible},
we also test whether demand is invariant to permutations of these price--share
pairs within competitor groups. The three groups comprise competitors
sharing the product's brand only, its market segment only, or both.

\subsubsection{Data and testing framework}
\label{subsubsec:cereal_testing_framework}

The data come from Dominick's supermarkets in the Chicago area and
cover 45 cereals in 25 stores over 67 months during 1991--1996
\citep{fosgerauMonardoDePalma2024Data}.
The six brands are General Mills, Kellogg's, Nabisco, Post, Quaker, and
Ralston, and the three market segments are adults, kids, and all-family.
We study demand for General Mills Oatmeal (Raisin) Crisp, an adult cereal,
which we label product~1. The unit of observation is a store--month
market, indexed by $i$, giving $n=1{,}675$ observations.

Let $s_{ik}$ denote product $k$'s quantity sold divided by potential
market size, and let $s_{i0}=1-\sum_{k=1}^{45}s_{ik}$ denote the outside
share. The outcome is $Y_i=\log(s_{i1}/s_{i0})$. For each product $k$,
price $p_{ik}$ is revenue per ounce sold, deflated by the monthly CPI.

Let $\mathcal{P}_1^{\mathrm{brand}}$ and
$\mathcal{P}_1^{\mathrm{segment}}$ contain the products sharing the
brand and segment of product~1, respectively, including product~1 itself.
Competitors sharing both characteristics form
$\mathcal G_1=(\mathcal P_1^{\rm brand}\cap\mathcal P_1^{\rm segment})\setminus\{1\}$,
those sharing only the brand form
$\mathcal G_2=\mathcal P_1^{\rm brand}\setminus\mathcal P_1^{\rm segment}$,
and those sharing only the segment form
$\mathcal G_3=\mathcal P_1^{\rm segment}\setminus\mathcal P_1^{\rm brand}$.
The groups contain two, seven, and sixteen competitors, respectively.
For each competitor $j$, let $v_{ij}=(p_{ij},\log(s_{ij}/s_{i1}))'$.
For $r=1,2,3$, let $v_i^{(r)}$ stack the pairs $v_{ij}$ for
$j\in\mathcal G_r$ in product order.

The regressor vector
$X_i=(p_{i1},(v_i^{(1)})',(v_i^{(2)})',(v_i^{(3)})',C_i')'$
contains own price, the 25 competitor price--share pairs, and controls $C_i$
comprising 24 store, 11 month-of-year, and five year indicators.
We treat the price and share regressors as
endogenous. Let $P_i$ collect the CPI-deflated prices of corn, oats, rice, wheat, and sugar,
which we use as excluded instruments. These input costs are common across stores
in each month and take 67 distinct values in our sample. With $W_i=(P_i',C_i')'$, we maintain
the conditional quantile restriction
\begin{equation}
\mathbb{E}\!\left[\mathds{1}\{Y_i\leq h_\tau(X_i)\}-\tau\mid W_i\right]=0
\label{eq:empirical_cereal_npqiv}
\end{equation}
at $\tau\in\{0.25,0.50,0.75\}$.
We do not require $h_\tau$ to be point identified.
We write the structural quantile function as
\(
h_\tau(X_i)=\beta_{0\tau}+C_i'\beta_\tau+
g_\tau(p_{i1},v_i^{(1)},v_i^{(2)},v_i^{(3)})
\),
where $g_\tau$ is an unknown function of own price and competitors'
prices and relative shares. We test two restrictions on $g_\tau$, the
IPDL functional form and symmetry within competitor groups.
The controls $C_i$ enter linearly in both tests, and their coefficients
$\beta_\tau$ may differ across quantiles.

For both tests, we apply the BRS construction in
Section~\ref{subsec:bspline_sieves} to the arguments of $g_\tau$, with
degree $\kappa=2$. We combine the first $J$ nonconstant basis functions
with the intercept and the 40 controls in $C_i$ to form the structural
sieve vector $\psi^{J_{\mathrm{total}}}(X)$, where
$J_{\mathrm{total}}=J+41$.
The instrument sieve $b^K(W)$ uses cubic BRS or Fourier RFNN basis
functions of the cost shifters $P_i$, together with the intercept, $C_i$, and
interactions between $C_i$ and the cost features.
Appendix~\ref{app:empirical_cereal_implementation} describes how we construct
$\psi^{J_{\mathrm{total}}}(X)$, $b^K(W)$, and the bases used for the two
restricted fits.
For each instrument sieve, we conduct the tests separately with
$K(J)=5J$ and $K(J)=10J$. The RES retains $J=103$ and $206$
for $K(J)=5J$ and only $J=103$ for $K(J)=10J$. For each choice of
$K(J)$, we compute the $p$-values 
as in Step~3 of Section~\ref{subsec:adaptive_structural_grid},
using $J_{\mathrm{total}}=J+41$ degrees of freedom for each retained $J$.

\subsubsection{Inverse product differentiation logit functional form}

In the IPDL equation, own price and the product's log shares within
its brand and market segment enter linearly. At each $\tau$, we test the null
$H^{\mathrm L}_{0,\tau}$ that there exists $h_\tau\in\mathcal I(\mathbb P)$
whose component $g_\tau$ satisfies
\begin{equation}
g_\tau(p_{i1},v_i^{(1)},v_i^{(2)},v_i^{(3)})
=-\alpha_\tau p_{i1}+\gamma_{B\tau}\log\frac{s_{i1}}{\sum_{k\in\mathcal P_1^{\rm brand}}s_{ik}}
+\gamma_{S\tau}\log\frac{s_{i1}}{\sum_{k\in\mathcal P_1^{\rm segment}}s_{ik}}
\label{eq:empirical_cereal_nulls}
\end{equation}
for some coefficients $\alpha_\tau$, $\gamma_{B\tau}$, and $\gamma_{S\tau}$.
Here $-\alpha_\tau$ is the own-price coefficient, and
$\gamma_{B\tau}$ and $\gamma_{S\tau}$ are the coefficients on the
brand and segment log shares, respectively.
In this specification, competitors enter $g_\tau$ only through the two group
log shares. The nonparametric alternative allows $g_\tau$ to depend on
own price and all 25 competitor price--share pairs, with nonlinear
effects and interactions. As shown in Table~\ref{tab:empirical_cereal_results},
we reject the IPDL functional form at all three quantiles.

\subsubsection{Symmetry within competitor groups}

For each group $r=1,2,3$, let
$\pi_r:\mathcal G_r\to\mathcal G_r$ be a permutation of the competitor
indices. Suppressing the market index $i$, let $\pi_r v^{(r)}$ denote
the group vector with $v_{\pi_r(j)}$ in the position of competitor $j$.
At each $\tau$, we test the null hypothesis $H^{\mathrm S}_{0,\tau}$ that there
exists $h_\tau\in\mathcal I(\mathbb P)$ whose component $g_\tau$ satisfies
\begin{equation}
g_\tau(p,v^{(1)},v^{(2)},v^{(3)})
 =g_\tau(p,\pi_1 v^{(1)},\pi_2 v^{(2)},\pi_3 v^{(3)})
\label{eq:empirical_cereal_symmetry}
\end{equation}
for every triple of within-group permutations $(\pi_1,\pi_2,\pi_3)$.
Each permutation moves a competitor's price and relative share
together, keeping own price and group membership fixed.
The IPDL null in \eqref{eq:empirical_cereal_nulls} implies
$H^{\mathrm S}_{0,\tau}$ because the two group log shares are invariant
to within-group permutations. The symmetry null is less restrictive,
allowing nonlinear effects and interactions both within and across groups
as long as $g_\tau$ remains invariant to within-group permutations.
We reject this weaker restriction at all three quantiles.
For both hypotheses, all $p$-values in
Table~\ref{tab:empirical_cereal_results} are below $0.001$ across the two
instrument sieves and both choices of $K(J)$.
To assess whether the rejections are
robust to a more flexible restricted fit, we repeat the symmetry tests at $J=103$
using two larger sets of symmetric basis functions. In both cases, we
reject within-group symmetry at the $1\%$ level for all three quantiles
(see Appendix~\ref{subsec:empirical_cereal_individual}).
Given the demand specification in Section~\ref{subsubsec:cereal_testing_framework},
our results provide evidence against treating competitors within the
specified groups as interchangeable.

\begin{table}[!htbp]
\centering
\caption{$p$-values for adaptive tests of restrictions on cereal demand}
\label{tab:empirical_cereal_results}
\begin{threeparttable}
\begin{tabular}{@{}cccccc@{}}
\toprule
Hypothesis & IV sieve & $\widehat J$ & $\tau=0.25$ & $\tau=0.50$ & $\tau=0.75$\\
\midrule
\multicolumn{6}{@{}l}{\textit{Panel A. $K(J)=5J$}}\\[1pt]
\multirow{2}{*}{IPDL functional form} & Fourier RFNN & 103 & $<0.001$ & $<0.001$ & $<0.001$\\
 & Cubic BRS & 103 & $<0.001$ & $<0.001$ & $<0.001$\\
\multirow{2}{*}{Within-group symmetry} & Fourier RFNN & 103 & $<0.001$ & $<0.001$ & $<0.001$\\
 & Cubic BRS & 103 & $<0.001$ & $<0.001$ & $<0.001$\\
\addlinespace[3pt]
\multicolumn{6}{@{}l}{\textit{Panel B. $K(J)=10J$}}\\[1pt]
\multirow{2}{*}{IPDL functional form} & Fourier RFNN & 103 & $<0.001$ & $<0.001$ & $<0.001$\\
 & Cubic BRS & 103 & $<0.001$ & $<0.001$ & $<0.001$\\
\multirow{2}{*}{Within-group symmetry} & Fourier RFNN & 103 & $<0.001$ & $<0.001$ & $<0.001$\\
 & Cubic BRS & 103 & $<0.001$ & $<0.001$ & $<0.001$\\
\bottomrule
\end{tabular}
\begin{tablenotes}[flushleft]
\tablenote $\widehat J$ is the smallest $J$ yielding rejection at the $5\%$ level.
The reported $p$-values incorporate the Bonferroni adjustment across all $J$
retained by the RES, as in Step~3 of Section~\ref{subsec:adaptive_structural_grid}.
Table~\ref{tab:empirical_cereal_by_j} reports the individual $p$-values for each $J$ before adjustment.
\end{tablenotes}
\end{threeparttable}
\end{table}

\subsection{Engel curves and revealed preference}
\label{subsec:empirical_engel_design}

We apply our testing procedure to examine whether household expenditure
patterns are consistent with utility maximization under stable preferences.
Following \citet{blundellBrowningCrawford2003Engel}, we use Engel
curves to construct demand bundles at different prices and expenditure
levels. We first test whether these bundles satisfy the
generalized axiom of revealed preference
(GARP; \citealp{varian1982Nonparametric}).
We then test GARP jointly with weak normality of all goods and, separately,
with shape invariance (SI). Under weak normality, the quantity demanded of
each good is nondecreasing in expenditure. Under SI, the Engel curves for
each good share a common shape across household compositions up to shifts
in log expenditure and budget-share levels.

For mean Engel curves, we use annual Family Expenditure Survey
cross sections for 1974--1993. We select households in Great Britain (England, Wales, and Scotland)
with exactly two adults, at least one car, and a household head
aged 20--55. The final sample contains 42,227 household observations,
with annual sample sizes ranging from 1,981 to 2,266.
Appendix~\ref{subsec:engel_data} describes the data processing
 in detail.
We index survey years by $t=1974,\ldots,1993$ and households
within year $t$ by $i=1,\ldots,n_t$.

We use eight exhaustive groups of nondurable expenditures:
food consumed at home, food consumed
outside the home, alcohol, domestic energy, leisure, public transport,
private transport, and other nondurables and services.
We adapt the economic categories of
\citet{blundellChenKristensen2007Engel} to our expenditure variables.
Table~\ref{tab:engel_goods_plan} shows how expenditure
items are grouped into the eight categories.
For household $i$ in year $t$, total expenditure $x_{it}$ is the
sum of expenditures on these eight categories. The outcome vector
$Y_{it}=(Y_{it1},\ldots,Y_{it8})'$ contains the eight budget shares,
where $Y_{itg}$ is expenditure on category $g$ divided by $x_{it}$,
for $g=1,\ldots,8$.
We construct annual prices for the eight groups by combining the
Retail Prices Index (RPI) values for the 22 original goods using
chained Laspeyres indices, as in
\citet{blundellBrowningCrawford2003Engel}.
The price vector $p_t=(p_{t1},\ldots,p_{t8})'$ is common to all
households in year $t$.
Appendix~\ref{subsec:engel_data} gives the aggregation formula
and the construction of the prices.

We allow Engel curves to depend on a richer set of household
characteristics than in the empirical applications of
\citet{blundellBrowningCrawford2003Engel} and
\citet{blundellChenKristensen2007Engel}.
We control for the numbers of dependent children aged 0--4 and aged
5 or above, the household head's age, region, and quarter.
Region and quarter enter through dummy variables.
We denote these controls by $C_{it}$ and household income by $I_{it}$.
Household income refers to the survey's measure of usual weekly income
before taxes and National Insurance contributions.
We set $X_{it}=(\log x_{it},C_{it}')'$ and
$W_{it}=(\log I_{it},C_{it}')'$.
Let $h_t=(h_{t1},\ldots,h_{t8})'$ denote the system of structural
Engel curves in year $t$. The function $h_{tg}(\log x,c)$ gives the
budget share of good $g$ at expenditure $x$ and household
characteristics $c$.
We use log household income as an instrument for log total
expenditure \citep{blundellBrowningCrawford2003Engel,blundellChenKristensen2007Engel}.
We maintain the conditional moment restriction
$\mathbb E[Y_{it}-h_t(X_{it})\mid W_{it}]=0$ for each year $t$.

\subsubsection{Testing procedure}
\label{subsec:engel_testing}

We extend the adaptive NPIV test in Section~\ref{subsec:adaptive_npiv_test}
to the joint system of annual Engel curves. For each of the three
tests specified below, the procedure has three steps.
\begin{steplist}

\item \textbf{Step 1. Construct the sieves and determine the sieve dimensions.}
In each year $t$, we use a quadratic BRS structural basis
$\psi_t^J(X_{it})$ and either a cubic BRS or Fourier RFNN instrument
basis $b_t^K(W_{it})$, constructed as in
Sections~\ref{subsec:bspline_sieves} and~\ref{subsec:random_feature_sieves}.
Using the $n_t$ observations in year $t$, form
$\widehat G_{\psi,t,J}$, $\widehat G_{b,t,K}$, and $\widehat S_{t,J,K}$
as in Section~\ref{subsec:structure_space_test}, replacing $n$ by $n_t$
and adding the year subscript $t$.
Apply the RES procedure in Step~1 of
Section~\ref{subsec:structure_space_test} separately to each annual
sample with $K(J)=10J$. With $d_x=12$, $d_{x,\mathrm{ex}}=11$, and
$1{,}981\le n_t\le 2{,}266$, the starting dimension in every year is
$\underline J_{n_t}=\max\{25,\lfloor 12\sqrt{\log_2(n_t/12)}\rfloor\}=32$.
For each instrument basis (cubic BRS or Fourier RFNN), let
$\widehat{\mathcal I}$ be the
intersection of the RES index sets for the 20 years.
Both cubic BRS and Fourier RFNN bases yield
$\widehat{\mathcal I}=\{(32,320),(64,640),(128,1280)\}$.

\item \textbf{Step 2. Define the restricted fits and statistics.}
For each $(J,K)\in\widehat{\mathcal I}$, construct
$\widehat A_{t,J,K}$ by \eqref{eq:sample_augmented_sieve_matrix}
using the year-$t$ matrices and $r(J)=\max\{1,\lfloor0.1J\rfloor\}$.
For each instrument basis, all three tests use the same RES index set $\widehat{\mathcal I}$ and instruments $\widehat A_{t,J,K}\widehat G_{b,t,K}^{-1/2}b_t^K(W_{it})$.
For $h=(h_t)_{t=1974}^{1993}$ in the restricted sieve $\mathcal H_{0,J}$
defined below for each null hypothesis, let
\begin{equation}
Q_J(h)=\sum_t\frac{1}{n_t}
\left\|\sum_{i=1}^{n_t}
\widehat A_{t,J,K}\widehat G_{b,t,K}^{-1/2}b_t^K(W_{it})
\{Y_{it}-h_t(X_{it})\}'\right\|_F^2.
\label{eq:engel_system_criterion}
\end{equation}
We fix in advance a rule that selects the restricted fit
$\widehat h^{\mathrm R}_{J,K}=(\widehat h^{\mathrm R}_{t,J,K})_{t=1974}^{1993}$
as a measurable function of the sample.
The rule selects a minimizer of \eqref{eq:engel_system_criterion} if one exists
and otherwise a feasible approximate minimizer satisfying
\eqref{eq:engel_approximate_fit} in Appendix~\ref{subsec:engel_pvalue_bounds}.
Set $\widehat Q_J=Q_J(\widehat h^{\mathrm R}_{J,K})$ and
$\widehat W_J=(\widehat Q_J-\widehat D_J)/\widehat V_J$, where
\begin{align}
\widehat D_J&=\sum_t\frac1{n_t}\sum_{i=1}^{n_t}
       \left\|\widehat A_{t,J,K}\widehat G_{b,t,K}^{-1/2}
       b_t^K(W_{it})\right\|^2
\|Y_{it}-\widehat h^{\mathrm R}_{t,J,K}(X_{it})\|^2,\notag \\
\widehat V_J^2&=\sum_t
 \Bigg\|\frac1{n_t}\sum_{i=1}^{n_t}
    \Big(\widehat A_{t,J,K}\widehat G_{b,t,K}^{-1/2}
    b_t^K(W_{it})b_t^K(W_{it})'\widehat G_{b,t,K}^{-1/2}
    \widehat A_{t,J,K}'\Big)\notag \\
    &\qquad\qquad\otimes\bigl(\{Y_{it}-\widehat h^{\mathrm R}_{t,J,K}(X_{it})\}
    \{Y_{it}-\widehat h^{\mathrm R}_{t,J,K}(X_{it})\}'\bigr)
 \Bigg\|_F^2.
\label{eq:engel_system_statistic}
\end{align}
The statistic $\widehat W_J$ is the system analogue of
\eqref{eq:npiv_statistic}. Subtracting $\widehat D_J$ removes the
diagonal terms, while $\widehat V_J$ accounts for
heteroskedasticity and cross-good covariance within each annual sample.

\item \textbf{Step 3. Apply the adaptive rejection rule.}
The eight budget shares sum to one, leaving seven linearly independent
share equations in each year. With $J$ instruments per year and 20 years
of data, we use a chi-squared reference distribution with
$20\times7J=140J$ degrees of freedom.
As in Section~\ref{subsec:adaptive_npiv_test}, define
$p\text{-value}=\min\{1,\,
|\widehat{\mathcal I}|\min_{(J,K)\in\widehat{\mathcal I}}
\mathbb P(\chi^2_{140J}\geq
140J+\sqrt{140J}\widehat W_J)\}$.
Reject at level $\alpha$ when the $p$-value is less than or equal to $\alpha$.
\end{steplist}

In this application, the lower bounds on the $p$-values in
Appendix~\ref{subsec:engel_pvalue_bounds} suffice to determine whether to
reject without computing the restricted fits exactly.

\subsubsection{Generalized axiom of revealed preference}

Following \citet{blundellBrowningCrawford2003Engel}, we first test
whether the demand bundles constructed from the annual Engel
curves satisfy GARP.
GARP is a necessary and sufficient condition for a finite set of
price--quantity observations to be rationalized by a locally
nonsatiated utility function \citep{varian1982Nonparametric}.
For given household characteristics, the GARP test asks whether
the bundles across years and expenditure levels can be
rationalized by a single utility function.

At year-$t$ prices $p_t$, the mean budget share of good $g$ implies
a quantity of $q_{tg}(x,c)=x h_{tg}(\log x,c)/p_{tg}$.
For fixed household characteristics $c$, index a finite collection of
price--expenditure pairs $(p_a,x_a)$ by $a$, where $x_a$ is total
expenditure. Let $t(a)$ denote the year associated with pair $a$,
so that $p_a=p_{t(a)}$.
The corresponding demand bundle is
$q_a(c)=(q_{a1}(c),\ldots,q_{a8}(c))'$, where
$q_{ag}(c)=q_{t(a)g}(x_a,c)$.
We compare these bundles across years and expenditure levels at
fixed household characteristics $c$.
For each household type $c$, GARP is equivalent to the existence of
utility levels $u_a(c)\in\mathbb R$ and multipliers $\lambda_a(c)>0$
satisfying the Afriat inequalities
\citep{afriat1967Construction,varian1982Nonparametric}
\begin{equation}
\exists\,\{u_a(c)\in\mathbb R,\lambda_a(c)>0\}_a \ \text{ such that } \
u_b(c)\leq u_a(c)+\lambda_a(c)p_a'\{q_b(c)-q_a(c)\},
\ \ \forall a\ne b.
\label{eq:engel_afriat}
\end{equation}

In our application, we evaluate GARP for 408 household types,
defined by crossing the 17 combinations of head age and child counts
listed in Table~\ref{tab:engel_household_profiles} with all six regions
and four quarters.
For each household type $c$ and year $t$, we choose five expenditure levels
at the $0.10$, $0.25$, $0.50$, $0.75$, and $0.90$ quantiles of
total expenditure conditional on $c$ in that year.
We estimate these quantiles using auxiliary noncrossing quantile regressions of
log total expenditure on household characteristics, since some household
types are unobserved in certain annual samples.
Appendix~\ref{subsec:engel_auxiliary_domains} gives the details of joint noncrossing quantile regressions.
Pairing these levels with annual prices gives $5\times20=100$ price--expenditure pairs and 9,900 inequalities per household type, or $408\times9{,}900=4{,}039{,}200$ inequalities in total.
We use the same 100 pairs for all three tests and every $(J,K)\in\widehat{\mathcal I}$.

For the GARP test, we use the quadratic BRS basis
$\psi_t^J=(\psi_{t1},\ldots,\psi_{tJ})'$ in each year $t$.
We parameterize the share curves so that the eight budget shares
sum to one.
For fixed household type $c$, each annual share curve is piecewise
quadratic in log expenditure. We impose nonnegativity throughout the
expenditure range by requiring the minimum on each quadratic segment
to be nonnegative.
The restricted sieve $\mathcal H_{0,J}$ consists of systems
$h=(h_t)_t$ with each $h_{tg}$ in the quadratic BRS space
$\operatorname{span}\{\psi_{t1},\ldots,\psi_{tJ}\}$, satisfying
the Afriat inequalities \eqref{eq:engel_afriat}, with nonnegative
budget shares that sum to one.
Appendix~\ref{subsec:engel_restricted_sieves} gives the implementation details.

\subsubsection{Monotonicity}

We next test GARP jointly with weak normality of all goods.
Under weak normality, the quantity demanded of each good,
$q_{tg}(x,c)$, is nondecreasing in total expenditure $x$,
holding prices and household characteristics $c$ fixed
\citep[Assumption~2]{blundellBrowningCrawford2003Engel}.
With positive prices, weak normality is equivalent to
$h_{tg}+\partial h_{tg}/\partial\log x\geq0$ for all $t$ and $g$.
We impose quantity monotonicity in each year $t$ for all household types
observed in that year's sample. We also impose this restriction on any
of the 408 household types selected above for GARP evaluation that are
unobserved in the year-$t$ sample. For each household type, we use the same
expenditure range as for share nonnegativity.
We use the quadratic BRS basis $\psi_t^J$ in each year $t$ to construct
the restricted sieve for this joint test. For fixed household type $c$,
$h_{tg}+\partial h_{tg}/\partial\log x$ is piecewise quadratic in
log expenditure.
We impose quantity monotonicity throughout the expenditure range by
requiring the minimum of $h_{tg}+\partial h_{tg}/\partial\log x$
on each quadratic segment to be nonnegative.
The restricted sieve $\mathcal H_{0,J}$ for this test therefore consists
of systems in the quadratic BRS sieve satisfying the Afriat inequalities
\eqref{eq:engel_afriat} and quantity monotonicity, with nonnegative
budget shares that sum to one.
Appendix~\ref{subsec:engel_restricted_sieves} gives the implementation details.

\subsubsection{Shape invariance}

Finally, we test GARP jointly with shape invariance.
Under SI, household composition can shift the Engel curve for each
good horizontally in log expenditure and vertically in budget shares,
without changing its shape
\citep{pendakur1999Semiparametric,lewbel2010ShapeInvariant}.
Existing studies use SI to pool observations across household types
when estimating Engel curves
\citep{blundellBrowningCrawford2003Engel,blundellChenKristensen2007Engel}.
We test whether SI holds across households that differ in the number and ages of their children,
holding year, head age, region, and quarter fixed.

Write a household type as $c=(d,\widetilde c)$,
where $d$ records the numbers of dependent children aged 0--4 and
aged 5 or above, and $\widetilde c$ contains head age, region, and
quarter. Under SI, the annual Engel curves take the form
\begin{equation}
h_{tg}(\log x,d,\widetilde c)
=m_{tg}\bigl(\log x-b_t(d,\widetilde c),\widetilde c\bigr)
+a_{tg}(d,\widetilde c),
\label{eq:engel_si_composition}
\end{equation}
where $b_t$ is a horizontal shift in log expenditure common to all
eight goods, and $a_{tg}$ is a good-specific vertical shift in budget
shares that does not depend on expenditure. We normalize
$b_t(0,\widetilde c)=a_{tg}(0,\widetilde c)=0$, so that
$m_{tg}(\cdot,\widetilde c)$ is the reference Engel curve for childless
households with characteristics $\widetilde c$.
The common shift $b_t(d,\widetilde c)$ rescales total expenditure,
while the vertical shifts $a_{tg}(d,\widetilde c)$ capture how budget shares
vary with the number and ages of children.
The reference curves and both shifts may vary by year.
To parameterize the SI-restricted curves at each $J$, we use $\lfloor J/3\rfloor$
quadratic BRS functions for each of $m_{tg}$, $a_{tg}$, and $b_t$.
The shifts $a_{tg}$ and $b_t$ use the same basis in
$(d,\widetilde c)$, with separate coefficients for each shift.

We parameterize the reference curves $m_{tg}$ and vertical shifts
$a_{tg}$ so that
$\sum_{g=1}^{8}m_{tg}(\log x,\widetilde c)=1$ and
$\sum_{g=1}^{8}a_{tg}(d,\widetilde c)=0$.
Since the expenditure shift $b_t(d,\widetilde c)$ is common to all
goods, the resulting budget shares satisfy
$\sum_{g=1}^{8}h_{tg}(\log x,d,\widetilde c)=1$.
For fixed household type $c=(d,\widetilde c)$, each annual Engel
curve $h_{tg}$ is piecewise quadratic in log expenditure.
We impose nonnegativity throughout the expenditure range by requiring
the minimum of $h_{tg}$ on each quadratic segment to be nonnegative.
We also impose the Afriat inequalities \eqref{eq:engel_afriat} on the demand bundles at the
same 408 household types and fixed expenditure levels used for the
GARP test.
The restricted sieve $\mathcal H_{0,J}$ for this test therefore
consists of systems $h=(h_t)_t$ of the form
\eqref{eq:engel_si_composition} using quadratic BRS basis functions for
$m_{tg}$, $a_{tg}$, and $b_t$, satisfying the Afriat inequalities
\eqref{eq:engel_afriat}, with nonnegative budget shares that sum to one.
Appendix~\ref{subsec:engel_si} gives the implementation details.

\subsubsection{Results for mean Engel curves}

Table~\ref{tab:engel_npiv_adaptive} reports lower bounds on the $p$-values for the three
null hypotheses using cubic BRS and Fourier RFNN instruments.
As shown in Table~\ref{tab:engel_npiv_by_j}, the smallest individual
$p$-value lower bound across all tests and sieve dimensions is $0.5013$.
Since each test uses three sieve dimensions and $0.5013>1/3$,
all six Bonferroni-adjusted $p$-values equal one.
None of the three null hypotheses is rejected under either instrument basis.
Appendix~\ref{subsec:engel_pvalue_bounds} describes how we compute the
$p$-value lower bounds.

\begin{table}[!htbp]
\centering
\caption{Lower bounds on $p$-values for testing restrictions on mean Engel curves}
\label{tab:engel_npiv_adaptive}
\begin{threeparttable}
\begin{tabular}{@{}l cc@{\hspace{16pt}}cc@{}}
\toprule
 & \multicolumn{2}{c}{Cubic BRS IV} & \multicolumn{2}{c}{Fourier RFNN IV}\\
\cmidrule(r){2-3}\cmidrule(l){4-5}
Hypothesis & \shortstack{$p$-value\\lower bound} & $\widehat J$ & \shortstack{$p$-value\\lower bound} & $\widehat J$\\
\midrule
GARP & 1.000 & 64 & 1.000 & 64 \\
GARP and quantity monotonicity & 1.000 & 32 & 1.000 & 32 \\
GARP and shape invariance & 1.000 & 32 & 1.000 & 32 \\
\bottomrule
\end{tabular}
\begin{tablenotes}[flushleft]
\tablenote For both IV sieves, the values of $J$ retained by the RES in all 20 years are $32$, $64$, and $128$.
We report the sieve dimension $\widehat J$ obtained by applying the rule in Table~\ref{tab:zhu_dgp2}
at the $5\%$ level, using the upper bound on $\widehat W_J$ in place of the test statistic. 
\end{tablenotes}
\end{threeparttable}
\end{table}

\subsubsection{Quantile Engel curves}
\label{subsec:empirical_quantile_engel}

To complement the analysis of mean Engel curves, we apply our testing
procedure to quantile Engel curves in a two-good demand system.
\citet{blundellKristensenMatzkin2014Bounding} use quantile Engel curves
and revealed preference inequalities to bound counterfactual demand.
We first test GARP alone and then test it jointly with weak normality of both goods.

We follow the sample selection and choice of goods in
\citet[Section~6]{blundellKristensenMatzkin2014Bounding}, who use
the Family Expenditure Survey data assembled by
\citet{blundellBrowningCrawford2008Bounds}. We use
the public replication files and follow the accompanying data
preparation procedures.
We focus on the 1983--1990 surveys and retain couples with at least
one child and at least one car, yielding 13,093 household observations
and annual sample sizes of 1,538--1,743.
We consider two goods. The first is food, which includes purchases
for consumption at home and outside the home. The second is a
composite of all other nondurable goods and services.
We construct annual prices for the two goods from Retail Prices
Index (RPI) components. Appendix~\ref{subsec:quantile_engel_data}
describes the data construction.

For household $i$ in year $t$, let $Y_{it}$ denote the food budget
share, and let $x_{it}$ and $I_{it}$ denote adjusted total expenditure
and adjusted household income. Set $X_{it}=\log x_{it}$ and
$W_{it}=\log I_{it}$.
Let $h_{t,\tau}$ denote the structural quantile Engel curve for food
in year $t$.
We use log household income as an instrument for log total
expenditure in the NPQIV specification.
We maintain the conditional moment restriction
$\mathbb E[\mathds{1}\{Y_{it}\leq h_{t,\tau}(X_{it})\}-\tau
\mid W_{it}]=0$ for each year $t=1983,\ldots,1990$.
For quantile regression (QR), we set $W_{it}=X_{it}$.

For each quantile $\tau\in\{0.25,0.50,0.75\}$, we follow the testing procedure in Section~\ref{subsec:engel_testing},
replacing $Y_{it}-h_t(X_{it})$ by
$\mathds{1}\{Y_{it}\leq h_{t,\tau}(X_{it})\}-\tau$ in the definitions of $\widehat Q_J$ and $\widehat D_J$.
In Step~2, we apply the penalty rule in Appendix~\ref{app:restricted_fit_computation}
to each annual term. Since log expenditure is the only
argument of $h_{t,\tau}$, we have $d_x=1$ and $\lambda_{n_t}=9\sqrt{d_x}/n_t=9/n_t$.
We set $\widehat V_J=\tau(1-\tau)\sqrt{8J}$. The test statistic is
$\widehat W_J=(\widehat Q_J-\widehat D_J)/\widehat V_J$.
We use univariate quadratic BRS structural bases $\psi_t^J(X_{it})$
and cubic BRS instrument bases $b_t^K(W_{it})$, constructed as in
Section~\ref{subsec:bspline_sieves}, with $K(J)=10J$.
Let $\widehat{\mathcal I}$ be the intersection of the annual RES index sets. It equals $\{(3,30)\}$ for NPQIV and $\{(4,40),(8,80),(16,160)\}$ for QR.
For each quantile and null hypothesis, the NPQIV and QR $p$-values are given by
$\min\{1,\,
|\widehat{\mathcal I}|\min_{(J,K)\in\widehat{\mathcal I}}
\mathbb P(\chi^2_{8J}\geq 8J+\sqrt{8J}\widehat W_J)\}$.

To compare demand bundles for the same preference type across
years and expenditure levels, we follow
\citet{blundellKristensenMatzkin2014Bounding} in assuming
that food demand is increasing in a scalar taste rank that is stable
across expenditure levels and years.
For each year, we choose nineteen expenditure levels at the empirical
$0.05$, $0.10$, $\ldots$, and $0.95$ quantiles of total expenditure.
We hold these expenditure levels fixed across quantiles, methods,
hypotheses, and sieve dimensions. Combining them with the annual
price vectors gives $8\times19=152$ price--expenditure pairs $(p_a,x_a)$.
For each pair $a$, with expenditure $x_a$ and year-$t(a)$ prices
$p_a=p_{t(a)}$, we form the demand bundle
$q_a=(x_a h_{t(a),\tau}(\log x_a)/p_{a1},\,
x_a[1-h_{t(a),\tau}(\log x_a)]/p_{a2})'$.
At each $\tau$, we test whether the conditional quantile moments admit a system
of annual Engel curves whose demand bundles satisfy the Afriat inequalities
\eqref{eq:engel_afriat} for all $152\times151=22,952$ ordered pairs.
The budget shares $h_{t,\tau}$ and $1-h_{t,\tau}$ are piecewise
quadratic in log expenditure. Over each year's observed expenditure range, we require both shares to have nonnegative minima on every quadratic segment.
For the joint test, we require the quantity demanded of each good to be
nondecreasing in total expenditure. For food, this requires
$h_{t,\tau}+\partial h_{t,\tau}/\partial\log x\geq0$.
For the composite good, whose budget share is $1-h_{t,\tau}$, the
corresponding condition is $1-h_{t,\tau}-\partial h_{t,\tau}/\partial\log x\geq0$.
We therefore require
$0\leq h_{t,\tau}+\partial h_{t,\tau}/\partial\log x\leq1$
throughout the observed expenditure range. We check the minimum and
maximum of $h_{t,\tau}+\partial h_{t,\tau}/\partial\log x$ on each quadratic segment.
The restricted sieve $\mathcal H_{0,J}$ therefore consists of systems
of annual Engel curves $h_{t,\tau}$ in the quadratic BRS space
$\operatorname{span}\{\psi_{tj}:1\leq j\leq J_{\mathrm R,t}\}$ satisfying the
Afriat inequalities \eqref{eq:engel_afriat}, nonnegativity of both
budget shares, and, for the joint test, quantity monotonicity for
both goods.

We choose $J_{\mathrm R,t}$ as in Step~2 of
Section~\ref{subsec:adaptive_structural_grid} with $n=n_t$.
Appendices~\ref{subsec:quantile_engel_sieves} and~\ref{subsec:quantile_engel_pvalue_bounds}
describe the sieve construction and the computation of the $p$-value
lower bounds, respectively.
The smallest $p$-value lower bound in
Table~\ref{tab:quantile_engel_adaptive} is $0.704$, for the joint test of
GARP and quantity monotonicity under QR at $\tau=0.75$.
Under both NPQIV and QR, we find no evidence against GARP at any of the
three quantiles, either alone or jointly with weak normality of both goods.
Appendix~\ref{subsec:quantile_engel_unpenalized} also reports the corresponding
$p$-value lower bounds when we set the penalty parameter $\lambda_{n_t}$ to zero
in every year. The conclusions are unchanged.

\begin{table}[!htbp]
\centering
\caption{Lower bounds on $p$-values for testing restrictions on quantile Engel curves}
\label{tab:quantile_engel_adaptive}
\setstretch{1.12}
\begin{threeparttable}
\setlength{\tabcolsep}{4pt}
\begin{tabular}{@{}ll cc@{\hspace{12pt}}cc@{\hspace{12pt}}cc@{}}
\toprule
 & & \multicolumn{2}{c}{$\tau=0.25$} & \multicolumn{2}{c}{$\tau=0.50$} & \multicolumn{2}{c}{$\tau=0.75$}\\
\cmidrule(r){3-4}\cmidrule(r){5-6}\cmidrule{7-8}
Method & Null hypothesis & \shortstack{$p$-value\\lower bound} & $\widehat J$ & \shortstack{$p$-value\\lower bound} & $\widehat J$ & \shortstack{$p$-value\\lower bound} & $\widehat J$\\
\midrule
\multirow{2}{*}{NPQIV} & GARP & 0.952 & 3 & 0.999 & 3 & 0.959 & 3\\
 & GARP and monotonicity & 0.941 & 3 & 0.999 & 3 & 0.959 & 3\\
\addlinespace[2pt]
\multirow{2}{*}{QR} & GARP & 1.000 & 8 & 1.000 & 16 & 0.717 & 16\\
 & GARP and monotonicity & 1.000 & 4 & 1.000 & 16 & 0.704 & 16\\
\bottomrule
\end{tabular}
\begin{tablenotes}[flushleft]
\tablenote The values of $J$ retained by the RES in all eight years are $3$ for NPQIV and $4$, $8$, and $16$ for QR.
We report the sieve dimension $\widehat J$ obtained by applying the rule in Table~\ref{tab:zhu_dgp2}
at the $5\%$ level, using the upper bound on $\widehat W_J$ in place of the test statistic. 
\end{tablenotes}
\end{threeparttable}

\end{table}

\FloatBarrier

\paragraph{Formal verification.}
We have formalized the proofs of our main theoretical results and their supporting lemmas in Lean~4.
The formal proofs are available at this \href{https://github.com/zeqiwu1202/AHTLean}{link}.

\paragraph{Use of generative AI.} We started working on the project in June 2025. The research ideas, theoretical results, simulation designs and empirical applications are the authors' own. Since June 2026, the authors have used OpenAI's ChatGPT and Codex to assist with coding, refine the exposition, and check the mathematical proofs, including the formalization of proofs in Lean~4.
The authors take full responsibility for the paper's content.

\begin{singlespace}
\renewcommand{\bibsection}{\section*{\refname}\addcontentsline{toc}{section}{\refname}}
\setlength{\bibsep}{1.5pt} 
\interlinepenalty=10000
\bibliographystyle{ecta}
\bibliography{r}
\end{singlespace}

\clearpage
\appendix

\begin{center}
{\LARGE\textbf{Appendix}}
\end{center}
\section{Minimax Lower Bounds}\label{app:minimax_lower_bound_proof}
We first verify Assumption~\ref{ass:minimax_canonical_primitives}(i)--(ii) for the structural restrictions in Section~\ref{sec:minimax_lower_bound}. We then prove Theorem~\ref{thm:minimax_canonical_lower_sum} by establishing the composite null and classical $L^2$ separation terms in Lemmas~\ref{lem:general-boundary} and~\ref{lem:general-dense}, respectively, and the quantile threshold term in Lemma~\ref{lem:threshold-lower}.

Throughout this appendix, we distinguish the law $\mathbb P$ of a single observation from the joint law $\mathbb P^{\otimes n}$ of the i.i.d.\ sample. For a region $Q\subseteq\R^d$, $|Q|$ denotes its Lebesgue volume and $\overline Q$ denotes its closure in $\R^d$. For a finite set $Q$, $|Q|$ denotes its number of elements. The constant $C$ may change from line to line. Constants do not depend on sample sizes, partition sizes, or functions in the specified classes.

\subsection{Examples satisfying Assumption~\ref{ass:minimax_canonical_primitives}(i)--(ii)}\label{app:lower_examples}
Recall from Assumption~\ref{ass:minimax_canonical_primitives} that $\mathcal H=\{h\in H^{p_x}(\mathcal X):\|h\|_{H^{p_x}(\mathcal X)}\le R\}$, where $R>0$ is fixed and $p_x>d_x/2$. For each null class $\mathcal H_0$, the alternative class is $\mathcal P_1(\delta)=\{\mathbb P\in\mathcal P:d_{\mathbb P}(\mathcal H_0,\mathcal I(\mathbb P))\ge\delta\}$, where $d_{\mathbb P}(\mathcal H_0,\mathcal I(\mathbb P))$ is the conditional-moment distance in \eqref{eq:conditional_moment_distance}. We construct $h_\star$ and $h_g$ to verify Assumption~\ref{ass:minimax_canonical_primitives}(i), and $v$ to verify Assumption~\ref{ass:minimax_canonical_primitives}(ii).

\subsubsection{Nonnegativity, monotonicity, convexity, supermodularity,\texorpdfstring{\\}{ }and the Slutsky inequality}
Monotonicity and convexity concern $x_1$, holding the other coordinates fixed. Supermodularity and the Slutsky inequality require $d_x\ge2$. The Slutsky inequality involves the weak partial derivatives of $h(x)=h(x_1,\ldots,x_{d_x})$ with respect to log price $x_1$ and log income $x_2$. In Section~\ref{sec:empirical_gasoline_slutsky}, $d_x=7$ and $x_3,\ldots,x_7$ are household characteristics.
Under the smoothness conditions stated in the notes to Table~\ref{tab:null_class_indices},
we verify Assumption~\ref{ass:minimax_canonical_primitives}(i)--(ii) with $p_{\mathrm R}=p_x$, $d_{\mathrm R}=d_x$, and $r$ as given in Table~\ref{tab:shape_null_classes}.
\begin{table}[htbp]
\centering
\caption{Shape restrictions and null classes}
\label{tab:shape_null_classes}
\begin{threeparttable}
\begin{tabular}{@{}lcc@{}}
\toprule
Restriction & Null class & $r$ \\
\midrule
Nonnegativity & $\mathcal H_0=\{h\in\mathcal H:h(x)\ge0\text{ for all }x\in\mathcal X\}$ & $0$ \\
\addlinespace[3pt]
Monotonicity & $\mathcal H_0=\{h\in\mathcal H:\partial_1 h(x)\ge0\}$ & $1$ \\
\addlinespace[3pt]
Convexity & $\mathcal H_0=\{h\in\mathcal H:\partial_{11} h(x)\ge0\}$ & $2$ \\
\addlinespace[3pt]
Supermodularity & $\mathcal H_0=\{h\in\mathcal H:\partial_{ij} h(x)\ge0\text{ for all }1\le i<j\le d_x\}$ & $2$ \\
\addlinespace[3pt]
Slutsky inequality & $\mathcal H_0=\{h\in\mathcal H:\partial_1 h(x)+e^{x_1+h(x)-x_2}\partial_2 h(x)\le0\text{ a.e. on }\mathcal X\}$ & $1$ \\
\bottomrule
\end{tabular}
\begin{tablenotes}[flushleft]
\tablenote For monotonicity, convexity, and supermodularity, the inequalities hold a.e. in the interior of $\mathcal X$, with derivatives understood in the weak sense.
\end{tablenotes}
\end{threeparttable}
\end{table}

\paragraph{Choice of $\mathcal X^{(1)}$, $\mathcal D$, and $h_\star$.}
We choose $h_\star$ to be zero on $\mathcal D$ so that we only need to separate $\delta v$ from $\mathcal H_0$ on $\mathcal D$ in \eqref{eq:gen-geometry}. For monotonicity, we also want $\partial_1 h_\star$ to have a strictly positive lower bound on $\overline{\mathcal X^{(1)}}$ so that $\partial_1(h_\star+g)\ge0$ for $\|g\|_{C^1}$ sufficiently small.
Inside an open rectangle with compact closure in $\mathcal X$, choose $\mathcal D$ and $\mathcal X^{(1)}$ as sufficiently small open rectangular neighborhoods of two points with smaller and larger coordinate sums $\sum_{i=1}^{d_x}x_i$, respectively. By continuity of the coordinate sum, we can keep both closures inside that rectangle and choose $c\in\R$ satisfying $\sup_{x\in\overline{\mathcal D}}\sum_{i=1}^{d_x}x_i<c<\inf_{x\in\overline{\mathcal X^{(1)}}}\sum_{i=1}^{d_x}x_i$.
Take $\chi\in C^\infty(\R)$ with $\chi(t)=0$ for $t\le0$ and $\chi(t),\chi'(t),\chi''(t)>0$ for $t>0$. For example, set $\chi(t)=\int_0^t(t-u)e^{-1/u}\,du$ for $t>0$ and $\chi(t)=0$ otherwise. Define $h_\star(x)=\eta\chi(\sum_{i=1}^{d_x}x_i-c)$, where $\eta>0$ for the first four restrictions in Table~\ref{tab:shape_null_classes} and $\eta<0$ for the Slutsky inequality. Since $\mathcal X$ is bounded, $h_\star$ admits a smooth compactly supported extension from $\mathcal X$ to $\R^{d_x}$, and thus belongs to $H^{p_x}(\mathcal X)$. We choose $|\eta|$ small enough that $\|h_\star\|_{H^{p_x}(\mathcal X)}\le R/2$.
For all $1\le i,j\le d_x$, the chain rule gives $\partial_i h_\star(x)=\eta\chi'(\sum_{k=1}^{d_x}x_k-c)$ and $\partial_{ij}h_\star(x)=\eta\chi''(\sum_{k=1}^{d_x}x_k-c)$. When $\eta>0$, $h_\star$ and its first and second partial derivatives are nonnegative on $\mathcal X$. When $\eta<0$, $\partial_1 h_\star=\partial_2 h_\star\le0$ on $\mathcal X$, so $h_\star$ satisfies the Slutsky inequality. Thus $h_\star\in\mathcal H_0$ in each case. We take $d_{\mathrm R}=d_x$, so $x^{(1)}=x$ and the second coordinate block is omitted.

\paragraph{Verification of Assumption~\ref{ass:minimax_canonical_primitives}(i).}
For every smooth $g$ with compact support in $\mathcal X^{(1)}$ satisfying the nonnegativity and norm restrictions in Assumption~\ref{ass:minimax_canonical_primitives}(i), set $h_g=h_\star+g$. We first verify that $h_g$ satisfies the corresponding shape restriction in Table~\ref{tab:shape_null_classes}. For the nonnegativity restriction, $h_g\ge0$ since $h_\star\ge0$ and $g\ge0$.
We next consider the remaining four restrictions in Table~\ref{tab:shape_null_classes}. On $\overline{\mathcal X^{(1)}}$, the choice of $c$ gives $\sum_{k=1}^{d_x}x_k-c>0$. Since $\chi',\chi''>0$ on $(0,\infty)$, the continuous functions $|\partial_i h_\star|$ and $|\partial_{ij}h_\star|$ attain strictly positive minima on $\overline{\mathcal X^{(1)}}$ for all $1\le i,j\le d_x$. Choose $c_{\mathrm{loc}}$ smaller than all these minima. For $r=1$, the bound $\|g\|_{C^1}\le c_{\mathrm{loc}}$ then gives $\partial_1 h_g\ge0$ for monotonicity and $\partial_1 h_g,\partial_2 h_g\le0$ for the Slutsky inequality. For $r=2$, the bound $\|g\|_{C^2}\le c_{\mathrm{loc}}$ gives $\partial_{ij}h_g\ge0$ for all $1\le i,j\le d_x$, ensuring convexity and supermodularity.
Outside $\mathcal X^{(1)}$, $g$ and its derivatives vanish.

For all five restrictions in Table~\ref{tab:shape_null_classes}, it remains to verify that $h_g\in\mathcal H$. Since $h_g-h_\star=g$ on $\mathcal X$ and $p_{\mathrm R}=p_x$, the definition of the Sobolev norm gives $\|h_g-h_\star\|_{H^{p_x}(\mathcal X)}\le\|g\|_{H^{p_x}(\R^{d_x})}\le c_{\mathrm{loc}}$. Taking $c_{\mathrm{loc}}\le R/2$, we obtain $\|h_g\|_{H^{p_x}(\mathcal X)}\le R/2+c_{\mathrm{loc}}\le R$. Thus $h_g\in\mathcal H_0$ in each case. Moreover, $h_g-h_\star=g$ on $\mathcal X^{(1)}$ and $h_g=h_\star$ on $\mathcal D$, as required by Assumption~\ref{ass:minimax_canonical_primitives}(i).

\paragraph{Verification of Assumption~\ref{ass:minimax_canonical_primitives}(ii).}
For each $i=1,\ldots,d_x$, choose a nonnegative function $\psi_i\in C^\infty(\R)$ that is not identically zero and has compact support in the $i$th coordinate interval of $\mathcal D$. For the first four restrictions, set $\psi(x)=\prod_{i=1}^{d_x}\psi_i(x_i)$ and define
\[
 v=\begin{cases}
 -\psi/\bigl(\int_{\mathcal D}\psi(x)\,dx\bigr), & \text{for nonnegativity},\\[2pt]
 \partial_1\psi/\bigl(\int_{\mathcal D}|\partial_1\psi(x)|\,dx\bigr), & \text{for monotonicity},\\[2pt]
 -\partial_{11}\psi/\bigl(\int_{\mathcal D}|\partial_{11}\psi(x)|\,dx\bigr), & \text{for convexity},\\[2pt]
 -\partial_{12}\psi/\bigl(\int_{\mathcal D}|\partial_{12}\psi(x)|\,dx\bigr), & \text{for supermodularity}.
 \end{cases}
\]
Each denominator is positive, and $v$ is smooth, compactly supported in $\mathcal D$, and satisfies $\int_{\mathcal D}|v|\,dx=1$.
For each of the first four restrictions in Table~\ref{tab:shape_null_classes}, we have $\int_{\mathcal D}\varphi v\,dx\le0$ for every $\varphi\in\mathcal H_0$. Under nonnegativity, the inequality follows from $v\le0$. For monotonicity, integration by parts gives $\int_{\mathcal D}\varphi\,\partial_1\psi\,dx=-\int_{\mathcal D}\psi\,\partial_1\varphi\,dx\le0$ since $\psi\ge0$ and $\partial_1\varphi\ge0$. For convexity and supermodularity, take $(i,j)=(1,1)$ and $(1,2)$, respectively. Integrating by parts twice gives $-\int_{\mathcal D}\varphi\,\partial_{ij}\psi\,dx=-\int_{\mathcal D}\psi\,\partial_{ij}\varphi\,dx\le0$ since $\psi\ge0$ and $\partial_{ij}\varphi\ge0$.
For every $x\in\mathcal D$, the choice of $c$ gives $\sum_{i=1}^{d_x}x_i-c<0$, so $h_\star(x)=0$ because $\chi(t)=0$ for $t\le0$. Hence, for every $\delta>0$,
\[
 \|v\|_\infty\int_{\mathcal D}|\varphi(x)-h_\star(x)-\delta v(x)|\,dx
 \ge\left|\int_{\mathcal D}(\varphi-h_\star-\delta v)v\,dx\right|
 \ge\delta\int_{\mathcal D}v^2\,dx.
\]
Taking the infimum over $\varphi\in\mathcal H_0$ proves \eqref{eq:gen-geometry} with $c_D=\int_{\mathcal D}v^2\,dx/\|v\|_\infty>0$ and $\delta_0=1$.

For the Slutsky inequality, take any nonnegative $v\in C^\infty(\mathcal D)$ with compact support in $\mathcal D$ and $\int_{\mathcal D}v\,dx=1$. For every $\varphi\in\mathcal H_0$, we have
\begin{equation}\label{eq:slutsky-null}
\int_{\mathcal D}v\bigl\{e^{x_2-x_1}\partial_1\varphi+\partial_2(e^\varphi)\bigr\}\,dx
\le0,
\end{equation}
where we have multiplied the Slutsky inequality by $e^{x_2-x_1}v\ge0$ and integrated over $\mathcal D$. The identity $\partial_2(e^\varphi)=e^\varphi\partial_2\varphi$ follows from the chain rule for weak derivatives since $p_x>d_x/2\ge1$ implies $\varphi\in H^1(\mathcal D)\cap L^\infty(\mathcal D)$.
We next replace $\varphi$ on the left of \eqref{eq:slutsky-null} by $h_\star+\delta v$, which equals $\delta v$ on $\mathcal D$. For $0<\delta\le1$, integration by parts gives
\[
\begin{aligned}
\int_{\mathcal D}e^{x_2-x_1}v\,\partial_1(\delta v)\,dx
&=\frac{\delta}{2}\int_{\mathcal D}e^{x_2-x_1}\partial_1(v^2)\,dx
=\frac{\delta}{2}\int_{\mathcal D}e^{x_2-x_1}v^2\,dx,\\
\int_{\mathcal D}v\,\partial_2(e^{\delta v})\,dx
&=-\int_{\mathcal D}e^{\delta v}\partial_2 v\,dx
=-\frac{1}{\delta}\int_{\mathcal D}\partial_2(e^{\delta v}-1)\,dx=0,
\end{aligned}
\]
where the boundary terms vanish because $v$ and $e^{\delta v}-1$ have compact support in $\mathcal D$. Adding the two identities yields
\begin{equation}\label{eq:slutsky-perturbation}
\int_{\mathcal D}v\bigl\{e^{x_2-x_1}\partial_1(\delta v)+\partial_2(e^{\delta v})\bigr\}\,dx
=\frac{\delta}{2}\int_{\mathcal D}e^{x_2-x_1}v^2\,dx>0.
\end{equation}
Subtracting \eqref{eq:slutsky-null} from \eqref{eq:slutsky-perturbation} and integrating by parts again gives
\[
\begin{aligned}
\frac{\delta}{2}\int_{\mathcal D}e^{x_2-x_1}v^2\,dx
&\le\int_{\mathcal D}v\bigl\{e^{x_2-x_1}\partial_1(\delta v-\varphi)
+\partial_2(e^{\delta v}-e^\varphi)\bigr\}\,dx\\
&=\int_{\mathcal D}\bigl\{(\varphi-\delta v)\partial_1(e^{x_2-x_1}v)
+(e^\varphi-e^{\delta v})\partial_2v\bigr\}\,dx\le C\int_{\mathcal D}|\varphi-\delta v|\,dx,
\end{aligned}
\]
where the last inequality uses the smoothness and compact support of $v$ to bound $\partial_1(e^{x_2-x_1}v)$ and $\partial_2v$, and the mean value theorem to bound $|e^\varphi-e^{\delta v}|$ by $C|\varphi-\delta v|$. The constant $C$ is independent of $\varphi$ and $\delta$ since $\sup_{\varphi\in\mathcal H_0}\|\varphi\|_\infty\le CR$ by Sobolev embedding and $\|\delta v\|_\infty\le\|v\|_\infty$ for $0<\delta\le1$. Taking the infimum over $\varphi\in\mathcal H_0$ gives \eqref{eq:gen-geometry} with $c_D=(2C)^{-1}\int_{\mathcal D}e^{x_2-x_1}v^2\,dx>0$ and $\delta_0=1$.

\subsubsection{Additivity}
Let $I_1,\ldots,I_L$, $L\ge2$, be nonempty proper subsets of $\{1,\ldots,d_x\}$ whose union is $\{1,\ldots,d_x\}$, and set $d_k=|I_k|$. The coordinate subsets $I_1,\ldots,I_L$ may overlap. The null class is $\mathcal H_0=\bigl\{h\in\mathcal H: h(x)=\alpha+\sum_{\ell=1}^Lg_\ell(x_{I_\ell})\text{ for all }x\in\mathcal X\bigr\}$.
Here $\alpha\in\R$ and each $g_\ell$ is a real-valued function defined on $\{x_{I_\ell}:x\in\mathcal X\}$. 

\paragraph{Verification of Assumption~\ref{ass:minimax_canonical_primitives}(i).}
We verify Assumption~\ref{ass:minimax_canonical_primitives}(i) with $d_{\mathrm R}=\max_{1\le k\le L}d_k$, $p_{\mathrm R}=p_x$, and $r=0$. 
Choose a block $I_\ell$ with $d_\ell=d_{\mathrm R}$ and, after reordering coordinates, set $x^{(1)}=x_{I_\ell}$ and let $x^{(2)}$ contain the remaining coordinates. Take $h_\star=0$. Choose an open, axis-aligned rectangle $\mathcal Q$ with $\overline{\mathcal Q}\subset\mathcal X$. Choose nonempty open rectangles $\mathcal X^{(1)}\subset\R^{d_\ell}$ and $\mathcal X^{(2)}\subset\R^{d_x-d_\ell}$ for these two coordinate groups, with the closure of their product contained in $\mathcal Q$. Also choose nonempty open intervals $\mathcal D_i\subset\R$, $i=1,\ldots,d_x$, such that $\mathcal D=\prod_{i=1}^{d_x}\mathcal D_i$ has closure contained in $\mathcal Q$ and $\mathcal X^{(1)}\cap\prod_{i\in I_\ell}\mathcal D_i=\varnothing$. For each nonnegative $g\in C^\infty(\R^{d_{\mathrm R}})$ with compact support in $\mathcal X^{(1)}$ satisfying the norm restriction in Assumption~\ref{ass:minimax_canonical_primitives}(i), set $h_g(x)=g(x_{I_\ell})$. We will choose $c_{\mathrm{loc}}$ sufficiently small to ensure $h_g\in\mathcal H_0$.

To bound $\|h_g-h_\star\|_{H^{p_x}(\mathcal X)}$, choose a fixed smooth compactly supported $\chi$ on $\R^{d_x-d_{\mathrm R}}$ equal to one on the projection of $\mathcal X$ onto the $x^{(2)}$ coordinates. The function $g(x^{(1)})\chi(x^{(2)})$ extends $h_g$ to $\R^{d_x}$ and has Fourier transform $\widehat g(\xi)\widehat\chi(\eta)$. For every $p\ge0$, $(1+|\xi|^2+|\eta|^2)^p\le(1+|\xi|^2)^p(1+|\eta|^2)^p$. The definition of the Sobolev norm via the Fourier transform, together with restriction to $\mathcal X$, therefore gives, for $p_{\mathrm R}\ge p_x$,
\begin{equation}\label{eq:coordinate-lift}
 \|x\mapsto g(x^{(1)})\|_{H^{p_x}(\mathcal X)}
 \le C\|g\|_{H^{p_x}(\R^{d_{\mathrm R}})}
 \le C\|g\|_{H^{p_{\mathrm R}}(\R^{d_{\mathrm R}})}.
\end{equation}
Here $h_\star=0$ and $h_g(x)=g(x^{(1)})$ on $\mathcal X$, so $\|h_g-h_\star\|_{H^{p_x}(\mathcal X)}=\|x\mapsto g(x^{(1)})\|_{H^{p_x}(\mathcal X)}$. Since $p_{\mathrm R}=p_x$, \eqref{eq:coordinate-lift} and the norm restriction in Assumption~\ref{ass:minimax_canonical_primitives}(i) yield $\|h_g-h_\star\|_{H^{p_x}(\mathcal X)}\le C\|g\|_{H^{p_{\mathrm R}}(\R^{d_{\mathrm R}})}\le C c_{\mathrm{loc}}$, with $C$ independent of $g$. Taking $c_{\mathrm{loc}}>0$ small enough so that $C c_{\mathrm{loc}}\le R$ ensures $h_g\in\mathcal{H}_0$. By construction, $h_g(x)=h_\star(x)+g(x^{(1)})$ for $x\in\mathcal X^{(1)}\times\mathcal X^{(2)}$. For $x\in\mathcal D$, we have $x^{(1)}\in\prod_{i\in I_\ell}\mathcal D_i$ and hence $x^{(1)}\notin\mathcal X^{(1)}$. Since $g$ is supported in $\mathcal X^{(1)}$, this gives $h_g(x)=g(x^{(1)})=0=h_\star(x)$ on $\mathcal D$. The origin is interior to $\mathcal H$, so Assumption~\ref{ass:minimax_canonical_primitives}(i) holds.

\paragraph{Verification of Assumption~\ref{ass:minimax_canonical_primitives}(ii).}
For each coordinate $i=1,\ldots,d_x$, take a nonzero $\psi_i\in C^\infty(\mathcal D_i)$ with compact support in $\mathcal D_i$ and $\int_{\mathcal D_i}\psi_i=0$. Such a function can be obtained by differentiating a nonzero smooth function with compact support in $\mathcal D_i$. Define $v(x)=\prod_{i=1}^{d_x}\psi_i(x_i)/\bigl(\int_{\mathcal D}\prod_{i=1}^{d_x}|\psi_i(x_i)|\,dx\bigr)$.
The denominator is positive, and $v$ is smooth, has compact support in $\mathcal D$, and satisfies $\int_{\mathcal D}|v(x)|\,dx=1$.

We next prove $\int_{\mathcal D}\varphi v\,dx=0$ for every $\varphi\in\mathcal H_0$. Choose an arbitrary reference point $z=(z_1,\ldots,z_{d_x})\in\mathcal D$ and hold it fixed as $x$ varies over $\mathcal D$. Each component $g_k(x_{I_k})$ is independent of at least one coordinate $x_i$, with $i\notin I_k$. Replacing $x_i$ by $z_i$ leaves $g_k$ unchanged, so subtracting its values before and after the replacement gives zero. For $S\subseteq\{1,\ldots,d_x\}$, write $S^c=\{1,\ldots,d_x\}\setminus S$. We obtain $(x_S,z_{S^c})$ from $x$ by replacing $x_i$ with $z_i$ for each $i\notin S$, leaving the other coordinates unchanged. Thus $(x_S,z_{S^c})=x$ when $S=\{1,\ldots,d_x\}$ and $(x_S,z_{S^c})=z$ when $S=\varnothing$. All these points lie in $\mathcal D$ because $\mathcal D$ is a Cartesian product of intervals.

Fix a component $g_k(x_{I_k})$. Since $I_k$ is a proper subset of $\{1,\ldots,d_x\}$, choose $i\notin I_k$. Group all subsets of $\{1,\ldots,d_x\}$ into pairs $S$ and $S\cup\{i\}$, with $S$ ranging over the subsets that do not contain $i$. Each subset appears in exactly one pair. The two corresponding vectors differ only in their $i$th coordinate, which is $z_i$ for $S$ and $x_i$ for $S\cup\{i\}$. Because $i\notin I_k$, this replacement leaves every argument of $g_k$ unchanged, so the two evaluations of $g_k$ are equal. Moreover, $|S\cup\{i\}|=|S|+1$, so their coefficients satisfy $(-1)^{d_x-|S\cup\{i\}|}=-(-1)^{d_x-|S|}$. Thus, for every $x\in\mathcal D$, $\sum_{S\subseteq\{1,\ldots,d_x\}}(-1)^{d_x-|S|}g_k\!\left((x_S,z_{S^c})_{I_k}\right)=0$. Applying this argument separately to each $k$ eliminates every additive component. The constant $\alpha$ also has equal values within each pair and therefore cancels. Summing the contributions in $\varphi(x)=\alpha+\sum_{k=1}^L g_k(x_{I_k})$ gives
\begin{equation}\label{eq:additive-coordinate-cancellation}
 \sum_{S\subseteq\{1,\ldots,d_x\}}(-1)^{d_x-|S|}
       \varphi(x_S,z_{S^c})=0,\qquad \text{for any }x\in\mathcal D\text{ and }\varphi\in\mathcal H_0.
\end{equation}
Fix $\varphi\in\mathcal H_0$ and $z\in\mathcal D$. Since $\varphi\in H^{p_x}(\mathcal X)$ and $p_x>d_x/2$, Sobolev embedding gives a continuous representative of $\varphi$. For each $S\subseteq\{1,\ldots,d_x\}$, the function $x\mapsto\varphi(x_S,z_{S^c})\prod_{i=1}^{d_x}\psi_i(x_i)$ is continuous with compact support in $\mathcal D$ and hence absolutely integrable, so Fubini's theorem applies.
Multiplying \eqref{eq:additive-coordinate-cancellation} by $\prod_{i=1}^{d_x}\psi_i(x_i)$ and integrating over $\mathcal D$, we obtain
\[
 0=\sum_{S\subseteq\{1,\ldots,d_x\}}(-1)^{d_x-|S|}
 \int_{\mathcal D}\varphi(x_S,z_{S^c})\prod_{i=1}^{d_x}\psi_i(x_i)\,dx=\int_{\mathcal D}\varphi(x)\prod_{i=1}^{d_x}\psi_i(x_i)\,dx,
\]
where the last equality follows by integrating first with respect to $x_i$ for some $i\notin S$ whenever $S\subsetneq\{1,\ldots,d_x\}$. Indeed, $\varphi(x_S,z_{S^c})$ does not depend on $x_i$ and $\int_{\mathcal D_i}\psi_i(x_i)\,dx_i=0$. By the normalization defining $v$, we obtain $\int_{\mathcal D}\varphi v\,dx=0$. Consequently,
\begin{equation}\label{eq:additive-separation}
 \|v\|_\infty\int_{\mathcal D}|\varphi(x)-\delta v(x)|\,dx
 \ge\left|\int_{\mathcal D}(\varphi-\delta v)v\,dx\right|
 =\delta\int_{\mathcal D}v(x)^2\,dx.
\end{equation}
Take $c_D=\{\int_{\mathcal D}v(x)^2\,dx\}/\|v\|_\infty>0$ and $\delta_0=1$. Since \eqref{eq:additive-separation} holds for every additive $\varphi\in\mathcal H_0$, Assumption~\ref{ass:minimax_canonical_primitives}(ii) follows.

\subsubsection{Partial linearity}
After reordering coordinates, write $x=(x^{(1)},x^{(2)})$, with both blocks nonempty and $x^{(1)}$ of dimension $d_{\mathrm R}$, where $1\le d_{\mathrm R}<d_x$. The null class is $\mathcal H_0=\{h\in\mathcal H:\text{for some }\beta,\widetilde g,\ h(x)=\widetilde g(x^{(1)})+(x^{(2)})'\beta\text{ for all }x\in\mathcal X\}$, where $\widetilde g$ is a real-valued function defined on $\{x^{(1)}:x\in\mathcal X\}$ and $\beta\in\R^{d_x-d_{\mathrm R}}$. We verify Assumption~\ref{ass:minimax_canonical_primitives}(i)--(ii) with $p_{\mathrm R}=p_x$ and $r=0$.

\paragraph{Verification of Assumption~\ref{ass:minimax_canonical_primitives}(i).}
Choose an open, axis-aligned rectangle with closure contained in $\mathcal X$. Inside the rectangle, choose two products of nonempty open rectangles, $\mathcal X^{(1)}\times\mathcal X^{(2)}$ and $\mathcal D^{(1)}\times\mathcal D^{(2)}$, whose closures remain inside the rectangle and whose first-coordinate blocks satisfy $\mathcal X^{(1)}\cap\mathcal D^{(1)}=\varnothing$. Here $\mathcal D^{(1)}\subset\R^{d_{\mathrm R}}$ and $\mathcal D^{(2)}\subset\R^{d_x-d_{\mathrm R}}$. Set $\mathcal D=\mathcal D^{(1)}\times\mathcal D^{(2)}$.
Take $h_\star=0$. For every smooth $g$ with compact support in $\mathcal X^{(1)}$ satisfying the nonnegativity and norm restrictions in Assumption~\ref{ass:minimax_canonical_primitives}(i), set $h_g(x)=g(x^{(1)})$ for $x\in\mathcal X$. $h_g$ has the partially linear form with $\widetilde g=g$ and $\beta=0$. Since $p_{\mathrm R}=p_x$, \eqref{eq:coordinate-lift} and the norm restriction in Assumption~\ref{ass:minimax_canonical_primitives}(i) give $\|h_g-h_\star\|_{H^{p_x}(\mathcal X)}\le C\|g\|_{H^{p_x}(\R^{d_{\mathrm R}})}\le Cc_{\mathrm{loc}}$. Taking $c_{\mathrm{loc}}>0$ small enough that $Cc_{\mathrm{loc}}\le R$ gives $\|h_g\|_{H^{p_x}(\mathcal X)}\le R$, hence $h_g\in\mathcal H_0$.
For every $x\in\mathcal X^{(1)}\times\mathcal X^{(2)}$, we have $h_g(x)=h_\star(x)+g(x^{(1)})$. For every $x\in\mathcal D$, we have $x^{(1)}\in\mathcal D^{(1)}$ and hence $x^{(1)}\notin\mathcal X^{(1)}$. The support of $g$ therefore gives $h_g(x)=g(x^{(1)})=0=h_\star(x)$. Since $\|h_\star\|_{H^{p_x}(\mathcal X)}=0<R$, Assumption~\ref{ass:minimax_canonical_primitives}(i) holds.

\paragraph{Verification of Assumption~\ref{ass:minimax_canonical_primitives}(ii).}
For $k=1,2$, choose a nonzero $\psi_k\in C^\infty(\mathcal D^{(k)})$ with compact support in $\mathcal D^{(k)}$ and $\int_{\mathcal D^{(k)}}\psi_k(x^{(k)})\,dx^{(k)}=0$. Such a function can be obtained by differentiating a nonzero smooth function with compact support in $\mathcal D^{(k)}$ with respect to one coordinate. Define $v(x)=\psi_1(x^{(1)})\psi_2(x^{(2)})/\bigl(\int_{\mathcal D}|\psi_1(x^{(1)})\psi_2(x^{(2)})|\,dx\bigr)$. The denominator is positive, and $v$ is smooth, has compact support in $\mathcal D$, and satisfies $\int_{\mathcal D}|v(x)|\,dx=1$.

Fix $\varphi\in\mathcal H_0$ and write $\varphi(x)=\widetilde g(x^{(1)})+(x^{(2)})'\beta$. To eliminate $(x^{(2)})'\beta$, fix $z^{(1)}\in\mathcal D^{(1)}$ and replace $x^{(1)}$ by $z^{(1)}$, keeping $x^{(2)}$ fixed. Since $\varphi(z^{(1)},x^{(2)})$ does not depend on $x^{(1)}$ and $\int_{\mathcal D^{(1)}}\psi_1(x^{(1)})\,dx^{(1)}=0$, integrating with respect to $x^{(1)}$ first gives $\int_{\mathcal D}\varphi(z^{(1)},x^{(2)})v(x)\,dx=0$. Thus, we have
\begin{align*}
 \int_{\mathcal D}\varphi(x)v(x)\,dx
 &=\int_{\mathcal D}\{\varphi(x)-\varphi(z^{(1)},x^{(2)})\}v(x)\,dx=\int_{\mathcal D}\{\widetilde g(x^{(1)})-\widetilde g(z^{(1)})\}v(x)\,dx=0,
\end{align*}
where the last equality follows by integrating with respect to $x^{(2)}$ first, since $\widetilde g(x^{(1)})-\widetilde g(z^{(1)})$ does not depend on $x^{(2)}$ and $\int_{\mathcal D^{(2)}}\psi_2(x^{(2)})\,dx^{(2)}=0$. Both applications of Fubini's theorem are valid since $\varphi$ is continuous by Sobolev embedding, $\widetilde g(x^{(1)})-\widetilde g(z^{(1)})=\varphi(x)-\varphi(z^{(1)},x^{(2)})$, and $v$ has compact support in $\mathcal D$. Since $h_\star=0$, \eqref{eq:additive-separation} holds for every partially linear $\varphi\in\mathcal H_0$. Taking the infimum over $\varphi\in\mathcal H_0$ proves \eqref{eq:gen-geometry} with $c_D=\int_{\mathcal D}v(x)^2\,dx/\|v\|_\infty>0$ and $\delta_0=1$, verifying Assumption~\ref{ass:minimax_canonical_primitives}(ii).

\subsubsection{Permutation symmetry}
Let $d_x\ge2$. We represent coordinate permutations by $d_x\times d_x$ permutation matrices, whose entries are in $\{0,1\}$, with exactly one entry equal to one in each row and each column. For such a matrix $G$, the matrix product $G x$ reorders the coordinates of $x$. Let $\mathcal G$ be a finite collection of these matrices containing the identity matrix and at least one nonidentity matrix. Assume that $\mathcal G$ is closed under multiplication and inversion: $G_1G_2\in \mathcal G$ for any $G_1,G_2\in \mathcal G$, and $G^{-1}\in \mathcal G$ for every $G\in \mathcal G$. Multiplication composes two coordinate permutations, and inversion reverses a permutation. Both operations therefore produce another permutation in $\mathcal G$. These conditions make $\mathcal G$ a group under matrix multiplication.

Write $G\mathcal X=\{Gx:x\in\mathcal X\}$. Assume that $G\mathcal X=\mathcal X$ for every $G\in \mathcal G$, so every permutation in $\mathcal G$ maps the support $\mathcal X$ onto itself. The null class is $\mathcal H_0=\{h\in\mathcal H:h(G x)=h(x)\text{ for every }x\in\mathcal X,\ G\in \mathcal G\}$. Take $d_{\mathrm R}=d_x$, $p_{\mathrm R}=p_x$, and $r=0$. Here $x^{(1)}=x$ and the second coordinate block is omitted.

\paragraph{Verification of Assumption~\ref{ass:minimax_canonical_primitives}(i).}
To obtain a symmetric function $h_g$, we shall sum $g(G^{-1}x)$ over $G\in\mathcal G$. To have $h_g(x)=g(x)$ on $\mathcal X^{(1)}$, it suffices to choose $\mathcal X^{(1)}$ so that the sets $G\mathcal X^{(1)}$, $G\in\mathcal G$, are pairwise disjoint.
Since the finitely many hyperplanes $x_i=x_j$, $i<j$, cannot cover an open rectangle, we can choose an interior point $c=(c_1,\ldots,c_{d_x})$ of $\mathcal X$ with pairwise distinct coordinates. For $i=1,\ldots,d_x$, let $I_i$ be an open interval centered at $c_i$. Choose the intervals small enough that $\mathcal Q=I_1\times\cdots\times I_{d_x}$ satisfies $\overline{\mathcal Q}\subset\mathcal X$ and $I_i\cap I_j=\varnothing$ for all $i\ne j$. Fix distinct $G_1,G_2\in\mathcal G$. Since $G_1\ne G_2$, their $k$th rows differ for some $k$. Each row of a permutation matrix contains exactly one entry equal to one, so $(G_1x)_k=x_i$ and $(G_2x)_k=x_j$ for some $i\ne j$ and every $x\in\mathcal Q$. The $k$th coordinate therefore ranges over $I_i$ in $G_1\mathcal Q$ and over $I_j$ in $G_2\mathcal Q$. Since $I_i\cap I_j=\varnothing$, we have $G_1\mathcal Q\cap G_2\mathcal Q=\varnothing$. Choose nonempty open rectangles $\mathcal X^{(1)}$ and $\mathcal D_0$ with disjoint closures contained in $\mathcal Q$. Since each $G\in\mathcal G$ is one-to-one and maps $\mathcal X$ onto itself, the sets $G\overline{\mathcal X^{(1)}}$ and $G\overline{\mathcal D_0}$, $G\in\mathcal G$, are pairwise disjoint subsets of $\mathcal X$. Fix a nonidentity $G_0\in\mathcal G$ and set $\mathcal D=\mathcal D_0\cup G_0\mathcal D_0$. Then $\mathcal D$ is open and disjoint from $G\mathcal X^{(1)}$ for every $G\in\mathcal G$.

Take $h_\star=0$. For every smooth $g$ with compact support in $\mathcal X^{(1)}$ satisfying the nonnegativity and norm restrictions in Assumption~\ref{ass:minimax_canonical_primitives}(i), define $h_g(x)=\sum_{G\in \mathcal G}g(G^{-1}x)$ for $x\in\mathcal X$. For every $G_1\in\mathcal G$, we have $h_g(G_1x)=\sum_{G\in\mathcal G}g((G_1^{-1}G)^{-1}x)=h_g(x)$, where the last equality follows since $G_1^{-1}G$ runs through $\mathcal G$ exactly once as $G$ runs through $\mathcal G$. Coordinate permutations preserve the Sobolev norm on $\R^{d_x}$. Restriction to $\mathcal X$, the triangle inequality, and the norm restriction in Assumption~\ref{ass:minimax_canonical_primitives}(i) therefore give $\|h_g-h_\star\|_{H^{p_x}(\mathcal X)}\le C|\mathcal G|\|g\|_{H^{p_x}(\R^{d_x})}\le C|\mathcal G|c_{\mathrm{loc}}$. Taking $c_{\mathrm{loc}}>0$ small enough that $C|\mathcal G|c_{\mathrm{loc}}\le R$ gives $\|h_g\|_{H^{p_x}(\mathcal X)}\le R$, hence $h_g\in\mathcal H_0$.
For every $x\in\mathcal X^{(1)}$ and every nonidentity $G\in\mathcal G$, pairwise disjointness of the sets $G\mathcal X^{(1)}$, $G\in\mathcal G$, implies $G^{-1}x\notin\mathcal X^{(1)}$. Since $g$ has compact support in $\mathcal X^{(1)}$, we have $g(G^{-1}x)=0$. Hence only the identity permutation can contribute to the sum defining $h_g$. Thus $h_g(x)=g(x)=h_\star(x)+g(x)$ for every $x\in \mathcal{X}^{(1)}$. For every $x\in\mathcal D$, we have $x\notin G\mathcal X^{(1)}$ for all $G\in \mathcal G$, so $g(G^{-1}x)=0$ and $h_g(x)=0=h_\star(x)$. Since $\|h_\star\|_{H^{p_x}(\mathcal X)}=0<R$, Assumption~\ref{ass:minimax_canonical_primitives}(i) holds.

\paragraph{Verification of Assumption~\ref{ass:minimax_canonical_primitives}(ii).}
Choose $v\in C^\infty(\R^{d_x})$ with compact support in $\mathcal D_0$ and $\int_{\mathcal D_0}|v|\,dx=1$. Fix $\varphi\in\mathcal H_0$ and $\delta>0$. Because $v$ is supported in $\mathcal D_0$ and $\mathcal D_0\cap G_0\mathcal D_0=\varnothing$, we have $v(G_0x)=0$ for every $x\in\mathcal D_0$. By permutation symmetry, $\varphi(G_0x)=\varphi(x)$ for every $x\in\mathcal X$. Changing variables on $G_0\mathcal D_0$ and using $|\det G_0|=1$, we obtain
\[
\begin{aligned}
 \int_{\mathcal D}|\varphi(x)-\delta v(x)|\,dx
 &=\int_{\mathcal D_0}\big\{|\varphi(x)-\delta v(x)|+|\varphi(G_0x)-\delta v(G_0x)|\big\}\,dx\\
 &=\int_{\mathcal D_0}\big\{|\varphi(x)-\delta v(x)|+|\varphi(x)|\big\}\,dx.
\end{aligned}
\]
 The triangle inequality gives $|\varphi-\delta v|+|\varphi|\ge\delta|v|$, so $\int_{\mathcal D}|\varphi-\delta v|\,dx\ge\delta$. Since $h_\star=0$, taking the infimum over $\varphi\in\mathcal H_0$ proves \eqref{eq:gen-geometry} with $c_D=1$ and $\delta_0=1$.

\subsubsection{Single-index model}
Assume $d_x\ge2$, and let $\mathcal I$ be a fixed bounded interval containing $\{\beta'x:x\in\mathcal X,\ \beta\in\R^{d_x},\ \|\beta\|=1\}$. Such an interval exists because $\mathcal X$ is bounded. The null class is $\mathcal H_0=\{h\in\mathcal H:\text{for some }\beta,\widetilde g\text{ with }\|\beta\|=1,\ h(x)=\widetilde g(\beta'x)\text{ for all }x\in\mathcal X\}$, where $\beta\in\R^{d_x}$ and $\widetilde g$ is a real-valued function defined on $\mathcal I$. We verify Assumption~\ref{ass:minimax_canonical_primitives}(i)--(ii) with $d_{\mathrm R}=1$, $p_{\mathrm R}=p_x$, and $r=0$. Write $x^{(1)}=x_1$ and $x^{(2)}=(x_2,\ldots,x_{d_x})$.

\paragraph{Verification of Assumption~\ref{ass:minimax_canonical_primitives}(i).}
Choose an open, axis-aligned rectangle $\mathcal Q$ with $\overline{\mathcal Q}\subset\mathcal X$. Choose a nonempty open interval $\mathcal X^{(1)}\subset\R$ and a nonempty open rectangle $\mathcal X^{(2)}\subset\R^{d_x-1}$ whose Cartesian product has closure contained in $\mathcal Q$. Also choose $c\in\mathcal Q$ and $r_D>0$ so that the open ball $\mathcal D=\{x\in\R^{d_x}:\|x-c\|<4r_D\}$ has closure contained in $\mathcal Q$ and its first-coordinate projection $(c_1-4r_D,c_1+4r_D)$ is disjoint from $\mathcal X^{(1)}$. These choices are possible by taking two disjoint subintervals of the first-coordinate interval of $\mathcal Q$, placing $\mathcal X^{(1)}$ in one and $c_1$ in the other, and choosing $r_D$ sufficiently small. In particular, $\mathcal D$ and $\mathcal X^{(1)}\times\mathcal X^{(2)}$ are disjoint subsets of $\mathcal X$.

Take $h_\star=0$. For every smooth $g$ with compact support in $\mathcal X^{(1)}$ satisfying the nonnegativity and norm restrictions in Assumption~\ref{ass:minimax_canonical_primitives}(i), define $h_g(x)=g(x_1)$ for $x\in\mathcal X$. The function $h_g$ has a single-index representation with $\beta=e_1$, the first coordinate vector, and $\widetilde g(t)=g(t)$ for every $t\in\mathcal I$. Since $p_{\mathrm R}=p_x$, \eqref{eq:coordinate-lift} and the norm restriction in Assumption~\ref{ass:minimax_canonical_primitives}(i) give $\|h_g-h_\star\|_{H^{p_x}(\mathcal X)}\le C\|g\|_{H^{p_{\mathrm R}}(\R)}\le Cc_{\mathrm{loc}}$, with $C$ independent of $g$. Taking $c_{\mathrm{loc}}>0$ small enough that $Cc_{\mathrm{loc}}\le R$ ensures $\|h_g\|_{H^{p_x}(\mathcal X)}\le R$, hence $h_g\in\mathcal H_0$.

For every $x\in\mathcal X^{(1)}\times\mathcal X^{(2)}$, we have $h_g(x)=g(x^{(1)})=h_\star(x)+g(x^{(1)})$. For every $x\in\mathcal D$, we have $x_1\in(c_1-4r_D,c_1+4r_D)$ and hence $x_1\notin\mathcal X^{(1)}$. Since $g$ has compact support in $\mathcal X^{(1)}$, we obtain $h_g(x)=g(x_1)=0=h_\star(x)$. The zero function belongs to $\mathcal H_0$ and satisfies $\|h_\star\|_{H^{p_x}(\mathcal X)}=0<R$, so Assumption~\ref{ass:minimax_canonical_primitives}(i) holds.

\paragraph{Verification of Assumption~\ref{ass:minimax_canonical_primitives}(ii).}
Let $\mathcal D_0=\{x\in\R^{d_x}:\|x-c\|<r_D\}$ be the open ball with center $c$ and radius $r_D$, so $\overline{\mathcal D_0}\subset\mathcal D$. Choose a nonpositive $v\in C^\infty(\R^{d_x})$ with compact support in $\mathcal D_0$ and $\int_{\mathcal D_0}|v(x)|\,dx=1$. Then $v$ has compact support in $\mathcal D$ and satisfies $\int_{\mathcal D}|v(x)|\,dx=1$.

Fix any $\varphi\in\mathcal H_0$ and $\delta>0$, and choose a representation $\varphi(x)=\widetilde g(\beta'x)$ with $\|\beta\|=1$. Since $d_x\ge2$, there is a unit vector $u\in\R^{d_x}$ perpendicular to $\beta$, so $\beta'u=0$. For each $x\in\mathcal D_0$, we pair $x$ with the point $x+3r_Du$, obtained by moving a distance $3r_D$ in the direction $u$. As $x$ ranges over $\mathcal D_0$, the translated points form the ball $\mathcal D_0+3r_Du=\{x+3r_Du:x\in\mathcal D_0\}$.
For every $x\in\mathcal D_0$, the triangle and reverse triangle inequalities give
\[
 2r_D<3r_D-\|x-c\|
 \le\|x+3r_Du-c\|
 \le3r_D+\|x-c\|<4r_D.
\]
Thus $\mathcal D_0+3r_Du$ is contained in $\mathcal D$ and disjoint from $\overline{\mathcal D_0}$. Since $v$ has compact support in $\mathcal D_0$, we have $v(x+3r_Du)=0$ for every $x\in\mathcal D_0$. At the same time, $\beta'(x+3r_Du)=\beta'x+3r_D\beta'u=\beta'x$, so $\varphi(x+3r_Du)=\widetilde g(\beta'(x+3r_Du))=\widetilde g(\beta'x)=\varphi(x)$.

Restricting the integral over $\mathcal D$ to the two disjoint balls $\mathcal D_0$ and $\mathcal D_0+3r_Du$ and changing variables in the integral over the translated ball, we obtain
\begin{align}
 &\int_{\mathcal D}|\varphi(x)-\delta v(x)|\,dx\ge\int_{\mathcal D_0}|\varphi(x)-\delta v(x)|\,dx
       +\int_{\mathcal D_0+3r_Du}|\varphi(x)-\delta v(x)|\,dx\notag \\
 &\quad=\int_{\mathcal D_0}\bigl\{|\varphi(x)-\delta v(x)|
                    +|\varphi(x+3r_Du)|\bigr\}\,dx\notag \\
 &\quad=\int_{\mathcal D_0}\bigl\{|\varphi(x)-\delta v(x)|+|\varphi(x)|\bigr\}\,dx
       \ge\delta\int_{\mathcal D_0}|v(x)|\,dx=\delta,
\label{eq:single-index-separation}
\end{align}
where the last inequality follows from $|\varphi(x)-\delta v(x)|+|\varphi(x)|\ge\delta|v(x)|$. The sets $\mathcal D$ and $\mathcal D_0$ and the function $v$ were fixed before choosing $\varphi$ and its direction $\beta$. Only the translation direction $u$ depends on $\beta$, and such a direction exists for every unit $\beta$. Thus \eqref{eq:single-index-separation} holds for every $\varphi\in\mathcal H_0$. Since $h_\star=0$, taking the infimum over $\varphi\in\mathcal H_0$ proves \eqref{eq:gen-geometry} with $c_D=1$ and $\delta_0=1$, verifying Assumption~\ref{ass:minimax_canonical_primitives}(ii).

\subsubsection{Entropy bounds for the null classes in Table~\ref{tab:null_class_indices}}\label{app:null_class_entropy}
We now verify the entropy bound in Assumption~\ref{ass:sieve_approximation}(ii) for the additive, partially linear, and single-index null classes with the same $p_{\mathrm R}$ and $d_{\mathrm R}$ as in the lower bound.
Suppose that $\mathcal X$ is a product of bounded closed intervals. We may take $\mathcal X=[-1,1]^{d_x}$ since translating and rescaling each coordinate preserves the three restrictions and changes the Sobolev norm by at most a fixed factor.
By the definition of the Sobolev norm on $\mathcal X$, we can extend each $\varphi\in\mathcal H_0$ to $\R^{d_x}$ so that $\|\varphi\|_{H^{p_x}(\R^{d_x})}\le C$.

\paragraph{Additivity and partial linearity.}
Under additivity, $\varphi(x)=\alpha+\sum_{k=1}^L g_k(x_{I_k})$ for $x\in\mathcal X$, where the sets $I_k$ may overlap and $d_{\mathrm R}=\max_{1\le k\le L}|I_k|$.
For any $x,z\in\mathcal X$, we have
\begin{equation}\label{eq:additive-decomposition}
 \varphi(x)=\sum_{S\subseteq\{1,\ldots,d_x\}}\sum_{T\subseteq S}(-1)^{|S|-|T|}\varphi(x_T,z_{T^c})
 =\sum_{|S|\le d_{\mathrm R}}\sum_{T\subseteq S}(-1)^{|S|-|T|}\varphi(x_T,z_{T^c}),
\end{equation}
where the first equality follows by interchanging the two sums and noting that $\sum_{S\supseteq T}(-1)^{|S|-|T|}=\mathds{1}\{|T|=d_x\}$ by the binomial theorem.
To show the second equality, fix $S$ with $|S|>d_{\mathrm R}$. For each $g_k$, there exists $i\in S\setminus I_k$ since $|I_k|\le d_{\mathrm R}$. As in the proof of \eqref{eq:additive-coordinate-cancellation}, pairing each $T\subseteq S$ not containing $i$ with $T\cup\{i\}$ eliminates the contribution of $g_k$. Since $\alpha$ also cancels, we have $\sum_{T\subseteq S}(-1)^{|S|-|T|}\varphi(x_T,z_{T^c})=0$.

To bound the Sobolev norms of the functions of $x_T$ in terms of $\|\varphi\|_{H^{p_x}(\mathcal X)}$, we average the decomposition of $\varphi(x)$ in \eqref{eq:additive-decomposition} over $z$ uniformly on $\mathcal X$. For each $x\in\mathcal X$, we obtain
\begin{equation}\label{eq:additive-average}
 \varphi(x)=\sum_{|S|\le d_{\mathrm R}}\sum_{T\subseteq S}(-1)^{|S|-|T|}2^{-|T^c|}
 \int_{[-1,1]^{|T^c|}}\varphi(x_T,z_{T^c})\,dz_{T^c},
\end{equation}
where integrating first over $z_T$ gives the factor $2^{-d_x}2^{|T|}=2^{-|T^c|}$ since $\varphi(x_T,z_{T^c})$ does not depend on $z_T$.

For each nonempty index set $T$ with $|T|\le d_{\mathrm R}$, put the coordinates in $T$ first. For any $\varphi\in H^{p_x}(\R^{d_x})$ and $w\in L^2(\R^{|T^c|})$, we have
\begin{equation}\label{eq:sobolev-average}
\begin{aligned}
 &\left\|\int \varphi(\cdot,z)w(z)\,dz\right\|_{H^{p_x}(\R^{|T|})}^2
 =\int (1+\|\xi\|^2)^{p_x}\left|\int\widehat{\varphi}(\xi,\eta)\widehat w(-\eta)\,d\eta\right|^2\,d\xi\\
 &\quad\le\|w\|_{L^2(\R^{|T^c|})}^2
 \iint (1+\|\xi\|^2)^{p_x}|\widehat{\varphi}(\xi,\eta)|^2\,d\eta\,d\xi
 \le\|w\|_{L^2(\R^{|T^c|})}^2\|\varphi\|_{H^{p_x}(\R^{d_x})}^2,
\end{aligned}
\end{equation}
where the equality follows from Plancherel's identity in $z$ and the first inequality follows from the Cauchy--Schwarz inequality in $\eta$ and $\|\widehat w\|_{L^2(\R^{|T^c|})}=\|w\|_{L^2(\R^{|T^c|})}$.
Taking $w$ to be the uniform density on $[-1,1]^{|T^c|}$ gives $\|w\|_{L^2(\R^{|T^c|})}=2^{-|T^c|/2}$. Thus, by \eqref{eq:sobolev-average} and $\|\varphi\|_{H^{p_x}(\R^{d_x})}\le C$, the average $\int\varphi(\cdot,z_{T^c})w(z_{T^c})\,dz_{T^c}$ belongs to a fixed ball in $H^{p_x}([-1,1]^{|T|})$.
For $T=\varnothing$, the average is a constant bounded in absolute value by $\|\varphi\|_\infty\le C$.

Fix $0<\epsilon\le1$. For each nonempty index set $T$ with $|T|\le d_{\mathrm R}$, we have $p_x>d_x/2\ge |T|/2$. Thus, by \citet[Corollary~2(2) and Section~3.3.2]{nicklPotscher2007BracketingMetricEntropy}, we can cover the fixed ball in $H^{p_x}([-1,1]^{|T|})$ by at most $\exp(C\epsilon^{-|T|/p_x})$ brackets of width $3^{-d_x}\epsilon$. For $T=\varnothing$, at most $C/\epsilon$ intervals of the same width suffice.
For any $\varphi\in\mathcal H_0$, choose from each cover a bracket $[\ell_T,u_T]$ such that
\[
 \ell_T(x_T)\le 2^{-|T^c|}\int_{[-1,1]^{|T^c|}}\varphi(x_T,z_{T^c})\,dz_{T^c}\le u_T(x_T).
\]
For each pair $(S,T)$ in \eqref{eq:additive-average}, we use $[\ell_T,u_T]$ if $|S|-|T|$ is even and $[-u_T,-\ell_T]$ otherwise. Summing the lower and upper endpoints separately gives a bracket for $\varphi$ of width at most $3^{-d_x}\epsilon\sum_{|S|\le d_{\mathrm R}}2^{|S|}\le\epsilon$, since $\sum_{S\subseteq\{1,\ldots,d_x\}}2^{|S|}=3^{d_x}$.
Once we choose one bracket $[\ell_T,u_T]$ for each $T$ in \eqref{eq:additive-average}, the bracket for $\varphi$ is determined. Thus, we can cover $\mathcal H_0$ by at most $(C/\epsilon)\prod_{1\le |T|\le d_{\mathrm R}}\exp(C\epsilon^{-|T|/p_x})$ brackets. Taking logarithms, we obtain
\[
 \log N_{[]}(\epsilon,\mathcal H_0,\|\cdot\|_\infty)
 \le C\log(e/\epsilon)+C\sum_{1\le |T|\le d_{\mathrm R}}\epsilon^{-|T|/p_x}
 \le C\epsilon^{-d_{\mathrm R}/p_x},\qquad 0<\epsilon\le1,
\]
where $C\log(e/\epsilon)$ accounts for $T=\varnothing$.
Thus, for additivity, the entropy bound in Assumption~\ref{ass:sieve_approximation}(ii) holds with $p_{\mathrm R}=p_x$ and $d_{\mathrm R}=\max_{1\le k\le L}|I_k|$. The partially linear class is contained in the additive class with $x^{(1)}$ as one block and each coordinate of $x^{(2)}$ as a separate block. Hence, for partial linearity, the entropy bound holds with $p_{\mathrm R}=p_x$ and $d_{\mathrm R}=\dim(x^{(1)})$.

\paragraph{Single-index model.}
Fix $\varphi\in\mathcal H_0$ and write $\varphi(x)=\widetilde g(\beta'x)$ for $x\in\mathcal X$, where $\|\beta\|=1$. Choose a vertex $x_\beta$ of $\mathcal X$ with $\beta'x_\beta=\|\beta\|_1$. Then $\varphi(x)=f(\beta'x/\|\beta\|_1)$, where $f(t)=\varphi(tx_\beta)=\widetilde g(t\|\beta\|_1)$ for $-1\le t\le1$.
Fix $0<\gamma<\min\{1,p_x-d_x/2\}$. By Sobolev embedding and $\|x_\beta\|=\sqrt{d_x}$, we have $\|f\|_\infty\le C$ and $|f(t)-f(\widetilde t)|\le C|t-\widetilde t|^\gamma$ uniformly over $\varphi$ and $\beta$.
Fix $0<\epsilon\le1$ and a $c\epsilon^{1/\gamma}$-cover of the unit sphere with log cardinality at most $C\log(e/\epsilon)$. For each $\beta$, choose $u$ in the cover with $\|\beta-u\|\le c\epsilon^{1/\gamma}$. Then
\[
 \sup_{x\in\mathcal X}\left|f\left(\frac{\beta'x}{\|\beta\|_1}\right)-f\left(\frac{u'x}{\|u\|_1}\right)\right|
 \le C\left\|\frac{\beta}{\|\beta\|_1}-\frac{u}{\|u\|_1}\right\|_1^\gamma
 \le C\|\beta-u\|^\gamma\le\epsilon/4,
\]
where the first inequality follows from the H\"older continuity of $f$, the second from $\|\beta\|_1,\|u\|_1\ge1$, and the last holds for $c$ sufficiently small.
An $\epsilon/4$-approximation of $f$ under the sup norm on $[-1,1]$, evaluated at $u'x/\|u\|_1$, thus approximates $\varphi(x)$ uniformly to within $\epsilon/2$. Adding and subtracting $\epsilon/2$ gives a bracket of width $\epsilon$ for $\varphi$.
Since the cover has log cardinality at most $C\log(e/\epsilon)\le C\epsilon^{-1/p_x}$, it suffices to construct an $\epsilon/4$-cover of the functions $f$ under the sup norm with log cardinality at most $C\epsilon^{-1/p_x}$.

We approximate $f$ separately on $[-1,0]$ and $[0,1]$. For each $\sigma\in\{-1,1\}$, we can approximate $f(\sigma)$ to within $\epsilon/8$ using at most $C/\epsilon$ grid points since $\|f\|_\infty\le C$. It remains to approximate $f(t)-f(\sigma)$ to within $\epsilon/8$ for $0\le\sigma t<1$.
For $\delta=2^{-j}$, $j=0,1,\ldots$, consider the interval $\{t\in[-1,1]:\delta/2\le |t-\sigma|\le\delta\}$. On this interval, the H\"older continuity of $f$ gives $|f(t)-f(\sigma)|\le C\delta^\gamma$. We show below that the same bound holds in the $H^{p_x}$ norm after rescaling the interval to $[1/2,1]$, i.e.,
\begin{equation}\label{eq:single-index-local}
 \left\|s\mapsto f\bigl(\sigma(1-\delta s)\bigr)-f(\sigma)\right\|_{H^{p_x}([1/2,1])}\le C\delta^\gamma.
\end{equation}
If $\delta^\gamma\le c\epsilon$, we approximate $f(t)-f(\sigma)$ by zero since $C\delta^\gamma\le\epsilon/8$ for $c$ sufficiently small.
If $\delta^\gamma>c\epsilon$, \eqref{eq:single-index-local} implies that the functions $s\mapsto f(\sigma(1-\delta s))-f(\sigma)$ belong to a ball of radius $C\delta^\gamma$ in $H^{p_x}([1/2,1])$. Rescaling the one-dimensional Sobolev entropy bound gives an $\epsilon/8$-cover of these functions under the sup norm with log cardinality at most $C(\delta^\gamma/\epsilon)^{1/p_x}$.
For each $\sigma$, we add the same approximation of $f(\sigma)$ on all intervals, giving a uniform error of at most $\epsilon/4$. At shared endpoints we use the approximation from the interval on the left. Combining the covers over $j$ and $\sigma$, we obtain an $\epsilon/4$-cover of the functions $f$ with log cardinality at most
\[
 C\log(e/\epsilon)+C\sum_{j:\,2^{-j\gamma}>c\epsilon}(2^{-j\gamma}/\epsilon)^{1/p_x}
 \le C\log(e/\epsilon)+C\epsilon^{-1/p_x}\sum_{j\ge0}2^{-j\gamma/p_x}
 \le C\epsilon^{-1/p_x}.
\]

It remains to prove \eqref{eq:single-index-local}. Consider $\sigma=1$. Since $\varphi(x)=f(t)$ whenever $x\in\mathcal X$ and $\beta'x=t\|\beta\|_1$, we can recover $f(1-\delta s)$ by averaging $\varphi$ around $(1-\delta s)x_\beta$ in directions orthogonal to $\beta$.
For $1/2\le s\le1$, we can use the same radius $\delta/2$ since $(1-\delta s)x_\beta$ is at distance $\delta s\ge\delta/2$ from the boundary of $\mathcal X$.
Let the columns of $E$ form an orthonormal basis of $\beta^\perp$. For $\|z\|\le1/2$, we have $\|(1-\delta s)x_\beta+\delta Ez\|_\infty\le1-\delta s+\delta/2\le1$ and $\beta'Ez=0$. Thus, $\varphi((1-\delta s)x_\beta+\delta Ez)=f(1-\delta s)$.
Take a fixed probability density $w\in L^2(\R^{d_x-1})$ supported on $\{\|z\|\le1/2\}$. To apply \eqref{eq:sobolev-average} on $\R^{d_x}$, choose a fixed smooth compactly supported function $\chi$ equal to one on the ball of radius $\sqrt{d_x}+1$ centered at the origin.
Since $\|Ez-sx_\beta\|\le\sqrt{d_x}+1$ on the support of $w$, we have
\[
 f(1-\delta s)-f(1)=\int G(Ez-sx_\beta)w(z)\,dz,
 \quad\text{where } G(\widetilde x)=\chi(\widetilde x)\{\varphi(x_\beta+\delta\widetilde x)-\varphi(x_\beta)\}.
\]
Applying \eqref{eq:sobolev-average} with $T=\{1\}$ to $(s,z)\mapsto G(Ez-sx_\beta)$ and using the change of variables $\widetilde x=Ez-sx_\beta$, we obtain
$\|s\mapsto f(1-\delta s)-f(1)\|_{H^{p_x}([1/2,1])}\le C\|G\|_{H^{p_x}(\R^{d_x})}$. The constant is uniform in $\beta$ since $(-x_\beta,E)$ has bounded norm and $|\det(-x_\beta,E)|=|\beta'x_\beta|=\|\beta\|_1\ge1$.
Thus, to prove \eqref{eq:single-index-local} for $\sigma=1$, it suffices to show that $\|G\|_{H^{p_x}(\R^{d_x})}\le C\delta^\gamma$.

Write $\varphi=\varphi_{\mathrm H}+\varphi_{\mathrm L}$, where $\widehat{\varphi}_{\mathrm H}(\xi)=\widehat{\varphi}(\xi)\mathds{1}\{\delta\|\xi\|>1\}$.
For $\varphi_{\mathrm H}$, a change of variables gives
\[
 \|\varphi_{\mathrm H}(x_\beta+\delta\,\cdot)\|_{H^{p_x}(\R^{d_x})}^2
 =\delta^{-d_x}\int_{\delta\|\xi\|>1}(1+\delta^2\|\xi\|^2)^{p_x}|\widehat{\varphi}(\xi)|^2\,d\xi
 \le C\delta^{2p_x-d_x},
\]
where we use $1+\delta^2\|\xi\|^2\le2\delta^2\|\xi\|^2$ on $\{\delta\|\xi\|>1\}$ and $\|\varphi\|_{H^{p_x}(\R^{d_x})}\le C$.
By Sobolev embedding, $|\varphi_{\mathrm H}(x_\beta)|\le C\|\varphi_{\mathrm H}(x_\beta+\delta\,\cdot)\|_{H^{p_x}(\R^{d_x})}\le C\delta^{p_x-d_x/2}$. Since multiplication by $\chi$ is bounded on $H^{p_x}(\R^{d_x})$, we have
$\|\chi(\cdot)\{\varphi_{\mathrm H}(x_\beta+\delta\,\cdot)-\varphi_{\mathrm H}(x_\beta)\}\|_{H^{p_x}(\R^{d_x})}\le C\delta^{p_x-d_x/2}$.
For $\varphi_{\mathrm L}$, Fourier inversion and the triangle inequality give
\[
 \|\chi(\cdot)\{\varphi_{\mathrm L}(x_\beta+\delta\,\cdot)-\varphi_{\mathrm L}(x_\beta)\}\|_{H^{p_x}(\R^{d_x})}
 \le C\int_{\delta\|\xi\|\le1}
 \|\chi(\widetilde x)(e^{i\delta\widetilde x'\xi}-1)\|_{H^{p_x}(\R^{d_x})}|\widehat\varphi(\xi)|\,d\xi.
\]
For $\delta\|\xi\|\le1$, the function $\widetilde x\mapsto\chi(\widetilde x)(e^{i\delta\widetilde x'\xi}-1)$ and all its derivatives up to order $\lceil p_x\rceil$ are bounded by $C\delta\|\xi\|$ since $\chi$ has compact support and $|e^{i\delta\widetilde x'\xi}-1|\le\delta\|\widetilde x\|\|\xi\|$.
Hence its $H^{p_x}(\R^{d_x})$ norm is at most $C\delta\|\xi\|\le C(\delta\|\xi\|)^\gamma$. By the Cauchy--Schwarz inequality, we obtain
\begin{align*}
 &\|\chi(\cdot)\{\varphi_{\mathrm L}(x_\beta+\delta\,\cdot)-\varphi_{\mathrm L}(x_\beta)\}\|_{H^{p_x}(\R^{d_x})}
 \le C\delta^\gamma\int_{\delta\|\xi\|\le1}\|\xi\|^\gamma|\widehat{\varphi}(\xi)|\,d\xi\\
 &\quad\le C\delta^\gamma\|\varphi\|_{H^{p_x}(\R^{d_x})}
 \left(\int\frac{\|\xi\|^{2\gamma}}{(1+\|\xi\|^2)^{p_x}}\,d\xi\right)^{1/2}\le C\delta^\gamma,
\end{align*}
where the integral is finite since $p_x-\gamma>d_x/2$.
Combining the bounds for $\varphi_{\mathrm H}$ and $\varphi_{\mathrm L}$ gives $\|G\|_{H^{p_x}(\R^{d_x})}\le C(\delta^{p_x-d_x/2}+\delta^\gamma)\le C\delta^\gamma$. This proves \eqref{eq:single-index-local} for $\sigma=1$. Replacing $x_\beta$ by $-x_\beta$ gives the same bound for $s\mapsto f(-1+\delta s)-f(-1)$, proving \eqref{eq:single-index-local} for $\sigma=-1$.
Thus, the entropy bound in Assumption~\ref{ass:sieve_approximation}(ii) holds for the single-index null class with $p_{\mathrm R}=p_x$ and $d_{\mathrm R}=1$.

\subsection{Distributions with matching moments}
\begin{lemma}[Distributions with matching moments]\label{lem:priors}
For every integer $L\ge1$, there are finitely supported probability measures $\mu_{0,L},\mu_{1,L}$ on $[-1,1]$ satisfying $\int_{-1}^{1}t^k\,d\mu_{0,L}(t)=\int_{-1}^{1}t^k\,d\mu_{1,L}(t)$ for $k=0,\ldots,L$.
The measure $\mu_{0,L}$ is supported on $[0,1]$, and $\mu_{1,L}$ is supported on $[0,1]\cup\{-\Delta_L\}$, where $\Delta_L=1/(4L^2)$. Moreover, $\mu_{1,L}\{-\Delta_L\}\ge2/(1+\cosh1)>1/2$.
\end{lemma}
\begin{proof}
We form the two probability measures from the positive and negative interpolation weights. For $j=0,\ldots,L$, set $t_j=\{1-\cos(j\pi/L)\}/2\in[0,1]$ and $w_j=\prod_{r=0,\,r\ne j}^L(-\Delta_L-t_r)/(t_j-t_r)$. Lagrange interpolation gives $P(-\Delta_L)=\sum_{j=0}^Lw_jP(t_j)$ for every polynomial $P$ of degree at most $L$.

Since $t_0<\cdots<t_L$ and $-\Delta_L<0$, all $L$ numerator factors in $w_j$ are negative, while exactly $L-j$ denominator factors are negative. Thus $w_j>0$ for even $j$ and $w_j<0$ for odd $j$. Moving the terms with negative weights gives $\sum_{j\text{ even}}w_jP(t_j)=P(-\Delta_L)+\sum_{j\text{ odd}}|w_j|P(t_j)$.
Taking $P\equiv1$ gives the common total weight $M_L:=\sum_{j\text{ even}}w_j=1+\sum_{j\text{ odd}}|w_j|$. Let $\delta_t$ denote the unit point mass at $t$. Dividing by $M_L$ defines the probability measures $\mu_{0,L}=M_L^{-1}\sum_{j\text{ even}}w_j\delta_{t_j}$ and $\mu_{1,L}=M_L^{-1}(\delta_{-\Delta_L}+\sum_{j\text{ odd}}|w_j|\delta_{t_j})$. Applying the interpolation identity to $P(t)=t^k$ and dividing by $M_L$ gives $\int_{-1}^{1}t^k\,d\mu_{0,L}(t)=\int_{-1}^{1}t^k\,d\mu_{1,L}(t)$ for $k=0,\ldots,L$.

Since $\sum_{j=0}^L|w_j|=M_L+(M_L-1)$, the mass at $-\Delta_L$ is $\mu_{1,L}\{-\Delta_L\}=M_L^{-1}=2/(1+\sum_{j=0}^L|w_j|)$. The degree-$L$ Chebyshev polynomial $P_L^{\mathrm{Cheb}}$ satisfies $P_L^{\mathrm{Cheb}}(\cos u)=\cos(Lu)$ and $P_L^{\mathrm{Cheb}}(\cosh u)=\cosh(Lu)$. Taking $u=j\pi/L$ gives $P_L^{\mathrm{Cheb}}(1-2t_j)=\cos(j\pi)=(-1)^j$, so that $w_jP_L^{\mathrm{Cheb}}(1-2t_j)=|w_j|$. Moreover, $P_L^{\mathrm{Cheb}}$ is increasing on $[1,\infty)$. Since $1+2\Delta_L=1+1/(2L^2)\le\cosh(1/L)$, interpolation with $P(t)=P_L^{\mathrm{Cheb}}(1-2t)$ gives
\[
 \sum_{j=0}^L|w_j|
 =\sum_{j=0}^Lw_jP_L^{\mathrm{Cheb}}(1-2t_j)
 =P_L^{\mathrm{Cheb}}(1+2\Delta_L)
 \le P_L^{\mathrm{Cheb}}\{\cosh(1/L)\}=\cosh1.
\]
Therefore $\mu_{1,L}\{-\Delta_L\}\ge2/(1+\cosh1)>1/2$.
\end{proof}

\begin{lemma}[Symmetric distributions with matching moments]\label{lem:symmetric-priors}
For every sufficiently large even integer $L$, there are symmetric, finitely supported probability measures $\nu_0,\nu_1$ on $[-1,1]$ such that
\begin{equation}\label{eq:threshold-priors}
 \int t^l\,d\nu_0(t)=\int t^l\,d\nu_1(t),\quad l=0,\ldots,L,\qquad
 \int |t|\,d\nu_1(t)\ge\tfrac12,\qquad
 \int |t|\,d(\nu_0-\nu_1)(t)\asymp L^{-1}.
\end{equation}
\end{lemma}
\begin{proof}
Lemma~1 and Section~3.1 of \citet{cai2011Testing} give two symmetric probability measures $\nu_0,\nu_1$ on $[-1,1]$ such that $\int t^l\,d\nu_0(t)=\int t^l\,d\nu_1(t)$ for $l=0,\ldots,L$ and $\int |t|\,d(\nu_0-\nu_1)(t)\asymp L^{-1}$.
Section~7 of \citet{cai2011Testing} constructs these measures with finite support.

To ensure that the absolute first moment is at least $1/2$, replace each original measure $\nu$ by $\tfrac12\nu+\tfrac14\delta_{-1}+\tfrac14\delta_1$. This mixture retains half of the original probability mass and adds probability $1/4$ at each endpoint $-1$ and $1$. Here $\delta_t$ assigns probability one to $t$. Since $|-1|=|1|=1$, the absolute first moment of the mixture is $\tfrac12\int|t|\,d\nu(t)+\tfrac12\ge\tfrac12$. Since we add the same masses at $-1$ and $1$ to both measures, the difference between the $l$th moments of the two mixtures is $\tfrac12\int t^l\,d(\nu_0-\nu_1)(t)=0$ for $l=0,\ldots,L$. Similarly, the difference between their absolute first moments is $\tfrac12\int |t|\,d(\nu_0-\nu_1)(t)\asymp L^{-1}$. The mixtures remain symmetric and finitely supported. We continue to write $\nu_0,\nu_1$ for the resulting mixtures, which satisfy \eqref{eq:threshold-priors}.
\end{proof}

\subsection{Three lower bounds}\label{app:three_lower_bounds}
The following lemmas establish the composite null, classical $L^2$ separation, and quantile threshold terms in \eqref{eq:intro_lower_rate}. Combining them gives the lower bound in Theorem~\ref{thm:minimax_canonical_lower_sum}. In all three lemmas, $\mathcal P$ denotes the same class of laws as in Theorem~\ref{thm:minimax_canonical_lower_sum}.

\begin{lemma}[Composite null lower bound]\label{lem:general-boundary}
Suppose $p_{\mathrm R}<\infty$. Then there exists a constant $c>0$ such that
\[
 \inf_{\mathtt T_n\in[0,1]}\left\{
 \sup_{\mathbb P\in\mathcal P_0}\mathbb E_{\mathbb P^{\otimes n}}\mathtt T_n
 +\sup_{\mathbb P\in\mathcal P_1(c\delta_n^{\mathrm B})}
 \mathbb E_{\mathbb P^{\otimes n}}(1-\mathtt T_n)\right\}\to 1,
\]
where
\[
 \delta_n^{\mathrm B}
 =\left(\frac n{\log n}\right)^{-\frac{\max\{p_{\mathrm R}/d_{\mathrm R},p_w/d_w\}}
 {2\max\{p_{\mathrm R}/d_{\mathrm R},p_w/d_w\}+1}}
 (\log n)^{-2}.
\]

\end{lemma}

\begin{lemma}[Classical $L^2$ separation lower bound]\label{lem:general-dense}
For every $\gamma\in(0,1)$, there exists a constant $c_\gamma>0$ such that
\begin{equation}\label{eq:general-dense-risk}
 \liminf_{n\to\infty}\inf_{\mathtt T_n\in[0,1]}
 \left\{
 \sup_{\mathbb P\in\mathcal P_0}\mathbb E_{\mathbb P^{\otimes n}}\mathtt T_n
 +\sup_{\mathbb P\in\mathcal P_1(c_\gamma n^{-2p_w/(4p_w+d_w)})}
 \mathbb E_{\mathbb P^{\otimes n}}(1-\mathtt T_n)
 \right\}>\gamma.
\end{equation}
\end{lemma}

\begin{lemma}[Quantile threshold lower bound]\label{lem:threshold-lower}
Suppose $p_{\mathrm R}<\infty$. Then there exists a constant $c>0$ such that
\[
 \inf_{\mathtt T_n\in[0,1]}\left\{
 \sup_{\mathbb P\in\mathcal P_0}\mathbb E_{\mathbb P^{\otimes n}}\mathtt T_n
 +\sup_{\mathbb P\in\mathcal P_1\left(c(n/\log n)^{-p_{\mathrm R}/(p_{\mathrm R}+d_{\mathrm R})}(\log n)^{-1}\right)}
 \mathbb E_{\mathbb P^{\otimes n}}(1-\mathtt T_n)\right\}\to1.
\]
\end{lemma}

In proving Lemmas~\ref{lem:general-boundary}--\ref{lem:threshold-lower}, we may initially take the density bound $\bar f$ and the radius of the $H^{p_w}(\mathcal W)$ ball to be sufficiently large.
To see why, suppose that $f_{Y\mid X,W,\mathbb P}$ and $\sup_{\varphi\in\mathcal H_0}\|m_{\mathbb P}(\cdot;\varphi)\|_{H^{p_w}(\mathcal W)}$ are bounded by a common constant $C\ge1$ over the laws constructed below.
By Sobolev embedding, we can take $B>\sup_{h\in\mathcal H}\|h\|_\infty$.
For $0<\lambda<1$, we keep $(X,W)$ unchanged and replace $Y$ with probability $1-\lambda$ by an independent draw from a density bounded by $\lambda$ whose CDF equals $\tau$ on $[-B,B]$.
For example, we can distribute masses $\tau$ and $1-\tau$ uniformly over $[-B-1/\lambda,-B]$ and $[B,B+1/\lambda]$, respectively.
Under the resulting law $\mathbb P_\lambda$, we have $m_{\mathbb P_\lambda}(W;\varphi)=\lambda m_{\mathbb P}(W;\varphi)$ for every $\varphi\in\mathcal H$ since $|\varphi(X)|<B$.
Thus, $\mathcal I(\mathbb P_\lambda)=\mathcal I(\mathbb P)$ and the distance in \eqref{eq:conditional_moment_distance} is multiplied by $\lambda$.
Moreover, $f_{Y\mid X,W,\mathbb P_\lambda}\le\lambda(C+1)$ and $\sup_{\varphi\in\mathcal H_0}\|m_{\mathbb P_\lambda}(\cdot;\varphi)\|_{H^{p_w}(\mathcal W)}\le\lambda C$.
We can therefore choose a fixed $\lambda>0$ small enough to meet both bounds prescribed in Theorem~\ref{thm:minimax_canonical_lower_sum}.

Apply the replacement independently to each observation. For any $[0,1]$-valued test $\mathtt T_n$, define $\mathtt T_n^*$ by averaging $\mathtt T_n$ over the replacements conditional on the original sample.
Since the replacement rule does not depend on $\mathbb P$, the same test $\mathtt T_n^*$ satisfies $\mathbb E_{\mathbb P^{\otimes n}}\mathtt T_n^*=\mathbb E_{\mathbb P_\lambda^{\otimes n}}\mathtt T_n$ for every $\mathbb P$.
Hence, a lower bound on the sum of the two worst-case errors at separation $\delta$ for the original laws holds at separation $\lambda\delta$ for the resulting laws.
In the proofs of Lemmas~\ref{lem:general-boundary}--\ref{lem:threshold-lower}, we choose $c$ and $c_\gamma$ for the original laws. The corresponding separation constants for the prescribed bounds are $\lambda c$ and $\lambda c_\gamma$.

\subsection{Data-generating processes for the lower bounds}
The proofs of Lemmas~\ref{lem:general-boundary} and~\ref{lem:general-dense} use the following family of observation laws. For each $h\in\mathcal H$ and each admissible number of cells $J_{\mathrm{lb}}$, we construct a law $\mathbb P$ admitting $h$ as a structural solution. We first specify the distribution of $(X,W)$ and the conditional law of $Y$ given $(X,W)$. We then verify the NPQIV restriction, establish uniform density and moment smoothness bounds over $h\in\mathcal H$, and prove the separation bound \eqref{eq:gen-full-separation}. The structural functions and parameter values are chosen separately in the two proofs.

\subsubsection{Construction of smooth bump functions}
\label{sec:explicit-profiles}
We construct the smooth bumps used to define the null and alternative structural functions and the corresponding observation laws. 

\paragraph{The construction region.}
For $p_{\mathrm R}<\infty$, use the rectangles in Assumption~\ref{ass:minimax_canonical_primitives}(i). For $p_{\mathrm R}=\infty$, choose a nonempty open rectangle $\mathcal X^{(1)}\subseteq\mathcal X\setminus\mathcal D$, whose existence is guaranteed by Assumption~\ref{ass:minimax_canonical_primitives}. When $d_{\mathrm R}=d_x$, write $x^{(1)}=x$. Coordinate blocks and rectangle factors of dimension zero are omitted, and their volume is taken to be one.

Shrink each chosen rectangle by keeping its center fixed and halving every side length, and retain the same notation for the smaller rectangles. Their product has compact closure in the interior of $\mathcal X$. For Lemma~\ref{lem:general-boundary}, every smooth $g$ with compact support in the smaller $\mathcal X^{(1)}$ and satisfying the nonnegativity and norm restrictions in Assumption~\ref{ass:minimax_canonical_primitives}(i) remains admissible. We keep $h_\star$, $\mathcal D$, and $v$ fixed, so \eqref{eq:gen-geometry} remains valid. We set $v(x)=0$ for $x\in\mathcal X\setminus\mathcal D$.

We construct the structural bumps in the first $m$ coordinates of $x$. For $x=(x_1,\ldots,x_{d_x})$, write $x_{1:m}=(x_1,\ldots,x_m)$. Let $\mathcal R\subset\R^m$ be the open rectangle in these coordinates and $\mathcal R_0\subset\R^{d_x-m}$ the open rectangle in the remaining coordinates. For Lemma~\ref{lem:general-boundary}, take $m=d_{\mathrm R}$, $\mathcal R=\mathcal X^{(1)}$, and $\mathcal R_0=\mathcal X^{(2)}$. For Lemma~\ref{lem:general-dense}, take $m=d_x$ and $\mathcal R=\mathcal X^{(1)}\times\mathcal X^{(2)}$, and omit $\mathcal R_0$.
In both constructions, $\mathcal R\times\mathcal R_0=\mathcal X^{(1)}\times\mathcal X^{(2)}$. The structural bumps are defined on $\R^m$ and evaluated at $x_{1:m}$ when used as functions of $x$.

\paragraph{A fixed smooth bump function.}
We begin with the smooth bump
\[
 \beta(t)=\begin{cases}
 \exp\{16-[(t-1/4)(3/4-t)]^{-1}\},&1/4<t<3/4,\\
 0,&\text{otherwise}.
 \end{cases}
\]
The function $\beta$ is nonnegative, symmetric about $1/2$, and has maximum one. Its derivatives on $(1/4,3/4)$ are the exponential factor times rational functions with poles only at the endpoints. Exponential decay makes $\beta$ and all its derivatives on $(1/4,3/4)$ tend to zero at both endpoints. Thus defining $\beta(t)=0$ outside $(1/4,3/4)$ gives a smooth function on $\R$ supported in $[1/4,3/4]$. Put $\beta_m(t)=\prod_{k=1}^m\beta(t_k)$ for $t=(t_1,\ldots,t_m)\in\R^m$ and $\mu_m=\int_{\R^m}\beta_m(t)\,dt>0$.

\begin{figure}[!htbp]
\centering
\includegraphics[width=0.75\textwidth]{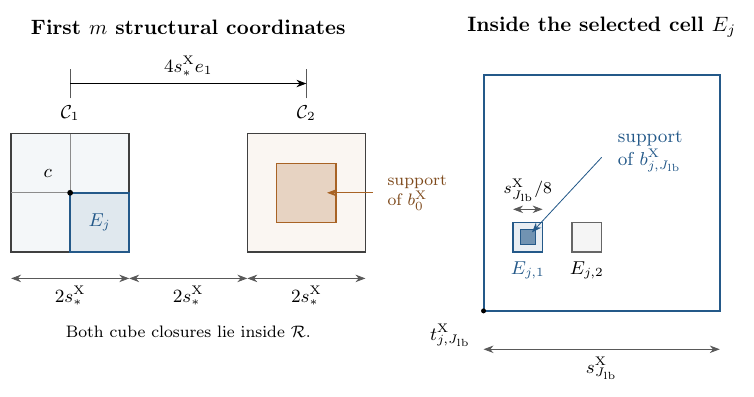}
\caption{For $m=2$, both panels show the first two structural coordinates; the common factor $\mathcal R_0$ is omitted. The cells $E_j$ partition $\mathcal C_1$ up to their boundaries (four are shown), and the support of $b_0^{\mathrm X}$ is shown in orange within $\mathcal C_2$. The right panel shows $E_{j,1}$ and $E_{j,2}$ within the cell $E_j$ highlighted in blue on the left. Both subregions have side $s_{J_{\mathrm{lb}}}^{\mathrm X}/8$ in the displayed coordinates. The support of $b_{j,J_{\mathrm{lb}}}^{\mathrm X}$ lies strictly inside the first displayed subcube; the equal volumes of $E_{j,1}$ and $E_{j,2}$ make $\mathds{1}_{E_{j,1}}-\mathds{1}_{E_{j,2}}$ integrate to zero in \eqref{eq:gen-design}.}
\label{fig:minimax-local-bumps}
\end{figure}

\paragraph{Local bumps and a fixed auxiliary function.}
We use the superscript $\mathrm X$ for structural bumps and $\mathrm W$ for instrument bumps.
Let $c$ be the center of $\mathcal R$ and $s_*^{\mathrm X}$ one sixteenth of its shortest side length. With $e_1=(1,0,\ldots,0)'\in\R^m$, define the regions $\mathcal C_1=\bigl(c+(-s_*^{\mathrm X},s_*^{\mathrm X})^m\bigr)\times\mathcal R_0$ and $\mathcal C_2=\bigl(c+4s_*^{\mathrm X}e_1+(-s_*^{\mathrm X},s_*^{\mathrm X})^m\bigr)\times\mathcal R_0$. The projections of $\mathcal C_1$ and $\mathcal C_2$ onto the first $m$ coordinates are cubes with disjoint closures inside $\mathcal R$, since every face of $\mathcal R$ is at least $8s_*^{\mathrm X}$ from $c$. Figure~\ref{fig:minimax-local-bumps} shows the construction in the first $m$ coordinates.

For each integer $\ell\ge1$, set $J_{\mathrm{lb}}=2^{md_w\ell}$, the common number of structural and instrument cells. Since $J_{\mathrm{lb}}^{1/m}=2^{d_w\ell}$ and $J_{\mathrm{lb}}^{1/d_w}=2^{m\ell}$ are both integers, we can use the same $J_{\mathrm{lb}}$ in dimensions $m$ and $d_w$. We partition $c+(-s_*^{\mathrm X},s_*^{\mathrm X})^m$ into $J_{\mathrm{lb}}$ cubes of side length $s_{J_{\mathrm{lb}}}^{\mathrm X}=2s_*^{\mathrm X}J_{\mathrm{lb}}^{-1/m}$. Let $t_{j,J_{\mathrm{lb}}}^{\mathrm X}$, $j=1,\ldots,J_{\mathrm{lb}}$, be their lower corners, and set $E_j=\bigl(t_{j,J_{\mathrm{lb}}}^{\mathrm X}+(0,s_{J_{\mathrm{lb}}}^{\mathrm X})^m\bigr)\times\mathcal R_0$. The open cells $E_j$ partition $\mathcal C_1$ up to boundaries of Lebesgue measure zero.

Inside each cell, take $E_{j,1}=\bigl(t_{j,J_{\mathrm{lb}}}^{\mathrm X}+s_{J_{\mathrm{lb}}}^{\mathrm X}(1/8,1/4,\ldots,1/4)+(0,s_{J_{\mathrm{lb}}}^{\mathrm X}/8)^m\bigr)\times\mathcal R_0$ and $E_{j,2}=\bigl(t_{j,J_{\mathrm{lb}}}^{\mathrm X}+s_{J_{\mathrm{lb}}}^{\mathrm X}(3/8,1/4,\ldots,1/4)+(0,s_{J_{\mathrm{lb}}}^{\mathrm X}/8)^m\bigr)\times\mathcal R_0$. Both subregions lie in $E_j$, have disjoint closures, and have volume $(s_{J_{\mathrm{lb}}}^{\mathrm X}/8)^m|\mathcal R_0|$. Define the local bump by
\[
 b_{j,J_{\mathrm{lb}}}^{\mathrm X}(t)=\frac{8^m}{(2s_*^{\mathrm X})^m\mu_m|\mathcal R_0|}
       \beta_m\!\left(\frac{t-t_{j,J_{\mathrm{lb}}}^{\mathrm X}-s_{J_{\mathrm{lb}}}^{\mathrm X}(1/8,1/4,\ldots,1/4)}{s_{J_{\mathrm{lb}}}^{\mathrm X}/8}\right), \ j=1,\ldots,J_{\mathrm{lb}}.
\]
The support of $b_{j,J_{\mathrm{lb}}}^{\mathrm X}$ is a cube of side $s_{J_{\mathrm{lb}}}^{\mathrm X}/16$, strictly inside the projection of $E_{j,1}$ onto the first $m$ coordinates. The equal-volume region $E_{j,2}$ makes $\mathds{1}_{E_{j,1}}-\mathds{1}_{E_{j,2}}$ integrate to zero, preserving the marginal distribution of $W$ in \eqref{eq:gen-design}.
We also define a fixed auxiliary bump function
\[
 b_0^{\mathrm X}(t)=\frac1{(2s_*^{\mathrm X})^m\mu_m|\mathcal R_0|}
              \beta_m\!\left(\frac{t-c-4s_*^{\mathrm X}e_1+s_*^{\mathrm X}\iota_m}{2s_*^{\mathrm X}}\right),
\]
where $\iota_m=(1,\ldots,1)'\in\R^m$. The support of $b_0^{\mathrm X}$ lies strictly inside the projection of $\mathcal C_2$ onto the first $m$ coordinates. We will choose its coefficient to offset changes in the integrals of the local bumps and $v$, so that the constant term in \eqref{eq:gen-coefficients} is the same across the structural functions compared in each proof.

All cells and $\mathcal C_2$ lie in $\mathcal R\times\mathcal R_0$, which is disjoint from the fixed open set $\mathcal D$ in Assumption~\ref{ass:minimax_canonical_primitives}. Integration over the remaining $d_x-m$ coordinates contributes the factor $|\mathcal R_0|$, so the normalizations give
\begin{equation*}
 \int_{E_{j,1}}b_{j,J_{\mathrm{lb}}}^{\mathrm X}(x_{1:m})\,dx=J_{\mathrm{lb}}^{-1},\qquad
 \int_{\mathcal C_2}b_0^{\mathrm X}(x_{1:m})\,dx=1,\qquad
 \int_{E_{j,1}}b_{j,J_{\mathrm{lb}}}^{\mathrm X}(x_{1:m})^2\,dx\asymp J_{\mathrm{lb}}^{-1}.
\end{equation*}
The functions $b_{j,J_{\mathrm{lb}}}^{\mathrm X}$ and $b_0^{\mathrm X}$ are smooth on $\R^m$ with compact support in $\mathcal R$. The height $\|b_{j,J_{\mathrm{lb}}}^{\mathrm X}\|_\infty=\|b_{1,J_{\mathrm{lb}}}^{\mathrm X}\|_\infty$ is independent of $J_{\mathrm{lb}}$. The nonnegative auxiliary bump $b_0^{\mathrm X}$ is fixed independently of $J_{\mathrm{lb}}$.

\paragraph{Bump functions for the instrument variables.}
For $w=(w_1,\ldots,w_{d_w})\in\R^{d_w}$, define
\[
 \beta_{d_w}^{\circ}(w)=\frac{(w_1-\tfrac12)\beta_{d_w}(w)}
 {\left\{\int_{\R^{d_w}}(w_1-\tfrac12)^2\beta_{d_w}(w)^2\,dw\right\}^{1/2}}.
\]
The denominator is positive, and $0\le \beta_{d_w}\le1$. Both $\beta_{d_w}^{\circ}$ and $\beta_{d_w}\beta_{d_w}^{\circ}$ are odd about $w_1=1/2$. Thus $\int_{\R^{d_w}}\beta_{d_w}^{\circ}(w)\,dw=0$, $\int_{\R^{d_w}}\beta_{d_w}(w)\beta_{d_w}^{\circ}(w)\,dw=0$, and $\int_{\R^{d_w}}\beta_{d_w}^{\circ}(w)^2\,dw=1$.

Choose two cubes $\mathcal W_1,\mathcal W_2\subset\mathcal W$, fixed independently of $J_{\mathrm{lb}}$, with common side length $s_*^{\mathrm W}>0$ and sides parallel to the coordinate axes. Place them a positive distance from each other and from the boundary of $\mathcal W$.

Since $J_{\mathrm{lb}}^{1/d_w}=2^{m\ell}$ is an integer, divide $\mathcal W_1$ into $J_{\mathrm{lb}}$ cubes of side length $s_{J_{\mathrm{lb}}}^{\mathrm W}=s_*^{\mathrm W}J_{\mathrm{lb}}^{-1/d_w}$. Denote their lower corners by $t_{j,J_{\mathrm{lb}}}^{\mathrm W}$, $j=1,\ldots,J_{\mathrm{lb}}$, and define the local instrument bumps by
\begin{equation}\label{eq:explicit-instrument-profiles}
 b_{j,J_{\mathrm{lb}}}^{\mathrm W}(w)=\beta_{d_w}\!\left(\frac{w-t_{j,J_{\mathrm{lb}}}^{\mathrm W}}{s_{J_{\mathrm{lb}}}^{\mathrm W}}\right),\qquad
 b_{j,J_{\mathrm{lb}}}^{\mathrm W,\circ}(w)=\sqrt{|\mathcal W|}\,\bigl(s_{J_{\mathrm{lb}}}^{\mathrm W}\bigr)^{-d_w/2}
                   \beta_{d_w}^{\circ}\!\left(\frac{w-t_{j,J_{\mathrm{lb}}}^{\mathrm W}}{s_{J_{\mathrm{lb}}}^{\mathrm W}}\right).
\end{equation}
Let $t_0^{\mathrm W}$ be the lower corner of $\mathcal W_2$. We also define the fixed auxiliary instrument bump
\[
 b_0^{\mathrm W,\circ}(w)=\sqrt{|\mathcal W|}\,\bigl(s_*^{\mathrm W}\bigr)^{-d_w/2}
                   \beta_{d_w}^{\circ}\!\left(\frac{w-t_0^{\mathrm W}}{s_*^{\mathrm W}}\right).
\]
The functions $b_{j,J_{\mathrm{lb}}}^{\mathrm W}$ and $b_{j,J_{\mathrm{lb}}}^{\mathrm W,\circ}$ are smooth and compactly supported inside the $j$th cell of $\mathcal W_1$. The smooth auxiliary bump $b_0^{\mathrm W,\circ}$ has compact support in $\mathcal W_2$ and is fixed independently of $J_{\mathrm{lb}}$.

Let $W$ be uniformly distributed on $\mathcal W$, with law $\mathbb{P}_{W}$. For $f,g\in L^2(W)$, write $\langle f,g\rangle=\mathbb E[f(W)g(W)]=|\mathcal W|^{-1}\int_{\mathcal W}f(w)g(w)\,dw$, so $\|f\|_{L^2(W)}^2=\langle f,f\rangle$. A change of variables shows that $b_{j,J_{\mathrm{lb}}}^{\mathrm W,\circ}$, $j=1,\ldots,J_{\mathrm{lb}}$, and $b_0^{\mathrm W,\circ}$ have unit norm and mean zero. Their disjoint supports make them orthonormal. The zero integral of $\beta_{d_w}\beta_{d_w}^{\circ}$ and disjoint supports give $\langle b_{j,J_{\mathrm{lb}}}^{\mathrm W},b_{k,J_{\mathrm{lb}}}^{\mathrm W,\circ}\rangle=\langle b_{j,J_{\mathrm{lb}}}^{\mathrm W},b_0^{\mathrm W,\circ}\rangle=0$ for all $j,k\in\{1,\ldots,J_{\mathrm{lb}}\}$. The $b_{j,J_{\mathrm{lb}}}^{\mathrm W}$ have equal integrals and equal squared norms for every $j=1,\ldots,J_{\mathrm{lb}}$, with
\begin{equation}\label{eq:explicit-instrument-l2-bounds}
 \|b_{j,J_{\mathrm{lb}}}^{\mathrm W}\|_{L^2(W)}^2
 \le\frac{\bigl(s_*^{\mathrm W}\bigr)^{d_w}}{|\mathcal W|J_{\mathrm{lb}}}\le\frac1{J_{\mathrm{lb}}},
 \qquad \sum_{j=1}^{J_{\mathrm{lb}}}b_{j,J_{\mathrm{lb}}}^{\mathrm W}\le1.
\end{equation}
The bound $\bigl(s_*^{\mathrm W}\bigr)^{d_w}/|\mathcal W|\le1$ uses $\mathcal W_1\subset\mathcal W$. Define the fixed constant
\[
 C_b=\frac{\sqrt{|\mathcal W|}\,\bigl(s_*^{\mathrm W}\bigr)^{-d_w/2}}
 {4\left\{\int_{\R^{d_w}}(w_1-\tfrac12)^2\beta_{d_w}(w)^2\,dw\right\}^{1/2}}.
\]
Since $|w_1-1/2|\le1/4$ on the support of $\beta_{d_w}$ and $(s_{J_{\mathrm{lb}}}^{\mathrm W})^{-d_w/2}=(s_*^{\mathrm W})^{-d_w/2}\sqrt {J_{\mathrm{lb}}}$, rescaling gives
\begin{equation}\label{eq:explicit-profile-bounds}
 |b_{j,J_{\mathrm{lb}}}^{\mathrm W,\circ}|\le C_b\sqrt {J_{\mathrm{lb}}}\,b_{j,J_{\mathrm{lb}}}^{\mathrm W},\qquad
 \|b_{j,J_{\mathrm{lb}}}^{\mathrm W,\circ}\|_\infty\le C_b\sqrt {J_{\mathrm{lb}}},\qquad
 \|b_0^{\mathrm W,\circ}\|_\infty\le C_b.
\end{equation}

\paragraph{Sobolev bounds for linear combinations of bump functions.}
To choose perturbation amplitudes satisfying the structural and moment smoothness restrictions, we bound the Sobolev norms of linear combinations of $b_{j,J_{\mathrm{lb}}}^{\mathrm X},b_{j,J_{\mathrm{lb}}}^{\mathrm W},b_{j,J_{\mathrm{lb}}}^{\mathrm W,\circ}$.
Fix an integer $k\ge0$ and set $f=\sum_{j=1}^{J_{\mathrm{lb}}}a_jb_{j,J_{\mathrm{lb}}}^{\mathrm X}$. For a multi-index $\alpha=(\alpha_1,\ldots,\alpha_m)$ of nonnegative integers, write $|\alpha|=\sum_{i=1}^m\alpha_i$ and let $\partial^\alpha$ denote the corresponding weak derivative. The multinomial theorem gives $(1+|\xi|^2)^k\asymp\sum_{|\alpha|\le k}\prod_{i=1}^m|\xi_i|^{2\alpha_i}$ for every $\xi\in\R^m$, with comparison constants that do not depend on $\xi$. Plancherel's identity therefore yields
\[
 \|f\|_{H^k(\R^m)}^2
 =\int_{\R^m}(1+|\xi|^2)^k|\widehat f(\xi)|^2\,d\xi\asymp\sum_{|\alpha|\le k}\int_{\R^m}|\partial^\alpha f(t)|^2\,dt.
\]
To bound the derivative integrals of $f$, we first consider each bump separately. For $|\alpha|\le k$, the chain rule and a change of variables give
\[
 \int_{\R^m}|\partial^\alpha b_{j,J_{\mathrm{lb}}}^{\mathrm X}(t)|^2\,dt
 =\|b_{1,J_{\mathrm{lb}}}^{\mathrm X}\|_\infty^2(s_{J_{\mathrm{lb}}}^{\mathrm X}/8)^{m-2|\alpha|}
   \int_{\R^m}|\partial^\alpha\beta_m(t)|^2\,dt\lesssim J_{\mathrm{lb}}^{2|\alpha|/m-1}\le J_{\mathrm{lb}}^{2k/m-1},
\]
where $s_{J_{\mathrm{lb}}}^{\mathrm X}/8=(s_*^{\mathrm X}/4)J_{\mathrm{lb}}^{-1/m}$, the bump height is independent of $J_{\mathrm{lb}}$, and $J_{\mathrm{lb}}\ge1$. The implicit constant is uniform over $|\alpha|\le k$.
Thus, we have
\[
 \|f\|_{H^k(\R^m)}^2
 \lesssim\sum_{|\alpha|\le k}\int_{\R^m}|\partial^\alpha f(t)|^2\,dt=\sum_{j=1}^{J_{\mathrm{lb}}}a_j^2\sum_{|\alpha|\le k}
       \int_{\R^m}|\partial^\alpha b_{j,J_{\mathrm{lb}}}^{\mathrm X}(t)|^2\,dt
 \le C_kJ_{\mathrm{lb}}^{2k/m-1}\sum_{j=1}^{J_{\mathrm{lb}}}a_j^2,
\]
where the cross terms in $|\partial^\alpha f|^2$ vanish since the derivatives $\partial^\alpha b_{j,J_{\mathrm{lb}}}^{\mathrm X}$ are supported in the disjoint cubes defining the cells $E_j$. Here $C_k>0$ is independent of $J_{\mathrm{lb}}$, $j$, and $a_1,\ldots,a_{J_{\mathrm{lb}}}$.

For a noninteger order $p=k+\theta$, $0<\theta<1$, H\"older's inequality with exponents $1/(1-\theta)$ and $1/\theta$, applied to the Fourier integrals, gives
\(
 \|f\|_{H^p(\R^m)}
 \le \|f\|_{H^k(\R^m)}^{1-\theta}
      \|f\|_{H^{k+1}(\R^m)}^\theta
\).
Substituting the bounds at orders $k$ and $k+1$ gives $\|f\|_{H^p(\R^m)}\le C_pJ_{\mathrm{lb}}^{p/m-1/2}(\sum_{j=1}^{J_{\mathrm{lb}}}a_j^2)^{1/2}$ for every fixed $p\ge0$.

To bound the Sobolev norm on $\mathcal X$, we use the Fourier argument for the first inequality in \eqref{eq:coordinate-lift}, with $d_{\mathrm R}=m$ and $p_x=p$. It gives $\|x\mapsto f(x_{1:m})\|_{H^p(\mathcal X)}\le C\|f\|_{H^p(\R^m)}$, with $C\ge1$ independent of $f$. For $m=d_x$, the inequality follows directly by definition. Hence, for $f=\sum_{j=1}^{J_{\mathrm{lb}}}a_jb_{j,J_{\mathrm{lb}}}^{\mathrm X}$,
\begin{equation}\label{eq:explicit-structural-scaling}
 \left\|x\mapsto\sum_{j=1}^{J_{\mathrm{lb}}}a_jb_{j,J_{\mathrm{lb}}}^{\mathrm X}(x_{1:m})\right\|_{H^p(\mathcal X)}
 \le C\left\|\sum_{j=1}^{J_{\mathrm{lb}}}a_jb_{j,J_{\mathrm{lb}}}^{\mathrm X}\right\|_{H^p(\R^m)}\le C_pJ_{\mathrm{lb}}^{p/m-1/2}\left(\sum_{j=1}^{J_{\mathrm{lb}}}a_j^2\right)^{1/2}.
\end{equation}
At each point at most one bump is nonzero, so rescaling its derivatives gives, for every fixed integer $r\ge0$,
\begin{equation}\label{eq:explicit-structural-cr}
 \left\|\sum_{j=1}^{J_{\mathrm{lb}}}a_jb_{j,J_{\mathrm{lb}}}^{\mathrm X}\right\|_{C^r(\R^m)}
 \le C_rJ_{\mathrm{lb}}^{r/m}\max_{1\le j\le J_{\mathrm{lb}}}|a_j|,
\end{equation}
where $C_r$ is independent of $J_{\mathrm{lb}}$ and $a_1,\ldots,a_{J_{\mathrm{lb}}}$.

For instrument bumps, let $\alpha$ be a multi-index in dimension $d_w$ with $|\alpha|\le k$. Rescaling gives
\[
 \int_{\R^{d_w}}|\partial^\alpha b_{j,J_{\mathrm{lb}}}^{\mathrm W}(w)|^2\,dw
 \le C_kJ_{\mathrm{lb}}^{2|\alpha|/d_w-1},\qquad
 \int_{\R^{d_w}}|\partial^\alpha b_{j,J_{\mathrm{lb}}}^{\mathrm W,\circ}(w)|^2\,dw
 \le C_kJ_{\mathrm{lb}}^{2|\alpha|/d_w}.
\]
The extra factor $J_{\mathrm{lb}}$ for $b_{j,J_{\mathrm{lb}}}^{\mathrm W,\circ}$ comes from $(s_{J_{\mathrm{lb}}}^{\mathrm W})^{-d_w}=(s_*^{\mathrm W})^{-d_w}J_{\mathrm{lb}}$ in the squared derivative integral. As the supports are disjoint across $j$, we sum the derivative integrals weighted by $a_j^2$ over $j$ and $|\alpha|\le k$ to bound the squared $H^k(\R^{d_w})$ norms. We then interpolate between integer orders as in \eqref{eq:explicit-structural-scaling}. For the $b_{j,J_{\mathrm{lb}}}^{\mathrm W}$ coefficients, also use $\sum_{j=1}^{J_{\mathrm{lb}}}a_j^2\le J_{\mathrm{lb}}\max_j|a_j|^2$. We obtain
\begin{equation}\label{eq:gen-profile-smooth}
 \left\|\sum_{j=1}^{J_{\mathrm{lb}}}a_jb_{j,J_{\mathrm{lb}}}^{\mathrm W}\right\|_{H^{p_w}(\R^{d_w})}
 \le CJ_{\mathrm{lb}}^{p_w/d_w}\max_j|a_j|,\quad
 \left\|\sum_{j=1}^{J_{\mathrm{lb}}}a_jb_{j,J_{\mathrm{lb}}}^{\mathrm W,\circ}\right\|_{H^{p_w}(\R^{d_w})}
 \le CJ_{\mathrm{lb}}^{p_w/d_w}\left(\sum_{j=1}^{J_{\mathrm{lb}}}a_j^2\right)^{1/2}.
\end{equation}

\subsubsection{The design distribution}
\label{sec:gen-design}
To obtain the coefficients of $b_{j,J_{\mathrm{lb}}}^{\mathrm W,\circ}$ in \eqref{eq:gen-coefficients}, we include $b_{j,J_{\mathrm{lb}}}^{\mathrm W,\circ}(w)$ in the conditional density of $X$ given $W=w$ on $E_{j,1}$. Since $b_{j,J_{\mathrm{lb}}}^{\mathrm W,\circ}$ takes both signs, we also include the nonnegative function $b_{j,J_{\mathrm{lb}}}^{\mathrm W}$ and use \eqref{eq:explicit-profile-bounds} to ensure that the density is positive. Set $c_0=1/(8\max\{1,C_b\})$. For $0<\nu\le1/4$, define
\begin{align}
 p_{J_{\mathrm{lb}}}(x,w)={}&1+\frac\nu2\sum_{j=1}^{J_{\mathrm{lb}}}\mathds{1}_{E_j}(x)
                     \left\{J_{\mathrm{lb}}b_{j,J_{\mathrm{lb}}}^{\mathrm W}(w)-\sum_{k=1}^{J_{\mathrm{lb}}}b_{k,J_{\mathrm{lb}}}^{\mathrm W}(w)\right\}\notag \\
 &+c_0\nu\sqrt {J_{\mathrm{lb}}}\sum_{j=1}^{J_{\mathrm{lb}}}
             \{\mathds{1}_{E_{j,1}}(x)-\mathds{1}_{E_{j,2}}(x)\}b_{j,J_{\mathrm{lb}}}^{\mathrm W,\circ}(w).
\label{eq:gen-design}
\end{align}
For $x\in E_j$, only the summand with index $j$ can be nonzero in the sum involving $b_{j,J_{\mathrm{lb}}}^{\mathrm W,\circ}$ in \eqref{eq:gen-design}. By \eqref{eq:explicit-profile-bounds}, its absolute value, including the factor $c_0\nu\sqrt{J_{\mathrm{lb}}}$, is at most $c_0C_b\nu J_{\mathrm{lb}}b_{j,J_{\mathrm{lb}}}^{\mathrm W}\le\nu J_{\mathrm{lb}}b_{j,J_{\mathrm{lb}}}^{\mathrm W}/8$. Since $\sum_{k=1}^{J_{\mathrm{lb}}}b_{k,J_{\mathrm{lb}}}^{\mathrm W}\le1$, \eqref{eq:gen-design} gives $p_{J_{\mathrm{lb}}}\ge1-\nu/2+3\nu J_{\mathrm{lb}}b_{j,J_{\mathrm{lb}}}^{\mathrm W}/8$. Using $b_{j,J_{\mathrm{lb}}}^{\mathrm W}\ge0$ and $\nu\le1/4$, we obtain $p_{J_{\mathrm{lb}}}\ge7/8$ for every $j=1,\ldots,J_{\mathrm{lb}}$.
Outside $\bigcup_jE_j$, all indicators in \eqref{eq:gen-design} vanish, so $p_{J_{\mathrm{lb}}}=1$. Thus $p_{J_{\mathrm{lb}}}$ is positive. Define
\[
 f_{X,W,J_{\mathrm{lb}}}(x,w)=\frac{p_{J_{\mathrm{lb}}}(x,w)}{|\mathcal X||\mathcal W|},
 \qquad (x,w)\in\mathcal X\times\mathcal W.
\]
For every $j=1,\ldots,J_{\mathrm{lb}}$, $b_{j,J_{\mathrm{lb}}}^{\mathrm W}$ has the same mean under $\mathbb{P}_{W}$, while $b_{j,J_{\mathrm{lb}}}^{\mathrm W,\circ}$ has mean zero. Integrating \eqref{eq:gen-design} with respect to $\mathbb{P}_{W}$ therefore gives $\int p_{J_{\mathrm{lb}}}(x,w)\,d\mathbb{P}_{W}(w)=1$ for every $x$. The equal volumes of $E_j$, the identity $\sum_{j=1}^{J_{\mathrm{lb}}}(J_{\mathrm{lb}}b_{j,J_{\mathrm{lb}}}^{\mathrm W}-\sum_{k=1}^{J_{\mathrm{lb}}}b_{k,J_{\mathrm{lb}}}^{\mathrm W})=0$, and $|E_{j,1}|=|E_{j,2}|$ give $\int_{\mathcal X}p_{J_{\mathrm{lb}}}(x,w)\,dx=|\mathcal X|$ for every $w\in\mathcal W$. Thus $f_{X,W,J_{\mathrm{lb}}}$ has uniform marginals on $\mathcal X$ and $\mathcal W$, respectively. The conditional density of $X$ given $W=w$ is $p_{J_{\mathrm{lb}}}(\cdot,w)/|\mathcal X|$.
We have $p_{J_{\mathrm{lb}}}(x,w)=1$ for $x\in\mathcal C_2\cup\mathcal D$ and $w\in\mathcal W$. The joint density $f_{X,W,J_{\mathrm{lb}}}$ is positive on $\mathcal X\times\mathcal W$, with an upper bound that may grow with $J_{\mathrm{lb}}$.

\subsubsection{Conditional response distribution and moment smoothness}
\label{sec:gen-response}
Keeping $f_{X,W,J_{\mathrm{lb}}}$ fixed, we construct a conditional response law satisfying the NPQIV restriction for each $h\in\mathcal H$. Take $0<\delta_{J_{\mathrm{lb}}}\le1$, $0<\Delta\le1$, and $0<\nu\le1/4$, and set
$M=1+\|v\|_\infty$, where $v$ is the fixed smooth perturbation from Assumption~\ref{ass:minimax_canonical_primitives}(ii). For a real number $y$, write $y_+=\max\{y,0\}$. Define
\begin{align*}
 H_{\Delta\delta_{J_{\mathrm{lb}}}}^{\mathrm{cap}}(x,y)&=\min\{|y-h_\star(x)-\Delta\delta_{J_{\mathrm{lb}}} v(x)|,M\Delta\delta_{J_{\mathrm{lb}}}\},\\
 H_{\Delta\delta_{J_{\mathrm{lb}}}}^{\mathrm{rem}}(x,y)&=(|y-h_\star(x)-\Delta\delta_{J_{\mathrm{lb}}} v(x)|-M\Delta\delta_{J_{\mathrm{lb}}})_+.
\end{align*}
Both $H_{\Delta\delta_{J_{\mathrm{lb}}}}^{\mathrm{cap}}$ and $H_{\Delta\delta_{J_{\mathrm{lb}}}}^{\mathrm{rem}}$ are nonnegative and $1$-Lipschitz in $y$. Define
\begin{equation}\label{eq:gen-threshold}
\renewcommand{\arraystretch}{1.2}
 H_{J_{\mathrm{lb}}}(x,w,y)=\!\left\{
 \begin{array}{@{}l@{\;}l@{}}
 y-h_\star(x)+\frac{c_0\nu}{\sqrt {J_{\mathrm{lb}}}}H_{\Delta\delta_{J_{\mathrm{lb}}}}^{\mathrm{cap}}(x,y)\sum_{j=1}^{J_{\mathrm{lb}}}b_{j,J_{\mathrm{lb}}}^{\mathrm W,\circ}(w)&\\[-0.4ex]
 \quad+c_0b_0^{\mathrm W,\circ}(w)H_{\Delta\delta_{J_{\mathrm{lb}}}}^{\mathrm{rem}}(x,y),&x\in\mathcal D,\\
 \min\{(y-h_\star(x))_+,4\delta_{J_{\mathrm{lb}}}\|b_{1,J_{\mathrm{lb}}}^{\mathrm X}\|_\infty\},&x\in\bigcup\limits_{j=1}^{J_{\mathrm{lb}}} E_{j,1},\\
 y-h_\star(x),&x\in\mathcal C_2,\\
 0,&\text{otherwise}.
 \end{array}\right.
\end{equation}
If $x\in E_{j,1}$ for some $j\in\{1,\ldots,J_{\mathrm{lb}}\}$, the second branch in \eqref{eq:gen-threshold} truncates $y-h_\star(x)$ to $[0,4\delta_{J_{\mathrm{lb}}}\|b_{1,J_{\mathrm{lb}}}^{\mathrm X}\|_\infty]$ and is nondecreasing and $1$-Lipschitz in $y$. For $x\in\mathcal D$, $H_{\Delta\delta_{J_{\mathrm{lb}}}}^{\mathrm{cap}}$ multiplies the local instrument bumps $b_{j,J_{\mathrm{lb}}}^{\mathrm W,\circ}$, whereas $H_{\Delta\delta_{J_{\mathrm{lb}}}}^{\mathrm{rem}}$ multiplies the fixed bump $b_0^{\mathrm W,\circ}$. The bound $H_{\Delta\delta_{J_{\mathrm{lb}}}}^{\mathrm{cap}}\le M\Delta\delta_{J_{\mathrm{lb}}}$ controls the coefficients of the local bumps in the moment smoothness bound \eqref{eq:gen-full-smooth}. The remainder multiplies a fixed smooth function, while $H_{\Delta\delta_{J_{\mathrm{lb}}}}^{\mathrm{cap}}+H_{\Delta\delta_{J_{\mathrm{lb}}}}^{\mathrm{rem}}=|y-h_\star(x)-\Delta\delta_{J_{\mathrm{lb}}}v(x)|$ retains the full deviation used in \eqref{eq:gen-cap-rem-lower}.

The functions $b_{j,J_{\mathrm{lb}}}^{\mathrm W,\circ}$, $j=1,\ldots,J_{\mathrm{lb}}$, have pairwise disjoint supports, so at each $w$ at most one of them is nonzero. By \eqref{eq:explicit-profile-bounds} and $\nu\le1/4$, we obtain $\|\nu J_{\mathrm{lb}}^{-1/2}\sum_{j=1}^{J_{\mathrm{lb}}}b_{j,J_{\mathrm{lb}}}^{\mathrm W,\circ}\|_\infty\le\nu C_b\le C_b/4$. The chosen $c_0$ gives
\begin{equation}\label{eq:gen-response-coeff-bound}
c_0\left(\left\|\nu J_{\mathrm{lb}}^{-1/2}\sum_{j=1}^{J_{\mathrm{lb}}}b_{j,J_{\mathrm{lb}}}^{\mathrm W,\circ}\right\|_\infty
 +\|b_0^{\mathrm W,\circ}\|_\infty\right)\le5/32<1/4.
\end{equation}
Fix $x\in\mathcal D$ and $w\in\mathcal W$, and take $y_2>y_1$. By \eqref{eq:gen-response-coeff-bound} and the $1$-Lipschitz properties of $H_{\Delta\delta_{J_{\mathrm{lb}}}}^{\mathrm{cap}}$ and $H_{\Delta\delta_{J_{\mathrm{lb}}}}^{\mathrm{rem}}$, subtracting the first branch of \eqref{eq:gen-threshold} at $y_1$ from its value at $y_2$ gives
\[
 \left|H_{J_{\mathrm{lb}}}(x,w,y_2)-H_{J_{\mathrm{lb}}}(x,w,y_1)-(y_2-y_1)\right|\le\frac14(y_2-y_1).
\]
Therefore,
\[
 \frac34(y_2-y_1)\le H_{J_{\mathrm{lb}}}(x,w,y_2)-H_{J_{\mathrm{lb}}}(x,w,y_1)\le\frac54(y_2-y_1)
\]
for every $x\in\mathcal D$, $w\in\mathcal W$, and $y_2>y_1$.
For $x\in E_{j,1}$, the derivative $\partial_y H_{J_{\mathrm{lb}}}(x,w,y)$ lies between zero and one for almost every $y$. It equals one on $\mathcal C_2$ and zero outside $\mathcal D\cup\mathcal C_2\cup\bigcup_j E_{j,1}$. Thus $H_{J_{\mathrm{lb}}}$ is nondecreasing and absolutely continuous in $y$, with derivative between zero and $3/2$ almost everywhere.

Sobolev embedding and the definition of $H^{p_x}(\mathcal X)$ give $\sup_{h\in\mathcal H}\|h\|_\infty\le CR$ because $p_x>d_x/2$.
Let $B=2+\sup_{h\in\mathcal{H}}\|h\|_\infty+\|h_\star\|_\infty$ and
$C_H=4\|b_{1,J_{\mathrm{lb}}}^{\mathrm X}\|_\infty+3B+\|v\|_\infty+1$. Both are finite and independent of $J_{\mathrm{lb}},\delta_{J_{\mathrm{lb}}},\Delta,\nu$. Fix $w\in\mathcal W$ and $y\in[-B,B]$. Then $|y-h_\star(x)|\le2B$ for every $x\in\mathcal X$. If $x\in\mathcal D$, \eqref{eq:gen-response-coeff-bound} and the first branch of \eqref{eq:gen-threshold} give
\(
 \left|H_{J_{\mathrm{lb}}}(x,w,y)-(y-h_\star(x))\right|\le (2B+\|v\|_\infty)/4.
\)
If $x\in E_{j,1}$ for some $j\in\{1,\ldots,J_{\mathrm{lb}}\}$, the second branch of \eqref{eq:gen-threshold} and $\delta_{J_{\mathrm{lb}}}\le1$ give $0\le H_{J_{\mathrm{lb}}}(x,w,y)\le4\|b_{1,J_{\mathrm{lb}}}^{\mathrm X}\|_\infty$. If $x\in\mathcal C_2$, then $H_{J_{\mathrm{lb}}}(x,w,y)=y-h_\star(x)$. For all remaining $x$, $H_{J_{\mathrm{lb}}}(x,w,y)=0$. Consequently, $|H_{J_{\mathrm{lb}}}(x,w,y)|\le C_H$ for every $x\in\mathcal X$, $w\in\mathcal W$, and $|y|\le B$. For a given $h\in\mathcal{H}$, we seek a conditional distribution $F_{\mathbb P}$ such that $\mathbb E[F_{\mathbb P}(h(X)\mid X,W)\mid W=w]=\tau$. To this end, define
\[
 \overline H_{h,J_{\mathrm{lb}}}(w)=\int_{\mathcal X}H_{J_{\mathrm{lb}}}(x,w,h(x))p_{J_{\mathrm{lb}}}(x,w)\,dx,\qquad w\in\mathcal W.
\]
Since $p_{J_{\mathrm{lb}}}(\cdot,w)/|\mathcal X|$ is the conditional density of $X$ given $W=w$, we have $\overline H_{h,J_{\mathrm{lb}}}(w)/|\mathcal X|=\mathbb E[H_{J_{\mathrm{lb}}}(X,w,h(X))\mid W=w]$. Thus, $\int_{\mathcal X}p_{J_{\mathrm{lb}}}(x,w)\,dx=|\mathcal X|$ gives $|\overline H_{h,J_{\mathrm{lb}}}(w)|/|\mathcal X|\le C_H$ for every $w\in\mathcal W$. Set
\begin{equation}\label{eq:gen-c-tau}
 c_\tau=\frac{\min\{\tau,1-\tau\}\min\{1,|\mathcal X|\}}{8C_H}>0.
\end{equation}
The constant $c_\tau$ is independent of $J_{\mathrm{lb}},\delta_{J_{\mathrm{lb}}},\Delta,\nu$. For each $h\in\mathcal H$, construct a law $\mathbb P$ whose conditional CDF, for $x\in\mathcal X$, $w\in\mathcal W$, and $y\in[-B,B]$, is
\begin{equation}\label{eq:gen-cdf}
 F_{\mathbb P}(y\mid x,w)=\tau+c_\tau\left\{H_{J_{\mathrm{lb}}}(x,w,y)-\frac{\overline H_{h,J_{\mathrm{lb}}}(w)}{|\mathcal X|}\right\}.
\end{equation}
The bounds on $H_{J_{\mathrm{lb}}}$ and $\overline H_{h,J_{\mathrm{lb}}}$ and the definition of $c_\tau$ give $|F_{\mathbb P}(y\mid x,w)-\tau|\le\min\{\tau,1-\tau\}/4$ for $y\in[-B,B]$. Hence
$F_{\mathbb P}(-B\mid x,w)\ge\tau/2$ and
$1-F_{\mathbb P}(B\mid x,w)\ge(1-\tau)/2$.
Set $f_-(y)=\mathds{1}(-B-2\leq y\leq-B-1)$ and $f_+(y)=\mathds{1}(B+1\leq y\leq B+2)$. We define the conditional density of $Y$ given $X=x$ and $W=w$ by
\begin{align}
 f_{\mathbb P}(y\mid x,w)={}&c_\tau\partial_yH_{J_{\mathrm{lb}}}(x,w,y)\mathds{1}(-B\leq y\leq B)\nonumber\\*
 &+F_{\mathbb P}(-B\mid x,w)f_-(y)
   +\{1-F_{\mathbb P}(B\mid x,w)\}f_+(y).
 \label{eq:gen-response-density}
\end{align}
Choose a measurable version of $\partial_yH_{J_{\mathrm{lb}}}(x,w,y)$ taking values in $[0,3/2]$. The three terms in \eqref{eq:gen-response-density} are nonnegative. For fixed $x\in\mathcal X$ and $w\in\mathcal W$, their integrals with respect to $y$ are $F_{\mathbb P}(B\mid x,w)-F_{\mathbb P}(-B\mid x,w)$, $F_{\mathbb P}(-B\mid x,w)$, and $1-F_{\mathbb P}(B\mid x,w)$, respectively, and sum to one.
For $y\in[-B,B]$, integrating the density in \eqref{eq:gen-response-density} over $(-\infty,y]$ gives $F_{\mathbb P}(y\mid x,w)$ in \eqref{eq:gen-cdf}. The intervals $[-B,B]$, $[-B-2,-B-1]$, and $[B+1,B+2]$ are pairwise disjoint, so $f_{\mathbb P}(y\mid x,w)\le\max\{1,3c_\tau/2\}$. The left and right tail masses are at least $\tau/2$ and $(1-\tau)/2$, respectively. Thus, for every $h\in\mathcal H$, we define $(Y,X,W)\sim\mathbb P$ with joint density $f_{X,W,J_{\mathrm{lb}}}(x,w)f_{\mathbb P}(y\mid x,w)$.

Note that every $\varphi(x)$ with $\varphi\in\mathcal{H}$ lies in $[-B,B]$. Under $\mathbb P$, integrating \eqref{eq:gen-cdf} with respect to the conditional density $p_{J_{\mathrm{lb}}}(\cdot,w)/|\mathcal X|$ gives
\begin{align}
 m_{\mathbb P}(w;\varphi)
 &=\mathbb E\!\left[\mathds{1}(Y\le\varphi(X))-\tau\mid W=w\right]=\frac{c_\tau}{|\mathcal X|}\{\overline H_{\varphi,J_{\mathrm{lb}}}(w)-\overline H_{h,J_{\mathrm{lb}}}(w)\},
 \quad m_{\mathbb P}(w;h)=0.
\label{eq:gen-moment}
\end{align}
Thus $h\in\mathcal I(\mathbb P)$.

\paragraph{Uniform conditional moment smoothness.}
For $h\in\mathcal H$, substituting \eqref{eq:gen-threshold} and \eqref{eq:gen-design} into the definition of $\overline H_{h,J_{\mathrm{lb}}}(w)$ gives
\begin{align}
 \overline H_{h,J_{\mathrm{lb}}}(w)={}&\sum_{j=1}^{J_{\mathrm{lb}}}a_j(h)
 +\int_{\mathcal C_2\cup\mathcal D}(h-h_\star)dx+\frac\nu2\sum_{j=1}^{J_{\mathrm{lb}}}\left\{J_{\mathrm{lb}}a_j(h)-\sum_{k=1}^{J_{\mathrm{lb}}}a_k(h)\right\}b_{j,J_{\mathrm{lb}}}^{\mathrm W}(w)\nonumber\\
 &+\frac{c_0\nu}{\sqrt {J_{\mathrm{lb}}}}\sum_{j=1}^{J_{\mathrm{lb}}}
       \{J_{\mathrm{lb}}a_j(h)+a^{\mathrm{cap}}(h)\}b_{j,J_{\mathrm{lb}}}^{\mathrm W,\circ}(w)
 +c_0a^{\mathrm{rem}}(h)b_0^{\mathrm W,\circ}(w),
 \label{eq:gen-coefficients}
\end{align}
where
\begin{align*}
 a_j(h)&=\int_{E_{j,1}}\min\{(h-h_\star)_+,4\delta_{J_{\mathrm{lb}}}\|b_{1,J_{\mathrm{lb}}}^{\mathrm X}\|_\infty\}\,dx,\\
 a^{\mathrm{cap}}(h)&=\int_{\mathcal D}H_{\Delta\delta_{J_{\mathrm{lb}}}}^{\mathrm{cap}}(x,h(x))dx,\quad
 a^{\mathrm{rem}}(h)=\int_{\mathcal D}H_{\Delta\delta_{J_{\mathrm{lb}}}}^{\mathrm{rem}}(x,h(x))dx.
\end{align*}
The integrals over $E_j$ reduce to $E_{j,1}$ because $H_{J_{\mathrm{lb}}}(x,w,h(x))=0$ on $E_j\setminus E_{j,1}$, and $p_{J_{\mathrm{lb}}}(x,w)=1$ on $\mathcal C_2\cup\mathcal D$. In particular, the coefficient of $b_{j,J_{\mathrm{lb}}}^{\mathrm W,\circ}$ in \eqref{eq:gen-coefficients} is the sum of $c_0\nu\sqrt{J_{\mathrm{lb}}}\,a_j(h)$ from $E_{j,1}$ and $c_0\nu a^{\mathrm{cap}}(h)/\sqrt{J_{\mathrm{lb}}}$ from $\mathcal D$.

The integrand defining $a_j(h)$ lies in $[0,4\delta_{J_{\mathrm{lb}}}\|b_{1,J_{\mathrm{lb}}}^{\mathrm X}\|_\infty]$. Since $|E_{j,1}|\le C/J_{\mathrm{lb}}$, we have $0\le a_j(h)\le C\delta_{J_{\mathrm{lb}}}/J_{\mathrm{lb}}$ and $|J_{\mathrm{lb}}a_j(h)-\sum_{k=1}^{J_{\mathrm{lb}}}a_k(h)|\le C\delta_{J_{\mathrm{lb}}}$, for every $h\in\mathcal H$, with $C$ independent of $h$. Also $a^{\mathrm{cap}}(h)\le M\Delta\delta_{J_{\mathrm{lb}}}|\mathcal D|\le C\delta_{J_{\mathrm{lb}}}$. Since $\sup_{h\in\mathcal H}\|h\|_\infty<B$ and $\Delta\delta_{J_{\mathrm{lb}}}\le1$, we have $a^{\mathrm{rem}}(h)\le C$ and $|\int_{\mathcal C_2\cup\mathcal D}(h-h_\star)\,dx|\le C$.

In \eqref{eq:gen-coefficients}, the coefficient of $b_{j,J_{\mathrm{lb}}}^{\mathrm W}$ is bounded in absolute value by $C\nu\delta_{J_{\mathrm{lb}}}$ for every $j$. Thus, by the first inequality in \eqref{eq:gen-profile-smooth}, the $H^{p_w}(\R^{d_w})$ norm of the sum involving $b_{j,J_{\mathrm{lb}}}^{\mathrm W}$ is at most $C\nu\delta_{J_{\mathrm{lb}}}J_{\mathrm{lb}}^{p_w/d_w}$. For the sum involving $b_{j,J_{\mathrm{lb}}}^{\mathrm W,\circ}$, the second inequality in \eqref{eq:gen-profile-smooth} gives
\[
 \begin{aligned}
 &\left\|\frac{c_0\nu}{\sqrt{J_{\mathrm{lb}}}}\sum_{j=1}^{J_{\mathrm{lb}}}
  \{J_{\mathrm{lb}}a_j(h)+a^{\mathrm{cap}}(h)\}b_{j,J_{\mathrm{lb}}}^{\mathrm W,\circ}\right\|_{H^{p_w}(\R^{d_w})}\\
 &\quad\le CJ_{\mathrm{lb}}^{p_w/d_w}\left(\frac{\nu^2}{J_{\mathrm{lb}}}
 \sum_{j=1}^{J_{\mathrm{lb}}}\{J_{\mathrm{lb}}a_j(h)+a^{\mathrm{cap}}(h)\}^2\right)^{1/2}
 \le C\nu\delta_{J_{\mathrm{lb}}}J_{\mathrm{lb}}^{p_w/d_w},
 \end{aligned}
\]
where the last inequality uses $0\le J_{\mathrm{lb}}a_j(h)+a^{\mathrm{cap}}(h)\le C\delta_{J_{\mathrm{lb}}}$ for every $j$, so the sum of the $J_{\mathrm{lb}}$ squares is at most $C J_{\mathrm{lb}}\delta_{J_{\mathrm{lb}}}^2$. Moreover, $b_0^{\mathrm W,\circ}$ has a fixed $H^{p_w}(\R^{d_w})$ norm. The terms independent of $w$ in \eqref{eq:gen-coefficients} are uniformly bounded constants and hence have uniformly bounded $H^{p_w}(\mathcal W)$ norms, since we can extend $1$ on $\mathcal W$ to a fixed smooth function with compact support in $\R^{d_w}$. For every law $\mathbb P$ constructed in \eqref{eq:gen-response-density}, applying the triangle inequality to \eqref{eq:gen-coefficients} on $\mathcal W$ and using \eqref{eq:gen-moment} yields
\begin{equation}\label{eq:gen-full-smooth}
 \sup_{h\in\mathcal{H}}\|\overline H_{h,J_{\mathrm{lb}}}\|_{H^{p_w}(\mathcal W)}
 +\sup_{\varphi\in\mathcal{H}_0}
        \|m_{\mathbb P}(\cdot;\varphi)\|_{H^{p_w}(\mathcal W)}
 \le C\{1+\nu \delta_{J_{\mathrm{lb}}} J_{\mathrm{lb}}^{p_w/d_w}\}.
\end{equation}
We choose $\delta_{J_{\mathrm{lb}}}$ so that $\nu\delta_{J_{\mathrm{lb}}} J_{\mathrm{lb}}^{p_w/d_w}\le1$. Then \eqref{eq:gen-full-smooth} gives uniformly bounded $H^{p_w}(\mathcal W)$ norms of the conditional moments over $J_{\mathrm{lb}}$, $h\in\mathcal H$, and $\varphi\in\mathcal H_0$.

\subsubsection{Separation from the null class \texorpdfstring{$\mathcal H_0$}{H0}}

Consider a law $\mathbb P$ constructed in \eqref{eq:gen-response-density} with structural solution $h$. Suppose $\Delta\delta_{J_{\mathrm{lb}}}\le\delta_0$, where $\delta_0$ is the constant in Assumption~\ref{ass:minimax_canonical_primitives}(ii). Suppose $h$ satisfies $a^{\mathrm{cap}}(h)=a^{\mathrm{rem}}(h)=0$ and $a_j(h)=0$ for at least $J_{\mathrm{lb}}/4$ indices $j\in\{1,\ldots,J_{\mathrm{lb}}\}$. We derive a lower bound on $d_{\mathbb P}(\mathcal H_0,\mathcal I(\mathbb P))$.

For every $\varphi\in\mathcal{H}_0$, the identity $H_{\Delta\delta_{J_{\mathrm{lb}}}}^{\mathrm{cap}}(x,y)+H_{\Delta\delta_{J_{\mathrm{lb}}}}^{\mathrm{rem}}(x,y)=|y-h_\star(x)-\Delta\delta_{J_{\mathrm{lb}}} v(x)|$ and \eqref{eq:gen-geometry} with $\delta=\Delta\delta_{J_{\mathrm{lb}}}$ give
\begin{equation}\label{eq:gen-cap-rem-lower}
 a^{\mathrm{cap}}(\varphi)+a^{\mathrm{rem}}(\varphi)
 =\int_{\mathcal D}|\varphi-h_\star-\Delta\delta_{J_{\mathrm{lb}}} v|dx\ge c_D\Delta\delta_{J_{\mathrm{lb}}}.
\end{equation}
To bound $\|\overline H_{\varphi,J_{\mathrm{lb}}}-\overline H_{h,J_{\mathrm{lb}}}\|_{L^2(W)}$ from below, we consider the coefficients of $b_{j,J_{\mathrm{lb}}}^{\mathrm W,\circ}$ for $j$ with $a_j(h)=0$ and of $b_0^{\mathrm W,\circ}$ in \eqref{eq:gen-coefficients}. Recall from Section~\ref{sec:explicit-profiles} that the instrument bumps satisfy, for all $j,k\in\{1,\ldots,J_{\mathrm{lb}}\}$,
\begin{align*}
 \langle b_{j,J_{\mathrm{lb}}}^{\mathrm W,\circ},b_{k,J_{\mathrm{lb}}}^{\mathrm W,\circ}\rangle
 &=\mathds{1}(j=k),\qquad
 \langle b_{j,J_{\mathrm{lb}}}^{\mathrm W,\circ},b_0^{\mathrm W,\circ}\rangle=0,\qquad
 \|b_0^{\mathrm W,\circ}\|_{L^2(W)}=1,\\
 \langle b_{k,J_{\mathrm{lb}}}^{\mathrm W},b_{j,J_{\mathrm{lb}}}^{\mathrm W,\circ}\rangle
 &=\langle b_{k,J_{\mathrm{lb}}}^{\mathrm W},b_0^{\mathrm W,\circ}\rangle=0,\qquad
 \langle 1,b_{j,J_{\mathrm{lb}}}^{\mathrm W,\circ}\rangle=\langle 1,b_0^{\mathrm W,\circ}\rangle=0.
\end{align*}
Thus, for each $j\in\{1,\ldots,J_{\mathrm{lb}}\}$ with $a_j(h)=0$, we subtract the expansion \eqref{eq:gen-coefficients} for $h$ from that for $\varphi$. Since $a^{\mathrm{cap}}(h)=a^{\mathrm{rem}}(h)=0$ and $a_j(\varphi)\ge0$, we obtain
\begin{align*}
 \langle \overline H_{\varphi,J_{\mathrm{lb}}}-\overline H_{h,J_{\mathrm{lb}}},b_{j,J_{\mathrm{lb}}}^{\mathrm W,\circ}\rangle
 &=c_0\nu\sqrt {J_{\mathrm{lb}}}a_j(\varphi)+\frac{c_0\nu}{\sqrt {J_{\mathrm{lb}}}}a^{\mathrm{cap}}(\varphi)
 \ge\frac{c_0\nu}{\sqrt {J_{\mathrm{lb}}}}a^{\mathrm{cap}}(\varphi),\\
 \langle \overline H_{\varphi,J_{\mathrm{lb}}}-\overline H_{h,J_{\mathrm{lb}}},b_0^{\mathrm W,\circ}\rangle
 &=c_0a^{\mathrm{rem}}(\varphi).
\end{align*}
Since $a_j(h)=0$ for at least $J_{\mathrm{lb}}/4$ indices $j$, applying Bessel's inequality to the corresponding $b_{j,J_{\mathrm{lb}}}^{\mathrm W,\circ}$ and to $b_0^{\mathrm W,\circ}$ gives
\begin{align*}
 \|\overline H_{\varphi,J_{\mathrm{lb}}}-\overline H_{h,J_{\mathrm{lb}}}\|_{L^2(W)}^2
 &\ge c_0^2\{(\nu^2/4)a^{\mathrm{cap}}(\varphi)^2+a^{\mathrm{rem}}(\varphi)^2\}\\
 &\ge \frac{c_0^2\nu^2}{8}
                \{a^{\mathrm{cap}}(\varphi)+a^{\mathrm{rem}}(\varphi)\}^2
 \ge\frac{c_0^2c_D^2}{8}\nu^2\Delta^2\delta_{J_{\mathrm{lb}}}^2,
\end{align*}
where the second inequality follows from $\nu\le1$ and $a^2+b^2\ge(a+b)^2/2$, and the last inequality follows from \eqref{eq:gen-cap-rem-lower}. Taking square roots, applying \eqref{eq:gen-moment}, and taking the infimum over $\varphi\in\mathcal H_0$ in \eqref{eq:conditional_moment_distance}, we obtain
\begin{equation}\label{eq:gen-full-separation}
 d_{\mathbb P}(\mathcal H_0,\mathcal I(\mathbb P))\ge\frac{c_\tau c_0c_D}{|\mathcal X|\sqrt8}\nu\Delta\delta_{J_{\mathrm{lb}}}.
\end{equation}

\subsection{Proof of Lemma~\ref{lem:general-boundary}}

\begin{proof}
We construct null and alternative structural functions and compare the resulting mixture distributions. We use the construction in Sections~\ref{sec:explicit-profiles}--\ref{sec:gen-response} with $m=d_{\mathrm R}$. For an integer $L\ge1$, let $\Delta=\Delta_L=(4L^2)^{-1}$ and set
\[
 \delta_{J_{\mathrm{lb}}}=a_0J_{\mathrm{lb}}^{-p_{\mathrm R}/d_{\mathrm R}},\qquad
 \nu=\tfrac14J_{\mathrm{lb}}^{-(p_w/d_w-p_{\mathrm R}/d_{\mathrm R})_+}.
\]
Here $a_0$ is a fixed positive constant satisfying $a_0\le\min\{1,\delta_0\}$, whose value will be chosen below. By the choice of $\nu$ and $\delta_{J_{\mathrm{lb}}}$, we have
$\nu \delta_{J_{\mathrm{lb}}} J_{\mathrm{lb}}^{p_w/d_w} =\tfrac{a_0}{4}J_{\mathrm{lb}}^{p_w/d_w-p_{\mathrm R}/d_{\mathrm R} -(p_w/d_w-p_{\mathrm R}/d_{\mathrm R})_+} \le a_0/4.$
Thus \eqref{eq:gen-full-smooth} bounds $\|m_{\mathbb P}(\cdot;\varphi)\|_{H^{p_w}(\mathcal W)}$ uniformly over $J_{\mathrm{lb}}$, $h\in\mathcal H$, and $\varphi\in\mathcal H_0$. The design in Section~\ref{sec:gen-design} has a positive joint density and uniform marginals on $\mathcal X$ and $\mathcal W$. For every law $\mathbb P$ constructed with $h\in\mathcal H$, \eqref{eq:gen-response-density} gives $f_{\mathbb P}(y\mid x,w)\le\max\{1,3c_\tau/2\}$, and \eqref{eq:gen-moment} gives $m_{\mathbb P}(\cdot;h)=0$.

Recall that $v$ is the fixed smooth function from Assumption~\ref{ass:minimax_canonical_primitives}(ii), with $\int_{\mathcal D}|v|\,dx=1$. For a coefficient vector $\theta=(\theta_1,\ldots,\theta_{J_{\mathrm{lb}}})\in\R^{J_{\mathrm{lb}}}$, write $\bar\theta=J_{\mathrm{lb}}^{-1}\sum_{j=1}^{J_{\mathrm{lb}}}\theta_j$. Recall from Lemma~\ref{lem:priors} that $\mu_{0,L}$ is supported on $[0,1]$, whereas $\mu_{1,L}$ assigns positive mass to $-\Delta$. To keep the local perturbations nonnegative as required by Assumption~\ref{ass:minimax_canonical_primitives}(i), we use $\theta_j$ for $\theta_j\in[0,1]$ in the null construction and $\theta_j+\Delta$ for $\theta_j\in[-\Delta,1]$ in the alternative construction. In particular, $\theta_j=-\Delta$ gives a zero coefficient in the alternative construction, as needed for \eqref{eq:gen-full-separation}. For $x^{(1)}\in\R^{d_{\mathrm R}}$, define
\begin{align}
 g^0_\theta(x^{(1)})&=\delta_{J_{\mathrm{lb}}}\sum_{j=1}^{J_{\mathrm{lb}}}\theta_jb_{j,J_{\mathrm{lb}}}^{\mathrm X}(x^{(1)})+\delta_{J_{\mathrm{lb}}}(3-\bar\theta)b_0^{\mathrm X}(x^{(1)}),
                   &&\theta\in[0,1]^{J_{\mathrm{lb}}},\notag \\
 g^1_\theta(x^{(1)})&=\delta_{J_{\mathrm{lb}}}\sum_{j=1}^{J_{\mathrm{lb}}}(\theta_j+\Delta)b_{j,J_{\mathrm{lb}}}^{\mathrm X}(x^{(1)})\notag \\
 &\quad+\delta_{J_{\mathrm{lb}}}\left(3-\bar\theta-\Delta-\Delta\int_{\mathcal D}v\,dx\right)b_0^{\mathrm X}(x^{(1)}),
                   &&\theta\in[-\Delta,1]^{J_{\mathrm{lb}}}.
\label{eq:gen-structural-families}
\end{align}
The functions $g^0_\theta$ and $g^1_\theta$ in \eqref{eq:gen-structural-families} are smooth on $\R^{d_{\mathrm R}}$ and have compact support in $\mathcal X^{(1)}$. For $g^0_\theta$, the coefficients of $b_{j,J_{\mathrm{lb}}}^{\mathrm X}$ divided by $\delta_{J_{\mathrm{lb}}}$ lie in $[0,1]$, and the coefficient of $b_0^{\mathrm X}$ divided by $\delta_{J_{\mathrm{lb}}}$ lies in $[2,3]$. For $g^1_\theta$, the corresponding coefficient ranges are $[0,5/4]$ and $[3/2,13/4]$, because $\Delta\le1/4$ and $\left|\int_{\mathcal D}v\,dx\right|\le1$. Thus both functions are nonnegative.

Let $C_{p_{\mathrm R}}$ be the constant in the $H^{p_{\mathrm R}}$ bound \eqref{eq:explicit-structural-scaling} and $C_r$ the constant in the $C^r$ bound \eqref{eq:explicit-structural-cr}. Set
$C_g=2\left(C_{p_{\mathrm R}}+C_r+\|b_0^{\mathrm X}\|_{H^{p_{\mathrm R}}(\R^{d_{\mathrm R}})} +\|b_0^{\mathrm X}\|_{C^r(\R^{d_{\mathrm R}})}\right).$
The fixed auxiliary bump function $b_0^{\mathrm X}$ is smooth, so $C_g$ is finite and independent of $J_{\mathrm{lb}},L$. For $i\in\{0,1\}$, applying \eqref{eq:explicit-structural-scaling} and \eqref{eq:explicit-structural-cr} to \eqref{eq:gen-structural-families} and using the triangle inequality gives
\begin{align}
 &\|g^i_\theta\|_{H^{p_{\mathrm R}}(\R^{d_{\mathrm R}})}+\|g^i_\theta\|_{C^r(\R^{d_{\mathrm R}})}
 \le\frac{5\delta_{J_{\mathrm{lb}}}}{4}\left(C_{p_{\mathrm R}}J_{\mathrm{lb}}^{p_{\mathrm R}/d_{\mathrm R}}
                           +C_rJ_{\mathrm{lb}}^{r/d_{\mathrm R}}\right)\notag \\
 &\qquad+\frac{13\delta_{J_{\mathrm{lb}}}}{4}\left(\|b_0^{\mathrm X}\|_{H^{p_{\mathrm R}}(\R^{d_{\mathrm R}})}+\|b_0^{\mathrm X}\|_{C^r(\R^{d_{\mathrm R}})}\right)\le2C_g a_0,
\label{eq:boundary-local-norm}
\end{align}
where the last inequality uses $r\le p_{\mathrm R}$, $J_{\mathrm{lb}}\ge1$, and $\delta_{J_{\mathrm{lb}}}=a_0J_{\mathrm{lb}}^{-p_{\mathrm R}/d_{\mathrm R}}$. Recall that $C$ and $c_{\mathrm{loc}}$ are the fixed positive constants in Assumption~\ref{ass:minimax_canonical_primitives}(i). Choose
\[
 a_0=\min\left\{1,\delta_0,\frac{c_{\mathrm{loc}}}{4C_g},
 \frac{R-\|h_\star\|_{H^{p_x}(\mathcal X)}}
      {2(2CC_g+\|v\|_{H^{p_x}(\mathcal X)})}\right\}>0.
\]
Here $a_0>0$ since $\|h_\star\|_{H^{p_x}(\mathcal X)}<R$. By \eqref{eq:boundary-local-norm}, $\|g^i_\theta\|_{H^{p_{\mathrm R}}(\R^{d_{\mathrm R}})}+\|g^i_\theta\|_{C^r(\R^{d_{\mathrm R}})}$ is at most $2C_ga_0\le c_{\mathrm{loc}}/2$. Since the coefficients in \eqref{eq:gen-structural-families} are nonnegative, both $g^0_\theta$ and $g^1_\theta$ satisfy the nonnegativity and norm restrictions in Assumption~\ref{ass:minimax_canonical_primitives}(i). For each $g^i_\theta$, $i=0,1$, choose a corresponding $h_{g^i_\theta}\in\mathcal H_0$ supplied by Assumption~\ref{ass:minimax_canonical_primitives}(i), and set
$h^0_\theta=h_{g^0_\theta}$ and $h^1_\theta=h_{g^1_\theta}+\Delta\delta_{J_{\mathrm{lb}}} v$.
Then
\[
\begin{aligned}
 \|h^1_\theta-h_\star\|_{H^{p_x}(\mathcal X)}
 &\le C\|g^1_\theta\|_{H^{p_{\mathrm R}}(\R^{d_{\mathrm R}})}
       +\Delta\delta_{J_{\mathrm{lb}}}\|v\|_{H^{p_x}(\mathcal X)}\\
 &\le a_0(2CC_g+\|v\|_{H^{p_x}(\mathcal X)})
 \le\frac{R-\|h_\star\|_{H^{p_x}(\mathcal X)}}{2},
\end{aligned}
\]
where the first inequality uses Assumption~\ref{ass:minimax_canonical_primitives}(i) and the triangle inequality, the second uses \eqref{eq:boundary-local-norm}, $\Delta\le1/4$, and $\delta_{J_{\mathrm{lb}}}\le a_0$, and the last follows from the choice of $a_0$.
Consequently, the triangle inequality gives $\|h^1_\theta\|_{H^{p_x}(\mathcal X)}\le (R+\|h_\star\|_{H^{p_x}(\mathcal X)})/2<R$, so $h^1_\theta\in\mathcal H$ for every $\theta\in[-\Delta,1]^{J_{\mathrm{lb}}}$.

\paragraph{Computing the observation laws.}
Let $\mathbb P^i_{\theta,J_{\mathrm{lb}}}$ be the law constructed in \eqref{eq:gen-response-density} with $h=h^i_\theta$, for $i=0,1$.
By the construction in \eqref{eq:gen-cdf} and
\eqref{eq:gen-response-density}, the law $\mathbb P$
depends on $h$ only through $\overline H_{h,J_{\mathrm{lb}}}$.
It therefore suffices to compute $\overline H_{h^i_\theta,J_{\mathrm{lb}}}$,
$i=0,1$, using \eqref{eq:gen-coefficients}.
Since $H_{J_{\mathrm{lb}}}(x,w,h(x))=0$ for
$x\notin\mathcal C_2\cup\mathcal D\cup\bigcup_{j=1}^{J_{\mathrm{lb}}}E_{j,1}$,
we only need the values of $h^i_\theta$
on $\mathcal C_2$, $\mathcal D$, and $E_{j,1}$,
$j=1,\ldots,J_{\mathrm{lb}}$.
For each $j=1,\ldots,J_{\mathrm{lb}}$ and $x\in E_{j,1}\subset\mathcal X^{(1)}\times\mathcal X^{(2)}$, Assumption~\ref{ass:minimax_canonical_primitives}(i) gives $h_{g^i_\theta}(x)-h_\star(x)=g^i_\theta(x^{(1)})$ for $i=0,1$. Since $v$ is supported in $\mathcal D$ and $E_{j,1}\cap\mathcal D=\varnothing$, we have $v(x)=0$. The disjoint supports of the structural bumps also give $b_0^{\mathrm X}(x^{(1)})=0$ and $b_{k,J_{\mathrm{lb}}}^{\mathrm X}(x^{(1)})=0$ for $k\ne j$. Thus only the $j$th local bump remains in \eqref{eq:gen-structural-families}. Using $h^0_\theta=h_{g^0_\theta}$ and $h^1_\theta=h_{g^1_\theta}+\Delta\delta_{J_{\mathrm{lb}}}v$, we obtain $h^0_\theta(x)-h_\star(x)=\delta_{J_{\mathrm{lb}}}\theta_jb_{j,J_{\mathrm{lb}}}^{\mathrm X}(x^{(1)})$ and $h^1_\theta(x)-h_\star(x)=\delta_{J_{\mathrm{lb}}}(\theta_j+\Delta)b_{j,J_{\mathrm{lb}}}^{\mathrm X}(x^{(1)})$. For $h^0_\theta$, $0\le\theta_j\le1$, and for $h^1_\theta$, $0\le\theta_j+\Delta\le1+\Delta\le5/4$. Both differences therefore lie in $[0,(5/4)\delta_{J_{\mathrm{lb}}}\|b_{1,J_{\mathrm{lb}}}^{\mathrm X}\|_\infty]$, below the upper bound $4\delta_{J_{\mathrm{lb}}}\|b_{1,J_{\mathrm{lb}}}^{\mathrm X}\|_\infty$ in the second branch of \eqref{eq:gen-threshold}. Hence $H_{J_{\mathrm{lb}}}(x,w,h^i_\theta(x))=h^i_\theta(x)-h_\star(x)$ for $i=0,1$ and every $w\in\mathcal W$, $x\in E_{j,1}$. Integrating over $E_{j,1}$ gives $a_j(h^i_\theta)=\delta_{J_{\mathrm{lb}}}(\theta_j+i\Delta)/J_{\mathrm{lb}}$, since $\int_{E_{j,1}} b_{j,J_{\mathrm{lb}}}^{\mathrm X}(x^{(1)})\,dx=1/J_{\mathrm{lb}}$.

For $x\in\mathcal C_2\subset\mathcal X^{(1)}\times\mathcal X^{(2)}$, Assumption~\ref{ass:minimax_canonical_primitives}(i) gives $h_{g^i_\theta}(x)-h_\star(x)=g^i_\theta(x^{(1)})$ for $i=0,1$. Here $v$ and all local bumps vanish, so only the multiple of $b_0^{\mathrm X}$ in \eqref{eq:gen-structural-families} remains in $h^i_\theta-h_\star$. Also, $H_{J_{\mathrm{lb}}}(x,w,h^i_\theta(x))=h^i_\theta(x)-h_\star(x)$ for $i=0,1$, and $\int_{\mathcal C_2}b_0^{\mathrm X}(x^{(1)})\,dx=1$.

For $x\in\mathcal D$, Assumption~\ref{ass:minimax_canonical_primitives}(i) gives $h^i_\theta(x)=h_\star(x)+i\Delta\delta_{J_{\mathrm{lb}}}v(x)$. Since $|v(x)|<M$ and $\int_{\mathcal D}|v|\,dx=1$, the definitions of $H_{\Delta\delta_{J_{\mathrm{lb}}}}^{\mathrm{cap}}$ and $H_{\Delta\delta_{J_{\mathrm{lb}}}}^{\mathrm{rem}}$ give $a^{\mathrm{cap}}(h^i_\theta)=(1-i)\Delta\delta_{J_{\mathrm{lb}}}$ and $a^{\mathrm{rem}}(h^i_\theta)=0$. Combining the calculations on $E_{j,1}$, $\mathcal C_2$, and $\mathcal D$, we obtain, for $i\in\{0,1\}$ and $j=1,\ldots,J_{\mathrm{lb}}$,
\begin{align}
 &a_j(h^i_\theta)=\delta_{J_{\mathrm{lb}}}(\theta_j+i\Delta)/J_{\mathrm{lb}},\qquad
 \int_{\mathcal C_2}(h^i_\theta-h_\star)\,dx
   =\delta_{J_{\mathrm{lb}}}\left[3-\bar\theta-i\Delta\left(1+\int_{\mathcal D}v\,dx\right)\right],\notag \\
 &\int_{\mathcal D}(h^i_\theta-h_\star)\,dx
   =i\Delta\delta_{J_{\mathrm{lb}}}\int_{\mathcal D}v\,dx,\qquad
 a^{\mathrm{cap}}(h^i_\theta)=(1-i)\Delta\delta_{J_{\mathrm{lb}}},\qquad
 a^{\mathrm{rem}}(h^i_\theta)=0.
\label{eq:gen-family-coefficients}
\end{align}
For $i=0,1$, \eqref{eq:gen-family-coefficients} gives
\begin{align*}
 &\sum_{j=1}^{J_{\mathrm{lb}}}a_j(h^i_\theta)+\int_{\mathcal C_2}(h^i_\theta-h_\star)\,dx
                    +\int_{\mathcal D}(h^i_\theta-h_\star)\,dx=3\delta_{J_{\mathrm{lb}}},\\
 &J_{\mathrm{lb}}a_j(h^i_\theta)-\sum_{k=1}^{J_{\mathrm{lb}}}a_k(h^i_\theta)=\delta_{J_{\mathrm{lb}}}(\theta_j-\bar\theta),\qquad j=1,\ldots,J_{\mathrm{lb}}.
\end{align*}
By \eqref{eq:gen-coefficients}, $\overline H_{h^0_\theta,J_{\mathrm{lb}}}(w)$ and $\overline H_{h^1_\theta,J_{\mathrm{lb}}}(w)$ both have constant term $3\delta_{J_{\mathrm{lb}}}$ and the same coefficient of $b_{j,J_{\mathrm{lb}}}^{\mathrm W}(w)$ for each $j\in\{1,\ldots,J_{\mathrm{lb}}\}$. Also, $J_{\mathrm{lb}}a_j(h^i_\theta)+a^{\mathrm{cap}}(h^i_\theta)=\delta_{J_{\mathrm{lb}}}\{\theta_j+i\Delta+(1-i)\Delta\}=\delta_{J_{\mathrm{lb}}}(\theta_j+\Delta)$. Substitution into \eqref{eq:gen-coefficients} yields
\begin{equation}\label{eq:gen-affine}
 \overline H_{h^i_\theta,J_{\mathrm{lb}}}(w)
 =3\delta_{J_{\mathrm{lb}}}+\frac{\nu \delta_{J_{\mathrm{lb}}}}{2}\sum_{j=1}^{J_{\mathrm{lb}}}(\theta_j-\bar\theta)b_{j,J_{\mathrm{lb}}}^{\mathrm W}(w)
       +\frac{c_0\nu\delta_{J_{\mathrm{lb}}}}{\sqrt {J_{\mathrm{lb}}}}\sum_{j=1}^{J_{\mathrm{lb}}}(\theta_j+\Delta)b_{j,J_{\mathrm{lb}}}^{\mathrm W,\circ}(w),\qquad i=0,1,
\end{equation}
for $\theta\in[0,1]^{J_{\mathrm{lb}}}$ when $i=0$ and $\theta\in[-\Delta,1]^{J_{\mathrm{lb}}}$ when $i=1$. For $h^0_\theta$, the additional $\Delta$ in the $b_{j,J_{\mathrm{lb}}}^{\mathrm W,\circ}$ coefficient comes from $a^{\mathrm{cap}}(h^0_\theta)=\Delta\delta_{J_{\mathrm{lb}}}$. For $h^1_\theta$, it comes from $a_j(h^1_\theta)=\delta_{J_{\mathrm{lb}}}(\theta_j+\Delta)/J_{\mathrm{lb}}$.

For $y\in[-B,B]$, the density in \eqref{eq:gen-response-density} is $c_\tau\partial_yH_{J_{\mathrm{lb}}}(x,w,y)$ and does not depend on $h$. The tail masses depend on $h$ only through $\overline H_{h,J_{\mathrm{lb}}}(w)$. Equation~\eqref{eq:gen-affine} therefore gives $\mathbb P^0_{\theta,J_{\mathrm{lb}}}=\mathbb P^1_{\theta,J_{\mathrm{lb}}}$ for $\theta\in[0,1]^{J_{\mathrm{lb}}}$.

\paragraph{Mixture distributions and total variation.}
We use the method of two fuzzy hypotheses in \citet{tsybakov2009Introduction} to obtain the testing lower bound. To this end, we construct two mixture distributions and bound their total variation distance. By Lemma~\ref{lem:priors}, $\mu_{0,L}$ is supported on $[0,1]$ and $\mu_{1,L}$ on $[0,1]\cup\{-\Delta\}$. For $i=0,1$, draw the coefficients $\theta_1,\ldots,\theta_{J_{\mathrm{lb}}}$ independently from $\mu_{i,L}$ and average the sample law $(\mathbb P^i_{\theta,J_{\mathrm{lb}}})^{\otimes n}$ over these draws. This defines the mixtures
\[
 \mathbb M_{0,n}=\int(\mathbb P^0_{\theta,J_{\mathrm{lb}}})^{\otimes n}\,d\mu_{0,L}^{\otimes J_{\mathrm{lb}}}(\theta)
         =\int(\mathbb P^1_{\theta,J_{\mathrm{lb}}})^{\otimes n}\,d\mu_{0,L}^{\otimes J_{\mathrm{lb}}}(\theta), \quad
 \mathbb M_{1,n}=\int(\mathbb P^1_{\theta,J_{\mathrm{lb}}})^{\otimes n}\,d\mu_{1,L}^{\otimes J_{\mathrm{lb}}}(\theta).
\]
Since $h^0_\theta\in\mathcal H_0$ for every $\theta\in[0,1]^{J_{\mathrm{lb}}}$, $\mathbb M_{0,n}$ is a mixture of null distributions. Writing $\mathbb M_{0,n}$ in terms of $\mathbb P^1_{\theta,J_{\mathrm{lb}}}$ allows us to compare $\mathbb M_{0,n}$ and $\mathbb M_{1,n}$ using the same family $(\mathbb P^1_{\theta,J_{\mathrm{lb}}})^{\otimes n}$, with different distributions of $\theta$.

Write $\operatorname{TV}(\mathbb P,\widetilde{\mathbb P})=\tfrac12\int|d\mathbb P-d\widetilde{\mathbb P}|$ for total variation distance. We compare $\mathbb M_{0,n}$ and $\mathbb M_{1,n}$ by changing the distribution of one coefficient $\theta_j$ at a time. For each $j\in\{1,\ldots,J_{\mathrm{lb}}\}$, hold $\theta_k\in[-\Delta,1]$, $k\ne j$, fixed, and let $\mathbb P_{j,t}$ denote $\mathbb P^1_{\theta,J_{\mathrm{lb}}}$ with $\theta_j=t$. Thus $\int\mathbb P_{j,t}^{\otimes n}\,d\mu_{0,L}(t)$ and $\int\mathbb P_{j,t}^{\otimes n}\,d\mu_{1,L}(t)$ are the distributions of the sample when only the distribution of the $j$th coefficient is changed.

To relate these distributions to $\mathbb M_{0,n}$ and $\mathbb M_{1,n}$, consider a sequence of $J_{\mathrm{lb}}+1$ mixture distributions generated by $\mu_{1,L}^{\otimes j}\otimes\mu_{0,L}^{\otimes(J_{\mathrm{lb}}-j)}$, $j=0,\ldots,J_{\mathrm{lb}}$, within the family $(\mathbb P^1_{\theta,J_{\mathrm{lb}}})^{\otimes n}$. Consecutive mixtures differ only in the distribution of one coefficient. We obtain
\begin{align}
 &\operatorname{TV}(\mathbb M_{0,n},\mathbb M_{1,n})\notag \\
 &\quad\le\sum_{j=1}^{J_{\mathrm{lb}}}\int
 \operatorname{TV}\!\left(\int\mathbb P_{j,t}^{\otimes n}\,d\mu_{0,L}(t),
                         \int\mathbb P_{j,t}^{\otimes n}\,d\mu_{1,L}(t)\right)
 \prod_{k<j}d\mu_{1,L}(\theta_k)\prod_{k>j}d\mu_{0,L}(\theta_k)\notag \\
 &\quad\le\sum_{j=1}^{J_{\mathrm{lb}}}
 \sup_{\theta_k\in[-\Delta,1],\,k\ne j}
 \operatorname{TV}\!\left(\int\mathbb P_{j,t}^{\otimes n}\,d\mu_{0,L}(t),
                         \int\mathbb P_{j,t}^{\otimes n}\,d\mu_{1,L}(t)\right),
\label{eq:gen-mixture-coordinate-reduction}
\end{align}
where the first inequality uses the triangle inequality and convexity of total variation, and the second bounds each average by the supremum over the remaining coefficients.
Thus, by \eqref{eq:gen-mixture-coordinate-reduction}, it suffices to bound $\operatorname{TV}\!\left(\int\mathbb P_{j,t}^{\otimes n}\,d\mu_{0,L}(t),
\int\mathbb P_{j,t}^{\otimes n}\,d\mu_{1,L}(t)\right)$ uniformly over $\theta_k\in[-\Delta,1]$, $k\ne j$.

Fix $j$ and the coefficients $\theta_k$, $k\ne j$, and use $\mathbb P_{j,0}^{\otimes n}$ as the reference law. By \eqref{eq:gen-response-density}, changing $t$ affects only the two strictly positive tail weights, so $\mathbb P_{j,t}$ is absolutely continuous with respect to $\mathbb P_{j,0}$ for every $t\in[-\Delta,1]$. We obtain
\begin{align}
 &\operatorname{TV}\!\left(\int\mathbb P_{j,t}^{\otimes n}\,d\mu_{0,L}(t),
                         \int\mathbb P_{j,t}^{\otimes n}\,d\mu_{1,L}(t)\right)=\frac12\mathbb E_{\mathbb P_{j,0}^{\otimes n}}\!\left[
       \left|\int\frac{d\mathbb P_{j,t}^{\otimes n}}{d\mathbb P_{j,0}^{\otimes n}}
                  \,d(\mu_{0,L}-\mu_{1,L})(t)\right|\right]\notag \\
 &\quad\le\frac12\left(\mathbb E_{\mathbb P_{j,0}^{\otimes n}}\!\left[
       \left\{\int\frac{d\mathbb P_{j,t}^{\otimes n}}{d\mathbb P_{j,0}^{\otimes n}}
                  \,d(\mu_{0,L}-\mu_{1,L})(t)\right\}^{2}\right]\right)^{1/2},
\label{eq:gen-mixture-tv-l2}
\end{align}
where the equality uses the definition of total variation and the identity $\frac{d\{\int\mathbb P_{j,t}^{\otimes n}\,d\mu_{i,L}(t)\}}{d\mathbb P_{j,0}^{\otimes n}}=\int\frac{d\mathbb P_{j,t}^{\otimes n}}{d\mathbb P_{j,0}^{\otimes n}}\,d\mu_{i,L}(t)$, valid for $i=0,1$ by Fubini's theorem, and the inequality uses Cauchy--Schwarz.
We now compute the likelihood ratios and bound the second moment in \eqref{eq:gen-mixture-tv-l2}. Write $f_{j,0}(y\mid x,w)$ for the conditional density of $Y$ given $X=x$ and $W=w$ under $\mathbb P_{j,0}$. When we replace $\theta_j=0$ by $\theta_j=t$, $\bar\theta$ changes by $t/J_{\mathrm{lb}}$. Thus, in \eqref{eq:gen-affine}, $\theta_k-\bar\theta$ changes by $t\{\mathds{1}(k=j)-1/J_{\mathrm{lb}}\}$ and $\theta_k+\Delta$ changes by $t\mathds{1}(k=j)$. In \eqref{eq:gen-cdf}, we subtract $c_\tau\overline H_{h^1_\theta,J_{\mathrm{lb}}}(w)/|\mathcal X|$ at both $y=-B$ and $y=B$. Since the tail probabilities in \eqref{eq:gen-response-density} are $F_{\mathbb P_{j,t}}(-B\mid x,w)$ and $1-F_{\mathbb P_{j,t}}(B\mid x,w)$, the change in the conditional density is proportional to $f_+(y)-f_-(y)$. Dividing by $f_{j,0}(y\mid x,w)$, we obtain
\begin{align*}
      &\frac{d\mathbb P_{j,t}}{d\mathbb P_{j,0}}(Y_i,X_i,W_i)=1+tU_i,\\
      &U_i=\frac{c_\tau\{f_+(Y_i)-f_-(Y_i)\}}
                {|\mathcal X|f_{j,0}(Y_i\mid X_i,W_i)}\left[\frac{\nu \delta_{J_{\mathrm{lb}}}}{2}\left\{b_{j,J_{\mathrm{lb}}}^{\mathrm W}(W_i)-J_{\mathrm{lb}}^{-1}\sum_{k=1}^{J_{\mathrm{lb}}}b_{k,J_{\mathrm{lb}}}^{\mathrm W}(W_i)\right\}
                                  +\frac{c_0\nu\delta_{J_{\mathrm{lb}}}}{\sqrt {J_{\mathrm{lb}}}}b_{j,J_{\mathrm{lb}}}^{\mathrm W,\circ}(W_i)\right].
\end{align*}
The common factor $f_{X,W,J_{\mathrm{lb}}}(X_i,W_i)$ cancels from the likelihood ratio. If $f_{j,0}(Y_i\mid X_i,W_i)=0$, the conditional densities under every $\mathbb P_{j,t}$ also vanish at $(Y_i,X_i,W_i)$, and we set $U_i=0$ at these points. Under $\mathbb P_{j,0}^{\otimes n}$, the $U_i$ are independent and identically distributed. Independence of the observations also gives $\frac{d\mathbb P_{j,t}^{\otimes n}}{d\mathbb P_{j,0}^{\otimes n}}=\prod_{i=1}^n(1+tU_i)$. Thus the integral in \eqref{eq:gen-mixture-tv-l2} is $\int\prod_{i=1}^n(1+tU_i)\,d(\mu_{0,L}-\mu_{1,L})(t)$. To calculate its second moment, we first establish the mean and second-moment bounds for $U_i$.

Taking the conditional expectation under $\mathbb P_{j,0}$ given $X_i,W_i$ cancels the density $f_{j,0}(y\mid X_i,W_i)$ in the denominator of $U_i$. Since $\int_{\mathbb R}\{f_+(y)-f_-(y)\}\,dy=1-1=0$, we obtain $\mathbb E_{\mathbb P_{j,0}}[U_i\mid X_i,W_i]=0$, and hence $\mathbb E_{\mathbb P_{j,0}}U_i=0$ by iterated expectations.

Since $\|b_{k,J_{\mathrm{lb}}}^{\mathrm W}\|_{L^2(W)}=\|b_{j,J_{\mathrm{lb}}}^{\mathrm W}\|_{L^2(W)}$ for every $k=1,\ldots,J_{\mathrm{lb}}$ and the supports are pairwise disjoint,
\[
 \left\|b_{j,J_{\mathrm{lb}}}^{\mathrm W}-J_{\mathrm{lb}}^{-1}\sum_{k=1}^{J_{\mathrm{lb}}}b_{k,J_{\mathrm{lb}}}^{\mathrm W}\right\|_{L^2(W)}^2
 =(1-J_{\mathrm{lb}}^{-1})\|b_{j,J_{\mathrm{lb}}}^{\mathrm W}\|_{L^2(W)}^2\le J_{\mathrm{lb}}^{-1},
\]
where the inequality uses \eqref{eq:explicit-instrument-l2-bounds}.
By \eqref{eq:gen-response-density}, $f_{j,0}(y\mid x,w)\ge\tau/2$ for $y\in[-B-2,-B-1]$ and $f_{j,0}(y\mid x,w)\ge(1-\tau)/2$ for $y\in[B+1,B+2]$, for every $(x,w)\in\mathcal X\times\mathcal W$. Also, by the definitions of $f_+$ and $f_-$, $U_i=0$ when $Y_i$ lies outside these two intervals. Integrating $U_i^2$ over the two intervals, using the fact that $W$ is uniformly distributed on $\mathcal W$, and applying the triangle inequality with $\|b_{j,J_{\mathrm{lb}}}^{\mathrm W,\circ}\|_{L^2(W)}=1$ therefore gives
\begin{equation}\label{eq:gen-coordinate-second-moment}
 \mathbb E_{\mathbb P_{j,0}}U_i^2
 \le\frac{2c_\tau^2}{|\mathcal X|^2}
       \left(\frac1\tau+\frac1{1-\tau}\right)
       \left(\frac12+c_0\right)^2\frac{\nu^2\delta_{J_{\mathrm{lb}}}^2}{J_{\mathrm{lb}}}
 \le\frac{\nu^2\delta_{J_{\mathrm{lb}}}^2}{32J_{\mathrm{lb}}},
\end{equation}
where the last inequality uses $c_0\le1/8$, $C_H\ge1$, and \eqref{eq:gen-c-tau}. The bound in \eqref{eq:gen-coordinate-second-moment} holds for every admissible $J_{\mathrm{lb}},L$, every $j=1,\ldots,J_{\mathrm{lb}}$, and every choice of $\theta_k\in[-\Delta,1]$, $k\ne j$.

For the second moment in \eqref{eq:gen-mixture-tv-l2}, we have
\begin{align}
 &\mathbb E_{\mathbb P_{j,0}^{\otimes n}}\!\left[
 \left\{\int\prod_{i=1}^n(1+tU_i)\,d(\mu_{0,L}-\mu_{1,L})(t)\right\}^{2}
 \right]\notag \\
 &\quad=\iint\{1+t\widetilde t\mathbb E_{\mathbb P_{j,0}}U_1^2\}^{n}
       \,d(\mu_{0,L}-\mu_{1,L})(t)\,d(\mu_{0,L}-\mu_{1,L})(\widetilde t)\notag \\
 &\quad=\sum_{k=0}^{n}\binom nk(\mathbb E_{\mathbb P_{j,0}}U_1^2)^k
       \left\{\int t^k\,d(\mu_{0,L}-\mu_{1,L})(t)\right\}^{2}\le4\sum_{k=L+1}^{\infty}\frac{(n\mathbb E_{\mathbb P_{j,0}}U_1^2)^k}{k!},
\label{eq:gen-mixture-l2}
\end{align}
where the first equality follows from the finite supports of $\mu_{0,L}$ and $\mu_{1,L}$ and the fact that the $U_i$ are i.i.d.\ with mean zero under $\mathbb P_{j,0}^{\otimes n}$. For the second equality, we expand the $n$th power and integrate $(t\widetilde t)^k$ with respect to $\mu_{0,L}-\mu_{1,L}$ in each variable. For the inequality, Lemma~\ref{lem:priors} gives $\int t^k\,d(\mu_{0,L}-\mu_{1,L})(t)=0$ for $k=0,\ldots,L$, while $|\int t^k\,d(\mu_{0,L}-\mu_{1,L})(t)|\le2$ and $\binom nk\le n^k/k!$ for $k\le n$.
Substituting \eqref{eq:gen-mixture-l2} into \eqref{eq:gen-mixture-tv-l2} gives
\[
 \operatorname{TV}\!\left(\int\mathbb P_{j,t}^{\otimes n}\,d\mu_{0,L}(t),
                         \int\mathbb P_{j,t}^{\otimes n}\,d\mu_{1,L}(t)\right)
 \le\left\{\sum_{k=L+1}^{\infty}\frac{(n\mathbb E_{\mathbb P_{j,0}}U_1^2)^k}{k!}\right\}^{1/2}.
\]
Using \eqref{eq:gen-coordinate-second-moment} in \eqref{eq:gen-mixture-l2} and applying \eqref{eq:gen-mixture-tv-l2} and \eqref{eq:gen-mixture-coordinate-reduction} yields
\begin{equation}\label{eq:gen-mixture-tv-bound}
 \operatorname{TV}(\mathbb M_{0,n},\mathbb M_{1,n})
 \le J_{\mathrm{lb}}\left\{\sum_{k=L+1}^{\infty}\frac{(n\nu^2\delta_{J_{\mathrm{lb}}}^2/(32J_{\mathrm{lb}}))^k}{k!}\right\}^{1/2}.
\end{equation}

\paragraph{Choice of $J_{\mathrm{lb}}$ and $L$.}
By \eqref{eq:gen-mixture-tv-bound}, we need the series starting at $k=L+1$ to be $o(J_{\mathrm{lb}}^{-2})$. We take $L$ of order $\log n$ and choose $J_{\mathrm{lb}}$ so that $n\nu^2\delta_{J_{\mathrm{lb}}}^2/J_{\mathrm{lb}}\le\log n$. For $n\ge3$, set $J_{\mathrm{lb}}=2^{d_{\mathrm R}d_w\left\lceil\frac{\log_2(n/\log n)}{d_{\mathrm R}d_w(2\max\{p_{\mathrm R}/d_{\mathrm R},p_w/d_w\}+1)}\right\rceil}$ and $L=\lceil4\log n\rceil$. Recall that $\delta_{J_{\mathrm{lb}}}=a_0J_{\mathrm{lb}}^{-p_{\mathrm R}/d_{\mathrm R}}$ and $\nu=\tfrac14J_{\mathrm{lb}}^{-(p_w/d_w-p_{\mathrm R}/d_{\mathrm R})_+}$. Then
\begin{gather}
 \left(\frac n{\log n}\right)^{1/(2\max\{p_{\mathrm R}/d_{\mathrm R},p_w/d_w\}+1)}
 \le J_{\mathrm{lb}}<
 2^{d_{\mathrm R}d_w}\left(\frac n{\log n}\right)^{1/(2\max\{p_{\mathrm R}/d_{\mathrm R},p_w/d_w\}+1)},\notag \\
 \frac{c_0\nu\delta_{J_{\mathrm{lb}}}}{\sqrt {J_{\mathrm{lb}}}}=\frac{c_0a_0}{4}J_{\mathrm{lb}}^{-\max\{p_{\mathrm R}/d_{\mathrm R},p_w/d_w\}-1/2}.
\label{eq:boundary-resolution-general}
\end{gather}
The density bound derived from \eqref{eq:gen-response-density}, the bound on $\|m_{\mathbb P}(\cdot;\varphi)\|_{H^{p_w}(\mathcal W)}$ in \eqref{eq:gen-full-smooth}, and the bound on $\|g^i_\theta\|_{H^{p_{\mathrm R}}(\R^{d_{\mathrm R}})}+\|g^i_\theta\|_{C^r(\R^{d_{\mathrm R}})}$ in \eqref{eq:boundary-local-norm} have constants independent of $J_{\mathrm{lb}},L$, and hence of $n$.

To bound the series in \eqref{eq:gen-mixture-tv-bound}, \eqref{eq:boundary-resolution-general} and $a_0\le1$ give
\[
 \frac{n\nu^2\delta_{J_{\mathrm{lb}}}^2}{32J_{\mathrm{lb}}}
 =\frac{a_0^2 n}{512}J_{\mathrm{lb}}^{-2\max\{p_{\mathrm R}/d_{\mathrm R},p_w/d_w\}-1}
 \le\frac{\log n}{32}.
\]
Since $L\ge4\log n$, we have $(\log n)/32\le L/128\le L/(16e)$. Replacing $n\nu^2\delta_{J_{\mathrm{lb}}}^2/(32J_{\mathrm{lb}})$ by $L/(16e)$ in the series in \eqref{eq:gen-mixture-tv-bound}, we obtain
\[
 \sum_{k=L+1}^{\infty}\frac{(L/(16e))^k}{k!}
 =\sum_{k=L+1}^{\infty}\frac{1}{(16e)^k}\frac{L^k}{k!}
 \le (16e)^{-(L+1)}\sum_{k=0}^{\infty}\frac{L^k}{k!}
 =(16e)^{-(L+1)}e^L\le 16^{-(L+1)},
\]
where $(16e)^{-k}\le(16e)^{-(L+1)}$ for every $k\ge L+1$. Taking the square root and multiplying by $J_{\mathrm{lb}}$ in \eqref{eq:gen-mixture-tv-bound} gives
\begin{equation}\label{eq:gen-mixture-tv-vanishing}
 \operatorname{TV}(\mathbb M_{0,n},\mathbb M_{1,n})
 \le J_{\mathrm{lb}}16^{-(L+1)/2}
 \le J_{\mathrm{lb}}n^{-2}\le 1/n\to 0,
\end{equation}
where $16^{-(L+1)/2}\le\exp\{-2(\log n)\log16\}\le n^{-2}$ by $L\ge4\log n$, and \eqref{eq:boundary-resolution-general} gives $J_{\mathrm{lb}}\le n$ for all sufficiently large $n$.

Let $N_-(\theta)=\#\{j\in\{1,\ldots,J_{\mathrm{lb}}\}:\theta_j=-\Delta\}$. Recall from \eqref{eq:gen-family-coefficients} that $a^{\mathrm{cap}}(h^1_\theta)=a^{\mathrm{rem}}(h^1_\theta)=0$ and $a_j(h^1_\theta)=\delta_{J_{\mathrm{lb}}}(\theta_j+\Delta)/J_{\mathrm{lb}}$. In particular, $a_j(h^1_\theta)=0$ whenever $\theta_j=-\Delta$. Therefore \eqref{eq:gen-full-separation} gives
\[
 d_{\mathbb P^1_{\theta,J_{\mathrm{lb}}}}(\mathcal H_0,\mathcal I(\mathbb P^1_{\theta,J_{\mathrm{lb}}}))
 \ge\frac{c_\tau c_0c_D}{|\mathcal X|\sqrt8}\nu \Delta\delta_{J_{\mathrm{lb}}}
 \qquad\text{whenever }N_-(\theta)\ge J_{\mathrm{lb}}/4.
\]

By Lemma~\ref{lem:priors}, $\mu_{1,L}\{-\Delta\}\ge p_*:=2/(1+\cosh1)>1/2$. Under $\mu_{1,L}^{\otimes J_{\mathrm{lb}}}$, the indicators of $\theta_j=-\Delta$ are independent. Hoeffding's inequality \citep[Proposition~2.5]{wainwright2019HighDimensionalStatistics} therefore gives
$\mu_{1,L}^{\otimes J_{\mathrm{lb}}}\{N_-<J_{\mathrm{lb}}/4\}\le e^{-2J_{\mathrm{lb}}(p_*-1/4)^2}\le e^{-J_{\mathrm{lb}}/8}$.
By \eqref{eq:boundary-resolution-general} and $4\log n\le L\le5\log n$ for large $n$,
\[
 \nu \Delta\delta_{J_{\mathrm{lb}}}=\frac{a_0}{16}J_{\mathrm{lb}}^{-\max\{p_{\mathrm R}/d_{\mathrm R},p_w/d_w\}}L^{-2}\asymp\left(\frac n{\log n}\right)^{-\frac{\max\{p_{\mathrm R}/d_{\mathrm R},p_w/d_w\}}{2\max\{p_{\mathrm R}/d_{\mathrm R},p_w/d_w\}+1}}
                  (\log n)^{-2}
 =\delta_n^{\mathrm B}.
\]
Choose a constant $c>0$, independent of $n$, such that $c\delta_n^{\mathrm B}\le\frac{c_\tau c_0c_D}{|\mathcal X|\sqrt8}\nu\Delta\delta_{J_{\mathrm{lb}}}$ for all sufficiently large $n$. Such a choice is possible because $\nu\Delta\delta_{J_{\mathrm{lb}}}\asymp\delta_n^{\mathrm B}$.

Split the integral defining $\mathbb E_{\mathbb M_{1,n}}(1-\mathtt T_n)$ over $\{\theta:N_-(\theta)\ge J_{\mathrm{lb}}/4\}$ and its complement. If $N_-(\theta)\ge J_{\mathrm{lb}}/4$, then $d_{\mathbb P^1_{\theta,J_{\mathrm{lb}}}}(\mathcal H_0,\mathcal I(\mathbb P^1_{\theta,J_{\mathrm{lb}}}))\ge c\delta_n^{\mathrm B}$. The set $\{\theta:N_-(\theta)<J_{\mathrm{lb}}/4\}$ has $\mu_{1,L}^{\otimes J_{\mathrm{lb}}}$-probability at most $e^{-J_{\mathrm{lb}}/8}$. Hence, for every test,
\[
 \mathbb E_{\mathbb M_{1,n}}(1-\mathtt T_n)
 \le
 \sup_{\mathbb P\in\mathcal P_1(c\delta_n^{\mathrm B})}
       \mathbb E_{\mathbb P^{\otimes n}}(1-\mathtt T_n)+e^{-J_{\mathrm{lb}}/8}.
\]
Since $h^0_\theta\in\mathcal H_0$ for every $\theta\in[0,1]^{J_{\mathrm{lb}}}$, we have $\sup_{\mathbb P\in\mathcal P_0}\mathbb E_{\mathbb P^{\otimes n}}\mathtt T_n\ge\mathbb E_{\mathbb M_{0,n}}\mathtt T_n$. Combining the bounds on $\mathbb E_{\mathbb M_{0,n}}\mathtt T_n$ and $\mathbb E_{\mathbb M_{1,n}}(1-\mathtt T_n)$, we have
\begin{align*}
 &\sup_{\mathbb P\in\mathcal P_0}\mathbb E_{\mathbb P^{\otimes n}}\mathtt T_n
 +\sup_{\mathbb P\in\mathcal P_1(c\delta_n^{\mathrm B})}
       \mathbb E_{\mathbb P^{\otimes n}}(1-\mathtt T_n)\\
 &\quad\ge
 \mathbb E_{\mathbb M_{0,n}}\mathtt T_n+\mathbb E_{\mathbb M_{1,n}}(1-\mathtt T_n)-e^{-J_{\mathrm{lb}}/8}\ge1-\operatorname{TV}(\mathbb M_{0,n},\mathbb M_{1,n})-e^{-J_{\mathrm{lb}}/8}=1-o(1),
\end{align*}
where the last inequality uses $|\mathbb E_{\mathbb M_{1,n}}\mathtt T_n-\mathbb E_{\mathbb M_{0,n}}\mathtt T_n|\le\operatorname{TV}(\mathbb M_{0,n},\mathbb M_{1,n})$ for $0\le\mathtt T_n\le1$, and the final equality follows from \eqref{eq:gen-mixture-tv-vanishing} and $J_{\mathrm{lb}}\to\infty$.
The test $\mathtt T_n\equiv0$ shows that the infimum of the error sum over tests is at most one. Together with the lower bound $1-o(1)$, this proves convergence to one. This completes the proof.
\end{proof}

\subsection{Proof of Lemma~\ref{lem:general-dense}}

\begin{proof}
Recall that $h_\star\in\mathcal H_0$ is the fixed function in Assumption~\ref{ass:minimax_canonical_primitives}, with $\|h_\star\|_{H^{p_x}(\mathcal X)}<R$. As in the proof of Lemma~\ref{lem:general-boundary}, we construct alternative structural functions and average their corresponding sample laws to form a mixture distribution. We then bound the total variation distance between this mixture and $\mathbb P_{\star,J_{\mathrm{lb}}}^{\otimes n}$, where $\mathbb P_{\star,J_{\mathrm{lb}}}$ is the law constructed in \eqref{eq:gen-response-density} with $h=h_\star$. We use the construction in Sections~\ref{sec:explicit-profiles}--\ref{sec:gen-response} with $m=d_x$, so $x_{1:m}=x$. Recall that $v$ is the fixed smooth function from Assumption~\ref{ass:minimax_canonical_primitives}(ii), with $\int_{\mathcal D}|v|\,dx=1$. Set
\begin{equation}\label{eq:dense-eta0}
 \eta_0=\min\left\{1,\delta_0,
 \frac{R-\|h_\star\|_{H^{p_x}(\mathcal X)}}
 {2\{2C_{p_x}+2\|b_0^{\mathrm X}\|_{H^{p_x}(\R^{d_x})}+\|v\|_{H^{p_x}(\mathcal X)}\}}\right\}>0,
\end{equation}
where $C_{p_x}$ is the constant in \eqref{eq:explicit-structural-scaling}. For $0<\eta\le\eta_0$, set $\delta_{J_{\mathrm{lb}}}=\eta J_{\mathrm{lb}}^{-p_x/d_x}$, $\nu=\tfrac14J_{\mathrm{lb}}^{-(p_w/d_w-p_x/d_x)}$, and $\Delta=1$. Since $p_w/d_w\ge p_x/d_x$, we have $\nu\le1/4$ and $\nu\delta_{J_{\mathrm{lb}}}J_{\mathrm{lb}}^{p_w/d_w}=\eta/4\le\eta_0/4$. Thus \eqref{eq:gen-full-smooth} bounds $\|m_{\mathbb P}(\cdot;\varphi)\|_{H^{p_w}(\mathcal W)}$ uniformly over $J_{\mathrm{lb}}$, $h\in\mathcal H$, $\varphi\in\mathcal H_0$, and $0<\eta\le\eta_0$. For every law $\mathbb P$ constructed with $h\in\mathcal H$, \eqref{eq:gen-response-density} gives $f_{\mathbb P}(y\mid x,w)\le\max\{1,3c_\tau/2\}$, and \eqref{eq:gen-moment} gives $m_{\mathbb P}(\cdot;h)=0$.

\paragraph{Construction of the alternatives.}
To apply \eqref{eq:gen-full-separation}, we need $a_j(h_\theta)=0$ for at least $J_{\mathrm{lb}}/4$ indices. We choose the signs in pairs so that one coefficient in each pair is zero and the sum of the two coefficients does not depend on the signs. We can then use the same multiple of $b_0^{\mathrm X}$ for all sign vectors to make the constant term in \eqref{eq:gen-coefficients} zero. The choice $J_{\mathrm{lb}}=2^{d_xd_w\ell}$ makes $J_{\mathrm{lb}}$ even. For each $\theta\in\{-1,1\}^{J_{\mathrm{lb}}}$ satisfying $\theta_{2k}=-\theta_{2k-1}$ for every $k=1,\ldots,J_{\mathrm{lb}}/2$, define
\begin{equation}\label{eq:dense-structural-family}
 h_\theta(x)=h_\star(x)+\delta_{J_{\mathrm{lb}}}\sum_{j=1}^{J_{\mathrm{lb}}}(1+\theta_j)b_{j,J_{\mathrm{lb}}}^{\mathrm X}(x)-\delta_{J_{\mathrm{lb}}}\left(1+\int_{\mathcal D}v\,dx\right)b_0^{\mathrm X}(x)+\delta_{J_{\mathrm{lb}}}v(x).
\end{equation}
Each pair of coefficients $(1+\theta_{2k-1},1+\theta_{2k})$ is either $(2,0)$ or $(0,2)$, and $|1+\int_{\mathcal D}v\,dx|\le2$ because $\int_{\mathcal D}|v|\,dx=1$. We obtain
\begin{align*}
 \|h_\theta-h_\star\|_{H^{p_x}(\mathcal X)}
 &\le2C_{p_x}\delta_{J_{\mathrm{lb}}}J_{\mathrm{lb}}^{p_x/d_x}
       +2\delta_{J_{\mathrm{lb}}}\|b_0^{\mathrm X}\|_{H^{p_x}(\R^{d_x})}+\delta_{J_{\mathrm{lb}}}\|v\|_{H^{p_x}(\mathcal X)}\\
 &\le\eta\{2C_{p_x}+2\|b_0^{\mathrm X}\|_{H^{p_x}(\R^{d_x})}+\|v\|_{H^{p_x}(\mathcal X)}\}
 \le\frac{R-\|h_\star\|_{H^{p_x}(\mathcal X)}}{2},
\end{align*}
where the first inequality uses \eqref{eq:explicit-structural-scaling} and the triangle inequality, the second uses $\delta_{J_{\mathrm{lb}}}J_{\mathrm{lb}}^{p_x/d_x}=\eta$ and $\delta_{J_{\mathrm{lb}}}\le\eta$, and the last uses $\eta\le\eta_0$ and the definition of $\eta_0$ in \eqref{eq:dense-eta0}. Consequently, $\|h_\theta\|_{H^{p_x}(\mathcal X)}\le(R+\|h_\star\|_{H^{p_x}(\mathcal X)})/2<R$, so $h_\theta\in\mathcal H$ for every paired sign vector $\theta$. Let $\mathbb P_{\theta,J_{\mathrm{lb}}}$ be the law constructed in \eqref{eq:gen-response-density} with $h=h_\theta$.

\paragraph{Computing the observation laws.}
By \eqref{eq:gen-cdf} and \eqref{eq:gen-response-density}, the law $\mathbb P$ depends on $h$ only through $\overline H_{h,J_{\mathrm{lb}}}$. We therefore compute $\overline H_{h_\star,J_{\mathrm{lb}}}$ and $\overline H_{h_\theta,J_{\mathrm{lb}}}$ using \eqref{eq:gen-coefficients}.
For $h=h_\star$, we have $a_j(h_\star)=0$ for all $j$ and $\int_{\mathcal C_2\cup\mathcal D}(h-h_\star)\,dx=0$ in \eqref{eq:gen-coefficients}. For $x\in\mathcal D$, the definitions of $H_{\delta_{J_{\mathrm{lb}}}}^{\mathrm{cap}}$ and $H_{\delta_{J_{\mathrm{lb}}}}^{\mathrm{rem}}$ give $H_{\delta_{J_{\mathrm{lb}}}}^{\mathrm{cap}}(x,h_\star(x))=\delta_{J_{\mathrm{lb}}}|v(x)|$ and $H_{\delta_{J_{\mathrm{lb}}}}^{\mathrm{rem}}(x,h_\star(x))=0$. Hence $a^{\mathrm{cap}}(h_\star)=\delta_{J_{\mathrm{lb}}}$ and $a^{\mathrm{rem}}(h_\star)=0$. Substitution into \eqref{eq:gen-coefficients} gives
\begin{equation}\label{eq:dense-null-signal}
 \overline H_{h_\star,J_{\mathrm{lb}}}(w)=\frac{c_0\nu\delta_{J_{\mathrm{lb}}}}{\sqrt {J_{\mathrm{lb}}}}\sum_{j=1}^{J_{\mathrm{lb}}}b_{j,J_{\mathrm{lb}}}^{\mathrm W,\circ}(w),\qquad w\in\mathcal W.
\end{equation}

For $x\in E_{j,1}$, the supports of $b_0^{\mathrm X}$, $v$, and $b_{k,J_{\mathrm{lb}}}^{\mathrm X}$ with $k\ne j$ are disjoint from $E_{j,1}$. Equation~\eqref{eq:dense-structural-family} therefore gives $h_\theta(x)-h_\star(x)=\delta_{J_{\mathrm{lb}}}(1+\theta_j)b_{j,J_{\mathrm{lb}}}^{\mathrm X}(x)\in[0,2\delta_{J_{\mathrm{lb}}}\|b_{1,J_{\mathrm{lb}}}^{\mathrm X}\|_\infty]$. The second branch of \eqref{eq:gen-threshold} then gives $H_{J_{\mathrm{lb}}}(x,w,h_\theta(x))=h_\theta(x)-h_\star(x)$ for every $w\in\mathcal W$ and every $j=1,\ldots,J_{\mathrm{lb}}$. For $x\in\mathcal C_2$, \eqref{eq:dense-structural-family} gives $h_\theta(x)-h_\star(x)=-\delta_{J_{\mathrm{lb}}}(1+\int_{\mathcal D}v\,dx)b_0^{\mathrm X}(x)$. For $x\in\mathcal D$, $h_\theta(x)-h_\star(x)=\delta_{J_{\mathrm{lb}}}v(x)$, so both $H_{\delta_{J_{\mathrm{lb}}}}^{\mathrm{cap}}(x,h_\theta(x))$ and $H_{\delta_{J_{\mathrm{lb}}}}^{\mathrm{rem}}(x,h_\theta(x))$ are zero. Thus
\begin{align}
 &a_j(h_\theta)=\delta_{J_{\mathrm{lb}}}(1+\theta_j)/J_{\mathrm{lb}},\qquad
 a^{\mathrm{cap}}(h_\theta)=a^{\mathrm{rem}}(h_\theta)=0,\qquad j=1,\ldots,J_{\mathrm{lb}},\notag \\
 &\int_{\mathcal C_2}(h_\theta-h_\star)\,dx
   =-\delta_{J_{\mathrm{lb}}}\left(1+\int_{\mathcal D}v\,dx\right),\qquad
 \int_{\mathcal D}(h_\theta-h_\star)\,dx=\delta_{J_{\mathrm{lb}}}\int_{\mathcal D}v\,dx,
\label{eq:dense-family-coefficients}
\end{align}
where the integrals use $\int_{E_{j,1}}b_{j,J_{\mathrm{lb}}}^{\mathrm X}(x)\,dx=J_{\mathrm{lb}}^{-1}$ and $\int_{\mathcal C_2}b_0^{\mathrm X}(x)\,dx=1$. Since $\sum_{j=1}^{J_{\mathrm{lb}}}\theta_j=0$, we have $\sum_{j=1}^{J_{\mathrm{lb}}}a_j(h_\theta)=\delta_{J_{\mathrm{lb}}}$ and $J_{\mathrm{lb}}a_j(h_\theta)-\sum_{k=1}^{J_{\mathrm{lb}}}a_k(h_\theta)=\delta_{J_{\mathrm{lb}}}\theta_j$. The part of \eqref{eq:gen-coefficients} independent of $w$ is therefore $\delta_{J_{\mathrm{lb}}}-\delta_{J_{\mathrm{lb}}}(1+\int_{\mathcal D}v\,dx)+\delta_{J_{\mathrm{lb}}}\int_{\mathcal D}v\,dx=0$. Substitution into \eqref{eq:gen-coefficients} yields
\begin{equation}\label{eq:dense-affine-signal}
 \overline H_{h_\theta,J_{\mathrm{lb}}}(w)=\frac{\nu\delta_{J_{\mathrm{lb}}}}{2}\sum_{j=1}^{J_{\mathrm{lb}}}\theta_jb_{j,J_{\mathrm{lb}}}^{\mathrm W}(w)
 +\frac{c_0\nu\delta_{J_{\mathrm{lb}}}}{\sqrt {J_{\mathrm{lb}}}}\sum_{j=1}^{J_{\mathrm{lb}}}(1+\theta_j)b_{j,J_{\mathrm{lb}}}^{\mathrm W,\circ}(w).
\end{equation}
Recall from \eqref{eq:dense-family-coefficients} that $a^{\mathrm{cap}}(h_\theta)=a^{\mathrm{rem}}(h_\theta)=0$ and $a_j(h_\theta)=0$ whenever $\theta_j=-1$. For each $k=1,\ldots,J_{\mathrm{lb}}/2$, the pair $(\theta_{2k-1},\theta_{2k})$ is either $(1,-1)$ or $(-1,1)$ and therefore contains exactly one entry equal to $-1$. Hence exactly one of $a_{2k-1}(h_\theta)$ and $a_{2k}(h_\theta)$ is zero, giving $a_j(h_\theta)=0$ for exactly $J_{\mathrm{lb}}/2$ indices $j\in\{1,\ldots,J_{\mathrm{lb}}\}$. Since $\Delta=1$ and $\delta_{J_{\mathrm{lb}}}\le\eta_0\le\delta_0$, \eqref{eq:gen-full-separation} gives
\begin{equation}\label{eq:dense-full-null-separation}
 d_{\mathbb P_{\theta,J_{\mathrm{lb}}}}(\mathcal H_0,\mathcal I(\mathbb P_{\theta,J_{\mathrm{lb}}}))
 \ge\frac{c_\tau c_0c_D}{|\mathcal X|\sqrt8}\nu\delta_{J_{\mathrm{lb}}}
 \qquad\text{for every paired sign vector }\theta.
\end{equation}

\paragraph{Mixture distribution and total variation.}
Draw $\theta_1,\theta_3,\ldots,\theta_{J_{\mathrm{lb}}-1}$ independently with probabilities $1/2$ on $-1$ and $1$, and set $\theta_{2k}=-\theta_{2k-1}$ for $k=1,\ldots,J_{\mathrm{lb}}/2$. Let $\mathbb E_\theta$ denote expectation over the resulting sign vector $\theta$ and define the mixture distribution $\mathbb M_n=\mathbb E_\theta[\mathbb P_{\theta,J_{\mathrm{lb}}}^{\otimes n}]$. To obtain the testing lower bound, we bound its total variation distance from $\mathbb P_{\star,J_{\mathrm{lb}}}^{\otimes n}$. By \eqref{eq:gen-response-density}, $f_{\mathbb P_{\star,J_{\mathrm{lb}}}}(y\mid x,w)>0$ whenever $f_{\mathbb P_{\theta,J_{\mathrm{lb}}}}(y\mid x,w)>0$. Hence $\mathbb P_{\theta,J_{\mathrm{lb}}}$ is absolutely continuous with respect to $\mathbb P_{\star,J_{\mathrm{lb}}}$. We have
\begin{align}
 \operatorname{TV}(\mathbb M_n,\mathbb P_{\star,J_{\mathrm{lb}}}^{\otimes n})
 &=\frac12\mathbb E_{\mathbb P_{\star,J_{\mathrm{lb}}}^{\otimes n}}\left|\frac{d\mathbb M_n}{d\mathbb P_{\star,J_{\mathrm{lb}}}^{\otimes n}}-1\right|\notag \\
 &\le\frac12\left\{\mathbb E_{\mathbb P_{\star,J_{\mathrm{lb}}}^{\otimes n}}\left[\left(\frac{d\mathbb M_n}{d\mathbb P_{\star,J_{\mathrm{lb}}}^{\otimes n}}-1\right)^2\right]\right\}^{1/2}
 =\frac12\{\chi^2(\mathbb M_n,\mathbb P_{\star,J_{\mathrm{lb}}}^{\otimes n})\}^{1/2},
\label{eq:dense-tv-chi}
\end{align}
where $\chi^2(\mathbb P,\widetilde{\mathbb P})=\int(d\mathbb P/d\widetilde{\mathbb P}-1)^2\,d\widetilde{\mathbb P}$ when $\mathbb P$ is absolutely continuous with respect to $\widetilde{\mathbb P}$. The first equality in \eqref{eq:dense-tv-chi} uses the definition of total variation, the inequality uses Cauchy--Schwarz, and the last equality uses the definition of $\chi^2$ divergence.

We now compute the likelihood ratios needed in \eqref{eq:dense-tv-chi}. Subtracting \eqref{eq:dense-null-signal} from \eqref{eq:dense-affine-signal} and using $\theta_{2k}=-\theta_{2k-1}$ gives $\overline H_{h_\theta,J_{\mathrm{lb}}}(w)-\overline H_{h_\star,J_{\mathrm{lb}}}(w)=\sum_{k=1}^{J_{\mathrm{lb}}/2}\theta_{2k-1}d_k(w)$, where, for $k=1,\ldots,J_{\mathrm{lb}}/2$,
\[
 d_k(w)=\frac{\nu\delta_{J_{\mathrm{lb}}}}{2}\{b_{2k-1,J_{\mathrm{lb}}}^{\mathrm W}(w)-b_{2k,J_{\mathrm{lb}}}^{\mathrm W}(w)\}
 +\frac{c_0\nu\delta_{J_{\mathrm{lb}}}}{\sqrt {J_{\mathrm{lb}}}}\{b_{2k-1,J_{\mathrm{lb}}}^{\mathrm W,\circ}(w)-b_{2k,J_{\mathrm{lb}}}^{\mathrm W,\circ}(w)\}.
\]
By \eqref{eq:gen-cdf}, for $y=-B$ and $y=B$, we have
\[
 F_{\mathbb P_{\theta,J_{\mathrm{lb}}}}(y\mid x,w)-F_{\mathbb P_{\star,J_{\mathrm{lb}}}}(y\mid x,w)
 =-\frac{c_\tau}{|\mathcal X|}\sum_{k=1}^{J_{\mathrm{lb}}/2}\theta_{2k-1}d_k(w).
\]
Thus the changes in the left and right tail probabilities have opposite signs, since the left tail probability is $F_{\mathbb P}(-B\mid x,w)$ and the right tail probability is $1-F_{\mathbb P}(B\mid x,w)$. The conditional density on $[-B,B]$ is unchanged. Substituting both changes into \eqref{eq:gen-response-density} gives
\begin{equation}\label{eq:dense-likelihood}
 \frac{d\mathbb P_{\theta,J_{\mathrm{lb}}}}{d\mathbb P_{\star,J_{\mathrm{lb}}}}(Y,X,W)
 =1+D(Y,X,W)\sum_{k=1}^{J_{\mathrm{lb}}/2}\theta_{2k-1}d_k(W),
\end{equation}
where $D(Y,X,W)=c_\tau\{f_+(Y)-f_-(Y)\}/\{|\mathcal X|f_{\mathbb P_{\star,J_{\mathrm{lb}}}}(Y\mid X,W)\}$ when $f_{\mathbb P_{\star,J_{\mathrm{lb}}}}(Y\mid X,W)>0$.  When $f_{\mathbb P_{\star,J_{\mathrm{lb}}}}(Y\mid X,W)=0$, we also have $f_{\mathbb P_{\theta,J_{\mathrm{lb}}}}(Y\mid X,W)=0$ for every paired sign vector $\theta$, and we set $D(Y,X,W)=0$.
Under $\mathbb P_{\star,J_{\mathrm{lb}}}$, integration with respect to $f_{\mathbb P_{\star,J_{\mathrm{lb}}}}(y\mid X,W)$ gives $\mathbb E_{\mathbb P_{\star,J_{\mathrm{lb}}}}[D(Y,X,W)\mid X,W]=\frac{c_\tau}{|\mathcal X|}\int_{\mathbb R}\{f_+(y)-f_-(y)\}\,dy=0$, since $f_+$ and $f_-$ each integrate to one.
For $k\ne l$, $d_k$ and $d_l$ use bumps from disjoint instrument cells, so $d_k(w)d_l(w)=0$ for every $w\in\mathcal W$.

We now expand the second moment in \eqref{eq:dense-tv-chi}. Let $\widetilde\theta$ be an independent copy of $\theta$. For fixed paired sign vectors $\theta,\widetilde\theta$, \eqref{eq:dense-likelihood} gives
\begin{equation}\label{eq:dense-likelihood-cross-moment}
 \mathbb E_{\mathbb P_{\star,J_{\mathrm{lb}}}}\!\left[
 \frac{d\mathbb P_{\theta,J_{\mathrm{lb}}}}{d\mathbb P_{\star,J_{\mathrm{lb}}}}
 \frac{d\mathbb P_{\widetilde\theta,J_{\mathrm{lb}}}}{d\mathbb P_{\star,J_{\mathrm{lb}}}}
 \right]=1+\sum_{k=1}^{J_{\mathrm{lb}}/2}\theta_{2k-1}\widetilde\theta_{2k-1}
 \mathbb E_{\mathbb P_{\star,J_{\mathrm{lb}}}}[D(Y,X,W)^2d_k(W)^2]\ge0,
\end{equation}
where the equality uses $\mathbb E_{\mathbb P_{\star,J_{\mathrm{lb}}}}[D(Y,X,W)\mid X,W]=0$ and $d_k(W)d_l(W)=0$ for $k\ne l$, and the inequality holds because both likelihood ratios are nonnegative. Averaging over $\theta,\widetilde\theta$ and using independence of the observations yields
\begin{align*}
 &1+\chi^2(\mathbb M_n,\mathbb P_{\star,J_{\mathrm{lb}}}^{\otimes n})
 =\mathbb E_{\mathbb P_{\star,J_{\mathrm{lb}}}^{\otimes n}}\left[\left(\frac{d\mathbb M_n}{d\mathbb P_{\star,J_{\mathrm{lb}}}^{\otimes n}}\right)^2\right]=\mathbb E_{\mathbb P_{\star,J_{\mathrm{lb}}}^{\otimes n}}\!\left[
 \mathbb E_\theta\!\left[\frac{d\mathbb P_{\theta,J_{\mathrm{lb}}}^{\otimes n}}{d\mathbb P_{\star,J_{\mathrm{lb}}}^{\otimes n}}\right]
 \mathbb E_{\widetilde\theta}\!\left[\frac{d\mathbb P_{\widetilde\theta,J_{\mathrm{lb}}}^{\otimes n}}{d\mathbb P_{\star,J_{\mathrm{lb}}}^{\otimes n}}\right]
 \right]\\
 &\quad=\mathbb E_{\theta,\widetilde\theta}\!\left[
 \left\{1+\sum_{k=1}^{J_{\mathrm{lb}}/2}\theta_{2k-1}\widetilde\theta_{2k-1}
 \mathbb E_{\mathbb P_{\star,J_{\mathrm{lb}}}}[D(Y,X,W)^2d_k(W)^2]\right\}^{n}\right],
\end{align*}
where we used the definition of $\chi^2$ divergence and $d\mathbb M_n/d\mathbb P_{\star,J_{\mathrm{lb}}}^{\otimes n}= \mathbb E_\theta[d\mathbb P_{\theta,J_{\mathrm{lb}}}^{\otimes n}/d\mathbb P_{\star,J_{\mathrm{lb}}}^{\otimes n}]$. Since $\theta$ and $\widetilde\theta$ are independent and have the same distribution, we can write $(d\mathbb M_n/d\mathbb P_{\star,J_{\mathrm{lb}}}^{\otimes n})^2$ as an expectation of the product of the two likelihood ratios. By Fubini's theorem, we first take expectation over the sample for fixed $\theta,\widetilde\theta$. Independence of the observations then gives the $n$th power of the expectation in \eqref{eq:dense-likelihood-cross-moment}. Consequently,
\begin{align}
 1+\chi^2(\mathbb M_n,\mathbb P_{\star,J_{\mathrm{lb}}}^{\otimes n})
 &\le\prod_{k=1}^{J_{\mathrm{lb}}/2}\cosh\!\left(n\mathbb E_{\mathbb P_{\star,J_{\mathrm{lb}}}}[D(Y,X,W)^2d_k(W)^2]\right)\notag \\
 &\le\exp\!\left\{\frac{n^2}{2}\sum_{k=1}^{J_{\mathrm{lb}}/2}
                 \bigl(\mathbb E_{\mathbb P_{\star,J_{\mathrm{lb}}}}[D(Y,X,W)^2d_k(W)^2]\bigr)^2\right\},
\label{eq:dense-chi-moment-bound}
\end{align}
where the first inequality uses $1+x\le e^x$ and independence of the products $\theta_{2k-1}\widetilde\theta_{2k-1}$ across $k$. Each product takes the values $-1$ and $1$ with probability $1/2$, so averaging each exponential factor gives $\cosh u=(e^u+e^{-u})/2$. The second inequality uses $\cosh u\le e^{u^2/2}$.

To apply \eqref{eq:dense-chi-moment-bound}, we bound $\mathbb E_{\mathbb P_{\star,J_{\mathrm{lb}}}}[D(Y,X,W)^2d_k(W)^2]$ for $k=1,\ldots,J_{\mathrm{lb}}/2$.
By the definitions of $f_+$ and $f_-$, $D(Y,X,W)=0$ outside the two tail intervals. Integrating $D(Y,X,W)^2$ over these intervals gives
\begin{align*}
 \mathbb E_{\mathbb P_{\star,J_{\mathrm{lb}}}}[D(Y,X,W)^2\mid X,W]
 &=\frac{c_\tau^2}{|\mathcal X|^2}
 \left\{\frac1{F_{\mathbb P_{\star,J_{\mathrm{lb}}}}(-B\mid X,W)}
       +\frac1{1-F_{\mathbb P_{\star,J_{\mathrm{lb}}}}(B\mid X,W)}\right\}\\
 &\le\frac{2c_\tau^2}{|\mathcal X|^2}\{\tau^{-1}+(1-\tau)^{-1}\}
 =:C_{\mathrm{tail}},
\end{align*}
where the inequality uses $F_{\mathbb P_{\star,J_{\mathrm{lb}}}}(-B\mid X,W)\ge\tau/2$ and $1-F_{\mathbb P_{\star,J_{\mathrm{lb}}}}(B\mid X,W)\ge(1-\tau)/2$.
For every $k=1,\ldots,J_{\mathrm{lb}}/2$, we have
\[
 \|d_k\|_{L^2(W)}^2
 =\frac{\nu^2\delta_{J_{\mathrm{lb}}}^2}{2}\|b_{1,J_{\mathrm{lb}}}^{\mathrm W}\|_{L^2(W)}^2
 +\frac{2c_0^2\nu^2\delta_{J_{\mathrm{lb}}}^2}{J_{\mathrm{lb}}}
 \le\frac{\nu^2\delta_{J_{\mathrm{lb}}}^2}{J_{\mathrm{lb}}},
\]
where we used the orthogonality of the four bumps in $d_k$ and the identities $\|b_{j,J_{\mathrm{lb}}}^{\mathrm W}\|_{L^2(W)}=\|b_{1,J_{\mathrm{lb}}}^{\mathrm W}\|_{L^2(W)}$ and $\|b_{j,J_{\mathrm{lb}}}^{\mathrm W,\circ}\|_{L^2(W)}=1$ for every $j=1,\ldots,J_{\mathrm{lb}}$. The inequality follows from \eqref{eq:explicit-instrument-l2-bounds} and $c_0=1/(8\max\{1,C_b\})\le1/8$.

Using $\mathbb E_{\mathbb P_{\star,J_{\mathrm{lb}}}}[D(Y,X,W)^2\mid X,W]\le C_{\mathrm{tail}}$ and the fact that $W$ is uniformly distributed on $\mathcal W$, iterated expectations give
\begin{equation}\label{eq:dense-pair-second-moment}
 \mathbb E_{\mathbb P_{\star,J_{\mathrm{lb}}}}[D(Y,X,W)^2d_k(W)^2]
 \le C_{\mathrm{tail}}\|d_k\|_{L^2(W)}^2
 \le C_{\mathrm{tail}}\frac{\nu^2\delta_{J_{\mathrm{lb}}}^2}{J_{\mathrm{lb}}},\qquad k=1,\ldots,J_{\mathrm{lb}}/2.
\end{equation}
Substituting \eqref{eq:dense-pair-second-moment} into \eqref{eq:dense-chi-moment-bound} and summing over $k=1,\ldots,J_{\mathrm{lb}}/2$ gives
\begin{equation}\label{eq:dense-chi}
 1+\chi^2(\mathbb M_n,\mathbb P_{\star,J_{\mathrm{lb}}}^{\otimes n})
 \le\exp\!\left\{\frac{C_{\mathrm{tail}}^2}{4}
                       \frac{n^2\nu^4\delta_{J_{\mathrm{lb}}}^4}{J_{\mathrm{lb}}}\right\}
 \le\exp\!\left\{C_{\mathrm{tail}}^2
                       \frac{n^2\nu^4\delta_{J_{\mathrm{lb}}}^4}{J_{\mathrm{lb}}}\right\}.
\end{equation}

\paragraph{Choice of $J_{\mathrm{lb}}$ and $\eta$.}
By \eqref{eq:dense-chi}, we need to control $n^2\nu^4\delta_{J_{\mathrm{lb}}}^4/J_{\mathrm{lb}}$. Recall that $\delta_{J_{\mathrm{lb}}}=\eta J_{\mathrm{lb}}^{-p_x/d_x}$ and $\nu=\tfrac14J_{\mathrm{lb}}^{-(p_w/d_w-p_x/d_x)}$, so $\nu\delta_{J_{\mathrm{lb}}}=\tfrac\eta4J_{\mathrm{lb}}^{-p_w/d_w}$. Thus, to bound $n^2\nu^4\delta_{J_{\mathrm{lb}}}^4/J_{\mathrm{lb}}$ by $\eta^4/256$, it suffices to choose $J_{\mathrm{lb}}$ so that $n^2J_{\mathrm{lb}}^{-4p_w/d_w-1}\le 1$. For $n\ge2$, set $J_{\mathrm{lb}}=2^{d_xd_w\left\lceil\frac{2\log_2 n}{d_xd_w(4p_w/d_w+1)}\right\rceil}$. Then
\begin{equation}\label{eq:dense-resolution}
 \begin{gathered}
 n^{2/(4p_w/d_w+1)}\le J_{\mathrm{lb}}<2^{d_xd_w}n^{2/(4p_w/d_w+1)},
 \frac{n^2\nu^4\delta_{J_{\mathrm{lb}}}^4}{J_{\mathrm{lb}}}
 =\frac{\eta^4}{256}n^2J_{\mathrm{lb}}^{-4p_w/d_w-1}\le\frac{\eta^4}{256}.
 \end{gathered}
\end{equation}
Choose $\eta=\min\left\{\eta_0/2,[256\log\{1+(1-\gamma)^2/4\}/C_{\mathrm{tail}}^2]^{1/4}\right\}>0$ for the $\gamma\in(0,1)$ specified in Lemma~\ref{lem:general-dense}. Equations \eqref{eq:dense-tv-chi}, \eqref{eq:dense-chi}, and \eqref{eq:dense-resolution} give
\begin{equation}\label{eq:dense-tv-bound}
 \operatorname{TV}(\mathbb M_n,\mathbb P_{\star,J_{\mathrm{lb}}}^{\otimes n})
 \le\tfrac12\{\exp(C_{\mathrm{tail}}^2\eta^4/256)-1\}^{1/2}
 \le(1-\gamma)/4,
\end{equation}
where the last inequality follows from the choice of $\eta$.
We choose the constant $c_\gamma$ in Lemma~\ref{lem:general-dense} as $c_\gamma=\frac{c_\tau c_0c_D\eta}{8|\mathcal X|\sqrt8}\,2^{-d_xp_w}>0$. For every paired sign vector $\theta$, the choice of $J_{\mathrm{lb}}$ in \eqref{eq:dense-resolution} gives
\begin{align}
 d_{\mathbb P_{\theta,J_{\mathrm{lb}}}}(\mathcal H_0,\mathcal I(\mathbb P_{\theta,J_{\mathrm{lb}}}))
 &\ge\frac{c_\tau c_0c_D}{|\mathcal X|\sqrt8}\nu\delta_{J_{\mathrm{lb}}}
 =\frac{c_\tau c_0c_D\eta}{4|\mathcal X|\sqrt8}J_{\mathrm{lb}}^{-p_w/d_w}\notag \\
 &\ge\frac{c_\tau c_0c_D\eta}{4|\mathcal X|\sqrt8}\,2^{-d_xp_w}n^{-2p_w/(4p_w+d_w)}
 =2c_\gamma n^{-2p_w/(4p_w+d_w)},
\label{eq:dense-separated-family}
\end{align}
where the first inequality is \eqref{eq:dense-full-null-separation}, the first equality uses $\nu\delta_{J_{\mathrm{lb}}}=\tfrac\eta4J_{\mathrm{lb}}^{-p_w/d_w}$, and the second inequality uses \eqref{eq:dense-resolution}.
Since $h_\star\in\mathcal H_0$ and every law $\mathbb P_{\theta,J_{\mathrm{lb}}}$ entering $\mathbb M_n$ satisfies \eqref{eq:dense-separated-family}, every test satisfies
\begin{align*}
 &\sup_{\mathbb P\in\mathcal P_0}\mathbb E_{\mathbb P^{\otimes n}}\mathtt T_n
 +\sup_{\mathbb P\in\mathcal P_1(c_\gamma n^{-2p_w/(4p_w+d_w)})}
       \mathbb E_{\mathbb P^{\otimes n}}(1-\mathtt T_n)\\
 &\quad\ge\mathbb E_{\mathbb P_{\star,J_{\mathrm{lb}}}^{\otimes n}}\mathtt T_n
           +\mathbb E_{\mathbb M_n}(1-\mathtt T_n)\ge1-\operatorname{TV}(\mathbb M_n,\mathbb P_{\star,J_{\mathrm{lb}}}^{\otimes n})
 \ge(3+\gamma)/4>\gamma,
\end{align*}
where the second inequality uses $|\mathbb E_{\mathbb M_n}\mathtt T_n-\mathbb E_{\mathbb P_{\star,J_{\mathrm{lb}}}^{\otimes n}}\mathtt T_n|\le\operatorname{TV}(\mathbb M_n,\mathbb P_{\star,J_{\mathrm{lb}}}^{\otimes n})$ for $0\le\mathtt T_n\le1$, and the third uses \eqref{eq:dense-tv-bound}. The density bound from \eqref{eq:gen-response-density} and the moment bound in \eqref{eq:gen-full-smooth} hold for every $0<\eta\le\eta_0$, with constants independent of $\gamma$.
Taking the infimum over tests and then $\liminf_{n\to\infty}$ proves \eqref{eq:general-dense-risk} and completes the proof.
\end{proof}

\subsection{Proof of Lemma~\ref{lem:threshold-lower}}
\begin{proof}
We use the structural bumps and cells in Section~\ref{sec:explicit-profiles} with $m=d_{\mathrm R}$, and take $X$ and $W$ to be independent and uniform on their supports. The response construction uses the fixed instrument $b_0^{\mathrm W,\circ}$, which has mean zero and unit $L^2(W)$ norm. Retain $c_0=1/(8\max\{1,C_b\})$, so $c_0\|b_0^{\mathrm W,\circ}\|_\infty\le1/8$. Throughout this proof, $J_{\mathrm{lb}}=2^{d_{\mathrm R}d_w\ell}$ for integers $\ell\ge1$, as in Section~\ref{sec:explicit-profiles}.

\paragraph{Step 1: Priors and structural functions.}
For each sufficiently large even integer $L$, take $\nu_0,\nu_1$ from Lemma~\ref{lem:symmetric-priors} and set $\Delta=\int|t|\,d(\nu_0-\nu_1)(t)$. Equation~\eqref{eq:threshold-priors} gives $\Delta\asymp L^{-1}$ and $0<\Delta\le1/2$.
Since $h_\star\in\mathcal H_0$, evaluating \eqref{eq:gen-geometry} at $\varphi=h_\star$ gives $0<c_D\le\int_{\mathcal D}|v|\,dx=1$. For a sufficiently small fixed $\eta>0$, set $\delta_{J_{\mathrm{lb}}}=\eta J_{\mathrm{lb}}^{-p_{\mathrm R}/d_{\mathrm R}}$ and $\delta=\delta_{J_{\mathrm{lb}}}\Delta/4$. Let $c_L=\int|t|\,d\nu_1(t)-c_D\Delta/16$, so $c_L\ge1/2-1/32=15/32>0$ by \eqref{eq:threshold-priors}.

For $\theta\in[-1,1]^{J_{\mathrm{lb}}}$, write $T_\theta=J_{\mathrm{lb}}^{-1}\sum_{j=1}^{J_{\mathrm{lb}}}|\theta_j|$ and define
\[
 \mathcal E_i=\left\{\theta\in[-1,1]^{J_{\mathrm{lb}}}:\left|T_\theta-\int|t|\,d\nu_i(t)\right|\le c_D\Delta/32\right\},
 \qquad i=0,1.
\]
Since $\int|t|\,d\nu_0(t)-c_D\Delta/32>\int|t|\,d\nu_1(t)+c_D\Delta/32$, we have $\mathcal E_0\cap\mathcal E_1=\varnothing$. Moreover,
\begin{align*}
 T_\theta-(c_L+\Delta/4)&\ge(3/4+c_D/32)\Delta>0,\qquad \theta\in\mathcal E_0,\\
 T_\theta-c_L&\ge c_D\Delta/32>0,\qquad \theta\in\mathcal E_1.
\end{align*}
In Step~2, we construct the conditional distribution of $Y$ so that changing $\theta_j$ affects the conditional density only for $x\in E_{j,1}$. For this purpose, we need the integral in \eqref{eq:threshold-common-offset} to be independent of $\theta$ and $i$. We shall choose the coefficients $r_{i,\theta}$ so that $-\delta_{J_{\mathrm{lb}}}r_{i,\theta}T_\theta+(1-i)\delta=-\delta_{J_{\mathrm{lb}}}c_L$ for $i=0,1$ and all $\theta\in\mathcal E_i$. Since $\delta=\delta_{J_{\mathrm{lb}}}\Delta/4$, it suffices to have $r_{i,\theta}T_\theta=c_L+(1-i)\Delta/4$. For $\theta\in\mathcal E_0$, define $r_{0,\theta}=(c_L+\Delta/4)/T_\theta$, so that $r_{0,\theta}T_\theta=c_L+\Delta/4$. For $\theta\in\mathcal E_1$, define $r_{1,\theta}=c_L/T_\theta$, so that $r_{1,\theta}T_\theta=c_L$. In each case, the numerator is positive and smaller than $T_\theta$, so $0<r_{i,\theta}\le1$ for $\theta\in\mathcal E_i$, $i=0,1$.

For $i=0,1$ and $\theta\in\mathcal E_i$, define
\begin{align}
 g^i_\theta(x^{(1)})={}&\delta_{J_{\mathrm{lb}}}\sum_{j=1}^{J_{\mathrm{lb}}}\{1-r_{i,\theta}\operatorname{sgn}(\theta_j)\}b_{j,J_{\mathrm{lb}}}^{\mathrm X}(x^{(1)})\notag \\
 &+\left[4\delta_{J_{\mathrm{lb}}}-\delta_{J_{\mathrm{lb}}}\left\{1-\frac{r_{i,\theta}}{J_{\mathrm{lb}}}\sum_{j=1}^{J_{\mathrm{lb}}}\operatorname{sgn}(\theta_j)\right\}
             -i\delta\int_{\mathcal D}v(x)\,dx\right]b_0^{\mathrm X}(x^{(1)}),\notag \\
 h^0_\theta(x)={}&h_{g^0_\theta}(x),\qquad
 h^1_\theta(x)=h_{g^1_\theta}(x)+\delta v(x),
 \qquad\operatorname{sgn}(0)=0.
\label{eq:threshold-structural}
\end{align}
For $\theta\in\mathcal E_i$, the coefficient multiplying $b_{j,J_{\mathrm{lb}}}^{\mathrm X}(x^{(1)})$ in \eqref{eq:threshold-structural} is $\delta_{J_{\mathrm{lb}}}\{1-r_{i,\theta}\operatorname{sgn}(\theta_j)\}$ and lies in $[0,2\delta_{J_{\mathrm{lb}}}]$. Since $|r_{i,\theta}J_{\mathrm{lb}}^{-1}\sum_{j=1}^{J_{\mathrm{lb}}}\operatorname{sgn}(\theta_j)|\le1$, $|\int_{\mathcal D}v(x)\,dx|\le1$, and $\delta\le\delta_{J_{\mathrm{lb}}}/8$, the coefficient multiplying $b_0^{\mathrm X}(x^{(1)})$ lies in $[2\delta_{J_{\mathrm{lb}}}-\delta,4\delta_{J_{\mathrm{lb}}}+\delta]$, a subset of $[0,5\delta_{J_{\mathrm{lb}}}]$. Since $b_0^{\mathrm X}$ is fixed and smooth and $\delta_{J_{\mathrm{lb}}}J_{\mathrm{lb}}^{r/d_{\mathrm R}}\le\delta_{J_{\mathrm{lb}}}J_{\mathrm{lb}}^{p_{\mathrm R}/d_{\mathrm R}}=\eta$, \eqref{eq:explicit-structural-scaling} and \eqref{eq:explicit-structural-cr} give $\|g^i_\theta\|_{H^{p_{\mathrm R}}(\mathbb R^{d_{\mathrm R}})}+\|g^i_\theta\|_{C^r(\mathbb R^{d_{\mathrm R}})}\le C\eta$.
Enlarge $C$, if necessary, so that Assumption~\ref{ass:minimax_canonical_primitives}(i) also gives $\|h_{g^i_\theta}-h_\star\|_{H^{p_x}(\mathcal X)}\le C\eta$ whenever $C\eta\le c_{\mathrm{loc}}$.
Choose $\eta$ so that $C\eta\le c_{\mathrm{loc}}$, $\eta/8\le\delta_0$, and $C\eta+(\eta/8)\|v\|_{H^{p_x}(\mathcal X)}<R-\|h_\star\|_{H^{p_x}(\mathcal X)}$. Then $h^0_\theta\in\mathcal H_0$ and, since $\delta\le\eta/8$, $h^1_\theta\in\mathcal H$.

\paragraph{Step 2: Observation laws and moment smoothness.}
For $u=y-h_\star(x)$ and every $\theta\in[-1,1]^{J_{\mathrm{lb}}}$, define
\begin{equation}\label{eq:threshold-map}
 H_{\theta,J_{\mathrm{lb}}}(x,w,y)=
 \begin{cases}
 u+c_0b_0^{\mathrm W,\circ}(w)\theta_j
       \{\min\{u_+,2\delta_{J_{\mathrm{lb}}} b_{j,J_{\mathrm{lb}}}^{\mathrm X}(x^{(1)})\}-\delta_{J_{\mathrm{lb}}} b_{j,J_{\mathrm{lb}}}^{\mathrm X}(x^{(1)})\},
       &x\in E_{j,1},\\
 u+c_0b_0^{\mathrm W,\circ}(w)|u-\delta v(x)|,&x\in\mathcal D,\\
 u,&x\in\mathcal C_2,\\
 0,&\text{otherwise}.
 \end{cases}
\end{equation}
Both $u\mapsto\min\{u_+,2\delta_{J_{\mathrm{lb}}}b_{j,J_{\mathrm{lb}}}^{\mathrm X}(x^{(1)})\}$ and $u\mapsto|u-\delta v(x)|$ are $1$-Lipschitz. Since $|\theta_j|\le1$ and $c_0\|b_0^{\mathrm W,\circ}\|_\infty\le1/8$, the map $y\mapsto H_{\theta,J_{\mathrm{lb}}}(x,w,y)$ is nondecreasing and absolutely continuous, with derivative between zero and $5/4$ almost everywhere. For $x\in\mathcal D$, Assumption~\ref{ass:minimax_canonical_primitives}(i) and \eqref{eq:threshold-structural} give $h^0_\theta(x)=h_\star(x)$ for $\theta\in\mathcal E_0$ and $h^1_\theta(x)=h_\star(x)+\delta v(x)$ for $\theta\in\mathcal E_1$. Substitution of \eqref{eq:threshold-structural} into \eqref{eq:threshold-map} yields, for $\theta\in \mathcal E_i$,
\begin{align}
 \int_{\mathcal X}H_{\theta,J_{\mathrm{lb}}}(x,w,h^i_\theta(x))\,dx
 &=4\delta_{J_{\mathrm{lb}}}+c_0b_0^{\mathrm W,\circ}(w)
       \{-\delta_{J_{\mathrm{lb}}}r_{i,\theta}T_\theta+(1-i)\delta\}\notag \\
 &=4\delta_{J_{\mathrm{lb}}}-c_0\delta_{J_{\mathrm{lb}}}c_Lb_0^{\mathrm W,\circ}(w)=:\overline H_{J_{\mathrm{lb}}}(w),
\label{eq:threshold-common-offset}
\end{align}
where the constant $4\delta_{J_{\mathrm{lb}}}$ is the integral of $h^i_\theta-h_\star$ over $\bigcup_{j=1}^{J_{\mathrm{lb}}}E_{j,1}$, $\mathcal C_2$, and $\mathcal D$. Indeed, $\int_{E_{j,1}}b_{j,J_{\mathrm{lb}}}^{\mathrm X}(x^{(1)})\,dx=1/J_{\mathrm{lb}}$ gives
\[
 \sum_{j=1}^{J_{\mathrm{lb}}}\int_{E_{j,1}}(h^i_\theta-h_\star)\,dx
 =\delta_{J_{\mathrm{lb}}}\left\{1-\frac{r_{i,\theta}}{J_{\mathrm{lb}}}\sum_{j=1}^{J_{\mathrm{lb}}}\operatorname{sgn}(\theta_j)\right\}.
\]
The integral over $\mathcal D$ is $i\delta\int_{\mathcal D}v\,dx$. Since $\int_{\mathcal C_2}b_0^{\mathrm X}(x^{(1)})\,dx=1$, the integral over $\mathcal C_2$ equals the coefficient of $b_0^{\mathrm X}$ in \eqref{eq:threshold-structural}, which is $4\delta_{J_{\mathrm{lb}}}$ minus the two integrals over $\bigcup_j E_{j,1}$ and $\mathcal D$.
For $x\in E_{j,1}$ and $y=h^i_\theta(x)$, we have $u=\delta_{J_{\mathrm{lb}}}\{1-r_{i,\theta}\operatorname{sgn}(\theta_j)\}b_{j,J_{\mathrm{lb}}}^{\mathrm X}(x^{(1)})\in[0,2\delta_{J_{\mathrm{lb}}}b_{j,J_{\mathrm{lb}}}^{\mathrm X}(x^{(1)})]$. Thus, the minimum in \eqref{eq:threshold-map} equals $u$. Since $\theta_j\operatorname{sgn}(\theta_j)=|\theta_j|$, the term multiplying $c_0b_0^{\mathrm W,\circ}(w)$ in the first case of \eqref{eq:threshold-map} equals $-\delta_{J_{\mathrm{lb}}}r_{i,\theta}|\theta_j|b_{j,J_{\mathrm{lb}}}^{\mathrm X}(x^{(1)})$. Its integral over $\bigcup_{j=1}^{J_{\mathrm{lb}}}E_{j,1}$ is $-\delta_{J_{\mathrm{lb}}}r_{i,\theta}\allowbreak J_{\mathrm{lb}}^{-1}\sum_{j=1}^{J_{\mathrm{lb}}}|\theta_j|=-\delta_{J_{\mathrm{lb}}}r_{i,\theta}T_\theta$, and the corresponding integral over $\mathcal D$ is $(1-i)\delta\int_{\mathcal D}|v(x)|\,dx=(1-i)\delta$.
Substituting $r_{0,\theta}T_\theta=c_L+\Delta/4$, $r_{1,\theta}T_\theta=c_L$, and $\delta=\delta_{J_{\mathrm{lb}}}\Delta/4$ gives the expression for $\overline H_{J_{\mathrm{lb}}}(w)$ in \eqref{eq:threshold-common-offset}. In particular, $\overline H_{J_{\mathrm{lb}}}(w)$ does not depend on $\theta$ or $i$.

Choose a fixed $B>1+\sup_{h\in\mathcal H}\|h\|_\infty+2\eta\|b_{1,J_{\mathrm{lb}}}^{\mathrm X}\|_\infty$ and a sufficiently small fixed $c_\tau>0$.
For every $\theta\in[-1,1]^{J_{\mathrm{lb}}}$, define $\mathbb P_{\theta,J_{\mathrm{lb}}}$ by the independent uniform design and the conditional CDF
\begin{equation}\label{eq:threshold-cdf}
 F_{\mathbb P_{\theta,J_{\mathrm{lb}}}}(y\mid x,w)=\tau+c_\tau\left\{H_{\theta,J_{\mathrm{lb}}}(x,w,y)
                                    -\frac{\overline H_{J_{\mathrm{lb}}}(w)}{|\mathcal X|}\right\},\quad |y|\le B.
\end{equation}
For $|y|\le B$, the quantities $H_{\theta,J_{\mathrm{lb}}}(x,w,y)$ and $\overline H_{J_{\mathrm{lb}}}(w)$ are uniformly bounded. Thus $c_\tau$ can be chosen independently of $J_{\mathrm{lb}}$ and $\theta$ so that $F_{\mathbb P_{\theta,J_{\mathrm{lb}}}}(-B\mid x,w)\ge\tau/2$ and $1-F_{\mathbb P_{\theta,J_{\mathrm{lb}}}}(B\mid x,w)\ge(1-\tau)/2$. Extend $F_{\mathbb P_{\theta,J_{\mathrm{lb}}}}$ outside $[-B,B]$ by the density construction in \eqref{eq:gen-response-density}, with $H_{J_{\mathrm{lb}}}$ replaced by $H_{\theta,J_{\mathrm{lb}}}$ and the endpoint values taken from \eqref{eq:threshold-cdf}. The resulting conditional densities integrate to one and are bounded by $\max\{1,5c_\tau/4\}$, uniformly over $J_{\mathrm{lb}}$ and $\theta\in[-1,1]^{J_{\mathrm{lb}}}$.

For every $\varphi\in\mathcal H$, we have
\begin{align}
 m_{\mathbb P_{\theta,J_{\mathrm{lb}}}}(w;\varphi)
 &=\mathbb E_{\mathbb P_{\theta,J_{\mathrm{lb}}}}[\mathds{1}\{Y\le\varphi(X)\}-\tau\mid W=w]\notag \\
 &=\frac{c_\tau}{|\mathcal X|}
 \left\{\int_{\mathcal X}H_{\theta,J_{\mathrm{lb}}}(x,w,\varphi(x))\,dx-\overline H_{J_{\mathrm{lb}}}(w)\right\},
\label{eq:threshold-moment}
\end{align}
where for the second equality we first condition on $X$ and $W$ and apply \eqref{eq:threshold-cdf} since $\|\varphi\|_\infty<B$. We then integrate over $X$, which is uniform on $\mathcal X$ and independent of $W$.
The function $m_{\mathbb P_{\theta,J_{\mathrm{lb}}}}(\cdot;\varphi)$ lies in $\operatorname{span}\{1,b_0^{\mathrm W,\circ}\}$ with uniformly bounded coefficients for $\theta\in[-1,1]^{J_{\mathrm{lb}}}$ and $\varphi\in\mathcal H$. Its $H^{p_w}(\mathcal W)$ norm is therefore uniformly bounded for the fixed $p_w$. For $i=0,1$ and $\theta\in\mathcal E_i$, equations~\eqref{eq:threshold-common-offset} and \eqref{eq:threshold-moment} give $m_{\mathbb P_{\theta,J_{\mathrm{lb}}}}(w;h^i_\theta)=0$, so $h^i_\theta\in\mathcal I(\mathbb P_{\theta,J_{\mathrm{lb}}})$. Since $h^0_\theta\in\mathcal H_0$, we have $\mathbb P_{\theta,J_{\mathrm{lb}}}\in\mathcal P_0$ for $\theta\in\mathcal E_0$.

\paragraph{Step 3: Separation from the whole null.}
Fix $\theta\in\mathcal E_1$ and $\varphi\in\mathcal H_0$. Since $b_0^{\mathrm W,\circ}$ has mean zero and unit $L^2(W)$ norm, equations~\eqref{eq:threshold-map}, \eqref{eq:threshold-common-offset}, and \eqref{eq:threshold-moment} give
\begin{align}
 &\langle m_{\mathbb P_{\theta,J_{\mathrm{lb}}}}(\cdot;\varphi),b_0^{\mathrm W,\circ}\rangle_{L^2(W)}\notag \\
 &=\frac{c_\tau c_0}{|\mathcal X|}\Biggl[\delta_{J_{\mathrm{lb}}}c_L
   +\int_{\mathcal D}|\varphi(x)-h_\star(x)-\delta v(x)|\,dx\notag \\
 &\qquad+\sum_{j=1}^{J_{\mathrm{lb}}}\theta_j\int_{E_{j,1}}
   \Bigl\{\min\{(\varphi(x)-h_\star(x))_+,2\delta_{J_{\mathrm{lb}}}b_{j,J_{\mathrm{lb}}}^{\mathrm X}(x^{(1)})\}
   -\delta_{J_{\mathrm{lb}}}b_{j,J_{\mathrm{lb}}}^{\mathrm X}(x^{(1)})\Bigr\}\,dx\Biggr]\notag \\
 &\ge\frac{c_\tau c_0}{|\mathcal X|}
   \{\delta_{J_{\mathrm{lb}}}(c_L-T_\theta)+c_D\delta\}
   \ge\frac{5c_\tau c_0c_D}{32|\mathcal X|}\delta_{J_{\mathrm{lb}}}\Delta,
\label{eq:threshold-separation}
\end{align}
where the integrand over $E_{j,1}$ has absolute value at most $\delta_{J_{\mathrm{lb}}}b_{j,J_{\mathrm{lb}}}^{\mathrm X}(x^{(1)})$ and $\int_{E_{j,1}}b_{j,J_{\mathrm{lb}}}^{\mathrm X}(x^{(1)})\,dx\allowbreak=J_{\mathrm{lb}}^{-1}$. Thus the weighted sum is at least $-\delta_{J_{\mathrm{lb}}}J_{\mathrm{lb}}^{-1}\sum_{j=1}^{J_{\mathrm{lb}}}|\theta_j|=-\delta_{J_{\mathrm{lb}}}T_\theta$, while \eqref{eq:gen-geometry} bounds the integral over $\mathcal D$ below by $c_D\delta$. For $\theta\in\mathcal E_1$, we have $T_\theta\le\int |t|\,d\nu_1(t)+c_D\Delta/32$. Since $c_L=\int |t|\,d\nu_1(t)-c_D\Delta/16$, we have $c_L-T_\theta\ge-3c_D\Delta/32$. Thus $\delta_{J_{\mathrm{lb}}}(c_L-T_\theta)+c_D\delta\ge(1/4-3/32)c_D\delta_{J_{\mathrm{lb}}}\Delta$, where $\delta=\delta_{J_{\mathrm{lb}}}\Delta/4$.
Recall that $m_{\mathbb P_{\theta,J_{\mathrm{lb}}}}(\cdot;\varphi)\in\operatorname{span}\{1,b_0^{\mathrm W,\circ}\}$. Since $\|b_0^{\mathrm W,\circ}\|_{L^2(W)}=1$, by Cauchy--Schwarz, we have
\[
 \|m_{\mathbb P_{\theta,J_{\mathrm{lb}}}}(\cdot;\varphi)\|_{L^2(W)}\ge\langle m_{\mathbb P_{\theta,J_{\mathrm{lb}}}}(\cdot;\varphi),b_0^{\mathrm W,\circ}\rangle_{L^2(W)}.
\]
Taking the infimum over $\varphi\in\mathcal H_0$ and using \eqref{eq:threshold-separation} and $\Delta\asymp L^{-1}$ in \eqref{eq:threshold-priors} yields
\[
 d_{\mathbb P_{\theta,J_{\mathrm{lb}}}}(\mathcal H_0,\mathcal I(\mathbb P_{\theta,J_{\mathrm{lb}}}))=\inf_{\varphi\in\mathcal H_0}\|m_{\mathbb P_{\theta,J_{\mathrm{lb}}}}(\cdot;\varphi)\|_{L^2(W)}\ge c\delta_{J_{\mathrm{lb}}}/L.
\]
Thus $\mathbb P_{\theta,J_{\mathrm{lb}}}\in\mathcal P_1(c\delta_{J_{\mathrm{lb}}}/L)$ for $\theta\in\mathcal E_1$.

\paragraph{Step 4: Mixture comparison and choice of the number of cells.}
For $i=0,1$, draw $\theta_1,\ldots,\theta_{J_{\mathrm{lb}}}$ independently from $\nu_i$ and then draw the sample from $\mathbb P_{\theta,J_{\mathrm{lb}}}^{\otimes n}$. The resulting sample law is $\mathbb M_{i,n}=\int\mathbb P_{\theta,J_{\mathrm{lb}}}^{\otimes n}\,d\nu_i^{\otimes J_{\mathrm{lb}}}(\theta)$. We integrate over all $\theta$ in the support of $\nu_i^{\otimes J_{\mathrm{lb}}}$ to use the moment equalities in \eqref{eq:threshold-priors}. We bound $\nu_i^{\otimes J_{\mathrm{lb}}}(\mathcal E_i^c)$ separately when relating the two mixtures to the testing errors.

We compare $\mathbb M_{0,n}$ and $\mathbb M_{1,n}$ by changing the distribution of one coefficient $\theta_j$ at a time. For each $j\in\{1,\ldots,J_{\mathrm{lb}}\}$, hold $\theta_k\in[-1,1]$, $k\ne j$, fixed, and let $\mathbb P_{j,t}$ denote $\mathbb P_{\theta,J_{\mathrm{lb}}}$ with $\theta_j=t$, $t\in[-1,1]$.
Consider the $J_{\mathrm{lb}}+1$ sample mixtures obtained from the priors $\nu_1^{\otimes j}\otimes\nu_0^{\otimes(J_{\mathrm{lb}}-j)}$, $j=0,\ldots,J_{\mathrm{lb}}$. For $j=1,\ldots,J_{\mathrm{lb}}$, the mixtures for $j-1$ and $j$ differ only in the distribution of $\theta_j$, which changes from $\nu_0$ to $\nu_1$. The triangle inequality and convexity argument in \eqref{eq:gen-mixture-coordinate-reduction} applies with $\mu_{i,L}$ replaced by $\nu_i$ and $[-\Delta,1]$ replaced by $[-1,1]$, giving
\[
 \begin{aligned}
 &\operatorname{TV}(\mathbb M_{0,n},\mathbb M_{1,n})\le\sum_{j=1}^{J_{\mathrm{lb}}}
 \sup_{\theta_k\in[-1,1],\,k\ne j}
 \operatorname{TV}\!\left(\int\mathbb P_{j,t}^{\otimes n}\,d\nu_0(t),
                         \int\mathbb P_{j,t}^{\otimes n}\,d\nu_1(t)\right).
 \end{aligned}
\]
Fix $j$ and the coefficients $\theta_k$, $k\ne j$, and use $\mathbb P_{j,0}^{\otimes n}$ as the reference law. By \eqref{eq:threshold-map} and \eqref{eq:gen-response-density}, changing $t$ affects the conditional density only for $x\in E_{j,1}$, where the reference density equals $c_\tau$ on $[-B,B]$ and has strictly positive weights on both tail intervals. Thus $\mathbb P_{j,t}$ is absolutely continuous with respect to $\mathbb P_{j,0}$ for every $t\in[-1,1]$. Applying \eqref{eq:gen-mixture-tv-l2} with $\mu_{i,L}$ replaced by $\nu_i$, $i=0,1$, gives
\[
 \operatorname{TV}\!\left(\int\mathbb P_{j,t}^{\otimes n}\,d\nu_0(t),
                         \int\mathbb P_{j,t}^{\otimes n}\,d\nu_1(t)\right)\le\frac12\left(\mathbb E_{\mathbb P_{j,0}^{\otimes n}}\!\left[
       \left\{\int\frac{d\mathbb P_{j,t}^{\otimes n}}{d\mathbb P_{j,0}^{\otimes n}}
                  \,d(\nu_0-\nu_1)(t)\right\}^{2}\right]\right)^{1/2}.
\]
We now compute the likelihood ratios and bound the second moment in \eqref{eq:gen-mixture-tv-l2} for the priors $\nu_0,\nu_1$. Write $f_{j,0}(y\mid x,w)$ for the conditional density of $Y$ given $X=x$ and $W=w$ under $\mathbb P_{j,0}$. The conditional density under $\mathbb P_{j,t}$ is $f_{j,0}(y\mid x,w)+tD_j(y,x,w)$, where
\begin{align*}
 D_j(y,x,w)={}&c_\tau c_0b_0^{\mathrm W,\circ}(w)\mathds{1}_{E_{j,1}}(x)
 \Bigl[\mathds{1}\{0<y-h_\star(x)<2\delta_{J_{\mathrm{lb}}}b_{j,J_{\mathrm{lb}}}^{\mathrm X}(x^{(1)})\}\\
 &\qquad-\delta_{J_{\mathrm{lb}}}b_{j,J_{\mathrm{lb}}}^{\mathrm X}(x^{(1)})\{f_-(y)+f_+(y)\}\Bigr].
\end{align*}
We obtain the formula for $D_j$ by collecting the coefficient of $t$ in the conditional density under $\mathbb P_{j,t}$ given by \eqref{eq:gen-response-density}. For $x\in E_{j,1}$, differentiating $\min\{(y-h_\star(x))_+,2\delta_{J_{\mathrm{lb}}}b_{j,J_{\mathrm{lb}}}^{\mathrm X}(x^{(1)})\}-\delta_{J_{\mathrm{lb}}}b_{j,J_{\mathrm{lb}}}^{\mathrm X}(x^{(1)})$ with respect to $y$ gives the indicator $\mathds{1}\{0<y-h_\star(x)<2\delta_{J_{\mathrm{lb}}}b_{j,J_{\mathrm{lb}}}^{\mathrm X}(x^{(1)})\}$ in $D_j$ for almost every $y$. By the choice of $B$, the clipped term in \eqref{eq:threshold-map} equals $-\delta_{J_{\mathrm{lb}}}b_{j,J_{\mathrm{lb}}}^{\mathrm X}(x^{(1)})$ at $y=-B$ and $\delta_{J_{\mathrm{lb}}}b_{j,J_{\mathrm{lb}}}^{\mathrm X}(x^{(1)})$ at $y=B$. In \eqref{eq:gen-response-density}, the left and right tail densities are $F_{\mathbb P_{j,t}}(-B\mid x,w)f_-(y)$ and $\{1-F_{\mathbb P_{j,t}}(B\mid x,w)\}f_+(y)$, respectively. Their coefficients of $t$ therefore give $-\delta_{J_{\mathrm{lb}}}b_{j,J_{\mathrm{lb}}}^{\mathrm X}(x^{(1)})\{f_-(y)+f_+(y)\}$ inside the brackets in $D_j$, with the minus sign for $f_+$ coming from $1-F_{\mathbb P_{j,t}}(B\mid x,w)$. The offset $\overline H_{J_{\mathrm{lb}}}$ is independent of $\theta$ and contributes no $t$-dependent term.

Interpret $D_j(y,x,w)/f_{j,0}(y\mid x,w)$ as zero wherever $f_{j,0}(y\mid x,w)=0$. The $n$-observation likelihood ratio is $d\mathbb P_{j,t}^{\otimes n}/d\mathbb P_{j,0}^{\otimes n}=\prod_{i=1}^{n}\{1+tD_j(Y_i,X_i,W_i)/f_{j,0}(Y_i\mid X_i,W_i)\}$.

Since $\theta_j=0$ under $\mathbb P_{j,0}$, \eqref{eq:threshold-map} gives $f_{j,0}(y\mid x,w)=c_\tau$ for $x\in E_{j,1}$ and $0<y-h_\star(x)<2\delta_{J_{\mathrm{lb}}}b_{j,J_{\mathrm{lb}}}^{\mathrm X}(x^{(1)})$. By \eqref{eq:gen-response-density}, $f_{j,0}(y\mid x,w)=F_{\mathbb P_{j,0}}(-B\mid x,w)\ge\tau/2$ for $y\in[-B-2,-B-1]$, and $f_{j,0}(y\mid x,w)=1-F_{\mathbb P_{j,0}}(B\mid x,w)\ge(1-\tau)/2$ for $y\in[B+1,B+2]$. For $x\in E_{j,1}$, we integrate $D_j(y,x,w)^2/f_{j,0}(y\mid x,w)$ over the three disjoint intervals on which $D_j$ can be nonzero. The interval $0<y-h_\star(x)<2\delta_{J_{\mathrm{lb}}}b_{j,J_{\mathrm{lb}}}^{\mathrm X}(x^{(1)})$ has length $2\delta_{J_{\mathrm{lb}}}b_{j,J_{\mathrm{lb}}}^{\mathrm X}(x^{(1)})$, whereas each tail interval has length one. Using the bounds on $f_{j,0}$, independence of $X$ and $W$, $\|b_0^{\mathrm W,\circ}\|_{L^2(W)}=1$ and the bump integrals in Section~\ref{sec:explicit-profiles}, we obtain
\[
 \mathbb E_{\mathbb P_{j,0}}\left[\left\{\frac{D_j(Y,X,W)}{f_{j,0}(Y\mid X,W)}\right\}^2\right]
 \le\frac{2c_\tau c_0^2\delta_{J_{\mathrm{lb}}}}{|\mathcal X|J_{\mathrm{lb}}}
       +C\delta_{J_{\mathrm{lb}}}^2\int_{E_{j,1}}b_{j,J_{\mathrm{lb}}}^{\mathrm X}(x^{(1)})^2\,dx\le C\delta_{J_{\mathrm{lb}}}/J_{\mathrm{lb}}.
\]
For $x\in E_{j,1}$, the indicator in $D_j$ integrates to $2\delta_{J_{\mathrm{lb}}}b_{j,J_{\mathrm{lb}}}^{\mathrm X}(x^{(1)})$ and $\int_{\mathbb R}(f_-+f_+)\,dy=2$. Since $D_j(y,x,w)=0$ for $x\notin E_{j,1}$, we have $\int_{\mathbb R}D_j(y,x,w)\,dy=0$ for all $x,w$. Hence $\mathbb E_{\mathbb P_{j,0}}[D_j(Y,X,W)/f_{j,0}(Y\mid X,W)\mid X,W]=0$. Thus, by independence of the observations,
\[
 \mathbb E_{\mathbb P_{j,0}^{\otimes n}}\left[
 \frac{d\mathbb P_{j,t}^{\otimes n}}{d\mathbb P_{j,0}^{\otimes n}}
 \frac{d\mathbb P_{j,\widetilde t}^{\otimes n}}{d\mathbb P_{j,0}^{\otimes n}}\right]=
 \left(1+t\widetilde t\mathbb E_{\mathbb P_{j,0}}\left[\left\{\frac{D_j(Y,X,W)}{f_{j,0}(Y\mid X,W)}\right\}^2\right]\right)^n.
\]
Recall that $\nu_0$ and $\nu_1$ are the priors from Lemma~\ref{lem:symmetric-priors} chosen in Step~1. As in \eqref{eq:gen-mixture-l2}, we expand the $n$th power and integrate with respect to $\nu_0-\nu_1$ in both $t$ and $\widetilde t$ to obtain
\begin{align*}
 &\mathbb E_{\mathbb P_{j,0}^{\otimes n}}\left[\left\{\int
 \frac{d\mathbb P_{j,t}^{\otimes n}}{d\mathbb P_{j,0}^{\otimes n}}
 \,d(\nu_0-\nu_1)(t)\right\}^2\right]\\
 &=\sum_{l=L+1}^{n}\binom nl
   \left\{\int t^l\,d(\nu_0-\nu_1)(t)\right\}^2
   \left(\mathbb E_{\mathbb P_{j,0}}\left[\left\{\frac{D_j(Y,X,W)}{f_{j,0}(Y\mid X,W)}\right\}^2\right]\right)^l\\
 &\le4\sum_{l=L+1}^{n}\binom nl\left(\frac{C\delta_{J_{\mathrm{lb}}}}{J_{\mathrm{lb}}}\right)^l
 \le4\sum_{l=L+1}^{\infty}\frac{(Cn\delta_{J_{\mathrm{lb}}}/J_{\mathrm{lb}})^l}{l!},
\end{align*}
where the sum starts at $l=L+1$ because $\int t^l\,d(\nu_0-\nu_1)(t)=0$ for $l=0,\ldots,L$ by \eqref{eq:threshold-priors}. For the first inequality, we use the second moment bound for $D_j(Y,X,W)/f_{j,0}(Y\mid X,W)$ and $|\int t^l\,d(\nu_0-\nu_1)(t)|\le2$ since both priors are supported on $[-1,1]$. The last inequality follows from $\binom nl\le n^l/l!$ for $l\le n$.
We now use \eqref{eq:gen-mixture-tv-l2} with $\mu_{i,L}$ replaced by $\nu_i$. Substituting the upper bound $4\sum_{l=L+1}^{\infty}(Cn\delta_{J_{\mathrm{lb}}}/J_{\mathrm{lb}})^l/l!$ for the second moment, we obtain
\[
 \operatorname{TV}\!\left(\int\mathbb P_{j,t}^{\otimes n}\,d\nu_0(t),
                         \int\mathbb P_{j,t}^{\otimes n}\,d\nu_1(t)\right)
 \le\left\{\sum_{l=L+1}^{\infty}\frac{(Cn\delta_{J_{\mathrm{lb}}}/J_{\mathrm{lb}})^l}{l!}\right\}^{1/2},
\]
uniformly over $j=1,\ldots,J_{\mathrm{lb}}$ and the fixed coefficients $\theta_k\in[-1,1]$, $1\le k\le J_{\mathrm{lb}}$, $k\ne j$.
Summing over $j=1,\ldots,J_{\mathrm{lb}}$ in the bound for $\operatorname{TV}(\mathbb M_{0,n},\mathbb M_{1,n})$ gives
\begin{equation}\label{eq:threshold-mixture-tv}
 \operatorname{TV}(\mathbb M_{0,n},\mathbb M_{1,n})
 \le J_{\mathrm{lb}}\left\{\sum_{l=L+1}^{\infty}\frac{(Cn\delta_{J_{\mathrm{lb}}}/J_{\mathrm{lb}})^l}{l!}\right\}^{1/2}.
\end{equation}
Set $L=2\lceil4\log n\rceil$. Take $J_{\mathrm{lb}}$ to be the smallest number in the geometric sequence in Section~\ref{sec:explicit-profiles} such that
$J_{\mathrm{lb}}\ge C_1(n/\log n)^{d_{\mathrm R}/(p_{\mathrm R}+d_{\mathrm R})}$.
Since consecutive values of $J_{\mathrm{lb}}$ have ratio $2^{d_{\mathrm R}d_w}$, we have $J_{\mathrm{lb}}\asymp C_1(n/\log n)^{d_{\mathrm R}/(p_{\mathrm R}+d_{\mathrm R})}$ and
$Cn\delta_{J_{\mathrm{lb}}}/J_{\mathrm{lb}}=C\eta nJ_{\mathrm{lb}}^{-(1+p_{\mathrm R}/d_{\mathrm R})}\le C\eta C_1^{-(1+p_{\mathrm R}/d_{\mathrm R})}\log n$.
Since $L\ge8\log n$, taking $C_1$ large enough that $C\eta C_1^{-(1+p_{\mathrm R}/d_{\mathrm R})}\le1/(2e)$ gives $Cn\delta_{J_{\mathrm{lb}}}/J_{\mathrm{lb}}\le L/(16e)$. Hence, using the exponential series as in the proof of \eqref{eq:gen-mixture-tv-vanishing}, we obtain
\[
 \sum_{l=L+1}^{\infty}\frac{(Cn\delta_{J_{\mathrm{lb}}}/J_{\mathrm{lb}})^l}{l!}
 \le\sum_{l=L+1}^{\infty}\frac{(L/(16e))^l}{l!}
 \le(16e)^{-(L+1)}e^L\le16^{-(L+1)}.
\]
Substitution into \eqref{eq:threshold-mixture-tv} gives
\[
 \operatorname{TV}(\mathbb M_{0,n},\mathbb M_{1,n})
 \le J_{\mathrm{lb}}16^{-(L+1)/2}\le n^{1-4\log16}=o(1),
\]
where $J_{\mathrm{lb}}\le n$ for all sufficiently large $n$ and $L\ge8\log n$.

For the events $\mathcal E_i$ defined in Step~1, $\mathcal E_i^c=[-1,1]^{J_{\mathrm{lb}}}\setminus\mathcal E_i$ consists of the coefficient vectors satisfying $\bigl|T_\theta-\int|t|\,d\nu_i(t)\bigr|>c_D\Delta/32$. Under $\nu_i^{\otimes J_{\mathrm{lb}}}$, $T_\theta=J_{\mathrm{lb}}^{-1}\sum_{j=1}^{J_{\mathrm{lb}}}|\theta_j|$ averages independent variables in $[0,1]$, each with mean $\int|t|\,d\nu_i(t)$. Thus Hoeffding's inequality \citep[Proposition~2.5]{wainwright2019HighDimensionalStatistics} and \eqref{eq:threshold-priors} give, for $i=0,1$,
\[
 \nu_i^{\otimes J_{\mathrm{lb}}}(\mathcal E_i^c)\le2\exp\{-2J_{\mathrm{lb}}(c_D\Delta/32)^2\}\le2\exp(-cJ_{\mathrm{lb}}/L^2)=o(1).
\]
Here $J_{\mathrm{lb}}/L^2\to\infty$ since $J_{\mathrm{lb}}\asymp(n/\log n)^{d_{\mathrm R}/(p_{\mathrm R}+d_{\mathrm R})}$ and $L\asymp\log n$. By \eqref{eq:threshold-structural}, \eqref{eq:threshold-moment}, and \eqref{eq:threshold-separation}, $\mathbb P_{\theta,J_{\mathrm{lb}}}\in\mathcal P_0$ for $\theta\in\mathcal E_0$, and $\mathbb P_{\theta,J_{\mathrm{lb}}}\in\mathcal P_1(c\delta_{J_{\mathrm{lb}}}/L)$ for $\theta\in\mathcal E_1$. As in the proof of Lemma~\ref{lem:general-boundary}, split the integrals defining $\mathbb E_{\mathbb M_{0,n}}\mathtt T_n$ and $\mathbb E_{\mathbb M_{1,n}}(1-\mathtt T_n)$ over $\mathcal E_0,\mathcal E_0^c$ and $\mathcal E_1,\mathcal E_1^c$, respectively. Since $0\le\mathtt T_n\le1$, every test satisfies $\mathbb E_{\mathbb M_{0,n}}\mathtt T_n\le\sup_{\mathbb P\in\mathcal P_0}\mathbb E_{\mathbb P^{\otimes n}}\mathtt T_n+\nu_0^{\otimes J_{\mathrm{lb}}}(\mathcal E_0^c)$ and $\mathbb E_{\mathbb M_{1,n}}(1-\mathtt T_n)\le\sup_{\mathbb P\in\mathcal P_1(c\delta_{J_{\mathrm{lb}}}/L)}\mathbb E_{\mathbb P^{\otimes n}}(1-\mathtt T_n)+\nu_1^{\otimes J_{\mathrm{lb}}}(\mathcal E_1^c)$. Consequently,
\begin{align*}
 &\sup_{\mathbb P\in\mathcal P_0}\mathbb E_{\mathbb P^{\otimes n}}\mathtt T_n
 +\sup_{\mathbb P\in\mathcal P_1(c\delta_{J_{\mathrm{lb}}}/L)}\mathbb E_{\mathbb P^{\otimes n}}(1-\mathtt T_n)\ge\mathbb E_{\mathbb M_{0,n}}\mathtt T_n
       +\mathbb E_{\mathbb M_{1,n}}(1-\mathtt T_n)
       -\sum_{i=0}^{1}\nu_i^{\otimes J_{\mathrm{lb}}}(\mathcal E_i^c)\\
 &\ge1-\operatorname{TV}(\mathbb M_{0,n},\mathbb M_{1,n})
       -\sum_{i=0}^{1}\nu_i^{\otimes J_{\mathrm{lb}}}(\mathcal E_i^c)=1-o(1),
\end{align*}
where the second inequality uses the definition of total variation. The test $\mathtt T_n\equiv0$ has error sum one, so the infimum over tests converges to one.
Finally, substituting $J_{\mathrm{lb}}\asymp(n/\log n)^{d_{\mathrm R}/(p_{\mathrm R}+d_{\mathrm R})}$ and $L\asymp\log n$ into the separation bound gives
\[
 \frac{\delta_{J_{\mathrm{lb}}}}{L}
 =\frac{\eta J_{\mathrm{lb}}^{-p_{\mathrm R}/d_{\mathrm R}}}{L}
 \asymp(n/\log n)^{-p_{\mathrm R}/(p_{\mathrm R}+d_{\mathrm R})}(\log n)^{-1}.
\]
Reducing the separation constant if necessary proves the asserted lower bound with constants independent of $n$.
\end{proof}

\subsection{Proof of Theorem~\ref{thm:minimax_canonical_lower_sum}}
\begin{proof}
Fix $\alpha\in(0,1)$. It suffices to prove the lower bound for all $[0,1]$-valued tests.
Take $\gamma=\alpha$ in Lemma~\ref{lem:general-dense}. If $p_{\mathrm R}=\infty$, then $\delta_n^\star=n^{-2p_w/(4p_w+d_w)}$ by \eqref{eq:intro_lower_rate}, and we take $c=c_\gamma$ for the original laws.

For $p_{\mathrm R}<\infty$, the three terms in \eqref{eq:intro_lower_rate}, in order, are the separation rates in Lemmas~\ref{lem:general-dense}, \ref{lem:general-boundary}, and~\ref{lem:threshold-lower}. We take $c$ to be the smallest of the three separation constants for the original laws in the proofs of these lemmas.
For each $n$, we use the construction corresponding to the largest term in \eqref{eq:intro_lower_rate}. For example, if $\delta_n^\star=\delta_n^{\mathrm B}$, the alternatives used in Lemma~\ref{lem:general-boundary} have separation at least $c\delta_n^{\mathrm B}=c\delta_n^\star$.

At separation $c\delta_n^\star$, the sum of the two worst-case errors over the constructed laws is at least $1-o(1)$ if we use Lemma~\ref{lem:general-boundary} or~\ref{lem:threshold-lower}. If we use Lemma~\ref{lem:general-dense}, \eqref{eq:dense-tv-bound} gives the lower bound $1-(1-\alpha)/4=(3+\alpha)/4$.
The maximum of the density and Sobolev bounds over the constructions gives a common $C$ independent of $n$ and $\alpha$. We therefore replace $Y$ as in Section~\ref{app:three_lower_bounds}, choosing a single $0<\lambda<1$ to meet both prescribed bounds for all $n$ and $\alpha$.
Since replacing $Y$ multiplies the distance in \eqref{eq:conditional_moment_distance} by $\lambda$, we take $c_\alpha=\lambda c$. The resulting laws $\mathbb P_\lambda$ belong to $\mathcal P_0$ under the null and to $\mathcal P_1(c_\alpha\delta_n^\star)$ under the separated alternatives. Taking the infimum over $[0,1]$-valued tests and then the limit inferior gives
\[
 \liminf_{n\to\infty}\inf_{\mathtt T_n\in[0,1]}\left\{
 \sup_{\mathbb P\in\mathcal P_0}\mathbb E_{\mathbb P^{\otimes n}}\mathtt T_n
 +\sup_{\mathbb P\in\mathcal P_1(c_\alpha\delta_n^\star)}\mathbb E_{\mathbb P^{\otimes n}}(1-\mathtt T_n)
 \right\}\ge\frac{3+\alpha}{4}>\alpha.
\]
Restricting the infimum to $\{0,1\}$-valued tests gives \eqref{eq:minimax_canonical_lower_sum_conclusion}.
\end{proof}

\subsection{Lower bound under the sieve conditions}
\begin{proposition}\label{prop:minimax_common_class}
Suppose that Assumption~\ref{ass:sieve_approximation}(ii) holds and that the restricted sieves $\mathcal H_{0,J_{\mathrm R}}$ satisfy $\sup_{h\in\mathcal H_0}\inf_{\varphi\in\mathcal H_{0,J_{\mathrm R}}}\|\varphi-h\|_{L^2(\mu_X)}\lesssim J_{\mathrm R}^{-3/4}$, $J_{\mathrm R}\ge1$, where $\mu_X$ is the uniform distribution on $\mathcal X$. Take $K(J)=10J$ and $r(J)=\max\{\lfloor0.1J\rfloor,1\}$ as in Section~\ref{subsec:augmented_sieve_motivation}. Then there exist sieves $\psi^J$ and $b^K$ for which the lower bound in Theorem~\ref{thm:minimax_canonical_lower_sum} remains valid when $\mathcal P$ is restricted to laws satisfying Assumptions~\ref{ass:augmented_geometry_res} and~\ref{ass:sieve_approximation}. The same sieves can be used for every $a\ge0$ with $p_w/d_w>3/4+a/d_x$. The constants in Assumptions~\ref{ass:augmented_geometry_res} and~\ref{ass:sieve_approximation} can be chosen independently of $n$ and $\alpha$. If $\mathcal X$ and $\mathcal W$ are rectangles, we may take $\psi^J$ and $b^K$ to be the BRS bases of Section~\ref{subsec:bspline_sieves} with any fixed degrees $\kappa_x,\kappa_w\ge1$ and any fixed ordering within ties.
\end{proposition}

\begin{proof}
Fix $a\ge0$ with $p_w/d_w>3/4+a/d_x$. The laws used to prove Theorem~\ref{thm:minimax_canonical_lower_sum} need not satisfy Assumption~\ref{ass:augmented_geometry_res}(ii). For example, in the proof of Lemma~\ref{lem:threshold-lower}, $X$ and $W$ are independent. Thus, $S_{J,K}=\e[\widetilde\psi^J(X)]\e[\widetilde b^K(W)]'$ has rank at most one, so $\sigma_{\min}(S_{J,K})=0$ for $J\ge2$. We will change the joint distribution of $(X,W)$ so that both singular value bounds hold, while preserving the identified set and multiplying the separation distance by a fixed positive constant.

For a given number of cells $J_{\mathrm{lb}}$, consider any one of the families in the proofs of Lemmas~\ref{lem:general-boundary}--\ref{lem:threshold-lower}. For $p_{\mathrm R}=\infty$, we use only Lemma~\ref{lem:general-dense}. As in the proof of Theorem~\ref{thm:minimax_canonical_lower_sum}, we choose a single $\lambda\in(0,1)$ to meet the prescribed density and Sobolev bounds for all $n$ and $\alpha$. Recall from Section~\ref{app:three_lower_bounds} that with probability $1-\lambda$ we replace $Y$ by an independent draw from a density bounded by $\lambda$ whose CDF equals $\tau$ on the range of every $\varphi\in\mathcal H$. Write $\mathbb P_\lambda$ for the resulting law, suppressing the dependence on $J_{\mathrm{lb}}$ and on the parameter $\theta$ indexing the null and alternative laws. Within each family, the distribution of $(X,W)$ is the same for all $\theta$, with uniform marginals $\mu_X$ and $\mu_W$.

We mix each null and alternative law with the same law $\mathbb P_{\rm tail}$. Specifically, take
\begin{equation}\label{eq:common-observation-mixture}
 \widetilde{\mathbb P}=\omega\mathbb P_\lambda+(1-\omega)\mathbb P_{\rm tail},
 \qquad 0<\omega<1,
\end{equation}
where $\mathbb P_{\rm tail}$ does not depend on $\theta$ and has the same marginals $\mu_X$ and $\mu_W$. Under $\mathbb P_{\rm tail}$, we draw $Y$ independently of $(X,W)$ from the density used to replace $Y$. Thus, $\mathbb P_{\rm tail}(Y\le\varphi(X)\mid X,W)=\tau$ for every $\varphi\in\mathcal H$. The two laws in \eqref{eq:common-observation-mixture} have the same marginal $\mu_W$, so conditioning on $W$ leaves the mixing probabilities unchanged. Hence
\begin{equation}\label{eq:common-moment-transfer}
 m_{\widetilde{\mathbb P}}(W;\varphi)=\omega m_{\mathbb P_\lambda}(W;\varphi),
 \qquad \varphi\in\mathcal H.
\end{equation}
It follows that $\mathcal I(\widetilde{\mathbb P})=\mathcal I(\mathbb P_\lambda)$. Taking $L^2(W)$ norms in \eqref{eq:common-moment-transfer} and then the infimum over $\varphi\in\mathcal H_0$ shows that the distance in \eqref{eq:conditional_moment_distance} is multiplied by $\omega$. Moreover, given a sample from $\mathbb P_\lambda$, we can generate a sample from $\widetilde{\mathbb P}$ by independently replacing each observation with probability $1-\omega$ by a draw from $\mathbb P_{\rm tail}$. Since the replacements do not depend on $\theta$, we can transfer the testing risk bound to the mixture in Step~10.

In Steps~1--3 we show how to choose $\omega$ and $\mathbb P_{\rm tail}$ given the two projection bounds in \eqref{eq:brs-pairing}. To prove these bounds, we map the supports of $X$ and $W$ to unit cubes and pair subcubes of equal probability. Steps~4--7 give full column rank for a projection on a single pair of cubes. In Steps~8 and~9 we obtain a uniform lower bound on the smallest singular values over all pairs and levels and sum the squared projection bounds over the cubes. In Step~10 we verify Assumption~\ref{ass:sieve_approximation} and conclude the proof.

\paragraph{Step 1. The two singular values in Assumption~\ref{ass:augmented_geometry_res}.}
We evaluate the BRS bases of Section~\ref{subsec:bspline_sieves} at $U_X(X)$ and $U_W(W)$, where $U_X$ and $U_W$ carry $\mu_X$ and $\mu_W$ to the uniform distributions on the corresponding unit cubes. For rectangular supports, we simply rescale each coordinate. For general supports, we need the structural cells in \eqref{eq:gen-design} to stay away from the origin in Step~2 and the instrument bumps to remain smooth in Step~10. We map the smaller rectangle $\mathcal X^{(1)}\times\mathcal X^{(2)}$ in Section~\ref{sec:explicit-profiles} affinely onto an interior cube of volume $\mu_X(\mathcal X^{(1)}\times\mathcal X^{(2)})$. Similarly, we choose $\mathcal W_1$ and $\mathcal W_2$ inside a fixed interior rectangle of $\mu_W$ probability less than one and map the rectangle affinely onto an interior cube of equal probability. On the complements we use measure preserving bijections up to null sets.\footnote{Normalize the measure on each complement, rescale into a unit cube and interleave the binary digits of the coordinates. The resulting real variable has an atomless distribution. Its distribution function gives a uniform variable and the quantile function recovers the variable almost surely. Composing the map for one complement with the inverse for the other gives the desired bijection.} Set the basis functions equal to zero on the exceptional sets. We fix both maps, the degrees $\kappa_x,\kappa_w\ge1$ and the orderings within ties independently of $J_{\mathrm{lb}}$, $n$, $\alpha$ and $a$.

In Steps~1--9 we write $X,W$ for the transformed variables. Let $\mathcal S_{x,J}$ and $\mathcal S_{w,K}$ be the spans of $\psi^J$ and $b^K$, respectively. Write $\Pi_V$ for the orthogonal projection onto $V$ and $\|\cdot\|$ for the $L^2$ norm under the uniform measure. By orthonormality, $G_{\psi,J}=I_J$, $G_{b,K}=I_K$ and $B_{K,r}$ consists of the first $r$ columns of $I_K$. Under $\widetilde{\mathbb P}$, let $Tf=\mathbb E[f(X)\mid W]$ and let $\mathcal V_{J,K}=\Pi_{\mathcal S_{w,K}}T(\mathcal S_{x,J})$. Since $K=10J$ and $r=\max\{\lfloor0.1J\rfloor,1\}$, Assumption~\ref{ass:augmented_geometry_res}(i) holds. For part (ii) it suffices to show that
\begin{equation}\label{eq:brs-geometry}
 \inf_{f\in\mathcal S_{x,J},\,\|f\|=1}\|\Pi_{\mathcal S_{w,K}}Tf\|\asymp J^{-a/d_x},
 \qquad
 \inf_{v\in\mathcal S_{w,r},\,\|v\|=1}\|\Pi_{\mathcal V_{J,K}}v\|\gtrsim1.
\end{equation}
Indeed, for $f=u'\psi^J$ we have $\Pi_{\mathcal S_{w,K}}Tf=u'S_{J,K}b^K$ and $\|f\|=\|u\|$. Thus, the first infimum in \eqref{eq:brs-geometry} equals $\sigma_{\min}(S_{J,K})$. If $\sigma_{\min}(S_{J,K})>0$, $S_{J,K}$ has full row rank and the components of $V_{J,K}b^K$ form an orthonormal basis of $\mathcal V_{J,K}$. For $v=z'b^r$ we then have $\|\Pi_{\mathcal V_{J,K}}v\|=\|V_{J,K}B_{K,r}z\|$ and $\|v\|=\|z\|$, so the second infimum equals $\sigma_{\min}(V_{J,K}B_{K,r})$.

The first $N$ products in either basis may include only some of the products of a given weight. To allow for any ordering within ties, let $V(t)$ be the span of all products of total weight at most $t$. If the $N$th product has weight $t$, write $V_N^-=V(t-1)$ and $V_N^+=V(t)$. For the structural basis, denote $V_N^-$ and $V_N^+$ by $\mathcal S_{x,N}^-$ and $\mathcal S_{x,N}^+$, respectively, so that $\mathcal S_{x,N}^-\subseteq\mathcal S_{x,N}\subseteq\mathcal S_{x,N}^+$. We use the analogous notation for the instrument basis. In dimension $d$ and for degree $\kappa$, $j/2\le c_\kappa(j)\le j$ gives $\dim V(t)\asymp t^d$ and $t\asymp N^{1/d}$ for large $N$. In Step~4 we need to know how much the dimension can change when we include or omit all products of weight $t$. We have
\begin{equation}\label{eq:brs-count}
 \dim V_N^+\le(2+o(1))N,\qquad \dim V_N^-\ge(1/2-o(1))N.
\end{equation}
To see this, fix $k_2,\ldots,k_d$ with $\sum_{i=2}^d c_\kappa(k_i)<t$. To obtain total weight $t$, we need $c_\kappa(k_1)=t-\sum_{i=2}^d c_\kappa(k_i)>0$. Each positive polynomial weight occurs once and the constant has weight zero. For $j\ge0$ there are $2^j$ indices of weight $\kappa+2^j$ and $\kappa+2^j$ indices of smaller weight. Thus, the number of choices of $k_1$ giving total weight $t$ is at most the number giving total weight less than $t$. If $\sum_{i=2}^d c_\kappa(k_i)=t$, only $k_1=0$ gives total weight $t$. There are $O((1+t)^{d-1})$ such products. Summing over $k_2,\ldots,k_d$ gives $\dim V(t)\le2\dim V(t-1)+O((1+t)^{d-1})$. Combining this inequality with $\dim V(t-1)<N\le\dim V(t)$ gives \eqref{eq:brs-count}.

\paragraph{Step 2. Construction of the conditional expectation operator.}
For the upper bound on the first infimum in \eqref{eq:brs-geometry}, it suffices to find one unit function $f\in\mathcal S_{x,J}$ with $\|Tf\|\lesssim J^{-a/d_x}$ for each sufficiently large $J$. The lower bound must hold for every unit function in $\mathcal S_{x,J}$. We therefore reduce the coefficient of one spline at each level of subdivision and leave the coefficients in all orthogonal directions unchanged.

Let $T_{J_{\mathrm{lb}}}$ be the conditional expectation operator under $\mathbb P_\lambda$. By \eqref{eq:gen-design}, the density of $(X,W)$ relative to the product of the marginals is one outside the structural cells. For Lemma~\ref{lem:threshold-lower} it is one everywhere. Since the structural cells are bounded away from the origin by Step~1, for any $f$ of mean zero supported sufficiently close to the origin, $T_{J_{\mathrm{lb}}}f=\int f(x)\,dx=0$. By \eqref{eq:common-observation-mixture}, only $\mathbb P_{\rm tail}$ contributes to $Tf$ for such $f$.

Fix a common multiple $b$ of $d_x$ and $d_w$ such that $2^{b/d_x}>\kappa_x$ and $2^{b/d_w}>\kappa_w$. Divide each unit cube into $L=2^b$ equal subcubes, $2^{b/d}$ along each axis in dimension $d$, and repeat the subdivision on each subcube. Thus, the number of cubes at depth $\ell$ is $L^\ell$ on both sides even when $d_x\ne d_w$. At depth $\ell$ the structural cube containing the origin is $C_\ell=[0,2^{-q_\ell})^{d_x}$, where $q_\ell=b\ell/d_x$. We construct a unit spline $\phi_\ell$ supported on $C_\ell\setminus C_{\ell+1}$ using products of a single weight. These products occur at indices of order $2^{q_\ell d_x}$, so the factor $2^{-aq_\ell}=(2^{q_\ell d_x})^{-a/d_x}$ gives the desired rate for $J\asymp 2^{q_\ell d_x}$.

Let $S_j$ be the univariate spline space of degree $\kappa_x$ with simple interior knots on the grid of mesh $2^{-j}$. Choose an integer $h_0$ with $2^{h_0-1}>2\kappa_x$ and a unit function $u\in S_{h_0+1}\ominus S_{h_0}$ supported on $[1/2,1]$. Indeed, on $[1/2,1]$ the finer space has dimension $2^{h_0}+\kappa_x$. Vanishing through derivative order $\kappa_x-1$ at both endpoints imposes at most $2\kappa_x$ constraints and orthogonality to $S_{h_0}$ at most $2^{h_0-1}+\kappa_x$ more, leaving at least $2^{h_0-1}-2\kappa_x>0$ dimensions. Extend a nonzero solution by zero to $\mathbb R$ and normalize it. We take
\begin{equation}\label{eq:brs-attenuation}
 D_af=f-\sum_{\ell\ge\ell_0}(1-2^{-aq_\ell})\langle f,\phi_\ell\rangle\phi_\ell,
 \qquad
 \phi_\ell(x)=2^{q_\ell d_x/2}\prod_{i=1}^{d_x}u(2^{q_\ell}x_i),
\end{equation}
where we choose $\ell_0$ in Step~3. Each rescaled factor belongs to $S_{q_\ell+h_0+1}$ and is orthogonal to $S_{q_\ell+h_0}$ since $v(2^{-q_\ell}\cdot)\in S_{h_0}$ on $[0,1]$ for every $v\in S_{q_\ell+h_0}$. By Section~\ref{subsec:bspline_sieves}, every product in the expansion of $\phi_\ell$ has weight $d_x(\kappa_x+2^{q_\ell+h_0})$. Since $u$ is supported on $[1/2,1]$, $\phi_\ell$ is supported on $C_\ell\setminus C_{\ell+1}$ up to null sets. The functions $\phi_\ell$ have mean zero and unit norm, and their disjoint supports give orthogonality. Hence $D_a\phi_\ell=2^{-aq_\ell}\phi_\ell$ for $\ell\ge\ell_0$, and $D_af=f$ whenever $\langle f,\phi_\ell\rangle=0$ for all $\ell\ge\ell_0$. In particular, $D_0=I$.

For $a>0$, $D_a$ in \eqref{eq:brs-attenuation} need not map nonnegative functions to nonnegative functions. To obtain a transition kernel, take $R_c=cI+(1-c)\Pi_{\rm av}$ for $0<c<1$, where $(\Pi_{\rm av}f)(x)=|E|^{-1}\int_E f(z)\,dz$ for $x\in E=C_\ell\setminus C_{\ell+1}$, $\ell\ge0$. Since $\Pi_{\rm av}\phi_\ell=0$, we have $R_cD_a=cD_a+(1-c)\Pi_{\rm av}$. For $x\in E$, the kernel of $R_cD_a$ assigns mass $c$ to $x$ and has density
\[
 \frac{1-c}{|E|}-c\,\mathds{1}\{\ell\ge\ell_0\}(1-2^{-aq_\ell})\phi_\ell(x)\phi_\ell(z),\qquad z\in E.
\]
By \eqref{eq:brs-attenuation}, $|E|\|\phi_\ell\|_\infty^2\le\|u\|_\infty^{2d_x}$. Choose $c$ so that $c\|u\|_\infty^{2d_x}\le1-c$. The density is then nonnegative and integrates to $1-c$. Thus, $R_cD_a$ is a symmetric transition kernel with uniform invariant distribution. Since $R_c\phi_\ell=c\phi_\ell$, \eqref{eq:brs-attenuation} gives $R_cD_a\phi_\ell=c\,2^{-aq_\ell}\phi_\ell$ for $\ell\ge\ell_0$.

We now construct a map $F$ from the structural unit cube to the instrument unit cube. Starting with these two cubes, choose a permutation $\pi$ of $\{1,\ldots,L\}$ and pair structural subcube $i$ with instrument subcube $\pi(i)$. Repeat this for each of the $L$ pairs, allowing a different permutation for each pair. This defines a tree whose root is the pair of unit cubes. Each node is a pair of cubes and its children are the $L$ pairs obtained at the next subdivision. We refer to the collection of permutations as a tree of permutations. The subtree at a node consists of its permutation and those of all its descendants.

For almost every $x$, the instrument cubes paired with the successive structural cubes containing $x$ are nested and shrink to a single point $F(x)$. Reversing the permutations gives $F^{-1}$ up to null sets. Since paired cubes have equal probability, $F$ preserves the uniform measure. Write $U_F f=f\circ F^{-1}$, so that $U_F^*v=v\circ F$. Draw $X$ uniformly, draw a point from $R_cD_a$ given $X$ and apply $F$ to that point to obtain $W$. By symmetry of the kernel, the conditional mean of $f(X)$ given $W$ is $(R_cD_af)(F^{-1}(W))=(U_FR_cD_af)(W)$.

We use $D_a$ to obtain the rate $J^{-a/d_x}$ in \eqref{eq:brs-geometry}. We therefore require the projection of $U_FR_cf$ onto the instrument sieve to have norm at least a fixed fraction of $\|f\|$. For the second infimum in \eqref{eq:brs-geometry} we impose the analogous bound on the adjoint $R_cU_F^*$. To allow for ties, we enlarge the space of functions being projected and reduce the space onto which we project as in Step~1. Specifically, we seek $F$, $J_0\ge2$ and $\beta>0$ such that for all $J\ge J_0$,
\begin{equation}\label{eq:brs-pairing}
 \begin{aligned}
 \|\Pi_{\mathcal S_{w,K}^-}U_FR_cf\|&\ge\beta\|f\| &&(f\in\mathcal S_{x,J}^+),\\
 \|\Pi_{\mathcal S_{x,J}^-}R_cU_F^*v\|&\ge\beta\|v\| &&(v\in\mathcal S_{w,r}^+).
 \end{aligned}
\end{equation}
We first derive \eqref{eq:brs-geometry} from \eqref{eq:brs-pairing} and then construct $F$ independently of $a$ and $J_{\mathrm{lb}}$.

\paragraph{Step 3. Derivation of \eqref{eq:brs-geometry} from \eqref{eq:brs-pairing}.}
Suppose for now that \eqref{eq:brs-pairing} holds. For the finitely many $J<J_0$, it suffices to bound the smallest singular value of $(\langle T\psi_j,b_i\rangle)_{1\le i,j\le J}$ away from zero uniformly over the laws $\mathbb P_\lambda$. To this end, we mix in a small proportion of observations from the joint density $1+\delta_*\sum_{j=2}^{J_0}\psi_j(x)b_j(w)$ relative to the product marginals. The sum is bounded and centered in each variable, so a sufficiently small $\delta_*>0$ gives a nonnegative density with uniform marginals. Let $T_*$ be the corresponding conditional expectation operator. By orthonormality, $T_*\psi_1=b_1$ and $T_*\psi_j=\delta_*b_j$ for $2\le j\le J_0$. Let $T_\xi=(1-\xi)U_FR_c+\xi T_*$. The determinant of the leading $J\times J$ block of $T_\xi$ is a polynomial in $\xi$ that equals $\delta_*^{J-1}$ at $\xi=1$. Choose $0<\xi<\min\{1,\beta/4\}$ avoiding the finitely many roots for $J<J_0$. Since $\|T_\xi-U_FR_c\|\le2\xi$ by contraction, \eqref{eq:brs-pairing} holds with $T_\xi,T_\xi^*$ in place of $U_FR_c,R_cU_F^*$ and $\beta/2$ in place of $\beta$.

We choose $\ell_0$ so large that $C_{\ell_0}$ is disjoint from the image of the smaller structural rectangle in Step~1 and $d_x(\kappa_x+2^{q_{\ell_0}+h_0})$ exceeds the weight of the $J_0$th structural product. For $\ell\ge\ell_0$, the support and zero integral of $\phi_\ell$ give $T_{J_{\mathrm{lb}}}\phi_\ell=0$. Also, $\phi_\ell\perp\mathcal S_{x,J_0}$, so $T_*\phi_\ell=0$. By \eqref{eq:brs-attenuation}, $D_af=f$ for $f\in\mathcal S_{x,J_0}$, $T_{J_{\mathrm{lb}}}D_a=T_{J_{\mathrm{lb}}}$ and $T_*D_a=T_*$. Under $\mathbb P_{\rm tail}$ we now draw $(X,W)$ as in Step~2 with probability $1-\xi$ and from the density defining $T_*$ with probability $\xi$. Applying $U_X^{-1}$ and $U_W^{-1}$ gives the law on the original supports. Since both components have uniform marginals in the transformed coordinates, the operator under $\mathbb P_{\rm tail}$ is $(1-\xi)U_FR_cD_a+\xi T_*=T_\xi D_a$. Substituting into \eqref{eq:common-observation-mixture} gives
\begin{equation}\label{eq:brs-factor}
 T=(1-\omega)T_\xi D_a+\omega T_{J_{\mathrm{lb}}}
   =\overline T D_a,\qquad
 \overline T=(1-\omega)T_\xi+\omega T_{J_{\mathrm{lb}}}.
\end{equation}
Let $2\beta_0$ be the minimum of $\beta/2$ and the smallest singular values of the leading $J\times J$ blocks of $T_\xi$ for $J<J_0$. Take $0<\omega<\beta_0/2$. Since $\|\overline T-T_\xi\|\le2\omega$, the smallest singular value of $(\langle\overline T\psi_j,b_i\rangle)_{1\le i,j\le J}$ is at least $2\beta_0-2\omega\ge\beta_0$ for $J<J_0$. For $J\ge J_0$ and $f\in\mathcal S_{x,J}^+$, we have $\|\Pi_{\mathcal S_{w,K}^-}\overline T f\|\ge\|\Pi_{\mathcal S_{w,K}^-}T_\xi f\|-2\omega\|f\|\ge\beta_0\|f\|$. Applying the same argument to the adjoint gives $\|\Pi_{\mathcal S_{x,J}^-}\overline T^*v\|\ge\beta_0\|v\|$ for $v\in\mathcal S_{w,r}^+$.

For the first infimum in \eqref{eq:brs-geometry}, the products of weight $t=d_x(\kappa_x+2^{q_\ell+h_0})$ occupy positions $\dim V(t-1)+1$ through $\dim V(t)$, both of order $2^{q_\ell d_x}$. If $\phi_\ell$ is not orthogonal to $\mathcal S_{x,J}$, then $2^{q_\ell d_x}\lesssim J$ and all the products in $\phi_\ell$ belong to $\mathcal S_{x,J}^+$. Thus, for $f\in\mathcal S_{x,J}$, \eqref{eq:brs-attenuation} gives $D_af\in\mathcal S_{x,J}^+$ and $\|D_af\|\gtrsim J^{-a/d_x}\|f\|$ since $2^{-aq_\ell}\gtrsim J^{-a/d_x}$ for every such $\ell$. By \eqref{eq:brs-factor}, for $J\ge J_0$ we have
\[
 \|\Pi_{\mathcal S_{w,K}}Tf\|\ge\|\Pi_{\mathcal S_{w,K}^-}\overline T D_af\|
 \ge\beta_0\|D_af\|\gtrsim J^{-a/d_x}\|f\|.
\]
For the upper bound, take $J$ large and choose the largest $\ell\ge\ell_0$ for which $\mathcal S_{x,J}$ contains all products of weight $d_x(\kappa_x+2^{q_\ell+h_0})$. Then $\phi_\ell\in\mathcal S_{x,J}$ and $2^{q_\ell d_x}\asymp J$ since $2^{q_{\ell+1}d_x}=L2^{q_\ell d_x}$. By \eqref{eq:brs-attenuation} and \eqref{eq:brs-factor}, $\|\Pi_{\mathcal S_{w,K}}T\phi_\ell\|\le 2^{-aq_\ell}\|\overline T\phi_\ell\|\le2^{-aq_\ell}\lesssim J^{-a/d_x}$. Increasing the constant gives the upper bound for the finitely many smaller $J$.

For the second infimum in \eqref{eq:brs-geometry}, we use the fact that $\mathcal S_{x,J}^-$ contains either all or none of the products at each weight. Since each $2^{-aq_\ell}$ is positive, $D_a(\mathcal S_{x,J}^-)=\mathcal S_{x,J}^-$ by \eqref{eq:brs-attenuation}. By \eqref{eq:brs-factor}, $\Pi_{\mathcal S_{w,K}}\overline T(\mathcal S_{x,J}^-)=\Pi_{\mathcal S_{w,K}}T(\mathcal S_{x,J}^-)\subseteq\mathcal V_{J,K}$. For $J\ge J_0$ and $v\in\mathcal S_{w,r}$, we have
\[
 \|\Pi_{\mathcal V_{J,K}}v\|
 \ge\sup_{g\in\mathcal S_{x,J}^-,\,\|g\|=1}
 |\langle v,\Pi_{\mathcal S_{w,K}}\overline T g\rangle|
 =\|\Pi_{\mathcal S_{x,J}^-}\overline T^*v\|\ge\beta_0\|v\|,
\]
where the first inequality uses $\|\Pi_{\mathcal S_{w,K}}\overline T g\|\le1$, the equality uses $v\in\mathcal S_{w,K}$ and the last inequality uses $v\in\mathcal S_{w,r}^+$.

For $J<J_0$, $D_a$ is the identity on $\mathcal S_{x,J}$. The bound on the leading $J\times J$ block of $\overline T$ therefore gives $\|\Pi_{\mathcal S_{w,J}}Tf\|\ge\beta_0\|f\|$ for $f\in\mathcal S_{x,J}$ and $\|\Pi_{\mathcal S_{x,J}}T^*v\|\ge\beta_0\|v\|$ for $v\in\mathcal S_{w,r}\subseteq\mathcal S_{w,J}$. Since $\mathcal S_{w,J}\subseteq\mathcal S_{w,K}$ and $\|\Pi_{\mathcal V_{J,K}}v\|\ge\|\Pi_{\mathcal S_{x,J}}T^*v\|$ by the same supremum argument, this proves \eqref{eq:brs-geometry} for all $J$. It remains to choose the permutations in \eqref{eq:brs-pairing}.

\paragraph{Step 4. Dimensions of the local spline spaces.}
We prove \eqref{eq:brs-pairing} by bounding the projections on each pair of cubes and adding the squared bounds. For the first projection, we restrict $f\in\mathcal S_{x,J}^+$ to a structural cube. On the paired instrument cube we use test functions that belong to $\mathcal S_{w,K}^-$ when extended by zero. Test functions on different cubes are then orthogonal. For the reverse projection we restrict $v\in\mathcal S_{w,r}^+$ to an instrument cube and extend test functions on the paired structural cube by zero into $\mathcal S_{x,J}^-$. We choose the depth $\ell$ so that $M_0\le J/L^\ell<LM_0$ for $J\ge J_0$, where we specify $M_0$ and $J_0\ge M_0$ below. This keeps the number of coefficients on each cube bounded as $J$ increases.

For a given basis and weight cutoff $t$, let $V_{\rm loc}$ contain the restrictions of the splines in $V(t)$ to a cube. We construct a subspace $V_{\rm test}$ whose functions extend by zero into $V(t)$. In comparing dimensions, we use different cutoffs on the two cubes. For example, in the first projection we compare $V_{\rm loc}$ for $\mathcal S_{x,J}^+$ with $V_{\rm test}$ for $\mathcal S_{w,K}^-$. We show that there are at least twice as many independent test functions as coefficients to determine.

In dimension $d$, rescale a cube of side $2^{-q}$ to the unit cube, where $q=b\ell/d$. To impose the boundary conditions for extension by zero and bound the dimensions in Step~6, we use a basis whose $\kappa$th derivatives are Walsh functions or zero. For $x=\sum_{i\ge1}2^{-i}x_i$ in $[0,1)$, let $w_D(x)=\prod_{i\in D}(-1)^{x_i}$, where $x_i$ are the binary digits of $x$ and $D$ is a finite set of positive integers. Take $w_\varnothing=1$. By independence of the digits under the uniform measure, the $2^j$ functions with $D\subseteq\{1,\ldots,j\}$ form an orthonormal basis for functions constant on the $2^j$ dyadic intervals. The $\kappa$th derivative of a spline of degree $\kappa$ and mesh $2^{-j}$ is constant on these intervals. Thus, integrating the Walsh functions $\kappa$ times from zero and adding $x^i/i!$, $0\le i<\kappa$, gives a basis for the spline space. Write $I^\kappa w_D$ for the integrated functions.

We first determine which products are needed in $V_{\rm loc}$. A univariate spline on a grid of depth at most $q$ is a polynomial on the cube. A grid of depth $q+j$, $j\ge1$, gives mesh $2^{-j}$ after rescaling, so its splines use only $w_D$ with $D\subseteq\{1,\ldots,j\}$ in the $\kappa$th derivative. Accordingly, assign weight zero to the polynomials through degree $\kappa$, including $I^\kappa w_\varnothing$, and weight $\kappa+2^{q+\max D-1}$ to $I^\kappa w_D$ for $D\ne\varnothing$. Let $V_{\rm loc}$ be the span of all products of total weight at most $t$. Restricting a product in $V(t)$ to the cube cannot increase the weight in any coordinate, so the restriction belongs to $V_{\rm loc}$.

To extend a product spline by zero, it suffices for its univariate factors and their derivatives through order $\kappa-1$ to vanish at both endpoints. We therefore let $V_{\rm test}$ be the span of the products in $V_{\rm loc}$ that use $I^\kappa w_D$ with $|D|\ge\kappa$ on every axis. Note that $\int_0^1 x^i w_D(x)\,dx=0$ for $i<|D|$ since each term in the expansion of $x^i$ misses some digit in $D$. For $|D|\ge\kappa$, this gives $(I^\kappa w_D)^{(i)}(1)=\frac{1}{(\kappa-1-i)!}\int_0^1(1-x)^{\kappa-1-i}w_D(x)\,dx=0$ for $0\le i<\kappa$, and the same derivatives vanish at zero by construction. Rescaling back and extending by zero therefore gives a spline on the grid of depth $q+\max D$ using only weights at most $\kappa+2^{q+\max D-1}$. Thus, every function in $V_{\rm test}$ extends by zero into $V(t)$. For the projection of $1$ in Step~6, we need a test function with nonzero integral. For $t/2^q$ sufficiently large we can take $D=\{1,\ldots,\kappa\}$ on every axis. Then $\int_0^1 I^\kappa w_D(x)\,dx=\int_0^1(1-x)^\kappa w_D(x)\,dx/\kappa!\ne0$ since only the terms using each of the $\kappa$ digits once contribute and their integrals have the same sign.

For $\mathcal L=V_{\rm loc}$ or $V_{\rm test}$, we have
\begin{equation}\label{eq:brs-local-size}
 \dim\mathcal L=L^{-\ell}\dim V(t)+O\big(H^{d-1}(1+\log H)^{\kappa-1}\big),
 \qquad H=t/2^q\ge1.
\end{equation}
Indeed, there are $2^{j-1}$ sets $D$ with $\max D=j$, compared with $2^{q+j-1}$ original indices of the same weight. Thus, for products with grid depth greater than $q$ on every axis, the local count equals the original count divided by $2^{qd}=L^\ell$. The remaining original products have at least one coordinate of grid depth at most $q$, with $O(2^q)$ choices on that axis and $O(t)$ on each other axis. Dividing by $L^\ell$ gives $O(H^{d-1})$. The local products with a polynomial factor also number $O(H^{d-1})$ since there are only $\kappa+1$ such factors on each axis. To pass from $V_{\rm loc}$ to $V_{\rm test}$, we omit at most $O((1+\log H)^{\kappa-1})$ factors per axis by counting subsets of size less than $\kappa$ among $O(1+\log H)$ digits. Multiplying by $O(H^{d-1})$ for the other axes gives \eqref{eq:brs-local-size}.

Write $m_{\rm loc}=\dim V_{\rm loc}$ and $m_{\rm test}=\dim V_{\rm test}$, using the respective weight cutoffs of $\mathcal S_{x,J}^+,\mathcal S_{w,K}^-$ for the first projection and of $\mathcal S_{w,r}^+,\mathcal S_{x,J}^-$ for the second. By \eqref{eq:brs-count},
\[
 \frac{\dim\mathcal S_{w,K}^-}{\dim\mathcal S_{x,J}^+}\ge\frac{K}{4J}-o(1),
 \qquad
 \frac{\dim\mathcal S_{x,J}^-}{\dim\mathcal S_{w,r}^+}\ge\frac{J}{4r}-o(1).
\]
Since $K=10J$ and $r/J\to1/10$, both ratios have limit inferior at least $5/2$. For all four cutoffs, $L^{-\ell}\dim V(t)\asymp H^d\asymp J/L^\ell$. Since $J/L^\ell\ge M_0$, we can make the relative error $O(H^{-1}(1+\log H)^{\kappa-1})$ in \eqref{eq:brs-local-size} arbitrarily small by increasing $M_0$. Thus, we can choose $M_0$ and then $J_0\ge M_0$ so that $m_{\rm test}\ge2m_{\rm loc}$ for both projections whenever $J\ge J_0$. With $M_0$ fixed, $J/L^\ell<LM_0$ also bounds $H$ from above. Hence $\max D$ is bounded. There are only finitely many products to choose from and thus only finitely many pairs of local spaces.

\paragraph{Step 5. Matrices of the local projections.}
Fix a pair of cubes at depth $\ell$, rescale both to unit cubes and let $F$ denote the map defined by the subtree at this pair. On the structural cube $C_\ell$ containing the origin, the sets $C_{\ell+j}\setminus C_{\ell+j+1}$ rescale to $C_j\setminus C_{j+1}$ for $j\ge0$. Thus, the first projection in \eqref{eq:brs-pairing} uses $\Pi_{V_{\rm test}}U_FR_c$ on this pair. Each other structural cube lies in a single $C_j\setminus C_{j+1}$, $j<\ell$. On such a cube $R_cf$ is $cf$ plus a constant and hence belongs to $V_{\rm loc}$ after rescaling. It suffices there to bound $\Pi_{V_{\rm test}}U_F$ on $V_{\rm loc}$. For the reverse projection we use $\Pi_{V_{\rm test}}R_cU_F^*$ and $\Pi_{V_{\rm test}}U_F^*$ with the roles of the two cubes reversed, as shown in Step~9.

Fix orthonormal bases of $V_{\rm loc}$ and $V_{\rm test}$ for each pair of spaces in Step~4. Each projection has a matrix with $m_{\rm loc}$ columns and $m_{\rm test}$ rows. To see how the entries depend on the permutations, choose $s$ so that after $s$ further subdivisions all the functions in the finitely many spaces are polynomials on each of the $k=L^s$ cells. Counting the current node as depth zero, fix the permutations at depths $0,\ldots,s$. This pairs the cells and also their children. Give paired cells the same index $i$. In each structural cell choose the child at the upper corner. Since it does not contain the origin, $\Pi_{\rm av}f$ is constant on this child even when the cell contains the origin. Let $F_i$ map the chosen child to its partner, with both children rescaled to unit cubes. Fix the entire subtree at every other pair of children. This leaves $k$ subtrees whose permutations we can choose separately.

Let $\mathbf v_x$ consist of the nonconstant monomials of degree at most $\kappa_x$ in each coordinate, centered under the uniform measure on the structural unit cube. Define $\mathbf v_w$ similarly for degree $\kappa_w$ on the instrument unit cube. For $\Pi_{V_{\rm test}}U_F$ and $\Pi_{V_{\rm test}}U_FR_c$, the matrix has the form
\begin{equation}\label{eq:brs-local-matrix}
 N(\Xi)=N_*+\frac{c_0}{L^{s+1}}\sum_{i=1}^k \Gamma_i'\Xi_i\Lambda_i,\qquad
 \Xi_i=\int\mathbf v_w(F_i(x))\mathbf v_x(x)'\,dx,
\end{equation}
where $\Xi=(\Xi_1,\ldots,\Xi_k)$, $c_0=1$ for $U_F$ and $U_F^*$, and $c_0=c$ for $U_FR_c$ and $R_cU_F^*$. To verify \eqref{eq:brs-local-matrix}, let $u$ and $v$ be the coefficient vectors of $f\in V_{\rm loc}$ and $g\in V_{\rm test}$. On the chosen children of cell pair $i$, write $f$ as a constant plus $(\Lambda_i u)'\mathbf v_x$ and $g$ as a constant plus $(\Gamma_i v)'\mathbf v_w$. Since $F_i$ preserves the uniform measure, the integrals involving a constant do not depend on $F_i$. We include these integrals and those over the other children in $N_*$. The part of $\langle U_F f,g\rangle$ that depends on $F_i$ is
\[
 L^{-(s+1)}\int (\Gamma_i v)'\mathbf v_w(F_i(x))\mathbf v_x(x)'\Lambda_i u\,dx
 =L^{-(s+1)}(\Gamma_i v)'\Xi_i\Lambda_i u,
\]
where $L^{-(s+1)}$ is the volume of the chosen child. For $\langle U_FR_cf,g\rangle$, the contribution is $cL^{-(s+1)}(\Gamma_i v)'\Xi_i\Lambda_i u$ since $\Pi_{\rm av}f$ is constant on the chosen structural child. Adding the contributions over $i$ to $v'N_*u$ gives $v'N(\Xi)u$.

For the reverse projection, $\Lambda_i u$ gives the coefficients of $f$ on the instrument child and $\Gamma_i v$ those of $g$ on the structural child. Since $\langle R_cU_F^*f,g\rangle=\langle f,U_FR_cg\rangle$ and $\langle U_F^*f,g\rangle=\langle f,U_Fg\rangle$, the contribution is $c_0L^{-(s+1)}(\Gamma_i v)'\Xi_i'\Lambda_i u$. Thus, we use \eqref{eq:brs-local-matrix} with $\Xi_i'$ in place of $\Xi_i$ for the reverse projection.

\paragraph{Step 6. Rank of the local projections.}
Fix one of the local projections and all the permutations outside the $k$ subtrees chosen in Step~5. We first allow the entries of $\Xi_1,\ldots,\Xi_k$ to vary freely and show that $N(\Xi)$ has full column rank for some $\Xi$. In Step~7 we obtain full column rank with $\Xi_1,\ldots,\Xi_k$ generated by permutations as in \eqref{eq:brs-local-matrix}.

For a coefficient vector $u$, changing $\Xi_i$ can affect $N(\Xi)u$ only if $\Lambda_i u\ne0$. In that case $\Xi_i\Lambda_i u$ can take any value, so we can change $N(\Xi)u$ by any vector in $\operatorname{range}(\Gamma_i')$. The same holds for the reverse projection with $\Xi_i'$ in place of $\Xi_i$. For $I\subseteq\{1,\ldots,k\}$, let $E_I=\bigcap_{i\notin I}\ker\Lambda_i$. If $I=\{i:\Lambda_i u\ne0\}$, then $u\in E_I$ and the possible changes in $N(\Xi)u$ form the space $\sum_{i\in I}\operatorname{range}(\Gamma_i')$. We show that for every $I\subseteq\{1,\ldots,k\}$,
\begin{equation}\label{eq:brs-local-rank}
 \dim E_I\le 1+(m_{\rm loc}-1)\frac{|I|}{k},\qquad
 \dim\Big(\sum_{i\in I}\operatorname{range}(\Gamma_i')\Big)
 \ge m_{\rm test}\frac{|I|}{k}.
\end{equation}
For both inequalities we use the following fact. In the span of $p$ orthonormal products of Walsh functions, any subspace supported on a set of measure $v$ has dimension at most $pv$. Indeed, complete an orthonormal basis of the subspace to one of the span. The sum of squares is unchanged by the change of basis and equals $p$ almost everywhere since each Walsh product takes values in $\{-1,1\}$. Integrating over the set gives the bound since each basis function of the subspace contributes one.

For the first inequality in \eqref{eq:brs-local-rank}, $\Lambda_i u=0$ means that the function with coefficient vector $u$ is constant on the chosen child of cell $i$. As a polynomial on cell $i$, it must be constant on the whole cell. Thus, for $u\in E_I$ every derivative of positive order vanishes on the interiors of the cells outside $I$. To apply the dimension bound for Walsh products, group the products in $V_{\rm loc}$ by a multi-index $\gamma$. In each coordinate assign order $j$ to $x^j/j!$ for $j<\kappa$ and order $\kappa$ to $I^\kappa w_D$. Applying $\partial^\gamma$ to the products in group $\gamma$ gives orthonormal Walsh products.

Starting with $E_I$, take the derivatives $\partial^\gamma$ for $\gamma\ne0$ in decreasing order of $|\gamma|$. At each step retain only the functions $f$ for which $\partial^\gamma f=0$ on the cell interiors. Suppose the groups already treated have zero coefficients. Every remaining group other than $\gamma$ has smaller order in at least one coordinate, even if it has the same total order. Hence only group $\gamma$ contributes to $\partial^\gamma f$, and its coefficients are zero if the derivative vanishes, by orthogonality of the Walsh products. If the group contains $p$ products, the derivative lies in the span of the corresponding $p$ Walsh products and vanishes outside the cells in $I$. By the dimension bound just proved, imposing $\partial^\gamma f=0$ reduces the dimension by at most $p|I|/k$. There are $m_{\rm loc}-1$ nonconstant products in all. Only constants remain after the last derivative, giving the first inequality in \eqref{eq:brs-local-rank}.

For the second inequality in \eqref{eq:brs-local-rank}, differentiate $\kappa$ times on every axis of the test cube. This derivative maps the $m_{\rm test}$ basis products in Step~4 to orthonormal Walsh products and is therefore injective. A function with coefficient vector in $\bigcap_{i\in I}\ker\Gamma_i$ is constant on each cell in $I$, so its derivative vanishes there. Hence $\dim(\bigcap_{i\in I}\ker\Gamma_i)\le m_{\rm test}(1-|I|/k)$. The second inequality in \eqref{eq:brs-local-rank} follows since $(\bigcap_{i\in I}\ker\Gamma_i)^\perp=\sum_{i\in I}\operatorname{range}(\Gamma_i')$.

We now choose $\Xi$ to maximize $\sum_{I\subseteq\{1,\ldots,k\}}\dim(N(\Xi)E_I)$. The maximum exists since the sum takes only finitely many integer values. Suppose $N(\Xi)u=0$ for some $u\ne0$ and let $I=\{i:\Lambda_i u\ne0\}$. Then $u\in E_I$. The coefficient vector $u_0$ of the constant function $1$ also belongs to $E_I$ since $\Lambda_i u_0=0$ for all $i$. By \eqref{eq:brs-local-matrix}, $N(\Xi)u_0$ does not depend on $\Xi$. Since $U_F1=U_F^*1=R_c1=1$, $N(\Xi)u_0$ represents $\Pi_{V_{\rm test}}1$, which is nonzero by Step~4. Thus, $u$ and $u_0$ are linearly independent and $\dim E_I\ge2$. By \eqref{eq:brs-local-rank} and $m_{\rm test}\ge2m_{\rm loc}$,
\[
 \dim\Big(\sum_{i\in I}\operatorname{range}(\Gamma_i')\Big)
 \ge m_{\rm test}|I|/k\ge 2(\dim E_I-1)
 \ge\dim E_I>\dim(N(\Xi)E_I),
\]
where the strict inequality uses $N(\Xi)u=0$. Hence, for some $i\in I$ we can choose $w$ such that $\Gamma_i'w\notin N(\Xi)E_I$.

Add $t w(\Lambda_i u)'$ to $\Xi_i$ in \eqref{eq:brs-local-matrix}, or to $\Xi_i'$ for the reverse projection, and write $N_t$ for $N(\Xi)$ after this change. For every $z\in E_I$,
\[
 N_tz-N(\Xi)z=\frac{t c_0}{L^{s+1}}\langle\Lambda_i u,\Lambda_i z\rangle\Gamma_i'w.
\]
Taking $z=u$ gives $N_tu=t c_0 L^{-(s+1)}\|\Lambda_i u\|^2\Gamma_i'w$. For $t\ne0$, we have $\Gamma_i'w\in N_tE_I$ since $\Lambda_i u\ne0$. As $N_tz-N(\Xi)z$ is a multiple of $\Gamma_i'w$ for every $z\in E_I$, it follows that
\[
 N_tE_I=N(\Xi)E_I+\operatorname{span}\{\Gamma_i'w\},\qquad t\ne0.
\]
Since $\Gamma_i'w\notin N(\Xi)E_I$, we have $\dim(N_tE_I)=\dim(N(\Xi)E_I)+1$. For all sufficiently small $|t|$, $\dim(N_tE_{I_0})\ge\dim(N(\Xi)E_{I_0})$ for every $I_0\subseteq\{1,\ldots,k\}$. Indeed, in a fixed basis of $E_{I_0}$, any minor of $N_t|_{E_{I_0}}$ that is nonzero at $t=0$ stays nonzero by continuity. Since there are only finitely many $I_0$, we can take the same $t\ne0$ for all of them. Hence $\sum_{I_0}\dim(N_tE_{I_0})>\sum_{I_0}\dim(N(\Xi)E_{I_0})$ for this $t$, contradicting the choice of $\Xi$. Thus, $N(\Xi)$ has full column rank. Since its entries are affine in $\Xi$, $\det(N(\Xi)'N(\Xi))$ is a nonzero polynomial of degree at most $2m_{\rm loc}$.

For Step~8 we need the Euclidean norm of the coefficients of $\det(N(\Xi)'N(\Xi))$ to be bounded away from zero uniformly over the fixed permutations. The permutations held fixed in Step~5 range over a compact product of finite sets. If two trees agree through depth $j$, their images of a point off the cell boundaries lie in the same cube of diameter tending to zero as $j\to\infty$. For any structural spline $f$ and instrument spline $g$, continuity of $g$ thus gives continuity of $\int(R_cf)(x)g(F(x))\,dx$ and $\int f(x)g(F(x))\,dx$ in the permutations. The coefficients of the determinant are therefore continuous in the fixed permutations. Since the polynomial is nonzero for every choice of these permutations and only finitely many pairs of spaces occur, its coefficient norm is uniformly bounded away from zero.

\paragraph{Step 7. Moment matrices generated by the permutations.}
The matrices $\Xi_i$ in \eqref{eq:brs-local-matrix} must come from permutations. Let $\mathcal M$ be the set of moment matrices $\Xi_{\rm root}=\int\mathbf v_w(F(x))\mathbf v_x(x)'\,dx$ obtained by varying the tree on a pair of unit cubes. Since we can choose the $k$ subtrees separately, the possible values of $\Xi$ are exactly $\mathcal M^k$. By Step~6, it suffices to show that no nonzero polynomial vanishes on $\mathcal M^k$. We first prove this for one matrix and then apply the result to each argument of $\det(N(\Xi)'N(\Xi))$.

Let $\pi$ be the permutation at the root of a tree. Integrating over the $L$ children gives
\begin{equation}\label{eq:brs-moment}
 \Xi_{\rm root}=L^{-1}\sum_{i=1}^L
 \{\overline{\mathbf v}_{w,\pi(i)}\overline{\mathbf v}_{x,i}'
    +H_{w,\pi(i)}\Xi_i H_{x,i}'\},
\end{equation}
where $\Xi_i$ is the moment matrix for the subtree at child $i$ and $\overline{\mathbf v}_{x,i},\overline{\mathbf v}_{w,\pi(i)}$ are the averages of $\mathbf v_x,\mathbf v_w$ on child $i$ and its partner. Indeed, after rescaling the two children to unit cubes, the monomial vectors become $\overline{\mathbf v}_{x,i}+H_{x,i}\mathbf v_x$ and $\overline{\mathbf v}_{w,\pi(i)}+H_{w,\pi(i)}\mathbf v_w$. The cross terms integrate to zero since both marginals are uniform and the monomials are centered. Ordering the monomials by total degree gives triangular matrices $H_{x,i},H_{w,\pi(i)}$ with nonzero diagonal entries. Thus, if we fix $\pi$ and all $\Xi_j$ with $j\ne i$, the map $\Xi_i\mapsto\Xi_{\rm root}$ in \eqref{eq:brs-moment} is affine and invertible.

We first vary $\pi$ to show that differences of elements of $\mathcal M$ span the matrix space. Draw the permutations independently and uniformly at every node. For each $x$ off the cell boundaries, $F(x)$ is uniform since at each subdivision the partner of the child containing $x$ is uniform among the $L$ children. Hence $\mathbb E[\Xi_i]=0$ and \eqref{eq:brs-moment} gives $\mathbb E[\Xi_{\rm root}\mid\pi]=L^{-1}\sum_i\overline{\mathbf v}_{w,\pi(i)}\overline{\mathbf v}_{x,i}'$. Interchanging the partners $j_1,j_2$ of $i_1,i_2$ changes this conditional mean by
\[
 L^{-1}(\overline{\mathbf v}_{w,j_2}-\overline{\mathbf v}_{w,j_1})
       (\overline{\mathbf v}_{x,i_1}-\overline{\mathbf v}_{x,i_2})'.
\]
To see that the vectors $\overline{\mathbf v}_{x,i}$ span the coordinate space of $\mathbf v_x$, suppose a nonzero linear combination of the centered monomials has zero average on every child. Its average over a cube of the same size is a polynomial in the lower corner of the cube, of degree at most $\kappa_x$ in each coordinate. It vanishes on a grid with $2^{b/d_x}>\kappa_x$ points on each axis and hence vanishes identically. This is impossible since averaging preserves the terms of highest total degree. The same argument applies to $\overline{\mathbf v}_{w,j}$. Since the averages sum to zero on each side, their pairwise differences span the respective spaces. Any two distinct structural children can be paired with any two distinct instrument children. Thus, the changes in $\mathbb E[\Xi_{\rm root}\mid\pi]$ span the matrix space. Each change is a difference of two averages of elements of $\mathcal M$ and hence belongs to the span of differences of elements of $\mathcal M$.

Now suppose a nonzero polynomial vanishes on $\mathcal M$ and let $P$ be one of smallest degree. Fix $\pi$ and all $\Xi_i$ with $i>2$ in \eqref{eq:brs-moment}. Replacing $\Xi_2$ by $\widetilde\Xi_2$, both in $\mathcal M$, gives
\[
 P\big(\Xi_{\rm root}+L^{-1}H_{w,\pi(2)}(\widetilde\Xi_2-\Xi_2)H_{x,2}'\big)
 -P(\Xi_{\rm root})=0,\qquad \Xi_1\in\mathcal M.
\]
As a polynomial in $\Xi_1$, the difference has degree strictly less than that of $P$ since the two arguments differ by a matrix independent of $\Xi_1$. By minimality the difference is zero for every matrix $\Xi_1$. The affine map from $\Xi_1$ to $\Xi_{\rm root}$ is invertible, so the equality holds for every $\Xi_{\rm root}$. Thus, $P$ is invariant under translation by $L^{-1}H_{w,\pi(2)}(\widetilde\Xi_2-\Xi_2)H_{x,2}'$. It is also invariant under real multiples of each such translation since a univariate polynomial constant at all integers is constant. Since the differences $\widetilde\Xi_2-\Xi_2$ with $\widetilde\Xi_2,\Xi_2\in\mathcal M$ span the matrix space and $H_{w,\pi(2)}$ and $H_{x,2}$ are invertible, the translations also span the matrix space. Hence $P$ is constant and must be zero, a contradiction.

Finally, if a polynomial vanishes on $\mathcal M^k$, fix its last $k-1$ arguments in $\mathcal M$. As a polynomial of the first argument it vanishes on $\mathcal M$, so it vanishes for every value of that argument. Repeating this argument for each remaining variable shows that the polynomial is identically zero. In particular, some choice of the $k$ subtrees gives $\det(N(\Xi)'N(\Xi))>0$ for the projection fixed in Step~6.

\paragraph{Step 8. A uniform lower bound on the smallest singular values.}
For \eqref{eq:brs-pairing} we need $\sigma_{\min}(N(\Xi))\ge\epsilon>0$ for every local matrix at every node of a single tree. Step~7 gives full column rank for one matrix at one node. We cannot choose the permutations at each node separately since changing a subtree can change the moment matrices at its ancestors. If the $L$ subtrees already satisfy $\sigma_{\min}(N(\Xi))\ge\epsilon$ through their first $j$ levels, we need only check the new root.

Let $\mathbb Q_0$ be the law of independent uniform permutations at all nodes. Given $\mathbb Q_j$, draw $L$ independent subtrees with law $\mathbb Q_j$ and an independent uniform permutation at the root. Let $\mathbb Q_{j+1}$ be the law of this tree conditional on $\sigma_{\min}(N(\Xi))\ge\epsilon$ for every local matrix at the root. We show by induction that for suitable $\epsilon>0$ and $p\in(0,1)$, the probability that at least one local matrix at the new root has $\sigma_{\min}(N(\Xi))<\epsilon$ before conditioning is at most $p$ for all $j\ge0$.

Suppose the failure probabilities in constructing $\mathbb Q_1,\ldots,\mathbb Q_j$ are at most $p$. For any local matrix, all singular values are at most one since $U_F$, $U_FR_c$ and their adjoints are contractions. Thus, $\sigma_{\min}(N(\Xi))<\epsilon$ implies $\det(N(\Xi)'N(\Xi))\le\epsilon^2$. Divide the determinant by the Euclidean norm of its coefficients and denote the resulting polynomial by $P$. By Step~6, $|P(\Xi)|\le C\epsilon^2$ whenever $\sigma_{\min}(N(\Xi))<\epsilon$, uniformly over the permutations fixed in Step~5.

We first bound the probability that $|P(\Xi)|$ is small for $k=L^s$ independent trees. Let
\[
 q_j(t)=\max_{0\le i\le j}\sup_P \mathbb Q_i^{\otimes k}\{|P(\Xi)|\le t\},
\]
where $\Xi_1,\ldots,\Xi_k$ are the moment matrices of the trees. The supremum is over polynomials of unit coefficient norm and degree at most $2\max m_{\rm loc}$, with the maximum taken over the spaces in Step~4. We show that for $0<t<\delta$,
\begin{equation}\label{eq:brs-recursion}
 q_j(t)\le (1-p)^{-N_h}\{1-(L!)^{-N_h}\}q_j(t/\eta),
 \qquad N_h=k\sum_{i=0}^{h-1}L^i,
\end{equation}
where $h\ge1$, $\delta>0$ and $0<\eta<1$ are independent of $j,p,\epsilon$. Here $N_h$ counts the permutations in the first $h$ levels of the $k$ trees. The factor $(1-p)^{-N_h}$ comes from conditioning at these nodes. The factor $1-(L!)^{-N_h}$ arises because at least one choice of these permutations rules out $|P(\Xi)|\le t$ regardless of the remaining subtrees.

To choose $h$ and $\delta$, fix $P$. By Step~7 there are $k$ trees for which $P(\Xi)\ne0$. By continuity, we can fix the permutations in finitely many levels of these trees so that $|P(\Xi)|$ stays bounded away from zero for every choice of the permutations at deeper levels. Since the moment matrices are bounded, half this lower bound still holds for all polynomials with coefficients sufficiently close to those of $P$. A finite cover of the unit sphere of coefficients gives $h$ and $\delta$ such that, for each $P$, some choice of the first $h$ levels gives $|P(\Xi)|>\delta$ for every continuation.

We next account for conditioning in $\mathbb Q_i$. For any events $A,B$ with $\Pr(B)\ge1-p$, we have $\Pr(A\mid B)=\Pr(A\cap B)/\Pr(B)\le(1-p)^{-1}\Pr(A)$. Thus, for an upper bound we can drop the conditioning at the root of each tree and use the independent subtrees in the definition of $\mathbb Q_i$. We repeat this for the first $h$ levels, drawing independent uniform permutations once we reach $\mathbb Q_0$. This bounds $\mathbb Q_i^{\otimes k}\{|P(\Xi)|\le t\}$ by $(1-p)^{-N_h}$ times the probability under independent uniform permutations at depths $0,\ldots,h-1$ and independent subtrees with law $\mathbb Q_{\max\{i-h,0\}}$ at depth $h$. Fix one choice of the first $h$ levels for which $|P(\Xi)|>\delta$ for every continuation. Under this product law, that choice has probability $(L!)^{-N_h}$ and contributes zero for $t<\delta$.

For every other choice of the first $h$ levels, fix all but one subtree at depth $h$ in each tree. The $k$ remaining subtrees are independent with the same law $\mathbb Q_{\max\{i-h,0\}}$. Iterating \eqref{eq:brs-moment} expresses each argument of $P$ as an invertible affine function of the moment matrix of the corresponding subtree. There are finitely many linear parts and the translations range over a compact set. Since each substitution is invertible, the polynomial after substitution is nonzero. By compactness of the unit sphere of coefficients, its coefficient norm is bounded below by some $\eta\in(0,1)$ uniformly over the substitutions and $P$. Dividing by the coefficient norm gives another polynomial of unit coefficient norm and no larger degree. Under the product law, the conditional probability of $|P(\Xi)|\le t$ given the fixed permutations is therefore at most $q_j(t/\eta)$. Summing over the remaining choices of the first $h$ levels and multiplying by $(1-p)^{-N_h}$ gives \eqref{eq:brs-recursion}.

Choose $p>0$ so small that $\gamma=(1-p)^{-N_h}\{1-(L!)^{-N_h}\}<1$. For any integer $m\ge1$ and $0<t<\delta\eta^m$, iterating \eqref{eq:brs-recursion} gives $q_j(t)\le\gamma^m q_j(t/\eta^m)\le\gamma^m$. Thus, $q_j(t)$ tends to zero as $t\downarrow0$ uniformly in $j$ under the induction hypothesis.

We now return to the new root in the construction of $\mathbb Q_{j+1}$. The $k$ subtrees defining $\Xi_1,\ldots,\Xi_k$ in Step~5 start at depth $s+1$. To apply the bound for independent trees, we drop the conditioning at depths $1,\ldots,s$ as in the proof of \eqref{eq:brs-recursion}. There is no conditioning yet at the new root. Under the resulting product law, fix the permutations at depths $0,\ldots,s$ and all but the $k$ chosen subtrees at depth $s+1$. This fixes the coefficients of $P$ and leaves the $k$ subtrees independent with law $\mathbb Q_{\max\{j-s,0\}}$. Accounting for the $\sum_{i=1}^s L^i$ nodes at depths $1,\ldots,s$ gives, for each local matrix at the new root,
\[
 \Pr\{\sigma_{\min}(N(\Xi))<\epsilon\}
 \le (1-p)^{-\sum_{i=1}^s L^i}q_j(C\epsilon^2).
\]
Choose $m$ large enough that summing $(1-p)^{-\sum_{i=1}^s L^i}\gamma^m$ over the finitely many local matrices gives at most $p$. Then choose $\epsilon>0$ so that $C\epsilon^2<\delta\eta^m$. By the union bound, the probability that $\sigma_{\min}(N(\Xi))<\epsilon$ for at least one local matrix at the new root is at most $p$. This proves the induction step and also covers $j=0$, when there is no conditioning below the root.

Under $\mathbb Q_j$, $j\ge1$, we have $\sigma_{\min}(N(\Xi))\ge\epsilon$ for every local matrix at depths $0,\ldots,j-1$ by conditioning at the root and by construction of the subtrees. The sets of trees satisfying this inequality through depth $j-1$ are therefore nonempty and nested. They are closed by the continuity established in Step~6. By compactness we can fix one tree in their intersection.

\paragraph{Step 9. Proof of \eqref{eq:brs-pairing}.}
Fix the tree in Step~8 and take $J\ge J_0$ and $\ell$ as in Step~4. On a rescaled pair of cubes, let $u$ be the coefficient vector of $f\in V_{\rm loc}$ in the orthonormal basis on the structural cube. For the matrix in \eqref{eq:brs-local-matrix} representing $\Pi_{V_{\rm test}}U_F$ we have $\|\Pi_{V_{\rm test}}U_F f\|=\|N(\Xi)u\|\ge\epsilon\|u\|=\epsilon\|f\|$. Using the matrix of $\Pi_{V_{\rm test}}U_FR_c$ gives $\|\Pi_{V_{\rm test}}U_FR_cf\|\ge\epsilon\|f\|$.

For $f\in\mathcal S_{x,J}^+$, we apply the bound for $U_FR_c$ on $C_\ell$ since the averages over $C_i\setminus C_{i+1}$, $i\ge\ell$, rescale to $\Pi_{\rm av}$ on the unit cube. On each other structural cube at depth $\ell$, $R_cf$ equals $cf$ plus a constant. Its restriction therefore belongs to $V_{\rm loc}$ after rescaling, and we apply the bound for $U_F$ with $R_cf$ in place of $f$. After rescaling back, the test functions extended by zero span mutually orthogonal subspaces of $\mathcal S_{w,K}^-$. Thus, $\|\Pi_{\mathcal S_{w,K}^-}U_FR_cf\|^2$ is at least the sum of the squared local projection norms, each multiplied by the cube volume $L^{-\ell}$. We obtain
\[
 \|\Pi_{\mathcal S_{w,K}^-}U_FR_cf\|^2
 \ge\epsilon^2\{\|\mathds{1}_{C_\ell}f\|^2+\|\mathds{1}_{C_\ell^c}R_cf\|^2\}
 \ge c^2\epsilon^2\|f\|^2,
\]
where the last inequality follows from $\|R_c g\|^2=c^2\|g\|^2+(1-c^2)\|\Pi_{\rm av}g\|^2$ with $g=\mathds{1}_{C_\ell^c}f$. Indeed, $R_cg=\mathds{1}_{C_\ell^c}R_cf$ since $C_\ell^c$ is a union of whole sets $C_i\setminus C_{i+1}$.

For the reverse projection, let $g\in V_{\rm loc}$ on the rescaled instrument cube. Step~8 gives $\|\Pi_{V_{\rm test}}R_cU_F^*g\|\ge\epsilon\|g\|$ and $\|\Pi_{V_{\rm test}}U_F^*g\|\ge\epsilon\|g\|$, with $V_{\rm test}$ on the structural cube. For $v\in\mathcal S_{w,r}^+$, we apply the first inequality to $v$ on $F(C_\ell)$ after rescaling. Each other instrument cube is paired with a structural cube on which $\Pi_{\rm av}U_F^*v$ is constant. Hence $U_FR_cU_F^*v=cv+(1-c)U_F\Pi_{\rm av}U_F^*v$ equals $cv$ plus a constant on that instrument cube. Since $R_cU_F^*v=U_F^*(U_FR_cU_F^*v)$, we apply the second inequality to $U_FR_cU_F^*v$ on each such cube after rescaling. The test functions extended by zero now belong to $\mathcal S_{x,J}^-$. Summing over the cubes gives
\[
 \|\Pi_{\mathcal S_{x,J}^-}R_cU_F^*v\|^2
 \ge\epsilon^2\{\|\mathds{1}_{F(C_\ell)}v\|^2+\|\mathds{1}_{F(C_\ell)^c}U_FR_cU_F^*v\|^2\}
 \ge c^2\epsilon^2\|v\|^2,
\]
where the last inequality follows from $\|\mathds{1}_{F(C_\ell)^c}U_FR_cU_F^*v\|=\|R_c(\mathds{1}_{C_\ell^c}U_F^*v)\|\ge c\|\mathds{1}_{F(C_\ell)^c}v\|$. This proves \eqref{eq:brs-pairing} with $\beta=c\epsilon$. The choices of $F$, $J_0$ and $\beta$ in Steps~4--9 are independent of $a$, $J_{\mathrm{lb}}$, $n$ and $\alpha$. Thus, Step~3 gives \eqref{eq:brs-geometry} for the same bases for every admissible $a$.

\paragraph{Step 10. Sieve approximation and testing risk.}
For Assumption~\ref{ass:sieve_approximation}(i), recall from Step~1 that every univariate index among the first $N$ products is at most twice the weight of the $N$th product and hence is $O(N^{1/d})$. The $N$ functions are therefore polynomials of degree at most $\kappa$ in each coordinate on the cells of a common dyadic grid of mesh comparable to $N^{-1/d}$. On the unit cube the sup norm of such a polynomial is bounded by a constant times its $L^2$ norm. Rescaling to each cell of volume comparable to $N^{-1}$ gives $\|f\|_\infty^2\lesssim N\|f\|^2$ for every $f$ in the span of the first $N$ products. Since $G_{\psi,J}=I_J$ and $G_{b,K}=I_K$, taking the supremum over unit functions in $\mathcal S_{x,J}$ and $\mathcal S_{w,K}$ gives $\zeta_\psi(J)^2\lesssim J$ and $\zeta_b(K)^2\lesssim K$, respectively. Assumption~\ref{ass:sieve_approximation}(ii) holds by hypothesis.

For Assumption~\ref{ass:sieve_approximation}(iii), we return to the original coordinates and apply the spline approximation bound in Section~\ref{subsec:bspline_sieves} after transforming $W$. For $\varphi\in\mathcal H_0$, write $m(w)=m_{\widetilde{\mathbb P}}(U_W^{-1}(w);\varphi)$ for $w\in[0,1]^{d_w}$. Since $U_W$ need not be smooth on all of $\mathcal W$, we verify directly that $\|m\|_{H^{p_w}}$ is uniformly bounded. Recall that the replacement of $Y$ in Section~\ref{app:three_lower_bounds} and the mixture in \eqref{eq:common-observation-mixture} multiply the original conditional moment by $\lambda$ and $\omega$, respectively. For Lemmas~\ref{lem:general-boundary} and~\ref{lem:general-dense}, \eqref{eq:gen-moment} and \eqref{eq:gen-coefficients} express the original moment as a bounded constant plus a sum of bumps supported in $\mathcal W_1\cup\mathcal W_2$. By \eqref{eq:gen-profile-smooth} and the coefficient bounds used to prove \eqref{eq:gen-full-smooth}, the sum extended by zero has uniformly bounded $H^{p_w}(\R^{d_w})$ norm since $\nu\delta_{J_{\mathrm{lb}}}J_{\mathrm{lb}}^{p_w/d_w}\le1$. For Lemma~\ref{lem:threshold-lower}, \eqref{eq:threshold-moment} gives only a bounded constant and a bounded multiple of $b_0^{\mathrm W,\circ}$. Since $U_W$ is affine on the rectangle containing $\mathcal W_1$ and $\mathcal W_2$, a change of variables in the Fourier integral changes the Sobolev norm of the sum of bumps by at most a fixed factor. The constant part is unchanged. Thus, $\|m\|_{H^{p_w}}\lesssim1$ uniformly in $\varphi$ and the constructed laws.

Take $s=\min\{p_w,\kappa_w+1\}$. By Section~\ref{subsec:bspline_sieves}, $\|(I-\Pi_{\mathcal S_{w,K}})m\|\le C K^{-s/d_w}\|m\|_{H^s}$ for all sufficiently large $K$. For $s=p_w$ the error is at most $C_W K^{-p_w/d_w}$. For $s<p_w$, Sobolev interpolation and Young's inequality as in the discussion following Assumption~\ref{ass:sieve_approximation} give
\[
 \|(I-\Pi_{\mathcal S_{w,K}})m\|\le C K^{-s/d_w}\|m\|^{1-s/p_w}
 \le\tfrac12\|m\|+C_W K^{-p_w/d_w}.
\]
Thus, $\|\Pi_{\mathcal S_{w,K}}m\|\ge\tfrac12\|m\|-C_W K^{-p_w/d_w}$ in both cases, increasing $C_W$ if necessary for the finitely many small $K$. Since $U_W(W)$ is uniform on the unit cube and the instrument basis is evaluated at $U_W(W)$, we have $\|\Pi_{\mathcal S_{w,K}}m\|=\|\Pi_{b^K}m_{\widetilde{\mathbb P}}(\cdot;\varphi)\|_{L^2(W)}$ and $\|m\|=\|m_{\widetilde{\mathbb P}}(\cdot;\varphi)\|_{L^2(W)}$. This proves the first inequality in Assumption~\ref{ass:sieve_approximation}(iii) with $c_W=1/2$.

Conditional on $(X,W)$, the density of $Y$ in \eqref{eq:common-observation-mixture} is a convex combination of the two conditional densities, with weights that may depend on $(X,W)$. The two densities are bounded by $\bar f$ and $\lambda\le\bar f$, respectively, so the mixture is bounded by $\bar f$. By \eqref{eq:common-moment-transfer}, the prescribed Sobolev bound on $\mathcal W$ also holds. For a null law, take $h\in\mathcal I(\widetilde{\mathbb P})\cap\mathcal H_0$. Since $m_{\widetilde{\mathbb P}}(W;h)=0$, the density bound gives $|m_{\widetilde{\mathbb P}}(W;\varphi)|\le\bar f\,\mathbb E_{\widetilde{\mathbb P}}[|\varphi(X)-h(X)|\mid W]$. By conditional Jensen's inequality and the uniform marginal $\mu_X$,
\[
 \inf_{\varphi\in\mathcal H_{0,J_{\mathrm R}}}
 \|m_{\widetilde{\mathbb P}}(\cdot;\varphi)\|_{L^2(W)}
 \le\bar f\inf_{\varphi\in\mathcal H_{0,J_{\mathrm R}}}\|\varphi-h\|_{L^2(\mu_X)}
 \lesssim J_{\mathrm R}^{-3/4},
\]
where the last inequality follows from the approximation bound in Proposition~\ref{prop:minimax_common_class}. This proves the second inequality in Assumption~\ref{ass:sieve_approximation}(iii). For fixed $a$, the constants in Assumptions~\ref{ass:augmented_geometry_res} and~\ref{ass:sieve_approximation} are independent of $J_{\mathrm{lb}}$, $\theta$, $n$ and $\alpha$.

Finally, fix $\alpha\in(0,1)$. For each $n$ we use the construction corresponding to the largest term in \eqref{eq:intro_lower_rate} as in the proof of Theorem~\ref{thm:minimax_canonical_lower_sum}. Given a sample from $\mathbb P_\lambda$, apply the independent replacements described after \eqref{eq:common-moment-transfer}. The resulting sample has law $\widetilde{\mathbb P}^{\otimes n}$. For any $[0,1]$-valued test $\mathtt T_n$ on this sample, let $\mathtt T_n^*$ be its expectation over the replacements conditional on the original sample. Since neither $\omega$ nor $\mathbb P_{\rm tail}$ depends on $\theta$, the same test $\mathtt T_n^*$ satisfies $\mathbb E_{\mathbb P_\lambda^{\otimes n}}\mathtt T_n^*=\mathbb E_{\widetilde{\mathbb P}^{\otimes n}}\mathtt T_n$ for every $\theta$. The identity also holds for $1-\mathtt T_n$.

The proof of Theorem~\ref{thm:minimax_canonical_lower_sum} gives a uniform lower bound of $(3+\alpha)/4-o(1)$ on the sum of the two worst-case errors of $\mathtt T_n^*$ over the constructed laws $\mathbb P_\lambda$ at separation $c_\alpha\delta_n^\star$, where $c_\alpha$ already includes the factor $\lambda$. By \eqref{eq:common-moment-transfer}, the null laws remain in $\mathcal P_0$ and the alternatives in $\mathcal P_1(c_\alpha\delta_n^\star)$ become laws in $\mathcal P_1(\omega c_\alpha\delta_n^\star)$. All the resulting laws satisfy Assumptions~\ref{ass:augmented_geometry_res} and~\ref{ass:sieve_approximation}. Hence the sum of the two worst-case errors of $\mathtt T_n$ over the restricted class at separation $\omega c_\alpha\delta_n^\star$ is at least $(3+\alpha)/4-o(1)$. Taking the infimum over $\{0,1\}$-valued tests and then the limit inferior gives \eqref{eq:minimax_canonical_lower_sum_conclusion} with separation constant $\omega c_\alpha$ since $(3+\alpha)/4>\alpha$.
\end{proof}

\section{Proof of Theorem~\ref{thm:conditional_moment_power}}

\label{app:main_theorem_proofs}

This section proves the size and adaptive power conclusions of Theorem~\ref{thm:conditional_moment_power}. Section~\ref{app:common_auxiliary} collects the shared notation and technical lemmas, Section~\ref{app:augmented_size_control} proves size control, and Section~\ref{app:conditional_moment_power_proof} establishes uniform power at the separation rate $\delta_n$. For size and power, we first state the lemmas, use them to prove the corresponding part of the theorem, and then prove the lemmas. Throughout this section, $c,c_1,c_2,\ldots$ and $C,C_1,C_2,\ldots$ denote finite positive constants that may change from one occurrence to another.

When $p_{\mathrm R}=\infty$, Assumption~\ref{ass:sieve_approximation}(ii) gives $\log N_{[]}\!\left(\epsilon,\mathcal H_0,\|\cdot\|_\infty\right)\le C\log(e/\epsilon)\le C\epsilon^{-d_w/(2p_w)}$ for $0<\epsilon\le1$.
The approximation rate $J_{\mathrm R}^{-3/4}$ in Assumption~\ref{ass:sieve_approximation}(iii) does not depend on $p_{\mathrm R}$.
We can therefore apply the proof for finite $p_{\mathrm R}$ using $2p_w/d_w>3/2$ in place of $p_{\mathrm R}/d_{\mathrm R}$. Substituting $2p_w/d_w$ for $p_{\mathrm R}/d_{\mathrm R}$ in \eqref{eq:intro_adaptive_rate} gives composite null and quantile threshold terms $n^{-2p_w/(4p_w+d_w)}$ and $n^{-2p_w/(2p_w+d_w)}$, respectively, both no larger than $(\sqrt{\log\log n}/n)^{2p_w/(4p_w+d_w)}$ for all sufficiently large $n$. It therefore suffices to prove Theorem~\ref{thm:conditional_moment_power} for finite $p_{\mathrm R}$, as we assume throughout the rest of this section.

\subsection{Notation and auxiliary results}

\label{app:common_auxiliary}

This subsection collects the results used by both proofs. Throughout
this appendix, $\mathbb P$ retains the observed-data law defined
in Section~\ref{subsec:model_hypotheses_dictionaries}. For events involving the full sample,
we also use $\mathbb P$ to denote the joint law
$\mathbb P^{\otimes n}$ of the $n$ observations. For any integrable measurable function $f$ of
a generic observation $Z$, write 
\[
\mathbb P f:=\int f(z)\,d\mathbb P(z)=\mathbb E f\quad\text{and}\quad\mathbb{P}_{n}f:=\frac{1}{n}\sum^{n}_{i=1}f(Z_{i}).
\]
Thus $\mathbb P$ and $\mathbb{P}_{n}$ are the population and
empirical averaging operators, respectively, and $\mathbb{P}_{n}-\mathbb P$
is the centered empirical process. 

Throughout this section, unless stated otherwise, whenever $(J,K)$
appears in a statement, it is understood to be a candidate pair on
the deterministic path $K=K(J)$. We write $r=r(J)$ for the number of instrument basis functions retained from the start of $b^K$.

Let the deterministic dyadic grid be ordered by $J_{\ell}:=\underline{J}_{n}2^{\ell}$,
with $K_{\ell}:=K(J_{\ell})$. Set $\bar{j}_{n}:=\max\{\ell\ge0:K_{\ell}<n\}$;
since $K(J)\asymp J$, we have $J_{\bar{j}_{n}}\asymp n$. For each
candidate pair, set
$\varepsilon_{J,n}:=C_{\mathrm{RES}}K\sqrt{\frac{\log K}{n}}$.
Fix some constant $\rho_{0}\in(0,1)$ and define the deterministic
crossing index by 
\begin{equation}
j^{+}_{n}:=\min\left\{ 0\le\ell\le\bar{j}_{n}:(\log\log n)\frac{\varepsilon_{J_{\ell},n}}{\sigma_{\min}(S_{{J}_{\ell},K_{\ell}})}\ge1+\rho_{0}\right\} .\label{eq:def of j_n^+}
\end{equation}
If the displayed set is empty, set $j^{+}_{n}=\bar{j}_{n}$; Lemma~\ref{lem:deterministic_res_crossing_endpoint}
shows that this convention is irrelevant eventually. Define the upper
deterministic RES grid by
$\mathcal{I}^{+}_{n}:=\{(J_{\ell},K_{\ell}):0\le\ell\le j^{+}_{n}\}$.
For all sufficiently large $n$, the upper grid $\mathcal{I}^{+}_{n}$
includes the deterministic crossing pair $(J^{+}_{n},K^{+}_{n})$,
where $J^{+}_{n}:=J_{j^{+}_{n}}$ and $K^{+}_{n}:=K_{j^{+}_{n}}$ are the
structural and instrument sieve dimensions at the crossing index $j^{+}_{n}$, respectively.
The upper grid also serves as a deterministic envelope for $\widehat{\mathcal{I}}_{n}$
with probability tending to one uniformly over $\mathbb P\in\mathcal P$. We also write
$J^{-}_{n}:=J_{j^{-}_{n}}$, where $j^{-}_{n}$ is defined in Lemma~\ref{lem:deterministic_res_buffer}.

\subsubsection{Crossing indices}

\label{app:deterministic_res_localization} 
\begin{lemma}[Deterministic crossing index and dimension]
 \label{lem:deterministic_res_crossing_endpoint} Under Assumptions~\ref{ass:augmented_geometry_res}
and \ref{ass:sieve_approximation}(i), the set defining the deterministic
crossing index $j^{+}_{n}$ is nonempty for all sufficiently large
$n$. Consequently, the fallback convention $j^{+}_{n}=\bar{j}_{n}$
is not invoked eventually. Moreover, $j^{+}_{n}\asymp\log n$, and
hence $j^{+}_{n}\to\infty$. The deterministic crossing dimension
$J^{+}_{n}$ satisfies $(J^{+}_{n})^{2a/d_{x}+2}(\log n)(\log\log n)=o(n)$
and $J^{+}_{n}<n$ eventually. 
\end{lemma}

\begin{proof}
Fix $(J,K)$. Assumption~\ref{ass:augmented_geometry_res} gives
$K\asymp J$ and $\sigma_{\min}(S_{{J},K})\asymp J^{-a/d_{x}}$. Since
$J\ge\underline{J}_{n}\to\infty$, we also have $\log K\asymp\log J$
uniformly over $(J,K)$. Hence 
\begin{equation}
\frac{\varepsilon_{J,n}}{\sigma_{\min}(S_{{J},K})}\asymp J^{a/d_{x}+1}\sqrt{\frac{\log J}{n}}\label{eq:deterministic_res_ratio_order}
\end{equation}
uniformly over $(J,K)$. Since $J_{\bar{j}_{n}}\asymp n$, \eqref{eq:deterministic_res_ratio_order}
gives $(\log\log n)\varepsilon_{J_{\bar{j}_{n}},n}/\sigma_{\min}(S_{{J}_{\bar{j}_{n}},K_{\bar{j}_{n}}})\to\infty$.
Thus, for all sufficiently large $n$, the set defining the deterministic
crossing index $j^{+}_{n}$ is nonempty. Hence the fallback convention
$j^{+}_{n}=\bar{j}_{n}$ is not invoked.

Since $j^{+}_{n}\le\bar{j}_{n}$ and $J<K(J)$, we have $J_n^+\le J_{\bar j_n}<K_{\bar j_n}<n$.
Also $j^{+}_{n}\le\bar{j}_{n}\le1+\log_{2}(n/\underline{J}_{n})$,
so $j^{+}_{n}=O(\log n)$. For the lower bound, the definition of
$j^{+}_{n}$ in \eqref{eq:def of j_n^+} and \eqref{eq:deterministic_res_ratio_order}
imply $1+\rho_{0}\le C(\log\log n)(J^{+}_{n})^{a/d_{x}+1}\sqrt{\log n/n}$,
because $J^{+}_{n}<n$ eventually. Hence $J^{+}_{n}\ge c\left\{ \frac{n}{(\log\log n)^{2}\log n}\right\} ^{1/(2a/d_{x}+2)}$.
Since $\underline{J}_{n}\asymp\sqrt{\log n}$, this lower bound gives
$j^{+}_{n}=\log_{2}(J^{+}_{n}/\underline{J}_{n})\gtrsim\log n$. Therefore
$j^{+}_{n}\asymp\log n$ and, in particular, $j^{+}_{n}\to\infty$.

For every $0\le\ell<j^{+}_{n}$, we have
$(\log\log n)\varepsilon_{J_{\ell},n}/\sigma_{\min}(S_{{J}_{\ell},K_{\ell}})<1+\rho_{0}$ by \eqref{eq:def of j_n^+}.
It follows from \eqref{eq:deterministic_res_ratio_order} that
$J^{a/d_{x}+1}_{\ell}\sqrt{\log J_{\ell}/n}\lesssim1/(\log\log n)$
for all $0\le\ell<j^{+}_{n}$. Since $j^{+}_{n}\to\infty$, we have
$j^{+}_{n}\ge1$ eventually. Then we have $J^{+}_{n}=2J_{j^{+}_{n}-1}$
and 
\[
\frac{(J^{+}_{n})^{a/d_{x}+1}\sqrt{\log J^{+}_{n}/n}}{J^{a/d_{x}+1}_{j^{+}_{n}-1}\sqrt{\log J_{j^{+}_{n}-1}/n}}=2^{a/d_{x}+1}\sqrt{\frac{\log(2J_{j^{+}_{n}-1})}{\log J_{j^{+}_{n}-1}}}\lesssim1.
\]
Thus, taking $\ell=j_n^+-1$ in $J^{a/d_{x}+1}_{\ell}\sqrt{\log J_{\ell}/n}\lesssim1/(\log\log n)$,
we have $(J_n^+)^{a/d_x+1}\sqrt{\log J_n^+/n}\lesssim1/(\log\log n)$ as well.
Since every $(J,K)\in\mathcal{I}^{+}_{n}$ corresponds to some $0\le\ell\le j^{+}_{n}$,
we obtain
\begin{equation}
J^{a/d_{x}+1}\sqrt{\frac{\log J}{n}}\lesssim\frac{1}{\log\log n}\text{ uniformly over }(J,K)\in\mathcal{I}^{+}_{n}.\label{eq:pre_crossing_upper_dimension_bound}
\end{equation}
In particular, $(J^{+}_{n})^{2a/d_{x}+2}\log J^{+}_{n}/n\lesssim(\log\log n)^{-2}$.
The definition of $J^{+}_{n}$ and \eqref{eq:deterministic_res_ratio_order}
also give $(J^{+}_{n})^{2a/d_{x}+2}\log J^{+}_{n}/n\gtrsim(\log\log n)^{-2}$.
As a result, $(J^{+}_{n})^{2a/d_{x}+2}\log J^{+}_{n}(\log\log n)^{2}\asymp n$.
Since $j^{+}_{n}\asymp\log n$, we have $\log J^{+}_{n}=\log(\underline{J}_{n}2^{j^{+}_{n}})\asymp\log n$,
which leads to $(J^{+}_{n})^{2a/d_{x}+2}(\log n)(\log\log n)=o(n)$.
\end{proof}

\begin{lemma}
 \label{lem:deterministic_res_buffer} Under Assumptions~\ref{ass:augmented_geometry_res}
and \ref{ass:sieve_approximation}(i), there is a fixed integer $b_{\mathrm{RES}}$
such that, with $j^{-}_{n}:=\max\{1,j^{+}_{n}-b_{\mathrm{RES}}\}$
and $\mathcal{I}^{-}_{n}:=\{(J_{\ell},K_{\ell}):0\le\ell<j^{-}_{n}\}$,
\[
(\log\log n)\max_{(J,K)\in\mathcal{I}^{-}_{n}}\varepsilon_{J,n}/\sigma_{\min}(S_{J,K})\le1-\rho_{0}
\]
eventually, and $j^{+}_{n}/j^{-}_{n}\to1$. 
\end{lemma}

\begin{proof}
Set $\omega_{J,n}=J^{a/d_x+1}\sqrt{\log J/n}$. By \eqref{eq:pre_crossing_upper_dimension_bound}, $(\log\log n)\omega_{J_n^+,n}\lesssim1$.
For any integer $b\ge1$ and $0\le\ell<j_n^+-b$, we have $J_\ell/J_n^+=2^{\ell-j_n^+}\le2^{-b}$. Since $\log J_\ell\le\log J_n^+$, we obtain
\[
 \frac{\omega_{J_\ell,n}}{\omega_{J_n^+,n}}
 =\left(\frac{J_\ell}{J_n^+}\right)^{a/d_x+1}
 \sqrt{\frac{\log J_\ell}{\log J_n^+}}\le 2^{-(a/d_x+1)b}.
\]
It follows from \eqref{eq:deterministic_res_ratio_order} that
\[
 (\log\log n)\frac{\varepsilon_{J_\ell,n}}{\sigma_{\min}(S_{J_\ell,K_\ell})}
 \le C(\log\log n)\omega_{J_\ell,n}
 \le C(\log\log n)2^{-(a/d_x+1)b}\omega_{J_n^+,n}
 \le C2^{-(a/d_x+1)b},
\]
where $C$ does not depend on $b$, $\ell$ or $n$.
We can therefore fix $b=b_{\mathrm{RES}}$ large enough that $C2^{-(a/d_x+1)b_{\mathrm{RES}}}\le1-\rho_0$.
Since $j^{+}_{n}\to\infty$ by Lemma~\ref{lem:deterministic_res_crossing_endpoint},
$j^{-}_{n}=j^{+}_{n}-b_{\mathrm{RES}}$ eventually. Taking the maximum over $0\le\ell<j_n^-$ gives the required bound of $1-\rho_0$.
Also, $j_n^+/j_n^-=(1-b_{\mathrm{RES}}/j_n^+)^{-1}\to1$.
\end{proof}

\subsubsection{Properties of the selected instrument space}

\label{app:augmented_projection_geometry}

We first give a  bound for row-space projections.
\begin{lemma}
\label{lem:row_space_perturbation}
For arbitrary integers $1\le J\le K$, let $S_{J,K},\widetilde{S}_{J,K}\in\mathbb{R}^{J\times K}$
have full row rank. Let $V_{J,K},\widetilde{V}_{J,K}\in\mathbb{R}^{J\times K}$
have orthonormal rows spanning the row spaces of $S_{J,K}$ and $\widetilde{S}_{J,K}$,
respectively. Then
\begin{align*}
&\|\widetilde{V}_{J,K}'\widetilde{V}_{J,K}-V_{J,K}'V_{J,K}\|
=\|(I_K-V_{J,K}'V_{J,K})\widetilde{V}_{J,K}'\|
=\sqrt{1-\sigma_{\min}(\widetilde{V}_{J,K}V_{J,K}')^2},\\
&\|\widetilde{V}_{J,K}'\widetilde{V}_{J,K}-V_{J,K}'V_{J,K}\|
\le\frac{\|\widetilde{S}_{J,K}-S_{J,K}\|}{\sigma_{\min}(\widetilde{S}_{J,K})}.
\end{align*}
\end{lemma}

\begin{proof}
Since $V_{J,K}V_{J,K}'=\widetilde{V}_{J,K}\widetilde{V}_{J,K}'=I_J$, direct multiplication gives
\[
\begin{aligned}
 &(\widetilde{V}_{J,K}'\widetilde{V}_{J,K}-V_{J,K}'V_{J,K})^2
 =V_{J,K}'(I_J-V_{J,K}\widetilde{V}_{J,K}'\widetilde{V}_{J,K}V_{J,K}')V_{J,K}\\
 &\qquad +(I_K-V_{J,K}'V_{J,K})\widetilde{V}_{J,K}'\widetilde{V}_{J,K}(I_K-V_{J,K}'V_{J,K}).
\end{aligned}
\]
The ranges of the two symmetric matrices on the right are contained in the row space of $V_{J,K}$ and its orthogonal complement, respectively. Thus, the norm of their sum is the maximum of their norms.
Since $V_{J,K}V_{J,K}'=I_J$, the first norm is $\|I_J-V_{J,K}\widetilde{V}_{J,K}'\widetilde{V}_{J,K}V_{J,K}'\|$.
The second is $\|(I_K-V_{J,K}'V_{J,K})\widetilde{V}_{J,K}'\|^2
=\|I_J-\widetilde{V}_{J,K}V_{J,K}'V_{J,K}\widetilde{V}_{J,K}'\|$,
by computing the Gram matrix of $(I_K-V_{J,K}'V_{J,K})\widetilde{V}_{J,K}'$.
The matrices $V_{J,K}\widetilde{V}_{J,K}'\widetilde{V}_{J,K}V_{J,K}'$ and
$\widetilde{V}_{J,K}V_{J,K}'V_{J,K}\widetilde{V}_{J,K}'$ have the same eigenvalues,
equal to the squared singular values of $\widetilde{V}_{J,K}V_{J,K}'$.
Since $\|\widetilde{V}_{J,K}V_{J,K}'\|\le1$,
both norms equal $1-\sigma_{\min}(\widetilde{V}_{J,K}V_{J,K}')^2$, and
$\|\widetilde{V}_{J,K}'\widetilde{V}_{J,K}-V_{J,K}'V_{J,K}\|^2
=\|(I_K-V_{J,K}'V_{J,K})\widetilde{V}_{J,K}'\|^2
=1-\sigma_{\min}(\widetilde{V}_{J,K}V_{J,K}')^2$.

To prove the perturbation bound, note that $V_{J,K}'V_{J,K}$ and $\widetilde V_{J,K}'\widetilde V_{J,K}$ project onto the row spaces of $S_{J,K}$ and $\widetilde S_{J,K}$, respectively. Thus,
$S_{J,K}=S_{J,K}V_{J,K}'V_{J,K}$ and
$\widetilde{S}_{J,K}=\widetilde{S}_{J,K}\widetilde{V}_{J,K}'\widetilde{V}_{J,K}$.
Hence $(I_K-V_{J,K}'V_{J,K})S_{J,K}'=0$ and
$(\widetilde{V}_{J,K}\widetilde{S}_{J,K}')'(\widetilde{V}_{J,K}\widetilde{S}_{J,K}')
=\widetilde{S}_{J,K}\widetilde{S}_{J,K}'$.
It follows that $\widetilde{V}_{J,K}\widetilde{S}_{J,K}'$ is invertible with
$\sigma_{\min}(\widetilde{V}_{J,K}\widetilde{S}_{J,K}')=\sigma_{\min}(\widetilde{S}_{J,K})$,
and $\widetilde{V}_{J,K}'=\widetilde{S}_{J,K}'(\widetilde{V}_{J,K}\widetilde{S}_{J,K}')^{-1}$.
Consequently,
\begin{equation}
(I_K-V_{J,K}'V_{J,K})\widetilde{V}_{J,K}'
=(I_K-V_{J,K}'V_{J,K})(\widetilde{S}_{J,K}'-S_{J,K}')
(\widetilde{V}_{J,K}\widetilde{S}_{J,K}')^{-1}.
\label{eq:guided_svd_residual_identity}
\end{equation}
Taking norms in \eqref{eq:guided_svd_residual_identity}, using
$\|I_K-V_{J,K}'V_{J,K}\|\le1$ and
$\|(\widetilde{V}_{J,K}\widetilde{S}_{J,K}')^{-1}\|=1/\sigma_{\min}(\widetilde{S}_{J,K})$,
proves the perturbation bound.
\end{proof}

For the appendix proofs, write $\widehat{j}:=|\widehat{\mathcal{I}}_{n}|$.
Equivalently, we have 
\begin{equation}
\widehat{j}:=\inf\{1\leq\ell\le\bar{j}_{n}:C_{\mathrm{RES}}(\log\log n)K_{\ell}\sqrt{\frac{\log K_{\ell}}{n}}\ge\sigma_{\min}(\widehat{S}_{{J}_{\ell},K_{\ell}})\}\label{eq:def of hat j}
\end{equation}
and $\widehat{j}=\bar{j}_{n}+1$ if the above set is empty. Later
we will show that $j^{-}_{n}\le\widehat{j}\le j^{+}_{n}$ with probability
approaching one. For the proofs, we define $\widehat A_{J,K}$,
$\widehat h^{\mathrm R}_{J,K}$, and $\widehat W_n(J,K)$
by Step~2 of Section~\ref{subsec:adaptive_structural_grid}
for every candidate pair $(J,K)$ with $K<n$.
Recall that $\widetilde{b}^{K}(W)=G^{-1/2}_{b,K}b^{K}(W)$.
We can express the sample instruments in the population basis $\widetilde b^K(W)$ as
\begin{equation}
\widehat{A}_{J,K}\widehat{G}^{-1/2}_{b,K}b^{K}(W)=\widehat{\Lambda}_{J,K}\widetilde{b}^{K}(W),\qquad\text{where }\widehat{\Lambda}_{J,K}:=\widehat{A}_{J,K}\widehat{G}^{-1/2}_{b,K}G^{1/2}_{b,K}\in\mathbb{R}^{J\times K}.\label{eq:feasible_population_coordinate_coeff}
\end{equation}

For any candidate $\varphi\in\mathcal{H}$, define the feasible
diagonal-deleted statistic by
\[
\widehat{W}_{n}(J,K;\varphi):=\frac{1}{n\tau(1-\tau)\sqrt{J}}\sum_{i\ne k}\rho(Z_{i},\varphi)\rho(Z_{k},\varphi)\widetilde{b}^{K}(W_{i})'\widehat{\Lambda}_{J,K}'\widehat{\Lambda}_{J,K}\widetilde{b}^{K}(W_{k})
\]
and its oracle counterpart by
\begin{equation}
W^{\circ}(J,K;\varphi):=\frac{1}{n\tau(1-\tau)\sqrt{J}}\sum_{i\ne k}\rho(Z_{i},\varphi)\rho(Z_{k},\varphi)\widetilde{b}^{K}(W_{i})'A_{J,K}'A_{J,K}\widetilde{b}^{K}(W_{k}).\label{eq:aug_oracle_statistic}
\end{equation}

\begin{lemma}
 \label{lem:augmented_matrix_res_projector} Under Assumptions~\ref{ass:augmented_geometry_res}
and \ref{ass:sieve_approximation}(i), write
\[
\widehat{S}^{\,\circ}_{J,K}:=G^{-1/2}_{\psi,J}\left\{ (1/n)\sum^{n}_{i=1}\psi^{J}(X_{i})b^{K}(W_{i})'\right\}G^{-1/2}_{b,K}.
\]
The following conclusions hold simultaneously with probability tending to one uniformly over $\mathbb P\in\mathcal P$.
(i)
\begin{align*} & \max_{(J,K)\in\mathcal{I}^{+}_{n}}\sqrt{\frac{n}{J\log J}}\Big[\|\widehat{S}^{\,\circ}_{{J},K}-S_{{J},K}\|+\|G^{-1/2}_{b,K}(\widehat{G}_{b,K}-G_{b,K})G^{-1/2}_{b,K}\|\\
 & \qquad+\|G^{-1/2}_{b,{r}}(\widehat{G}_{b,{r}}-G_{b,{r}})G^{-1/2}_{b,{r}}\|+\|G^{-1/2}_{\psi,{J}}(\widehat{G}_{\psi,{J}}-G_{\psi,{J}})G^{-1/2}_{\psi,{J}}\|\Big]\le C.
\end{align*}
(ii) $j^{-}_{n}\le\widehat{j}\le j^{+}_{n}$; and (iii) for every
$(J,K)\in\mathcal{I}^{+}_{n}$ there is an orthogonal $Q_{J,J}\in\mathbb{R}^{J\times J}$
such that 
\begin{equation}
 \|\widehat{\Lambda}_{J,K}'Q_{J,J}-A_{J,K}'\|+\|\widehat{\Lambda}_{J,K}'\widehat{\Lambda}_{J,K}-A_{J,K}'A_{J,K}\|\le CJ^{a/d_{x}+1/2}\sqrt{\frac{\log J}{n}}.
\label{eq:aligned_feasible_coefficient_bound}
\end{equation}
\end{lemma}

\begin{proof}
We first establish part (i) for the three sample Gram matrices
without the diagonal adjustment described in footnote~\ref{fn:singular_gram}.
Assumption~\ref{ass:sieve_approximation}(i) gives $\zeta_{\psi}({J})\lesssim\sqrt{{J}}$
and $\zeta_{b}(K)\lesssim\sqrt{K}$. Thus $\|\widetilde\psi^J(X)\widetilde b^K(W)'\|\lesssim\sqrt{JK}$. Moreover,
$\|\mathbb E[\|\widetilde b^K(W)\|^2\widetilde\psi^J(X)\widetilde\psi^J(X)']\|\le\zeta_b(K)^2\lesssim K$
since $\mathbb E[\widetilde\psi^J(X)\widetilde\psi^J(X)']=I_J$. Interchanging $\widetilde b^K(W)$ and $\widetilde\psi^J(X)$ gives the bound $CJ$.
For each of the three sample Gram matrices, the same calculation applies with the two vectors equal. Centering the summands at most doubles the norm bound and does not increase either variance bound.
We apply the matrix Bernstein inequality in \citet[Theorem~6.1.1]{tropp2015Introduction} to $\widehat{S}^{\,\circ}_{{J},K}-S_{{J},K}$,
$G^{-1/2}_{b,K}(\widehat{G}_{b,K}-G_{b,K})G^{-1/2}_{b,K}$, $G^{-1/2}_{b,{r}}(\widehat{G}_{b,{r}}-G_{b,{r}})G^{-1/2}_{b,{r}}$, and
$G^{-1/2}_{\psi,{J}}(\widehat{G}_{\psi,{J}}-G_{\psi,{J}})G^{-1/2}_{\psi,{J}}$
for each $(J,K)\in\mathcal I_n^+$. Since $K\asymp r\asymp J$, the probability that any of the four norms exceeds $C(\sqrt{J\log J/n}+J\log J/n)$ is at most $CJ^{-2}$ for $C$ sufficiently large.
Taking a union bound over $(J,K)\in\mathcal I_n^+$ gives a probability of at most $C\underline J_n^{-2}\sum_{\ell=0}^{j_n^+}2^{-2\ell}=o(1)$, since $J_\ell=\underline J_n2^\ell$ and $\underline J_n\asymp\sqrt{\log n}$. By \eqref{eq:pre_crossing_upper_dimension_bound},
$\max_{(J,K)\in\mathcal I_n^+}J\log J/n=o(1)$, which proves Lemma~\ref{lem:augmented_matrix_res_projector}(i).

For the rest of the proof, we work on the event in Lemma~\ref{lem:augmented_matrix_res_projector}(i).
Write $G_{q}$ and $\widehat{G}_{q}$ for the population and sample Gram matrices, respectively,
for $q\in\{(\psi,{J}),(b,K),(b,{r})\}$, and let $E_{q}:=G^{-1/2}_{q}(\widehat{G}_{q}-G_{q})G^{-1/2}_{q}$.
Since $\max_q\|E_q\|\le C\sqrt{J\log J/n}=o(1)$ uniformly over $(J,K)\in\mathcal I_n^+$, each $\widehat G_q=G_q^{1/2}(I+E_q)G_q^{1/2}$ is positive definite for all sufficiently large $n$.
Thus, no diagonal adjustment is needed on this event.
Let $D_{q}:=(I+E_{q})^{1/2}$ and $U_{q}:=\widehat{G}^{-1/2}_{q}G^{1/2}_{q}D_{q}$.
Because $G^{1/2}_{q}\widehat{G}^{-1}_{q}G^{1/2}_{q}=D^{-2}_{q}$,
each $U_{q}$ is orthogonal and 
\begin{equation}
\widehat{G}^{-1/2}_{q}G^{1/2}_{q}=U_{q}D^{-1}_{q},\qquad G^{1/2}_{q}\widehat{G}^{-1/2}_{q}=D^{-1}_{q}U_{q}'.\label{eq:relative_gram_orthogonal_factorization}
\end{equation}

Since each $E_{q}$ is symmetric, all its eigenvalues lie in an interval
of radius $C\sqrt{J\log J/n}=o(1)$ around zero. The scalar bounds
$|(1+t)^{1/2}-1|+|(1+t)^{-1/2}-1|\le C|t|$ on that interval therefore
give 
\begin{equation}
\max_{q\in\{(\psi,J),(b,K),(b,r)\}}\{\|D_{q}-I\|+\|D^{-1}_{q}-I\|\}\le C\sqrt{\frac{J\log J}{n}}\label{eq:relative_gram_spectral_factor_bound}
\end{equation}
uniformly over $(J,K)\in\mathcal{I}^{+}_{n}$.

We now prove Lemma~\ref{lem:augmented_matrix_res_projector}(ii). Substituting \eqref{eq:relative_gram_orthogonal_factorization} into the definition of $\widehat S_{J,K}$ gives $U_{\psi,J}'\widehat S_{J,K}U_{b,K}=D_{\psi,J}^{-1}\widehat S^{\,\circ}_{J,K}D_{b,K}^{-1}$.
For $\widehat B_{K,r}=\widehat G_{b,K}^{1/2}\Pi_{K,r}\widehat G_{b,r}^{-1/2}$, inverting the second identity in \eqref{eq:relative_gram_orthogonal_factorization} gives $U_{b,K}'\widehat G_{b,K}^{1/2}=D_{b,K}G_{b,K}^{1/2}$. Since $\widehat G_{b,r}^{-1/2}U_{b,r}=G_{b,r}^{-1/2}D_{b,r}^{-1}$, we have $U_{b,K}'\widehat B_{K,r}U_{b,r}=D_{b,K}B_{K,r}D_{b,r}^{-1}$.
By Cauchy--Schwarz, we have $\|S_{{J},K}\|\le1$. By the definition
of $B_{K,{r}}$, we have $\|B_{K,{r}}\|=1$. Hence Lemma~\ref{lem:augmented_matrix_res_projector}(i)
and \eqref{eq:relative_gram_spectral_factor_bound}
imply 
\begin{align}
 & \|U_{\psi,{J}}'\widehat{S}_{{J},K}U_{b,K}-S_{{J},K}\|+\|U_{b,K}'\widehat{B}_{K,{r}}U_{b,{r}}-B_{K,{r}}\|\nonumber \\
= & \|D^{-1}_{\psi,{J}}\widehat{S}^{\,\circ}_{{J},K}D^{-1}_{b,K}-S_{{J},K}\|+\|D_{b,K}B_{K,{r}}D^{-1}_{b,{r}}-B_{K,{r}}\|\le C\sqrt{\frac{J\log J}{n}}\label{eq:aligned_sample_primitive_matrices}
\end{align}
uniformly over $(J,K)\in\mathcal{I}^{+}_{n}$. Because multiplication
by $U_{\psi,{J}}$ and $U_{b,K}$ does not change singular values, the
singular-value perturbation bound in \citet[Chapter~IV, Theorem~4.11]{StewartSun1990}
yields 
\[
|\sigma_{\min}(\widehat{S}_{{J},K})-\sigma_{\min}(S_{{J},K})|\le\|U_{\psi,{J}}'\widehat{S}_{{J},K}U_{b,K}-S_{{J},K}\|\le C\sqrt{\frac{J\log J}{n}}=o(1)
\]
uniformly over $(J,K)\in\mathcal{I}^{+}_{n}$. Dividing by $\sigma_{\min}(S_{J,K})$ and taking the maximum over $(J,K)\in\mathcal I_n^+$, we obtain
\begin{align} & \max_{(J,K)\in\mathcal{I}^{+}_{n}}\frac{|\sigma_{\min}(\widehat{S}_{{J},K})-\sigma_{\min}(S_{{J},K})|}{\sigma_{\min}(S_{{J},K})}\lesssim\max_{(J,K)\in\mathcal{I}^{+}_{n}}J^{a/d_{x}+1/2}\sqrt{\frac{\log J}{n}}\notag \\
 & \quad\le\underline{J}^{-1/2}_{n}\max_{(J,K)\in\mathcal{I}^{+}_{n}}J^{a/d_{x}+1}\sqrt{\frac{\log J}{n}}\lesssim\frac{\underline{J}^{-1/2}_{n}}{\log\log n}=o(1),
\label{eq:singular value perta}
\end{align}
where we used $\sigma_{\min}(S_{J,K})\gtrsim J^{-a/d_x}$ from Assumption~\ref{ass:augmented_geometry_res}(ii) in the first line and $J\ge\underline J_n$ and \eqref{eq:pre_crossing_upper_dimension_bound} in the second.
Consequently, $\sigma_{\min}(\widehat{S}_{{J},K})=\{1+o(1)\}\sigma_{\min}(S_{{J},K})$
uniformly over $(J,K)\in\mathcal{I}^{+}_{n}$. By the definition of
$\varepsilon_{J,n}$, uniformly over $(J,K)\in\mathcal{I}^{+}_{n}$,
\begin{equation}
C_{\mathrm{RES}}(\log\log n)K\sqrt{\frac{\log K}{n}}=(\log\log n)\varepsilon_{J,n}.\label{eq: epsilon transfer}
\end{equation}
For every $0\le\ell<j^{-}_{n}$, Lemma~\ref{lem:deterministic_res_buffer}
gives $(\log\log n)\varepsilon_{J_{\ell},n}\le(1-\rho_{0})\sigma_{\min}(S_{{J}_{\ell},K_{\ell}})$.
Therefore, \eqref{eq: epsilon transfer} and \eqref{eq:singular value perta}
yield that 
\begin{align*} & C_{\mathrm{RES}}(\log\log n)K_{\ell}\sqrt{\frac{\log K_{\ell}}{n}}\le(1-\rho_{0})\sigma_{\min}(S_{{J}_{\ell},K_{\ell}})\\
 & \qquad=\{1+o(1)\}(1-\rho_{0})\sigma_{\min}(\widehat{S}_{{J}_{\ell},K_{\ell}})<\sigma_{\min}(\widehat{S}_{{J}_{\ell},K_{\ell}})
\end{align*}
eventually, because $\rho_{0}>0$ is fixed. Thus none of the indices
$0\le\ell<j^{-}_{n}$ satisfies the inequality in \eqref{eq:def of hat j},
and $\widehat{j}\ge j^{-}_{n}$.

At the crossing index $\ell=j^{+}_{n}$, Lemma~\ref{lem:deterministic_res_crossing_endpoint}
and the definition of $j^{+}_{n}$ give $(\log\log n)\varepsilon_{J^{+}_{n},n}\ge(1+\rho_{0})\sigma_{\min}(S_{{J^{+}_{n}},K^{+}_{n}})$.
By \eqref{eq: epsilon transfer} and \eqref{eq:singular value perta}, we have
\begin{align*} & C_{\mathrm{RES}}(\log\log n)K^{+}_{n}\sqrt{\frac{\log K^{+}_{n}}{n}}\ge(1+\rho_{0})\sigma_{\min}(S_{{J^{+}_{n}},K^{+}_{n}})\\
 & \qquad=\{1+o(1)\}(1+\rho_{0})\sigma_{\min}(\widehat{S}_{{J^{+}_{n}},K^{+}_{n}})>\sigma_{\min}(\widehat{S}_{{J^{+}_{n}},K^{+}_{n}})
\end{align*}
eventually, because $\rho_{0}>0$ is fixed. Hence the inequality in
\eqref{eq:def of hat j} holds at $\ell=j^{+}_{n}$, so $\widehat{j}\le j^{+}_{n}$.
We have therefore proved the stated conclusion $j^{-}_{n}\le\widehat{j}\le j^{+}_{n}$.

We now prove Lemma~\ref{lem:augmented_matrix_res_projector}(iii). Uniformly over $(J,K)\in\mathcal{I}^{+}_{n}$,
set $\widetilde{S}_{J,K}:=U_{\psi,J}'\widehat{S}_{J,K}U_{b,K}$,
$\widetilde{V}_{J,K}:=\widehat{V}_{J,K}U_{b,K}$, and
$\widetilde{B}_{K,r}:=U_{b,K}'\widehat{B}_{K,r}U_{b,r}$.
Because $U_{\psi,J}$ and $U_{b,K}$ are orthogonal,
$\widetilde{S}_{J,K}'\widetilde{S}_{J,K}=U_{b,K}'\widehat{S}_{J,K}'\widehat{S}_{J,K}U_{b,K}$.
Thus the rows of $\widetilde{V}_{J,K}$ are the transposes of the leading
$J$ right singular vectors of $\widetilde{S}_{J,K}$, and
$\widetilde{V}_{J,K}\widetilde{V}_{J,K}'=I_J$.
Equation~\eqref{eq:aligned_sample_primitive_matrices} and
Assumption~\ref{ass:augmented_geometry_res} give
\begin{equation}
\frac{\|\widetilde{S}_{J,K}-S_{J,K}\|}{\sigma_{\min}(S_{J,K})}
+\|\widetilde{B}_{K,r}-B_{K,r}\|
\le C J^{a/d_{x}+1/2}\sqrt{\frac{\log J}{n}},
\label{eq: s / sigma + tilde B -B}
\end{equation}
uniformly over $(J,K)\in\mathcal{I}^{+}_{n}$.
By \eqref{eq:pre_crossing_upper_dimension_bound}, the maximum of the
right-hand side of \eqref{eq: s / sigma + tilde B -B} is bounded by
$C\underline{J}_n^{-1/2}/\log\log n=o(1)$.
Since $\sigma_{\min}(\widetilde S_{J,K})=\sigma_{\min}(\widehat S_{J,K})$, it follows from \eqref{eq:singular value perta} that
$\sigma_{\min}(\widetilde{S}_{J,K})\ge\sigma_{\min}(S_{J,K})/2$
for all sufficiently large $n$, uniformly over $(J,K)\in\mathcal I_n^+$.
Applying Lemma~\ref{lem:row_space_perturbation} to $S_{J,K}$ and $\widetilde{S}_{J,K}$,
with orthonormal row-space bases $V_{J,K}$ and $\widetilde{V}_{J,K}$, gives
\begin{equation}
\|\widetilde{V}_{J,K}'\widetilde{V}_{J,K}-V_{J,K}'V_{J,K}\|
\le\frac{\|\widetilde{S}_{J,K}-S_{J,K}\|}{\sigma_{\min}(\widetilde{S}_{J,K})}
\le2\frac{\|\widetilde{S}_{J,K}-S_{J,K}\|}{\sigma_{\min}(S_{J,K})}.
\label{eq:sin theta bound}
\end{equation}

We next bound $\|U_{b,K}'\widehat{A}_{J,K}'\widehat{A}_{J,K}U_{b,K}-A_{J,K}'A_{J,K}\|$
using the population counterpart of the SVD construction in Section~\ref{subsec:augmented_sieve_motivation}.
For an orthonormal basis $u_1,\ldots,u_{J-r}$ of the null space of $B_{K,r}'V_{J,K}'$,
$A_{J,K}'A_{J,K}=B_{K,r}B_{K,r}'+V_{J,K}'(\sum_{j=1}^{J-r}u_ju_j')V_{J,K}$.
Rearranging gives
$V_{J,K}'V_{J,K}-A_{J,K}'A_{J,K}+B_{K,r}B_{K,r}'
=V_{J,K}'(I_J-\sum_{j=1}^{J-r}u_ju_j')V_{J,K}$.
The matrix $I_J-\sum_{j=1}^{J-r}u_ju_j'$ projects orthogonally onto
$\mathrm{span}(V_{J,K}B_{K,r})$, the orthogonal complement of the null space of
$B_{K,r}'V_{J,K}'$.
Since $V_{J,K}V_{J,K}'=I_J$,
$V_{J,K}'(I_J-\sum_{j=1}^{J-r}u_ju_j')V_{J,K}$ is symmetric and idempotent.
Also, $V_{J,K}$ maps $\mathbb{R}^K$ onto $\mathbb{R}^J$, so the range of
$V_{J,K}'(I_J-\sum_{j=1}^{J-r}u_ju_j')V_{J,K}$ is
$V_{J,K}'\mathrm{span}(V_{J,K}B_{K,r})=\mathrm{span}(V_{J,K}'V_{J,K}B_{K,r})$.
Thus $V_{J,K}'V_{J,K}-A_{J,K}'A_{J,K}+B_{K,r}B_{K,r}'$ is the orthogonal projection
onto $\mathrm{span}(V_{J,K}'V_{J,K}B_{K,r})$, the row space of $B_{K,r}'V_{J,K}'V_{J,K}$.

Adding and subtracting $V_{J,K}'V_{J,K}\widetilde{B}_{K,r}$ and using
$\widetilde{B}_{K,r}'\widetilde{B}_{K,r}=I_r$ and $\|V_{J,K}'V_{J,K}\|=1$ gives
\[
\|\widetilde{V}_{J,K}'\widetilde{V}_{J,K}\widetilde{B}_{K,r}-V_{J,K}'V_{J,K}B_{K,r}\|\le\|\widetilde{V}_{J,K}'\widetilde{V}_{J,K}-V_{J,K}'V_{J,K}\|
+\|\widetilde{B}_{K,r}-B_{K,r}\|=o(1)
\]
uniformly over $\mathcal{I}^{+}_{n}$ by \eqref{eq:sin theta bound} and
\eqref{eq: s / sigma + tilde B -B}.
Moreover, $V_{J,K}V_{J,K}'=I_J$ and Assumption~\ref{ass:augmented_geometry_res}
give $\sigma_{\min}(V_{J,K}'V_{J,K}B_{K,r})=\sigma_{\min}(V_{J,K}B_{K,r})\ge c$.
The singular-value perturbation inequality therefore yields
$\sigma_{\min}(\widetilde{V}_{J,K}'\widetilde{V}_{J,K}\widetilde{B}_{K,r})\ge c/2$
uniformly for all sufficiently large $n$.

Recall from Section~\ref{subsec:augmented_sieve_motivation} that we solve \eqref{eq:sample_augmented_sieve_matrix} by taking $\widehat A_{J,K}'=[\widehat B_{K,r},\widehat V_{J,K}'\widehat u_1,\ldots,\widehat V_{J,K}'\widehat u_{J-r}]$, where $\widehat u_1,\ldots,\widehat u_{J-r}$ are the last $J-r$ right singular vectors in a full SVD of $\widehat B_{K,r}'\widehat V_{J,K}'$.
We show that the same $\widehat u_1,\ldots,\widehat u_{J-r}$ form an orthonormal basis of the null space of $\widetilde B_{K,r}'\widetilde V_{J,K}'$. By the definitions of $\widetilde B_{K,r}$ and $\widetilde V_{J,K}$, we have
$\widetilde B_{K,r}'\widetilde V_{J,K}'=U_{b,r}'\widehat B_{K,r}'\widehat V_{J,K}'$.
Since $U_{b,r}$ is orthogonal, the two matrices $\widetilde B_{K,r}'\widetilde V_{J,K}'$ and $\widehat B_{K,r}'\widehat V_{J,K}'$ have the same null space.
Moreover, $\widetilde V_{J,K}\widetilde V_{J,K}'=I_J$ gives
$\sigma_{\min}(\widetilde B_{K,r}'\widetilde V_{J,K}')=\sigma_{\min}(\widetilde V_{J,K}'\widetilde V_{J,K}\widetilde B_{K,r})\ge c/2$.
Thus both matrices have rank $r$. It follows from the full SVD of $\widehat B_{K,r}'\widehat V_{J,K}'$ that $\widehat u_1,\ldots,\widehat u_{J-r}$ span their common null space.
Substituting $U_{b,K}'\widehat B_{K,r}=\widetilde B_{K,r}U_{b,r}'$ and $U_{b,K}'\widehat V_{J,K}'=\widetilde V_{J,K}'$ into $U_{b,K}'\widehat A_{J,K}'$ and using $U_{b,r}'U_{b,r}=I_r$, we obtain
\[
 U_{b,K}'\widehat A_{J,K}'\widehat A_{J,K}U_{b,K}
 =\widetilde B_{K,r}\widetilde B_{K,r}'
 +\widetilde V_{J,K}'\Big(\sum_{j=1}^{J-r}\widehat u_j\widehat u_j'\Big)\widetilde V_{J,K}.
\]
Subtracting the two sides from $\widetilde V_{J,K}'\widetilde V_{J,K}+\widetilde B_{K,r}\widetilde B_{K,r}'$, we obtain
\[
 \widetilde V_{J,K}'\widetilde V_{J,K}-U_{b,K}'\widehat A_{J,K}'\widehat A_{J,K}U_{b,K}+\widetilde B_{K,r}\widetilde B_{K,r}'=\widetilde V_{J,K}'\Big(I_J-\sum_{j=1}^{J-r}\widehat u_j\widehat u_j'\Big)\widetilde V_{J,K}.
\]
Here $I_J-\sum_{j=1}^{J-r}\widehat u_j\widehat u_j'$ projects onto the orthogonal complement of the null space of $\widetilde B_{K,r}'\widetilde V_{J,K}'$, namely $\mathrm{span}(\widetilde V_{J,K}\widetilde B_{K,r})$. Since $\widetilde V_{J,K}\widetilde V_{J,K}'=I_J$, the matrix on the right is symmetric and idempotent with range $\mathrm{span}(\widetilde V_{J,K}'\widetilde V_{J,K}\widetilde B_{K,r})$. It is therefore the orthogonal projection onto the row space of $\widetilde B_{K,r}'\widetilde V_{J,K}'\widetilde V_{J,K}$.
Applying Lemma~\ref{lem:row_space_perturbation}, with row dimension $r$,
to the full-row-rank $r\times K$ matrices $B_{K,r}'V_{J,K}'V_{J,K}$ and
$\widetilde{B}_{K,r}'\widetilde{V}_{J,K}'\widetilde{V}_{J,K}$ gives
\begin{align*}
&\bigl\|\bigl(\widetilde{V}_{J,K}'\widetilde{V}_{J,K}
-U_{b,K}'\widehat{A}_{J,K}'\widehat{A}_{J,K}U_{b,K}
+\widetilde{B}_{K,r}\widetilde{B}_{K,r}'\bigr)
-\bigl(V_{J,K}'V_{J,K}-A_{J,K}'A_{J,K}+B_{K,r}B_{K,r}'\bigr)\bigr\|\\
&\quad\le
\frac{\|\widetilde{B}_{K,r}'\widetilde{V}_{J,K}'\widetilde{V}_{J,K}-B_{K,r}'V_{J,K}'V_{J,K}\|}
{\sigma_{\min}(\widetilde{B}_{K,r}'\widetilde{V}_{J,K}'\widetilde{V}_{J,K})}
\le\frac{2}{c}
\|\widetilde{V}_{J,K}'\widetilde{V}_{J,K}\widetilde{B}_{K,r}
-V_{J,K}'V_{J,K}B_{K,r}\|.
\end{align*}
The second inequality uses
$\sigma_{\min}(\widetilde{V}_{J,K}'\widetilde{V}_{J,K}\widetilde{B}_{K,r})\ge c/2$
and invariance of the operator norm and singular values under transposition.
The triangle inequality and
$\|\widetilde{B}_{K,r}\widetilde{B}_{K,r}'-B_{K,r}B_{K,r}'\|\le2\|\widetilde{B}_{K,r}-B_{K,r}\|$
then yield
\[
\begin{aligned}
&\|U_{b,K}'\widehat A_{J,K}'\widehat A_{J,K}U_{b,K}
-A_{J,K}'A_{J,K}\|\\
&\quad\le
\left(1+\frac{2}{c}\right)
\|\widetilde V_{J,K}'\widetilde V_{J,K}-V_{J,K}'V_{J,K}\|
+\left(2+\frac{2}{c}\right)
\|\widetilde B_{K,r}-B_{K,r}\|\\
&\quad\le CJ^{a/d_x+1/2}\sqrt{\frac{\log J}{n}},
\end{aligned}
\]
uniformly over $\mathcal{I}^{+}_{n}$ by
\eqref{eq:sin theta bound} and \eqref{eq: s / sigma + tilde B -B}.

We next bound
$\|U_{b,K}'\widehat{A}_{J,K}'Q_{J,J}-A_{J,K}'\|$
for a suitable orthogonal matrix $Q_{J,J}$.
Applying the singular-value identity in Lemma~\ref{lem:row_space_perturbation}
to $A_{J,K}$ and $\widehat{A}_{J,K}U_{b,K}$, both with orthonormal rows, gives
\[
\sigma_{\min}(\widehat{A}_{J,K}U_{b,K}A_{J,K}')^2
=1-\|U_{b,K}'\widehat{A}_{J,K}'\widehat{A}_{J,K}U_{b,K}-A_{J,K}'A_{J,K}\|^2
=1-o(1)
\]
uniformly over $\mathcal{I}^{+}_{n}$. Consequently, on the event where the bound
in Lemma~\ref{lem:augmented_matrix_res_projector}(i) holds, for all sufficiently large $n$ and every
$(J,K)\in\mathcal{I}^{+}_{n}$, there is a unique orthogonal matrix $Q_{J,J}$
such that $Q_{J,J}'\widehat{A}_{J,K}U_{b,K}A_{J,K}'$ is symmetric positive definite.
With this choice of $Q_{J,J}$, Lemma~4.2 of \citet{Cape2020} yields
\begin{align*}
\|U_{b,K}'\widehat{A}_{J,K}'Q_{J,J}-A_{J,K}'\|
&\le\sqrt{2}\,
\|U_{b,K}'\widehat{A}_{J,K}'\widehat{A}_{J,K}U_{b,K}-A_{J,K}'A_{J,K}\|\le C J^{a/d_{x}+1/2}\sqrt{\frac{\log J}{n}}
\end{align*}
uniformly over $(J,K)\in\mathcal{I}^{+}_{n}$.

Recall that $\widehat{\Lambda}_{J,K}=\widehat{A}_{J,K}\widehat{G}^{-1/2}_{b,K}G^{1/2}_{b,K}$.
By \eqref{eq:relative_gram_orthogonal_factorization}, we have
$\widehat{\Lambda}_{J,K}'Q_{J,J}=D^{-1}_{b,K}U_{b,K}'\widehat{A}_{J,K}'Q_{J,J}$.
As a result, 
\begin{align}
 & \|\widehat{\Lambda}_{J,K}'Q_{J,J}-A_{J,K}'\|=\|D^{-1}_{b,K}U_{b,K}'\widehat{A}_{J,K}'Q_{J,J}-A_{J,K}'\|\notag\\
\leq & \|D^{-1}_{b,K}-I\|\cdot\|U_{b,K}'\widehat{A}_{J,K}'Q_{J,J}\|+\|U_{b,K}'\widehat{A}_{J,K}'Q_{J,J}-A_{J,K}'\|\leq CJ^{a/d_{x}+1/2}\sqrt{\frac{\log J}{n}}\label{eq:aligned_feasible_coefficient_estimate}
\end{align}
uniformly over $(J,K)\in\mathcal{I}^{+}_{n}$, where we used \eqref{eq:relative_gram_spectral_factor_bound},
$\|U_{b,K}'\widehat{A}_{J,K}'Q_{J,J}\|=1$ and the bound for $\|U_{b,K}'\widehat{A}_{J,K}'Q_{J,J}-A_{J,K}'\|$. Moreover, we have
\[
\widehat{\Lambda}_{J,K}'\widehat{\Lambda}_{J,K}-A_{J,K}'A_{J,K} =(\widehat{\Lambda}_{J,K}'Q_{J,J}-A_{J,K}')(\widehat{\Lambda}_{J,K}'Q_{J,J})' \quad+A_{J,K}'(\widehat{\Lambda}_{J,K}'Q_{J,J}-A_{J,K}')'.
\]
Because $A_{J,K}A_{J,K}'=I_{J}$, we have $\|A_{J,K}'\|=1$. Moreover,
\eqref{eq:aligned_feasible_coefficient_estimate} implies
\(
\|\widehat{\Lambda}_{J,K}'Q_{J,J}\|\le\|A_{J,K}'\|+\|\widehat{\Lambda}_{J,K}'Q_{J,J}-A_{J,K}'\|\le C
\)
uniformly over $(J,K)\in\mathcal{I}^{+}_{n}$. Therefore,
\eqref{eq:aligned_feasible_coefficient_estimate} gives
\begin{align}\|\widehat{\Lambda}_{J,K}'\widehat{\Lambda}_{J,K}-A_{J,K}'A_{J,K}\| & \le\|\widehat{\Lambda}_{J,K}'Q_{J,J}-A_{J,K}'\|\bigl(\|\widehat{\Lambda}_{J,K}'Q_{J,J}\|+\|A_{J,K}'\|\bigr)\notag \\
 & \le CJ^{a/d_{x}+1/2}\sqrt{\frac{\log J}{n}}.
\label{eq:aligned_feasible_lambda_product_estimate}
\end{align}
Combining \eqref{eq:aligned_feasible_coefficient_estimate} and
\eqref{eq:aligned_feasible_lambda_product_estimate} proves
\eqref{eq:aligned_feasible_coefficient_bound}.
\end{proof}

For $(J,K)$, let $\mathcal{A}_{J,K}$ denote the span of the $J$ components of $A_{J,K}\widetilde{b}^{K}(W)$,
and let $\Pi_{\mathcal{A}_{J,K}}$ denote the $L^{2}(W)$-orthogonal
projection onto this space. 
\begin{lemma}
 \label{lem:w_sieve_bridge_smooth_moments} Under Assumptions~\ref{ass:augmented_geometry_res}
and \ref{ass:sieve_approximation}(iii), for every $(J,K)$ and every
$\varphi\in\mathcal{H}_{0}$, 
\begin{align*}
\|\Pi_{\mathcal{A}_{J,K}}m_{\mathbb P}(\cdot;\varphi)\|_{L^{2}(W)} & \geq c_W\|m_{\mathbb P}(\cdot;\varphi)\|_{L^{2}(W)}-C_{W}J^{-p_{w}/d_{w}},\\
\inf_{\varphi\in\mathcal{H}_{0,J_{\mathrm R}}}\|\Pi_{\mathcal{A}_{J,K}}m_{\mathbb P}(\cdot;\varphi)\|_{L^{2}(W)} & \geq c_W d_{\mathbb P}(\mathcal H_0,\mathcal I(\mathbb P))-C_{W}J^{-p_{w}/d_{w}}.
\end{align*}
\end{lemma}

\begin{proof}
By construction, $A_{J,K}'A_{J,K}B_{K,r}=B_{K,r}$, so
$B_{K,r}'\widetilde{b}^{K}(W)=(A_{J,K}B_{K,r})'A_{J,K}\widetilde{b}^{K}(W)$.
Since $B_{K,r}'\widetilde{b}^{K}(W)=G^{-1/2}_{b,r}b^{r}(W)$, we have, for every $\varphi\in\mathcal H_0$,
\[
\|\Pi_{\mathcal A_{J,K}}m_{\mathbb P}(\cdot;\varphi)\|_{L^2(W)}
\ge\|\Pi_{b^r}m_{\mathbb P}(\cdot;\varphi)\|_{L^2(W)}\ge c_W\|m_{\mathbb P}(\cdot;\varphi)\|_{L^2(W)}-C_Wr^{-p_w/d_w},
\]
where the first inequality holds because $\mathcal A_{J,K}$ contains the span of $b^r(W)$, and the second follows from Assumption~\ref{ass:sieve_approximation}(iii) with $K=r$.
Since $r\asymp J$, we obtain the first conclusion by enlarging $C_W$ if necessary.
Taking the infimum over $\varphi\in\mathcal{H}_{0,J_{\mathrm R}}$ and using $\mathcal{H}_{0,J_{\mathrm R}}\subset\mathcal{H}_{0}$ and \eqref{eq:conditional_moment_distance}
gives the second conclusion. 
\end{proof}

\begin{lemma}\label{lem:augmented_weighted_threshold_overlap}
Under Assumptions~\ref{ass:sampling_density} and~\ref{ass:sieve_approximation}(i), let $q(W)$ be either $A_{J,K}\widetilde b^K(W)$ or $\widetilde b^K(W)$. For every pointwise bracket $[\ell,u]$ with $\|u-\ell\|_\infty\le\eta$ and every deterministic vector $v$ of the corresponding dimension,
\begin{align}
\mathbb E[(v'q)^2\mathds{1}\{\ell(X)<Y\le u(X)\}]&\le\bar f\eta\|v\|^2,\notag \\
\mathbb E[|v'q|\mathds{1}\{\ell(X)<Y\le u(X)\}]&\le\bar f\eta\|v\|.
\label{eq:upper-band}
\end{align}
For all $\varphi,\psi\in\mathcal{H}$, $\|m_{\mathbb P}(\cdot;\varphi)-m_{\mathbb P}(\cdot;\psi)\|_{L^2(W)}\le\bar f\|\varphi-\psi\|_{L^2(X)}$.
\end{lemma}
\begin{proof}
By Assumption~\ref{ass:sampling_density}, the conditional density of $Y$ given $(X,W)$ is bounded by $\bar f$. Since $0\le u(X)-\ell(X)\le\eta$, we have $\mathbb P\{\ell(X)<Y\le u(X)\mid X,W\}\le\bar f\{u(X)-\ell(X)\}\le\bar f\eta$. Multiplying by $(v'q)^2$ or $|v'q|$ and taking expectations gives \eqref{eq:upper-band}, where we use $\mathbb E(v'q)^2=\|v\|^2$ by $\mathbb E[qq']=I$ and $\mathbb E|v'q|\le\|v\|$ by Cauchy--Schwarz. For $\varphi,\psi\in\mathcal H$, the density bound gives $|m_{\mathbb P}(W;\varphi)-m_{\mathbb P}(W;\psi)|\le\bar f\mathbb E[|\varphi(X)-\psi(X)|\mid W]$. Squaring, applying conditional Jensen's inequality, and integrating yields the squared bound $\bar f^2\|\varphi-\psi\|_{L^2(X)}^2$. All constants are uniform over $\mathbb P\in\mathcal P$ and the sieve dimensions $(J,K)$.
\end{proof}

\subsubsection{Uniform threshold-process bounds}

\begin{lemma}[A weighted threshold bound]
\label{lem:weighted-threshold-dyadic}
Under Assumptions~\ref{ass:sampling_density} and~\ref{ass:sieve_approximation}(ii), let $q^L:\mathcal W\to\mathbb R^L$ be a deterministic measurable function satisfying $\mathbb E[q^L(W)q^L(W)^{\prime}]=I_L$ and $\sup_{w\in\mathcal W}\|q^L(w)\|\le C_q\sqrt L$ for a fixed $C_q<\infty$. The dimension $L$ may grow with $n$. The following bounds hold for every $n,L,J_{\mathrm R}\ge1$ and $t\ge1$.

(i) For every deterministic unit vector $v\in\mathbb R^L$, with probability at least $1-e^{-t}$,
\begin{align*}
 &\sup_{\varphi\in\mathcal H_{0,J_{\mathrm R}}}
 \bigl|(\mathbb P_n-\mathbb P)[v'q^L(W)\rho(Z,\varphi)]\bigr|\\
 &\quad\le C\left(\sqrt{\frac tn}+\frac{\sqrt L\,t}{n}\right)
 +C\begin{cases}
 n^{-1/(1+d_{\mathrm R}/p_{\mathrm R})},&p_{\mathrm R}/d_{\mathrm R}<1,\\
 n^{-1/2}\log(en)\sqrt{\log(2L)},&p_{\mathrm R}/d_{\mathrm R}=1,\\
 \sqrt{\log(2L)/n},&p_{\mathrm R}/d_{\mathrm R}>1.
 \end{cases}
\end{align*}

(ii) With probability at least $1-ce^{-t}$,
\begin{align*}
 \sup_{\varphi\in\mathcal H_{0,J_{\mathrm R}}}
 \big\|(\mathbb P_n-\mathbb P)[q^L(W)\rho(Z,\varphi)]\big\|
 &\le C\left(\sqrt{\frac{L+t}{n}}+\frac{\sqrt L(L+t)}{n}\right)\\
 &\quad+C\begin{cases}
 n^{-1/(1+d_{\mathrm R}/p_{\mathrm R})}, & p_{\mathrm R}/d_{\mathrm R}\ne1,\\
 n^{-1/2}\log(en)\sqrt{\log(2L)}, & p_{\mathrm R}/d_{\mathrm R}=1.
 \end{cases}
\end{align*}
The constants $C,c>0$ may depend on $C_q$ but do not depend on $n,L,J_{\mathrm R},t,v,q^L$, or $\mathbb P\in\mathcal P$.
\end{lemma}

\begin{proof}
For (i), fix a deterministic unit vector $v\in\mathbb R^L$ and let $q(w)=v'q^L(w)$.
Then $|q(W)|\le C_q\sqrt L$ and $1=\mathbb E[q(W)^2]\le C_q^2L$.
All suprema over $\varphi$ are taken over $\mathcal H_{0,J_{\mathrm R}}$.
By Assumption~\ref{ass:sieve_approximation}(ii), each score $\rho(\cdot,\varphi)$ is a pointwise limit of scores from a common countable subclass.
Since $|q(W)\rho(Z,\varphi)|\le C_q\sqrt L$, dominated convergence allows us to take the supremum in (i) over this subclass.
The centered functions $q(W)\rho(Z,\varphi)-\mathbb E[q(W)\rho(Z,\varphi)]$ are bounded in absolute value by $2C_q\sqrt L$ and have variance at most $\mathbb E[q(W)^2]=1$.
By \citet[Theorem~2.3]{bousquet2002Bennett}, with probability at least $1-e^{-t}$,
\begin{equation}\label{eq:weighted-threshold-concentration}
 \sup_\varphi\big|(\mathbb P_n-\mathbb P)[q(W)\rho(Z,\varphi)]\big|
 \lesssim\mathbb E\sup_\varphi\big|(\mathbb P_n-\mathbb P)[q(W)\rho(Z,\varphi)]\big|
 +\sqrt{\frac tn}+\frac{\sqrt L\,t}{n},
\end{equation}
where we apply the inequality to the centered functions divided by $2C_q\sqrt L$ and use ${2\sqrt{ab}\le a+b}$.
To bound the expectation in \eqref{eq:weighted-threshold-concentration}, we partition $\mathcal W$ by $|q(w)|$, normalize $q$ on each set and use $\mathbb E[q(W)^2]=1$ to sum the bounds.

Let $E_0=\{w:|q(w)|\le1\}$ and $E_j=\{w:2^{j-1}<|q(w)|\le2^j\}$ for $j=1,\ldots,H$, where $H=\lceil\log_2(C_q\sqrt L)\rceil$.
For $0\le j\le H$, set $p_j=\mathbb P(W\in E_j)$ and $N_j=\sum_{i=1}^n\mathds{1}\{W_i\in E_j\}$.
On $E_j$, write $q(w)=2^ja_j(w)$, where $|a_j(w)|\le1$.
Let $\varepsilon_1,\ldots,\varepsilon_n$ be i.i.d.\ Rademacher signs independent of the data.
By symmetrization and the triangle inequality,
\begin{equation}\label{eq:weighted-threshold-symmetrization}
\begin{aligned}
 &\mathbb E\sup_\varphi\big|(\mathbb P_n-\mathbb P)[q(W)\rho(Z,\varphi)]\big|
 \le\frac{2}{n}\,\mathbb E\Biggl[\sup_\varphi
 \biggl|\sum_{i=1}^n \varepsilon_i q(W_i)\rho(Z_i,\varphi)\biggr|\Biggr]\\
 &\quad\le\frac{2}{n}\sum_{j=0}^H 2^j\,\mathbb E\Biggl[\sup_\varphi
 \biggl|\sum_{i:\,W_i\in E_j}
 \varepsilon_i a_j(W_i)\rho(Z_i,\varphi)\biggr|\Biggr].
\end{aligned}
\end{equation}

Fix $j\in\{0,\ldots,H\}$. If $N_j=0$, the sum over $i$ with $W_i\in E_j$ in \eqref{eq:weighted-threshold-symmetrization} is zero.
On $\{N_j\ge1\}$, we show that
\begin{equation}\label{eq:weighted-threshold-conditional}
 \mathbb E\Biggl[\sup_\varphi
 \biggl|\sum_{i:\,W_i\in E_j}
 \varepsilon_i a_j(W_i)\rho(Z_i,\varphi)\biggr|
 \,\Biggm|\,N_j\Biggr]
 \lesssim
 \begin{cases}
 N_j^{d_{\mathrm R}/(p_{\mathrm R}+d_{\mathrm R})},&p_{\mathrm R}<d_{\mathrm R},\\
 \sqrt{N_j}\log(eN_j),&p_{\mathrm R}=d_{\mathrm R},\\
 \sqrt{N_j},&p_{\mathrm R}>d_{\mathrm R}.
 \end{cases}
\end{equation}
Conditional on $N_j$, the $N_j$ observations $Z_i$ with $W_i\in E_j$, listed in increasing order of $i$, are i.i.d.\ with law $\mathbb P(\cdot\mid W\in E_j)$.
To see this, first condition on the set of indices $i$ with $W_i\in E_j$. By independence, the joint law of the selected observations depends on this set only through its size $N_j$.
The signs $\varepsilon_i$ remain independent of the observations, so the summands in \eqref{eq:weighted-threshold-conditional} have conditional mean zero and are bounded in absolute value by one.

Let $\varepsilon$ be a Rademacher sign independent of $Z$.
For any bracket $[\ell,u]$ with $\|u-\ell\|_\infty\le\eta$ and $\ell\le\varphi\le u$, we have $\rho(Z,\ell)\le\rho(Z,\varphi)\le\rho(Z,u)$.
Multiplying by $\varepsilon a_j(W)$ reverses the inequalities wherever $\varepsilon a_j(W)<0$.
On $E_j$, the resulting bracket has width $|a_j(W)|\mathds{1}\{\ell(X)<Y\le u(X)\}$.
By Assumption~\ref{ass:sampling_density}, $\mathbb P\{\ell(X)<Y\le u(X)\mid X,W\}\le\bar f\eta$.
Since $|a_j(W)|\le1$ on $E_j$, both the width and its square have expectation at most $\bar f\eta$ conditional on $W\in E_j$.
For $0<\epsilon\le1$, take $\eta=\epsilon/(1+\bar f)$ for $L^1$ brackets and $\eta=\epsilon^2/(1+\bar f)$ for $L^2$ brackets.
Since $\mathcal H_{0,J_{\mathrm R}}\subseteq\mathcal H_0$, Assumption~\ref{ass:sieve_approximation}(ii) bounds the $L^1$ and $L^2$ bracketing entropies of $\{\varepsilon a_j(W)\rho(Z,\varphi):\varphi\in\mathcal H_{0,J_{\mathrm R}}\}$ at width $\epsilon$ by $C\epsilon^{-d_{\mathrm R}/p_{\mathrm R}}$ and $C\epsilon^{-2d_{\mathrm R}/p_{\mathrm R}}$, respectively, uniformly over $j$ with $p_j>0$ and $\mathbb P\in\mathcal P$.
For $\epsilon>1$, a single bracket suffices since $\rho(Z,\varphi)$ takes values in $[-\tau,1-\tau]$ and $|a_j(W)|\le1$ on $E_j$.

Since the summands have conditional mean zero, the sum in \eqref{eq:weighted-threshold-conditional} is $\sqrt{N_j}$ times the empirical process in \citet{han2021SetStructured} with sample size $N_j$.
For $p_{\mathrm R}<d_{\mathrm R}$, we use the $L^1$ bracketing entropy bound and apply \citet[Theorem~2.1(1)]{han2021SetStructured} with $p=\sigma=1$ and $\alpha=d_{\mathrm R}/p_{\mathrm R}$.
Multiplying by $\sqrt{N_j}$ gives $C\sqrt{N_j}\,N_j^{(d_{\mathrm R}-p_{\mathrm R})/\{2(d_{\mathrm R}+p_{\mathrm R})\}}=CN_j^{d_{\mathrm R}/(p_{\mathrm R}+d_{\mathrm R})}$.
For $p_{\mathrm R}\ge d_{\mathrm R}$, take $\sigma=1$ and $\gamma=(2\sqrt{N_j})^{-1}$ in \citet[eq.~(2.6)]{han2021SetStructured}.
Substituting the $L^2$ bracketing entropy bound and multiplying by $\sqrt{N_j}$ gives
\[
 C\sqrt{N_j}\left(\sqrt{N_j}\,\gamma+
 \int_\gamma^1\epsilon^{-d_{\mathrm R}/p_{\mathrm R}}\,d\epsilon\right)
 \lesssim
 \begin{cases}
 \sqrt{N_j}\log(eN_j),&p_{\mathrm R}=d_{\mathrm R},\\
 \sqrt{N_j},&p_{\mathrm R}>d_{\mathrm R},
 \end{cases}
\]
where the integral equals $\log(2\sqrt{N_j})$ for $p_{\mathrm R}=d_{\mathrm R}$ and is bounded by $p_{\mathrm R}/(p_{\mathrm R}-d_{\mathrm R})$ for $p_{\mathrm R}>d_{\mathrm R}$.
This proves \eqref{eq:weighted-threshold-conditional}.

For $p_{\mathrm R}=d_{\mathrm R}$, we bound $\sqrt{N_j}\log(eN_j)$ in \eqref{eq:weighted-threshold-conditional} by $\sqrt{N_j}\log(en)$ on $\{N_j\ge1\}$.
All three bounds now vanish at $N_j=0$.
We then take expectations over $N_j$ in \eqref{eq:weighted-threshold-conditional} to bound the sum over $j$ in \eqref{eq:weighted-threshold-symmetrization}.
Since $|q(W)|>2^{j-1}$ on $E_j$ for $j\ge1$ and the sets $E_j$ are disjoint, we have
\[
 \sum_{j=0}^H 4^jp_j
 \le 1+4\sum_{j=1}^H\mathbb E\big[q(W)^2\mathds{1}\{W\in E_j\}\big]
 \le 1+4\mathbb E[q(W)^2]=5.
\]
For $p_{\mathrm R}<d_{\mathrm R}$, Jensen's inequality and $\mathbb E N_j=np_j$ give
\[
 \frac1n\sum_{j=0}^H 2^j\,\mathbb E\big[N_j^{\frac{d_{\mathrm R}}{p_{\mathrm R}+d_{\mathrm R}}}\big]
 \le n^{-\frac{p_{\mathrm R}}{p_{\mathrm R}+d_{\mathrm R}}}
 \sum_{j=0}^H 2^jp_j^{\frac{d_{\mathrm R}}{p_{\mathrm R}+d_{\mathrm R}}}
 \lesssim n^{-\frac{p_{\mathrm R}}{p_{\mathrm R}+d_{\mathrm R}}}
 \sum_{j=0}^H 2^{-j\frac{d_{\mathrm R}-p_{\mathrm R}}{p_{\mathrm R}+d_{\mathrm R}}}
 \lesssim n^{-1/(1+d_{\mathrm R}/p_{\mathrm R})},
\]
where $p_j\le 5\cdot 4^{-j}$ and the geometric sum is bounded uniformly in $H$ since $p_{\mathrm R}<d_{\mathrm R}$.
Thus, \eqref{eq:weighted-threshold-symmetrization} and \eqref{eq:weighted-threshold-conditional} bound the expected supremum in \eqref{eq:weighted-threshold-concentration} by $Cn^{-1/(1+d_{\mathrm R}/p_{\mathrm R})}$.
For $p_{\mathrm R}\ge d_{\mathrm R}$, it remains to bound $n^{-1}\sum_{j=0}^H 2^j\mathbb E\sqrt{N_j}$. By Jensen's inequality and Cauchy--Schwarz,
\[
 \frac1n\sum_{j=0}^H 2^j\,\mathbb E\sqrt{N_j}
 \le\frac1{\sqrt n}\sum_{j=0}^H 2^j\sqrt{p_j}
 \le\left(\frac{H+1}{n}\sum_{j=0}^H 4^jp_j\right)^{1/2}
 \lesssim\sqrt{\frac{\log(2L)}n},
\]
where $H+1\le 2+\log_2(C_q\sqrt L)\lesssim\log(2L)$ since $C_q$ is fixed.
Thus, \eqref{eq:weighted-threshold-symmetrization} and \eqref{eq:weighted-threshold-conditional} give the bound $C\sqrt{\log(2L)/n}$ for $p_{\mathrm R}>d_{\mathrm R}$ and $C\log(en)\sqrt{\log(2L)/n}$ for $p_{\mathrm R}=d_{\mathrm R}$.
Substituting the three bounds into \eqref{eq:weighted-threshold-concentration} proves (i).

For (ii), choose a deterministic maximal subset of the Euclidean unit sphere in $\mathbb R^L$ whose pairwise distances exceed $1/2$.
By maximality, every unit vector is within distance $1/2$ of a point in this subset, so it forms a Euclidean $1/2$-cover of the sphere.
The open balls of radius $1/4$ centered at its points are disjoint and contained in the ball of radius $5/4$ centered at the origin.
Comparing volumes bounds the number of points by $((5/4)/(1/4))^L=5^L$.
For any $z\ne0$, choose a vector $v$ in the cover with $\|z/\|z\|-v\|\le1/2$.
By Cauchy--Schwarz, $\|z\|=(z/\|z\|)'z\le |v'z|+\|z\|/2$.
Hence $\|z\|\le2\max_{v\text{ in the cover}}|v'z|$ for every $z\in\mathbb R^L$.

Take $s=t+L\log 5$ and apply (i) with tail parameter $s$ to each direction $v$ in the cover.
By the union bound, the inequalities hold simultaneously for all $v$ in the cover with probability at least $1-5^Le^{-s}=1-e^{-t}$.
On this event, applying the covering inequality to $z=(\mathbb P_n-\mathbb P)[q^L(W)\rho(Z,\varphi)]$ gives
\[
 \sup_\varphi\|(\mathbb P_n-\mathbb P)[q^L(W)\rho(Z,\varphi)]\|
 \le 2\max_{v\text{ in the cover}}\sup_\varphi
 \big|(\mathbb P_n-\mathbb P)[v'q^L(W)\rho(Z,\varphi)]\big|.
\]
Since $s\lesssim L+t$, we have $\sqrt{s/n}\lesssim\sqrt{(L+t)/n}$ and $\sqrt L\,s/n\lesssim\sqrt L(L+t)/n$.
The bounds for the expected supremum in \eqref{eq:weighted-threshold-concentration} are uniform in $v$ and do not depend on $s$.
For $p_{\mathrm R}>d_{\mathrm R}$, $\sqrt{\log(2L)/n}\lesssim\sqrt{(L+t)/n}$ since $\log(2L)\lesssim L$.
This proves (ii).
\end{proof}

\subsubsection{Bonferroni critical-value bound}

\label{app:bonferroni_critical_value} 
\begin{lemma}
\label{lem:bonferroni_chisquare_quantile_bound} Under Assumptions~\ref{ass:augmented_geometry_res}
and \ref{ass:sieve_approximation}(i), there is a fixed finite constant
$C_{\mathrm{cv}}$ such that, for all large $n$, $\max_{(J,K)\in\mathcal{I}^{+}_{n}}(q(\alpha/j^{+}_{n},J)-J)/\sqrt{J}\le C_{\mathrm{cv}}\sqrt{\log\log n}$.
\end{lemma}

\begin{proof}
For $x>0$, the chi-square tail bound in \citet[Lemma~1 and (4.3), p.~1325]{laurentMassart2000Adaptive}
gives $\mathbb{P}\{\chi^{2}_{J}-J>2\sqrt{Jx}+2x\}\le e^{-x}$. Taking $x=\log(j^{+}_{n}/\alpha)$, we have
\[
\max_{(J,K)\in\mathcal{I}^{+}_{n}}\frac{q(\alpha/j^{+}_{n},J)-J}{\sqrt{J}}
\le 2\sqrt{x}+\frac{2x}{\sqrt{\underline{J}_{n}}}\lesssim\sqrt{\log\log n},
\]
where the last inequality follows from $\underline{J}_{n}\asymp\sqrt{\log n}$ and $x=O(\log\log n)$, since $\alpha$ is fixed and $j^{+}_{n}=O(\log n)$ by Lemma~\ref{lem:deterministic_res_crossing_endpoint}.
\end{proof}

\begin{lemma}[Anti-concentration]
Let $T^{0}_{J,K}=(\chi^{2}_{J}-J)/\sqrt{J}$.\label{lem:augmented_bonferroni_shifted_max_anti} Under Assumptions~\ref{ass:augmented_geometry_res} and~\ref{ass:sieve_approximation}(i),
if $0\le\eta_{n}=o((\log\log n)^{-1/2})$ and $j^{+}_{n}/j^{-}_{n}\to1$, then
\[
\sum_{(J,K)\in\mathcal{I}^{+}_{n}}\mathbb{P}\!\left\{ \left|T^{0}_{J,K}-\frac{q(\alpha/j^{-}_{n},J)-J}{\sqrt{J}}\right|\le\eta_{n}\right\} \leq C\alpha\frac{j^{+}_{n}+1}{j^{-}_{n}}\eta_{n}\sqrt{\log\log n}=o(1).
\]
\end{lemma}

\begin{proof}
Let $f_{J}$ denote the density of $T^{0}_{J,K}$, and write $\eta^{-}_{J}(\alpha):=\{q(\alpha/j^{-}_{n},J)-J\}/\sqrt{J}$.
By Lemma~\ref{lem:deterministic_res_crossing_endpoint} and $j^{+}_{n}/j^{-}_{n}\to1$,
we have $j^{-}_{n}\to\infty$. The Laurent--Massart lower-tail inequality
with $x=1$ gives $\mathbb{P}\{\chi^{2}_{J}\le J-2\sqrt{J}\}\le e^{-1}$.
Since $\alpha/j^{-}_{n}\to0$, it follows that $q(\alpha/j^{-}_{n},J)>J-2\sqrt{J}$
for all large $n$. Moreover, $j^{-}_{n}\le j^{+}_{n}$, and $q(a,J)$
is decreasing in $a$. Lemma~\ref{lem:bonferroni_chisquare_quantile_bound}
therefore gives, uniformly over $(J,K)\in\mathcal{I}^{+}_{n}$,
\begin{equation}
-2<\eta^{-}_{J}(\alpha)\le\frac{q(\alpha/j^{+}_{n},J)-J}{\sqrt{J}}\le C\sqrt{\log\log n}.\label{eq:bonferroni_threshold_range}
\end{equation}
Since $\mathbb P\{T^0_{J,K}>\eta_J^-(\alpha)\}=\alpha/j_n^-$, we bound $f_J(\eta_J^-(\alpha)+u)$ for $|u|\le\eta_n$ by comparing it with the average density on an interval to the right of $\eta_J^-(\alpha)$. For $t>-\sqrt{J}$, we have
\[
f_{J}(t)=\frac{\sqrt{J}}{2^{J/2}\Gamma(J/2)}(J+\sqrt{J}\,t)^{J/2-1}\exp\{-(J+\sqrt{J}\,t)/2\},
\]
and $(\log f_{J})'(t)=-(t+2J^{-1/2})/\{2(1+tJ^{-1/2})\}$. Since $J\ge\underline{J}_{n}\asymp\sqrt{\log n}$,
we have $(\log\log n/J)^{1/2}=o(1)$. By \eqref{eq:bonferroni_threshold_range} and $\eta_n=o((\log\log n)^{-1/2})$,
$|t|\lesssim 1+\sqrt{\log\log n}$ for $\eta^{-}_{J}(\alpha)-\eta_n\le t\le\eta^{-}_{J}(\alpha)+(\log\log n)^{-1/2}$.
Hence $1+tJ^{-1/2}\ge1/2$ and $|(\log f_{J})'(t)|\le C(1+\sqrt{\log\log n})$
uniformly over $(J,K)\in\mathcal I_n^+$ and all such $t$.

We take the interval to the right of $\eta_J^-(\alpha)$ to have length $(\log\log n)^{-1/2}$ so that the variation in the log density is bounded by a constant. Indeed, for $|u|\le\eta_n$ and $0\le s\le(\log\log n)^{-1/2}$, we have $|u-s|\le\eta_n+(\log\log n)^{-1/2}$. Thus, the mean value theorem gives
\[
 \left|\log f_J(\eta^-_J(\alpha)+u)-\log f_J(\eta^-_J(\alpha)+s)\right|
 \le C(1+\sqrt{\log\log n})|u-s|\le C.
\]
Exponentiating gives $f_J(\eta^-_J(\alpha)+u)\le C f_J(\eta^-_J(\alpha)+s)$. Integrating with respect to $s$, we have
\[
\begin{aligned}
 (\log\log n)^{-1/2}f_J(\eta^-_J(\alpha)+u)
 &\le C\int_0^{(\log\log n)^{-1/2}} f_J(\eta^-_J(\alpha)+s)\,ds\\
 &\le C\mathbb P\{T^0_{J,K}>\eta^-_J(\alpha)\}
 =C\frac{\alpha}{j_n^-},
\end{aligned}
\]
where the equality follows from the continuity of the chi-square distribution and the definition of $\eta^-_J(\alpha)$.
Hence $f_J(\eta^-_J(\alpha)+u)\le C(\alpha/j^-_n)\sqrt{\log\log n}$ uniformly over $(J,K)\in\mathcal I^+_n$ and $|u|\le\eta_n$.
Integrating over $-\eta_n\le u\le\eta_n$ and summing over the $j^+_n+1$ pairs in $\mathcal I^+_n$ gives
\[
\sum_{(J,K)\in\mathcal I^+_n}
\mathbb P\bigl\{|T^0_{J,K}-\eta^-_J(\alpha)|\le\eta_n\bigr\}
\le C\alpha\,\frac{j^+_n+1}{j^-_n}\,\eta_n\sqrt{\log\log n}.
\]
Since $(j^+_n+1)/j^-_n\to1$ and $\eta_n\sqrt{\log\log n}\to0$, the sum is $o(1)$.
\end{proof}

\subsection{Proof of the size conclusion in Theorem~\ref{thm:conditional_moment_power}}

\label{app:augmented_size_control}

Under $\mathbb P\in\mathcal P_0$, fix $h\in\mathcal I(\mathbb P)\cap\mathcal H_0$. We bound the probability that $\widehat W_n(J,K)>\widehat\eta_J(\alpha)$ for some $(J,K)\in\widehat{\mathcal I}_n$. The first lemma bounds the error from replacing the estimated instruments by their population counterparts. The second uses this bound to compare $\widehat W_n(J,K)$ with a statistic that has the same distribution as the oracle statistic $W^\circ(J,K;h)$ in \eqref{eq:aug_oracle_statistic}. The third approximates the distribution of $W^\circ(J,K;h)$ at each dimension $J$. The proofs of these three lemmas are in Section~\ref{app:size_lemma_proofs}.

\begin{lemma}
 \label{lem:feasible_augmented_null_transfer} Under Assumptions~\ref{ass:sampling_density},
\ref{ass:augmented_geometry_res}, and \ref{ass:sieve_approximation}(i),
for any fixed $C_0<\infty$, uniformly over $\mathbb P\in\mathcal P_0$ and deterministic $\varphi\in\mathcal H$ satisfying
$\max_{(J,K)\in\mathcal I_n^+}\|\mathbb E[\widetilde b^K(W)\rho(Z,\varphi)]\|\le C_0n^{-1/2}$,
\[
 \max_{(J,K)\in\mathcal I_n^+}
 |\widehat W_n(J,K;\varphi)-W^\circ(J,K;\varphi)|
 =O_{\mathbb P}\big((\log\log n)^{-1}\big).
\]
\end{lemma}

\begin{lemma}[Comparison for the restricted fit]
\label{lem:restricted_estimator_augmented_comparison}
Suppose Assumptions~\ref{ass:sampling_density}, \ref{ass:augmented_geometry_res}, and~\ref{ass:sieve_approximation} hold. For each $\mathbb P\in\mathcal P_0$ and $h\in\mathcal I(\mathbb P)\cap\mathcal H_0$, we can construct random variables $W_n^*(J,K)$ on a common extension of the probability space such that $W_n^*(J,K)$ has the same distribution as $W^\circ(J,K;h)$ for each $(J,K)\in\mathcal I_n^+$. Moreover, uniformly over $\mathbb P\in\mathcal P_0$ and $h\in\mathcal I(\mathbb P)\cap\mathcal H_0$,
\[
 \max_{(J,K)\in\mathcal I_n^+}
 [\widehat W_n(J,K)-W_n^*(J,K)]_+
 =o_{\mathbb P}\big((\log\log n)^{-3/4}\big).
\]
\end{lemma}

\begin{lemma}
 \label{lem:augmented_marginal_dejong} Under Assumptions~\ref{ass:sampling_density},
\ref{ass:augmented_geometry_res}, and \ref{ass:sieve_approximation}(i),
\[
\sup_{\mathbb P\in\mathcal P_0}\sup_{h\in\mathcal I(\mathbb P)\cap\mathcal H_0}\sum_{(J,K)\in\mathcal{I}^{+}_{n}}\sup_{t}\left|\mathbb P\{W^{\circ}(J,K;h)\le t\}-\mathbb{P}\left\{ \frac{\chi^{2}_{J}-J}{\sqrt{J}}\le t\right\} \right|=o(1).
\]
\end{lemma}

\begin{proof}[Proof of Theorem~\ref{thm:conditional_moment_power}(i)]
Fix $\mathbb P\in\mathcal P_0$ and $h\in\mathcal I(\mathbb P)\cap\mathcal H_0$. We work on the extended probability space of Lemma~\ref{lem:restricted_estimator_augmented_comparison} and continue to denote the probability measure by $\mathbb P$. Let~$\mathcal E_n$ be the event that $j_n^-\le\widehat j\le j_n^+$ and
$\max_{(J,K)\in\mathcal I_n^+}[\widehat W_n(J,K)-W_n^*(J,K)]_+\le(\log\log n)^{-3/4}$.
By Lemmas~\ref{lem:augmented_matrix_res_projector}(ii) and~\ref{lem:restricted_estimator_augmented_comparison}, $\inf_{\mathbb P\in\mathcal P_0}\inf_{h\in\mathcal I(\mathbb P)\cap\mathcal H_0}\mathbb P(\mathcal E_n)\to1$.
On $\mathcal{E}_{n}$,
\[
\widehat{\mathtt{T}}_{n}=1\quad\Rightarrow\quad\max_{(J,K)\in\mathcal{I}^{+}_{n}}\left\{ W_n^*(J,K)-\frac{q(\alpha/j^{-}_{n},J)-J}{\sqrt{J}}\right\} >-(\log\log n)^{-3/4}.
\]
Indeed, by \eqref{eq:adaptive_res_index_set}, $\widehat j\le j_n^+$ implies $\widehat{\mathcal I}_n\subseteq\mathcal I_n^+$. Since $\widehat j\ge j_n^-$ gives $\alpha/\widehat j\le\alpha/j_n^-$ and $q(a,J)$ decreases in $a$, \eqref{eq:adaptive_bonferroni_critical_value} gives $\widehat\eta_J(\alpha)\ge\{q(\alpha/j_n^-,J)-J\}/\sqrt J$.
On $\mathcal E_n$, we also have $\widehat W_n(J,K)\le W_n^*(J,K)+(\log\log n)^{-3/4}$ for every $(J,K)\in\mathcal I_n^+$.
Since $W_n^*(J,K)$ and $W^\circ(J,K;h)$ have the same distribution, the union bound and Lemma~\ref{lem:augmented_marginal_dejong} give
\begin{align*}\mathbb P(\{\widehat{\mathtt{T}}_{n}=1\}\cap\mathcal{E}_{n}) & \le\sum_{(J,K)\in\mathcal{I}^{+}_{n}}\mathbb P\!\left\{ W^{\circ}(J,K;h)>\frac{q(\alpha/j^{-}_{n},J)-J}{\sqrt{J}}-(\log\log n)^{-3/4}\right\}\\
 & \le\sum_{(J,K)\in\mathcal{I}^{+}_{n}}\mathbb{P}\!\left\{ \frac{\chi^{2}_{J}-J}{\sqrt{J}}>\frac{q(\alpha/j^{-}_{n},J)-J}{\sqrt{J}}-(\log\log n)^{-3/4}\right\} +o(1).
\end{align*}
By Lemma~\ref{lem:augmented_bonferroni_shifted_max_anti} with $\eta_n=(\log\log n)^{-3/4}$, the sum of the chi-square tail probabilities equals
\[
\sum_{(J,K)\in\mathcal I_n^+}\mathbb P\{\chi_J^2>q(\alpha/j_n^-,J)\}+o(1)
\le\alpha\frac{j_n^++1}{j_n^-}+o(1)=\alpha+o(1),
\]
where we used the definition of $q(a,J)$ and $j_n^+/j_n^-\to1$ from Lemma~\ref{lem:deterministic_res_buffer}.
Since $\mathbb P(\mathcal E_n^c)=o(1)$ uniformly, we have
$\mathbb P(\widehat{\mathtt{T}}_n=1)\le\mathbb P(\{\widehat{\mathtt{T}}_n=1\}\cap\mathcal E_n)+\mathbb P(\mathcal E_n^c)\le\alpha+o(1)$.
Taking the supremum over $\mathbb P\in\mathcal P_0$ proves the size conclusion.
\end{proof}

\subsubsection{Proofs of the size lemmas}\label{app:size_lemma_proofs}

\begin{proof}[Proof of Lemma~\ref{lem:feasible_augmented_null_transfer}]
Write $\bar\mu_K(\varphi)=\mathbb E[\widetilde b^K\rho(Z,\varphi)]$ and $\widehat{\bar\mu}_K(\varphi)=\mathbb P_n[\widetilde b^K\rho(Z,\varphi)]$. Let $D_{J,K}=\widehat\Lambda_{J,K}'\widehat\Lambda_{J,K}-A_{J,K}'A_{J,K}$. Subtracting the diagonal from the squared sample moment gives
\begin{align}
 &\tau(1-\tau)\sqrt J\{\widehat W_n(J,K;\varphi)-W^\circ(J,K;\varphi)\}=\frac1n\sum_{i\ne k}
 \rho(Z_i,\varphi)\rho(Z_k,\varphi)\widetilde b^K(W_i)'D_{J,K}\widetilde b^K(W_k)\nonumber\\
 &\quad=n\widehat{\bar\mu}_K(\varphi)'D_{J,K}\widehat{\bar\mu}_K(\varphi)
 -\mathbb P_n[\rho(Z,\varphi)^2\,(\widetilde b^K)'D_{J,K}\widetilde b^K].
 \label{eq:null_exact_diagonal_deletion}
\end{align}
Let $d_J=CJ^{a/d_x+1/2}\sqrt{\log J/n}$ with $C$ from \eqref{eq:aligned_feasible_coefficient_bound}. On the event that $\|D_{J,K}\|\le d_J$ for every $(J,K)\in\mathcal I_n^+$, \eqref{eq:null_exact_diagonal_deletion} and $\sup_w\|\widetilde b^K(w)\|^2\lesssim J$ give
\[
 \max_{(J,K)\in\mathcal I_n^+}|\widehat W_n(J,K;\varphi)-W^\circ(J,K;\varphi)|
 \lesssim\sum_{(J,K)\in\mathcal I_n^+}
 \frac{d_J}{\sqrt J}\big(n\|\widehat{\bar\mu}_K(\varphi)\|^2+J\big).
\]
For deterministic $\varphi$, expanding the squared norm of the sample mean gives
\[
 n\,\mathbb E\|\widehat{\bar\mu}_K(\varphi)\|^2
 =\mathbb E\|\widetilde b^K\rho(Z,\varphi)\|^2+(n-1)\|\bar\mu_K(\varphi)\|^2
 \le K+C_0^2\lesssim J,
\]
where the equality follows from independence across observations and the first inequality uses $|\rho(Z,\varphi)|\le1$, $\mathbb E\|\widetilde b^K\|^2=K$ by orthonormality, and $\|\bar\mu_K(\varphi)\|\le C_0n^{-1/2}$. The last inequality follows from $K\asymp J$.
Using $n\,\mathbb E\|\widehat{\bar\mu}_K(\varphi)\|^2\lesssim J$ to bound the unconditional expectation, we obtain
\[
 \mathbb E\sum_{(J,K)\in\mathcal I_n^+}\frac{d_J}{\sqrt J}
 \big(n\|\widehat{\bar\mu}_K(\varphi)\|^2+J\big)
 \lesssim \sum_{(J,K)\in\mathcal I_n^+}d_J\sqrt J\lesssim d_{J_n^+}\sqrt{J_n^+}\lesssim(\log\log n)^{-1},
\]
where the second inequality uses $d_{J_\ell}\sqrt{J_\ell}\le 2^{-(j_n^+-\ell)(a/d_x+1)}d_{J_n^+}\sqrt{J_n^+}$ since $J_{\ell+1}=2J_\ell$, and the last follows from \eqref{eq:pre_crossing_upper_dimension_bound}. Lemma~\ref{lem:augmented_matrix_res_projector}(iii) gives $\sup_{\mathbb P\in\mathcal P_0}\mathbb P\{\max_{(J,K)\in\mathcal I_n^+}\|D_{J,K}\|/d_J>1\}=o(1)$.
For any $M>0$, using \eqref{eq:null_exact_diagonal_deletion} on the event $\{\max_{(J,K)\in\mathcal I_n^+}\|D_{J,K}\|/d_J\le1\}$ and applying Markov's inequality, we obtain
\[
\begin{aligned}
 &\mathbb P\!\left\{\max_{(J,K)\in\mathcal I_n^+}
 |\widehat W_n(J,K;\varphi)-W^\circ(J,K;\varphi)|>
 \frac{M}{\log\log n}\right\}\\
 &\quad\le\frac{C\log\log n}{M}\,\mathbb E\sum_{(J,K)\in\mathcal I_n^+}
 \frac{d_J}{\sqrt J}\big(n\|\widehat{\bar\mu}_K(\varphi)\|^2+J\big)
 +o(1)\le\frac{C}{M}+o(1)
\end{aligned}
\]
uniformly over $\mathbb P\in\mathcal P_0$ and deterministic $\varphi\in\mathcal H$ with $\max_{(J,K)\in\mathcal I_n^+}\|\bar\mu_K(\varphi)\|\le C_0n^{-1/2}$.
\end{proof}

\begin{proof}[Proof of Lemma~\ref{lem:restricted_estimator_augmented_comparison}]
Fix $\mathbb P\in\mathcal P_0$ and $h\in\mathcal I(\mathbb P)\cap\mathcal H_0$. All constants and probability bounds in the proof are uniform over these choices. Set $\varepsilon_n=(\log\log n)^{-3/4}$. By Step~2 of Section~\ref{subsec:adaptive_structural_grid}, $J_{\mathrm R}\gtrsim n^{2/3}$ uniformly over $(J,K)\in\mathcal I_n^+$. Since the restricted sieves $\mathcal{H}_{0,J_{\mathrm{R}}}$ are nested, they all contain $\mathcal H_{0,\lfloor c n^{2/3}\rfloor}$ for some fixed $c>0$ and all sufficiently large $n$. By Assumption~\ref{ass:sieve_approximation}(iii), we can therefore choose a deterministic $h_n\in\mathcal H_{0,\lfloor c n^{2/3}\rfloor}$ such that $\|m_{\mathbb P}(\cdot;h_n)\|_{L^2(W)}\lesssim n^{-1/2}$.

We construct $W_n^*(J,K)$ by coupling the indicator at $h_n$ with a Bernoulli variable of mean $\tau$. Let $p_i=\tau+m_{\mathbb P}(W_i;h_n)$ denote the probability that $Y_i\le h_n(X_i)$ given $W_i$. Conditional on the sample, draw the $U_i^*$ independently, each uniformly on $[0,p_i]$ if $Y_i\le h_n(X_i)$ and on $[p_i,1]$ otherwise. Since the two cases have probabilities $p_i$ and $1-p_i$ given $W_i$, $U_i^*$ is uniform on $[0,1]$ conditional on $W_i$ and $\mathds{1}\{Y_i\le h_n(X_i)\}=\mathds{1}\{U_i^*\le p_i\}$ almost surely.
Set $\rho_i^*=\mathds{1}\{U_i^*\le\tau\}-\tau$. Define $W_n^*(J,K)$ by replacing each $\rho(Z_i,h)$ in $W^\circ(J,K;h)$ from \eqref{eq:aug_oracle_statistic} with $\rho_i^*$. By construction, the pairs $(Z_i,U_i^*)$ are i.i.d. Recall that we fixed $\mathbb P\in\mathcal P_0$ and $h\in\mathcal I(\mathbb P)\cap\mathcal H_0$. Since $\mathbb P(U_i^*\le\tau\mid W_i)=\mathbb P(Y_i\le h(X_i)\mid W_i)=\tau$, the random variables $\rho_i^*$ and $\rho(Z_i,h)$ have the same conditional distribution given $W_i$. It follows that $W_n^*(J,K)$ and $W^\circ(J,K;h)$ have the same distribution for each $(J,K)\in\mathcal I_n^+$.

Recall that $\widehat{\bar\mu}_K(\varphi)=\mathbb P_n[\widetilde b^K(W)\rho(Z,\varphi)]$. By \eqref{eq:feasible_population_coordinate_coeff}, the criterion in \eqref{eq:restricted_jk_estimator} is $\|\widehat\Lambda_{J,K}\widehat{\bar\mu}_K(\varphi)\|^2$. Separating the terms with $i=k$ from those with $i\ne k$ gives
\[
 \tau(1-\tau)\sqrt J\,\widehat W_n(J,K;\varphi)
 =n\|\widehat\Lambda_{J,K}\widehat{\bar\mu}_K(\varphi)\|^2
 -\mathbb P_n[\rho(Z,\varphi)^2\|\widehat\Lambda_{J,K}\widetilde b^K\|^2].
\]
By \eqref{eq:restricted_jk_estimator}, $\|\widehat\Lambda_{J,K}\widehat{\bar\mu}_K(\widehat h^{\mathrm R}_{J,K})\|^2\le\|\widehat\Lambda_{J,K}\widehat{\bar\mu}_K(h_n)\|^2$. Using the identity for $\widehat W_n(J,K;\varphi)$ at $\varphi=\widehat h^{\mathrm R}_{J,K}$ and $\varphi=h_n$, together with $\widehat W_n(J,K)=\widehat W_n(J,K;\widehat h^{\mathrm R}_{J,K})$ by \eqref{eq:jk_statistic}, we obtain
\begin{align}
 \widehat W_n(J,K)-W_n^*(J,K)
 &\le \widehat W_n(J,K;h_n)-W_n^*(J,K)\notag \\
 &\quad+\frac{\mathbb P_n[(\rho(Z,h_n)^2-\rho(Z,\widehat h^{\mathrm R}_{J,K})^2)
                          \|\widehat\Lambda_{J,K}\widetilde b^K\|^2]}
                    {\tau(1-\tau)\sqrt J}.
\label{eq:restricted-fit-comparison}
\end{align}
We first bound $\widehat W_n(J,K;h_n)-W_n^*(J,K)$ and then the difference between the diagonal terms at $h_n$ and $\widehat h^{\mathrm R}_{J,K}$ in \eqref{eq:restricted-fit-comparison}.

For $\widehat W_n(J,K;h_n)-W_n^*(J,K)$, adding and subtracting $W^\circ(J,K;h_n)$ gives
\begin{align}
 &\max_{(J,K)\in\mathcal I_n^+}|\widehat W_n(J,K;h_n)-W_n^*(J,K)|\le\max_{(J,K)\in\mathcal I_n^+}|W^\circ(J,K;h_n)-W_n^*(J,K)|\notag \\
 &\qquad+\max_{(J,K)\in\mathcal I_n^+}|\widehat W_n(J,K;h_n)-W^\circ(J,K;h_n)|.
\label{eq:restricted-fit-three-differences}
\end{align}
Fix $(J,K)\in\mathcal I_n^+$. By \eqref{eq:aug_oracle_statistic} and the definition of $W_n^*(J,K)$, we have
\begin{equation}\label{eq:restricted-fit-oracle-expansion}
\begin{aligned}
 W^\circ(J,K;h_n)-W_n^*(J,K)
 &=\frac{1}{n\tau(1-\tau)\sqrt J}\sum_{i\ne k}
 \widetilde b^K(W_i)'A_{J,K}'A_{J,K}\widetilde b^K(W_k)\\
 &\quad\times\{\rho(Z_i,h_n)\rho(Z_k,h_n)-\rho_i^*\rho_k^*\}.
\end{aligned}
\end{equation}
We bound the mean and variance of $W^\circ(J,K;h_n)-W_n^*(J,K)$ in \eqref{eq:restricted-fit-oracle-expansion}. Recall that $\bar\mu_K(\varphi)=\mathbb E[\widetilde b^K(W)\rho(Z,\varphi)]=\mathbb E[\widetilde b^K(W)m_{\mathbb P}(W;\varphi)]$. Applying Bessel's inequality to $m_{\mathbb P}(\cdot;h_n)$ with the orthonormal basis functions in $\widetilde b^K$ and using our choice of $h_n$, we obtain
\begin{equation}\label{eq:restricted-fit-comparator-moment}
 \|A_{J,K}\bar\mu_K(h_n)\|
 \le\|\bar\mu_K(h_n)\|
 \le\|m_{\mathbb P}(\cdot;h_n)\|_{L^2(W)}
 \lesssim n^{-1/2}.
\end{equation}
For $i\ne k$, $(Z_k,U_k^*)$ is independent of $(Z_i,U_i^*)$ and $\mathbb E[\rho_k^*\mid W_k]=0$. Thus $\mathbb E[\widetilde b^K(W_k)\rho_k^*]=0$, and we obtain
\begin{align}
 &\mathbb E\!\left[\{\rho(Z_i,h_n)\rho(Z_k,h_n)-\rho_i^*\rho_k^*\}
 \widetilde b^K(W_i)'A_{J,K}'A_{J,K}\widetilde b^K(W_k)\mid Z_i,U_i^*\right]\notag \\
 &\qquad=\rho(Z_i,h_n)\widetilde b^K(W_i)'A_{J,K}'A_{J,K}\bar\mu_K(h_n).
\label{eq:restricted-fit-conditional-mean}
\end{align}
Taking expectations over $(Z_i,U_i^*)$ in \eqref{eq:restricted-fit-conditional-mean}, summing over the $n(n-1)$ ordered pairs and using \eqref{eq:restricted-fit-comparator-moment}, we obtain
\[
 \mathbb E[W^\circ(J,K;h_n)-W_n^*(J,K)]
 =\frac{n-1}{\tau(1-\tau)\sqrt J}\|A_{J,K}\bar\mu_K(h_n)\|^2\lesssim J^{-1/2}.
\]

To bound $\operatorname{Var}\{W^\circ(J,K;h_n)-W_n^*(J,K)\}$, first consider distinct $i,k,\ell$. Conditional on $(Z_i,U_i^*)$, the pairs $(Z_k,U_k^*)$ and $(Z_\ell,U_\ell^*)$ are independent. Equation~\eqref{eq:restricted-fit-conditional-mean} and the law of total covariance therefore give
\begin{align*}
 &\operatorname{Cov}\!\Big(
 \{\rho(Z_i,h_n)\rho(Z_k,h_n)-\rho_i^*\rho_k^*\}
 \widetilde b^K(W_i)'A_{J,K}'A_{J,K}\widetilde b^K(W_k),\\
 &\qquad\qquad
 \{\rho(Z_i,h_n)\rho(Z_\ell,h_n)-\rho_i^*\rho_\ell^*\}
 \widetilde b^K(W_i)'A_{J,K}'A_{J,K}\widetilde b^K(W_\ell)\Big)\\
 &\qquad=\operatorname{Var}\!\left\{\rho(Z_i,h_n)\widetilde b^K(W_i)'A_{J,K}'A_{J,K}\bar\mu_K(h_n)\right\}\\
 &\qquad\le\mathbb E\!\left[\{\widetilde b^K(W_i)'A_{J,K}'A_{J,K}\bar\mu_K(h_n)\}^2\right]
 =\|A_{J,K}\bar\mu_K(h_n)\|^2\lesssim n^{-1},
\end{align*}
where we used $|\rho|\le1$, $\mathbb E[\widetilde b^K(\widetilde b^K)']=I_K$, $A_{J,K}A_{J,K}'=I_J$ and \eqref{eq:restricted-fit-comparator-moment}. By symmetry in $i$ and $k$, the covariance is $O(n^{-1})$ for any two index pairs $(i,k)$ and $(\ell,m)$ with $\#(\{i,k\}\cap\{\ell,m\})=1$. If $\{i,k\}\cap\{\ell,m\}=\varnothing$, independence makes the covariance zero.

For $(\ell,m)=(i,k)$ or $(\ell,m)=(k,i)$, note that
\begin{equation}\label{eq:restricted-fit-residual-second-moment}
\mathbb E\big[\{\rho(Z_i,h_n)-\rho_i^*\}^2\big]
=\mathbb E|m_{\mathbb P}(W_i;h_n)|\le\|m_{\mathbb P}(\cdot;h_n)\|_{L^2(W)}\lesssim n^{-1/2},
\end{equation}
where the equality follows since, conditional on $W_i$, the indicators $\mathds{1}\{U_i^*\le p_i\}$ and $\mathds{1}\{U_i^*\le\tau\}$ differ with probability $|p_i-\tau|=|m_{\mathbb P}(W_i;h_n)|$. The last inequality follows from \eqref{eq:restricted-fit-comparator-moment}.
Adding and subtracting $\rho_i^*\rho(Z_k,h_n)$ and using $|\rho_i^*|,|\rho(Z_k,h_n)|\le1$, we obtain
\[
 \{\rho(Z_i,h_n)\rho(Z_k,h_n)-\rho_i^*\rho_k^*\}^2\le C\big[\{\rho(Z_i,h_n)-\rho_i^*\}^2
 +\{\rho(Z_k,h_n)-\rho_k^*\}^2\big].
\]
Multiplying by $\{\widetilde b^K(W_i)'A_{J,K}'A_{J,K}\widetilde b^K(W_k)\}^2$, taking expectations, and using symmetry in $i$ and $k$, we obtain
\begin{align*}
 &\mathbb E\!\left[\{\rho(Z_i,h_n)\rho(Z_k,h_n)-\rho_i^*\rho_k^*\}^2
 \{\widetilde b^K(W_i)'A_{J,K}'A_{J,K}\widetilde b^K(W_k)\}^2\right]\\
 &\quad\le C\mathbb E\!\left[\{\rho(Z_i,h_n)-\rho_i^*\}^2
 \{\widetilde b^K(W_i)'A_{J,K}'A_{J,K}\widetilde b^K(W_k)\}^2\right]\\
 &\quad=C\mathbb E\!\left[\{\rho(Z_i,h_n)-\rho_i^*\}^2\|A_{J,K}\widetilde b^K(W_i)\|^2\right]\le CJ\,\mathbb E\big[\{\rho(Z_i,h_n)-\rho_i^*\}^2\big]\lesssim Jn^{-1/2},
\end{align*}
where the equality follows by conditioning on $(Z_i,U_i^*)$ and using independence, $\mathbb E[\widetilde b^K(\widetilde b^K)']=I_K$, and $A_{J,K}A_{J,K}'=I_J$. For the last two inequalities, we used $\|A_{J,K}\widetilde b^K(W_i)\|^2\le\zeta_b(K)^2\lesssim J$ by Assumption~\ref{ass:sieve_approximation}(i) and $K\asymp J$, together with \eqref{eq:restricted-fit-residual-second-moment}.

There are $O(n^3)$ choices of $(i,k,\ell,m)$ with $\#(\{i,k\}\cap\{\ell,m\})=1$ and $O(n^2)$ with $\{i,k\}=\{\ell,m\}$. Dividing the sum of the covariances by $n^2\tau^2(1-\tau)^2J$ and adding $\{\mathbb E[W^\circ(J,K;h_n)-W_n^*(J,K)]\}^2\lesssim J^{-1}$, we obtain
\[
 \mathbb E\big[\{W^\circ(J,K;h_n)-W_n^*(J,K)\}^2\big]
 \lesssim \frac1J+\frac{n^3n^{-1}+n^2Jn^{-1/2}}{n^2J}
 \lesssim J^{-1}+n^{-1/2}.
\]
Thus, by Cauchy--Schwarz,
\begin{align}
 \mathbb E\max_{(J,K)\in\mathcal I_n^+}|W^\circ(J,K;h_n)-W_n^*(J,K)|
 &\lesssim\left\{\sum_{(J,K)\in\mathcal I_n^+}(J^{-1}+n^{-1/2})\right\}^{1/2}\notag \\
 &\lesssim(\underline J_n^{-1}+n^{-1/2}\log n)^{1/2}=o(\varepsilon_n),
\label{eq:restricted-fit-oracle-maximum}
\end{align}
where we bound the squared maximum by the sum of the squares in the first inequality and use $J_{\ell+1}=2J_\ell$ and $\#\mathcal I_n^+=O(\log n)$ in the second. The last equality follows from $\underline J_n\asymp\sqrt{\log n}$.

We next bound $\widehat W_n(J,K;h_n)-W^\circ(J,K;h_n)$ in \eqref{eq:restricted-fit-three-differences}.
Taking the maximum in \eqref{eq:restricted-fit-comparator-moment} gives $\max_{(J,K)\in\mathcal I_n^+}\|\bar\mu_K(h_n)\|\le Cn^{-1/2}$.
Since $h_n$ is deterministic and common to all $(J,K)\in\mathcal I_n^+$, we can apply Lemma~\ref{lem:feasible_augmented_null_transfer} with $\varphi=h_n$ to obtain
\begin{align*}
 &\max_{(J,K)\in\mathcal I_n^+}|\widehat W_n(J,K;h_n)-W^\circ(J,K;h_n)|
 =O_{\mathbb P}((\log\log n)^{-1})=o_{\mathbb P}(\varepsilon_n).
\end{align*}
Also, by Markov's inequality and \eqref{eq:restricted-fit-oracle-maximum},
$\max_{(J,K)\in\mathcal I_n^+}|W^\circ(J,K;h_n)-W_n^*(J,K)|=o_{\mathbb P}(\varepsilon_n)$.
Thus both maxima on the right-hand side of \eqref{eq:restricted-fit-three-differences} are $o_{\mathbb P}(\varepsilon_n)$, and we obtain
\begin{equation}\label{eq:restricted-fit-feasible-comparator}
 \max_{(J,K)\in\mathcal I_n^+}|\widehat W_n(J,K;h_n)-W_n^*(J,K)|=o_{\mathbb P}(\varepsilon_n).
\end{equation}

We now bound the difference between the diagonal terms in \eqref{eq:restricted-fit-comparison}. Since the restricted fit $\widehat h^{\mathrm R}_{J,K}$ depends on the sample, we first bound the diagonal difference with $\widehat h^{\mathrm R}_{J,K}$ replaced by an arbitrary $\varphi\in\mathcal H_{0,J_{\mathrm R}}$. Recall that $d_J=CJ^{a/d_x+1/2}\sqrt{\log J/n}$, where $C$ is the constant in \eqref{eq:aligned_feasible_coefficient_bound}. On the event in Lemma~\ref{lem:augmented_matrix_res_projector}(iii), we have $\|\widehat\Lambda_{J,K}'\widehat\Lambda_{J,K}-A_{J,K}'A_{J,K}\|\le d_J$ and hence
\[
 \left|\|\widehat\Lambda_{J,K}\widetilde b^K\|^2-\|A_{J,K}\widetilde b^K\|^2\right|
 \le d_J\|\widetilde b^K\|^2\lesssim Jd_J
\]
for all $(J,K)\in\mathcal I_n^+$. Thus, for every $\varphi\in\mathcal H_{0,J_{\mathrm R}}$,
\begin{align}
 &\frac{\left|\mathbb P_n[\{\rho(Z,h_n)^2-\rho(Z,\varphi)^2\}\|\widehat\Lambda_{J,K}\widetilde b^K\|^2]\right|}
 {\tau(1-\tau)\sqrt J}\notag \\
 &\quad\le C\sqrt J\left|\mathbb P_n[J^{-1}\|A_{J,K}\widetilde b^K\|^2
 \{\rho(Z,h_n)^2-\rho(Z,\varphi)^2\}]\right|+C\sqrt J\,d_J.
\label{eq:restricted-fit-diagonal-split}
\end{align}
The identities $\rho^2=(1-2\tau)\rho+\tau(1-\tau)$ and $\mathbb E[\rho(Z,\varphi)\mid W]=m_{\mathbb P}(W;\varphi)$ give
\begin{align}
 &\mathbb P_n[J^{-1}\|A_{J,K}\widetilde b^K\|^2\{\rho(Z,h_n)^2-\rho(Z,\varphi)^2\}]\notag \\
 &\quad=(1-2\tau)\mathbb P[J^{-1}\|A_{J,K}\widetilde b^K\|^2
 \{m_{\mathbb P}(W;h_n)-m_{\mathbb P}(W;\varphi)\}]\notag \\
 &\qquad+(1-2\tau)(\mathbb P_n-\mathbb P)[J^{-1}\|A_{J,K}\widetilde b^K\|^2
 \{\rho(Z,h_n)-\rho(Z,\varphi)\}].
\label{eq:restricted-fit-diagonal-centering}
\end{align}
When $\tau=1/2$, we have $\rho(Z,h_n)^2-\rho(Z,\varphi)^2=0$, so both sides of \eqref{eq:restricted-fit-diagonal-centering} are zero. For general $\tau\in(0,1)$, we evaluate $\mathbb P$ in \eqref{eq:restricted-fit-diagonal-centering} at each fixed $\varphi\in\mathcal H_{0,J_{\mathrm R}}$ before substituting $\varphi=\widehat h^{\mathrm R}_{J,K}$.
For the population mean in \eqref{eq:restricted-fit-diagonal-centering}, we have
\begin{align}
 &\frac1{\sqrt J}\left|\mathbb P\!\left[\{m_{\mathbb P}(W;h_n)-m_{\mathbb P}(W;\varphi)\}\|A_{J,K}\widetilde b^K(W)\|^2\right]\right|\notag \\
 &\quad\le C\sqrt J\big\{\|m_{\mathbb P}(\cdot;h_n)\|_{L^2(W)}+\|m_{\mathbb P}(\cdot;\varphi)\|_{L^2(W)}\big\}.
\label{eq:restricted-fit-population-diagonal}
\end{align}
The inequality in \eqref{eq:restricted-fit-population-diagonal} follows from Cauchy--Schwarz and
\[
 \mathbb E\|A_{J,K}\widetilde b^K(W)\|^4
 \le\sup_w\|A_{J,K}\widetilde b^K(w)\|^2\,\mathbb E\|A_{J,K}\widetilde b^K(W)\|^2
 \lesssim J^2,
\]
where $\mathbb E\|A_{J,K}\widetilde b^K(W)\|^2=J$ by orthonormality. Equation~\eqref{eq:restricted-fit-comparator-moment} gives $\|m_{\mathbb P}(\cdot;h_n)\|_{L^2(W)}\lesssim n^{-1/2}$. To apply \eqref{eq:restricted-fit-population-diagonal} at $\varphi=\widehat h^{\mathrm R}_{J,K}$, it remains to bound $\|m_{\mathbb P}(\cdot;\widehat h^{\mathrm R}_{J,K})\|_{L^2(W)}$. We will use the minimization in \eqref{eq:restricted_jk_estimator} and a bound for $\|(\mathbb P_n-\mathbb P)[\widetilde b^K(W)\rho(Z,\varphi)]\|$ uniform over $\varphi\in\mathcal H_{0,J_{\mathrm R}}$.

Apply Lemma~\ref{lem:weighted-threshold-dyadic}(ii) with $L=K$, $q^L=\widetilde b^K$, and $t=J$.
Assumption~\ref{ass:sieve_approximation}(ii) gives $p_{\mathrm R}/d_{\mathrm R}\ge3/4$, so $n^{-1/(1+d_{\mathrm R}/p_{\mathrm R})}\le n^{-3/7}$. When $p_{\mathrm R}=d_{\mathrm R}$, the bound $K\asymp J\le J_n^+\lesssim\sqrt n$ gives $n^{-1/2}\log(en)\sqrt{\log(2K)}\lesssim n^{-1/2}\{\log(en)\}^{3/2}\lesssim n^{-3/7}$.
Moreover, $\sqrt K(K+J)/n\lesssim (J/\sqrt n)\sqrt{J/n}\lesssim\sqrt{J/n}$. Thus a union bound over $(J,K)\in\mathcal I_n^+$ gives, with probability at least $1-C\sum_{(J,K)\in\mathcal I_n^+}e^{-J}=1-o(1)$,
\begin{equation}\label{eq:restricted-fit-empirical}
 \sup_{\varphi\in\mathcal H_{0,J_{\mathrm R}}}
 \|(\mathbb P_n-\mathbb P)[\widetilde b^K(W)\rho(Z,\varphi)]\|
 \le C(n^{-3/7}+\sqrt{J/n})
\end{equation}
simultaneously for all $(J,K)\in\mathcal I_n^+$.

To bound $\|m_{\mathbb P}(\cdot;\widehat h^{\mathrm R}_{J,K})\|_{L^2(W)}$ in \eqref{eq:restricted-fit-population-diagonal}, we first bound $\|\widehat\Lambda_{J,K}\bar\mu_K(\widehat h^{\mathrm R}_{J,K})\|$. Work on the intersection of the event in \eqref{eq:restricted-fit-empirical} and the event in Lemma~\ref{lem:augmented_matrix_res_projector}(iii). Equation~\eqref{eq:aligned_feasible_coefficient_bound} gives $\|\widehat\Lambda_{J,K}\|\le1+d_J$. Applying $\|(\mathbb P_n-\mathbb P)[\widetilde b^K\rho(Z,\varphi)]\|\le C(n^{-3/7}+\sqrt{J/n})$ from \eqref{eq:restricted-fit-empirical} at $\varphi=\widehat h^{\mathrm R}_{J,K}$ and at $\varphi=h_n$, and using minimization in \eqref{eq:restricted_jk_estimator}, gives
\begin{align*}
 \|\widehat\Lambda_{J,K}\bar\mu_K(\widehat h^{\mathrm R}_{J,K})\|
 &\le\|\widehat\Lambda_{J,K}\widehat{\bar\mu}_K(\widehat h^{\mathrm R}_{J,K})\|+C(n^{-3/7}+\sqrt{J/n})\\
 &\le\|\widehat\Lambda_{J,K}\widehat{\bar\mu}_K(h_n)\|+C(n^{-3/7}+\sqrt{J/n})\\
 &\le\|\widehat\Lambda_{J,K}\bar\mu_K(h_n)\|+C(n^{-3/7}+\sqrt{J/n})
 \le C(n^{-3/7}+\sqrt{J/n}),
\end{align*}
where the final inequality uses \eqref{eq:restricted-fit-comparator-moment}. Since the components of $A_{J,K}\widetilde b^K$ are orthonormal, $\|\Pi_{\mathcal A_{J,K}}m_{\mathbb P}(\cdot;\varphi)\|_{L^2(W)}=\|A_{J,K}\bar\mu_K(\varphi)\|$. Also, $\|A_{J,K}-Q_{J,J}'\widehat\Lambda_{J,K}\|\le d_J$ by \eqref{eq:aligned_feasible_coefficient_bound}, and $Q_{J,J}'$ preserves Euclidean norms. Thus, applying Lemma~\ref{lem:w_sieve_bridge_smooth_moments} at $\varphi=\widehat h^{\mathrm R}_{J,K}$ and using Bessel's inequality, we have
\begin{align*}
 c_W\|m_{\mathbb P}(\cdot;\widehat h^{\mathrm R}_{J,K})\|_{L^2(W)}
 &\le\|A_{J,K}\bar\mu_K(\widehat h^{\mathrm R}_{J,K})\|+CJ^{-p_w/d_w}\\
 &\le\|\widehat\Lambda_{J,K}\bar\mu_K(\widehat h^{\mathrm R}_{J,K})\|
       +d_J\|\bar\mu_K(\widehat h^{\mathrm R}_{J,K})\|+CJ^{-p_w/d_w}\\
 &\le C(n^{-3/7}+\sqrt{J/n}+J^{-p_w/d_w})
       +d_J\|m_{\mathbb P}(\cdot;\widehat h^{\mathrm R}_{J,K})\|_{L^2(W)}.
\end{align*}
Since $\max_{(J,K)\in\mathcal I_n^+}d_J=o(1)$ by \eqref{eq:pre_crossing_upper_dimension_bound}, $c_W-d_J\ge c_W/2$ uniformly for all sufficiently large $n$. Moving $d_J\|m_{\mathbb P}(\cdot;\widehat h^{\mathrm R}_{J,K})\|_{L^2(W)}$ to the left gives $\|m_{\mathbb P}(\cdot;\widehat h^{\mathrm R}_{J,K})\|_{L^2(W)}\lesssim n^{-3/7}+\sqrt{J/n}+J^{-p_w/d_w}$ for all $(J,K)\in\mathcal I_n^+$. Substitution into \eqref{eq:restricted-fit-population-diagonal}, together with $\|m_{\mathbb P}(\cdot;h_n)\|_{L^2(W)}\lesssim n^{-1/2}$ from \eqref{eq:restricted-fit-comparator-moment}, gives
\begin{equation}\label{eq:restricted-fit-population-diagonal-bound}
 \frac1{\sqrt J}\left|\mathbb P\!\left[\{m_{\mathbb P}(W;h_n)-m_{\mathbb P}(W;\widehat h^{\mathrm R}_{J,K})\}\|A_{J,K}\widetilde b^K(W)\|^2\right]\right|
 \le C\sqrt J(n^{-3/7}+\sqrt{J/n}+J^{-p_w/d_w}).
\end{equation}

We next bound
\(
 (\mathbb P_n-\mathbb P)[J^{-1}\|A_{J,K}\widetilde b^K(W)\|^2
 \{\rho(Z,h_n)-\rho(Z,\varphi)\}]
\)
in \eqref{eq:restricted-fit-diagonal-centering}.
Orthonormality gives $\mathbb E[J^{-1}\|A_{J,K}\widetilde b^K(W)\|^2]=1$, and $0\le J^{-1}\|A_{J,K}\widetilde b^K(W)\|^2\le J^{-1}\zeta_b(K)^2\lesssim1$. Hence $1\le\big\|J^{-1}\|A_{J,K}\widetilde b^K(W)\|^2\big\|_{L^2(W)}\le C$. For each $(J,K)\in\mathcal I_n^+$, take the one-dimensional weight
\[
 q^1(W)=\frac{J^{-1}\|A_{J,K}\widetilde b^K(W)\|^2}
 {\big\|J^{-1}\|A_{J,K}\widetilde b^K(W)\|^2\big\|_{L^2(W)}}.
\]
Then $\mathbb E[q^1(W)^2]=1$ and $\sup_w|q^1(w)|\le C$. Apply Lemma~\ref{lem:weighted-threshold-dyadic}(ii) with $L=1$ and $t=J$. Since $p_{\mathrm R}/d_{\mathrm R}\ge3/4$, $n^{-1/2}\log(en)\lesssim n^{-3/7}$, and $(1+J)/n\lesssim\sqrt{J/n}$ for $J\le J_n^+\lesssim\sqrt n$, multiplying by $\big\|J^{-1}\|A_{J,K}\widetilde b^K(W)\|^2\big\|_{L^2(W)}\le C$ gives, with probability at least $1-ce^{-J}$,
\[
 \sup_{\varphi\in\mathcal H_{0,J_{\mathrm R}}}
 \left|(\mathbb P_n-\mathbb P)[J^{-1}\|A_{J,K}\widetilde b^K(W)\|^2\rho(Z,\varphi)]\right|
 \le C(n^{-3/7}+\sqrt{J/n}).
\]
Since $h_n\in\mathcal H_{0,J_{\mathrm R}}$, the triangle inequality and a union bound over $(J,K)\in\mathcal I_n^+$ give, with probability at least $1-C\sum_{(J,K)\in\mathcal I_n^+}e^{-J}=1-o(1)$,
\begin{align}
 &\sup_{\varphi\in\mathcal H_{0,J_{\mathrm R}}}\frac1{\sqrt J}
 \left|(\mathbb P_n-\mathbb P)\!\left[\{\rho(Z,h_n)-\rho(Z,\varphi)\}\|A_{J,K}\widetilde b^K(W)\|^2\right]\right|\notag \\
 &\quad\le2\sqrt J\sup_{\varphi\in\mathcal H_{0,J_{\mathrm R}}}
 \left|(\mathbb P_n-\mathbb P)[J^{-1}\|A_{J,K}\widetilde b^K(W)\|^2\rho(Z,\varphi)]\right|\le C\sqrt J(n^{-3/7}+\sqrt{J/n})
\label{eq:restricted-fit-empirical-diagonal-bound}
\end{align}
simultaneously for all $(J,K)\in\mathcal I_n^+$.

Evaluating \eqref{eq:restricted-fit-diagonal-centering} at $\varphi=\widehat h^{\mathrm R}_{J,K}$ and combining \eqref{eq:restricted-fit-diagonal-split} with the bounds \eqref{eq:restricted-fit-population-diagonal-bound} and \eqref{eq:restricted-fit-empirical-diagonal-bound}, we obtain
\begin{align}
 &\frac{\left|\mathbb P_n[\{\rho(Z,h_n)^2-\rho(Z,\widehat h^{\mathrm R}_{J,K})^2\}\|\widehat\Lambda_{J,K}\widetilde b^K\|^2]\right|}
 {\tau(1-\tau)\sqrt J}\notag \\
 &\quad\le\frac C{\sqrt J}\left|\mathbb P[\{m_{\mathbb P}(W;h_n)-m_{\mathbb P}(W;\widehat h^{\mathrm R}_{J,K})\}\|A_{J,K}\widetilde b^K(W)\|^2]\right|\notag \\
 &\qquad+\frac C{\sqrt J}\left|(\mathbb P_n-\mathbb P)[\{\rho(Z,h_n)-\rho(Z,\widehat h^{\mathrm R}_{J,K})\}\|A_{J,K}\widetilde b^K\|^2]\right|+C\sqrt J\,d_J\notag \\
 &\quad\le C\sqrt J\big(n^{-3/7}+\sqrt{J/n}+J^{-p_w/d_w}+d_J\big)=o_{\mathbb P}(\varepsilon_n)
\label{eq:restricted-fit-diagonal-bound}
\end{align}
with the inequalities holding simultaneously for all $(J,K)\in\mathcal I_n^+$ with probability tending to one. To see the uniform $o_{\mathbb P}(\varepsilon_n)$ rate in \eqref{eq:restricted-fit-diagonal-bound}, note that $\sqrt J\,n^{-3/7}\lesssim n^{-5/28}$ since $J_n^+\lesssim\sqrt n$, and $J/\sqrt n\lesssim\sqrt J\,d_J\lesssim(\log\log n)^{-1}$ by $a\ge0$ and \eqref{eq:pre_crossing_upper_dimension_bound}. Also, $J^{1/2-p_w/d_w}\le\underline J_n^{1/2-p_w/d_w}=o(\varepsilon_n)$ since $p_w/d_w>1/2$ and $\underline J_n\asymp\sqrt{\log n}$.
Taking positive parts and then the maximum in \eqref{eq:restricted-fit-comparison}, and applying \eqref{eq:restricted-fit-feasible-comparator} and \eqref{eq:restricted-fit-diagonal-bound}, proves $\max_{(J,K)\in\mathcal I_n^+}[\widehat W_n(J,K)-W_n^*(J,K)]_+=o_{\mathbb P}(\varepsilon_n)$ uniformly over $\mathbb P\in\mathcal P_0$ and $h\in\mathcal I(\mathbb P)\cap\mathcal H_0$.
\end{proof}

\begin{proof}[Proof of Lemma~\ref{lem:augmented_marginal_dejong}]
Fix $\mathbb P\in\mathcal P_0$, $h\in\mathcal I(\mathbb P)\cap\mathcal H_0$, and $(J,K)\in\mathcal I_n^+$.
All constants in the proof are uniform over these choices.
Put $x_{i}:=\{\tau(1-\tau)\}^{-1/2}A_{J,K}\widetilde{b}^{K}(W_{i})\rho(Z_{i},h)$.
Under the null, $\mathbb E[\rho(Z,h)\mid W]=0$ and $\mathbb E[\rho(Z,h)^{2}\mid W]=\tau(1-\tau)$.
Since $\mathbb{E}[\widetilde{b}^{K}(W)\widetilde{b}^{K}(W)']=I_{K}$
and $A_{J,K}A_{J,K}'=I_{J}$, iterated expectations give $\mathbb E x_{i}=0$
and $\mathbb E[x_{i}x_{i}']=I_{J}$. Since $|\rho(Z_{i},h)|\le1$,
$\|A_{J,K}\|=1$, and $\|\widetilde{b}^{K}(W_{i})\|\le\zeta_{b}(K)\lesssim K^{1/2}$,
Assumption~\ref{ass:sieve_approximation}(i) gives $\|x_{i}\|\le CK^{1/2}$.
Moreover, $\mathbb E[x_{i}x_{i}']=I_{J}$ gives $\mathbb E\|x_{i}\|^{2}=\mathrm{tr}\{\mathbb E[x_{i}x_{i}']\}=J$.
Therefore, $\mathbb E\|x_{i}\|^{4}\le CK\mathbb E\|x_{i}\|^{2}\le CKJ$,
uniformly over $\mathbb P\in\mathcal P_0$ and $h\in\mathcal I(\mathbb P)\cap\mathcal H_0$. The oracle statistic has the
representation $W^{\circ}(J,K;h)=(n\sqrt{J})^{-1}\sum_{i\ne k}x_{i}'x_{k}$.
For $i\ne k$, conditioning on $x_i$ gives $\mathbb E[(x_i'x_k)^2\mid x_i]=\|x_i\|^2$, so $\mathbb E(x_i'x_k)^2=J$. If $\ell\ne m$ and $\{i,k\}\ne\{\ell,m\}$, at least one index appears only once. Conditioning on all observations except the one with this index gives $\mathbb E[(x_i'x_k)(x_\ell'x_m)]=0$. Thus, for each of the $n(n-1)$ ordered pairs $(i,k)$, only $(\ell,m)=(i,k)$ and $(\ell,m)=(k,i)$ contribute to the variance. Hence $\sigma_n^2:=\mathrm{Var}_{\mathbb P}\{W^\circ(J,K;h)\}=2n(n-1)J/(n^2J)=2(n-1)/n$.
Let $\Phi$ be the standard normal distribution function. To compare $W^\circ(J,K;h)$ with the standardized chi-square variable, we use
\begin{align}
 &\sup_t\left|\mathbb P\{W^\circ(J,K;h)\le t\}
 -\mathbb P\{(\chi_J^2-J)/\sqrt J\le t\}\right|\notag \\
 &\quad\le\sup_t\left|\mathbb P\{W^\circ(J,K;h)\le t\}-\Phi(t/\sigma_n)\right|
 +\sup_t|\Phi(t/\sigma_n)-\Phi(t/\sqrt2)|\notag \\
 &\qquad+\sup_t\left|\Phi(t/\sqrt2)-\mathbb P\{(\chi_J^2-J)/\sqrt J\le t\}\right|.
\label{eq:de-jong-three-distances}
\end{align}
We first bound $\sup_t|\mathbb P\{W^\circ(J,K;h)\le t\}-\Phi(t/\sigma_n)|$.

For $i\ne k$, independence and $\mathbb E x_{i}=0$ give $\mathbb E[x_{i}'x_{k}\mid Z_{i}]=x_{i}'\mathbb E x_{k}=0$
and $\mathbb E[x_{i}'x_{k}\mid Z_{k}]=(\mathbb E x_{i})'x_{k}=0$.
Thus $W^{\circ}(J,K;h)/\sigma_{n}$ is a symmetric, completely degenerate
$U$-statistic of order two. The bound $\|x_{i}\|\le CK^{1/2}$ implies
that it belongs to $L^{4}(\mathbb P)$, and its variance is one
by the definition of $\sigma_{n}$. To apply \citet[Corollary~2.2]{dobler2024BerryEsseenDeJong},
we first bound the fourth-moment discrepancy $\left|\mathbb E\left[\left\{ W^{\circ}(J,K;h)/\sigma_{n}\right\} ^{4}\right]-3\right|$.
The identity $\mathbb E[x_{i}x_{i}']=I_{J}$ and $\|x_{i}\|\le CK^{1/2}$
imply, for every deterministic vector $u$, that $\mathbb E(u'x_{i})^{4}\le CK\|u\|^{4}$.
For independent copies $x_1,x_2,x_3,x_4$, conditioning on $x_1$ gives
$\mathbb E(x_1'x_2)^4\le CK\mathbb E\|x_1\|^4\le CK^2J$ and
$\mathbb E\{(x_1'x_2)^2(x_1'x_3)^2\}=\mathbb E\|x_1\|^4\le CKJ$.
Moreover, conditioning on $(x_1,x_3)$ and using $\mathbb E[x_ix_i']=I_J$, we obtain
$\mathbb E\{(x_1'x_2)(x_2'x_3)(x_3'x_4)(x_4'x_1)\}=\mathbb E(x_1'x_3)^2=J$.

To compare $\mathbb E[W^\circ(J,K;h)^4]$ with $3\sigma_n^4$, we represent
each factor $x_i'x_k$ in the fourth-moment expansion by an edge joining $i$ and $k$.
Each term carries the factor $(n\sqrt J)^{-4}=n^{-4}J^{-2}$. If an index occurs only
once, conditioning on the remaining observations gives zero because
$\mathbb E x_i=0$. Thus every nonzero contribution involves at most four
distinct indices.

There are two patterns with four distinct indices. First, two disjoint
edges may each occur twice (e.g., $\mathbb E[(x_{1}'x_{2})^{2}(x_{3}'x_{4})^{2}]=J^{2}$).
There are $\binom{n}{4}$ choices of the four indices, three ways
to split them into two disjoint edges, six ways to place the two copies
of each edge among the four factors, and $2^{4}$ orientations in
the ordered sum. Hence this pattern contributes exactly $288\binom{n}{4}/n^{4}=12(n-1)(n-2)(n-3)/n^{3}$.
Since $3\sigma^{4}_{n}=12(n-1)^{2}/n^{2}$, we have
$|288\binom{n}{4}/n^{4}-3\sigma_n^4|=12(n-1)(4n-6)/n^{3}\le Cn^{-1}$.
Second, the four edges may form a cycle (e.g., $\mathbb E[(x_{1}'x_{2})(x_{2}'x_{3})(x_{3}'x_{4})(x_{4}'x_{1})]=J$).
For each choice of four indices, there are three undirected cycles,
$4!$ orders of their edges among the four factors, and $2^{4}$ orientations.
The cycles contribute $1152\binom{n}{4}/(n^{4}J)=48(n-1)(n-2)(n-3)/(n^{3}J)\le C/J$.

With three distinct indices, there are two surviving patterns. First,
two doubled edges may share one index (e.g., $\mathbb E[(x_{1}'x_{2})^{2}(x_{1}'x_{3})^{2}]\le CKJ$).
Second, a triangle may have one doubled edge (e.g., $\mathbb E[(x_{1}'x_{2})^{2}(x_{1}'x_{3})(x_{2}'x_{3})]$).
Conditioning on $x_{1},x_{2}$ reduces its expectation to $\mathbb E(x_{1}'x_{2})^{3}$.
By Cauchy--Schwarz, $\mathbb E(x_1'x_2)^2=J$, and $\mathbb E(x_1'x_2)^4\le CK^2J$,
\[
 |\mathbb E(x_{1}'x_{2})^{3}|
 \le\{\mathbb E(x_1'x_2)^2\,\mathbb E(x_1'x_2)^4\}^{1/2}\le CKJ.
\]
There are $O(n^3)$ assignments of each type, so the terms with three
distinct indices contribute $O\{K/(Jn)\}$. With two distinct indices,
the same edge occurs four times. There are $O(n^2)$ such assignments,
and $\mathbb E(x_1'x_2)^4\le CK^2J$ gives a total contribution of $O\{K^2/(Jn^2)\}$.

Summing the contributions, subtracting $3\sigma_n^4$, and dividing by
$\sigma_n^4=4(n-1)^2/n^2$, we obtain
\begin{equation}
\left|\mathbb E\left[\left\{ \frac{W^{\circ}(J,K;h)}{\sigma_{n}}\right\} ^{4}\right]-3\right|\le C\left\{ J^{-1}+n^{-1}+\frac{K}{Jn}+\frac{K^{2}}{Jn^{2}}\right\}.\label{eq:de_jong_fourth_moment_bound}
\end{equation}
Applying \citet[Corollary~2.2]{dobler2024BerryEsseenDeJong} with
$p=2$ and using \eqref{eq:de_jong_fourth_moment_bound} gives, uniformly
over $\mathbb P\in\mathcal P_0$ and $h\in\mathcal I(\mathbb P)\cap\mathcal H_0$,
\begin{align*} & \sup_{t}\left|\mathbb P\{W^{\circ}(J,K;h)\le t\}-\Phi(t/\sigma_{n})\right|\le12\left|\mathbb E\left[\left\{ \frac{W^{\circ}(J,K;h)}{\sigma_{n}}\right\} ^{4}\right]-3\right|^{1/2}+\frac{38}{\sqrt{n}}\\
 & \quad\le C\left[J^{-1/2}+n^{-1/2}+\frac{K^{1/2}}{\sqrt{Jn}}+\frac{K}{\sqrt{J}\,n}\right].
\end{align*}

We next bound $\sup_t|\Phi(t/\sigma_n)-\Phi(t/\sqrt2)|$. Since $\sigma_n^2=2(n-1)/n$, the mean value theorem and $\sup_u|u\Phi'(u)|<\infty$ give
\(
 \sup_t|\Phi(t/\sigma_n)-\Phi(t/\sqrt2)|\le Cn^{-1}
\).

Finally, we bound $\sup_t|\mathbb P\{(\chi_J^2-J)/\sqrt J\le t\}-\Phi(t/\sqrt2)|$. The classical Berry--Esseen bound for a centered chi-square sum gives
\[
\sup_{t}\left|\mathbb{P}\left\{ \frac{\chi^{2}_{J}-J}{\sqrt{J}}\le t\right\} -\Phi(t/\sqrt{2})\right|\le CJ^{-1/2}.
\]
Substitution into \eqref{eq:de-jong-three-distances} gives
\begin{align*} & \sup_{t}\left|\mathbb P\{W^{\circ}(J,K;h)\le t\}-\mathbb{P}\left\{ \frac{\chi^{2}_{J}-J}{\sqrt{J}}\le t\right\} \right|\\
 & \quad\le C\left[J^{-1/2}+n^{-1/2}+\frac{K^{1/2}}{\sqrt{Jn}}+\frac{K}{\sqrt{J}\,n}\right].
\end{align*}
Using $J_\ell=\underline J_n2^\ell$, we obtain
\[
 \sum_{(J,K)\in\mathcal I_n^+}\left[J^{-1/2}+n^{-1/2}+\frac{K^{1/2}}{\sqrt{Jn}}+\frac{K}{\sqrt J\,n}\right]
 \lesssim\sum_{(J,K)\in\mathcal I_n^+}J^{-1/2}
 =\underline J_n^{-1/2}\sum_{\ell=0}^{j_n^+}2^{-\ell/2}=o(1),
\]
where the inequality uses $K\asymp J$ and $\sqrt J/n\le n^{-1/2}\le J^{-1/2}$ since $J\le J_n^+<n$ eventually by Lemma~\ref{lem:deterministic_res_crossing_endpoint}. The last equality follows from $\underline J_n\asymp\sqrt{\log n}$ and $\sum_{\ell=0}^{j_n^+}2^{-\ell/2}\le(1-2^{-1/2})^{-1}$. Since the bounds hold uniformly over $\mathbb P\in\mathcal P_0$ and $h\in\mathcal I(\mathbb P)\cap\mathcal H_0$, the conclusion follows.
\end{proof}

\subsection{Proof of the power conclusion in Theorem~\ref{thm:conditional_moment_power}}
\label{app:conditional_moment_power_proof}

Suppose Assumptions~\ref{ass:sampling_density}, \ref{ass:augmented_geometry_res}, and~\ref{ass:sieve_approximation} hold. Fix $M>0$ and $\mathbb P\in\mathcal P_1(M\delta_n/c_W)$. For each deterministic pair $(J,K)$, let $\mu^\circ_{J,K}(\varphi)=A_{J,K}\mathbb E[\widetilde b^K(W)\rho(Z,\varphi)]$. The constants in the bounds for $\inf_{\varphi\in\mathcal H_{0,J_{\mathrm R}}}\|\mu^\circ_{J,K}(\varphi)\|$ and $n\delta_n^2/\sqrt J$ in Lemma~\ref{lem:power-selected-pair} are independent of $M$. We show that $\widehat W_n(J,K)>\widehat\eta_J(\alpha)$ for at least one $(J,K)\in\widehat{\mathcal I}_n$ with probability tending to one. Section~\ref{app:selected_dimension} proves the next two lemmas, using two bounds proved in Section~\ref{subsec:audit-canonical}.

\begin{lemma}\label{lem:power-selected-pair}
Using $J_\ell=\underline J_n2^\ell$ from Section~\ref{app:common_auxiliary}, set $J=\inf\{J_\ell:0\le\ell\le\bar j_n,\ J_\ell\ge\delta_n^{-d_w/p_w}\}$ and $K=K(J)$. Then the following conclusions hold uniformly over $\mathbb P\in\mathcal P_1(M\delta_n/c_W)$.

(i) For all sufficiently large $n$, $(J,K)\in\mathcal I_n^-$ and $\inf_{\varphi\in\mathcal H_{0,J_{\mathrm R}}}\|\mu^\circ_{J,K}(\varphi)\|\ge(M-C)\delta_n$.

(ii) With probability tending to one, $(J,K)\in\widehat{\mathcal I}_n$ and $\widehat\eta_J(\alpha)\le C_{\rm cv}\sqrt{\log\log n}$.

(iii) $n\delta_n^2/\sqrt J\asymp n\delta_n^{2+d_w/(2p_w)}\gtrsim\sqrt{\log\log n}$.

(iv) For every fixed $c>0$, $J^{a/d_x+1}(\log n)^c/\sqrt n=o(1)$ and $J^2(\log n)^c/n=o(1)$.
\end{lemma}

\begin{lemma}\label{lem:power-feasible-lower}
Let $(J,K)$ be as in Lemma~\ref{lem:power-selected-pair}. For every sufficiently large fixed $M$, $\widehat W_n(J,K;\varphi)\ge c\,n\|\mu^\circ_{J,K}(\varphi)\|^2/\sqrt J$ holds simultaneously for all $\varphi\in\mathcal H_{0,J_{\mathrm R}}$ with probability tending to one uniformly over $\mathbb P\in\mathcal P_1(M\delta_n/c_W)$, where $c>0$ is independent of $M$.
\end{lemma}

\begin{proof}[Proof of Theorem~\ref{thm:conditional_moment_power}(ii)]
Take $(J,K)$ as defined in Lemma~\ref{lem:power-selected-pair}.
By Lemma~\ref{lem:power-selected-pair}(iii), we can fix $M>C$ sufficiently large that Lemma~\ref{lem:power-feasible-lower} applies and $c(M-C)^2 n\delta_n^2/\sqrt J>C_{\rm cv}\sqrt{\log\log n}$ for all sufficiently large $n$.
Since the bound in Lemma~\ref{lem:power-feasible-lower} holds simultaneously for all $\varphi\in\mathcal H_{0,J_{\mathrm R}}$, we can take $\varphi=\widehat h^{\mathrm R}_{J,K}\in\mathcal H_{0,J_{\mathrm R}}$. Thus, by Lemma~\ref{lem:power-selected-pair}(i), we have $\widehat W_n(J,K)\ge c\,n\|\mu^\circ_{J,K}(\widehat h^{\mathrm R}_{J,K})\|^2/\sqrt J\ge c(M-C)^2 n\delta_n^2/\sqrt J$ with probability tending to one.
Lemma~\ref{lem:power-selected-pair}(ii) then gives $(J,K)\in\widehat{\mathcal I}_n$ and $\widehat W_n(J,K)>\widehat\eta_J(\alpha)$ with probability tending to one uniformly over $\mathbb P\in\mathcal P_1(M\delta_n/c_W)$. By \eqref{eq:phi_bonferroni_shell}, the test rejects on this event.
\end{proof}

\subsubsection{Proofs of Lemmas~\ref{lem:power-selected-pair} and~\ref{lem:power-feasible-lower}}\label{app:selected_dimension}

\begin{proof}[Proof of Lemma~\ref{lem:power-selected-pair}]
The dimension $\delta_n^{-d_w/p_w}$ grows polynomially and hence exceeds $\underline J_n$ eventually. The first term of \eqref{eq:intro_adaptive_rate} gives
$\delta_n^{-d_w/p_w}\le\left(\frac n{\sqrt{\log\log n}}\right)^{2d_w/(4p_w+d_w)}=o(n)$.
Since $J_{\bar j_n}\asymp n$ and $\delta_n^{-d_w/p_w}=o(n)$, the set $\{J_\ell:0\le\ell\le\bar j_n,\ J_\ell\ge\delta_n^{-d_w/p_w}\}$ is nonempty for all sufficiently large $n$. By the definition of $J$ and $J_{\ell+1}=2J_\ell$, we have $\delta_n^{-d_w/p_w}\le J<2\delta_n^{-d_w/p_w}$. Since $p_w/d_w>3/4+a/d_x$, we have $2d_w/(4p_w+d_w)<1/(2+2a/d_x)$. The proof of Lemma~\ref{lem:deterministic_res_crossing_endpoint} gives $J_n^+=n^{1/(2+2a/d_x)+o(1)}$. Thus, $J=o(J_n^+)$. By Lemma~\ref{lem:deterministic_res_buffer}, $j_n^-=j_n^+-b_{\mathrm{RES}}$ eventually, where $b_{\mathrm{RES}}$ is fixed. Hence $J<J_n^-=2^{-b_{\mathrm{RES}}}J_n^+$ for all sufficiently large $n$, so $(J,K)\in\mathcal I_n^-$. Lemma~\ref{lem:augmented_matrix_res_projector}(ii) gives $j_n^-\le\widehat j\le j_n^+$ with probability tending to one. On $\{j_n^-\le\widehat j\le j_n^+\}$, we have $(J,K)\in\mathcal I_n^-\subseteq\widehat{\mathcal I}_n$. By \eqref{eq:adaptive_res_index_set}, the indices in $\widehat{\mathcal I}_n$ are $0,\ldots,\widehat j-1$ on the same event. Hence $|\widehat{\mathcal I}_n|=\widehat j\le j_n^+$ and $q(\alpha/\widehat j,J)\le q(\alpha/j_n^+,J)$. Thus, by \eqref{eq:adaptive_bonferroni_critical_value} and Lemma~\ref{lem:bonferroni_chisquare_quantile_bound}, we have $\widehat\eta_J(\alpha)\le C_{\rm cv}\sqrt{\log\log n}$.
The bound $J<2\delta_n^{-d_w/p_w}$ and $2d_w/(4p_w+d_w)<1/(2+2a/d_x)$ imply $J^{a/d_x+1}(\log n)^c/\sqrt n=o(1)$ and $J^2(\log n)^c/n=o(1)$ for every fixed $c>0$, since $a\ge0$ and every fixed power of $\log n$ is smaller than any positive power of $n$ eventually.

For every $\varphi\in\mathcal H_0$, we have
\begin{equation}\label{eq:upper-signal-bridge}
 c_W\|\mathbb E[\widetilde b^K\rho(Z,\varphi)]\|
 \le c_W\|m_{\mathbb P}(\cdot;\varphi)\|_{L^2(W)}
 \le\|\mu^\circ_{J,K}(\varphi)\|+CJ^{-p_w/d_w},
\end{equation}
where the first inequality follows from Bessel's inequality and the second from Lemma~\ref{lem:w_sieve_bridge_smooth_moments}, since orthonormality of the components of $A_{J,K}\widetilde b^K$ gives $\|\mu^\circ_{J,K}(\varphi)\|=\|\Pi_{\mathcal A_{J,K}}m_{\mathbb P}(\cdot;\varphi)\|_{L^2(W)}$.
For $\mathbb P\in\mathcal P_1(M\delta_n/c_W)$, $\|m_{\mathbb P}(\cdot;\varphi)\|_{L^2(W)}\ge M\delta_n/c_W$ for every $\varphi\in\mathcal H_{0,J_{\mathrm R}}$. Since $J^{-p_w/d_w}\le\delta_n$, \eqref{eq:upper-signal-bridge} gives $\inf_{\varphi\in\mathcal H_{0,J_{\mathrm R}}}\|\mu^\circ_{J,K}(\varphi)\|\ge(M-C)\delta_n$. Finally, $J\asymp\delta_n^{-d_w/p_w}$ gives $n\delta_n^2/\sqrt J\asymp n\delta_n^{2+d_w/(2p_w)}\gtrsim\sqrt{\log\log n}$, where the inequality follows by raising $\delta_n\ge(\sqrt{\log\log n}/n)^{2p_w/(4p_w+d_w)}$ in \eqref{eq:intro_adaptive_rate} to the power $2+d_w/(2p_w)$.
\end{proof}

\begin{proof}[Proof of Lemma~\ref{lem:power-feasible-lower}]
Take $(J,K)$ as defined in Lemma~\ref{lem:power-selected-pair}. Steps~1 and~2 use a common bound on the sample moment error $\|\widehat{\bar\mu}_K(\varphi)-\bar\mu_K(\varphi)\|$. Recall $\bar\mu_K(\varphi)=\mathbb E[\widetilde b^K(W)\rho(Z,\varphi)]$ and $\widehat{\bar\mu}_K(\varphi)=\mathbb P_n[\widetilde b^K(W)\rho(Z,\varphi)]$ from the proof of Lemma~\ref{lem:feasible_augmented_null_transfer}.
Apply Lemma~\ref{lem:weighted-threshold-dyadic}(ii) with $L=K$, $q^L=\widetilde b^K$, and $t=K\asymp J$. By Lemma~\ref{lem:power-selected-pair}(iv), $J^{3/2}/n=o(\sqrt{J/n})$. At $p_{\mathrm R}=d_{\mathrm R}$, the dimension $J\asymp\delta_n^{-d_w/p_w}$ grows polynomially in $n$ by \eqref{eq:intro_adaptive_rate}, so $\log(en)\sqrt{\log(2K)}=o(\sqrt J)$. Thus
\begin{equation}\label{eq:upper-vc-vector}
 \sup_{\varphi\in\mathcal H_{0,J_{\mathrm R}}}
 \|\widehat{\bar\mu}_K(\varphi)-\bar\mu_K(\varphi)\|\le C\{\sqrt{J/n}\vee n^{-p_{\mathrm R}/(p_{\mathrm R}+d_{\mathrm R})}\}
\end{equation}
with probability at least $1-Ce^{-cJ}\ge1-n^{-4}$ for all large $n$. Since $A_{J,K}A_{J,K}'=I_J$, we have $\|A_{J,K}\|=1$. Since $\mu^\circ_{J,K}(\varphi)=A_{J,K}\bar\mu_K(\varphi)$, \eqref{eq:upper-vc-vector} also bounds $\|A_{J,K}\widehat{\bar\mu}_K(\varphi)-\mu^\circ_{J,K}(\varphi)\|$ simultaneously for all $\varphi\in\mathcal H_{0,J_{\mathrm R}}$.

\paragraph{Step 1. Lower bound for $W^\circ(J,K;\varphi)$.}
For every sufficiently large fixed $M$, we show that, with probability tending to one, $W^\circ(J,K;\varphi)\ge c n\|\mu^\circ_{J,K}(\varphi)\|^2/\sqrt J$ simultaneously for all $\varphi\in\mathcal H_{0,J_{\mathrm R}}$. We prove this bound separately for the two ranges of $p_{\mathrm R}/d_{\mathrm R}$.

\smallskip\noindent\textbf{Step 1.1. The range $p_{\mathrm R}/d_{\mathrm R}\le p_w/d_w$.}
In this range $\delta_n=n^{-p_w/(2p_w+d_w)}\vee n^{-p_{\mathrm R}/(p_{\mathrm R}+d_{\mathrm R})}$ eventually. Since $\delta_n\ge n^{-p_w/(2p_w+d_w)}$, we have $n\delta_n^{2+d_w/p_w}\ge1$. Thus $J/n\asymp\delta_n^{-d_w/p_w}/n\lesssim\delta_n^2$. Hence $\sqrt{J/n}\vee n^{-p_{\mathrm R}/(p_{\mathrm R}+d_{\mathrm R})}\lesssim\delta_n$.
The bound in \eqref{eq:upper-vc-vector} implies $\|A_{J,K}\widehat{\bar\mu}_K(\varphi)\|\ge\|\mu^\circ_{J,K}(\varphi)\|-C\delta_n$. Also, $\|A_{J,K}\|=1$, $\sup_w\|\widetilde b^K(w)\|^2\lesssim K$, and $K\asymp J$ give $\sup_w\|A_{J,K}\widetilde b^K(w)\|^2\lesssim J$. When we expand $n^2\|A_{J,K}\widehat{\bar\mu}_K(\varphi)\|^2$, the sum of the terms with $i=k$ is $\sum_{i=1}^n\rho(Z_i,\varphi)^2\|A_{J,K}\widetilde b^K(W_i)\|^2\le CnJ$. Subtracting the diagonal terms and dividing by $n\tau(1-\tau)\sqrt J$ as in \eqref{eq:aug_oracle_statistic}, we obtain
\begin{equation}\label{eq:upper-finite-sieve-lower}
 W^\circ(J,K;\varphi)
 \ge \frac n{\tau(1-\tau)\sqrt J}
       (\|\mu^\circ_{J,K}(\varphi)\|-C\delta_n)^2-C\sqrt J
\end{equation}
whenever $\|\mu^\circ_{J,K}(\varphi)\|\ge C\delta_n$. Lemma~\ref{lem:power-selected-pair} gives $\delta_n/\|\mu^\circ_{J,K}(\varphi)\|\le C/(M-C)$. Together with $J/n\lesssim\delta_n^2$, this also gives $J/(n\|\mu^\circ_{J,K}(\varphi)\|^2)\le C/(M-C)^2$. Hence, for sufficiently large fixed $M$, \eqref{eq:upper-finite-sieve-lower} is bounded below by $cn\|\mu^\circ_{J,K}(\varphi)\|^2/\sqrt J$, uniformly over $\varphi\in\mathcal H_{0,J_{\mathrm R}}$.

\smallskip\noindent\textbf{Step 1.2. The range $p_{\mathrm R}/d_{\mathrm R}>p_w/d_w$.}
In Step~1.1, we used $J/n\lesssim\delta_n^2$ to control the diagonal terms in \eqref{eq:upper-finite-sieve-lower}. When $p_{\mathrm R}/d_{\mathrm R}>p_w/d_w$, however, \eqref{eq:intro_adaptive_rate} gives $\delta_n=o(n^{-p_w/(2p_w+d_w)})$. Since $J\asymp\delta_n^{-d_w/p_w}$, we have $n\delta_n^2/J\asymp n\delta_n^{2+d_w/p_w}\to0$. Thus, the bound $C\sqrt J$ on the diagonal terms in \eqref{eq:upper-finite-sieve-lower} is too large relative to $n\delta_n^2/\sqrt J$. We therefore work directly with the sum over $i\ne k$ in \eqref{eq:aug_oracle_statistic}.
For any deterministic pair $(J,K)$ and $\varphi\in\mathcal H_{0,J_{\mathrm R}}$, let $\xi_i(\varphi)=A_{J,K}\widetilde b^K(W_i)\rho(Z_i,\varphi)-\mu^\circ_{J,K}(\varphi)$. For fixed $\varphi$, $\xi_1(\varphi),\ldots,\xi_n(\varphi)$ are independent and have mean zero.
Substituting $A_{J,K}\widetilde b^K(W_i)\rho(Z_i,\varphi)=\xi_i(\varphi)+\mu^\circ_{J,K}(\varphi)$ into \eqref{eq:aug_oracle_statistic} gives
\begin{align*}
 &\rho(Z_i,\varphi)\rho(Z_k,\varphi)\widetilde b^K(W_i)'A_{J,K}'A_{J,K}\widetilde b^K(W_k)\\
 &\quad=\xi_i(\varphi)'\xi_k(\varphi)+\mu^\circ_{J,K}(\varphi)'\xi_i(\varphi)
 +\mu^\circ_{J,K}(\varphi)'\xi_k(\varphi)+\|\mu^\circ_{J,K}(\varphi)\|^2.
\end{align*}
In the sum over $i\ne k$, each $\mu^\circ_{J,K}(\varphi)'\xi_i(\varphi)$ occurs $2(n-1)$ times. Thus
\begin{multline}\label{eq:upper-hoeffding}
 W^\circ(J,K;\varphi)
 =\frac{n-1}{\tau(1-\tau)\sqrt J}
 \left\{\|\mu^\circ_{J,K}(\varphi)\|^2+
 2(\mathbb P_n-\mathbb P)[\mu^\circ_{J,K}(\varphi)'A_{J,K}\widetilde b^K(W)\rho(Z,\varphi)]\right\}\\
 +U_{J,K}(\varphi),
\end{multline}
where $U_{J,K}(\varphi)=\{n\tau(1-\tau)\sqrt J\}^{-1}\sum_{i\ne k}\xi_i(\varphi)'\xi_k(\varphi)$.

By \eqref{eq:upper-linear-control} in Lemma~\ref{lem:power-moment-fluctuation}, with probability tending to one, we have
\[
 2\left|(\mathbb P_n-\mathbb P)[\mu^\circ_{J,K}(\varphi)'A_{J,K}\widetilde b^K(W)\rho(Z,\varphi)]\right|\le\|\mu^\circ_{J,K}(\varphi)\|^2/2
\]
simultaneously over $\varphi\in\mathcal H_{0,J_{\mathrm R}}$. Thus the lower bound for the expression in braces in \eqref{eq:upper-hoeffding} is $\|\mu^\circ_{J,K}(\varphi)\|^2/2$. By Lemma~\ref{lem:power-quadratic-lower}, the negative part of $U_{J,K}(\varphi)$ is uniformly $o_{\mathbb P}(n\delta_n^2/\sqrt J)$. Since Lemma~\ref{lem:power-selected-pair} gives $n\|\mu^\circ_{J,K}(\varphi)\|^2/\sqrt J\ge(M-C)^2 n\delta_n^2/\sqrt J$, \eqref{eq:upper-hoeffding} yields $W^\circ(J,K;\varphi)\ge c n\|\mu^\circ_{J,K}(\varphi)\|^2/\sqrt J$ for all $\varphi\in\mathcal H_{0,J_{\mathrm R}}$ with probability tending to one.

\paragraph{Step 2. Bound on $|\widehat W_n(J,K;\varphi)-W^\circ(J,K;\varphi)|$.}

Recall that $D_{J,K}=\widehat\Lambda_{J,K}'\widehat\Lambda_{J,K}-A_{J,K}'A_{J,K}$ and $d_J=CJ^{a/d_x+1/2}\sqrt{\log J/n}$, where $C$ is the constant in \eqref{eq:aligned_feasible_coefficient_bound}. Since $(J,K)\in\mathcal I_n^-\subseteq\mathcal I_n^+$ by Lemma~\ref{lem:power-selected-pair}(i), Lemma~\ref{lem:augmented_matrix_res_projector}(iii) gives $\|D_{J,K}\|\le d_J$ with probability tending to one. We work on the intersection of $\{\|D_{J,K}\|\le d_J\}$ and the event in \eqref{eq:upper-vc-vector}. Since \eqref{eq:intro_adaptive_rate} gives $n^{-p_{\mathrm R}/(p_{\mathrm R}+d_{\mathrm R})}\le\delta_n$, \eqref{eq:upper-signal-bridge} and \eqref{eq:upper-vc-vector} imply
\[
 \|\widehat{\bar\mu}_K(\varphi)\|
 \le c_W^{-1}\|\mu^\circ_{J,K}(\varphi)\|+C\{J^{-p_w/d_w}+\sqrt{J/n}+\delta_n\}
 \qquad\text{for all }\varphi\in\mathcal H_{0,J_{\mathrm R}}.
\]
In \eqref{eq:null_exact_diagonal_deletion}, the diagonal contribution to $|\widehat W_n(J,K;\varphi)-W^\circ(J,K;\varphi)|$ is at most $Cd_J\sqrt J$, by \eqref{eq:aligned_feasible_coefficient_bound}, $|\rho(Z,\varphi)|\le1$, and $\sup_w\|\widetilde b^K(w)\|^2\lesssim J$. For the quadratic form in \eqref{eq:null_exact_diagonal_deletion}, we use $\|D_{J,K}\|\le d_J$ and substitute the bound on $\|\widehat{\bar\mu}_K(\varphi)\|$ to obtain
\begin{align}
 |\widehat W_n(J,K;\varphi)-W^\circ(J,K;\varphi)|
 &\le C d_J\frac n{\sqrt J}\|\widehat{\bar\mu}_K(\varphi)\|^2+C d_J\sqrt J\notag \\
 &\le C d_J\frac n{\sqrt J}
       \{\|\mu^\circ_{J,K}(\varphi)\|^2+J^{-2p_w/d_w}+\delta_n^2\}+C d_J\sqrt J,
\label{eq:upper-projection-transfer}
\end{align}
where the contribution of $J/n$ from squaring $\sqrt{J/n}$ is $Cd_J(n/\sqrt J)(J/n)=Cd_J\sqrt J$.

\paragraph{Step 3. Lower bound for the feasible statistic.}
Lemma~\ref{lem:power-selected-pair} gives $J^{-p_w/d_w}\asymp\delta_n$ and $\|\mu^\circ_{J,K}(\varphi)\|\ge(M-C)\delta_n$. Hence $J^{-2p_w/d_w}+\delta_n^2\le C\delta_n^2\le C(M-C)^{-2}\|\mu^\circ_{J,K}(\varphi)\|^2$ in \eqref{eq:upper-projection-transfer} for sufficiently large fixed $M$. By the definition of $d_J$ and Lemma~\ref{lem:power-selected-pair}(iv), $d_J\sqrt J=CJ^{a/d_x+1}\sqrt{\log J/n}=o(1)$. Since $n\delta_n^2/\sqrt J\gtrsim\sqrt{\log\log n}$ by Lemma~\ref{lem:power-selected-pair}(iii), we have $d_J=o(1)$ and $d_JJ/(n\delta_n^2)\lesssim d_J\sqrt J/\sqrt{\log\log n}=o(1)$. Thus $|\widehat W_n(J,K;\varphi)-W^\circ(J,K;\varphi)|$ in \eqref{eq:upper-projection-transfer} is $o(n\|\mu^\circ_{J,K}(\varphi)\|^2/\sqrt J)$ uniformly over $\varphi\in\mathcal H_{0,J_{\mathrm R}}$. On the intersection of the events in Steps~1 and~2, the lower bound for $W^\circ(J,K;\varphi)$ in Step~1 therefore gives
\[
 \widehat W_n(J,K;\varphi)
 \ge W^\circ(J,K;\varphi)-|\widehat W_n(J,K;\varphi)-W^\circ(J,K;\varphi)|
 \ge cn\|\mu^\circ_{J,K}(\varphi)\|^2/\sqrt J
\]
for all $\varphi\in\mathcal H_{0,J_{\mathrm R}}$ and all sufficiently large $n$, after reducing $c$ if necessary.
\end{proof}

\subsubsection{Auxiliary Lemmas~\ref{lem:power-moment-fluctuation} and~\ref{lem:power-quadratic-lower}}
\label{subsec:audit-canonical}

For $p_{\mathrm R}/d_{\mathrm R}>p_w/d_w$, the next two lemmas bound the terms in \eqref{eq:upper-hoeffding}. Lemma~\ref{lem:power-moment-fluctuation} ensures that the expression in braces of \eqref{eq:upper-hoeffding} is at least $\|\mu^\circ_{J,K}(\varphi)\|^2/2$.

\begin{lemma}\label{lem:power-moment-fluctuation}
Suppose $p_{\mathrm R}/d_{\mathrm R}>p_w/d_w$ and let $(J,K)$ be as in Lemma~\ref{lem:power-selected-pair}. For every sufficiently large fixed $M$, we have
\begin{equation}\label{eq:upper-linear-control}
 \sup_{\varphi\in\mathcal H_{0,J_{\mathrm R}}}
 \frac{|(\mathbb P_n-\mathbb P)[\mu^\circ_{J,K}(\varphi)'A_{J,K}\widetilde b^K(W)\rho(Z,\varphi)]|}
 {\|\mu^\circ_{J,K}(\varphi)\|^2}\le\frac14
\end{equation}
with probability tending to one uniformly over $\mathbb P\in\mathcal P_1(M\delta_n/c_W)$.
\end{lemma}

We also need a lower bound on $U_{J,K}(\varphi)$ that holds simultaneously for all $\varphi\in\mathcal H_{0,J_{\mathrm R}}$.

\begin{lemma}\label{lem:power-quadratic-lower}
Suppose $p_{\mathrm R}/d_{\mathrm R}>p_w/d_w$ and let $(J,K)$ be as in Lemma~\ref{lem:power-selected-pair}. For every sufficiently large fixed $M$, we have
\begin{equation}\label{eq:upper-canonical}
 \sup_{\varphi\in\mathcal H_{0,J_{\mathrm R}}}\max\{-U_{J,K}(\varphi),0\}
 =o_{\mathbb P}\!\left(\frac{n \delta_n^2}{\sqrt J}\right)
\end{equation}
uniformly over $\mathbb P\in\mathcal P_1(M\delta_n/c_W)$.
\end{lemma}

To prove Lemmas~\ref{lem:power-moment-fluctuation} and~\ref{lem:power-quadratic-lower}, we first introduce a sequence of nested partitions of $\mathcal H_{0,J_{\mathrm R}}$ and their associated brackets.

\paragraph{Nested brackets and their nodes.}
A partition $\mathfrak T_k$ of $\mathcal H_{0,J_{\mathrm R}}$ is a collection of pairwise disjoint, nonempty subsets whose union is $\mathcal H_{0,J_{\mathrm R}}$. Each member $\mathfrak t\in\mathfrak T_k$ is called a node at level $k$.
Write $\mathfrak t_k(\varphi)$ for the unique node containing $\varphi$. The partitions are nested in the sense that each node in $\mathfrak T_{k+1}$ is contained in a unique node in $\mathfrak T_k$, called its parent.
The bracket associated with $\mathfrak t_k(\varphi)$ is $[\ell_k(\varphi),u_k(\varphi)]$, whose endpoints are the same for all functions in that node. For any functions $\ell\le u$, $[\ell,u]$ denotes the set of functions $f$ satisfying $\ell(x)\le f(x)\le u(x)$ for every $x$.

\begin{lemma}[Nested brackets]\label{lem:power-nested-brackets}
Under Assumption~\ref{ass:sieve_approximation}(ii), there exists a sequence of nested partitions $\mathfrak T_k$, $k\ge0$, of $\mathcal H_{0,J_{\mathrm R}}$.
At level $k$, each node $\mathfrak t_k(\varphi)$ is contained in a pointwise bracket $[\ell_k(\varphi),u_k(\varphi)]$ of sup-norm width at most $\eta_k=2^{-k}$, meaning that $\|u_k(\varphi)-\ell_k(\varphi)\|_\infty\le\eta_k$.
The partitions satisfy $\log|\mathfrak T_k|\le C\eta_k^{-d_{\mathrm R}/p_{\mathrm R}}$, and their bracket endpoints satisfy $\ell_k(\varphi)\le\ell_{k+1}(\varphi)\le\varphi\le u_{k+1}(\varphi)\le u_k(\varphi)$.
Adding $\ell_k(\varphi)$ and $u_k(\varphi)$ for all $k\ge0$ and $\varphi\in\mathcal H_{0,J_{\mathrm R}}$ to $\mathcal H_{0,J_{\mathrm R}}$ preserves the sup-norm log bracketing bound $C\epsilon^{-d_{\mathrm R}/p_{\mathrm R}}$ for $0<\epsilon\le1$.
\end{lemma}

\begin{proof}
We first construct the nested partitions and their brackets, then bound the bracketing number after adding all bracket endpoints. At each level $k\ge0$, Assumption~\ref{ass:sieve_approximation}(ii) provides a finite pointwise bracketing cover of $\mathcal H_0$ with log cardinality at most $C\eta_k^{-d_{\mathrm R}/p_{\mathrm R}}$. Every bracket $[\ell,u]$ in the cover satisfies $\|u-\ell\|_\infty\le\eta_k$. The brackets may overlap, so we fix an ordering of each cover and assign every $\varphi\in\mathcal H_{0,J_{\mathrm R}}$ to the first bracket in that ordering that contains it. Since $\mathcal H_{0,J_{\mathrm R}}\subseteq\mathcal H_0$, every $\varphi\in\mathcal H_{0,J_{\mathrm R}}$ belongs to at least one bracket, and the ordering makes the assignment unique.
To obtain nested partitions, at level $k$ we put two functions in the same node exactly when their assigned brackets agree at every level $0,\ldots,k$. Every function has a unique sequence of assignments, so the resulting nonempty nodes are pairwise disjoint and have union $\mathcal H_{0,J_{\mathrm R}}$. They therefore form a finite partition $\mathfrak T_k$. Agreement of the assignments through level $k+1$ implies agreement through level $k$, so each node in $\mathfrak T_{k+1}$ is contained in a unique node in $\mathfrak T_k$.

We next construct a bracket for each node by intersecting its assigned brackets. At level $0$, let $\ell_0(\varphi)$ and $u_0(\varphi)$ be the endpoints of the bracket assigned to $\varphi$. For $k\ge1$, let $[\ell,u]$ be the bracket assigned to $\varphi$ at level $k$ and define the endpoints pointwise by $\ell_k(\varphi)=\max\{\ell_{k-1}(\varphi),\ell\}$ and $u_k(\varphi)=\min\{u_{k-1}(\varphi),u\}$. Thus $\ell_k(\varphi)$ is the pointwise maximum of the lower endpoints assigned at levels $0,\ldots,k$, and $u_k(\varphi)$ is the corresponding pointwise minimum of the upper endpoints. These endpoints are measurable, and they are the same for every function in a given node because the assignments through level $k$ are the same. Every function in the node belongs to all of its assigned brackets, so the maxima and minima give $\ell_{k-1}(\varphi)\le\ell_k(\varphi)\le\varphi\le u_k(\varphi)\le u_{k-1}(\varphi)$ for $k\ge1$. Consequently, $\mathfrak t_k(\varphi)\subseteq[\ell_k(\varphi),u_k(\varphi)]$, and the bracket of each child node is contained in the bracket of its parent. Moreover, for the bracket $[\ell,u]$ assigned at level $k$, the construction gives $0\le u_k(\varphi)-\ell_k(\varphi)\le u-\ell$ pointwise. Taking sup norms yields $\|u_k(\varphi)-\ell_k(\varphi)\|_\infty\le\|u-\ell\|_\infty\le\eta_k$.

To bound the number of nodes, note that a node at level $k$ is determined by one assigned bracket at each level $0,\ldots,k$. The cover at level $j$ contains at most $\exp(C\eta_j^{-d_{\mathrm R}/p_{\mathrm R}})$ brackets, so $|\mathfrak T_k|\le\prod_{j=0}^k\exp(C\eta_j^{-d_{\mathrm R}/p_{\mathrm R}})=\exp\!\left(C\sum_{j=0}^k\eta_j^{-d_{\mathrm R}/p_{\mathrm R}}\right)$. Since $\eta_j=2^{-j}$, taking logarithms and summing the geometric series gives $\log|\mathfrak T_k|\le C\sum_{j=0}^k2^{j d_{\mathrm R}/p_{\mathrm R}}\le C2^{k d_{\mathrm R}/p_{\mathrm R}}=C\eta_k^{-d_{\mathrm R}/p_{\mathrm R}}$.

It remains to cover $\mathcal H_{0,J_{\mathrm R}}$ together with all endpoints $\ell_j(\varphi)$ and $u_j(\varphi)$, $j\ge0$, $\varphi\in\mathcal H_{0,J_{\mathrm R}}$. Fix $0<\epsilon\le1$ and choose $k\ge0$ so that $\eta_k\le\epsilon<2\eta_k$. The $|\mathfrak T_k|$ node brackets at level $k$ cover $\mathcal H_{0,J_{\mathrm R}}$ and have sup-norm width at most $\epsilon$. For every $j\ge k$, bracket nesting gives $\ell_k(\varphi)\le\ell_j(\varphi)\le\varphi\le u_j(\varphi)\le u_k(\varphi)$. Hence both endpoints at level $j$ lie in the bracket of their unique level-$k$ ancestor, so the same level-$k$ brackets cover all endpoints at levels $j\ge k$.
At each coarser level $0\le j<k$, there are at most $2|\mathfrak T_j|$ endpoints. Cover each endpoint by its singleton bracket, which has width zero. Because $\mathfrak T_{j+1}$ refines $\mathfrak T_j$, $|\mathfrak T_j|\le|\mathfrak T_k|$ for $j<k$. The number of brackets required to cover $\mathcal H_{0,J_{\mathrm R}}$ together with all bracket endpoints is therefore at most $|\mathfrak T_k|+2\sum_{j=0}^{k-1}|\mathfrak T_j|\le(2k+1)|\mathfrak T_k|$. Using the bound on $\log|\mathfrak T_k|$, $\log(2k+1)\le C\eta_k^{-d_{\mathrm R}/p_{\mathrm R}}$, and $\eta_k>\epsilon/2$, we obtain
\begin{align*}
&\log N_{[]}\!\left(\epsilon,
\mathcal H_{0,J_{\mathrm R}}\cup
\{\ell_j(\varphi),u_j(\varphi):j\ge0,\ \varphi\in\mathcal H_{0,J_{\mathrm R}}\},
\|\cdot\|_\infty\right)\\
&\qquad\le\log(2k+1)+\log|\mathfrak T_k|
\le C\eta_k^{-d_{\mathrm R}/p_{\mathrm R}}
\le C\epsilon^{-d_{\mathrm R}/p_{\mathrm R}}.
\end{align*}
\end{proof}

\begin{proof}[Proof of Lemma~\ref{lem:power-moment-fluctuation}]
Take $(J,K)$ as defined in Lemma~\ref{lem:power-selected-pair}. We first bound the empirical process $(\mathbb P_n-\mathbb P)[v'A_{J,K}\widetilde b^K(W)\rho(Z,\varphi)]$ uniformly over $\varphi\in\mathcal H_{0,J_{\mathrm R}}$ for each deterministic $v\in\mathbb R^J$. For $R/2<\|\mu^\circ_{J,K}(\varphi)\|\le R$, we then choose representatives in the nodes of Lemma~\ref{lem:power-nested-brackets} and expand $\mu^\circ_{J,K}(\varphi)$ along those representatives. Applying \eqref{eq:upper-direction} to their moment-vector differences gives \eqref{eq:upper-linear-shell}, which we divide by $\|\mu^\circ_{J,K}(\varphi)\|^2$.

\paragraph{Step 1. A bound for each deterministic direction $v$.}
For a deterministic unit vector $v\in\mathbb R^J$, $\|A_{J,K}'v\|=1$. Apply Lemma~\ref{lem:weighted-threshold-dyadic}(i) with $L=K$, $q^L=\widetilde b^K$, and direction $A_{J,K}'v$. Since $J\ge1$, for $p_{\mathrm R}/d_{\mathrm R}<1$ we have $n^{-p_{\mathrm R}/(p_{\mathrm R}+d_{\mathrm R})}\le(\sqrt J/n)^{p_{\mathrm R}/(p_{\mathrm R}+d_{\mathrm R})}$. For $p_{\mathrm R}/d_{\mathrm R}>1$, $\sqrt{\log(2K)/n}\le C\log n/\sqrt n$. At $p_{\mathrm R}=d_{\mathrm R}$, $n^{-1/2}\log(en)\sqrt{\log(2K)}=o(J^{1/4}/\sqrt n)$, since $K\asymp J$ and $J$ grows polynomially in $n$. Rescaling by $\|v\|$ and using $K\asymp J$ and $\log n\ge1$ therefore gives, for each deterministic $v\in\mathbb R^J$ and $t\ge1$, with probability at least $1-e^{-t}$,
\begin{align}
 &\sup_{\varphi\in\mathcal H_{0,J_{\mathrm R}}}
 \bigl|(\mathbb P_n-\mathbb P)
 [v'A_{J,K}\widetilde b^K(W)\rho(Z,\varphi)]\bigr|\notag \\
 &\qquad\le C\|v\|\biggl(
 \frac{\log n}{\sqrt n}
 +\left(\frac{\sqrt J}{n}\right)^{p_{\mathrm R}/(p_{\mathrm R}+d_{\mathrm R})}
 +\sqrt{\frac tn}
 +\frac{\sqrt J\,t\log n}{n}
 \biggr).
\label{eq:upper-direction}
\end{align}

\paragraph{Step 2. Representatives in the nodes $\mathfrak t\in\mathfrak T_k$.}
By Lemma~\ref{lem:augmented_weighted_threshold_overlap}, $\|A_{J,K}\|=1$, and Bessel's inequality, $\|\mu^\circ_{J,K}(\varphi)-\mu^\circ_{J,K}(\psi)\|\le\bar f\|\varphi-\psi\|_\infty$. Thus, if $\varphi,\psi$ belong to the same node $\mathfrak t\in\mathfrak T_k$, Lemma~\ref{lem:power-nested-brackets} gives $\|\mu^\circ_{J,K}(\varphi)-\mu^\circ_{J,K}(\psi)\|\le\bar f\eta_k$.
Fix $R>0$. At every level $k\ge0$, for each node $\mathfrak t\in\mathfrak T_k$ that intersects $\{\varphi\in\mathcal H_{0,J_{\mathrm R}}:R/2<\|\mu^\circ_{J,K}(\varphi)\|\le R\}$, choose one representative $\phi_{\mathfrak t}$ from this intersection. For every $\varphi$ satisfying $R/2<\|\mu^\circ_{J,K}(\varphi)\|\le R$, the representative $\phi_{\mathfrak t_k(\varphi)}$ is therefore defined and satisfies
$\|\mu^\circ_{J,K}(\varphi)-\mu^\circ_{J,K}(\phi_{\mathfrak t_k(\varphi)})\|\le\bar f\eta_k$.
For a node $\widetilde{\mathfrak t}\in\mathfrak T_{k+1}$ with a representative $\phi_{\widetilde{\mathfrak t}}$, let $\mathfrak t\in\mathfrak T_k$ be its parent. Since $\phi_{\widetilde{\mathfrak t}}\in\mathfrak t$ and $R/2<\|\mu^\circ_{J,K}(\phi_{\widetilde{\mathfrak t}})\|\le R$, the representative $\phi_{\mathfrak t}$ is also defined. Both $\phi_{\widetilde{\mathfrak t}}$ and $\phi_{\mathfrak t}$ belong to $\mathfrak t$, so $\|\mu^\circ_{J,K}(\phi_{\widetilde{\mathfrak t}})-\mu^\circ_{J,K}(\phi_{\mathfrak t})\|\le\bar f\eta_k$. The partitions and the representatives are deterministic for each $\mathbb P\in\mathcal P_1(M\delta_n/c_W)$.

\paragraph{Step 3. The bound for $R/2<\|\mu^\circ_{J,K}(\varphi)\|\le R$.}
We prove \eqref{eq:upper-linear-shell} by bounding $|(\mathbb P_n-\mathbb P)[\mu^\circ_{J,K}(\varphi)'A_{J,K}\widetilde b^K(W)\rho(Z,\varphi)]|$ simultaneously for all $\varphi\in\mathcal H_{0,J_{\mathrm R}}$ with $R/2<\|\mu^\circ_{J,K}(\varphi)\|\le R$. In \eqref{eq:upper-direction}, the same vector $v$ must be used for all $\varphi$ in the supremum. To allow the vector $\mu^\circ_{J,K}(\varphi)$ to vary with $\varphi$, we first replace it by $\mu^\circ_{J,K}(\phi_{\mathfrak t_k(\varphi)})$ at each level $k$. We keep $\rho(Z,\varphi)$ unchanged.
We start at the first level $\ell_*\ge0$ with $\eta_{\ell_*}\le R/\{8(1+\bar f)\}$. By Step 2, $\|\mu^\circ_{J,K}(\varphi)-\mu^\circ_{J,K}(\phi_{\mathfrak t_{\ell_*}(\varphi)})\|\le\bar f\eta_{\ell_*}\le R/8$.
To approximate $\mu^\circ_{J,K}(\varphi)$ to within $0<\epsilon\le R/8$, continue to level $\ell_*+L$, where $L$ is the largest integer $\ell\ge0$ with $R2^{-\ell-3}\ge\epsilon/2$. Thus $\epsilon/2\le R2^{-L-3}<\epsilon$. Telescoping along the nodes $\mathfrak t_{\ell_*+\ell}(\varphi)$, $0\le\ell\le L$, gives
\begin{align}
 \mu^\circ_{J,K}(\varphi)
 &=\mu^\circ_{J,K}(\phi_{\mathfrak t_{\ell_*}(\varphi)})+\sum_{\ell=1}^{L}
 \{\mu^\circ_{J,K}(\phi_{\mathfrak t_{\ell_*+\ell}(\varphi)})
   -\mu^\circ_{J,K}(\phi_{\mathfrak t_{\ell_*+\ell-1}(\varphi)})\}\notag \\
 &\quad+\{\mu^\circ_{J,K}(\varphi)
   -\mu^\circ_{J,K}(\phi_{\mathfrak t_{\ell_*+L}(\varphi)})\}.
\label{eq:upper-chain-decomposition}
\end{align}
Step 3.1 bounds the empirical process corresponding to $\mu^\circ_{J,K}(\varphi)-\mu^\circ_{J,K}(\phi_{\mathfrak t_{\ell_*+L}(\varphi)})$ in \eqref{eq:upper-chain-remainder}. We handle this difference first because the error bound determines the choice of $\epsilon_n$ and hence $L$. With $L$ fixed, Step 3.2 proves \eqref{eq:upper-chain-initial} for $\mu^\circ_{J,K}(\phi_{\mathfrak t_{\ell_*}(\varphi)})$ and \eqref{eq:upper-chain-increment} for each difference in the sum over $1\le\ell\le L$ in \eqref{eq:upper-chain-decomposition}. Step 3.3 uses \eqref{eq:upper-chain-decomposition} to add the bounds and obtain \eqref{eq:upper-linear-shell}.

\smallskip\noindent\textbf{Step 3.1. Controlling the error in \eqref{eq:upper-chain-remainder} from replacing $\mu^\circ_{J,K}(\varphi)$ by $\mu^\circ_{J,K}(\phi_{\mathfrak t_{\ell_*+L}(\varphi)})$.}
For the final representative $\phi_{\mathfrak t_{\ell_*+L}(\varphi)}$, Step 2 gives $\|\mu^\circ_{J,K}(\varphi)-\mu^\circ_{J,K}(\phi_{\mathfrak t_{\ell_*+L}(\varphi)})\|\le\bar f\eta_{\ell_*+L}\le R2^{-L-3}<\epsilon$. We next bound $\sup_{\varphi\in\mathcal H_{0,J_{\mathrm R}}}\|\widehat{\bar\mu}_K(\varphi)-\bar\mu_K(\varphi)\|$ to control the error from replacing $\mu^\circ_{J,K}(\varphi)$ by $\mu^\circ_{J,K}(\phi_{\mathfrak t_{\ell_*+L}(\varphi)})$ in the empirical process.
For $p_{\mathrm R}\ge d_{\mathrm R}$, $n^{-p_{\mathrm R}/(p_{\mathrm R}+d_{\mathrm R})}\le n^{-1/2}\le\sqrt{J/n}$. If $p_w/d_w<p_{\mathrm R}/d_{\mathrm R}<1$, \eqref{eq:intro_adaptive_rate} gives $\delta_n=n^{-p_{\mathrm R}/(2p_{\mathrm R}+d_{\mathrm R})}$ for all sufficiently large $n$. Since $J\asymp\delta_n^{-d_w/p_w}$ and $p_w/d_w<p_{\mathrm R}/d_{\mathrm R}$, we have $J\gtrsim n^{d_{\mathrm R}/(2p_{\mathrm R}+d_{\mathrm R})}$ and hence
\[
 \frac{n^{-p_{\mathrm R}/(p_{\mathrm R}+d_{\mathrm R})}}{\sqrt{J/n}}
 \lesssim n^{-p_{\mathrm R}^2/\{(p_{\mathrm R}+d_{\mathrm R})(2p_{\mathrm R}+d_{\mathrm R})\}}
 \to0.
\]
Thus \eqref{eq:upper-vc-vector} gives $\sup_{\varphi\in\mathcal H_{0,J_{\mathrm R}}}\|\widehat{\bar\mu}_K(\varphi)-\bar\mu_K(\varphi)\|\le C\sqrt{J/n}$ with probability at least $1-Cn^{-4}$.
On this event, for every $\varphi\in\mathcal H_{0,J_{\mathrm R}}$ with $R/2<\|\mu^\circ_{J,K}(\varphi)\|\le R$, we have
\begin{align}
 &\left|(\mathbb P_n-\mathbb P)
 [\{\mu^\circ_{J,K}(\varphi)
   -\mu^\circ_{J,K}(\phi_{\mathfrak t_{\ell_*+L}(\varphi)})\}'
 A_{J,K}\widetilde b^K(W)\rho(Z,\varphi)]\right|\notag \\
 &\quad=\left|\{\mu^\circ_{J,K}(\varphi)
   -\mu^\circ_{J,K}(\phi_{\mathfrak t_{\ell_*+L}(\varphi)})\}'
 A_{J,K}\{\widehat{\bar\mu}_K(\varphi)-\bar\mu_K(\varphi)\}\right|\notag \\
 &\quad\le\epsilon\sup_{\varphi\in\mathcal H_{0,J_{\mathrm R}}}
 \|\widehat{\bar\mu}_K(\varphi)-\bar\mu_K(\varphi)\|
 \le C\epsilon\sqrt{J/n},
\label{eq:upper-chain-remainder}
\end{align}
where the equality follows from the definitions of $\widehat{\bar\mu}_K(\varphi)$ and $\bar\mu_K(\varphi)$. The first inequality follows from Cauchy--Schwarz, $\|A_{J,K}\|=1$, and $\|\mu^\circ_{J,K}(\varphi)-\mu^\circ_{J,K}(\phi_{\mathfrak t_{\ell_*+L}(\varphi)})\|<\epsilon$. Lemma~\ref{lem:power-selected-pair} gives $\|\mu^\circ_{J,K}(\varphi)\|^2\ge(M-C)^2\delta_n^2$, so choosing $\epsilon\sqrt{J/n}=o(\delta_n^2)$ gives $C\epsilon\sqrt{J/n}=o(\|\mu^\circ_{J,K}(\varphi)\|^2)$. Set $\epsilon_n=\delta_n^2/(\sqrt{J/n}\log n)$ and choose $L$ so that $\epsilon_n/2\le R2^{-L-3}<\epsilon_n$. Then $C\epsilon_n\sqrt{J/n}=C\delta_n^2/\log n$. To verify that $\epsilon_n=o(\delta_n)$, note that $p_{\mathrm R}/d_{\mathrm R}>p_w/d_w$ gives $p_{\mathrm R}/(2p_{\mathrm R}+d_{\mathrm R})>p_w/(2p_w+d_w)$. Since $2p_w/(4p_w+d_w)>p_w/(2p_w+d_w)$ and $p_{\mathrm R}/(p_{\mathrm R}+d_{\mathrm R})>p_{\mathrm R}/(2p_{\mathrm R}+d_{\mathrm R})$, \eqref{eq:intro_adaptive_rate} gives $\delta_n=o(n^{-p_w/(2p_w+d_w)})$. Hence $\epsilon_n/\delta_n\asymp\sqrt{n\delta_n^{2+d_w/p_w}}/\log n\to0$, and $\log(1/\epsilon_n)=O(\log n)$. If there is a $\varphi\in\mathcal H_{0,J_{\mathrm R}}$ with $R/2<\|\mu^\circ_{J,K}(\varphi)\|\le R$, then Lemma~\ref{lem:power-selected-pair} gives $R\ge(M-C)\delta_n$, so $\epsilon_n\le R/8$ eventually.

\smallskip\noindent\textbf{Step 3.2. Establishing \eqref{eq:upper-chain-initial} and \eqref{eq:upper-chain-increment}.}
Consider the initial vector $\mu^\circ_{J,K}(\phi_{\mathfrak t_{\ell_*}(\varphi)})$ in \eqref{eq:upper-chain-decomposition}. Every representative $\phi_{\mathfrak t}$ with $\mathfrak t\in\mathfrak T_{\ell_*}$ satisfies $\|\mu^\circ_{J,K}(\phi_{\mathfrak t})\|\le R$. The number of vectors $\mu^\circ_{J,K}(\phi_{\mathfrak t})$ is at most $|\mathfrak T_{\ell_*}|$. Bessel's inequality and $|\rho(Z,\varphi)|\le1$ give $\|\mu^\circ_{J,K}(\varphi)\|^2\le\mathbb E[\rho(Z,\varphi)^2]\le1$ for every $\varphi\in\mathcal H_{0,J_{\mathrm R}}$. Hence, if there is a $\varphi\in\mathcal H_{0,J_{\mathrm R}}$ with $R/2<\|\mu^\circ_{J,K}(\varphi)\|\le R$, then $R/2<\|\mu^\circ_{J,K}(\varphi)\|\le1$ and thus $R<2$. Since $\eta_0=1$, we have $\ell_*\ge1$, and the minimality of $\ell_*$ gives $\eta_{\ell_*}=\eta_{\ell_*-1}/2>R/\{16(1+\bar f)\}$. Lemma~\ref{lem:power-nested-brackets} therefore gives $\log|\mathfrak T_{\ell_*}|\le C\eta_{\ell_*}^{-d_{\mathrm R}/p_{\mathrm R}}\le CR^{-d_{\mathrm R}/p_{\mathrm R}}$. For $1\le\ell\le L$, each node $\widetilde{\mathfrak t}\in\mathfrak T_{\ell_*+\ell}$ with a representative has a unique parent $\mathfrak t\in\mathfrak T_{\ell_*+\ell-1}$. Since both $\phi_{\widetilde{\mathfrak t}}$ and $\phi_{\mathfrak t}$ belong to $\mathfrak t$, Step 2 gives $\|\mu^\circ_{J,K}(\phi_{\widetilde{\mathfrak t}})-\mu^\circ_{J,K}(\phi_{\mathfrak t})\|\le\bar f\eta_{\ell_*+\ell-1}\le CR2^{-\ell-3}$. There is at most one vector $\mu^\circ_{J,K}(\phi_{\widetilde{\mathfrak t}})-\mu^\circ_{J,K}(\phi_{\mathfrak t})$ per node $\widetilde{\mathfrak t}$, and $\log|\mathfrak T_{\ell_*+\ell}|\le C(R2^{-\ell-3})^{-d_{\mathrm R}/p_{\mathrm R}}$.

Fix $u\ge1$. For $0\le\ell\le L$, let $t_\ell=C_1(R2^{-\ell-3})^{-d_{\mathrm R}/p_{\mathrm R}}+u+2\ell$. For every node $\mathfrak t\in\mathfrak T_{\ell_*}$ with a representative, take $t=t_0$ and $v=\mu^\circ_{J,K}(\phi_{\mathfrak t})$ in \eqref{eq:upper-direction}. Since $\|v\|\le R$, we obtain, with probability at least $1-e^{-t_0}$,
\begin{align}
 &\sup_{\varphi\in\mathcal H_{0,J_{\mathrm R}}}
 \left|(\mathbb P_n-\mathbb P)
 [\mu^\circ_{J,K}(\phi_{\mathfrak t})'
 A_{J,K}\widetilde b^K(W)\rho(Z,\varphi)]\right|\notag \\
 &\qquad\le CR\left\{\frac{\log n}{\sqrt n}
 +(\sqrt J/n)^{p_{\mathrm R}/(p_{\mathrm R}+d_{\mathrm R})}
 +\sqrt{\frac{t_0}{n}}+\frac{\sqrt J\,t_0\log n}{n}\right\}.
\label{eq:upper-chain-initial}
\end{align}
For $1\le\ell\le L$ and every node $\widetilde{\mathfrak t}\in\mathfrak T_{\ell_*+\ell}$ with a representative and its parent $\mathfrak t\in\mathfrak T_{\ell_*+\ell-1}$, take $t=t_\ell$ and $v=\mu^\circ_{J,K}(\phi_{\widetilde{\mathfrak t}})-\mu^\circ_{J,K}(\phi_{\mathfrak t})$ in \eqref{eq:upper-direction}. Since $\|v\|\le CR2^{-\ell-3}$, we obtain, with probability at least $1-e^{-t_\ell}$,
\begin{align}
 &\sup_{\varphi\in\mathcal H_{0,J_{\mathrm R}}}
 \left|(\mathbb P_n-\mathbb P)
 \left[\{\mu^\circ_{J,K}(\phi_{\widetilde{\mathfrak t}})
 -\mu^\circ_{J,K}(\phi_{\mathfrak t})\}'
 A_{J,K}\widetilde b^K(W)\rho(Z,\varphi)\right]\right|\notag \\*
 &\qquad\le CR2^{-\ell-3}\left\{\frac{\log n}{\sqrt n}
 +(\sqrt J/n)^{p_{\mathrm R}/(p_{\mathrm R}+d_{\mathrm R})}
 +\sqrt{\frac{t_\ell}{n}}+\frac{\sqrt J\,t_\ell\log n}{n}\right\}.
\label{eq:upper-chain-increment}
\end{align}
Choose $C_1$ sufficiently large that $\log|\mathfrak T_{\ell_*+\ell}|\le C_1(R2^{-\ell-3})^{-d_{\mathrm R}/p_{\mathrm R}}$ for $0\le\ell\le L$. Then $|\mathfrak T_{\ell_*+\ell}|e^{-t_\ell}\le e^{-u-2\ell}$. By a union bound, with probability at least $1-C\sum_{\ell=0}^{L}e^{-u-2\ell}\ge1-Ce^{-u}$, \eqref{eq:upper-chain-initial} holds for every $\mathfrak t\in\mathfrak T_{\ell_*}$ containing a function $\varphi\in\mathcal H_{0,J_{\mathrm R}}$ with $R/2<\|\mu^\circ_{J,K}(\varphi)\|\le R$. On the same event, \eqref{eq:upper-chain-increment} holds for every $1\le\ell\le L$ and every pair $\widetilde{\mathfrak t}\in\mathfrak T_{\ell_*+\ell}$, $\mathfrak t\in\mathfrak T_{\ell_*+\ell-1}$ with $\widetilde{\mathfrak t}\subseteq\mathfrak t$, whenever $\widetilde{\mathfrak t}$ contains a function $\varphi\in\mathcal H_{0,J_{\mathrm R}}$ with $R/2<\|\mu^\circ_{J,K}(\varphi)\|\le R$. Now fix any $\varphi\in\mathcal H_{0,J_{\mathrm R}}$ with $R/2<\|\mu^\circ_{J,K}(\varphi)\|\le R$. Apply \eqref{eq:upper-chain-initial} with $\mathfrak t=\mathfrak t_{\ell_*}(\varphi)$. For each $1\le\ell\le L$, apply \eqref{eq:upper-chain-increment} with $\widetilde{\mathfrak t}=\mathfrak t_{\ell_*+\ell}(\varphi)$ and $\mathfrak t=\mathfrak t_{\ell_*+\ell-1}(\varphi)$. In both inequalities, evaluate the empirical process at this $\varphi$, so that every summand contains $\rho(Z,\varphi)$. By \eqref{eq:upper-chain-decomposition} and the triangle inequality, adding the right-hand side of \eqref{eq:upper-chain-initial} to the sum of the right-hand sides of \eqref{eq:upper-chain-increment} over $1\le\ell\le L$ bounds $|(\mathbb P_n-\mathbb P)[\mu^\circ_{J,K}(\phi_{\mathfrak t_{\ell_*+L}(\varphi)})' A_{J,K}\widetilde b^K(W)\rho(Z,\varphi)]|$.

\smallskip\noindent\textbf{Step 3.3. Summing the bounds to obtain \eqref{eq:upper-linear-shell}.}
By the definition of $t_\ell$, we have $\sqrt{t_\ell}\le\sqrt{C_1}(R2^{-\ell-3})^{-d_{\mathrm R}/(2p_{\mathrm R})}+\sqrt{u+2\ell}$ for $0\le\ell\le L$. We use this bound with $\ell=0$ in \eqref{eq:upper-chain-initial} and with $1\le\ell\le L$ in \eqref{eq:upper-chain-increment}. Multiplying by $R2^{-\ell-3}$ gives a power $1-d_{\mathrm R}/(2p_{\mathrm R})$ of $R2^{-\ell-3}$. For the term $\sqrt J\,t_\ell\log n/n$, multiplying $C_1(R2^{-\ell-3})^{-d_{\mathrm R}/p_{\mathrm R}}$ by $R2^{-\ell-3}$ gives the power $1-d_{\mathrm R}/p_{\mathrm R}$ instead. To bound $\sum_{\ell=0}^L(R2^{-\ell-3})^{1-d_{\mathrm R}/p_{\mathrm R}}$, put
\[
 G(R,\epsilon)=
 \begin{cases}
 CR^{1-d_{\mathrm R}/p_{\mathrm R}},&p_{\mathrm R}/d_{\mathrm R}>1,\\
 C\{1+\log(R/\epsilon)\},&p_{\mathrm R}/d_{\mathrm R}=1,\\
 C\epsilon^{1-d_{\mathrm R}/p_{\mathrm R}},&1/2<p_{\mathrm R}/d_{\mathrm R}<1.
 \end{cases}
\]
Since $p_{\mathrm R}/d_{\mathrm R}>1/2$, the exponent $1-d_{\mathrm R}/(2p_{\mathrm R})$ is positive. For the power $1-d_{\mathrm R}/p_{\mathrm R}$, the sum is bounded by a constant times its first summand if $p_{\mathrm R}>d_{\mathrm R}$ and its last summand if $p_{\mathrm R}<d_{\mathrm R}$. For $p_{\mathrm R}=d_{\mathrm R}$, the sum is $L+1\le C\{1+\log(R/\epsilon_n)\}$. Thus, using $\epsilon_n/2\le R2^{-L-3}<\epsilon_n$, we obtain
\[
 \sum_{\ell=0}^{L}
 (R2^{-\ell-3})^{1-d_{\mathrm R}/(2p_{\mathrm R})}
 \le CR^{1-d_{\mathrm R}/(2p_{\mathrm R})},
 \qquad
 \sum_{\ell=0}^{L}
 (R2^{-\ell-3})^{1-d_{\mathrm R}/p_{\mathrm R}}
 \le G(R,\epsilon_n).
\]
Since $\sum_{\ell=0}^{\infty}2^{-\ell}(1+\ell)<\infty$ and $\sqrt{u+2\ell}\le\sqrt u+\sqrt{2\ell}$, the contributions of $\log n/\sqrt n+(\sqrt J/n)^{p_{\mathrm R}/(p_{\mathrm R}+d_{\mathrm R})}$, $\sqrt{(u+2\ell)/n}$, and $\sqrt J(u+2\ell)\log n/n$ in \eqref{eq:upper-chain-initial} and \eqref{eq:upper-chain-increment} can be summed using
\begin{align*}
 &\sum_{\ell=0}^{L}R2^{-\ell-3}\le CR, \ 
 \sum_{\ell=0}^{L}R2^{-\ell-3}\sqrt{u+2\ell}\le CR(1+\sqrt u),\  \sum_{\ell=0}^{L}R2^{-\ell-3}(u+2\ell)\le CR(1+u).
\end{align*}

In \eqref{eq:upper-chain-decomposition}, we apply \eqref{eq:upper-chain-initial} at level $\ell_*$ and sum \eqref{eq:upper-chain-increment} over $1\le\ell\le L$. Adding $C\epsilon_n\sqrt{J/n}=C\delta_n^2/\log n$ from \eqref{eq:upper-chain-remainder}, we obtain, with probability at least $1-Ce^{-u}-Cn^{-4}$,
simultaneously for all $\varphi\in\mathcal H_{0,J_{\mathrm R}}$ with $R/2<\|\mu^\circ_{J,K}(\varphi)\|\le R$,
\begin{align}
 &|(\mathbb P_n-\mathbb P)[\mu^\circ_{J,K}(\varphi)'A_{J,K}\widetilde b^K(W)\rho(Z,\varphi)]|\notag \\
 &\quad\le C\bigg\{
 R\left(\frac{\log n}{\sqrt n}+(\sqrt J/n)^{p_{\mathrm R}/(p_{\mathrm R}+d_{\mathrm R})}\right)
 +\frac{R^{1-d_{\mathrm R}/(2p_{\mathrm R})}+R\sqrt u}{\sqrt n}
 \notag \\
 &\qquad{}+\frac{\sqrt J\log n}{n}
       \bigl(G(R,\epsilon_n)+R(1+u)\bigr)
 +\frac{(\delta_n)^2}{\log n}\bigg\}.
\label{eq:upper-linear-shell}
\end{align}

\paragraph{Step 4. Division by $\|\mu^\circ_{J,K}(\varphi)\|^2$.}
We first compare \eqref{eq:upper-linear-shell} with $R^2$ for $R\ge(M-C)\delta_n$. Put $u=C_2\log n$ with $C_2$ sufficiently large. Since $p_{\mathrm R}/d_{\mathrm R}>p_w/d_w$, we have $\delta_n\ge n^{-p_{\mathrm R}/(2p_{\mathrm R}+d_{\mathrm R})}$ by \eqref{eq:intro_adaptive_rate}, so $n\delta_n^{2+d_{\mathrm R}/p_{\mathrm R}}\ge1$. Thus $CR^{1-d_{\mathrm R}/(2p_{\mathrm R})}/\sqrt n$, divided by $R^2$, is at most $C(M-C)^{-1-d_{\mathrm R}/(2p_{\mathrm R})}$. Also, $\sqrt J\,\delta_n\asymp\delta_n^{1-d_w/(2p_w)}\to0$ polynomially. Since $n^{-1}\le\delta_n^{2+d_{\mathrm R}/p_{\mathrm R}}$, we have
\[
 \frac{(\sqrt J/n)^{p_{\mathrm R}/(p_{\mathrm R}+d_{\mathrm R})}}{\delta_n}
 \le(\sqrt J\,\delta_n)^{p_{\mathrm R}/(p_{\mathrm R}+d_{\mathrm R})}\to0,
 \qquad
 \frac{\log n}{\sqrt n\,\delta_n}\le\delta_n^{d_{\mathrm R}/(2p_{\mathrm R})}\log n\to0.
\]
Since $R\ge(M-C)\delta_n$, the contribution of $R\{\log n/\sqrt n+(\sqrt J/n)^{p_{\mathrm R}/(p_{\mathrm R}+d_{\mathrm R})}\}$ in \eqref{eq:upper-linear-shell} is $o(R^2)$ uniformly for $(M-C)\delta_n\le R<2$. The terms $R\sqrt{u}/\sqrt n$ and $\sqrt J\log n\,R(1+u)/n$ in \eqref{eq:upper-linear-shell}, divided by $R^2$, are bounded by $C\{\sqrt{\log n}/(\sqrt n\,\delta_n)+\sqrt J(\log n)^2/(n\delta_n)\}=o(1)$, where $\sqrt J(\log n)^2/(n\delta_n)=(\sqrt J\,\delta_n)\{\log n/(\sqrt n\,\delta_n)\}^2\to0$. The term $\delta_n^2/\log n$ in \eqref{eq:upper-linear-shell}, divided by $R^2$, satisfies $\delta_n^2/(R^2\log n)\le (M-C)^{-2}/\log n=o(1)$.

It remains to bound $\sqrt J\log n\,G(R,\epsilon_n)/(nR^2)$. For $p_{\mathrm R}>d_{\mathrm R}$, we have $G(R,\epsilon_n)=CR^{1-d_{\mathrm R}/p_{\mathrm R}}$. Since $R\ge(M-C)\delta_n$ and $n^{-1}\le\delta_n^{2+d_{\mathrm R}/p_{\mathrm R}}$, we obtain
\[
 \frac{\sqrt J\log n\,G(R,\epsilon_n)}{nR^2}
 \le\frac{C\sqrt J\log n}{n\delta_n^{1+d_{\mathrm R}/p_{\mathrm R}}}
 \le C\sqrt J\,\delta_n\log n=o(1).
\]
Now suppose $p_w/d_w<p_{\mathrm R}/d_{\mathrm R}\le1$. By Lemma~\ref{lem:power-selected-pair}(iv) with $c=2$, $J(\log n)^2/n=o(1)$. Hence $\epsilon_n=\delta_n^2\sqrt{n/J}/\log n\ge\delta_n^2$ for all sufficiently large $n$. For $p_{\mathrm R}<d_{\mathrm R}$, we have $G(R,\epsilon_n)=C\epsilon_n^{1-d_{\mathrm R}/p_{\mathrm R}}\le C\delta_n^{2(1-d_{\mathrm R}/p_{\mathrm R})}$ since $1-d_{\mathrm R}/p_{\mathrm R}<0$. For $p_{\mathrm R}=d_{\mathrm R}$, we have $G(R,\epsilon_n)=C\{1+\log(R/\epsilon_n)\}\le C\log n$ since $R<2$ and $\log(1/\delta_n)=O(\log n)$. In both cases, using $R\ge(M-C)\delta_n$ and $n^{-1}\le\delta_n^{2+d_{\mathrm R}/p_{\mathrm R}}$, we obtain
\begin{equation}\label{eq:upper-critical-shell-rate}
 \frac{\sqrt J\log n\,G(R,\epsilon_n)}{nR^2}
 \le\frac{C\sqrt J(\log n)^2}{n\delta_n^{2d_{\mathrm R}/p_{\mathrm R}}}
 \lesssim\delta_n^{2-d_{\mathrm R}/p_{\mathrm R}-d_w/(2p_w)}(\log n)^2\to0,
\end{equation}
where $J\asymp\delta_n^{-d_w/p_w}$ and $2-d_{\mathrm R}/p_{\mathrm R}-d_w/(2p_w)>2-3d_w/(2p_w)>0$ since $d_{\mathrm R}/p_{\mathrm R}<d_w/p_w<4/3$.
Combining \eqref{eq:upper-critical-shell-rate} with the bound for $\sqrt J\log n\,G(R,\epsilon_n)/(nR^2)$ when $p_{\mathrm R}>d_{\mathrm R}$, we conclude that all terms in \eqref{eq:upper-linear-shell} other than $CR^{1-d_{\mathrm R}/(2p_{\mathrm R})}/\sqrt n$ are $o(R^2)$ uniformly for $(M-C)\delta_n\le R<2$. For every $\varphi\in\mathcal H_{0,J_{\mathrm R}}$ with $R/2<\|\mu^\circ_{J,K}(\varphi)\|\le R$, we have $\|\mu^\circ_{J,K}(\varphi)\|^2>R^2/4$. Using $R\ge(M-C)\delta_n$ and $n\delta_n^{2+d_{\mathrm R}/p_{\mathrm R}}\ge1$, division of \eqref{eq:upper-linear-shell} by $\|\mu^\circ_{J,K}(\varphi)\|^2$ therefore gives, on the event in \eqref{eq:upper-linear-shell},
\begin{align}
 &\frac{|(\mathbb P_n-\mathbb P)[\mu^\circ_{J,K}(\varphi)'A_{J,K}\widetilde b^K(W)\rho(Z,\varphi)]|}
 {\|\mu^\circ_{J,K}(\varphi)\|^2}\notag \\
 &\qquad\le\frac{4C}{\sqrt n\,R^{1+d_{\mathrm R}/(2p_{\mathrm R})}}+o(1)
 \le4C(M-C)^{-1-d_{\mathrm R}/(2p_{\mathrm R})}+o(1).
\label{eq:upper-shell-relative-error}
\end{align}
The $o(1)$ in \eqref{eq:upper-shell-relative-error} is uniform for $(M-C)\delta_n\le R<2$. First choose a fixed $M$ large enough that $4C(M-C)^{-1-d_{\mathrm R}/(2p_{\mathrm R})}<1/8$. For this $M$, take $n$ large enough that the $o(1)$ in \eqref{eq:upper-shell-relative-error} is at most $1/8$ throughout $(M-C)\delta_n\le R<2$. The ratio on the left-hand side of \eqref{eq:upper-shell-relative-error} is then at most $1/4$. Finally, $\|\mu^\circ_{J,K}(\varphi)\|\ge(M-C)\delta_n$ by Lemma~\ref{lem:power-selected-pair}, and $\sup_{\varphi\in\mathcal H_{0,J_{\mathrm R}}}\|\mu^\circ_{J,K}(\varphi)\|\le1$ by Bessel's inequality and $|\rho(Z,\varphi)|\le1$. Consequently, for all sufficiently large $n$,
\[
 \mathcal H_{0,J_{\mathrm R}}
 =\bigcup_{\ell=0}^{\lceil\log_2\{1/[(M-C)\delta_n]\}\rceil}
 \bigl\{\varphi\in\mathcal H_{0,J_{\mathrm R}}: 2^{\ell-1}(M-C)\delta_n<\|\mu^\circ_{J,K}(\varphi)\|
 \le2^\ell(M-C)\delta_n\bigr\}.
\]
The number of indices is $1+\lceil\log_2\{1/[(M-C)\delta_n]\}\rceil=O(\log n)$, since $\log(1/\delta_n)=O(\log n)$. Taking a union bound in \eqref{eq:upper-linear-shell} with $R=2^\ell(M-C)\delta_n$ over $0\le\ell\le\lceil\log_2\{1/[(M-C)\delta_n]\}\rceil$ shows that \eqref{eq:upper-linear-control} holds with probability at least $1-C\log n\{n^{-C_2}+n^{-4}\}\to1$.
\end{proof}

\begin{proof}[Proof of Lemma~\ref{lem:power-quadratic-lower} for $p_w/d_w<p_{\mathrm R}/d_{\mathrm R}\le1$]
Take $(J,K)$ from Lemma~\ref{lem:power-selected-pair}. Throughout this proof, $\varphi$ ranges over $\mathcal H_{0,J_{\mathrm R}}$. In suprema over $f$ or $g$, we also include the endpoints $\ell_k(\varphi)$ and $u_k(\varphi)$ for all $k\ge0$ and $\varphi\in\mathcal H_{0,J_{\mathrm R}}$. We first approximate each $\varphi$ by the lower endpoint $\ell_{L_1}(\varphi)$ of its bracket in Lemma~\ref{lem:power-nested-brackets} and then bound $U_{J,K}(\ell_{L_1}(\varphi))$ uniformly over the finitely many endpoints at level $L_1$.

Since $p_{\mathrm R}/d_{\mathrm R}\le1<2p_w/d_w$, \eqref{eq:intro_adaptive_rate} gives $\delta_n=n^{-p_{\mathrm R}/(2p_{\mathrm R}+d_{\mathrm R})}$ eventually, and $J\asymp\delta_n^{-d_w/p_w}$. To make $\sqrt{J\eta_{L_1}}$ in \eqref{eq:upper-canonical-low-vector} of smaller order than $n\delta_n^2/\sqrt J$, we take $\sqrt{J\eta_{L_1}}\asymp n\delta_n^2/(\sqrt J\log n)$. Since $n\delta_n^2/J\asymp\delta_n^{d_w/p_w-d_{\mathrm R}/p_{\mathrm R}}\to0$, we can choose an integer $L_1\ge0$ so that $\eta_{L_1}=2^{-L_1}\asymp n^2\delta_n^4/(J\log n)^2$. Then $\eta_{L_1}\to0$.
By Lemma~\ref{lem:power-nested-brackets}, $\ell_{L_1}(\varphi)\le\varphi\le u_{L_1}(\varphi)$ and $\|u_{L_1}(\varphi)-\ell_{L_1}(\varphi)\|_\infty\le\eta_{L_1}$. To compare $U_{J,K}(\varphi)$ with $U_{J,K}(\ell_{L_1}(\varphi))$, we write the sum over $i\ne k$ as the sum over all $i,k$ minus the terms with $i=k$. Thus, for any $f$, we have
\begin{equation}\label{eq:upper-canonical-square}
 U_{J,K}(f)=\frac{\|n^{-1/2}\sum_{i=1}^n\xi_i(f)\|^2-n^{-1}\sum_{i=1}^n\|\xi_i(f)\|^2}
 {\tau(1-\tau)\sqrt J}.
\end{equation}
Subtracting \eqref{eq:upper-canonical-square} at $\ell_{L_1}(\varphi)$ from its value at $\varphi$ gives
\begin{align}
 &\tau(1-\tau)\sqrt J\{U_{J,K}(\varphi)-U_{J,K}(\ell_{L_1}(\varphi))\}\notag \\
 &\quad=\left\|n^{-1/2}\sum_{i=1}^n\xi_i(\varphi)\right\|^2
       -\left\|n^{-1/2}\sum_{i=1}^n\xi_i(\ell_{L_1}(\varphi))\right\|^2
       -\frac1n\sum_{i=1}^n\{\|\xi_i(\varphi)\|^2-\|\xi_i(\ell_{L_1}(\varphi))\|^2\}.
\label{eq:upper-canonical-low-difference}
\end{align}
To bound the difference of squared norms in \eqref{eq:upper-canonical-low-difference}, we use
\begin{align*}
 &\frac1{\sqrt J}\left|\left\|n^{-1/2}\sum_{i=1}^n\xi_i(\varphi)\right\|^2
       -\left\|n^{-1/2}\sum_{i=1}^n\xi_i(\ell_{L_1}(\varphi))\right\|^2\right|\\
 &\quad\le\frac{\|n^{-1/2}\sum_{i=1}^n\xi_i(\varphi)\|
                   +\|n^{-1/2}\sum_{i=1}^n\xi_i(\ell_{L_1}(\varphi))\|}{\sqrt J}
             \left\|n^{-1/2}\sum_{i=1}^n\{\xi_i(\varphi)-\xi_i(\ell_{L_1}(\varphi))\}\right\|.
\end{align*}
We bound the two factors separately. For the difference of the vectors, we use $\|\varphi-\ell_{L_1}(\varphi)\|_\infty\le\eta_{L_1}$. For the sum of the two norms divided by $\sqrt J$, it suffices to show that $\sup_f\|n^{-1/2}\sum_{i=1}^n\xi_i(f)\|=O_{\mathbb P}(\sqrt J)$, since the supremum includes both $\varphi$ and $\ell_{L_1}(\varphi)$.

Recall that $\xi_i(f)=A_{J,K}\widetilde b^K(W_i)\rho(Z_i,f)-\mathbb E[A_{J,K}\widetilde b^K(W)\rho(Z,f)]$. To bound the sum of $\xi_i(\varphi)-\xi_i(\ell_{L_1}(\varphi))$, we first fix a deterministic unit vector $v\in\mathbb R^J$. Then $\|A_{J,K}'v\|=1$. Apply Lemma~\ref{lem:weighted-threshold-dyadic}(i) with $L=K$, $q^L=\widetilde b^K$, and direction $A_{J,K}'v$.\footnote{By Lemma~\ref{lem:power-nested-brackets}, enlarging $\mathcal H_{0,J_{\mathrm R}}$ to include all bracket endpoints preserves its entropy bound. Since the endpoints form a countable set, the corresponding threshold class remains pointwise measurable. The proof of Lemma~\ref{lem:weighted-threshold-dyadic} uses only the bracketing bound and pointwise measurability in Assumption~\ref{ass:sieve_approximation}(ii), so both parts apply to the enlarged class.} Multiplying the bound in Lemma~\ref{lem:weighted-threshold-dyadic}(i) by $\sqrt n$ and integrating the tail bound, we obtain, by the triangle inequality,
\begin{align*}
 &\mathbb E\sup_{f,g}\left|n^{-1/2}\sum_{i=1}^n v'\{\xi_i(f)-\xi_i(g)\}\right|\\
 &\quad\le2\mathbb E\sup_f\left|n^{-1/2}\sum_{i=1}^n v'\xi_i(f)\right|
 \le C\left\{n^{\frac{d_{\mathrm R}-p_{\mathrm R}}{2(p_{\mathrm R}+d_{\mathrm R})}}(\log n)^{3/2}+\sqrt{J/n}\right\}.
\end{align*}
The factor $(\log n)^{3/2}$ includes the case $p_{\mathrm R}=d_{\mathrm R}$. Since $\rho(Z,\varphi)-\rho(Z,\ell_{L_1}(\varphi))$ is bounded in absolute value by $\mathbf 1\{\ell_{L_1}(\varphi)(X)<Y\le u_{L_1}(\varphi)(X)\}$, applying the first inequality in \eqref{eq:upper-band} with $q=A_{J,K}\widetilde b^K$ and $\eta=\eta_{L_1}$ gives $\mathbb E[(v'\{\xi_i(\varphi)-\xi_i(\ell_{L_1}(\varphi))\})^2]\le C\eta_{L_1}$. To apply Bousquet's inequality, consider all $v'\{\xi_i(f)-\xi_i(g)\}$, with $f,g$ in the enlarged class, satisfying $\mathbb E[(v'\{\xi_i(f)-\xi_i(g)\})^2]<2C\eta_{L_1}$. By pointwise measurability, we can approximate the two scores by scores from a countable subclass. By dominated convergence, the approximating differences eventually satisfy the strict second-moment inequality. Thus, the restricted class is pointwise measurable and has envelope $C\sqrt J$, since $|\rho|\le1$ and $\|A_{J,K}\widetilde b^K(W)\|\le C\sqrt J$. For each $\varphi$, taking $f=\varphi$ and $g=\ell_{L_1}(\varphi)$ satisfies the second-moment restriction by \eqref{eq:upper-band}. Bousquet's inequality \citep[Theorem~2.3]{bousquet2002Bennett} therefore gives, for $t\ge1$, with probability at least $1-e^{-t}$,
\[
 \sup_\varphi\left|n^{-1/2}\sum_{i=1}^n v'\{\xi_i(\varphi)-\xi_i(\ell_{L_1}(\varphi))\}\right|
 \le C\left\{n^{\frac{d_{\mathrm R}-p_{\mathrm R}}{2(p_{\mathrm R}+d_{\mathrm R})}}(\log n)^{3/2}
       +\sqrt{\eta_{L_1} t}+\sqrt{J/n}\,t\right\}.
\]
To bound the Euclidean norm, we use a cover on each block of coordinates so that we can take $t$ of order $\sqrt J$ in Bousquet's inequality. Partition the $J$ coordinates into at most $\lceil\sqrt J\rceil$ blocks, each containing at most $\lceil\sqrt J\rceil$ coordinates. For each block, use the deterministic Euclidean $1/2$-cover from the proof of Lemma~\ref{lem:weighted-threshold-dyadic}(ii), containing at most $5^{\lceil\sqrt J\rceil}$ vectors. Extend these vectors to $\mathbb R^J$ by setting their coordinates outside the block to zero. For every $z\in\mathbb R^J$,
\[
\begin{aligned}
 \|z\|
 &\le\sqrt{\lceil\sqrt J\rceil}\max_{\text{blocks}}
       \left(\sum_{j\text{ in the block}}z_j^2\right)^{1/2}\le2\sqrt{\lceil\sqrt J\rceil}\max_{v\text{ in all covers}}|v'z|
 \le CJ^{1/4}\max_{v\text{ in all covers}}|v'z|,
\end{aligned}
\]
where the first inequality follows by summing the squared norms over at most $\lceil\sqrt J\rceil$ blocks, the second uses the covering inequality established in the proof of Lemma~\ref{lem:weighted-threshold-dyadic}(ii), and the last uses $\lceil\sqrt J\rceil\le2\sqrt J$.

Apply the bound for $\sup_\varphi|n^{-1/2}\sum_{i=1}^n v'\{\xi_i(\varphi)-\xi_i(\ell_{L_1}(\varphi))\}|$ with $t=C_0\sqrt J$ to every vector in these covers, where $C_0>2\log5$ is fixed. Taking a union bound over at most $\lceil\sqrt J\rceil5^{\lceil\sqrt J\rceil}$ vectors and using $\|z\|\le CJ^{1/4}\max_{v\text{ in all covers}}|v'z|$ with $z=n^{-1/2}\sum_{i=1}^n\{\xi_i(\varphi)-\xi_i(\ell_{L_1}(\varphi))\}$, we obtain, with probability at least
\(
 1-\lceil\sqrt J\rceil5^{\lceil\sqrt J\rceil}e^{-C_0\sqrt J}
 \ge 1-C\sqrt J e^{-c\sqrt J}
\),
\begin{align}
 &\sup_\varphi\left\|n^{-1/2}\sum_{i=1}^n\{\xi_i(\varphi)-\xi_i(\ell_{L_1}(\varphi))\}\right\| \le CJ^{1/4}\left\{n^{\frac{d_{\mathrm R}-p_{\mathrm R}}{2(p_{\mathrm R}+d_{\mathrm R})}}(\log n)^{3/2}
       +\sqrt{\eta_{L_1}\sqrt J}+\frac J{\sqrt n}\right\}\notag \\
 &\quad\le C\left\{\sqrt{J\eta_{L_1}}
 +J^{1/4}n^{\frac{d_{\mathrm R}-p_{\mathrm R}}{2(p_{\mathrm R}+d_{\mathrm R})}}(\log n)^{3/2}
 +\frac{J^{5/4}}{\sqrt n}\right\}.
\label{eq:upper-canonical-low-vector}
\end{align}
In \eqref{eq:upper-canonical-low-vector}, $\sqrt{J\eta_{L_1}}\asymp n\delta_n^2/(\sqrt J\log n)=o(n\delta_n^2/\sqrt J)$. For the other two terms,
\begin{align*}
 \frac{J^{1/4}n^{\frac{d_{\mathrm R}-p_{\mathrm R}}{2(p_{\mathrm R}+d_{\mathrm R})}}(\log n)^{3/2}}
 {n\delta_n^2/\sqrt J}
 &\asymp\delta_n^{\frac{2p_{\mathrm R}^2+p_{\mathrm R}d_{\mathrm R}+d_{\mathrm R}^2}{2p_{\mathrm R}(p_{\mathrm R}+d_{\mathrm R})}-\frac{3d_w}{4p_w}}(\log n)^{3/2}\to0,\ \ \ 
 \frac{J^{5/4}/\sqrt n}{n\delta_n^2/\sqrt J}
 \asymp\delta_n^{1+\frac{3d_{\mathrm R}}{2p_{\mathrm R}}-\frac{7d_w}{4p_w}}\to0,
\end{align*}
where $p_{\mathrm R}\le d_{\mathrm R}$ and $p_w/d_w>3/4$ bound the two exponents below by $1-3d_w/(4p_w)>0$ and $5/2-7d_w/(4p_w)>1/6$, respectively. Thus \eqref{eq:upper-canonical-low-vector} gives $\sup_\varphi\|n^{-1/2}\sum_{i=1}^n\{\xi_i(\varphi)-\xi_i(\ell_{L_1}(\varphi))\}\|=o_{\mathbb P}(n\delta_n^2/\sqrt J)$.

To bound the sum of the two norms divided by $\sqrt J$, recall that $n^{-1/2}\sum_{i=1}^n\xi_i(f)=\sqrt n\,A_{J,K}(\mathbb P_n-\mathbb P)[\widetilde b^K(W)\rho(Z,f)]$. As in the proof of \eqref{eq:upper-vc-vector}, take $L=K$, $q^L=\widetilde b^K$, and $t=K$ in Lemma~\ref{lem:weighted-threshold-dyadic}(ii). Here $f$ ranges over $\mathcal H_{0,J_{\mathrm R}}$ and all bracket endpoints, as justified by Lemma~\ref{lem:power-nested-brackets}. By $K\asymp J$ and $J^2/n=o(1)$, we have $K^{3/2}/n=o(\sqrt{J/n})$. For $p_{\mathrm R}=d_{\mathrm R}$, $n^{-1/2}\log(en)\sqrt{\log(2K)}=o(\sqrt{J/n})$ since $J$ grows polynomially in $n$. Thus, using $\|A_{J,K}\|=1$, with probability at least $1-ce^{-K}$ we have
\[
\begin{aligned}
 \sup_f\left\|n^{-1/2}\sum_{i=1}^n\xi_i(f)\right\|
 &\le\sqrt n\sup_f\|(\mathbb P_n-\mathbb P)[\widetilde b^K(W)\rho(Z,f)]\|\\
 &\le C\sqrt n\left\{\sqrt{J/n}\vee n^{-p_{\mathrm R}/(p_{\mathrm R}+d_{\mathrm R})}\right\}
 \le C\sqrt J,
\end{aligned}
\]
where the last inequality follows from $n^{-p_{\mathrm R}/(p_{\mathrm R}+d_{\mathrm R})}\le\delta_n$ and $n\delta_n^2/J\to0$. On this event, taking $f=\varphi$ and $f=\ell_{L_1}(\varphi)$ gives $\{\|n^{-1/2}\sum_{i=1}^n\xi_i(\varphi)\|+\|n^{-1/2}\sum_{i=1}^n\xi_i(\ell_{L_1}(\varphi))\|\}/\sqrt J\le2C$. Multiplying by the norm of the difference and using \eqref{eq:upper-canonical-low-vector}, we obtain
\begin{align}
 &\sup_\varphi\frac1{\sqrt J}\left|\left\|n^{-1/2}\sum_{i=1}^n\xi_i(\varphi)\right\|^2
       -\left\|n^{-1/2}\sum_{i=1}^n\xi_i(\ell_{L_1}(\varphi))\right\|^2\right|\notag \\
 &\quad\le O_{\mathbb P}(1)\sup_\varphi\left\|n^{-1/2}\sum_{i=1}^n\{\xi_i(\varphi)-\xi_i(\ell_{L_1}(\varphi))\}\right\|
 =o_{\mathbb P}\!\left(\frac{n\delta_n^2}{\sqrt J}\right).
\label{eq:upper-canonical-low-squared-norms}
\end{align}

We next bound $U_{J,K}(f)$ at all lower endpoints $f=\ell_{L_1}(\varphi)$. For $z=(y,x,w)$, write $\xi(z,f)=A_{J,K}\widetilde b^K(w)\rho(z,f)-\mu^\circ_{J,K}(f)$, so that $\xi(Z_i,f)=\xi_i(f)$. For each fixed $f$, the kernel $H(z_1,z_2)=\xi(z_1,f)'\xi(z_2,f)/\{\tau(1-\tau)\sqrt J\}$ is symmetric and canonical since $\mathbb E\xi(Z,f)=0$. By orthonormality of $A_{J,K}\widetilde b^K$ and $|\rho(Z,f)|\le1$, $\mathbb E[(v'\xi(Z,f))^2]\le\mathbb E[(v'A_{J,K}\widetilde b^K(W))^2]=1$ for every unit vector $v$. Hence $\|\operatorname{Cov}(\xi(Z,f))\|\le1$. Since $\sup_z\|\xi(z,f)\|\le C\sqrt J$, we obtain
\[
 \mathbb EH(z,Z)^2
 =\frac{\xi(z,f)'\operatorname{Cov}(\xi(Z,f))\xi(z,f)}{\tau^2(1-\tau)^2J}
 \le\frac{\|\xi(z,f)\|^2}{\tau^2(1-\tau)^2J}\le C.
\]
Let $Z_1$ and $Z_2$ be independent observations with law $\mathbb P$. For $\mathbb E a(Z_1)^2\le1$, we also have $\|\mathbb E[\xi(Z_1,f)a(Z_1)]\|\le1$, since for any unit vector $v$, Cauchy--Schwarz gives $|\mathbb E[v'\xi(Z_1,f)a(Z_1)]|\le\{\mathbb E[(v'\xi(Z_1,f))^2]\mathbb E a(Z_1)^2\}^{1/2}\le1$. Applying the same bound to $\mathbb E[\xi(Z_2,f)b(Z_2)]$ and using independence, we obtain
\begin{gather*}
 \mathbb EH(Z_1,Z_2)^2\le C,\qquad
 \sup_z\mathbb EH(z,Z)^2\le C,\qquad \|H\|_\infty\le C\sqrt J,\\
 \sup_{\mathbb Ea(Z_1)^2\le1,\,\mathbb Eb(Z_2)^2\le1}
 |\mathbb E[H(Z_1,Z_2)a(Z_1)b(Z_2)]|\le C/\sqrt J.
\end{gather*}
Since $H$ is symmetric, we have $U_{J,K}(f)=n^{-1}\sum_{i\ne k}H(Z_i,Z_k)=(2/n)\sum_{i<k}H(Z_i,Z_k)$. For~the kernel $2H/n$, the four bounds on $H$ and (3.146)--(3.147) of \citet{gine2015Mathematical} imply that the coefficients of $\sqrt t$, $t$, $t^{3/2}$, and $t^2$ in their inequality~(3.159) are bounded by $C$, $C/\sqrt J$, $C/\sqrt n$, and $C\sqrt J/n$, respectively. Applying their Theorem~3.4.8 to $U_{J,K}(f)$ and its negative gives, for each fixed lower endpoint $f$ and every $t>0$,
\[
 \mathbb P\!\left\{|U_{J,K}(f)|>
 C\left(\sqrt t+\frac t{\sqrt J}+\frac{t^{3/2}}{\sqrt n}
       +\frac{\sqrt J\,t^2}{n}\right)\right\}
 \le2e^{1-t}.
\]
By Lemma~\ref{lem:power-nested-brackets}, there are at most $\exp(C\eta_{L_1}^{-d_{\mathrm R}/p_{\mathrm R}})$ distinct lower endpoints $\ell_{L_1}(\varphi)$. For the union bound, take $t=C_1\eta_{L_1}^{-d_{\mathrm R}/p_{\mathrm R}}$ with $C_1$ sufficiently large. To verify that $\sqrt t=o(n\delta_n^2/\sqrt J)$, we use $\eta_{L_1}\asymp\{n\delta_n^2/(J\log n)\}^2$, $n\delta_n^2=\delta_n^{-d_{\mathrm R}/p_{\mathrm R}}$, and $J\asymp\delta_n^{-d_w/p_w}$ to obtain
\begin{equation}\label{eq:upper-canonical-low-cover}
 \frac{\eta_{L_1}^{-d_{\mathrm R}/p_{\mathrm R}}}{(n\delta_n^2/\sqrt J)^2}
 \asymp(\log n)^{2d_{\mathrm R}/p_{\mathrm R}}
 \delta_n^{\frac{2d_{\mathrm R}(p_{\mathrm R}+d_{\mathrm R})}{p_{\mathrm R}^2}
 -\frac{(p_{\mathrm R}+2d_{\mathrm R})d_w}{p_{\mathrm R}p_w}}
 \to0,
\end{equation}
where the exponent of $\delta_n$ is at least $(1+2d_{\mathrm R}/p_{\mathrm R})(4/3-d_w/p_w)>0$ since $p_{\mathrm R}\le d_{\mathrm R}$ and $p_w/d_w>3/4$. A union bound over the lower endpoints at level $L_1$ gives
\begin{equation}\label{eq:upper-canonical-low-endpoints}
 \sup_\varphi|U_{J,K}(\ell_{L_1}(\varphi))|
 \le C\left\{\sqrt t+\frac t{\sqrt J}+\frac{t^{3/2}}{\sqrt n}
                     +\frac{\sqrt J\,t^2}{n}\right\}
 =o\!\left(\frac{n\delta_n^2}{\sqrt J}\right)
\end{equation}
with probability at least $1-2\exp\{1+C\eta_{L_1}^{-d_{\mathrm R}/p_{\mathrm R}}-t\}\ge1-Ce^{-ct}=1-o(1)$. To verify the final equality in \eqref{eq:upper-canonical-low-endpoints}, \eqref{eq:upper-canonical-low-cover} gives $\sqrt t=o(n\delta_n^2/\sqrt J)$. Since $n\delta_n^2/J\to0$, we have $t=o((n\delta_n^2/\sqrt J)^2)=o(J)$. Dividing $t/\sqrt J$, $t^{3/2}/\sqrt n$ and $\sqrt J\,t^2/n$ in \eqref{eq:upper-canonical-low-endpoints} by $\sqrt t$ gives $\sqrt{t/J}$, $t/\sqrt n$, and $\sqrt{Jt/n}\,t/\sqrt n$, which tend to zero by $J^2/n=o(1)$.

For the diagonal term in \eqref{eq:upper-canonical-low-difference}, we bound $\sup_\varphi\frac1{n\sqrt J}\left|\sum_{i=1}^n\{\|\xi_i(\varphi)\|^2-\|\xi_i(\ell_{L_1}(\varphi))\|^2\}\right|$.
For each $\varphi$, put $D_\varphi(Z)=\mathbf1\{\ell_{L_1}(\varphi)(X)<Y\le u_{L_1}(\varphi)(X)\}$. Since $D_\varphi$ is an indicator, Assumption~\ref{ass:sampling_density} gives $\mathbb ED_\varphi^2=\mathbb ED_\varphi\le C\eta_{L_1}$. By the choice of $L_1$ and Lemma~\ref{lem:power-selected-pair}, $n\eta_{L_1}/(n\delta_n^2/\sqrt J)^2\asymp n/\{J(\log n)^2\}\to\infty$. Together with \eqref{eq:upper-canonical-low-cover}, this gives $\eta_{L_1}^{-d_{\mathrm R}/p_{\mathrm R}}=o(n\eta_{L_1})$. For each fixed bracket, apply the one-sided Bernstein inequality in \citet[Proposition~2.14, p.~31]{wainwright2019HighDimensionalStatistics} to the independent indicators $D_\varphi(Z_i)$. We obtain
\[
 \mathbb P\!\left\{(\mathbb P_n-\mathbb P)D_\varphi\ge\eta_{L_1}\right\}
 \le\exp\!\left\{-\frac{n\eta_{L_1}^2}
 {2(\mathbb ED_\varphi^2+\eta_{L_1}/3)}\right\}
 \le e^{-cn\eta_{L_1}}.
\]
Functions in the same node of $\mathfrak T_{L_1}$ have the same $D_\varphi$. By Lemma~\ref{lem:power-nested-brackets}, there are at most $\exp(C\eta_{L_1}^{-d_{\mathrm R}/p_{\mathrm R}})$ distinct brackets. The bound $\mathbb ED_\varphi\le C\eta_{L_1}$ and a union bound therefore give, for a sufficiently large constant $C$,
\begin{equation}\label{eq:upper-canonical-low-band}
 \mathbb P\!\left\{\sup_\varphi\mathbb P_nD_\varphi>C\eta_{L_1}\right\}
 \le\exp\!\left\{C\eta_{L_1}^{-d_{\mathrm R}/p_{\mathrm R}}-cn\eta_{L_1}\right\}
 \to0,
\end{equation}
where the convergence follows from $\eta_{L_1}^{-d_{\mathrm R}/p_{\mathrm R}}=o(n\eta_{L_1})$ and $n\eta_{L_1}\to\infty$. Hence $\sup_\varphi\mathbb P_nD_\varphi\le C\eta_{L_1}$ with probability tending to one.

Since $\ell_{L_1}(\varphi)\le\varphi\le u_{L_1}(\varphi)$, we have $0\le\rho(Z_i,\varphi)-\rho(Z_i,\ell_{L_1}(\varphi))\le D_\varphi(Z_i)$. Taking the supremum over unit vectors in the second inequality of \eqref{eq:upper-band} gives $\|\mathbb E[A_{J,K}\widetilde b^K(W)\{\rho(Z,\varphi)-\rho(Z,\ell_{L_1}(\varphi))\}]\|\le C\eta_{L_1}$. The definition of $\xi_i$ and the triangle inequality, together with $\|A_{J,K}\widetilde b^K(W_i)\|\le C\sqrt J$, therefore give $\|\xi_i(\varphi)-\xi_i(\ell_{L_1}(\varphi))\|\le C\sqrt J D_\varphi(Z_i)+C\eta_{L_1}$. Expanding
\[
 \|\xi_i(\varphi)\|^2-\|\xi_i(\ell_{L_1}(\varphi))\|^2
 =2\xi_i(\ell_{L_1}(\varphi))'\{\xi_i(\varphi)-\xi_i(\ell_{L_1}(\varphi))\}
  +\|\xi_i(\varphi)-\xi_i(\ell_{L_1}(\varphi))\|^2
\]
and using $\|\xi_i(\ell_{L_1}(\varphi))\|\le C\sqrt J$, $D_\varphi^2=D_\varphi$, and $\eta_{L_1}\le1$ yields
\begin{align}
 &\sup_\varphi\frac1{n\sqrt J}\left|\sum_{i=1}^n
 \{\|\xi_i(\varphi)\|^2-\|\xi_i(\ell_{L_1}(\varphi))\|^2\}\right|\notag \\
 &\quad\le C\sqrt J\left(\sup_\varphi\mathbb P_nD_\varphi+\eta_{L_1}\right)
 \le C\sqrt J\eta_{L_1}=o\!\left(\frac{n\delta_n^2}{\sqrt J}\right),
\label{eq:upper-canonical-low-diagonal}
\end{align}
where the second inequality holds with probability tending to one by \eqref{eq:upper-canonical-low-band}, and $J\eta_{L_1}/(n\delta_n^2)\asymp n\delta_n^2/\{J(\log n)^2\}\to0$ by the choice of $L_1$.
Substituting the bounds in \eqref{eq:upper-canonical-low-squared-norms} and \eqref{eq:upper-canonical-low-diagonal} into \eqref{eq:upper-canonical-low-difference} gives
\[
 \sup_\varphi|U_{J,K}(\varphi)-U_{J,K}(\ell_{L_1}(\varphi))|
 =o_{\mathbb P}\!\left(\frac{n\delta_n^2}{\sqrt J}\right).
\]
Finally, \eqref{eq:upper-canonical-low-endpoints} and the triangle inequality give
\[
 \sup_\varphi|U_{J,K}(\varphi)|
 \le\sup_\varphi|U_{J,K}(\ell_{L_1}(\varphi))|
    +\sup_\varphi|U_{J,K}(\varphi)-U_{J,K}(\ell_{L_1}(\varphi))|
 =o_{\mathbb P}\!\left(\frac{n\delta_n^2}{\sqrt J}\right).
\]
This proves \eqref{eq:upper-canonical} uniformly over $\mathbb P\in\mathcal P_1(M\delta_n/c_W)$.
\end{proof}

\begin{proof}[Proof of Lemma~\ref{lem:power-quadratic-lower} for $p_{\mathrm R}/d_{\mathrm R}>1$]
Take $(J,K)$ as defined in Lemma~\ref{lem:power-selected-pair} and the brackets $[\ell_k(\varphi),u_k(\varphi)]$ of Lemma~\ref{lem:power-nested-brackets}. In what follows, $\varphi$ ranges over $\mathcal H_{0,J_{\mathrm R}}$. For the suprema over $f$, we also include all bracket endpoints.

\paragraph{Step 1. Decomposition of $U_{J,K}(\varphi)$ and choice of $L_1$.}
Choose $L_1$ so that $\eta_{L_1}=2^{-L_1}\asymp\sqrt{n/J}\,\delta_n^2/\log n$. Since $p_{\mathrm R}/d_{\mathrm R}>p_w/d_w$, Step~3.1 of the proof of Lemma~\ref{lem:power-moment-fluctuation} gives $\sqrt{n/J}\,\delta_n^2/\log n=\epsilon_n=o(\delta_n)$. Hence $\eta_{L_1}\to0$. For every $\varphi\in\mathcal H_{0,J_{\mathrm R}}$, telescoping along $\ell_k(\varphi)$, $0\le k\le L_1$, gives
\begin{equation}\label{eq:upper-canonical-telescope}
 U_{J,K}(\varphi)
 =U_{J,K}(\varphi)-U_{J,K}(\ell_{L_1}(\varphi))+U_{J,K}(\ell_0(\varphi))+\sum_{k=1}^{L_1}\{U_{J,K}(\ell_k(\varphi))-U_{J,K}(\ell_{k-1}(\varphi))\}.
\end{equation}
We first bound $U_{J,K}(\varphi)-U_{J,K}(\ell_{L_1}(\varphi))$ from below. Step 2 will show that it is at least $-C\eta_{L_1}\sqrt{n\log n}$. The choice of $L_1$ gives $\eta_{L_1}\sqrt{n\log n}\asymp n\delta_n^2/\sqrt{J\log n}=o(n\delta_n^2/\sqrt J)$. We then control $|U_{J,K}(\ell_0(\varphi))|$ and the sum in \eqref{eq:upper-canonical-telescope}.

\paragraph{Step 2. A lower bound for $U_{J,K}(\varphi)-U_{J,K}(\ell_{L_1}(\varphi))$.}
For every $\varphi\in\mathcal H_{0,J_{\mathrm R}}$, expanding the difference of the two U-statistics gives
\begin{align}
 &n\tau(1-\tau)\sqrt J\{U_{J,K}(\varphi)-U_{J,K}(\ell_{L_1}(\varphi))\}=2\sum_{i\neq k}\{\xi_i(\varphi)-\xi_i(\ell_{L_1}(\varphi))\}'\xi_k(\ell_{L_1}(\varphi))\notag \\
 &\qquad+\sum_{i\neq k}\{\xi_i(\varphi)-\xi_i(\ell_{L_1}(\varphi))\}'\{\xi_k(\varphi)-\xi_k(\ell_{L_1}(\varphi))\},
\label{eq:upper-canonical-terminal-expansion}
\end{align}
where the factor $2$ follows by interchanging $i$ and $k$ in one of the two sums of cross products. Since \eqref{eq:upper-canonical} only concerns the negative part of $U_{J,K}(\varphi)$, we bound the cross term in \eqref{eq:upper-canonical-terminal-expansion} in absolute value and the quadratic term from below. For the cross term, recall that
\[
 \xi_i(\varphi)-\xi_i(\ell_{L_1}(\varphi))
 =A_{J,K}\widetilde b^K(W_i)\{\rho(Z_i,\varphi)-\rho(Z_i,\ell_{L_1}(\varphi))\}-\{\mu^\circ_{J,K}(\varphi)-\mu^\circ_{J,K}(\ell_{L_1}(\varphi))\}.
\]
It follows that
\begin{align}
 &\sum_{i\neq k}\{\xi_i(\varphi)-\xi_i(\ell_{L_1}(\varphi))\}'\xi_k(\ell_{L_1}(\varphi))\notag \\
 &\quad=\sum_{i=1}^n\{\rho(Z_i,\varphi)-\rho(Z_i,\ell_{L_1}(\varphi))\}
   \widetilde b^K(W_i)'A_{J,K}'\sum_{k\neq i}\xi_k(\ell_{L_1}(\varphi))\notag \\
 &\qquad-(n-1)\{\mu^\circ_{J,K}(\varphi)-\mu^\circ_{J,K}(\ell_{L_1}(\varphi))\}'
   \sum_{k=1}^n\xi_k(\ell_{L_1}(\varphi)).
\label{eq:upper-canonical-cross-product}
\end{align}

\smallskip\noindent\textbf{Step 2.1. Bounds for $\sum_{k\neq i}\xi_k(f)$ and $\sum_{i=1}^n\xi_i(f)$.}
To control the two sums of $\xi_k(\ell_{L_1}(\varphi))$ in \eqref{eq:upper-canonical-cross-product}, we establish \eqref{eq:upper-canonical-directions} uniformly over $f$ in $\mathcal H_{0,J_{\mathrm R}}$ and all bracket endpoints and then take $f=\ell_{L_1}(\varphi)$. For a deterministic unit vector $v\in\mathbb R^J$, $\|A_{J,K}'v\|=1$. Apply Lemma~\ref{lem:weighted-threshold-dyadic}(i) with $L=K$, $q^L=\widetilde b^K$, direction $A_{J,K}'v$, and $t=C_0\log n$.\footnote{By Lemma~\ref{lem:power-nested-brackets}, adjoining the countable bracket endpoints to $\mathcal H_{0,J_{\mathrm R}}$ preserves the entropy bound and pointwise measurability. Lemma~\ref{lem:weighted-threshold-dyadic} therefore also applies to the enlarged class.} Since $p_{\mathrm R}/d_{\mathrm R}>1$, $K\asymp J$, and $\log(2K)\lesssim\log n$, multiplying the bound by $n$ gives, with probability at least $1-n^{-C_0}$,
\begin{equation}\label{eq:upper-canonical-fixed-direction}
 \sup_f\left|\sum_{i=1}^n v'\xi_i(f)\right|
 \le C\{\sqrt{n\log n}+\sqrt J\log n\}.
\end{equation}
Fix $i\le n$ and condition on $Z_i$. When $A_{J,K}\widetilde b^K(W_i)\ne0$, take $v=A_{J,K}\widetilde b^K(W_i)/\|A_{J,K}\widetilde b^K(W_i)\|$. Conditional on $Z_i$, $v$ is a fixed unit vector and the observations $Z_k$, $k\ne i$, remain independent with law $\mathbb P$. Applying the argument for \eqref{eq:upper-canonical-fixed-direction} to these $n-1$ observations with $t=C_0\log n$, we obtain
\begin{equation}\label{eq:upper-canonical-leave-one-out-conditional}
 \mathbb P\!\left\{
 \sup_f\frac{\left|\widetilde b^K(W_i)'A_{J,K}'\sum_{k\ne i}\xi_k(f)\right|}
 {\|A_{J,K}\widetilde b^K(W_i)\|}
 >C\{\sqrt{n\log n}+\sqrt J\log n\}\,\middle|\,Z_i
 \right\}\le n^{-C_0}.
\end{equation}
When $A_{J,K}\widetilde b^K(W_i)=0$, we set the ratios in \eqref{eq:upper-canonical-leave-one-out-conditional}--\eqref{eq:upper-canonical-directions} to zero, so \eqref{eq:upper-canonical-leave-one-out-conditional} also holds. A union bound over $i$ and the law of total expectation now give
\begin{align}
 &\mathbb P\!\left\{
 \max_{i\le n}\sup_f\frac{\left|\widetilde b^K(W_i)'A_{J,K}'\sum_{k\ne i}\xi_k(f)\right|}
 {\|A_{J,K}\widetilde b^K(W_i)\|}
 >C\{\sqrt{n\log n}+\sqrt J\log n\}\right\}\notag \\
 &\quad\le\sum_{i=1}^n\mathbb E\!\left[\mathbb P\!\left\{
 \sup_f\frac{\left|\widetilde b^K(W_i)'A_{J,K}'\sum_{k\ne i}\xi_k(f)\right|}
 {\|A_{J,K}\widetilde b^K(W_i)\|}
 >C\{\sqrt{n\log n}+\sqrt J\log n\}\,\middle|\,Z_i\right\}\right]\notag \\
 &\quad\le\sum_{i=1}^n n^{-C_0}=n^{1-C_0},
\label{eq:upper-canonical-leave-one-out-union}
\end{align}
where the second inequality uses \eqref{eq:upper-canonical-leave-one-out-conditional}.

Take $v$ successively equal to the $J$ coordinate vectors of $\mathbb R^J$. By a union bound, \eqref{eq:upper-canonical-fixed-direction} holds simultaneously for all $J$ coordinates of $\sum_{i=1}^n\xi_i(f)$ with probability at least $1-Jn^{-C_0}$. Since the Euclidean norm is at most $\sqrt J$ times the largest absolute coordinate and $J<n$ eventually, combining \eqref{eq:upper-canonical-fixed-direction} and \eqref{eq:upper-canonical-leave-one-out-union} gives, for fixed $C_0>2$, with probability at least $1-(n+J)n^{-C_0}=1-o(1)$ uniformly over $\mathbb P\in\mathcal P_1(M\delta_n/c_W)$,
\begin{align}
 \max_{i\le n}\sup_f\left|\frac{\widetilde b^K(W_i)'A_{J,K}'}{\|A_{J,K}\widetilde b^K(W_i)\|}
                 \sum_{k\neq i}\xi_k(f)\right|
 &\le C\{\sqrt{n\log n}+\sqrt J\log n\},\notag \\
 \sup_f\left\|\sum_{i=1}^n\xi_i(f)\right\|
 &\le C\sqrt J\{\sqrt{n\log n}+\sqrt J\log n\}.
\label{eq:upper-canonical-directions}
\end{align}

\smallskip\noindent\textbf{Step 2.2. A bound for the cross term in \eqref{eq:upper-canonical-terminal-expansion}.}
We now apply \eqref{eq:upper-canonical-directions} to the two terms on the right-hand side of \eqref{eq:upper-canonical-cross-product}. For $\varphi\in\mathcal H_{0,J_{\mathrm R}}$, put $D_\varphi(Z)=\mathds{1}\{\ell_{L_1}(\varphi)(X)<Y\le u_{L_1}(\varphi)(X)\}$. Then $0\le\rho(Z,\varphi)-\rho(Z,\ell_{L_1}(\varphi))\le D_\varphi(Z)$. We first bound $\sup_{\varphi\in\mathcal H_{0,J_{\mathrm R}}}\sum_{i=1}^nD_\varphi(Z_i)$ to control the first term in \eqref{eq:upper-canonical-cross-product}. Since $D_\varphi$ is an indicator, Assumption~\ref{ass:sampling_density} gives $\mathbb ED_\varphi^2=\mathbb ED_\varphi\le\bar f\eta_{L_1}$. For each fixed bracket, Bernstein's inequality \citep[Proposition~2.14, p.~31]{wainwright2019HighDimensionalStatistics} therefore gives $\mathbb P\{\sum_{i=1}^nD_\varphi(Z_i)>Cn\eta_{L_1}\}\le e^{-cn\eta_{L_1}}$ for a sufficiently large $C$.

By Lemma~\ref{lem:power-nested-brackets}, $\mathfrak T_{L_1}$ has at most $\exp(C\eta_{L_1}^{-d_{\mathrm R}/p_{\mathrm R}})$ nodes. Since $D_\varphi$ is the same for all functions in each node, it suffices to verify $\eta_{L_1}^{-d_{\mathrm R}/p_{\mathrm R}}=o(n\eta_{L_1})$ to apply a union bound over $\mathfrak T_{L_1}$.
Since $n\delta_n^{2+d_{\mathrm R}/p_{\mathrm R}}\ge1$ and $J\asymp\delta_n^{-d_w/p_w}$, we have $\eta_{L_1}\asymp\sqrt{n/J}\,\delta_n^2/\log n\gtrsim\delta_n^{1+(d_w/p_w-d_{\mathrm R}/p_{\mathrm R})/2}/\log n$. Raising the lower bound on $\eta_{L_1}$ to the power $-d_{\mathrm R}/p_{\mathrm R}$ and dividing by $J$ gives
\begin{equation}\label{eq:upper-canonical-end-entropy}
 \frac{\eta_{L_1}^{-d_{\mathrm R}/p_{\mathrm R}}}{J}
 \lesssim(\log n)^{d_{\mathrm R}/p_{\mathrm R}}
 \delta_n^{(1-d_{\mathrm R}/(2p_{\mathrm R}))(d_w/p_w-d_{\mathrm R}/p_{\mathrm R})}
 \to0,
\end{equation}
where the convergence follows since $\delta_n$ tends to zero at a polynomial rate and both factors in its exponent are positive by $p_{\mathrm R}/d_{\mathrm R}>\max\{1,p_w/d_w\}$.
Moreover, $n\eta_{L_1}/J\asymp(n\delta_n^2/\sqrt J)\{\sqrt n/(J\log n)\}\to\infty$ by Lemma~\ref{lem:power-selected-pair}(iii)--(iv).
Dividing \eqref{eq:upper-canonical-end-entropy} by $n\eta_{L_1}/J\to\infty$ gives $\eta_{L_1}^{-d_{\mathrm R}/p_{\mathrm R}}/(n\eta_{L_1})\to0$. Since $n\eta_{L_1}\to\infty$, a union bound therefore gives
\begin{equation}\label{eq:upper-canonical-final-band}
 \sup_{\varphi\in\mathcal H_{0,J_{\mathrm R}}}\sum_{i=1}^nD_\varphi(Z_i)\le Cn\eta_{L_1}
\end{equation}
with probability at least $1-\exp(C\eta_{L_1}^{-d_{\mathrm R}/p_{\mathrm R}}-cn\eta_{L_1})=1-o(1)$.

Applying the first inequality in \eqref{eq:upper-canonical-directions} with $f=\ell_{L_1}(\varphi)$ and using $0\le\rho(Z_i,\varphi)-\rho(Z_i,\ell_{L_1}(\varphi))\le D_\varphi(Z_i)$ give
\begin{align*}
 &\left|\sum_{i=1}^n\{\rho(Z_i,\varphi)-\rho(Z_i,\ell_{L_1}(\varphi))\}
   \widetilde b^K(W_i)'A_{J,K}'\sum_{k\neq i}\xi_k(\ell_{L_1}(\varphi))\right|\\
 &\quad\le C\{\sqrt{n\log n}+\sqrt J\log n\}
       \sum_{i=1}^nD_\varphi(Z_i)\|A_{J,K}\widetilde b^K(W_i)\|\\
 &\quad\le Cn\eta_{L_1}\sqrt J\{\sqrt{n\log n}+\sqrt J\log n\},
\end{align*}
where the second inequality uses \eqref{eq:upper-canonical-final-band} and $\|A_{J,K}\widetilde b^K(W_i)\|\le C\sqrt J$. For the second term in \eqref{eq:upper-canonical-cross-product}, taking the supremum over unit vectors in the second inequality of \eqref{eq:upper-band} gives $\|\mu^\circ_{J,K}(\varphi)-\mu^\circ_{J,K}(\ell_{L_1}(\varphi))\|\le C\eta_{L_1}$. Applying the second inequality in \eqref{eq:upper-canonical-directions} with $f=\ell_{L_1}(\varphi)$ therefore gives
\[
 \left|(n-1)\{\mu^\circ_{J,K}(\varphi)-\mu^\circ_{J,K}(\ell_{L_1}(\varphi))\}'\sum_{k=1}^n\xi_k(\ell_{L_1}(\varphi))\right|\le Cn\eta_{L_1}\sqrt J\{\sqrt{n\log n}+\sqrt J\log n\}.
\]
Applying the triangle inequality to \eqref{eq:upper-canonical-cross-product} and multiplying by $2/\{n\tau(1-\tau)\sqrt J\}$, we obtain
\begin{equation}\label{eq:upper-canonical-terminal-cross}
 \frac{2\left|\sum_{i\neq k}\{\xi_i(\varphi)-\xi_i(\ell_{L_1}(\varphi))\}'\xi_k(\ell_{L_1}(\varphi))\right|}{n\tau(1-\tau)\sqrt J}
 \le C\eta_{L_1}\{\sqrt{n\log n}+\sqrt J\log n\}.
\end{equation}

\smallskip\noindent\textbf{Step 2.3. A lower bound for the quadratic term in \eqref{eq:upper-canonical-terminal-expansion}.}
The definition of $\xi_i$, the bound $0\le\rho(Z_i,\varphi)-\rho(Z_i,\ell_{L_1}(\varphi))\le D_\varphi(Z_i)$, and \eqref{eq:upper-band} give $\|\xi_i(\varphi)-\xi_i(\ell_{L_1}(\varphi))\|\le C\sqrt J D_\varphi(Z_i)+C\eta_{L_1}$. Expanding the squared norm and using $D_\varphi^2=D_\varphi$ therefore give
\begin{align}
 &\sum_{i\neq k}\{\xi_i(\varphi)-\xi_i(\ell_{L_1}(\varphi))\}'\{\xi_k(\varphi)-\xi_k(\ell_{L_1}(\varphi))\}\notag \\
 &\quad=\left\|\sum_{i=1}^n\{\xi_i(\varphi)-\xi_i(\ell_{L_1}(\varphi))\}\right\|^2
       -\sum_{i=1}^n\|\xi_i(\varphi)-\xi_i(\ell_{L_1}(\varphi))\|^2\notag \\
 &\quad\ge-CJ\sum_{i=1}^nD_\varphi(Z_i)-Cn\eta_{L_1}^2
 \ge-CnJ\eta_{L_1}-Cn\eta_{L_1}^2,
\label{eq:upper-canonical-terminal-quadratic}
\end{align}
where the final inequality uses \eqref{eq:upper-canonical-final-band}. Thus \eqref{eq:upper-canonical-terminal-quadratic} bounds the quadratic term in \eqref{eq:upper-canonical-terminal-expansion}, divided by $n\tau(1-\tau)\sqrt J$, below by $-C\sqrt J\eta_{L_1}-C\eta_{L_1}^2/\sqrt J$.
Lemma~\ref{lem:power-selected-pair} gives $\sqrt J\log n=o(\sqrt{n\log n})$, and $\eta_{L_1}\to0$ gives $\eta_{L_1}^2/\sqrt J=o(\eta_{L_1}\sqrt{n\log n})$. Substituting \eqref{eq:upper-canonical-terminal-cross} and \eqref{eq:upper-canonical-terminal-quadratic} into \eqref{eq:upper-canonical-terminal-expansion} thus gives, simultaneously over $\varphi\in\mathcal H_{0,J_{\mathrm R}}$,
\begin{equation}\label{eq:upper-canonical-terminal}
 U_{J,K}(\varphi)
 \ge U_{J,K}(\ell_{L_1}(\varphi))-C\eta_{L_1}\sqrt{n\log n}\ge U_{J,K}(\ell_{L_1}(\varphi))-\frac{Cn\delta_n^2}{\sqrt{J\log n}}
\end{equation}
with probability tending to one, where the second inequality uses the choice of $L_1$.

\paragraph{Step 3. Bounds for $U_{J,K}(\ell_0(\varphi))$ and $U_{J,K}(\ell_k(\varphi))-U_{J,K}(\ell_{k-1}(\varphi))$.}
By \eqref{eq:upper-canonical-telescope}, to control $U_{J,K}(\ell_{L_1}(\varphi))$ it remains to bound $|U_{J,K}(\ell_0(\varphi))|$ and $\sum_{k=1}^{L_1}|U_{J,K}(\ell_k(\varphi))-U_{J,K}(\ell_{k-1}(\varphi))|$. We first bound one difference. Fix $1\le k\le L_1$ and a pair $(f,\ell)=(\ell_k(\varphi),\ell_{k-1}(\varphi))$. Put $\eta=\eta_{k-1}=2\eta_k$. Lemma~\ref{lem:power-nested-brackets} gives $\ell\le f$ and $\|f-\ell\|_\infty\le\eta$.
For $z=(y,x,w)$, write $\xi(z,f)=A_{J,K}\widetilde b^K(w)\rho(z,f)-\mu^\circ_{J,K}(f)$, so that $\xi(Z_i,f)=\xi_i(f)$, and put $\Delta(z)=\xi(z,f)-\xi(z,\ell)$. Dividing $\xi(z_1,f)'\xi(z_2,f)-\xi(z_1,\ell)'\xi(z_2,\ell)$ by $\tau(1-\tau)\sqrt J$ and expanding, we obtain the kernel
\[
 H(z_1,z_2)=\frac{\Delta(z_1)'\xi(z_2,\ell)+\xi(z_1,\ell)'\Delta(z_2)+
                         \Delta(z_1)'\Delta(z_2)}{\tau(1-\tau)\sqrt J}.
\]
The function $H$ is symmetric. For independent $Z_1,Z_2$ with law $\mathbb P$, $\mathbb E\xi(Z_2,\ell)=\mathbb E\Delta(Z_2)=0$ gives $\mathbb E[H(Z_1,Z_2)\mid Z_1]=0$. Moreover, $U_{J,K}(f)-U_{J,K}(\ell)=n^{-1}\sum_{i\neq j}H(Z_i,Z_j)$. To apply \citet[Theorem~3.4.8]{gine2015Mathematical} to $n^{-1}\sum_{i\neq j}H(Z_i,Z_j)$, we need bounds on $\mathbb EH(Z_1,Z_2)^2$, on $|\mathbb E[H(Z_1,Z_2)a(Z_1)b(Z_2)]|$ uniformly over $\mathbb E[a(Z_1)^2],\mathbb E[b(Z_2)^2]\le1$, and on $\sup_z\mathbb EH(z,Z)^2$ and $\|H\|_\infty$.

Since $\ell\le f$ and $\|f-\ell\|_\infty\le\eta$, \eqref{eq:upper-band} gives $\|\operatorname{Cov}(\Delta(Z))\|\le C\eta$ and $\operatorname{tr}\{\operatorname{Cov}(\Delta(Z))\}\le CJ\eta$. Orthonormality of $A_{J,K}\widetilde b^K$ and $|\rho(Z,\ell)|\le1$ give $\|\operatorname{Cov}(\xi(Z,\ell))\|\le1$. Independence and centering yield
\[
 \mathbb E[(\Delta(Z_1)'\xi(Z_2,\ell))^2]
 =\operatorname{tr}\{\operatorname{Cov}(\Delta(Z_1))\operatorname{Cov}(\xi(Z_2,\ell))\}
 \le CJ\eta.
\]
Interchanging $Z_1$ and $Z_2$ gives $\mathbb E[(\xi(Z_1,\ell)'\Delta(Z_2))^2]\le CJ\eta$. By independence, $\mathbb E[(\Delta(Z_1)'\Delta(Z_2))^2]$ equals $\operatorname{tr}\{\operatorname{Cov}(\Delta(Z))^2\}$ and is at most $CJ\eta^2$. By the definition of $H$ and $\eta\le1$, we obtain $\mathbb EH(Z_1,Z_2)^2\le C\eta$.
For $\mathbb E[a(Z_1)^2]\le1$ and $\mathbb E[b(Z_2)^2]\le1$, Cauchy--Schwarz and the covariance bounds give $\|\mathbb E[\Delta(Z_1)a(Z_1)]\|\le C\sqrt\eta$ and $\|\mathbb E[\xi(Z_2,\ell)b(Z_2)]\|\le1$. Factoring the expectations over $Z_1$ and $Z_2$ in each of the three summands of $H$ yields $|\mathbb E[H(Z_1,Z_2)a(Z_1)b(Z_2)]|\le C(\sqrt\eta+\eta)/\sqrt J\le C\sqrt{\eta/J}$.
For fixed $z$, $\|\operatorname{Cov}(\Delta(Z))\|\le C\eta$, $\|\operatorname{Cov}(\xi(Z,\ell))\|\le1$, and $\|\Delta(z)\|+\|\xi(z,\ell)\|\le C\sqrt J$ give
\[
 \mathbb EH(z,Z)^2
 \le\frac C J\bigl\{\|\Delta(z)\|^2+\eta\|\xi(z,\ell)\|^2+\eta\|\Delta(z)\|^2\bigr\}
 \le C.
\]
The pointwise bounds on $\Delta$ and $\xi(\cdot,\ell)$ also give $\|H\|_\infty\le C\sqrt J$.
Apply \citet[Theorem~3.4.8]{gine2015Mathematical} to $(2/n)\sum_{i<j}H(Z_i,Z_j)=U_{J,K}(f)-U_{J,K}(\ell)$ and its negative. For every $u>0$, we obtain
\begin{equation}\label{eq:upper-canonical-increment}
 \mathbb P\!\left\{|U_{J,K}(f)-U_{J,K}(\ell)|>
 C\left(\sqrt{\eta u}+\frac{\sqrt\eta\,u}{\sqrt J}
          +\frac{u^{3/2}}{\sqrt n}+\frac{\sqrt J\,u^2}{n}\right)\right\}
 \le2e^{1-u}.
\end{equation}

We next apply \eqref{eq:upper-canonical-increment} simultaneously to all $(f,\ell)=(\ell_k(\varphi),\ell_{k-1}(\varphi))$ and $1\le k\le L_1$. Lemma~\ref{lem:power-nested-brackets} gives at most $\exp(C\eta_k^{-d_{\mathrm R}/p_{\mathrm R}})$ such pairs at level $k$, since each node of $\mathfrak T_k$ has exactly one parent in $\mathfrak T_{k-1}$. Fix $x\ge1$ and take $C_1$ sufficiently large. For $1\le k\le L_1$, let $t_k=C_1x(1+\eta_k^{-d_{\mathrm R}/p_{\mathrm R}})$ and take $u=t_k$ in \eqref{eq:upper-canonical-increment}. Since $\eta_k=2^{-k}$, \eqref{eq:upper-canonical-end-entropy} gives $\max_{1\le k\le L_1}t_k=t_{L_1}=o(J)$. By Lemma~\ref{lem:power-selected-pair}(iv), $Jt_{L_1}/n=o(J^2/n)=o(1)$. Thus, uniformly over $1\le k\le L_1$, we have $\sqrt\eta\,t_k/\sqrt J=o(\sqrt{\eta t_k})$ and $\sqrt J\,t_k^2/n=o(t_k^{3/2}/\sqrt n)$.

For each fixed $x\ge1$ and all sufficiently large $n$, \eqref{eq:upper-canonical-increment} and a union bound over all pairs $(f,\ell)$ and levels $1\le k\le L_1$ give $|U_{J,K}(f)-U_{J,K}(\ell)|\le C\{\sqrt{\eta t_k}+t_k^{3/2}/\sqrt n\}$ simultaneously for all such pairs with probability at least
\[
 1-\sum_{k=1}^{L_1}2\exp\!\left\{1+C\eta_k^{-d_{\mathrm R}/p_{\mathrm R}}-t_k\right\}
 \ge 1-Ce^{-cx}\sum_{k=1}^{L_1}\exp\!\left(-c2^{k d_{\mathrm R}/p_{\mathrm R}}\right)
 \ge 1-Ce^{-cx},
\]
where the first inequality follows from the choice of $t_k$ and $x\ge1$, and the second uses $\sum_{k=1}^\infty\exp(-c2^{k d_{\mathrm R}/p_{\mathrm R}})<\infty$. On this event, using $\eta=2\eta_k$ and $t_k\le2C_1x\eta_k^{-d_{\mathrm R}/p_{\mathrm R}}$, we obtain
\begin{equation}\label{eq:upper-canonical-level}
 \sup_{\varphi\in\mathcal H_{0,J_{\mathrm R}}}
 |U_{J,K}(\ell_k(\varphi))-U_{J,K}(\ell_{k-1}(\varphi))|
 \le C\left\{\sqrt x\,\eta_k^{(1-d_{\mathrm R}/p_{\mathrm R})/2}
       +\frac{x^{3/2}}{\sqrt n}\eta_k^{-3d_{\mathrm R}/(2p_{\mathrm R})}\right\}
\end{equation}
simultaneously for $1\le k\le L_1$.
Summing \eqref{eq:upper-canonical-level} over $k$ gives, with the same probability,
\begin{align}
 &\sum_{k=1}^{L_1}\sup_{\varphi\in\mathcal H_{0,J_{\mathrm R}}}
 |U_{J,K}(\ell_k(\varphi))-U_{J,K}(\ell_{k-1}(\varphi))|\le C\sqrt x\sum_{k=1}^{L_1}\eta_k^{(1-d_{\mathrm R}/p_{\mathrm R})/2}
       +\frac{Cx^{3/2}}{\sqrt n}\sum_{k=1}^{L_1}\eta_k^{-3d_{\mathrm R}/(2p_{\mathrm R})}\notag \\
 &\quad\le C\left\{\sqrt x+
       \frac{x^{3/2}}{\sqrt n}\eta_{L_1}^{-3d_{\mathrm R}/(2p_{\mathrm R})}\right\},
\label{eq:upper-canonical-increment-sum}
\end{align}
where $p_{\mathrm R}/d_{\mathrm R}>1$ makes the first geometric sum bounded, and $\eta_k=2^{-k}$ bounds the second by a constant times $\eta_{L_1}^{-3d_{\mathrm R}/(2p_{\mathrm R})}$.

It remains to bound $|U_{J,K}(\ell_0(\varphi))|$. By Lemma~\ref{lem:power-nested-brackets}, there are at most $\exp(C)$ distinct lower endpoints at level $0$, so a second moment bound suffices. Fix $f=\ell_0(\varphi)$. In the expansion of $\mathbb E[U_{J,K}(f)^2]$, consider the product of $\xi_{i_1}(f)'\xi_{k_1}(f)$ and $\xi_{i_2}(f)'\xi_{k_2}(f)$ with $i_1\ne k_1$ and $i_2\ne k_2$. If an index occurs only once, conditioning on all other observations gives expectation zero since $\mathbb E\xi_i(f)=0$ for every $i$. Hence for each of the $n(n-1)$ ordered pairs $(i_1,k_1)$, only $(i_2,k_2)=(i_1,k_1)$ and $(i_2,k_2)=(k_1,i_1)$ contribute. Both products equal $\{\xi_{i_1}(f)'\xi_{k_1}(f)\}^2$. Conditioning on $Z_1$ gives $\mathbb E[\{\xi_1(f)'\xi_2(f)\}^2\mid Z_1]=\xi_1(f)'\operatorname{Cov}(\xi(Z,f))\xi_1(f)$. Taking expectations over $Z_1$ and summing over the $2n(n-1)$ ordered pairs of summands, we obtain
\[
 \mathbb E[U_{J,K}(f)^2]
 =\frac{2(n-1)}{n\tau^2(1-\tau)^2J}
 \mathbb E[\{\xi_1(f)'\xi_2(f)\}^2]
 =\frac{2(n-1)\operatorname{tr}\{\operatorname{Cov}(\xi(Z,f))^2\}}{n\tau^2(1-\tau)^2J}
 \le C,
\]
where $\operatorname{tr}\{\operatorname{Cov}(\xi(Z,f))^2\}\le J\|\operatorname{Cov}(\xi(Z,f))\|^2\le J$. Indeed, for every unit vector $v$, $|\rho(Z,f)|\le1$ and orthonormality give $\mathbb E[(v'\xi(Z,f))^2]\le\mathbb E[(v'A_{J,K}\widetilde b^K(W))^2]=1$. Applying Markov's inequality to $U_{J,K}(f)^2$ for each lower endpoint $f$ at level $0$ and taking a union bound, we obtain, for $x\ge1$,
\[
 \mathbb P\left\{\sup_{\varphi\in\mathcal H_{0,J_{\mathrm R}}}|U_{J,K}(\ell_0(\varphi))|>x\right\}
 \le |\mathfrak T_0|\,C/x^2\lesssim x^{-2}.
\]
Thus $\sup_{\varphi\in\mathcal H_{0,J_{\mathrm R}}}|U_{J,K}(\ell_0(\varphi))|=O_{\mathbb P}(1)$. Combining the bound for $|U_{J,K}(\ell_0(\varphi))|$ with \eqref{eq:upper-canonical-increment-sum} and \eqref{eq:upper-canonical-telescope}, we have
\begin{equation}\label{eq:upper-canonical-chain}
 \sup_{\varphi\in\mathcal H_{0,J_{\mathrm R}}}|U_{J,K}(\ell_{L_1}(\varphi))|
 =O_{\mathbb P}\left(1+
       \frac{\eta_{L_1}^{-3d_{\mathrm R}/(2p_{\mathrm R})}}{\sqrt n}\right).
\end{equation}

\paragraph{Step 4. Comparison with $n\delta_n^2/\sqrt J$.}
We divide $n^{-1/2}\eta_{L_1}^{-3d_{\mathrm R}/(2p_{\mathrm R})}$ in \eqref{eq:upper-canonical-chain} by $n\delta_n^2/\sqrt J$. The choice of $L_1$, $n\delta_n^{2+d_{\mathrm R}/p_{\mathrm R}}\ge1$, and $J\asymp\delta_n^{-d_w/p_w}$ give
\begin{align}
 \frac{n^{-1/2}\eta_{L_1}^{-3d_{\mathrm R}/(2p_{\mathrm R})}}{n\delta_n^2/\sqrt J}
 &\asymp\frac{J^{1/2+3d_{\mathrm R}/(4p_{\mathrm R})}(\log n)^{3d_{\mathrm R}/(2p_{\mathrm R})}}
 {n^{3/2+3d_{\mathrm R}/(4p_{\mathrm R})}\delta_n^{2+3d_{\mathrm R}/p_{\mathrm R}}}\notag \\
 &\lesssim(\log n)^{3d_{\mathrm R}/(2p_{\mathrm R})}
 \delta_n^{1+3d_{\mathrm R}^2/(4p_{\mathrm R}^2)-\{d_w/(4p_w)\}(2+3d_{\mathrm R}/p_{\mathrm R})}
 \to0,
\label{eq:upper-canonical-chain-rate}
\end{align}
where the exponent of $\delta_n$ equals $(3d_{\mathrm R}/p_{\mathrm R}-2)^2/12+(4/3-d_w/p_w)(2+3d_{\mathrm R}/p_{\mathrm R})/4>0$ because $p_w/d_w>3/4$.
Since $n\delta_n^2/\sqrt J\to\infty$ by Lemma~\ref{lem:power-selected-pair}, \eqref{eq:upper-canonical-chain} and \eqref{eq:upper-canonical-chain-rate} give $\sup_{\varphi\in\mathcal H_{0,J_{\mathrm R}}}|U_{J,K}(\ell_{L_1}(\varphi))|=o_{\mathbb P}(n\delta_n^2/\sqrt J)$. On the event in \eqref{eq:upper-canonical-terminal},
\[
 \sup_{\varphi\in\mathcal H_{0,J_{\mathrm R}}}\max\{-U_{J,K}(\varphi),0\}
 \le \sup_{\varphi\in\mathcal H_{0,J_{\mathrm R}}}|U_{J,K}(\ell_{L_1}(\varphi))|
       +\frac{Cn\delta_n^2}{\sqrt{J\log n}}=o_{\mathbb P}(n\delta_n^2/\sqrt J).
\]
This proves \eqref{eq:upper-canonical}.
\end{proof}

\section{Computation of the Restricted Fit\texorpdfstring{ in \eqref{eq:restricted_jk_estimator}}{}}
\label{app:restricted_fit_computation}

\subsection{Regularized sample criterion}

For each candidate pair $(J,K)$ with $K<n$, write the sample criterion in \eqref{eq:restricted_jk_estimator} as
\[
 Q_{J,K}(\varphi)=\left\|\frac1n\sum_{i=1}^n
 \widehat A_{J,K}\widehat G_{b,K}^{-1/2}b^K(W_i)
 \big\{\mathds{1}\{Y_i\le\varphi(X_i)\}-\tau\big\}\right\|^2.
\]
Since $Q_{J,K}(\varphi)$ is piecewise constant in the sieve coefficients, its gradient is zero almost everywhere, which complicates numerical minimization. To facilitate computation, we introduce a small penalty as in \citet{ChenPouzo2012} and approximately minimize the regularized criterion
\begin{equation}\label{eq:regularized_restricted_fit}
 Q_{J,K}(\varphi)+\lambda_n P_n(\varphi),\qquad
 P_n(\varphi)=
 \frac{\operatorname{Var}_n(\varphi(X))+
 |\mathcal X|^{-1}\inf_{\ell\in\mathcal L}\int_{\mathcal X}\{\varphi(x)-\ell(x)\}^2\,dx}
 {\operatorname{Var}_n(Y)}
\end{equation}
over $\varphi\in\mathcal H_{0,J_{\mathrm R}}$, where $\lambda_n\ge0$, $\operatorname{Var}_n(Y)=n^{-1}\sum_{i=1}^n(Y_i-\bar Y)^2$ is the sample variance of $Y$ with $\bar Y=n^{-1}\sum_{i=1}^n Y_i$, $|\mathcal X|=\int_{\mathcal X}dx\in(0,\infty)$, and $\mathcal L=\{x\mapsto a+b'x:a\in\mathbb R,\ b\in\mathbb R^{d_x}\}$ is the class of linear functions with an intercept.
Integration over $\mathcal X$ is with respect to Lebesgue measure for continuous components of $X$ and counting measure for discrete components.\footnote{In the gasoline demand application, we treat only the public transit indicator as discrete when computing the penalty.}
If $\operatorname{Var}_n(Y)=0$, we set $P_n(\varphi)=0$.
The variance term $\operatorname{Var}_n(\varphi(X))$ penalizes dispersion in the fitted values $\varphi(X_i)$. The normalized integral further penalizes departures from linearity by measuring the mean squared deviation of $\varphi$ from its best linear approximation under the uniform distribution on $\mathcal X$. Dividing by $\operatorname{Var}_n(Y)$ makes $P_n(\varphi)$ invariant to the units of the outcome.
The penalty affects the test statistic $\widehat W_n(J,K)$ in \eqref{eq:jk_statistic} only through the restricted fit $\widehat h^{\mathrm R}_{J,K}$.
In our implementation, we set $\lambda_n=9\sqrt{d_x}/n=O(n^{-1})$. As we show in Proposition~\ref{prop:regularized_restricted_fit}, the conclusions of Theorem~\ref{thm:conditional_moment_power} continue to hold with this choice of $\lambda_n$.
For the mean NPIV model, we solve the unpenalized two-stage least squares problem in Step~1 of Section~\ref{subsec:adaptive_npiv_test}.

\subsection{Effect of regularization on size and power}

The following proposition shows that, for $\lambda_n=O(n^{-1})$, using the regularized criterion \eqref{eq:regularized_restricted_fit} preserves the uniform size and power guarantees of Theorem~\ref{thm:conditional_moment_power} at the same separation rate.

\begin{proposition}\label{prop:regularized_restricted_fit}
Under the assumptions of Theorem~\ref{thm:conditional_moment_power}, let $\lambda_n\ge0$ satisfy $\lambda_n=O(n^{-1})$.
For each $(J,K)\in\widehat{\mathcal I}_n$, suppose that the restricted fit $\widehat h^{\mathrm R}_{J,K}\in\mathcal H_{0,J_{\mathrm R}}$ is a measurable function of the sample and approximately minimizes the regularized criterion \eqref{eq:regularized_restricted_fit} in the sense that
$Q_{J,K}(\widehat h^{\mathrm R}_{J,K})+\lambda_n P_n(\widehat h^{\mathrm R}_{J,K})\le Q_{J,K}(\varphi)+\lambda_n P_n(\varphi)+C/n$
for all $\varphi\in\mathcal H_{0,J_{\mathrm R}}$, where $C>0$ is independent of $n$, $J$, and $K$.
Then the uniform size and power conclusions of Theorem~\ref{thm:conditional_moment_power} hold at the same separation rate $\delta_n$.
\end{proposition}

\begin{proof}
By Assumption~\ref{ass:sieve_approximation}(ii), finitely many brackets with bounded endpoints cover $\mathcal H_0$, so $\sup_{\varphi\in\mathcal H_0}\|\varphi\|_\infty\le C$.
Since $\mathcal H_{0,J_{\mathrm R}}\subseteq\mathcal H_0$ and $0\in\mathcal L$, each term in the numerator of $P_n(\varphi)$ is bounded by $C^2$ uniformly over the restricted sieve $\mathcal H_{0,J_{\mathrm R}}$.
To bound $\operatorname{Var}_n(Y)$ from below, note that $\operatorname{Var}_n(Y)\ge (2n)^{-1}\sum_{i=1}^{\lfloor n/2\rfloor}(Y_{2i}-Y_{2i-1})^2$, where we use $(Y_{2i}-Y_{2i-1})^2\le 2\{(Y_{2i}-\bar Y)^2+(Y_{2i-1}-\bar Y)^2\}$.
Assumption~\ref{ass:sampling_density} bounds the marginal density of $Y$ by $\bar f$. For $t=1/(4\bar f)$, $\mathbb P(|Y_1-Y_2|\le t)\le 2t\bar f=1/2$. Since the pairs $(Y_{2i-1},Y_{2i})$ are independent and each indicator $\mathds{1}\{|Y_{2i}-Y_{2i-1}|>t\}$ has variance at most $1/4$, Chebyshev's inequality gives $\sum_{i=1}^{\lfloor n/2\rfloor}\mathds{1}\{|Y_{2i}-Y_{2i-1}|>t\}\ge\lfloor n/2\rfloor/4$ with probability at least $1-4/\lfloor n/2\rfloor\to1$ uniformly over $\mathbb P\in\mathcal P$.
On this event, $\operatorname{Var}_n(Y)\ge t^2\lfloor n/2\rfloor/(8n)\ge t^2/24>0$, so $P_n(\varphi)\le C$ uniformly over $\varphi\in\mathcal H_{0,J_{\mathrm R}}$.

Under the null, the proof of Lemma~\ref{lem:restricted_estimator_augmented_comparison}
gives a deterministic $h_n$ that satisfies \eqref{eq:restricted-fit-comparator-moment}
and belongs to $\mathcal H_{0,J_{\mathrm R}}$ for every $(J,K)\in\mathcal I_n^+$.
For the size proof only, set $\widehat h^{\mathrm R}_{J,K}=h_n$ and
$\widehat W_n(J,K)=\widehat W_n(J,K;h_n)$ for $(J,K)\in\mathcal I_n^+\setminus\widehat{\mathcal I}_n$.
This leaves the rejection rule unchanged.
On $\{\operatorname{Var}_n(Y)\ge t^2/24\}$, we have
\[
 Q_{J,K}(\widehat h^{\mathrm R}_{J,K})
 \le Q_{J,K}(h_n)+\lambda_n P_n(h_n)+C/n
 \le Q_{J,K}(h_n)+C_1/n
\]
for all $(J,K)\in\mathcal I_n^+$.
For $(J,K)\in\widehat{\mathcal I}_n\cap\mathcal I_n^+$, the first inequality follows
by taking $\varphi=h_n$ in the approximate minimization inequality and using $P_n\ge0$.
For the remaining pairs in $\mathcal I_n^+$, we have
$Q_{J,K}(\widehat h^{\mathrm R}_{J,K})=Q_{J,K}(h_n)$ by construction.
The second inequality follows from $\lambda_n=O(n^{-1})$ and the uniform bound on $P_n(h_n)$.
Using $nQ_{J,K}(\widehat h^{\mathrm R}_{J,K})\le nQ_{J,K}(h_n)+C_1$ in the derivation of \eqref{eq:restricted-fit-comparison} gives
$\widehat W_n(J,K)-W_n^*(J,K)\le \widehat W_n(J,K;h_n)-W_n^*(J,K)
+\frac{\mathbb P_n[\{\rho(Z,h_n)^2-\rho(Z,\widehat h^{\mathrm R}_{J,K})^2\}\|\widehat\Lambda_{J,K}\widetilde b^K\|^2]}{\tau(1-\tau)\sqrt J}
+\frac{C}{\sqrt J}$,
where $C/\sqrt J\le C/\sqrt{\underline J_n}=o((\log\log n)^{-3/4})$ since $\underline J_n\asymp\sqrt{\log n}$.

To bound the difference between the diagonal terms for $h_n$ and $\widehat h^{\mathrm R}_{J,K}$, recall from \eqref{eq:feasible_population_coordinate_coeff} that $\sqrt{Q_{J,K}(\varphi)}=\|\widehat\Lambda_{J,K}\widehat{\bar\mu}_K(\varphi)\|$. In the calculation following \eqref{eq:restricted-fit-empirical}, we now use $\sqrt{Q_{J,K}(\widehat h^{\mathrm R}_{J,K})}\le\sqrt{Q_{J,K}(h_n)+C/n}\le\sqrt{Q_{J,K}(h_n)}+C/\sqrt n$. Thus, on the intersection of $\{\operatorname{Var}_n(Y)\ge t^2/24\}$ and the events in \eqref{eq:restricted-fit-empirical} and Lemma~\ref{lem:augmented_matrix_res_projector}(iii), we have
\begin{align*}
 &\|\widehat\Lambda_{J,K}\bar\mu_K(\widehat h^{\mathrm R}_{J,K})\|
 \le \sqrt{Q_{J,K}(h_n)}+C/\sqrt n+C(n^{-3/7}+\sqrt{J/n})\\
 &\quad\le \|\widehat\Lambda_{J,K}\bar\mu_K(h_n)\|+C/\sqrt n+C(n^{-3/7}+\sqrt{J/n})
 \le C(n^{-3/7}+\sqrt{J/n}),
\end{align*}
where we apply \eqref{eq:restricted-fit-empirical} at $\widehat h^{\mathrm R}_{J,K}$ and $h_n$, respectively, in the first two inequalities and use $\|\widehat\Lambda_{J,K}\|\le 1+d_J$ by \eqref{eq:aligned_feasible_coefficient_bound}. The last inequality follows from \eqref{eq:restricted-fit-comparator-moment} and $n^{-1/2}\le n^{-3/7}$.
Applying Lemma~\ref{lem:w_sieve_bridge_smooth_moments} and \eqref{eq:aligned_feasible_coefficient_bound} as in the proof of Lemma~\ref{lem:restricted_estimator_augmented_comparison} gives $\|m_{\mathbb P}(\cdot;\widehat h^{\mathrm R}_{J,K})\|_{L^2(W)}\lesssim n^{-3/7}+\sqrt{J/n}+J^{-p_w/d_w}$ simultaneously for all $(J,K)\in\mathcal I_n^+$. Substituting this bound and \eqref{eq:restricted-fit-comparator-moment} into \eqref{eq:restricted-fit-population-diagonal} gives \eqref{eq:restricted-fit-population-diagonal-bound}. Since \eqref{eq:restricted-fit-empirical-diagonal-bound} holds uniformly over $\varphi\in\mathcal H_{0,J_{\mathrm R}}$, combining \eqref{eq:restricted-fit-diagonal-split}, \eqref{eq:restricted-fit-diagonal-centering}, \eqref{eq:restricted-fit-population-diagonal-bound}, and \eqref{eq:restricted-fit-empirical-diagonal-bound} gives \eqref{eq:restricted-fit-diagonal-bound}.
Since we use the same $h_n$ as in Lemma~\ref{lem:restricted_estimator_augmented_comparison}, the bound in \eqref{eq:restricted-fit-feasible-comparator} still holds. Taking positive parts and then the maximum over $\mathcal I_n^+$ in the bound for $\widehat W_n(J,K)-W_n^*(J,K)$, we obtain from \eqref{eq:restricted-fit-feasible-comparator} and \eqref{eq:restricted-fit-diagonal-bound} that $\max_{(J,K)\in\mathcal I_n^+}[\widehat W_n(J,K)-W_n^*(J,K)]_+=o_{\mathbb P}((\log\log n)^{-3/4})$ uniformly over $\mathbb P\in\mathcal P_0$ and $h\in\mathcal I(\mathbb P)\cap\mathcal H_0$. This proves Lemma~\ref{lem:restricted_estimator_augmented_comparison} for the regularized fit and yields the same size bound.

For power, take $(J,K)$ as in Lemma~\ref{lem:power-selected-pair} and fix $M$ sufficiently large.
The events in Lemma~\ref{lem:power-selected-pair}(ii) and Lemma~\ref{lem:power-feasible-lower} hold jointly with probability tending to one uniformly over $\mathbb P\in\mathcal P_1(M\delta_n/c_W)$.
On their intersection, $(J,K)\in\widehat{\mathcal I}_n$, so the regularized fit $\widehat h^{\mathrm R}_{J,K}$ is defined and belongs to $\mathcal H_{0,J_{\mathrm R}}$.
Since the lower bound on $\widehat W_n(J,K;\varphi)$ in Lemma~\ref{lem:power-feasible-lower} holds simultaneously for all $\varphi\in\mathcal H_{0,J_{\mathrm R}}$, we can take $\varphi=\widehat h^{\mathrm R}_{J,K}$ and conclude as in the proof of Theorem~\ref{thm:conditional_moment_power}(ii).
\end{proof}

\section{Additional Simulations for Monotonicity Tests}
\label{app:additional_simulations}

We test monotonicity in $x_1$ at the $5\%$ level using 300 replications per design. Let $W_{i\ell}=\Phi(W_{i\ell}^*)$, where $W_i^*$ is multivariate Gaussian with
standard normal marginals and pairwise correlation $\rho=0.4$, and
$\Phi$ is the standard normal distribution function. In the IV models (NPIV and NPQIV),
$d_{x,\mathrm{en}}=d_x/2$ covariates are endogenous, $d_w=d_x+d_{x,\mathrm{en}}$, and
\[
X_{ij}=\Phi\!\left(\frac{\sqrt{3}\,U_i
+(W^*_{i,2j-1}+W^*_{i,2j})/\sqrt{2+2\rho}
+\sqrt{2}\,\varepsilon_{ij}}{\sqrt{6}}\right),
\qquad j=1,\ldots,d_{x,\mathrm{en}},
\]
where $U_i$ and the $\varepsilon_{ij}$ are independent standard normals,
independent of $W_i^*$. We set $X_{ij}=W_{i,d_{x,\mathrm{en}}+j}$ for $j>d_{x,\mathrm{en}}$.
In quantile regression (QR), $X_i=W_i$ and $d_w=d_x$. The outcome is $Y_i=h(X_i)+U_i$ in NPIV
and $Y_i=h(X_i)+U_i-\Phi^{-1}(0.4)$ in both quantile models at $\tau=0.4$.
In all three models, the structural function $h\in\mathcal H$ is point identified.
For each model, we consider three designs with $(d_x,n)\in\{(4,2000),(10,4000),(20,8000)\}$.

\subsection{Size}

Under the null, we set $h(x)=h_0(x)$, where
\[
h_0(x)=x_1^3(1+e^{x_1})
+\frac{\sum_{j=2}^{d_x}\bigl[1+\cos(2\pi x_j)\bigr]}{\sqrt{d_x-1}}
+\frac{\sum_{2\le j<k\le d_x}
 \sin\!\bigl(\tfrac{\pi}{2}(2x_j-1)(2x_k-1)\bigr)}
 {\sqrt{2(d_x-1)(d_x-2)}}.
\]
The function $h_0$ is increasing in $x_1$ with zero derivative at $x_1=0$.
We use quadratic BRS bases for the structural sieve $\psi^J$ and the restricted sieve $\mathcal H_{0,J_{\mathrm R}}$.
In NPIV and NPQIV, we compare the $X$-guided and unguided tests to assess the finite-sample power gains discussed in Remark~\ref{rem:guided_instrument_gains}.
We consider cubic BRS and Fourier RFNN bases for $b^K$.
In QR, $\psi^J$ and $b^K$ use the same ordered quadratic BRS basis, so the two tests coincide.
We set $K(J)=10J$ in all three models.
Table~\ref{tab:simulation_monotonicity_size} shows that the empirical rejection probability under the null is below the nominal $5\%$ level in every setting.
The unguided test is particularly conservative, rejecting at most twice in 300 replications in each IV setting.

\begin{table}[!htbp]
\centering
\caption{Rejection probabilities under the null of monotonicity in $x_1$}
\label{tab:simulation_monotonicity_size}
\setlength{\tabcolsep}{5pt}
\begin{tabular}{@{}l*{5}{c}@{\hspace{1.5em}}*{4}{c}@{}}
\toprule
 & \multicolumn{5}{c@{\hspace{1.5em}}}{$X$-guided} & \multicolumn{4}{@{}c@{}}{Unguided}\\
\cmidrule(lr{1.5em}){2-6}\cmidrule{7-10}
 & \multicolumn{2}{c}{NPIV} & \multicolumn{2}{c}{NPQIV} & QR
 & \multicolumn{2}{@{}c}{NPIV} & \multicolumn{2}{c@{}}{NPQIV}\\
\cmidrule(lr){2-3}\cmidrule(lr){4-5}\cmidrule(lr{1.5em}){6-6}\cmidrule(r){7-8}\cmidrule(l){9-10}
$(d_x,n)$ & BRS & RFNN & BRS & RFNN & BRS & BRS & RFNN & BRS & RFNN\\
\midrule
$(4,2000)$ & 0.017 & 0.030 & 0.017 & 0.023 & 0.030 & 0.000 & 0.000 & 0.007 & 0.003\\
$(10,4000)$ & 0.043 & 0.037 & 0.030 & 0.040 & 0.043 & 0.000 & 0.000 & 0.000 & 0.000\\
$(20,8000)$ & 0.023 & 0.020 & 0.020 & 0.017 & 0.017 & 0.000 & 0.000 & 0.000 & 0.000\\
\bottomrule
\end{tabular}
\end{table}

\subsection{Power}

We set $h(x)=h_0(x)+c_A\cos(2\pi x_1)$ for $c_A=0,0.2,\ldots,1$.
At each positive value in this grid the function decreases near $x_1=0$.

\begin{figure}[!htbp]
\centering
\includegraphics[width=0.75\textwidth]{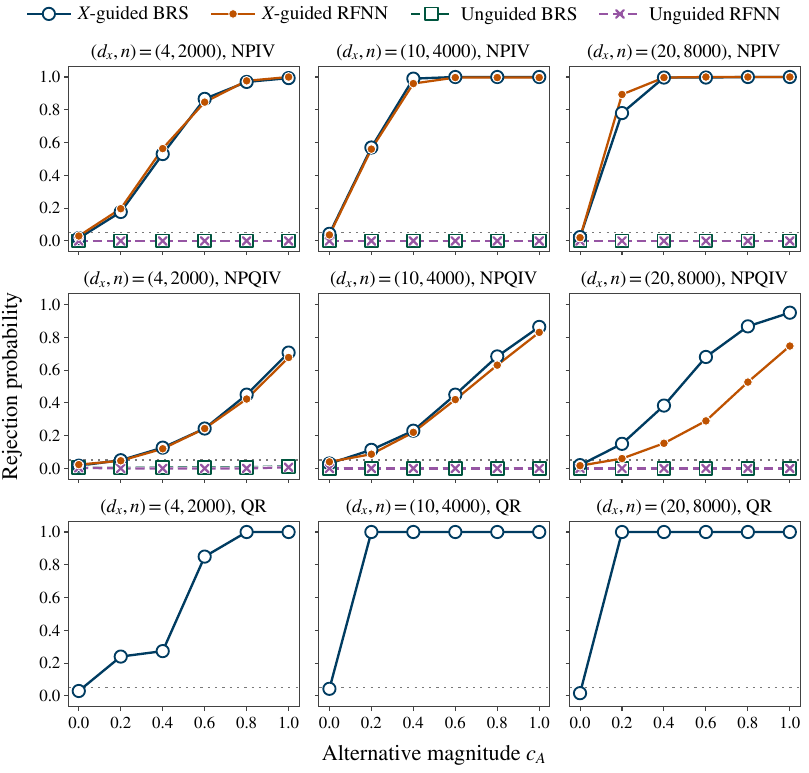}
\caption{Rejection probabilities for tests of monotonicity in $x_1$.
In NPIV and NPQIV, the four curves correspond to two instrument selection rules ($X$-guided and unguided) and two instrument bases (cubic BRS and Fourier RFNN).
In QR, the $X$-guided and unguided tests coincide, so we plot only the $X$-guided curve.
The dotted line marks the nominal $5\%$ level.}
\label{fig:simulation_monotonicity_power}
\end{figure}
Figure~\ref{fig:simulation_monotonicity_power} shows that the $X$-guided test is more powerful than the unguided test in both NPIV and NPQIV.
This holds across all three designs, for both instrument bases and at every $c_A>0$.\footnote{The $X$-guided test also has higher size-adjusted power than the unguided test.
For each IV model, design, and instrument basis, we compute a critical value for each test using the empirical 95th percentile of $\max_{(J,K)\in\widehat{\mathcal I}_n}\widehat W_n(J,K)/\widehat\eta_J(0.05)$ under $h_0$.
We keep the critical value and the draws of $(X_i,W_i,U_i)_{i=1}^n$ fixed as we vary $c_A$.
Averaging over the three designs, the two instrument bases, and the five positive values of $c_A$, we find that $X$-guided selection raises size-adjusted power from $6.1\%$ to $89.6\%$ in NPIV and from $5.3\%$ to $52.5\%$ in NPQIV.}
For the $X$-guided test in NPQIV, the cubic BRS instrument sieve yields higher power than the Fourier RFNN sieve for $d_x=10$ and $20$, with the largest gains at $d_x=20$.
In all three designs, the $X$-guided test has higher power in NPIV and QR than in NPQIV at every $c_A>0$.
This pattern is consistent with the difficulty of inference in NPQIV, where the inverse problem is nonlinear and ill-posed.

\section{Construction of Symmetric Basis Functions}
\label{app:symmetry_restricted_sieves}

We construct symmetric basis functions for the restricted fits in the
multiproduct demand simulation and the cereal demand application.
Each basis function is invariant to permutations of competitors within
each group $\mathcal G_r$. A permutation moves all variables of a
competitor together and fixes those of good~1.
In Section~\ref{subsec:simulation_monardo_symmetry},
\eqref{eq:simulation_monardo_symmetry_null} specifies
one group $\mathcal G_1=\{2,\ldots,d_{\mathrm g}\}$. Good~1 contributes
$(p_{i1},q_{i1})$ and each competitor contributes
$v_{ij}=(\log(s_{ij}/s_{i0}),p_{ij},q_{ij})'$, so $d_x=2+3(d_{\mathrm g}-1)$.
In the cereal application of Section~\ref{sec:empirical_cereal},
\eqref{eq:empirical_cereal_symmetry} specifies
three groups of 2, 7, and 16 competitors. Good~1 contributes $p_{i1}$
and each competitor contributes $v_{ij}=(p_{ij},\log(s_{ij}/s_{i1}))'$,
so $d_x=1+2\times25=51$. 

\paragraph{Symmetrization.}
Consider a quadratic BRS tensor product
$\psi_{\boldsymbol k}(x)=\prod_{\ell=1}^{d_x}\psi_{k_\ell+1}(x_\ell)$
from Section~\ref{subsec:bspline_sieves}, where $\psi_1=1$. Grouping
the indices by good gives
$\boldsymbol k=(\boldsymbol k^{(1)},\ldots,\boldsymbol k^{(d_{\mathrm g})})$,
where $d_{\mathrm g}$ is the total number of goods, including good~1 and its competitors.
Let $\Pi$ consist of all permutations that fix good~1 and relabel
competitors only within their groups. Define
$\mathcal O(\boldsymbol k)=\{(\boldsymbol k^{(1)},\boldsymbol k^{(\pi(2))},\ldots,
\boldsymbol k^{(\pi(d_{\mathrm g}))}):\pi\in\Pi\}$.
For each distinct set $\mathcal O(\boldsymbol k)$, we use one symmetric basis function,
\begin{equation}
\psi_{\boldsymbol k}^{\mathrm{sym}}(x)=\frac{1}{\sqrt{|\mathcal O(\boldsymbol k)|}}
  \sum_{\boldsymbol l\in\mathcal O(\boldsymbol k)}
       \psi_{\boldsymbol l}(x).
\label{eq:symmetry_averaged_basis}
\end{equation}

\paragraph{Construction at level $L$.}
We first specify which functions to include in the basis at each
integer level $L\ge2$. We then use $J_{\mathrm R}$ to select the
level for the restricted fit.
The basis at level $L$ includes each distinct
$\psi_{\boldsymbol k}^{\mathrm{sym}}$ from \eqref{eq:symmetry_averaged_basis}
for which the total weight of $\psi_{\boldsymbol k}$ satisfies
\begin{equation}
  \sum_{\ell=1}^{d_x}c_2(k_\ell)\le
  \begin{cases}
    L,   & \text{if }\psi_{\boldsymbol k}\text{ depends on variables from at most one good},\\
    L-1, & \text{otherwise},
  \end{cases}
\label{eq:symmetry_level_rule}
\end{equation}
where the univariate weight $c_2(k_\ell)$ is defined in Section~\ref{subsec:bspline_sieves}.
Thus, if $\psi_{\boldsymbol k}$ has total weight $L$ and depends on
variables from different goods, we first include
$\psi_{\boldsymbol k}^{\mathrm{sym}}$ as an individual basis function
at level $L+1$. At earlier levels, we allow for interactions between
competitors within the same group by including a normalized sum of
these interactions as a single basis function. Specifically, for each
group $\mathcal G_r$ and integer $t\ge1$ with $N_t>0$, we define
\begin{equation}
  \psi_{r,t}(X_i)=
  \frac{1}{\sqrt{\binom{|\mathcal G_r|}{2}N_t}}
  \sum_{\boldsymbol m:\,\sum_{a=1}^{d_v}c_2(m_a)=t}
  \ \sum_{j,k\in\mathcal G_r,\,j<k}
  \psi_{\boldsymbol m}(v_{ij})\,\psi_{\boldsymbol m}(v_{ik}),
\label{eq:symmetry_normalized_sum}
\end{equation}
where $d_v=\dim(v_{ij})$, $\boldsymbol m=(m_1,\ldots,m_{d_v})$ is a vector of
nonnegative integers, and $N_t$ is the number of such vectors of weight $t$.
For each $\boldsymbol m$, the inner sum uses the same tensor product
$\psi_{\boldsymbol m}(v)=\prod_{a=1}^{d_v}\psi_{m_a+1}(v_a)$ for both competitors in each pair.
For each group $\mathcal G_r$, we include $\psi_{r,t}$ from
\eqref{eq:symmetry_normalized_sum} in the basis at level $L$ for every
integer $t$ satisfying
\[
  \lceil L/2\rceil\le t\le L,\qquad N_t>0,\qquad
  \sum_{s=1}^{t}N_s<|\mathcal G_r|.
\]
We require the total number of tensor products of weights $1$ through
$t$ to be smaller than the number of competitors in $\mathcal G_r$.
Depending on $L$ and $|\mathcal G_r|$, a group can
contribute zero, one, or several functions $\psi_{r,t}$.
To see why we require $\lceil L/2\rceil\le t$, note that the factors
$\psi_{\boldsymbol m}(v_{ij})$ and $\psi_{\boldsymbol m}(v_{ik})$
in \eqref{eq:symmetry_normalized_sum} each have weight
$\sum_{a=1}^{d_v}c_2(m_a)=t$. Since $j\ne k$,
they depend on disjoint sets of coordinates of $X_i$, so their product
has total weight $t+t=2t$.
If $t<\lceil L/2\rceil$, then $2t\le L-1$. By the second case of
\eqref{eq:symmetry_level_rule}, the basis at level $L$ already includes
the $N_t$ corresponding symmetrized functions
$\psi_{\boldsymbol k}^{\mathrm{sym}}$ from \eqref{eq:symmetry_averaged_basis}.
For each $\boldsymbol m$ of weight $t$, form $\boldsymbol k$ by placing
$\boldsymbol m$ in the blocks of any two competitors in $\mathcal G_r$
and setting all other entries to zero. Then $\mathcal O(\boldsymbol k)$
contains one index vector for each unordered pair of competitors in $\mathcal G_r$.
By \eqref{eq:symmetry_averaged_basis}, the inner sum in \eqref{eq:symmetry_normalized_sum}
equals $\sqrt{\binom{|\mathcal G_r|}{2}}\,\psi_{\boldsymbol k}^{\mathrm{sym}}(X_i)$.
Summing over the $N_t$ choices of $\boldsymbol m$ and dividing by
$\sqrt{\binom{|\mathcal G_r|}{2}N_t}$, we obtain $\psi_{r,t}$ as the sum of
the $N_t$ symmetrized functions divided by $\sqrt{N_t}$.
Thus, omitting $\psi_{r,t}$ for $t<\lceil L/2\rceil$ does not change the span.
In particular, if $\psi_{r,t}$ is included at level $L$, it remains in the basis through level $2t$ since $N_t>0$ and $\sum_{s=1}^tN_s<|\mathcal G_r|$ do not depend on $L$. At level $2t+1$, all $N_t$ symmetrized functions enter the basis in place of $\psi_{r,t}$. By \eqref{eq:symmetry_level_rule}, we retain each $\psi_{\boldsymbol k}^{\mathrm{sym}}$ at all subsequent levels. Thus, the linear spans of the selected basis functions are nested across levels.

\paragraph{Choice of level.}
Let $D_L$ denote the total number of basis functions included at level $L$.
We count each distinct $\psi_{\boldsymbol k}^{\mathrm{sym}}$
selected by \eqref{eq:symmetry_level_rule} and each normalized sum
$\psi_{r,t}$ from \eqref{eq:symmetry_normalized_sum} included at level $L$
as one basis function.
For each candidate $J$, we take $J_{\mathrm R}$ from Step~2 of
Section~\ref{subsec:adaptive_structural_grid} and select the highest admissible level
\[
  L(J_{\mathrm R})=\max\big\{\ell\ge2:D_\ell\le \max\{D_2,J_{\mathrm R}-(2d_x+1)\}\big\}.
\]
Here $2d_x+1$ is the lower bound on $J$ in Step~1.
Taking the maximum with $D_2$ ensures that level $2$ is always admissible.
In the multiproduct demand simulation of Section~\ref{subsec:simulation_monardo_symmetry},
we use the $D_{L(J_{\mathrm R})}$ symmetric basis functions at level
$L(J_{\mathrm R})$ to compute the restricted fit.
In the cereal demand application of Section~\ref{sec:empirical_cereal},
we also include the 40 controls in $C_i$.
In both cases, we estimate the coefficients by approximately minimizing
the regularized criterion in \eqref{eq:regularized_restricted_fit}.

\section{Implementation of the Cereal Demand Tests}
\label{app:empirical_cereal_implementation}

For both cereal demand tests in Section~\ref{sec:empirical_cereal}, we apply
the starting dimension rule in Step~1 of Section~\ref{subsec:adaptive_structural_grid}
and the penalty rule in Appendix~\ref{app:restricted_fit_computation}
to the 51 endogenous arguments of $g_\tau$, with $d_x=51$ and
$d_{x,\mathrm{ex}}=0$. This gives $\underline J_n=103$.
For each candidate $J$, we include the intercept and the 40 controls in the structural sieve, giving $J_{\mathrm{total}}=J+41$.
In \eqref{eq:adaptive_res_upper_bound}, we therefore use $\sigma_{\min}(\widehat S_{J_{\mathrm{total}},K})$, with $K=K(J)$.
With $K(J)=5J$, both instrument sieves retain $(J,K)=(103,515)$
and $(206,1030)$ in \eqref{eq:adaptive_res_index_set}. With $K(J)=10J$,
both retain only $(103,1030)$. 
Thus, $J_{\mathrm{total}}=144$
at $J=103$ and $J_{\mathrm{total}}=247$ at $J=206$. Given the basis vectors
$\psi^{J_{\mathrm{total}}}(X)$ and $b^K(W)$ constructed in
Appendix~\ref{subsec:empirical_cereal_instruments}, we compute
$\widehat A_{J_{\mathrm{total}},K}$ by \eqref{eq:sample_augmented_sieve_matrix}
with $r=\max\{\lfloor0.1J\rfloor,1\}$, giving $r=10$ and $20$, respectively.
For each instrument family and retained pair $(J,K)$, both tests use the
same structural basis $\psi^{J_{\mathrm{total}}}(X)$, instrument basis
$b^K(W)$, and matrix $\widehat A_{J_{\mathrm{total}},K}$ at all three quantiles.

\subsection{Structural and instrument sieves}
\label{subsec:empirical_cereal_instruments}

We apply the BRS construction in Section~\ref{subsec:bspline_sieves},
with $\kappa=2$, to the arguments of $g_\tau$ in \eqref{eq:empirical_cereal_symmetry}.
We combine the first $J$ nonconstant tensor-product basis functions
$\psi_{\boldsymbol k}$ with the intercept and the 40 controls in $C_i$
to form $\psi^{J_{\mathrm{total}}}(X)$,
where $J_{\mathrm{total}}=J+41$.

For each instrument family, we construct an ordered set of $1{,}030$
instrument functions and use the first $K$ for both tests.
We rescale each of the five input prices in $P_i$ to $[0,1]$ using its
sample range and generate 100 candidate basis functions $q_\ell(P_i)$
using either the cubic BRS construction in Section~\ref{subsec:bspline_sieves}
or the Fourier RFNN construction in Section~\ref{subsec:random_feature_sieves},
with a fixed random seed and generation order for each family.
The candidate instrument functions are
$1$, $C_{ia}$, $q_\ell(P_i)$, and $C_{ia}q_\ell(P_i)$ for
$a=1,\ldots,40$ and $\ell=1,\ldots,100$.
We place the intercept and $C_i$ in the first 41 columns, followed by the
100 basis functions $q_\ell(P_i)$ and their interactions with each control
in turn, preserving the order of the basis functions throughout.

We factor the matrix of the first 41 columns as $QR$, where $Q$ has
orthonormal columns and $R$ is upper triangular. We use $Q$ to project the
remaining columns onto the orthogonal complement of the span of the intercept
and controls.
We discard an orthogonalized column if its Euclidean norm is at most
$10^{-9}$ times the larger of its original norm and one, and scale each
surviving column to unit Euclidean norm.
We then apply a column-pivoted $QR$ factorization to these normalized
columns. The pivot order selects each successive column by the largest
norm remaining after orthogonalization against the columns already selected.
We break ties in favor of the column appearing first in the original dictionary.
We retain the first $989=1{,}030-41$ independent columns in pivot order.

We concatenate the intercept and $C_i$ with the selected columns from
the original matrix in pivot order and apply a $QR$ factorization
without further pivoting. We choose the column signs so that the
triangular factor has a positive diagonal and multiply the orthonormal
columns by $\sqrt n$. For $K=515$ and $1{,}030$, the resulting instrument
vector $b^K(W_i)$ satisfies
\(
\widehat G_{b,K}
=\frac1n\sum_{i=1}^n b^K(W_i)b^K(W_i)'=I_K
\).
The first 41 functions span the intercept and $C_i$, and the remaining
$K-41$ functions are orthogonal to that span in the sample.
The construction uses only $P_i$ and $C_i$.

\subsection{Basis functions for the restricted fits}
\label{subsec:empirical_cereal_restricted_sieves}
Under the IPDL null in \eqref{eq:empirical_cereal_nulls}, we use the same
44 basis functions for every candidate dimension $J$. These consist of
the intercept, the 40 controls in $C_i$, own price, and the two group log
shares. We estimate the coefficients at each retained pair $(J,K)$
following the procedure in Appendix~\ref{app:restricted_fit_computation}.
Since the IPDL specification is linear in own price, the two group log shares,
and the controls, we retain only the variance component of the penalty in
\eqref{eq:regularized_restricted_fit} and numerically minimize
$Q_{J_{\mathrm{total}},K}(\varphi)+\lambda_n
\frac{\operatorname{Var}_n(\varphi(X))}{\operatorname{Var}_n(Y)}$.
The conclusion of Proposition~\ref{prop:regularized_restricted_fit} continues
to hold under the same assumptions because the variance component is
nonnegative and bounded above by $P_n(\varphi)$ in \eqref{eq:regularized_restricted_fit}.

For the symmetry tests in
Table~\ref{tab:empirical_cereal_results}, Step~2 of
Section~\ref{subsec:adaptive_structural_grid} gives $J_{\mathrm R}=J$.
We combine the symmetric basis functions constructed in
Appendix~\ref{app:symmetry_restricted_sieves}, including the intercept,
with the 40 controls in $C_i$. The resulting restricted sieve has
dimension 62 at $J=103$ and 101 at $J=206$. We obtain the restricted fit by
numerically minimizing the regularized criterion in
\eqref{eq:regularized_restricted_fit}.

\subsection{Individual \texorpdfstring{$p$}{p}-values by sieve dimension}
\label{subsec:empirical_cereal_individual}

For each retained pair $(J,K)$ and quantile $\tau$, the individual $p$-value is
$\mathbb P\!\bigl\{\chi^2_{J_{\mathrm{total}}}\ge
J_{\mathrm{total}}+\sqrt{J_{\mathrm{total}}}\,\widehat W_n(J,K)\bigr\}$,
where $J_{\mathrm{total}}=J+41$. We compute $\widehat W_n(J,K)$ from
\eqref{eq:jk_statistic} using the restricted fit described in
Appendix~\ref{subsec:empirical_cereal_restricted_sieves}, the matrix $\widehat A_{J_{\mathrm{total}},K}$,
and $\sqrt{J_{\mathrm{total}}}$ in place of $\sqrt J$ in the denominator.
Table~\ref{tab:empirical_cereal_by_j} reports the individual $p$-values
underlying the adaptive tests in Table~\ref{tab:empirical_cereal_results}.
All 36 $p$-values are below $0.001$.

\begin{table}[!htbp]
\centering
\caption{Individual $p$-values for the cereal demand tests by sieve dimension.}
\label{tab:empirical_cereal_by_j}
\small\setstretch{1.1}
\setlength{\tabcolsep}{3pt}
\begin{tabular*}{\textwidth}{@{\extracolsep{\fill}}cccccc@{}}
\toprule
Hypothesis & IV sieve & $(J,K)$ & $\tau=0.25$ & $\tau=0.50$ & $\tau=0.75$\\
\midrule
\multicolumn{6}{@{}l}{\textit{Panel A. $K(J)=5J$}}\\[1pt]
\multirow{4}{*}{IPDL functional form} & \multirow{2}{*}{Fourier RFNN} & $(103,515)$ & $2.7\times10^{-44}$ & $6.2\times10^{-50}$ & $5.2\times10^{-32}$\\
 &  & $(206,1030)$ & $1.3\times10^{-32}$ & $1.5\times10^{-58}$ & $1.5\times10^{-27}$\\
 & \multirow{2}{*}{Cubic BRS} & $(103,515)$ & $2.6\times10^{-45}$ & $1.8\times10^{-58}$ & $1.2\times10^{-24}$\\
 &  & $(206,1030)$ & $9.1\times10^{-33}$ & $5.2\times10^{-48}$ & $2.9\times10^{-27}$\\
\addlinespace[2pt]
\multirow{4}{*}{Within-group symmetry} & \multirow{2}{*}{Fourier RFNN} & $(103,515)$ & $1.0\times10^{-41}$ & $7.5\times10^{-34}$ & $1.1\times10^{-28}$\\
 &  & $(206,1030)$ & $1.9\times10^{-28}$ & $3.1\times10^{-22}$ & $1.7\times10^{-19}$\\
 & \multirow{2}{*}{Cubic BRS} & $(103,515)$ & $5.7\times10^{-46}$ & $6.8\times10^{-34}$ & $4.4\times10^{-29}$\\
 &  & $(206,1030)$ & $6.1\times10^{-27}$ & $4.4\times10^{-24}$ & $1.4\times10^{-18}$\\
\addlinespace[3pt]
\multicolumn{6}{@{}l}{\textit{Panel B. $K(J)=10J$}}\\[1pt]
\multirow{2}{*}{IPDL functional form} & Fourier RFNN & $(103,1030)$ & $7.7\times10^{-46}$ & $1.4\times10^{-61}$ & $1.4\times10^{-35}$\\
 & Cubic BRS & $(103,1030)$ & $3.9\times10^{-47}$ & $1.9\times10^{-56}$ & $7.4\times10^{-37}$\\
\multirow{2}{*}{Within-group symmetry} & Fourier RFNN & $(103,1030)$ & $1.4\times10^{-41}$ & $8.6\times10^{-32}$ & $9.2\times10^{-26}$\\
 & Cubic BRS & $(103,1030)$ & $8.5\times10^{-40}$ & $2.5\times10^{-26}$ & $5.1\times10^{-26}$\\
\bottomrule
\end{tabular*}
\end{table}

\begin{samepage}
\paragraph{Sensitivity to the size of the restricted sieve.}
All the symmetry tests in Table~\ref{tab:empirical_cereal_results} first
reject at $J=103$. To see whether these rejections persist with larger
restricted sieves, we fix $J=103$ and repeat the tests with
$J_{\mathrm R}=2J=206$ and $J_{\mathrm R}=4J=412$. For each instrument
sieve and each $K\in\{515,1030\}$, we use the same matrix
$\widehat A_{144,K}$ and penalty coefficient $\lambda_n$ as in the
original tests.
The rule in Appendix~\ref{app:symmetry_restricted_sieves} selects levels~3
and~4, with 61 and 226 symmetric basis functions, respectively, compared
with 22 at level~2. Both larger sieves allow own price to interact with
competitors' prices and relative shares. They also allow interactions
across competitor groups.
Table~\ref{tab:empirical_cereal_sensitivity} reports the individual
$p$-values. We continue to reject within-group symmetry at all three
quantiles for both instrument sieves and both choices of $K$. All 24
$p$-values are below $0.004$.
\end{samepage}

\begin{table}[!htbp]
\centering
\caption{Individual $p$-values for tests of within-group symmetry with larger restricted sieves at $J=103$}
\label{tab:empirical_cereal_sensitivity}
\small\setstretch{1.1}
\begin{threeparttable}
\setlength{\tabcolsep}{3pt}
\begin{tabular*}{\textwidth}{@{\extracolsep{\fill}}ccccc@{}}
\toprule
IV sieve & $J_{\mathrm R}$ & $\tau=0.25$ & $\tau=0.50$ & $\tau=0.75$\\
\midrule
\multicolumn{5}{@{}l}{\textit{Panel A. $K=515$}}\\[1pt]
\multirow{2}{*}{Fourier RFNN} & 206 & $1.2\times10^{-41}$ & $1.5\times10^{-19}$ & $4.5\times10^{-25}$\\
 & 412 & $3.9\times10^{-12}$ & $1.6\times10^{-5}$ & $6.7\times10^{-23}$\\
\multirow{2}{*}{Cubic BRS} & 206 & $5.5\times10^{-43}$ & $6.2\times10^{-22}$ & $1.1\times10^{-27}$\\
 & 412 & $5.2\times10^{-41}$ & $2.5\times10^{-6}$ & $4.8\times10^{-22}$\\
\addlinespace[3pt]
\multicolumn{5}{@{}l}{\textit{Panel B. $K=1030$}}\\[1pt]
\multirow{2}{*}{Fourier RFNN} & 206 & $3.1\times10^{-40}$ & $1.3\times10^{-15}$ & $3.4\times10^{-23}$\\
 & 412 & $4.6\times10^{-40}$ & $0.0038$ & $1.9\times10^{-17}$\\
\multirow{2}{*}{Cubic BRS} & 206 & $4.6\times10^{-41}$ & $2.8\times10^{-17}$ & $8.7\times10^{-23}$\\
 & 412 & $4.5\times10^{-40}$ & $0.0014$ & $4.4\times10^{-18}$\\
\bottomrule
\end{tabular*}
\begin{tablenotes}[flushleft]
\tablenote The restricted sieves for $J_{\mathrm R}=206$ and $412$ have
dimensions \mbox{$61+40=101$} and \mbox{$226+40=266$}, respectively. The symmetric
basis functions include the intercept, and the 40 additional terms are
the controls in $C_i$.
\end{tablenotes}
\end{threeparttable}
\end{table}

\section{Implementation of the Mean Engel Curve Tests}
\label{app:engel_implementation}

This appendix provides details on the data and implementation of
the mean Engel curve tests in Section~\ref{subsec:empirical_engel_design}.

\subsection{Data, sample, and prices}
\label{subsec:engel_data}
Monthly prices for 22 goods from January 1974 through December 1993
come from the replication data for \citet{blundellRobin1999Estimation}
in the ZBW Journal Data
Archive~(\href{https://doi.org/10.15456/jae.2022314.0706684364}{link}).
We combine the annual Family Expenditure Survey files for 1974--1993
from the UK Data Service~(\href{https://datacatalogue.ukdataservice.ac.uk/series/series/200016}{link})
with the expenditure and demographic files prepared by the Institute
for Fiscal Studies (IFS, study~8583)~(\href{https://datacatalogue.ukdataservice.ac.uk/studies/study/8583}{link}).
We use these household records to measure expenditure on the same
22 goods and aggregate it into the eight groups in
Table~\ref{tab:engel_goods_plan}.
All expenditures are measured in pounds per week at current prices.

We match household expenditure, demographic, and income records by
household identifier and survey year, requiring an unambiguous income
match and consistent information on car ownership. We select households
with exactly two adults, as classified in the IFS demographic files,
and at least one car. We require finite, nonnegative expenditure on
each of the 22 goods, finite, positive income, and positive total
expenditure across the eight groups. Within each year, we exclude
households whose total expenditure falls below the first or above the
ninety-ninth percentile among households meeting these criteria.
This leaves 59,001 households. The demographic files identify the
household head and report the head's age for all 59,001 households.
Restricting the sample to households in England, Wales, or Scotland
with heads aged 20--55 leaves 42,227 observations across the 20 annual
cross sections.

\begin{table}[htbp]
\centering
\caption{Aggregation of the nondurable expenditure basket.}
\label{tab:engel_goods_plan}
\small
\renewcommand{\arraystretch}{1.2}
\begin{tabular}{@{}p{0.24\textwidth}p{0.71\textwidth}@{}}
\toprule
Group & Original goods\\
\midrule
Food at home & Bread and cereals; meat and fish; dairy;
fruit and vegetables; other food and nonalcoholic drinks\\
Food outside home & Food consumed outside the home\\
Alcohol & Beer; wine;  spirits\\
Domestic energy & Electricity; gas\\
Leisure & Leisure goods; entertainment; television licence\\
Public transport & Fares\\
Private transport & Motoring; petrol\\
Other nondurables and services & Adult clothing; children's clothing;
household services; personal goods and services; tobacco\\
\bottomrule
\end{tabular}
\end{table}

For each of the 22 original goods, we average the 12 monthly RPI values in
each year. We divide these annual averages by the corresponding
1974 average and denote the resulting price of good $j$ in
year $t$ by $p_{tj}^{(22)}$.
Let $e_{itj}^{(22)}$ denote household $i$'s expenditure
on good $j$ in year $t$.
We combine these 22 prices into prices for the eight groups in
Table~\ref{tab:engel_goods_plan}, using Laspeyres price indices
as discussed by \citet{crawfordSmith2002Inflation}.
For each group, we sum expenditure on each good across households
in the previous year. A good's weight is
its share of that group's total expenditure. Writing $j\in g$ for
the goods in group $g$, we set
\[
\omega_{t-1,j\mid g}
=\frac{\sum_{i=1}^{n_{t-1}}e_{i,t-1,j}^{(22)}}
       {\sum_{k\in g}\sum_{i=1}^{n_{t-1}}e_{i,t-1,k}^{(22)}},
\qquad
p_{tg}=p_{t-1,g}\sum_{j\in g}\omega_{t-1,j\mid g}
                         \frac{p_{tj}^{(22)}}{p_{t-1,j}^{(22)}},
\]
with $p_{1974,g}=1$ for every group. The annual group price $p_{tg}$ is a
chained Laspeyres index.
We update the weights each year.
We use the same annual prices for all household types,
all $(J,K)\in\widehat{\mathcal I}$, and all three tests.

The household controls $C_{it}$ consist of
the two child counts, head age, five region indicators, and three
quarter indicators. The region indicators distinguish northern
England, the Midlands, southern England outside London, Greater
London, Wales, and Scotland, with northern England as the reference.
Thus, $C_{it}$ has 11 coordinates.

\subsection{Household types, expenditure levels, and ranges}
\label{subsec:engel_auxiliary_domains}

\paragraph{Household types.}
Let $\mathcal C^{\mathrm{GARP}}$ denote the 408 household types formed
by crossing the 17 head-age and child-count combinations in
Table~\ref{tab:engel_household_profiles} with the six regions and
four quarters.
In each of the 20 survey years, we evaluate demand for the same
408 household types.
We choose the 17 combinations to cover head ages from 25 to 50
and different family compositions, including households with no
dependent children, young children, older children, or both.

\begin{table}[htbp]
\centering
\caption{Head-age and child-count combinations for the GARP restrictions.}
\label{tab:engel_household_profiles}
\small
\renewcommand{\arraystretch}{1.2}
\setlength{\tabcolsep}{2pt}
\begin{tabular*}{0.95\textwidth}{@{\extracolsep{\fill}}l*{17}{c}@{}}
\toprule
Head age & 25 & \multicolumn{3}{c}{30} & \multicolumn{6}{c}{35}
 & \multicolumn{4}{c}{40} & \multicolumn{2}{c}{45} & 50\\
\cmidrule(l{2pt}r{2pt}){2-2}\cmidrule(l{2pt}r{2pt}){3-5}\cmidrule(l{2pt}r{2pt}){6-11}
\cmidrule(l{2pt}r{2pt}){12-15}\cmidrule(l{2pt}r{2pt}){16-17}\cmidrule(l{2pt}r{2pt}){18-18}
Children aged 0--4
 & 0 & 0 & 1 & 2 & 0 & 0 & 0 & 1 & 1 & 1 & 0 & 0 & 0 & 0 & 0 & 0 & 0\\
Children aged 5 or above
 & 0 & 0 & 0 & 0 & 0 & 1 & 2 & 0 & 1 & 2 & 0 & 1 & 2 & 3 & 1 & 2 & 0\\
\bottomrule
\end{tabular*}
\end{table}

\paragraph{Expenditure levels for the generalized axiom of revealed preference.}
For each of these household types, we select five
expenditure levels per year. We obtain the levels from conditional
quantile regressions of log total expenditure, estimated separately
for each year. We set
$\mathcal C_t=\{C_{it}:1\leq i\leq n_t\}\cup\mathcal C^{\mathrm{GARP}}$.
Thus, $\mathcal C_t$ includes all household types observed in year
$t$ and all 408 fixed GARP household types.
We estimate conditional quantiles of log total expenditure using
nonparametric quantile regression with the quadratic BRS basis functions
$\psi_{C,t}^{L}(c)$ from Section~\ref{subsec:bspline_sieves}, retaining
the first $L=108$ linearly independent functions, including the intercept.
For $\mathcal T=\{0.05,0.10,0.25,0.50,0.75,0.90,0.95\}$ and check loss
$\rho_\tau(v)=v(\tau-\mathds{1}\{v<0\})$, we estimate
\begin{equation}
\{\widehat\beta_{t,\tau}\}_{\tau\in\mathcal T}
\in\underset{\{\beta_{t,\tau}\}_{\tau\in\mathcal T}}{\arg\min}
\frac1{n_t}\sum_{i=1}^{n_t}\sum_{\tau\in\mathcal T}
\rho_\tau\!\left(\log x_{it}-\psi_{C,t}^{L}(C_{it})'\beta_{t,\tau}\right),
\label{eq:engel_auxiliary_quantiles}
\end{equation}
subject to the noncrossing inequalities
$\psi_{C,t}^{L}(c)'\beta_{t,\tau}\leq
\psi_{C,t}^{L}(c)'\beta_{t,\widetilde{\tau}}$
for all $c\in\mathcal C_t$ and $\tau,\widetilde{\tau}\in\mathcal T$ with $\tau<\widetilde{\tau}$.
The constrained problem in \eqref{eq:engel_auxiliary_quantiles}
can be reformulated as a linear program and solved efficiently.
Exponentiating the fitted log-expenditure
quantiles gives expenditure levels
$\widehat x_{t,\tau}(c)
=\exp\!\left\{\psi_{C,t}^{L}(c)'\widehat\beta_{t,\tau}\right\}$.
We use the five values of $\widehat x_{t,\tau}(c)$ with
$\tau\in\{0.10,0.25,0.50,0.75,0.90\}$ as the expenditure levels for GARP
for every $c\in\mathcal C^{\mathrm{GARP}}$.
Combining the five expenditure levels with each year's prices gives
100 price--expenditure pairs for each household type over the 20 years.

\paragraph{Expenditure ranges for nonnegativity and monotonicity.}
We require budget shares to be nonnegative over a continuous
expenditure range for each household type and year. When testing
GARP jointly with weak normality, we also require quantities to
be nondecreasing in expenditure over the same range.
For each $c\in\mathcal C_t$, we start with the range between the
fitted fifth and ninety-fifth percentiles. We extend the range
when necessary to include every expenditure observed for
household type $c$ in year $t$. Write the resulting range as
$I_t(c)=[\underline x_t(c),\overline x_t(c)]$, with endpoints
\begin{align}
\underline x_t(c)
&=\min\!\left(\{\widehat x_{t,0.05}(c)\}
       \cup\{x_{it}:C_{it}=c,\ 1\leq i\leq n_t\}\right),\notag \\
\overline x_t(c)
&=\max\!\left(\{\widehat x_{t,0.95}(c)\}
       \cup\{x_{it}:C_{it}=c,\ 1\leq i\leq n_t\}\right).
\label{eq:engel_expenditure_interval}
\end{align}
When no household of type $c$ is observed in year $t$,
the observed expenditure set $\{x_{it}:C_{it}=c,\ 1\leq i\leq n_t\}$
in \eqref{eq:engel_expenditure_interval}
is empty and the fitted fifth and ninety-fifth percentiles are the
endpoints. 
We fix the fitted quantiles, the GARP expenditure levels, and the
expenditure ranges before the whole testing procedure.
We use the same values and ranges for all three tests and
all $(J,K)\in\widehat{\mathcal I}$.

\subsection{Sieve construction and the random exponential scan index set}
\label{subsec:engel_sieves}

In each year $t$, all three tests use the same structural sieve
$\psi_t^J(X)$ to construct the RES index sets and guided instruments.
We construct $\psi_t^J(X)$ using the quadratic BRS basis functions
in Section~\ref{subsec:bspline_sieves}.
For the instrument sieve
$b_t^K(W)$, we use either cubic BRS basis functions or the Fourier
RFNN construction in Section~\ref{subsec:random_feature_sieves}.
Adding log expenditure to $C_{it}$ gives
$d_x=12$ for $\psi_t^J(X)$, while adding log income gives $d_w=12$
for $b_t^K(W)$.
An indicator has only two
support values, so its evaluated spline columns can be redundant.
We scan the ordered basis functions and retain linearly independent
columns in that order, using the same retained prefix for every good.
The dimensions $J$ and $K$ count the retained independent columns,
including the intercept. 

The annual sample sizes range from $1{,}981$ to $2{,}266$. With one endogenous and eleven exogenous regressors, Step~1 gives the same starting dimension, 32, in all 20 years. The restricted dimension uses each year's sample size. Successive doublings with $K(J)=10J<\min_t n_t$ give $J\in\{32,64,128\}$. For the cubic BRS instruments at $J=128$, we preserve the 640-column prefix and extend it in spline order using two passes of orthogonalization. For an annual candidate column $v$, we retain it when its residual norm exceeds $10^{-10}\max\{\sqrt{n_t},\|v\|\}$ and use the orthonormalized columns for RES and estimation.
For each instrument sieve, we apply the first-crossing rule
\eqref{eq:adaptive_res_upper_bound} to each year's $\widehat S_{t,J,K}$
and intersect the annual RES index sets. Denote the intersection by
$\widehat{\mathcal I}$.
The structural Gram matrix $\widehat G_{\psi,t,J}$, instrument
Gram matrix $\widehat G_{b,t,K}$, and matrix $\widehat S_{t,J,K}$
are shared across goods, as is the common RES index set
$\widehat{\mathcal I}$. In our application, both instrument sieves
(cubic BRS and Fourier RFNN) give
$\widehat{\mathcal I}=\{(32,320),(64,640),(128,1280)\}$.
For every $(J,K)\in\widehat{\mathcal I}$, we use $r(J)=\max\{1,\lfloor0.1J\rfloor\}$,
giving $r(J)=3,6,12$, respectively, and compute $\widehat A_{t,J,K}$ for each year using
\eqref{eq:sample_augmented_sieve_matrix}.

\subsection{Construction of restricted sieves}
\label{subsec:engel_restricted_sieves}
For each of the three tests, the restricted sieve $\mathcal H_{0,J}$
imposes the adding-up restriction,
nonnegative budget shares on the expenditure ranges $I_t(c)$, and
the Afriat inequalities \eqref{eq:engel_normalized_afriat} for GARP.
For the test of GARP and quantity monotonicity, we also require
each good's quantity to be nondecreasing in total expenditure on
$I_t(c)$, using the derivative in \eqref{eq:engel_quantity_derivative}.
For the test of GARP and shape invariance, we also impose the
SI representation \eqref{eq:engel_si_composition}, with the
parameterizations and restrictions on $m_{tg}$, $a_{tg}$, and $b_t$
specified in Section~\ref{subsec:engel_si}.

\subsubsection{Adding-up, nonnegativity, and monotonicity}

Let $\iota_8=(1,\ldots,1)'\in\mathbb R^8$ and choose a fixed
$8\times7$ contrast matrix $H$ with $H'H=I_7$ and $\iota_8'H=0$.
For the tests of GARP and GARP with monotonicity, we write
the vector of shares in year $t$ as
$h_t(\log x,c)=\frac18\iota_8+H\Theta_t'\psi_t^J(\log x,c)$, where
$\Theta_t\in\mathbb R^{J\times7}$.
The eight budget shares sum to one for all expenditure levels $x$
and household types $c$.
With the constant in $\psi_t^J$, varying $\Theta_t$ spans the full
linear share sieve subject to adding-up, with a separate coefficient
matrix for each year.

To obtain nonnegative budget shares, we further restrict the
coefficients $\Theta_t$ by imposing $h_{tg}(\log x,c)\geq0$ for all $x\in I_t(c)$
and $g=1,\ldots,8$.
For the test of GARP and quantity monotonicity, we also require each
good's quantity to be nondecreasing in total expenditure on $I_t(c)$.
The quantity derivative is
\begin{equation}
\frac{\partial q_{tg}(x,c)}{\partial x}
=\frac1{p_{tg}}\left\{h_{tg}(\log x,c)
+\frac{\partial h_{tg}(\log x,c)}{\partial\log x}\right\}.
\label{eq:engel_quantity_derivative}
\end{equation}
Since $p_{tg}>0$, quantity monotonicity is equivalent to
$h_{tg}(\log x,c)+\partial h_{tg}(\log x,c)/\partial\log x\geq0$.
For fixed $t$ and $c$, both $h_{tg}(\log x,c)$ and
$h_{tg}(\log x,c)+\partial h_{tg}(\log x,c)/\partial\log x$
are piecewise quadratic in $\log x$.
We impose nonnegativity of budget shares and monotonicity of
quantities in total expenditure segment by segment
using the fact that a quadratic $f(s)=A+Bs+Cs^2$ is nonnegative on
$[a,b]$ if and only if
\begin{equation}
f(a)\geq0,\qquad f(b)\geq0,\qquad
f\!\left(-\frac{B}{2C}\right)\geq0
\quad\text{if }C>0\text{ and }a<-\frac{B}{2C}<b.
\label{eq:engel_quadratic_minimum}
\end{equation}
We impose \eqref{eq:engel_quadratic_minimum} on each spline segment of
$[\log\underline x_t(c),\log\overline x_t(c)]$ for every
$c\in\mathcal C_t$, truncating segments at the range endpoints.

\subsubsection{Generalized axiom of revealed preference}

We impose the Afriat inequalities
\eqref{eq:engel_afriat} jointly on the demand bundles constructed at
the 100 price--expenditure pairs for each household type
(five expenditure levels for each of the 20 annual price vectors).
For each household type $c\in\mathcal C^{\mathrm{GARP}}$, index
the price--expenditure pairs $(p_a,x_a(c))$ by $a=1,\ldots,100$.
Set $p_{ag}=p_{t(a)g}$ and form the demand bundle $q_a(c)$ with
components $q_{ag}(c)=x_a(c) h_{t(a)g}(\log x_a(c),c)/p_{ag}$.
With positive prices, nonnegative bundles, and budget shares
summing to one, these 100 demand bundles $q_a(c)$ are
GARP-rationalizable if and only if there are utility levels $u_a(c)$ and multipliers
$\lambda_a(c)>0$ satisfying \eqref{eq:engel_afriat}.
Following \citet{blundellBrowningCrawford2003Engel}, we interpret
\eqref{eq:engel_afriat} as rationalizability of these 100 demand
bundles $q_a(c)$ for each fixed household type
$c\in\mathcal C^{\mathrm{GARP}}$.

We normalize \eqref{eq:engel_afriat} by setting
$\mu_a(c)=\lambda_a(c)x_a(c)$, $u_1(c)=0$, and
$\sum_{a=1}^{100}\mu_a(c)=100$ for each
$c\in\mathcal C^{\mathrm{GARP}}$.
The equivalent inequalities are
\begin{align}
&u_a(c)-u_b(c)+\mu_a(c)
\left\{\sum_{g=1}^8\frac{p_{ag}}{p_{bg}}
             \frac{x_b(c)}{x_a(c)}h_{t(b)g}(\log x_b(c),c)-1\right\}\geq0,\notag \\
&\mu_a(c)>0,\qquad a,b\in\{1,\ldots,100\},\quad a\ne b,
\quad c\in\mathcal C^{\mathrm{GARP}}.
\label{eq:engel_normalized_afriat}
\end{align}
For each household type $c$, all $100\times99=9{,}900$ ordered comparisons enter
\eqref{eq:engel_normalized_afriat}, including comparisons between
different expenditure levels and years. Across the 408 household types,
we impose $408\times9{,}900=4{,}039{,}200$ normalized Afriat inequalities
for GARP in each of the three tests, at each sieve dimension
$J\in\{32,64,128\}$.

\subsubsection{Shape invariance}
\label{subsec:engel_si}

We impose \eqref{eq:engel_si_composition} separately in each year $t$.
Each good $g$ has its own reference Engel curve $m_{tg}$ for childless
households and vertical shift in budget shares $a_{tg}$.
The horizontal shift in log expenditure $b_t$ is common to all eight goods.
Here $c=(d,\widetilde c)$, where $d$ records the numbers of dependent
children aged 0--4 and aged 5 or above, and $\widetilde c$ contains
head age, region, and quarter.

For each sieve dimension $J$, we represent the SI-restricted
curves using $L_J=\lfloor J/3\rfloor$ quadratic BRS basis functions for each of
$m_{tg}$, $a_{tg}$, and $b_t$, with 10, 21, and 42 basis functions at $J=32,64,128$, respectively.
We use the construction and ordering in Section~\ref{subsec:bspline_sieves}
for all three functions.
For the reference Engel curves $m_{tg}$, we construct the basis from
log expenditure $\log x$, head age, and the region and quarter
indicators. Let $\psi_t^m(\log x,\widetilde c)\in\mathbb R^{L_J}$ collect
the first $L_J$ linearly independent basis functions, including the intercept.\footnote{For all three values of $J$, the basis functions in $\psi_t^m$ have no interior knots in log expenditure.
Thus, for fixed $\widetilde c$, $m_{tg}(\log x,\widetilde c)$ is a polynomial of degree at most two in $\log x$.}

For the vertical shifts in budget shares $a_{tg}$ and the horizontal
shift in log expenditure $b_t$, let $\psi^b_{tk}(d,\widetilde c)$ denote
quadratic BRS functions of the household controls $(d,\widetilde c)$.
We subtract each function's value at $d=0$ and retain the first $L_J$
linearly independent basis functions. Write
$\psi_t^b(d,\widetilde c)
=\bigl(\psi^b_{t1}(d,\widetilde c),\ldots,
\psi^b_{t,L_J}(d,\widetilde c)\bigr)'\in\mathbb R^{L_J}$.
We construct the BRS bases using ranges for the household controls
$(d,\widetilde c)$ that cover the annual sample and the GARP household
types $c\in\mathcal C^{\mathrm{GARP}}$, with zero included in the range
of each child count.

Let $\Theta_t^m,\Theta_t^a\in\mathbb R^{L_J\times7}$ be the
coefficient matrices for $m_{tg}$ and $a_{tg}$, respectively.
Using the contrast matrix $H$, we set
\begin{align}
\bigl(m_{t1}(\log x,\widetilde c),\ldots,m_{t8}(\log x,\widetilde c)\bigr)'
&=\frac18\iota_8+H(\Theta_t^m)'\psi_t^m(\log x,\widetilde c),\notag \\
\bigl(a_{t1}(d,\widetilde c),\ldots,a_{t8}(d,\widetilde c)\bigr)'
&=H(\Theta_t^a)'
\bigl\{\psi_t^b(d,\widetilde c)-\psi_t^b(0,\widetilde c)\bigr\}.
\label{eq:engel_si_reference_shifts}
\end{align}
The common expenditure shift is
\begin{equation}
b_t(d,\widetilde c)=\sum_{k=1}^{L_J}\gamma_{tk}
 \bigl\{\psi^b_{tk}(d,\widetilde c)
             -\psi^b_{tk}(0,\widetilde c)\bigr\}.
\label{eq:engel_si_shift}
\end{equation}
Here $\gamma_{tk}\in\mathbb R$ is the coefficient on the $k$th basis
function in the year-$t$ expenditure shift $b_t$.
Subtracting the basis values at $d=0$ ensures that
$a_{tg}(0,\widetilde c)=b_t(0,\widetilde c)=0$ for every $\widetilde c$.
Since $\iota_8'H=0$, $\sum_{g=1}^8 m_{tg}(\log x,\widetilde c)=1$
for all $x$ and $\widetilde c$. The vertical shifts satisfy
$\sum_{g=1}^8 a_{tg}(d,\widetilde c)=0$ for all $(d,\widetilde c)$. Substituting $m_{tg}$, $a_{tg}$, and $b_t$ into
\eqref{eq:engel_si_composition} gives
\begin{equation}
h_t(\log x,d,\widetilde c)
=\frac18\iota_8
+H(\Theta_t^m)'\psi_t^m\bigl(\log x-b_t(d,\widetilde c),\widetilde c\bigr)+H(\Theta_t^a)'
\bigl\{\psi_t^b(d,\widetilde c)-\psi_t^b(0,\widetilde c)\bigr\}.
\label{eq:engel_si_restricted}
\end{equation}
Here $b_t$ is given by \eqref{eq:engel_si_shift}.
The share system $h=(h_t)_t$ satisfies SI and adding-up by construction.
For a fixed household type $c=(d,\widetilde c)$, $b_t(d,\widetilde c)$ and
$a_{tg}(d,\widetilde c)$ are constant in expenditure.
Hence the budget share $h_{tg}(\log x,d,\widetilde c)
=m_{tg}\bigl(\log x-b_t(d,\widetilde c),\widetilde c\bigr)
+a_{tg}(d,\widetilde c)$ is quadratic in $\log x$.
For every $c\in\mathcal C_t$, we impose $h_{tg}(\log x,c)\geq0$
for all $x\in I_t(c)$ and $g=1,\ldots,8$ by applying
\eqref{eq:engel_quadratic_minimum} to $h_{tg}(\log x,d,\widetilde c)$.
For GARP, we substitute the budget shares $h_{tg}(\log x,c)$ into
\eqref{eq:engel_normalized_afriat} at the fixed budgets.
The utility levels and positive multipliers remain specific to
each household type $c$, and all 4,039,200 comparisons are retained.
The SI share systems $h=(h_t)_t$ of the form
\eqref{eq:engel_si_restricted} that satisfy share nonnegativity and
the GARP inequalities \eqref{eq:engel_normalized_afriat} form the
restricted sieve $\mathcal H_{0,J}$ for the SI test.

\subsection{Computation of \texorpdfstring{$p$}{p}-value lower bounds}
\label{subsec:engel_pvalue_bounds}

Recall from Step~3 of Section~\ref{subsec:engel_testing} that,
for each test and instrument basis,
$p\text{-value}=\min\{1,\,
|\widehat{\mathcal I}|\min_{(J,K)\in\widehat{\mathcal I}}
p_J\}$,
where
$p_J=\mathbb P(\chi^2_{140J}\geq
140J+\sqrt{140J}\widehat W_J)$ is the $p$-value
for the dimension pair $(J,K)$ and
$\widehat W_J=(\widehat Q_J-\widehat D_J)/\widehat V_J$.
Here $\widehat Q_J=Q_J(\widehat h^{\mathrm R}_{J,K})$ is the value of
\eqref{eq:engel_system_criterion} at the restricted fit in Step~2.
If $Q_J$ attains its minimum over $\mathcal H_{0,J}$, we select
$\widehat h^{\mathrm R}_{J,K}$ from the minimizers. Otherwise, for a
prespecified $\varepsilon>0$, we select
$\widehat h^{\mathrm R}_{J,K}\in\mathcal H_{0,J}$ satisfying
\begin{equation}\label{eq:engel_approximate_fit}
Q_J(\widehat h^{\mathrm R}_{J,K})
\leq\min\left\{Q_J(\widetilde h),\,
\inf_{h\in\mathcal H_{0,J}}Q_J(h)+\varepsilon\right\},
\end{equation}
where $\widetilde h=(\widetilde h_t)_t$ is a numerically fitted system of annual share
curves. We verify that $\widetilde h$ satisfies all restrictions in
Section~\ref{subsec:engel_restricted_sieves}, including GARP across years.
If the infimum is not attained, it is strictly below the feasible value
$Q_J(\widetilde h)$, so a fit satisfying \eqref{eq:engel_approximate_fit} exists.\footnote{Several fits may minimize $Q_J$ or satisfy
\eqref{eq:engel_approximate_fit}. We give a measurable rule for
selecting one in Step~2, assuming $Q_J(\widetilde h)$ is measurable.
For $m=1,2,\ldots$, restrict the coefficients and utilities to $[-m,m]$
and the Afriat multipliers to $[1/m,m]$. These sets cover all feasible vectors.
On each nonempty set, $Q_J$ attains its minimum by compactness.
We break ties by minimizing the coordinates
successively in a fixed order. We take the first minimizer attaining
the overall infimum or, if none does, the first satisfying
\eqref{eq:engel_approximate_fit}. To verify measurability, fix a rational
$r$. By compactness and continuity, each minimum is at most $r$ exactly
when rational points in the box can satisfy all constraints, including
the objective bound $r$ and equalities fixing earlier minima, to arbitrary
accuracy. This uses only countably many measurable comparisons.}

Whether the minimum is attained or not, $\widehat Q_J\leq Q_J(\widetilde h)$.
Thus we can use $\overline Q_J=Q_J(\widetilde h)$ as an upper bound on
$\widehat Q_J$ without computing $\widehat h^{\mathrm R}_{J,K}$ exactly.
For each $(J,K)\in\widehat{\mathcal I}$, we bound $\widehat W_J$ from
above using $\widehat Q_J\leq\overline Q_J$, a lower bound $\underline D_J$
on the diagonal component $\widehat D_J$ in \eqref{eq:engel_system_statistic},
and $\widehat D_J/\sqrt{160J}\leq\widehat V_J\leq\widehat D_J$.
Since the chi-squared tail is decreasing, an upper bound on
$\widehat W_J$ gives a lower bound $\underline p_J$ on $p_J$.

To construct $\underline D_J$ for GARP and GARP with monotonicity tests,
we allow each share function $h_{tg}$ to vary independently over
$\operatorname{span}\{\psi_{t1},\ldots,\psi_{tJ}\}$ for every year
$t$ and good $g=1,\ldots,8$. This larger class contains
$\mathcal H_{0,J}$ and imposes no adding-up, nonnegativity,
monotonicity, or GARP restrictions.
Let $D_J(h)$ denote the diagonal component in
\eqref{eq:engel_system_statistic} evaluated at $h$.
Over this class, $D_J(h)$ is a
weighted least-squares criterion, with weights
$\|\widehat A_{t,J,K}\widehat G_{b,t,K}^{-1/2}b_t^K(W_{it})\|^2/n_t$.
For each year and good, we compute the weighted projection of
observed budget shares onto the span of the evaluated basis functions
$\psi_t^J(X_{it})$ by solving the weighted normal equations.
The solutions are global minimizers because the criterion is
quadratic and convex in the spline coefficients.
Evaluating $D_J(h)$ at these global minimizers gives the lower
bound $\underline D_J$.
Since the larger function class contains $\mathcal H_{0,J}$,
$\underline D_J\leq D_J(h)$ for every $h\in\mathcal H_{0,J}$.

For the SI with GARP test, we construct the larger class from
\eqref{eq:engel_si_composition}. For $(J,K)\in\widehat{\mathcal I}$,
the reference curve $m_{tg}(\log x,\widetilde c)$ is quadratic in $\log x$,
so the SI representation can be written exactly as
\[
h_{tg}(\log x,d,\widetilde c)
=m_{tg}(\log x,\widetilde c)+a_{tg}(d,\widetilde c)-b_t(d,\widetilde c)
\frac{\partial m_{tg}(\log x,\widetilde c)}{\partial\log x}
+\frac{b_t(d,\widetilde c)^2}{2} 
\frac{\partial^2 m_{tg}(\log x,\widetilde c)}{\partial(\log x)^2}.
\]
Substituting $m_{tg}$ from \eqref{eq:engel_si_reference_shifts}
and $b_t$ from \eqref{eq:engel_si_shift} into
$-b_t\,\partial m_{tg}/\partial\log x$
gives products of one coefficient of $m_{tg}$ and one coefficient
of $b_t$. The term
$\tfrac12 b_t^2\,\partial^2 m_{tg}/\partial(\log x)^2$
involves
products of one coefficient of $m_{tg}$ and two coefficients of $b_t$.
We retain the resulting products of basis functions and their
derivatives, and assign each its own free coefficient.
These coefficients are no longer required to equal products of the
original coefficients of $m_{tg}$ and $b_t$.
This gives a linear function class containing every SI share system.
We minimize the weighted least-squares criterion $D_J(h)$ in
\eqref{eq:engel_system_statistic} over this larger class. The weights are
$\|\widehat A_{t,J,K}\widehat G_{b,t,K}^{-1/2}b_t^K(W_{it})\|^2/n_t$.
For each year and good, we solve the weighted normal equations
for the resulting basis functions.
The solutions are global minimizers because $D_J(h)$ is quadratic
and convex in the free coefficients.
Evaluating $D_J(h)$ at these global minimizers gives the lower
bound $\underline D_J$.
Since the larger function class contains the SI restricted sieve
$\mathcal H_{0,J}$, $\underline D_J\leq D_J(h)$ for every
$h\in\mathcal H_{0,J}$.

To convert $\overline Q_J$ and $\underline D_J$ into a $p$-value lower bound,
define the annual residual covariance blocks
$\widehat\Omega_{t,J}=n_t^{-1}\sum_{i=1}^{n_t}
\bigl(\widehat A_{t,J,K}\widehat G_{b,t,K}^{-1/2}
b_t^K(W_{it})b_t^K(W_{it})'\widehat G_{b,t,K}^{-1/2}
\widehat A_{t,J,K}'\bigr)\otimes
\bigl(\{Y_{it}-\widehat h^{\mathrm R}_{t,J,K}(X_{it})\}
\{Y_{it}-\widehat h^{\mathrm R}_{t,J,K}(X_{it})\}'\bigr)$.
Their block-diagonal matrix is
$\widehat\Omega_J=\operatorname{diag}(\widehat\Omega_{1974,J},\ldots,
\widehat\Omega_{1993,J})$.
From \eqref{eq:engel_system_statistic},
$\widehat D_J=\operatorname{tr}(\widehat\Omega_J)$ and
$\widehat V_J=\|\widehat\Omega_J\|_F$.
Each summand in $\widehat\Omega_{t,J}$ is the Kronecker product of two positive semidefinite matrices of dimensions $J\times J$ and $8\times8$. Thus, $\widehat\Omega_J$ is positive semidefinite and its $20$ annual blocks give $\operatorname{rank}(\widehat\Omega_J)\leq20\times8J=160J$. We have $\widehat D_J/\sqrt{160J}\leq\widehat V_J\leq\widehat D_J$, where the first inequality follows by applying Cauchy--Schwarz to the at most $160J$ nonzero eigenvalues of $\widehat\Omega_J$ and the second follows from their nonnegativity.
At the restricted fit $\widehat h^{\mathrm R}_{J,K}$,
$\widehat Q_J\leq\overline Q_J$ and $\widehat D_J\geq\underline D_J$.
If $\underline D_J>\overline Q_J$, the numerator $\widehat Q_J-\widehat D_J$ is
negative, so $\widehat V_J\leq\widehat D_J$ gives
$\widehat W_J=(\widehat Q_J-\widehat D_J)/\widehat V_J\leq\widehat Q_J/\widehat D_J-1
\leq\overline Q_J/\underline D_J-1$.
For $0<\underline D_J\leq\overline Q_J$,
$\widehat V_J\geq\underline D_J/\sqrt{160J}$ and
$\overline Q_J-\underline D_J\geq0$, so
$\widehat W_J\leq(\overline Q_J-\underline D_J)/\widehat V_J
\leq\sqrt{160J}(\overline Q_J/\underline D_J-1)$.
Substituting the corresponding upper bound for $\widehat W_J$
into the definition of $p_J$ gives the lower bound
$\underline p_J$ because the chi-squared tail is decreasing.
The lower bound $\underline p_J$ holds for every $h\in\mathcal H_{0,J}$
with $Q_J(h)\leq\overline Q_J$.
The Bonferroni-adjusted lower bound is
$\min\{1,|\widehat{\mathcal I}|\min_{(J,K)\in\widehat{\mathcal I}}\underline p_J\}$.
Table~\ref{tab:engel_npiv_by_j} reports $\overline Q_J$, $\underline D_J$
and $\underline p_J$ for each dimension. All six adjusted lower bounds
in Table~\ref{tab:engel_npiv_adaptive} equal one. In both Engel applications
we round upper bounds up and lower bounds down when reporting them.

\begin{table}[htbp]
\centering
\caption{Lower bounds on $p$-values for mean Engel curve tests, by sieve dimension}
\label{tab:engel_npiv_by_j}
\small\setstretch{1.1}
\setlength{\tabcolsep}{3pt}
\begin{tabular*}{\textwidth}{@{\extracolsep{\fill}}lcrrrrrr@{}}
\toprule
& & \multicolumn{3}{c}{Cubic BRS IV}
  & \multicolumn{3}{c}{Fourier RFNN IV}\\
\cmidrule(lr){3-5}\cmidrule(l){6-8}
Hypothesis & $J$
 & \multicolumn{1}{c}{$\overline Q_J$}
 & \multicolumn{1}{c}{$\underline D_J$}
 & \multicolumn{1}{c}{$\underline p_J$}
 & \multicolumn{1}{c}{$\overline Q_J$}
 & \multicolumn{1}{c}{$\underline D_J$}
 & \multicolumn{1}{c}{$\underline p_J$}\\
\midrule
GARP & 32 & 3.3405 & 31.0226 & 0.7345 & 3.2045 & 31.0645 & 0.7356\\
 & 64 & 11.0767 & 60.6844 & 0.7172 & 7.1186 & 60.7581 & 0.7327\\
 & 128 & 7.6391 & 108.7772 & 0.7439 & 10.3177 & 108.8744 & 0.7382\\
GARP + monotonicity & 32 & 8.2920 & 31.0226 & 0.6960 & 7.8470 & 31.0645 & 0.6996\\
 & 64 & 15.0336 & 60.6844 & 0.7013 & 11.1163 & 60.7581 & 0.7171\\
 & 128 & 17.0033 & 108.7772 & 0.7238 & 19.1929 & 108.8744 & 0.7190\\
GARP + SI & 32 & 31.3592 & 31.8304 & 0.5013 & 29.8016 & 31.8550 & 0.5153\\
 & 64 & 32.5025 & 52.4028 & 0.6040 & 31.7168 & 52.5703 & 0.6086\\
 & 128 & 57.9555 & 77.5345 & 0.5695 & 57.0408 & 77.6491 & 0.5730\\
\bottomrule
\end{tabular*}
\end{table}

\section{Implementation of the Quantile Engel Curve Tests}
\label{app:quantile_engel}

This appendix provides details on the data and implementation of the Engel curve tests in
Section~\ref{subsec:empirical_quantile_engel}.

\subsection{Sample, expenditure, and prices}
\label{subsec:quantile_engel_data}

We follow the sample selection and choice of goods in
\citet[Section~6]{blundellKristensenMatzkin2014Bounding}, who use
the Family Expenditure Survey data assembled by
\citet{blundellBrowningCrawford2008Bounds}. We use
the public replication files for these data~(\href{https://www.econometricsociety.org/publications/econometrica/2008/11/01/best-nonparametric-bounds-demand-responses}{link})
and follow the accompanying data preparation procedures. We focus on
the 1983--1990 sample of couples with at least one child and at
least one car, and consider two goods: food and a composite of
other nondurables and services. The final sample contains
13,093 household observations.

We adjust expenditure on the two goods and household income for
household size using the OECD equivalence scale adopted by
\citet{blundellBrowningCrawford2008Bounds}. We divide both by
$1+0.29n_{\mathrm{children}}$, where $n_{\mathrm{children}}$ is the
number of children. We treat this adjustment as sufficient for
pooling households with different compositions.

We obtain annual RPI data from the public
replication archive of
\citet{debKitamuraQuahStoye2023Revealed}~(\href{https://zenodo.org/records/6310156}{link}).
Let $p_{jt}^{\mathrm{raw}}$ denote the annual RPI for original good $j$
in year $t$. We divide these indices by 100 to change their base
value from 100 to one. For household $i$ in year $t$, $w_{ijt}$
equals expenditure on original good $j$ divided by total expenditure
on food, other nondurables, and services.
For each year, we average these shares across
households. A good's weight within a group is its mean share divided
by the sum of mean shares for that group. Writing $j\in g$ for the
original goods in group $g$, we set
\[
\bar w_{jt}=\frac1{n_t}\sum_{i=1}^{n_t}w_{ijt},\qquad
p_{gt}^{0}=\sum_{j\in g}
\frac{\bar w_{jt}}{\sum_{k\in g}\bar w_{kt}}
\frac{p_{jt}^{\mathrm{raw}}}{100}.
\]
We apply the formula to food and to the composite of other
nondurables and services, obtaining $p_{1t}^{0}$ and $p_{2t}^{0}$.
We also apply it to the original other-nondurable group in the
public programs and denote its price index by
$p_{\mathrm{other\ nondurables},t}^{0}$.
Taking other nondurables as the numeraire, we use the relative
prices $p_t=(p_{1t}^{0},p_{2t}^{0})'/p_{\mathrm{other\ nondurables},t}^{0}$.
We divide adjusted expenditure and income by
$p_{\mathrm{other\ nondurables},t}^{0}$ as well to obtain $x$ and $I$.
Dividing prices and expenditure by the same index leaves
quantities $x h/p$ unchanged.

\subsection{Sieve construction}
\label{subsec:quantile_engel_sieves}

For each year, we map the observed ranges of $X_{it}$ and $W_{it}$
to $[0,1]$ and construct the structural sieve $\psi_t^J(X)$ and
instrument sieve $b_t^K(W)$ using the univariate BRS construction
in Section~\ref{subsec:bspline_sieves}.
The structural basis functions are quadratic, and the instrument
basis functions are cubic. We retain linearly independent
directions in their original order using the annual covariate
matrices.

We set $K(J)=10J$ and retain the first $r=\max\{1,\lfloor J/10\rfloor\}$ instrument basis functions.
We apply the dimension selection rule separately to each year's
sample. With $d_x=1$, the starting dimension is 3 under NPQIV and 4 under QR. The intersection of the annual RES index sets is $\{(3,30)\}$ for NPQIV and $\{(4,40),(8,80),(16,160)\}$ for QR. 

For each test, quantile $\tau$, and $(J,K)\in\widehat{\mathcal I}$, we
construct the restricted sieve $\mathcal H_{0,J}$ following the
mean Engel curve analysis in
Section~\ref{subsec:engel_restricted_sieves}.
In each year $t$, we let the food share curve $h_{t,\tau}$ vary
over $\operatorname{span}\{\psi_{tj}:1\leq j\leq J_{\mathrm R,t}\}$ and write
the other good's share as $1-h_{t,\tau}$.
The two shares therefore sum to one. We impose nonnegativity of both shares
on $[\min_i x_{it},\max_i x_{it}]$ in each year.
For the test of GARP and quantity monotonicity, we also impose
$0\leq h_{t,\tau}+\partial h_{t,\tau}/\partial\log x\leq1$
throughout the same range.
We impose these restrictions on each quadratic spline segment
as in \eqref{eq:engel_quadratic_minimum}.
For GARP, we use the 152 price--expenditure pairs in
Section~\ref{subsec:empirical_quantile_engel}, formed from nineteen
expenditure quantiles in each of the eight years.
For each quantile $\tau$, let $u_a$ and $\lambda_a>0$ be the
Afriat utility level and multiplier associated with pair
$a=1,\ldots,152$.
We set $\mu_a=\lambda_a x_a$, fix the utility origin at $u_1=0$,
and fix the common scale of the utilities and multipliers by
requiring $\sum_{a=1}^{152}\mu_a=100$.
We then impose the two-good version of the normalized Afriat
inequalities \eqref{eq:engel_normalized_afriat} on all
$152\times151$ ordered comparisons.

The annual BRS curve systems $h=(h_{t,\tau})_{t=1983}^{1990}$
with nonnegative shares for which there exist utility levels
$u_a$ and positive multipliers $\mu_a$ satisfying all
$152\times151$ normalized Afriat inequalities therefore form
$\mathcal H_{0,J}$ for the GARP test.
Adding quantity monotonicity for both goods on the annual
expenditure ranges gives $\mathcal H_{0,J}$ for the joint test.

\subsection{Computation of \texorpdfstring{$p$}{p}-value lower bounds}
\label{subsec:quantile_engel_pvalue_bounds}

As in Section~\ref{subsec:empirical_quantile_engel}, we define
$p\text{-value}=\min\{1,\,
|\widehat{\mathcal I}|\min_{(J,K)\in\widehat{\mathcal I}}p_J\}$
for both NPQIV and QR, at each quantile \(\tau\) and for each test.
Here $p_J=\mathbb P(\chi^2_{8J}\geq8J+\sqrt{8J}\widehat W_J)$
is the $p$-value for the dimension pair $(J,K)$, where
$\widehat W_J=(\widehat Q_J-\widehat D_J)/\widehat V_J$ and
$\widehat V_J=\tau(1-\tau)\sqrt{8J}$.
For a system of annual share curves $h=(h_{t,\tau})_{t=1983}^{1990}$, the
unpenalized criterion $Q_J(h)$ and its diagonal component $D_J(h)$ are
\begin{equation}\label{eq:quantile_engel_statistic}
\begin{aligned}
Q_J(h)&=\sum_t\frac1{n_t}
\left\|\sum_{i=1}^{n_t}
\widehat A_{t,J,K}\widehat G_{b,t,K}^{-1/2}b_t^K(W_{it})
\bigl[\mathds{1}\{Y_{it}\leq h_{t,\tau}(X_{it})\}-\tau\bigr]
\right\|^2,\\
D_J(h)&=\sum_t\frac1{n_t}\sum_{i=1}^{n_t}
\left\|\widehat A_{t,J,K}\widehat G_{b,t,K}^{-1/2}b_t^K(W_{it})\right\|^2
\bigl[\mathds{1}\{Y_{it}\leq h_{t,\tau}(X_{it})\}-\tau\bigr]^2.
\end{aligned}
\end{equation}
In Step~2, we select the restricted fit
$\widehat h^{\mathrm R}_{J,K}=(\widehat h^{\mathrm R}_{t,J,K})_{t=1983}^{1990}$
using the penalized criterion $Q_J(h)+P(h)$ over the restricted sieve
$\mathcal H_{0,J}$ in Section~\ref{subsec:quantile_engel_sieves}, where
\[
P(h)=\sum_t P_t(h_{t,\tau}),\qquad
P_t(h_{t,\tau})=n_t\lambda_{n_t}P_{n_t}(h_{t,\tau})=9P_{n_t}(h_{t,\tau}).
\]
Each year contributes $n_t$ times the criterion in \eqref{eq:regularized_restricted_fit},
with $P_{n_t}$ normalized by the sample variance of the food budget share
in year $t$. The penalty enters $\widehat W_J$ only through the restricted
fit, since $\widehat Q_J=Q_J(\widehat h^{\mathrm R}_{J,K})$ and
$\widehat D_J=D_J(\widehat h^{\mathrm R}_{J,K})$.
Since $\widehat V_J>0$ is known, an upper bound on
$\widehat Q_J-\widehat D_J$ gives a lower bound on $p_J$.

Let $\widetilde h\in\mathcal H_{0,J}$ be a numerically fitted system of share curves
and set $U_J=Q_J(\widetilde h)+P(\widetilde h)$. If $Q_J(h)+P(h)$ attains its minimum, we select
$\widehat h^{\mathrm R}_{J,K}$ from the minimizers. Otherwise, as in
\eqref{eq:engel_approximate_fit}, we select a feasible fit whose penalized
criterion value is within a prespecified $\varepsilon>0$ of the infimum
and does not exceed $U_J$. In both cases,
$\widehat Q_J+P(\widehat h^{\mathrm R}_{J,K})\leq U_J$.\footnote{The restricted fit in Step~2 need not be unique.
We give a measurable rule for selecting $\widehat h^{\mathrm R}_{J,K}$,
assuming $U_J$ is measurable.
For $m=1,2,\ldots$, restrict the spline coefficients and utility levels
$u_a$ to $[-m,m]$ and the normalized multipliers $\mu_a$ to $[1/m,m]$.
For each $m$, we consider the indicator vectors in
\eqref{eq:quantile_engel_statistic} in lexicographic order.
For each vector, we restrict the feasible set by imposing
$h_{t,\tau}(X_{it})\geq Y_{it}$ if entry $(i,t)$ is one and
$h_{t,\tau}(X_{it})\leq Y_{it}-1/m$ if it is zero.
Every feasible parameter vector belongs to one of these sets for some $m$.
On each nonempty set, $Q_J(h)$ is constant and $P(h)$ is continuous,
so $Q_J(h)+P(h)$ attains its minimum by compactness.
We break ties by minimizing the coordinates successively in a fixed order.
We take the first minimizer attaining the overall infimum or, if none
does, the first whose penalized criterion value is within $\varepsilon$
of the infimum and at most $U_J$. For each fixed indicator vector,
the measurability argument in Appendix~\ref{subsec:engel_pvalue_bounds} applies.}

To bound $\widehat Q_J-\widehat D_J$ from above, we replace $Q_J(h)$
in the penalized criterion by a weighted average of $Q_J(h)$ and $D_J(h)$.
For $0\leq a_J<1$, let $L_J$ be a lower bound on
$a_J Q_J(h)+(1-a_J)D_J(h)+P(h)$ over $\mathcal H_{0,J}$.
Since $\widehat h^{\mathrm R}_{J,K}\in\mathcal H_{0,J}$, we have
$a_J\widehat Q_J+{(1-a_J)}\widehat D_J+P(\widehat h^{\mathrm R}_{J,K})\geq L_J$.
Combining the lower bound $L_J$ with
$\widehat Q_J+P(\widehat h^{\mathrm R}_{J,K})\leq U_J$
and canceling the penalty gives
$(1-a_J)(\widehat Q_J-\widehat D_J)\leq U_J-L_J$.
Using $\widehat V_J=\tau(1-\tau)\sqrt{8J}$, we then obtain
\[
\widehat W_J\leq\frac{U_J-L_J}{(1-a_J)\widehat V_J},
\qquad
\underline p_J=\mathbb P\!\left(\chi^2_{8J}\geq
8J+\frac{U_J-L_J}{(1-a_J)\tau(1-\tau)}\right)\leq p_J.
\]
We choose a common weight $a_J$ for all eight years to tighten the
upper bound $(U_J-L_J)/(1-a_J)$ on $\widehat Q_J-\widehat D_J$.

It remains to show how to compute $L_J$ for a given $a_J$.
The Afriat inequalities in Section~\ref{subsec:quantile_engel_sieves}
link the share curves across years. We omit them so that we can bound each year's
contribution separately. Since omitting the Afriat inequalities cannot
increase the infimum of $a_J Q_J(h)+(1-a_J)D_J(h)+P(h)$, the sum of the
annual lower bounds is valid over $\mathcal H_{0,J}$.

Consider a single year~$t$. By \eqref{eq:quantile_engel_statistic},
the year's contributions to $Q_J(h)$ and $D_J(h)$ depend on the share
curve $h_{t,\tau}$ only through the $n_t$ indicators
$\mathds{1}\{Y_{it}\leq h_{t,\tau}(X_{it})\}$, one for each household.
For each household~$i$, we compute lower and upper bounds on the
fitted food share $h_{t,\tau}(X_{it})$ as the spline coefficients
vary over a given range. The indicator is zero if the upper bound
is below the observed food share $Y_{it}$ and one if the lower bound
is at least $Y_{it}$. Otherwise, we allow either value.
We bound the penalty $P_t(h_{t,\tau})$ separately because it can vary
even when all the indicators are fixed.

The restriction $0\leq h_{t,\tau}(\log x)\leq1$ over the
observed expenditure range gives bounds on each spline coefficient.
The Cartesian product of the coefficient intervals contains the
coefficient vector of every feasible share curve. We split one
interval at a time and obtain a lower bound on the year's contribution
to $a_J Q_J(h)+(1-a_J)D_J(h)+P(h)$ in each resulting region.
Splitting an interval can determine the values of more indicators
in \eqref{eq:quantile_engel_statistic}. Since $h_{t,\tau}(X_{it})$ is
linear in the coefficients, the interval endpoints give bounds on
each household's fitted food share. Suppose household~$i$ spends
$25\%$ of its budget on food. If the fitted share lies in $[0.20,0.30]$,
we allow the indicator to take either value. After a split, we
recompute the bounds in each smaller region. If the upper bound
falls to $0.24$, the indicator is zero throughout that region.
If the lower bound is at least $0.25$, the indicator is one.
For both NPQIV and QR, we use the bounds on fitted shares to determine
which indicators are fixed in each region. The two methods differ in
how they handle the indicators that remain undetermined.

For NPQIV, if at most six of the $n_t$ indicators for year~$t$ remain
undetermined in a region, we enumerate all combinations of their values.
Suppose, for example, that the bounds on fitted shares determine
$n_t-2$ indicators. We hold these indicators fixed and assign the
remaining two the values $(0,0)$, $(0,1)$, $(1,0)$, and $(1,1)$ in turn.
For each pair, we compute the year's contribution to
$a_J Q_J(h)+(1-a_J)D_J(h)$. Every coefficient vector in the region
yields one of the four pairs, so the smallest of the four contributions
is a lower bound even if some pairs are infeasible.

For NPQIV, if more than six indicators remain undetermined in a region,
we bound the annual contributions to $Q_J(h)$ and $D_J(h)$ separately.
For $D_J(h)$, we use
$\min\{\tau^2,(1-\tau)^2\}$ to bound the squared residual from below
whenever the indicator is undetermined.
For $Q_J(h)$, consider one component of the vector sum over $i$ in
\eqref{eq:quantile_engel_statistic}. We first sum the contributions of
households whose indicators are determined in the region. For each
remaining household, we compute its contribution twice, once with the
residual equal to $-\tau$ and once with the residual equal to $1-\tau$.
Adding the smaller of the two contributions for each remaining household
to the initial sum gives the lower endpoint of an interval containing
this component. Adding the larger contributions instead gives the upper
endpoint. If the interval contains zero, we use zero as a lower bound
on the squared component. Otherwise, we square the endpoint closest to
zero. Summing these lower bounds over all components and dividing by
$n_t$ gives a lower bound on the year's contribution to $Q_J(h)$.

Having bounded the year's contribution to $a_J Q_J(h)+(1-a_J)D_J(h)$,
we next bound the penalty $P_t(h_{t,\tau})$ from below.
For NPQIV ($J_{\mathrm R,t}=J=3$ in every year), we use a quadratic
basis that is orthogonal in the year-$t$ sample.
In this basis, $P_t(h_{t,\tau})$ is a weighted sum of the
squared linear and quadratic coefficients. We minimize each weighted
square over the corresponding coefficient interval. The sum of the two
minima gives a lower bound on $P_t(h_{t,\tau})$.
We can add the bounds on the penalty and the year's contribution
to $a_J Q_J(h)+(1-a_J)D_J(h)$ because both hold throughout the region,
even if no coefficient vector attains both.

For QR, let $\delta_{it}=\mathds{1}\{Y_{it}\leq h_{t,\tau}(X_{it})\}$.
For any $v\in\mathbb R^J$, completing the square in the year-$t$
contribution to $Q_J(h)$ in \eqref{eq:quantile_engel_statistic} gives
\[
\frac{1}{n_t}\left\|\sum_{i=1}^{n_t}
\widehat A_{t,J,K}\widehat G_{b,t,K}^{-1/2}b_t^K(W_{it})(\delta_{it}-\tau)\right\|^2
\geq -\frac{\|v\|^2}{n_t}+\frac{2}{n_t}\sum_{i=1}^{n_t}
v'\widehat A_{t,J,K}\widehat G_{b,t,K}^{-1/2}b_t^K(W_{it})(\delta_{it}-\tau).
\]
Multiplying the right-hand side by $a_J$ and adding $1-a_J$ times the
year's contribution to $D_J(h)$ gives a constant plus one term per household,
\begin{equation}\label{eq:quantile_engel_household_bound}
\begin{aligned}
-\frac{a_J\|v\|^2}{n_t}+\frac{1}{n_t}\sum_{i=1}^{n_t}
&\Bigl[2a_J v'\widehat A_{t,J,K}\widehat G_{b,t,K}^{-1/2}b_t^K(W_{it})(\delta_{it}-\tau)\\
&\quad {}+(1-a_J)\left\|\widehat A_{t,J,K}\widehat G_{b,t,K}^{-1/2}b_t^K(W_{it})\right\|^2
(\delta_{it}-\tau)^2\Bigr].
\end{aligned}
\end{equation}
For each household $i$ with an undetermined indicator, we minimize the
$i$th summand in \eqref{eq:quantile_engel_household_bound} over
$\delta_{it}\in\{0,1\}$. Let $\theta$ denote the spline coefficients and write
the penalty $P_t(h_{t,\tau})$ as $P_t(\theta)$. We use coordinate
descent to find an approximate minimizer $\theta^0$ of $P_t$ subject to
$\underline\theta_j\leq\theta_j\leq\overline\theta_j$ for all $j$.
We use convexity, then minimize each linear term at an endpoint.
\[
\begin{aligned}
P_t(\theta)
&\geq P_t(\theta^0)+\sum_j \frac{\partial P_t}{\partial\theta_j}(\theta^0)(\theta_j-\theta_j^0)\\
&\geq P_t(\theta^0)+\sum_j
\begin{cases}
\frac{\partial P_t}{\partial\theta_j}(\theta^0)(\underline\theta_j-\theta_j^0)
& \text{if }\frac{\partial P_t}{\partial\theta_j}(\theta^0)\geq0,\\
\frac{\partial P_t}{\partial\theta_j}(\theta^0)(\overline\theta_j-\theta_j^0)
& \text{if }\frac{\partial P_t}{\partial\theta_j}(\theta^0)<0.
\end{cases}
\end{aligned}
\]
Since $P_t\geq0$, we replace any negative penalty bound by zero.
Adding the bound from \eqref{eq:quantile_engel_household_bound} gives a
lower bound on the year's contribution to
$a_J Q_J(h)+(1-a_J)D_J(h)+P(h)$.\footnote{For QR, we can tighten the bound one household at a time.
Suppose only $\theta_j$ varies and $Y_{it}=0.25$. If the fitted share is below
$0.25$, household~$i$'s contribution to \eqref{eq:quantile_engel_household_bound}
is, say, $0.02$ above its minimum. Suppose reaching $0.25$ raises the
linear bound on $P_t$ by $0.04$ above its minimum. We can add
$\min\{0.02,0.04\}=0.02$ to the sum of the minima. The same change in
$\theta_j$ may raise the fitted shares of several households. In this
example, however, the total increase in the linear bound on $P_t$ is
still $0.04$. We need only $0.02$ of this increase for household~$i$,
leaving at most $0.02$ for all other households combined.}

For each year~$t$, we take the smallest lower bound across regions
because every admissible coefficient vector belongs to at least one
region.
Summing the eight annual lower bounds gives $L_J$ and hence
$\underline p_J$ for each $(J,K)\in\widehat{\mathcal I}$.
The Bonferroni-adjusted lower bound is
$\min\{1,|\widehat{\mathcal I}|\min_{(J,K)\in\widehat{\mathcal I}}\underline p_J\}$.
Table~\ref{tab:quantile_engel_by_j} reports the weights and bounds by sieve
dimension for the tests in Table~\ref{tab:quantile_engel_adaptive}.

\begin{table}[!htbp]
\centering
\caption{Lower bounds on $p$-values for quantile Engel curve tests with the penalty}
\label{tab:quantile_engel_by_j}
\small\setstretch{1.1}
\begin{threeparttable}
\setlength{\tabcolsep}{3pt}
\begin{tabular*}{\textwidth}{@{\extracolsep{\fill}}cccrrrrrr@{}}
\toprule
& & & \multicolumn{3}{c}{GARP}
  & \multicolumn{3}{c}{GARP and monotonicity}\\
\cmidrule(lr){4-6}\cmidrule(l){7-9}
$\tau$ & $J$ & $a_J$
 & \multicolumn{1}{c}{$U_J$}
 & \multicolumn{1}{c}{$L_J$}
 & \multicolumn{1}{c}{$\underline p_J$}
 & \multicolumn{1}{c}{$U_J$}
 & \multicolumn{1}{c}{$L_J$}
 & \multicolumn{1}{c}{$\underline p_J$}\\
\midrule
\multicolumn{9}{@{}l}{\textit{Panel A: NPQIV}}\\
0.25 & 3 & $25/32$ & 13.0341 & 13.4548 & 0.9522 & 13.0539 & 13.4548 & 0.9414\\
0.50 & 3 & $39/64$ & 14.8319 & 16.5482 & 0.9998 & 14.8319 & 16.5482 & 0.9998\\
0.75 & 3 & $87/128$ & 16.2196 & 16.8561 & 0.9590 & 16.2196 & 16.8561 & 0.9590\\
\multicolumn{9}{@{}l}{\textit{Panel B: QR}}\\
0.25 & 4 & $3/8$ & 18.7872 & 19.0377 & 0.5751 & 19.0000 & 19.0377 & 0.4828\\
 & 8 & $3/8$ & 21.2777 & 20.8532 & 0.3546 & 22.1100 & 22.4511 & 0.5801\\
 & 16 & $1/4$ & 22.7587 & 22.4150 & 0.4233 & 23.9490 & 24.1865 & 0.5256\\
0.50 & 4 & $3/8$ & 21.5271 & 23.2702 & 0.9350 & 21.5905 & 23.2702 & 0.9260\\
 & 8 & $3/8$ & 23.9760 & 25.2650 & 0.7591 & 24.4201 & 25.2650 & 0.6674\\
 & 16 & $3/8$ & 25.8782 & 25.5898 & 0.4378 & 26.4972 & 25.5898 & 0.3449\\
0.75 & 4 & $7/16$ & 22.4884 & 22.3682 & 0.4114 & 22.5263 & 22.5866 & 0.4953\\
 & 8 & $7/16$ & 23.6419 & 23.1143 & 0.3121 & 23.7378 & 23.2479 & 0.3229\\
 & 16 & $5/16$ & 25.9894 & 24.5733 & 0.2390 & 26.5805 & 25.1346 & 0.2348\\
\bottomrule
\end{tabular*}
\begin{tablenotes}[flushleft]
\tablenote $U_J\geq\inf_{h\in\mathcal H_{0,J}}\{Q_J(h)+P(h)\}$ and
$L_J\leq\inf_{h\in\mathcal H_{0,J}}\{a_J Q_J(h)+(1-a_J)D_J(h)+P(h)\}$.
The bounds apply to different criteria, so $L_J$ can exceed $U_J$.
\end{tablenotes}
\end{threeparttable}
\end{table}
\FloatBarrier

\subsection{Results without regularization}
\label{subsec:quantile_engel_unpenalized}

As a robustness check, we examine whether our rejection decisions
depend on the penalty. We set $\lambda_{n_t}=0$ in every year and keep
the sample, candidate dimensions, and restrictions fixed. The criterion
in Step~2 then reduces to $Q_J(h)$ in \eqref{eq:quantile_engel_statistic},
which depends on $h$ only through the indicator vector. Because this
vector takes only finitely many values, $Q_J(h)$ attains its minimum
over the nonempty sieve $\mathcal H_{0,J}$.
If several systems attain the minimum, we select $\widehat h^{\mathrm R}_{J,K}$
as in Appendix~\ref{subsec:quantile_engel_pvalue_bounds}.

For each $(J,K)\in\widehat{\mathcal I}$, we again obtain a lower bound
on $p_J$ without computing the restricted fit exactly.
Since $\widehat V_J=\tau(1-\tau)\sqrt{8J}$ is known, we need only an
upper bound on $\widehat Q_J$ and a lower bound on $\widehat D_J$.
Evaluating $Q_J$ at a feasible system of share curves
$\widetilde h\in\mathcal H_{0,J}$ gives
$\widehat Q_J\leq\overline Q_J=Q_J(\widetilde h)$.
To construct $\underline D_J$, write the weights in $D_J(h)$ as
$\ell_{it}=\|\widehat A_{t,J,K}\widehat G_{b,t,K}^{-1/2}
b_t^K(W_{it})\|^2/n_t$.
The squared indicator residual equals either $\tau^2$ or $(1-\tau)^2$.
Hence
$\widehat D_J\geq\min\{\tau^2,(1-\tau)^2\}\sum_{t,i}\ell_{it}$.
At $\tau=0.5$, we have $\tau^2=(1-\tau)^2=1/4$, so we can
set $\underline D_J=\widehat D_J=\frac14\sum_{t,i}\ell_{it}$.
For $\tau\in\{0.25,0.75\}$, we use
$\widehat Q_J\leq\overline Q_J$ to sharpen the lower bound.
Since the square of an indicator equals the indicator itself, expanding the square in $D_J(\widehat h^{\mathrm R}_{J,K})$ in \eqref{eq:quantile_engel_statistic} gives
\begin{equation}
\widehat D_J
=\tau(1-\tau)\sum_{t,i}\ell_{it}
+\sum_{t,i}(1-2\tau)\ell_{it}
\bigl[\mathds{1}\{Y_{it}\leq
\widehat h^{\mathrm R}_{t,J,K}(X_{it})\}-\tau\bigr].
\label{eq:quantile_engel_diagonal_identity}
\end{equation}
For each year $t$, we regress $(1-2\tau)\ell_{it}$ on the guided
instruments $\widehat A_{t,J,K}\widehat G_{b,t,K}^{-1/2}b_t^K(W_{it})$
by least squares. Let $c_t\in\mathbb R^J$ be the coefficient
vector. The residual is
$r_{it}=(1-2\tau)\ell_{it}
-b_t^K(W_{it})'\widehat G_{b,t,K}^{-1/2}\widehat A_{t,J,K}'c_t$.
In \eqref{eq:quantile_engel_diagonal_identity}, we replace $(1-2\tau)\ell_{it}$ by $c_t'\widehat A_{t,J,K}\widehat G_{b,t,K}^{-1/2}b_t^K(W_{it})+r_{it}$ and bound the contributions of the fitted values and residuals separately.
For the fitted values, we multiply $c_t$ by $\sqrt{n_t}$ and divide the sum over $i$ by $\sqrt{n_t}$. The squared norms of the resulting vectors sum over $t$ to $\sum_t n_t\|c_t\|^2$ and $\widehat Q_J$, respectively, by \eqref{eq:quantile_engel_statistic}. Applying Cauchy--Schwarz over $t$, we have
\[
\sum_t c_t'\sum_{i=1}^{n_t}
\widehat A_{t,J,K}\widehat G_{b,t,K}^{-1/2}b_t^K(W_{it})
\bigl[\mathds{1}\{Y_{it}\leq
\widehat h^{\mathrm R}_{t,J,K}(X_{it})\}-\tau\bigr]\geq-\sqrt{\widehat Q_J\sum_t n_t\|c_t\|^2}.
\]
For the regression residuals, each product of $r_{it}$ and the
indicator residual
$\mathds{1}\{Y_{it}\leq\widehat h^{\mathrm R}_{t,J,K}(X_{it})\}-\tau$
equals either $-\tau r_{it}$ or
$(1-\tau)r_{it}$. Their sum is therefore at least
$\sum_{t,i}\min\{-\tau r_{it},(1-\tau)r_{it}\}$.
Substituting both lower bounds into \eqref{eq:quantile_engel_diagonal_identity} and using
$\widehat Q_J\leq\overline Q_J$, we obtain
\begin{equation}
\begin{split}
\widehat D_J\geq{}&\tau(1-\tau)\sum_{t,i}\ell_{it}
 -\sqrt{\overline Q_J\sum_t n_t\|c_t\|^2}+\sum_{t,i}\min\{-\tau r_{it},(1-\tau)r_{it}\}.
\end{split}
\label{eq:quantile_engel_diagonal_bound}
\end{equation}
Both $\min\{\tau^2,(1-\tau)^2\}\sum_{t,i}\ell_{it}$ and the
right-hand side of \eqref{eq:quantile_engel_diagonal_bound} are
lower bounds on $\widehat D_J$. We set $\underline D_J$ equal
to the larger of these two bounds.

At the restricted fit $\widehat h^{\mathrm R}_{J,K}$,
$\widehat Q_J\leq\overline Q_J$ and
$\widehat D_J\geq\underline D_J$, so
$\widehat W_J\leq(\overline Q_J-\underline D_J)/\widehat V_J$.
Since the chi-squared tail is decreasing, we obtain
\[
\underline p_J=\mathbb P\!\left(\chi^2_{8J}\geq
8J+\sqrt{8J}\,(\overline Q_J-\underline D_J)/\widehat V_J\right)\leq p_J.
\]

Table~\ref{tab:quantile_engel_unpenalized_by_j}
reports $\overline Q_J$, $\underline D_J$, and $\underline p_J$ for each
sieve dimension. For NPQIV, $J=3$ is the only candidate, so the bounds
in Panel~A require no adjustment. At $\tau=0.25,0.50,0.75$, the $p$-value
lower bounds are $0.951$, $0.999$, and $0.954$ for GARP alone and
$0.913$, $0.999$, and $0.954$ for GARP and quantity monotonicity.
For each QR test in Panel~B, the smallest $\underline p_J$ over
$J=4,8,16$ exceeds $1/3$. The Bonferroni adjustment in
Appendix~\ref{subsec:quantile_engel_pvalue_bounds} therefore gives a
$p$-value lower bound of one for each of the six tests.
Following the rule in the note to Table~\ref{tab:quantile_engel_adaptive},
we report $\widehat J=3$ for NPQIV and $\widehat J=4$ for QR in every case.
Without the penalty, we again find no evidence against either null
hypothesis at any of the three quantiles.

\begingroup
\makeatletter
\setlength{\@fptop}{0pt}
\makeatother
\begin{table}[ht]
\centering
\caption{Lower bounds on $p$-values for quantile Engel curve tests without the penalty}
\label{tab:quantile_engel_unpenalized_by_j}
\small\setstretch{1.1}
\setlength{\tabcolsep}{3pt}
\begin{tabular*}{\textwidth}{@{\extracolsep{\fill}}ccrrrrrr@{}}
\toprule
& & \multicolumn{3}{c}{GARP}
  & \multicolumn{3}{c}{GARP and monotonicity}\\
\cmidrule(lr){3-5}\cmidrule(l){6-8}
$\tau$ & $J$
 & \multicolumn{1}{c}{$\overline Q_J$}
 & \multicolumn{1}{c}{$\underline D_J$}
 & \multicolumn{1}{c}{$\underline p_J$}
 & \multicolumn{1}{c}{$\overline Q_J$}
 & \multicolumn{1}{c}{$\underline D_J$}
 & \multicolumn{1}{c}{$\underline p_J$}\\
\midrule
\multicolumn{8}{@{}l}{\textit{Panel A: NPQIV}}\\
0.25 & 3 & 0.1448 & 2.0598 & 0.9513 & 0.3809 & 2.0214 & 0.9132\\
0.50 & 3 & 0.1286 & 6.0000 & 0.9999 & 0.1286 & 6.0000 & 0.9999\\
0.75 & 3 & 0.1182 & 2.0658 & 0.9549 & 0.1182 & 2.0658 & 0.9549\\
\multicolumn{8}{@{}l}{\textit{Panel B: QR}}\\
0.25 & 4 & 0.2543 & 2.0000 & 0.8878 & 0.1422 & 2.0000 & 0.9049\\
 & 8 & 1.1281 & 5.8244 & 0.9943 & 1.9511 & 5.3252 & 0.9563\\
 & 16 & 3.1592 & 15.0597 & 0.9999 & 4.9546 & 14.0830 & 0.9997\\
0.50 & 4 & 0.2392 & 8.0000 & 0.9999 & 0.2733 & 8.0000 & 0.9999\\
 & 8 & 1.7476 & 16.0000 & 0.9999 & 2.6175 & 16.0000 & 0.9999\\
 & 16 & 4.1579 & 32.0000 & 0.9999 & 4.6102 & 32.0000 & 0.9999\\
0.75 & 4 & 0.2449 & 2.0000 & 0.8893 & 0.1537 & 2.0000 & 0.9032\\
 & 8 & 1.2401 & 5.7476 & 0.9920 & 1.6029 & 5.5203 & 0.9791\\
 & 16 & 3.0149 & 15.1491 & 0.9999 & 6.1287 & 13.5391 & 0.9969\\
\bottomrule
\end{tabular*}
\end{table}
\clearpage
\endgroup

\end{document}